%% file: main.tex
\documentclass[journal=jctcce,manuscript=article,layout=twocolumn]{achemso}
\usepackage[T1]{fontenc}
\usepackage{lmodern}
\makeatletter
\acs@layout@ten
\makeatother
\SectionNumbersOn
\usepackage{amsmath,amssymb,bm,booktabs,array,multirow,threeparttable}
\usepackage{algorithm}
\usepackage[noend]{algpseudocode}
\usepackage{xcolor}
\usepackage{xr-hyper}
\usepackage[colorlinks=true,citecolor=blue,urlcolor=blue,linkcolor=blue]{hyperref}
\setkeys{acs}{articletitle=true,doi=true}
\hypersetup{pdftitle={Accelerating Self-Consistent-Field Convergence with a Minimal-Auxiliary Response Hessian}}
\input{macros.tex}
\title{Accelerating Self-Consistent-Field Convergence with a Minimal-Auxiliary Response Hessian}

\author{Zehao Zhou}
\email{zhouzehao@bza.edu.cn}
\author{Fusong Ju}
\author{Xinran Wei}
\author{Huanhuan Xia}
\affiliation{Zhongguancun Academy \& Zhongguancun Institute of Artificial Intelligence, Beijing, China}


\begin{document}

\begin{tocentry}
\todo{TOC graphic}
\end{tocentry}

\begin{abstract}
Direct inversion in the iterative subspace (DIIS) is the default accelerator of self-consistent-field (SCF) iterations, but each of its iterations costs a full Fock build, which dominates the cost of hybrid-functional calculations in triple-zeta and larger basis sets, and difficult open-shell cases may not converge at all. We replace the tail of the DIIS iteration by a second-order method whose Newton equation is solved with an inexpensive model of the electronic Hessian taken from the TDDFT-ris approximation: the two-electron response is resolved in a minimal auxiliary basis with one or a few Gaussians per atom, the exchange term is restricted to orbitals close to the gap, and the exchange--correlation kernel is omitted. Energies and orbital gradients remain those of the target functional. The model inverse is the initial matrix of a limited-memory quasi-Newton update, DIIS supplies the initial orbitals, and steps are accepted directly, so every Newton iteration consumes one Fock build. The auxiliary work of one Newton iteration grows more slowly with the basis than the cost of a Fock build, so the relative cost falls as the basis grows, from a median auxiliary cost of \val{cost/svp/all/r} Fock builds per Newton iteration in def2-SVP to \val{cost/tzvp/all/r} in def2-TZVP. In a def2-TZVP comparison of \val{tzvp/nstates} states with \val{tzvp/atommin}--\val{tzvp/atommax} atoms on A100 GPUs, the median wall-time speedup of the \val{tier/tzvp/all/pairs} calculations in which both methods reach the same state is \val{tier/tzvp/all/ratio}, with ris faster in \val{tier/tzvp/all/faster} of them and the speedup growing as the basis grows on sets of comparable composition; on the \val{tier/qzvp/open/planned} large open-shell states of \val{tier/qzvp/open/atoms} atoms in def2-QZVP the median wall-time speedup reaches \val{tier/qzvp/open/ratio}, whereas on \val{tier/qzvp/small/atoms}-atom molecules the fixed part of the auxiliary work weighs most. Calculations that do not converge with either method, or that end in different states, are reported individually and excluded from all ratios; on \val{tier/tzvp/all/rescue} of them only the second-order method converged and on none did only DIIS converge. On the \val{ecp/nstates} states of the comparison set whose def2 basis assigns effective core potentials to their 4d/5d transition-metal or iodine centres, ris is faster in each of the \val{tier/ecp/all/pairs} same-state calculations, with a median wall-time speedup of \val{tier/ecp/all/ratio}.
\end{abstract}

\section{Introduction}
The self-consistent-field (SCF) equations of Hartree--Fock and Kohn--Sham (KS) theory are solved at every geometry of an optimization or molecular-dynamics trajectory and precede essentially all correlated and response calculations.\cite{lehtola2020} For a fixed basis and functional, the cost of an SCF calculation is the product of two factors: the cost of one construction of the effective one-electron operator (a Fock build) and the number of such builds needed to reach self-consistency. Much recent effort, including GPU implementations,\cite{gpu4pyscf2024,gpu4pyscf2025} has gone into the first factor. This work addresses the second factor in the regime in which it matters most: hybrid functionals in triple-zeta and larger basis sets, molecules with one to several hundred atoms, and open-shell states that converge slowly. There a single Fock build takes minutes of GPU time, and an iteration saved is worth that much.

Pulay's commutator DIIS\cite{pulay1980,pulay1982} remains the default accelerator in most programs. It is inexpensive, since it extrapolates Fock matrices from a small subspace of previous iterates, and usually converges in 10--30 iterations from a good guess. It offers no guarantee of energy decrease, however, and may oscillate or stagnate for small-gap and open-shell systems. Energy-based interpolation schemes such as EDIIS\cite{ediis2002} and ADIIS\cite{adiis2010} improve the early iterations, and level shifting\cite{levelshift1973} stabilizes difficult cases at the price of slower final convergence. Direct minimization methods instead treat the energy as a function of orbital rotations. Fully second-order (quadratically convergent) SCF\cite{bacskay1981,headgordon1988}, which builds on the integral-direct SCF formulations of Alml\"of and co-workers\cite{almlof1982}, requires the action of the electronic Hessian, whose exact evaluation costs approximately one Fock build per Hessian--vector product. Approximate second-order methods\cite{chaban1997,neese2000} combine a model Hessian with quasi-Newton updates. Geometric direct minimization (GDM)\cite{gdm2002} uses quasi-Newton updates on the manifold of orthonormal orbitals and has recently been extended to low-spin restricted open-shell theory.\cite{burton2025} The augmented Roothaan--Hall (ARH) method\cite{arh2008} builds a Hessian model from previous density and Fock matrices. Trust-region augmented-Hessian (TRAH) solvers\cite{trah2021} and the co-iterative augmented Hessian of PySCF\cite{sun2016} provide robust second-order convergence for restricted and unrestricted references, at the cost of exact response evaluations in the inner iterations. Quasi-Newton unitary optimization (QUOTR)\cite{quotr2024} minimizes the number of Fock builds with a limited-memory BFGS update. General quasi-Newton strategies for wave-function optimization were reviewed by Fischer and Alml\"of.\cite{fischer1992}

These methods face a common trade-off. Without second-order information in the inner iterations, more outer iterations are required. With exact second-order information, each inner iteration costs about as much as an outer iteration. A Hessian model that is much cheaper than a Fock build but still captures the dominant two-electron coupling avoids both costs. Such models exist in excited-state theory. Density fitting (resolution of the identity, RI) of four-index integrals\cite{whitten1973,dunlap1979,eichkorn1995,weigend2006} reduces the cost of Coulomb-type contractions. The simplified TDA of Grimme\cite{stda2013} and the TDDFT-as approach of Giannone and Della Sala\cite{as2020} show that monopole- or minimal-basis approximations to the response kernel give useful excitation energies. Zhou, Della Sala, and Parker formalized this idea as TDDFT-ris,\cite{ris2023} in which the Coulomb and exchange response integrals are fitted with one $s$-type Gaussian per atom, whose exponent is set by an element-specific radius, and the exchange--correlation kernel is neglected. The same minimal-auxiliary operator, enriched with higher angular momentum, preconditions exact TDDFT solvers so that they converge in about five iterations.\cite{rid2024} The orbital Hessian of the SCF energy at a stationary point is, up to a constant factor, the static response matrix $\ApB$ whose action TDDFT-ris approximates. This makes the ris operator a natural model Hessian for orbital optimization. Its auxiliary work grows more slowly with the basis than the steeply scaling cost of a Fock build, so the relative cost of the model should fall as the basis grows.

The present work tests this idea for ground-state KS theory. Our contributions are as follows.
(i) We formulate a second-order SCF iteration for restricted and unrestricted KS (RKS, UKS) in which the Newton equation is solved by Krylov iteration with the ris model of $\ApB$, using separate auxiliary bases for Coulomb and exchange and restricting the exchange coupling to occupied and virtual orbitals close to the gap. The inverse of this model serves as the variable initial matrix of an L-BFGS recursion,\cite{nocedal1980,lbfgs1989} so that curvature information from previous steps corrects the model. Energies and gradients are those of the target functional throughout.
(ii) We combine the solver with a DIIS prewarm that switches on an orbital-gradient criterion and with direct step acceptance, so that every Newton iteration consumes exactly one Fock build.
(iii) We analyze the cost of a Newton iteration relative to a Fock build. The resulting balance explains when fewer builds also mean shorter wall time, and why the gain increases with the size of the basis.
(iv) We evaluate the method with PBE0 in def2-TZVP on \val{tzvp/nstates} states with \val{tzvp/atommin}--\val{tzvp/atommax} atoms in four subsets fixed before the calculations, in def2-TZVPD and def2-QZVP on subsets, and on two single systems with 170 and 660 atoms. The wall time of the complete SCF is the primary metric and the number of Fock builds the secondary one. Calculations that fail, do not converge within the build budget, or end in different states are reported as such and never enter a ratio.
We make no claim that minimal-auxiliary curvature, limited-memory updates, or a DIIS-to-Newton switch are individually new. The contribution lies in their combination, in the cost analysis, and in the evaluation. A complete def2-SVP comparison of the same subsets, the model ablations, and all per-system data are given in the Supporting Information.

\section{Theory}
\subsection{Orbital parametrization, gradient, and Hessian}
We consider real orbitals with integer occupations. For one spin channel, let $\mathbf{C}=[\mathbf{C}_{\mathrm{o}}\,\mathbf{C}_{\mathrm{v}}]$ contain $o$ occupied and $v$ virtual orbitals, and let indices $i,j$ ($a,b$) label occupied (virtual) orbitals. A unitary orbital update is parametrized by the matrix $\mathbf{x}\in\mathbb{R}^{o\times v}$, with $x_{ia}=\kappa_{ai}$:
\begin{equation}
\mathbf{C}(\mathbf{x})=\mathbf{C}\exp(\mathbf{K}),\qquad
\mathbf{K}=\begin{pmatrix}\mathbf{0}&-\mathbf{x}\\ \mathbf{x}^{\T}&\mathbf{0}\end{pmatrix}.
\label{eq:rotation}
\end{equation}
Occupied--occupied and virtual--virtual rotations leave the energy invariant and are excluded. We use this freedom to work in the semicanonical basis at every iteration, in which the occupied and virtual blocks of the current Fock matrix $\mathbf{F}$ are diagonal with eigenvalues $\varepsilon_i$ and $\varepsilon_a$.

For RKS, the energy derivatives at $\mathbf{x}=\mathbf{0}$ are
\begin{equation}
\frac{\partial E}{\partial x_{ia}} = 4F_{ia},\qquad
\frac{\partial^2 E}{\partial x_{ia}\,\partial x_{jb}} \simeq 4\ApB_{ia,jb},
\label{eq:rks-derivs}
\end{equation}
where, for a hybrid functional with exact-exchange fraction $\cx$,
\begin{multline}
\ApB_{ia,jb} = \delta_{ij}\delta_{ab}(\varepsilon_a-\varepsilon_i) + 4(ia|jb)\\
- \cx\big[(ij|ab)+(ib|ja)\big] + 4 (ia|f_{\mathrm{xc}}|jb).
\label{eq:apb-rks}
\end{multline}
Here $(pq|rs)$ denotes electron-repulsion integrals in Mulliken notation and $f_{\mathrm{xc}}$ is the exchange--correlation kernel. For range-separated hybrids, the exchange integrals involve the corresponding attenuated operator. The ``$\simeq$'' in eq~\ref{eq:rks-derivs} indicates that terms proportional to $F_{ia}$, which vanish at convergence, are omitted. For UKS with spin labels $\sigma,\tau$,
\begin{equation}
\frac{\partial E}{\partial x^{\sigma}_{ia}} = 2F^{\sigma}_{ia},\qquad
\frac{\partial^2 E}{\partial x^{\sigma}_{ia}\,\partial x^{\tau}_{jb}} \simeq 2\ApB^{\sigma\tau}_{ia,jb},
\end{equation}
with
\begin{multline}
\ApB^{\sigma\tau}_{ia,jb} = \delta_{\sigma\tau}\delta_{ij}\delta_{ab}(\varepsilon^{\sigma}_a-\varepsilon^{\sigma}_i) + 2(i^\sigma a^\sigma|j^\tau b^\tau)\\
- \delta_{\sigma\tau}\cx\big[(i^\sigma j^\sigma|a^\sigma b^\sigma)+(i^\sigma b^\sigma|j^\sigma a^\sigma)\big] + 2(i^\sigma a^\sigma|f^{\sigma\tau}_{\mathrm{xc}}|j^\tau b^\tau).
\label{eq:apb-uks}
\end{multline}
The Coulomb term couples all four spin blocks, whereas exact exchange couples only equal spins. In both cases the constant factor cancels from the Newton equation, which takes the common form
\begin{equation}
\ApB\,\mathbf{x} = -\Fov ,
\label{eq:newton}
\end{equation}
with $\mathbf{x}$ and $\Fov$ stacked over spins for UKS. The Hessian is applied as an operator; no matrix of dimension $ov\times ov$ is formed.

\subsection{Minimal-auxiliary (ris) model of the response operator}
Following TDDFT-ris,\cite{ris2023} each two-electron integral in eq~\ref{eq:apb-rks} or~\ref{eq:apb-uks} is approximated by Coulomb-metric density fitting,
\begin{equation}
(pq|rs) \approx \sum_{PQ}(pq|P)\,[\mathbf{V}^{-1}]_{PQ}\,(Q|rs)=\sum_{P}T^{P}_{pq}T^{P}_{rs},
\label{eq:ri}
\end{equation}
with $V_{PQ}=(P|Q)=\sum_{R}L_{PR}L_{QR}$ and $T^{P}_{pq}=\sum_{Q}(pq|Q)[\mathbf{L}^{-1}]_{PQ}$. The auxiliary basis is minimal. Each atom $A$ carries one uncontracted Gaussian shell per angular momentum, with exponent
\begin{equation}
\alpha_A = \theta / R_A^{2},\qquad \theta = 0.2,
\end{equation}
where $R_A$ is the element-specific radius of the TDDFT-ris parametrization. We use separate fitting sets for Coulomb and exchange. The Coulomb set $\mathcal{J}$ contains $s$ and $p$ shells on non-hydrogen atoms and an $s$ shell on hydrogen; the exchange set $\mathcal{K}$ contains a single $s$ shell per atom. The numbers of auxiliary functions, $\Nj$ and $\Nk=N_{\mathrm{atom}}$, therefore grow linearly with the number of atoms, are independent of the one-electron basis, and are one to two orders of magnitude smaller than standard RI-J basis sets.\cite{weigend2006} For range-separated hybrids, the exchange metric is evaluated with the attenuated operator. The exchange--correlation kernel is omitted entirely, as in TDDFT-ris.

The exchange term of eqs~\ref{eq:apb-rks} and~\ref{eq:apb-uks} is restricted to occupied and virtual orbitals that are close to the gap. With a window $K_{\mathrm{trunc}}$, the exchange coupling is retained for occupied orbitals within $K_{\mathrm{trunc}}$ of the lowest unoccupied orbital and for virtual orbitals within $K_{\mathrm{trunc}}$ of the highest occupied orbital; all other exchange integrals are dropped. The truncation removes only small corrections where the orbital-energy denominator of the Newton equation is large, and it reduces the cost of the exchange tensors and of their products. The window must exceed the HOMO--LUMO gap, since otherwise no occupied or no virtual orbital remains. In a scan from 10 to 80~eV (Supporting Information) the number of Fock builds and the wall time changed little; we use $K_{\mathrm{trunc}}=40$~eV throughout.

The resulting model is
\begin{multline}
\ApBris_{ia,jb} = \delta_{ij}\delta_{ab}(\varepsilon_a-\varepsilon_i) + 4\sum_{P\in\mathcal{J}} T^{P}_{ia}T^{P}_{jb}\\
- \cx\sum_{P\in\mathcal{K}_{ijab}}\big(T^{P}_{ij}T^{P}_{ab} + T^{P}_{ib}T^{P}_{ja}\big)
\label{eq:apb-ris}
\end{multline}
for RKS, where $\mathcal{K}_{ijab}$ is the exchange window. The window is defined by all four orbital indices, so a truncated tensor $T^{P}_{ij}$ or $T^{P}_{ab}$ cannot be reused between the $(ij|ab)$ and $(ib|ja)$ contractions; each of the two exchange contractions needs its own truncated tensor. The UKS model follows from eq~\ref{eq:apb-uks} in the same way, with factor 2 on the Coulomb term in all four spin blocks and same-spin exchange only. The orbital-energy differences are exact in the semicanonical basis, so all of the model error resides in the two-electron and kernel terms.

\paragraph{Cost per iteration.}
Because the orbitals change at every Newton iteration, the MO-basis tensors $T^{P}_{ia}$ ($P\in\mathcal{J}$) and $T^{P}_{ij}$, $T^{P}_{ab}$, $T^{P}_{ia}$ ($P\in\mathcal{K}$, hybrids only) must be rebuilt each time. In the build, the three-index AO integrals $(\mu\nu|P)$ are evaluated, transformed to the MO basis at a cost of $\mathcal{O}(N_{\mathrm{bf}}^{2}N_{\mathrm{aux}}\,o)$ and $\mathcal{O}(N_{\mathrm{bf}}N_{\mathrm{aux}}(ov+v^{2}))$, and multiplied by the inverse Cholesky factor of the metric. The metric and its factor depend only on the geometry and are computed once. One matrix--vector product (MVP) with eq~\ref{eq:apb-ris} costs $\mathcal{O}(\Nj ov)$ for the Coulomb term and $\mathcal{O}(\Nk ov(o+v))$ for the exchange term, the latter with the truncated index ranges. Storage of the persistent tensors is $\Nj ov+\Nk(o^{2}+v^{2}+ov)$ numbers per spin. For a fixed molecule, the auxiliary work grows at most quadratically with the number of basis functions $N_{\mathrm{bf}}$, through the integral transformation, while $N_{\mathrm{aux}}$ is fixed; a hybrid-functional Fock build grows more steeply, through the four-index exchange integrals and the larger number of significant shell quartets. The auxiliary work therefore becomes relatively cheaper as the basis grows, which section~\ref{sec:costbasis} quantifies. In the present implementation the transformation, not the matrix--vector products, dominates the auxiliary time at the largest sizes: for the 660-atom system of section~\ref{sec:single} the rebuild of the ris tensors takes \val{probe/build}~s, against \val{probe/mvp}~s per matrix--vector product, so the auxiliary work of one Newton iteration is \val{probe/aux4}~s and a Fock build \val{probe/fock}~s.

\subsection{Quasi-Newton correction with the ris initial inverse}
The ris model neglects $f_{\mathrm{xc}}$ and approximates the two-electron couplings. We correct it with information gathered along the trajectory. Let $\mathbf{x}^{(k)}$ be the accepted step at iteration $k$ and $\Fov^{(k)}$ the gradient in the semicanonical basis of that iteration. After the next Fock build and semicanonicalization, previous vectors are expressed in the new basis through
\begin{equation}
\mathcal{R}(\mathbf{v}) = \mathbf{R}_{\mathrm{oo}}\,\mathbf{v}\,\mathbf{R}_{\mathrm{vv}}^{\T},\qquad
\mathbf{R}=\mathbf{C}^{(k+1)\T}\mathbf{S}\,\mathbf{C}^{(k)},
\label{eq:transport}
\end{equation}
where $\mathbf{S}$ is the AO overlap matrix and $\mathbf{R}_{\mathrm{oo}}$, $\mathbf{R}_{\mathrm{vv}}$ are its occupied and virtual diagonal blocks. The new curvature update is
\begin{equation}
\mathbf{s}_k=\mathcal{R}(\mathbf{x}^{(k)}),\qquad
\mathbf{y}_k=\Fov^{(k+1)}-\mathcal{R}(\Fov^{(k)}),
\end{equation}
in the units of eq~\ref{eq:newton}. All stored updates are carried to the current basis with eq~\ref{eq:transport} and retained only if $\mathbf{s}^{\T}\mathbf{y}>10^{-8}\norm{\mathbf{s}}\norm{\mathbf{y}}$. At most $m=10$ updates are kept. Equation~\ref{eq:transport} is exact for rotations within the occupied and virtual subspaces. For finite occupied--virtual rotations it is an approximation, and we do not claim the convergence properties of Riemannian BFGS.

The step is $\mathbf{x}=-\mathbf{W}_k\Fov$. Here $\mathbf{W}_k$ is the L-BFGS inverse-Hessian approximation obtained from the stored updates by the standard two-loop recursion,\cite{nocedal1980} with the initial matrix
\begin{equation}
\mathbf{W}^{0}_k = \big[\ApBris(\mathbf{C}^{(k)})\big]^{-1}.
\end{equation}
The initial matrix is rebuilt at every iteration from the current orbitals, unlike the scalar initial matrix of conventional L-BFGS. Its action on the intermediate vector $\mathbf{q}$ of the first loop is computed by solving $\ApBris\,\mathbf{r}=\mathbf{q}$ with a Krylov subspace (Galerkin) linear solver of the type used for coupled-perturbed equations,\cite{pople1979} preconditioned by the orbital-energy differences $\varepsilon_a-\varepsilon_i$. The solver is stopped at a relative residual of $10^{-3}$ or after four matrix--vector products; the quasi-Newton recursion absorbs the error of this inexact inner solve. Only one linear solve is needed per Newton iteration. The two recursion loops cost $\mathcal{O}(m\,ov)$ operations. When no history is available (first step, or $m=0$), the step reduces to the inexact Newton step of the ris model.

Two optional ingredients act on the model only and are used only in the development measurements of the Supporting Information. A level shift replaces $\ApBris$ by $\ApBris+\sigma$ in eq~\ref{eq:newton}, with the gradient left exact; the ``gap'' rule sets $\sigma=0.01-E_{\mathrm{gap}}$ when the smallest semicanonical gap $E_{\mathrm{gap}}$ is negative and $\sigma=0$ otherwise. A diagonal model that keeps only $\varepsilon_a-\varepsilon_i$ isolates the contribution of the ris two-electron coupling in an ablation.

\subsection{Start-up, step control, and acceptance}
\label{sec:switch}
The ris model is a local approximation, and far from convergence the orbitals may not yet resemble the final state. We therefore start with conventional DIIS from the initial guess and switch to the Newton iteration once the DIIS orbital gradient falls below a threshold $g_{\mathrm{sw}}=0.03$. The switch is driven by the state of the iteration; there is no forced switch after a fixed number of cycles. The last DIIS Fock matrix is reused, so the switch costs no additional Fock build. The prewarm and the Newton phase each have a budget of 200 iterations (400 for the reattempted states, Computational Details); if the prewarm exhausts its budget without reaching $g_{\mathrm{sw}}$, the Newton phase starts from the last DIIS iterate.

Each step is scaled uniformly so that $\max_{ia}|x_{ia}|\le 0.2$~rad, and it is accepted directly, without line search and without an energy test. One Fock build follows each step, so every build after the switch advances the iteration and none is spent on rejected trials. Direct acceptance relies on the prewarm having brought the iteration close enough to the solution. It does not guarantee monotonic energy decrease, and the step cap is the only globalization. Fock matrices after a step are computed incrementally from the density difference, as in DIIS; this is used by both algorithms, and late iterations of both therefore cost less per build than the first ones. Convergence is declared when the energy change between consecutive iterations is below $10^{-8}\,E_\mathrm{h}$ and the orbital-gradient norm, in the convention of PySCF ($2\norm{\Fov}$ for RKS and $\norm{\Fov}$ for UKS), is below $10^{-6}$. The two algorithms use identical criteria. The gradient controls the accuracy: at $\norm{\mathbf{g}}=10^{-6}$ the energy error is of order $g^{2}/\lambda\approx 3\times10^{-10}\,E_\mathrm{h}$ for typical curvature $\lambda$, whereas a tighter bound on the energy change falls below the numerical noise of a system with several hundred atoms (Supporting Information).

The complete procedure is summarized in Algorithm~\ref{alg:soscf}.

\begin{algorithm*}[tb]
\caption{SOSCF with the ris model Hessian (RKS \& UKS)}
\label{alg:soscf}
\small
\begin{algorithmic}[1]
\Require initial density $\mathbf{D}_0$; switch threshold $g_{\mathrm{sw}}$; history size $m$; step cap $x_{\max}$
\State Run DIIS from $\mathbf{D}_0$ until $\norm{\mathbf{g}}<g_{\mathrm{sw}}$ or the prewarm budget is exhausted
\State Build the auxiliary metrics $\mathbf{V}_{\mathcal{J}},\mathbf{V}_{\mathcal{K}}$ and their Cholesky factors once
\State $\mathcal{H}\gets\emptyset$; reuse the last DIIS Fock matrix $\mathbf{F}$ and energy $E$
\For{$k=0,1,2,\dots$}
  \State Semicanonicalize $\mathbf{C}$ with respect to $\mathbf{F}$; form $\Fov$
  \If{$|\Delta E|<10^{-8}$ \textbf{and} $\norm{\mathbf{g}}<10^{-6}$} \State \textbf{return} converged \EndIf
  \If{$k>0$}
    \State Transport stored updates and $(\mathbf{x}^{(k-1)},\Fov^{(k-1)})$ with eq~\ref{eq:transport}
    \State Append $(\mathbf{s},\mathbf{y})$; discard updates failing the curvature test; keep last $m$
  \EndIf
  \State $\mathbf{q}\gets\Fov$; \textbf{for} $(\mathbf{s}_l,\mathbf{y}_l)\in\mathcal{H}$, newest first: $a_l\gets\rho_l\mathbf{s}_l^{\T}\mathbf{q}$, $\mathbf{q}\gets\mathbf{q}-a_l\mathbf{y}_l$
  \State Rebuild ris tensors for the current $\mathbf{C}$ \Comment{one build per iteration}
  \State Solve $\ApBris\mathbf{r}=\mathbf{q}$ by Krylov iteration (rel.\ residual $10^{-3}$, $\le 4$ MVPs)
  \State \textbf{for} $l$ oldest first: $b\gets\rho_l\mathbf{y}_l^{\T}\mathbf{r}$, $\mathbf{r}\gets\mathbf{r}+(a_l-b)\mathbf{s}_l$
  \State $\mathbf{x}\gets-\mathbf{r}$; \textbf{if} $\max|x_{ia}|>x_{\max}$: $\mathbf{x}\gets\mathbf{x}\,x_{\max}/\max|x_{ia}|$ \Comment{step cap, then direct acceptance}
  \State $\mathbf{C}\gets\mathbf{C}\exp(\mathbf{K}(\mathbf{x}))$; build $\mathbf{F}$ and $E$ incrementally \Comment{one Fock build}
\EndFor
\end{algorithmic}
\end{algorithm*}

\subsection{Cost balance}
\label{sec:costmodel}
Let $t_F$ be the time of one Fock build, $N_{\mathrm{D}}$ the number of builds needed by DIIS, $N_{\mathrm{w}}$ the number of prewarm builds, and $N_{\mathrm{N}}$ the number of Newton iterations. Each Newton iteration adds the auxiliary time $t_{\mathrm{aux}}=t_{\mathrm{build}}+n_{\mathrm{MVP}}t_{\mathrm{MVP}}+t_{\mathrm{small}}$, where $t_{\mathrm{small}}$ covers semicanonicalization, history transport, the recursion, and the matrix exponential. The prewarm is common to both algorithms. To first order, the method reduces wall time if and only if
\begin{equation}
\frac{N_{\mathrm{D}}-N_{\mathrm{w}}-N_{\mathrm{N}}}{N_{\mathrm{N}}} \;>\; \frac{t_{\mathrm{aux}}}{t_F}\equiv r ,
\label{eq:breakeven}
\end{equation}
where the left-hand side is the number of builds saved per Newton iteration and depends on the quality of the curvature model, while the right-hand side is the auxiliary cost per Newton iteration in units of a Fock build and depends on the implementation, on the system, and on the basis. A reduction in builds by itself is therefore not sufficient. The builds that the method saves are the last ones of the DIIS run, which are incremental and cheaper than the average; eq~\ref{eq:breakeven} with the average $t_F$ is therefore optimistic. The corresponding estimate of the relative wall time is $T_{\mathrm{ris}}/T_{\mathrm{DIIS}}\approx(N_{\mathrm{w}}+N_{\mathrm{N}}+rN_{\mathrm{N}})/N_{\mathrm{D}}$, with $t_F$ taken as the mean build time of the Newton phase. Section~\ref{sec:costbasis} tests this estimate against the measurements.

\section{Computational Details}
\paragraph{Implementation and software.}
The method was implemented in a development version of GPU4PySCF 1.5.2\cite{gpu4pyscf2024,gpu4pyscf2025} (with PySCF 2.12.1,\cite{pyscf2020} CuPy 13.4.1, and Libxc 7.0.0\cite{libxc2018}), reusing the ris three-index integral and MVP kernels of its TDDFT-ris module for the static $\ApB$ operator in RKS and UKS form. A CPU implementation with the same algorithm was written for PySCF-forge. \todo{repository/commit identifiers and release plan.} The source was frozen before the benchmark calculations. The occupied--occupied and virtual--virtual ris tensors are unpacked once per Newton step and reused by all matrix--vector products of that step. The Coulomb MO tensor $T^{P}_{ia}$ ($P\in\mathcal{J}$) is kept in GPU memory when it requires less than 30~GB; otherwise the Coulomb three-index integrals are evaluated on the fly in every product. In the def2-TZVP comparison the tensor was stored for all \val{tzvp/jstored} ris solves. For the 660-atom system in def2-TZVP the Coulomb term is evaluated on the fly and the remaining ris tensors are held in host memory, because they do not fit in GPU memory (section~\ref{sec:single}).

\paragraph{Hardware.}
Every SCF solve used a single NVIDIA A100-SXM4-80GB GPU. The comparison runs ran on four-GPU cloud nodes (48--56 virtual CPU cores and 480--980~GB of host memory per node, as allocated by the scheduler) with one state per GPU; the two algorithms of a state ran sequentially in one process on the same GPU and shared the integration grid and the initial guess. Independent solves for different states ran concurrently on the other GPUs of the node, and no solve was distributed over several GPUs. The single-system measurements of section~\ref{sec:single} ran on a workstation with one A100-SXM4-80GB, two Intel Xeon Platinum 8362 processors (2\,$\times$\,32 cores, 2.8~GHz), and 227~GiB of host memory, with NVIDIA driver 535.129.03 and the CUDA 12.8 runtime. The same software installation was used on the cloud nodes.

\paragraph{Numerical settings.}
The functional was PBE0\cite{pbe01999} throughout. The primary basis set is def2-TZVP;\cite{def22005} def2-TZVPD\cite{diffuse2010} and def2-QZVP\cite{def22005} were used on subsets, and def2-SVP for the comparison in the Supporting Information. Exchange--correlation grids were those of PySCF level 3 (Treutler--Ahlrichs radial and Becke partitioning\cite{treutler1995,becke1988}) with NWChem-type pruning, without a density cutoff on the grid; the integral screening threshold was $10^{-14}$, and the target Fock build used no density fitting. Both algorithms started from the same superposition-of-atomic-densities (MINAO) guess,\cite{lehtola2019,pyscf2020} without symmetry breaking for UKS, and used the same grid.

\paragraph{Algorithm settings.}
The DIIS reference is the default commutator DIIS of GPU4PySCF (subspace of eight, from the first iteration, no damping or level shift) with a budget of 200 iterations (400 for the reattempted states). SOSCF-ris used the following settings in all calculations of the main text unless stated otherwise: DIIS prewarm with $g_{\mathrm{sw}}=0.03$ and no forced switch; Coulomb fitting set $\mathcal{J}=$ sp, exchange fitting set $\mathcal{K}=$ s (one $s$ function per atom), $\theta=0.2$; $K_{\mathrm{trunc}}=40$~eV; Krylov inner solver with relative tolerance $10^{-3}$ and at most four matrix--vector products; L-BFGS memory $m=10$; step cap 0.2~rad; direct acceptance; double-precision ris tensors.

\paragraph{Stopping criteria and reattempts.} Both algorithms used the convergence criterion $|\Delta E|<10^{-8}\,E_\mathrm{h}$ and $\norm{\mathbf{g}}<10^{-6}$. Every solve stopped when the convergence criteria were met or when its iteration budget was exhausted; the budget was 200 iterations per phase (DIIS prewarm and ris Newton phase) in the standard settings and for the 660-atom system, and 400 iterations per phase for the reattempted states. Wall time was measured throughout but never used as a stopping criterion. States for which the two algorithms did not reach a common converged state within the standard budget were reattempted with the 400-iteration budget, and the results of that attempt are used throughout. One untimed Fock build precedes each state, so that the code paths are warm; it is not counted. DIIS always ran first in its process, so the ris solve includes the one-time initialization of the ris kernels. This favours DIIS slightly and corresponds to what a user of a single calculation experiences.

\paragraph{Metrics.}
The primary metric is the wall time of the complete SCF solve, measured with a host timer after synchronizing the CUDA stream at both ends. It includes the prewarm, all Fock builds, ris tensor builds, Krylov solves, and overhead, and it excludes molecule and grid setup, which are identical for both algorithms, as well as a final verification and file output. The secondary metric is the number of Fock builds, which counts every evaluation of the KS potential during the solve, including the prewarm and the Newton iterations. ris matrix--vector products are counted separately and are never converted into Fock-build equivalents. Per-state speedups $N_{\mathrm{DIIS}}/N_{\mathrm{ris}}$ and $t_{\mathrm{DIIS}}/t_{\mathrm{ris}}$ are reported as ranges and medians, or as counts of faster systems, over the same-state states of one subset; we do not sum wall times or build counts across states, because such sums are dominated by the slowest and largest members. Each solve was timed once. Repeated solves with identical settings on the same GPU reproduced the wall time of the 170-atom system in def2-SVP to within \val{repeat/diis/spread}\% (DIIS, three runs) and \val{repeat/ris/spread}\% (ris, three runs) at identical build counts (Supporting Information), so the wall-time differences reported below exceed the run-to-run variation by an order of magnitude or more.

\paragraph{Comparison set.}
The states were taken from published benchmark sets\cite{gmtkn2017,rost2021,s30l2015,s12l2012,l72013,lnci2022}, assembled and partitioned before any of the calculations reported here. The def2-TZVP set contains \val{tzvp/nstates} states on \val{tzvp/ngeom} geometries (\val{tzvp/nrks} RKS, \val{tzvp/nuks} UKS) with \val{tzvp/atommin}--\val{tzvp/atommax} atoms and \val{tzvp/naomin}--\val{tzvp/naomax} basis functions; its composition per subset is listed in Table~\ref{SI-tab:set} of the Supporting Information. It consists of every state of the def2-SVP comparison set of the Supporting Information except the \val{tzvp/ndropped} states that require effective core potentials. The four subsets separate size from difficulty and are reported separately: small and medium molecules (L1, \val{tier/tzvp/small/atoms} atoms) from GMTKN55\cite{gmtkn2017} and ROST61;\cite{rost2021} large closed-shell host--guest and noncovalent complexes (L2, \val{tier/tzvp/closed/atoms} atoms) from S30L, S12L, L7, and LNCI16\cite{s30l2015,s12l2012,l72013,lnci2022} and one boron- and nitrogen-doped polycyclic aromatic hydrocarbon; large open-shell and hard states (L3, \val{tier/tzvp/open/atoms} atoms), namely transition-metal clusters from crystal structures, nitrogenase P-cluster models, high-spin polycyclic hydrocarbons, and vertical ions of large complexes; and small hard open-shell states (L4, \val{tier/tzvp/hard/atoms} atoms). \val{tzvp/nalso} states of the small \& medium subset that are also known to be hard are counted only there. Table~\ref{tab:states} lists every state of the comparison set with its size in each basis.

\paragraph{Open-shell states and exclusions.} Multiplicity and charge of all open-shell states follow the published or constructed reference. The $2S$ column gives $2S=N_\alpha-N_\beta$, the spin polarization fixed in the UKS calculation; for a pure spin state this corresponds to multiplicity $2S+1$. The high-spin solutions of multinuclear clusters are used deliberately, because they place many electrons in singly occupied orbitals on several metal centres and expose the convergence behaviour of the optimizer; they are not claimed to be the chemical ground states of these compounds. Six broken-symmetry $2S=0$ singlets were excluded: those of Fe$_4$S$_4$(SCH$_3$)$_4$, acene-8, acene-20, the Fe--O--Fe porphyrin, the nitrogenase P-cluster model P$^{\mathrm{N}}$, and a synthetic Fe$_8$S$_7$Co$_2$ cluster; for none of them was a reproducible preparation of the broken-symmetry initial guess available. A separate subset of \val{ecp/nstates} states requires def2 effective core potentials\cite{andrae1990} on their 4d/5d transition-metal or iodine centres (section~\ref{sec:ecp}; Table~\ref{tab:ecpstates}); these states use the same settings and evaluation protocol with the ECPs and are reported as a single subset (LECP) rather than merged into the subsets of the main comparison.

\begin{table*}[p]
\caption{The comparison set: size subset (L1--L4, atom range below the code), state, atoms, charge $q$, spin $2S$, and number of basis functions $N_{\mathrm{bf}}$. SVP, TZVP, TZVPD, and QZVP denote def2-SVP, def2-TZVP, def2-TZVPD, and def2-QZVP. A dash marks states without a calculated basis size in that basis. The names of the four subsets are given in Computational Details. Ref.\ gives the provenance of the coordinates: a benchmark-set name cites the published set, COD $n$ is Crystallography Open Database entry $n$, a bare citation marks coordinates taken from the cited publication or repository, and This work marks geometries constructed for this study. The vertical ionizations were built on the published neutral geometries of the same complexes.}
\label{tab:states}
\centering
\scriptsize
\setlength{\tabcolsep}{2pt}
\begin{tabular}{@{}>{\centering\arraybackslash}p{1.4cm}lrrcrrrrl@{}}
\toprule
 & & & & & \multicolumn{4}{c}{$N_{\mathrm{bf}}$} & \\
\cmidrule(lr){6-9}
Subset & State & Atoms & $q$ & $2S$ & SVP & TZVP & TZVPD & QZVP & Ref.\ \\
\midrule
\input{generated/lb_states_cmp.tex} 
\bottomrule
\end{tabular}
\end{table*}

\begin{table}[tbp]
\caption{The ECP subset (LECP): state, atoms, charge $q$, spin $2S$, and number of basis functions $N_{\mathrm{bf}}$ in def2-TZVP with the def2 ECPs; the atom range is shown below the LECP code. Ref.\ gives the provenance of the coordinates, as in Table~\ref{tab:states}.}
\label{tab:ecpstates}
\centering
\scriptsize
\setlength{\tabcolsep}{1.5pt}
\begin{tabular}{@{}>{\centering\arraybackslash}p{1.4cm}lrrcrl@{}}
\toprule
 & & & & & \multicolumn{1}{c}{$N_{\mathrm{bf}}$} & \\
\cmidrule(lr){6-6}
Subset & State & Atoms & $q$ & $2S$ & ECP & Ref.\ \\
\midrule
\input{generated/lb_states_ecp.tex} 
\bottomrule
\end{tabular}
\end{table}

\paragraph{Same-state verification.}
A state enters a same-state comparison only if both algorithms report convergence within their budgets and their final energies agree to within $10^{-5}\,E_\mathrm{h}$. The convergence criteria pin each solve within roughly $10^{-9}\,E_\mathrm{h}$ of its stationary point, so the $10^{-5}\,E_\mathrm{h}$ threshold lies four orders of magnitude above the numerical band and is $10^{-5}\,E_\mathrm{h}=0.01$\,m$E_\mathrm{h}$, 3.5 times below the smallest difference between distinct solutions encountered in this set ($0.035$\,m$E_\mathrm{h}$); it therefore separates identical solutions from genuinely different ones. On the same-state def2-TZVP states the final energies agree to \val{tzvp/audit/dE}~$E_\mathrm{h}$, the $\langle S^2\rangle$ values to \val{tzvp/audit/dS2}, and the Mulliken atomic spin populations to \val{tzvp/audit/dloc}. Every other outcome is reported individually: ris converged but DIIS did not (``ris only''), the converse (``DIIS only''), neither converged, or both converged to energies that differ by more than $10^{-5}\,E_\mathrm{h}$ (``different states''). None of these enters a ratio, and no speedup is derived from a calculation that did not converge.

\section{Results and Discussion}
\subsection{Comparison by subset in def2-TZVP}
\label{sec:tzvp}
\iftzvpcomplete\else
\pending{The def2-TZVP comparison is complete for \val{tier/tzvp/all/done} of the \val{tzvp/nstates} states; the remaining \val{tier/tzvp/all/pending} are running. Tables~\ref{tab:tzvp}, \ref{tab:open}, and~\ref{tab:unpaired}, Figure~\ref{fig:basis}, and every number of this section are regenerated from the result files when they land; this box disappears automatically when the set is complete. Interpretations below that rest on single subsets are provisional until then.}
\fi
\begin{table*}[tb]
\caption{Comparison of DIIS and SOSCF-ris by subset in def2-TZVP, def2-TZVPD, and def2-QZVP (PBE0, 200-iteration budget per phase, 400 for the reattempted states of Table~\ref{tab:unpaired}, ris with $K_{\mathrm{trunc}}=40$~eV). $N_{\mathrm{st}}$ is the number of electronic states of the subset. $N_{\mathrm{same}}$ counts the same-state pairs: the states on which both algorithms converged to the same solution, defined as final energies agreeing within $10^{-5}\,E_\mathrm{h}$; every speedup in this table is computed over these pairs. The difference between $N_{\mathrm{st}}$ and $N_{\mathrm{same}}$ is accounted for by the four outcome columns on the right, which also carry the convergence behaviour: ``ris only'' counts the states on which ris converged within the budget while DIIS did not, and ``DIIS only'' the converse. The speedup columns summarize per-state speedups $N_{\mathrm{DIIS}}/N_{\mathrm{ris}}$ (SCF iterations) and $t_{\mathrm{DIIS}}/t_{\mathrm{ris}}$ (wall time) over the same-state states; Range gives the minimum and maximum. The last four columns count the remaining states by outcome. All \val{tzvp/nstates} def2-TZVP states have been solved; the mixed-valent Co$_4$ cluster reached the build budget of each phase without converging (Table~\ref{tab:unpaired}), so it enters no ratio. The def2-TZVPD and def2-QZVP subsets cover fewer states; they establish the basis dependence of the speedups rather than subset-level statistics.}
\label{tab:tzvp}
\footnotesize
\setlength{\tabcolsep}{3.5pt}
\begin{tabular}{@{}cccccccccccc@{}}
\toprule
 & & & & \multicolumn{2}{c}{\shortstack{SCF iteration\\speedup}} & \multicolumn{2}{c}{\shortstack{Wall-time\\speedup}} & & & \\
\cmidrule(lr){5-6}\cmidrule(lr){7-8}
Basis & Subset & $N_{\mathrm{st}}$ & $N_{\mathrm{same}}$ & Range & Median & Range & Median & \shortstack{ris\\only} & \shortstack{DIIS\\only} & Neither & Diff. \\
\midrule
\input{generated/lb_tzvp_tiers.tex} 
\addlinespace
\input{generated/lb_bigbasis_tiers.tex} 
\bottomrule
\end{tabular}
\end{table*}

Table~\ref{tab:tzvp} summarizes the def2-TZVP comparison by subset. Over all \val{tier/tzvp/all/pairs} same-state states, ris is faster in \val{tier/tzvp/all/faster}, with a median wall-time speedup of \val{tier/tzvp/all/ratio}. For the small and medium subset the median wall-time speedup is \val{tier/tzvp/small/ratio} (interquartile range \val{tier/tzvp/small/ratq1}--\val{tier/tzvp/small/ratq3}; ris faster in \val{tier/tzvp/small/faster} of the \val{tier/tzvp/small/pairs} same-state states), for the large closed-shell subset \val{tier/tzvp/closed/ratio} (\val{tier/tzvp/closed/ratq1}--\val{tier/tzvp/closed/ratq3}; \val{tier/tzvp/closed/faster} of \val{tier/tzvp/closed/pairs}), for the large open-shell subset \val{tier/tzvp/open/ratio} (\val{tier/tzvp/open/ratq1}--\val{tier/tzvp/open/ratq3}; \val{tier/tzvp/open/faster} of \val{tier/tzvp/open/pairs}), and for the small hard open-shell subset \val{tier/tzvp/hard/ratio} (\val{tier/tzvp/hard/ratq1}--\val{tier/tzvp/hard/ratq3}; \val{tier/tzvp/hard/faster} of \val{tier/tzvp/hard/pairs}). The per-state SCF iteration speedups have medians \val{tier/tzvp/small/fratio}, \val{tier/tzvp/closed/fratio}, \val{tier/tzvp/open/fratio}, and \val{tier/tzvp/hard/fratio}; section~\ref{sec:costbasis} explains why these exceed the wall-time gains.

\iftrajfig
\begin{figure*}[!t]
\centering
\includegraphics[width=0.75\textwidth]{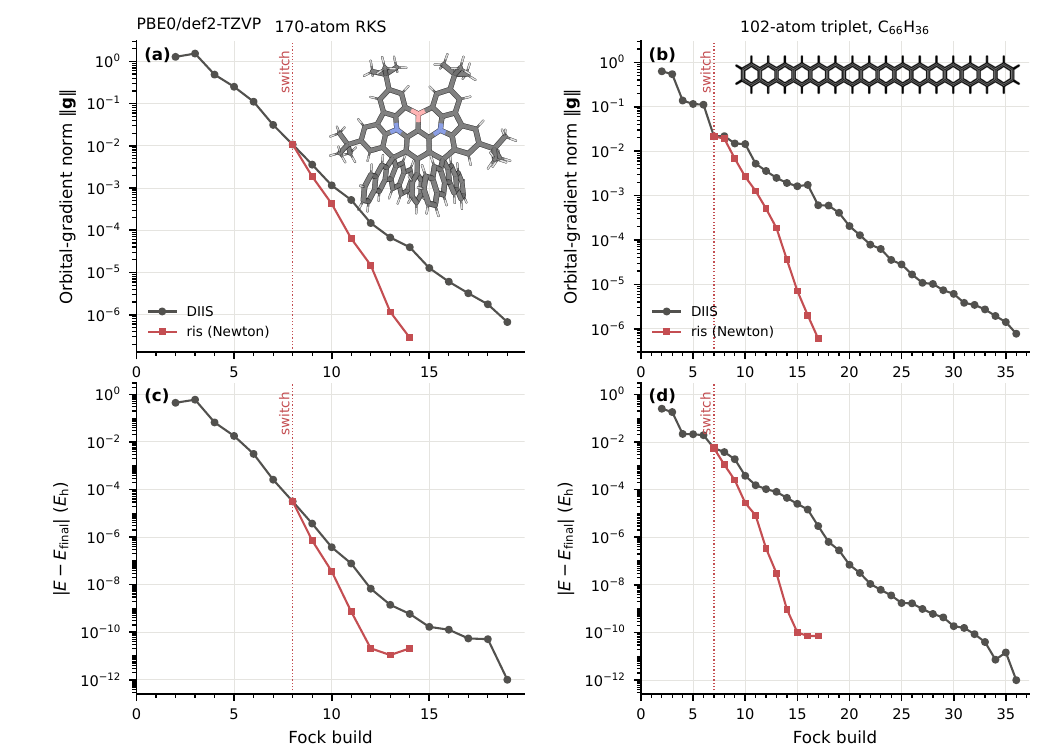}
\caption{Convergence trajectories of DIIS and SOSCF-ris (PBE0/def2-TZVP, 200-build budget per phase), started from the same MINAO guess on the same grid with identical settings; the molecular structures are drawn in the upper-right corner of panels (a) and (b). (a,\,c) the \val{traj/natoms}-atom RKS system; (b,\,d) the \val{acene16/natoms}-atom open-shell triplet C$_{66}$H$_{36}$ in def2-TZVP. Top row: orbital-gradient norm $\norm{\mathbf{g}}$, in the convention of PySCF ($2\norm{\Fov}$ for RKS and $\norm{\Fov}$ for UKS; section~\ref{sec:switch}); bottom row: energy difference relative to the final energy. Before the switch the two algorithms follow the same prewarm, so that segment is drawn once in the DIIS colour with circles; the Newton phase is drawn in red with squares. The dotted line marks the switch at $g_{\mathrm{sw}}=0.03$, after which the Newton phase converges quadratically. The final energies of the two algorithms agree to \val{traj/ediff}~$E_\mathrm{h}$ for the 170-atom system and to \val{acene16/dE}~$E_\mathrm{h}$ for the acene.}
\label{fig:traj}
\end{figure*}
\fi

\iftrajfig
Figure~\ref{fig:traj} shows what the wall-time gains of Table~\ref{tab:tzvp} look like locally. The two algorithms share the DIIS prewarm, so their trajectories coincide until the switch; at that point the Newton phase drives the orbital-gradient norm down quadratically over a handful of builds, whereas DIIS continues to reduce it slowly and non-monotonically. ris reaches the converged state with \val{traj/nris} builds in total against \val{traj/ndiis} for DIIS, and on the triplet acene with \val{acene16/nris} builds against \val{acene16/ndiis} (\val{acene16/tris}~s against \val{acene16/tdiis}~s). The acene trajectories are reproducible: two independent DIIS runs reproduce the same \val{acene16/ndiis} builds and agree to $10^{-13}$~$E_\mathrm{h}$ in energy, whereas on the high-spin Fe(II) porphyrin of section~\ref{sec:robust} two runs of the same prewarm drift apart within a few dozen builds and the build counts vary accordingly.
\fi

\begin{figure*}[!t]
\centering
\includegraphics[width=\textwidth]{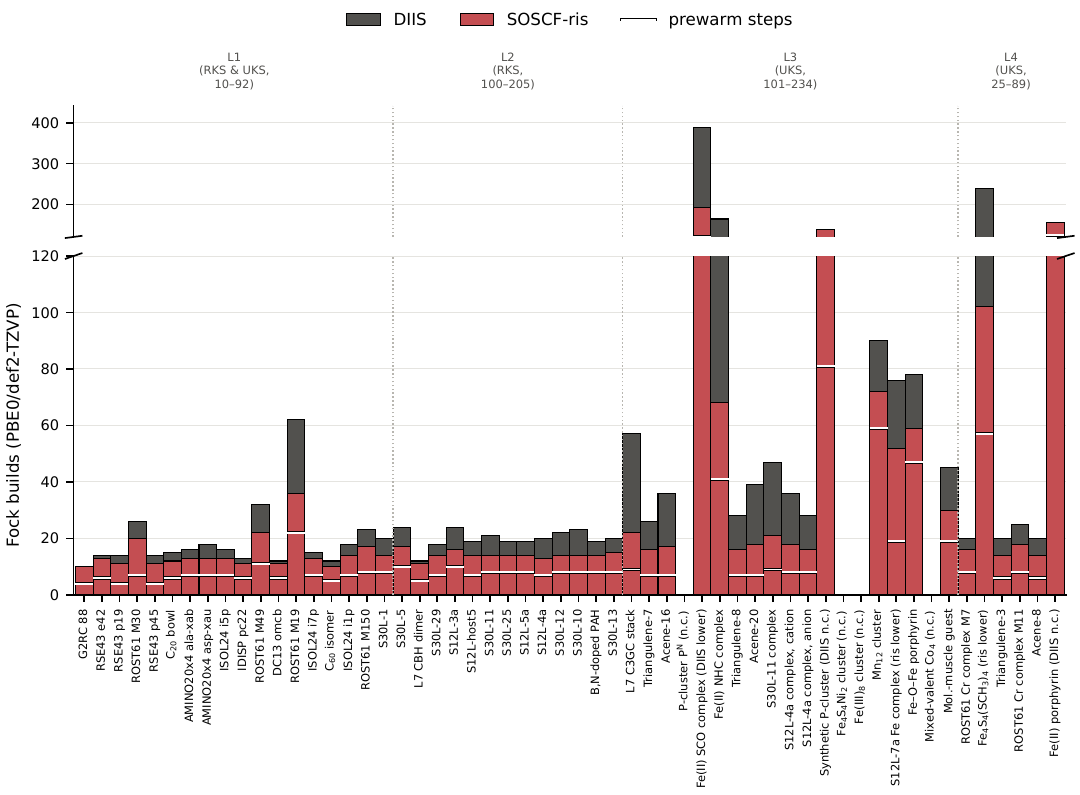}
\caption{Per-state Fock-build comparison of DIIS and SOSCF-ris on all \val{fig/perstate/nall} states of the PBE0/def2-TZVP set, ordered by subset and molecular size. The full-width grey bar is DIIS and the opaque red bar drawn over it is ris, so where ris needs fewer builds the grey top still marks the DIIS count. The vertical scale is broken above 120 builds: the lower pane resolves every state below that value and the small upper pane carries only the bars above it, so that the few outliers do not compress the remaining states; the break is marked by the slashes at both edges. The white line inside each ris bar marks the end of the prewarm: the builds below it are shared with DIIS, and only the part above it is the Newton part that ris adds. No bar is drawn for a solve that did not converge within its iteration budget (tick: \emph{n.c.} = not converged). For the \val{fig/perstate/ndiff} states on which both algorithms converged to different solutions (Table~\ref{tab:unpaired}), both bars are drawn and \emph{DIIS lower} or \emph{ris lower} marks the algorithm that reached the lower final energy. Dotted vertical lines separate the subsets, which are labelled above the bars with their subset code, spin references and atom ranges (from left: L1 RKS \& UKS, L2 RKS, L3 UKS, L4 UKS). Open-shell states are the triplet or high-spin preparations listed with their $2S$ in Table~\ref{tab:states}; for multinuclear clusters the high-spin determinant is used deliberately (Computational Details). The build count is lower for ris on \val{fig/perstate/nfewer} of the \val{fig/perstate/n} same-state states; the same counts are listed per state in Table~\ref{SI-tab:tzvpcases} of the Supporting Information.}
\label{fig:perstate}
\end{figure*}

Figure~\ref{fig:perstate} breaks the subset statistics into the individual states of the full set: the ris build count is lower on \val{fig/perstate/nfewer} of the \val{fig/perstate/n} same-state states, and the states on which the comparison is not a same-state one appear with their outcome marked.

The large open-shell subset (L3; Table~\ref{tab:open}) contains the most expensive calculations of the set, with single DIIS solves of several hours. Its first finished states show the full range of outcomes. The Fe--O--Fe porphyrin dimer is a same-state system: DIIS needs \val{case/tzvp/\feo/diis/N} Fock builds and \val{case/tzvp/\feo/diis/t}~s, ris \val{case/tzvp/\feo/kt40/N} builds (\val{case/tzvp/\feo/kt40/Nw} in the prewarm and \val{case/tzvp/\feo/kt40/Nn} Newton iterations) and \val{case/tzvp/\feo/kt40/t}~s, and the final energies differ by \val{pair/tzvp/\feo/dE}~$E_\mathrm{h}$. The reduction of \val{pair/tzvp/\feo/fred}\% in builds translates into \val{pair/tzvp/\feo/wred}\% in wall time; section~\ref{sec:costbasis} explains the difference. The other outcomes are discussed in section~\ref{sec:robust}.

\begin{table*}[tb]
\caption{Large open-shell/hard subset (L3, \val{tier/tzvp/open/atoms} atoms; PBE0/def2-TZVP): Fock builds $N$ and wall time $t$ (s) of DIIS and ris per state, and the difference of the final energies, $E_{\mathrm{ris}}-E_{\mathrm{DIIS}}$, in m$E_\mathrm{h}$ for different states or in $E_\mathrm{h}$ (absolute value) for same-state systems. The $2S$ column gives $2S=N_\alpha-N_\beta$ (multiplicity $2S+1$ for a pure spin state). A dagger on $N$ marks a run that stopped at its iteration budget (200, or 400 for the reattempted states, per phase); that entry is the number of Fock builds at which it stopped. The mixed-valent Co$_4$ cluster reached \val{case/tzvp/cod_1514468_co4_mixedvalent/kt40/N} Fock builds in \val{case/tzvp/cod_1514468_co4_mixedvalent/kt40/t}~s without converging (Table~\ref{tab:unpaired}).}
\label{tab:open}
\footnotesize
\setlength{\tabcolsep}{4pt}
\begin{tabular}{@{}lrrrrrrrrl@{}}
\toprule
 & & & & & \multicolumn{2}{c}{DIIS} & \multicolumn{2}{c}{ris} & \\
\cmidrule(lr){6-7}\cmidrule(lr){8-9}
State & Atoms & $N_{\mathrm{bf}}$ & $q$ & $2S$ & $N$ & $t$ & $N$ & $t$ & $\Delta E$ \\
\midrule
\input{generated/lb_tzvp_open.tex} 
\bottomrule
\end{tabular}
\end{table*}

\subsection{Why the gain grows with the basis set}
\label{sec:costbasis}
\begin{figure}[tb]
\centering
\includegraphics[width=\columnwidth]{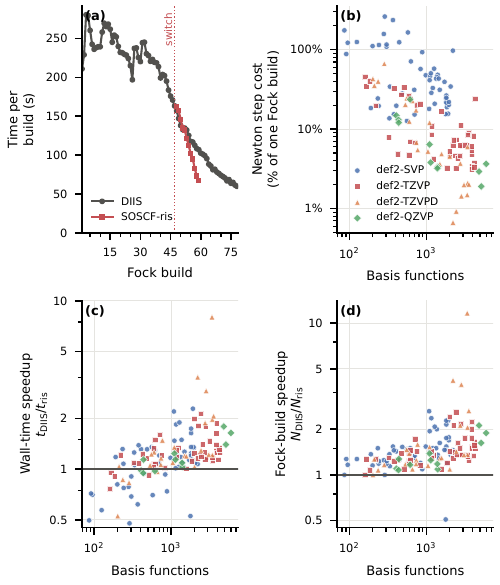}
\caption{(a) Wall time of each Fock build for DIIS and ris on the Fe--O--Fe porphyrin dimer (def2-TZVP); circles mark the individual Fock builds. Both algorithms build the Fock matrix incrementally from the density difference, so builds become cheaper as the SCF converges; the builds that ris saves are therefore the cheapest ones, which is why a reduction in build counts overestimates the wall-time gain (section~\ref{sec:costbasis}). The dotted line marks the switch from the DIIS prewarm to the Newton phase. (b) Extra cost of one Newton step (the ris tensor build plus the Krylov solve, relative to one Fock build; note the logarithmic scale), eq~\ref{eq:breakeven}, for every same-state ris solve against the number of basis functions, by basis set (distinguished by colour and marker symbol). (c) Total wall-time speedup $t_{\mathrm{DIIS}}/t_{\mathrm{ris}}$ of the same solves on a logarithmic scale; values above the line (speedup $>1$) are calculations in which ris is faster. (d) SCF iteration speedup $N_{\mathrm{DIIS}}/N_{\mathrm{ris}}$ of the same solves, with the same symbols as in (b); values above the line mean that ris used fewer Fock builds. The highest point in (c) and (d) is the same def2-TZVPD state, lc\_s12l\_3a (126 atoms): DIIS needed 198 Fock builds (14.4~h) and ris 17 (1.8~h) at the same final energy, speedups of 8.0 in wall time and 11.6 in build count; the log scales keep this outlier from compressing the cluster around 1.}
\label{fig:basis}
\end{figure}

Table~\ref{tab:costbasis} lists the measured terms of the cost balance of section~\ref{sec:costmodel} for every basis set and subset, over the states for which both algorithms converged to the same solution, and Figure~\ref{fig:basis} shows them per state. Two observations explain the pattern of wall-time gains.

First, the auxiliary work of a Newton iteration is nearly independent of the basis, whereas the Fock build is not. For the large closed-shell subset the mean Newton-phase Fock build takes \val{cost/svp/closed/tf}~s in def2-SVP and \val{cost/tzvp/closed/tf}~s in def2-TZVP, while the auxiliary time of a Newton iteration changes only from \val{cost/svp/closed/taux}~s to \val{cost/tzvp/closed/taux}~s. The auxiliary cost ratio $r$ of eq~\ref{eq:breakeven} therefore falls from a median of \val{cost/svp/all/r} over all same-state def2-SVP states to \val{cost/tzvpd/all/r} in def2-TZVPD, \val{cost/qzvp/all/r} in def2-QZVP, and \val{cost/tzvp/all/r} over the \val{cost/tzvp/all/n} same-state def2-TZVP states (Figure~\ref{fig:basis}b). At $r\approx0.1$ a Newton iteration costs about a tenth of a Fock build, and nearly every build saved becomes wall time saved. The effect is clearest on the \val{subset/q8/nmol} small molecules computed in all three of def2-SVP, def2-TZVPD, and def2-QZVP: the median SCF iteration speedup is nearly the same in all three bases (\val{subset/q8/svp/fratio}, \val{subset/q8/tzvpd/fratio}, and \val{subset/q8/qzvp/fratio}), but the median wall-time speedup moves from \val{subset/q8/svp/ratio} in def2-SVP through \val{subset/q8/tzvpd/ratio} in def2-TZVPD to \val{subset/q8/qzvp/ratio} in def2-QZVP; for these molecules a def2-SVP Fock build takes about a second and the size-independent part of the auxiliary work outweighs it.

Second, the builds that ris avoids are the cheapest ones of the DIIS run. Fock matrices are built incrementally from the density change, and as the iteration converges the build time falls (Figure~\ref{fig:basis}a). For the Fe--O--Fe porphyrin in def2-TZVP the first DIIS build takes \val{case/tzvp/\feo/diis/tfirst}~s and the last one \val{case/tzvp/\feo/diis/tlast}~s. Over the same build index after the switch, the ris build is cheaper than the DIIS build, by roughly a third at the last build they share (Figure~\ref{fig:basis}a): by a given index the Newton iteration is closer to the solution, so its density change, and with it the incremental cost of the build, is smaller. The effect is a property of the trajectory rather than of the solver and enters the cost balance only through the measured build times. ris avoids \val{pair/tzvp/\feo/fred}\% of the builds but only \val{pair/tzvp/\feo/dfock}~s of Fock time, and adds \val{pair/tzvp/\feo/daux}~s of auxiliary time over its \val{case/tzvp/\feo/kt40/Nn} Newton iterations ($r=$~\val{pair/tzvp/\feo/r}, with \val{pair/tzvp/\feo/save} builds saved per Newton iteration). The net wall-time reduction is \val{pair/tzvp/\feo/wred}\%. The prewarm of \val{case/tzvp/\feo/kt40/Nw} DIIS builds, which both algorithms share, accounts for most of the ris wall time in this state; the method cannot shorten it.

The terms of eq~\ref{eq:breakeven} give a per-state estimate of the wall time of ris relative to DIIS,
$T_{\mathrm{ris}}/T_{\mathrm{DIIS}}\approx(N_{\mathrm{w}}+N_{\mathrm{N}}+rN_{\mathrm{N}})/N_{\mathrm{D}}$.
The numerator counts what ris spends, in units of one Fock build: $N_{\mathrm{w}}$ prewarm builds, $N_{\mathrm{N}}$ Newton builds, and $r$ such builds of auxiliary work per Newton iteration. The denominator is the DIIS build count. Inserting the measured $r$ and build counts of each state, the estimate reproduces the sign of the measured wall-time change in \val{cost/all/agree} of the \val{cost/all/n} same-state states of all basis sets, and estimated and measured ratios correlate with \val{cost/all/corr} on a logarithmic scale. The exceptions (\val{cost/all/badnames}) have measured wall-time changes of at most \val{cost/all/badmax}\%; the estimate weighs all builds at the same average cost and does not resolve differences of that size.

\begin{table*}[tb]
\caption{Measured cost balance of the same-state ris solves by basis set and subset (PBE0). $N_{\mathrm{same}}$ counts the same-state pairs, as in Table~\ref{tab:tzvp} (both algorithms converged to the same solution, final energies within $10^{-5}\,E_\mathrm{h}$); all other columns report the median over these states of one subset; basis functions of the individual states are listed in Table~\ref{tab:states}. $t_F$: per state, the mean Fock-build time over the builds of the Newton phase (builds become cheaper as the phase converges); the table reports the median of that per-state average. $N_{\mathrm{w}}$ and $N_{\mathrm{N}}$: prewarm and Newton Fock builds of ris. $t_{\mathrm{aux}}$: per state, the auxiliary time per Newton iteration (ris tensor build plus Krylov solve), medianed as above. $r=t_{\mathrm{aux}}/t_F$: the cost of one Newton iteration in units of one Fock build (eq~\ref{eq:breakeven}), computed per state and medianed. Speedup: per-state speedups of ris over DIIS, medianed as above. Tail-phase iteration: $(N_{\mathrm{D}}-N_{\mathrm{w}})/N_{\mathrm{N}}$, the SCF iterations of DIIS after the shared prewarm divided by those of the ris Newton phase; by eq~\ref{eq:breakeven}, ris is faster in wall time when this exceeds $1+r$. Total SCF iteration: $N_{\mathrm{DIIS}}/N_{\mathrm{ris}}$, as in Table~\ref{tab:tzvp}. Total wall-time: $t_{\mathrm{DIIS}}/t_{\mathrm{ris}}$. The LECP row of the def2-TZVP block refers to the ECP subset of section~\ref{sec:ecp}; the def2-SVP rows refer to the comparison of the Supporting Information.}
\label{tab:costbasis}
\footnotesize
\setlength{\tabcolsep}{4pt}
\begin{tabular}{@{}llrrrrrrccc@{}}
\toprule
 & & & \multicolumn{5}{c}{Median} & \multicolumn{3}{c}{Speedup} \\
\cmidrule(lr){4-8}\cmidrule(lr){9-11}
Basis & Subset & $N_{\mathrm{same}}$ & $t_F$ (s) & $N_{\mathrm{w}}$ & $N_{\mathrm{N}}$ & $t_{\mathrm{aux}}$ (s) & $r$ & \shortstack{Tail-phase\\iteration} & \shortstack{Total SCF\\iteration} & \shortstack{Total\\wall-time} \\
\midrule
\input{generated/lb_cost_basis.tex} 
\bottomrule
\end{tabular}
\end{table*}

\subsection{Augmented and quadruple-zeta basis sets}
\label{sec:bigbasis}
The lower blocks of Table~\ref{tab:tzvp} give the comparison in def2-TZVPD (\val{tzvpd/nstates} states) and def2-QZVP (\val{qzvp/nstates} states) with the same iteration budget as in def2-TZVP. In def2-TZVPD the \val{tier/tzvpd/small/pairs} same-state small and medium molecules have per-state SCF iteration speedups of \val{tier/tzvpd/small/fratmin}--\val{tier/tzvpd/small/fratmax} (median \val{tier/tzvpd/small/fratio}) and wall-time speedups of \val{tier/tzvpd/small/wratmin}--\val{tier/tzvpd/small/wratmax} (median \val{tier/tzvpd/small/ratio}); ris is faster in wall time for \val{tier/tzvpd/small/faster} of them. For comparison, the same subset in def2-SVP has a median wall-time speedup of \tOneRatio{} (Supporting Information). The numbers of large closed-shell and large open-shell states converged with both algorithms are \val{tier/tzvpd/closed/pairs} and \val{tier/tzvpd/open/pairs}; their per-state wall-time speedups span \val{tier/tzvpd/closed/wratmin}--\val{tier/tzvpd/closed/wratmax} (median \val{tier/tzvpd/closed/ratio}) and \val{tier/tzvpd/open/wratmin}--\val{tier/tzvpd/open/wratmax} (median \val{tier/tzvpd/open/ratio}), respectively, but these few same-state states do not support a subset-level statement. For the remaining \val{tier/tzvpd/all/rescue} states DIIS reached the budget without converging while ris did converge; they do not enter the speedups, and they are budget limits and not convergence failures. In def2-QZVP all \val{tier/qzvp/small/pairs} small molecules converged to the same state; their per-state SCF iteration speedups are \val{tier/qzvp/small/fratmin}--\val{tier/qzvp/small/fratmax} (median \val{tier/qzvp/small/fratio}) and their wall-time speedups \val{tier/qzvp/small/wratmin}--\val{tier/qzvp/small/wratmax} (median \val{tier/qzvp/small/ratio}), with ris faster in wall time for \val{tier/qzvp/small/faster} of them. This subset contains only \val{tier/qzvp/small/planned} molecules of \val{tier/qzvp/small/atoms} atoms, the regime in which the fixed part of the auxiliary work weighs most; its composition, and not a basis effect, explains why the auxiliary cost ratio is not lower here than in def2-TZVP. All \val{tier/qzvp/open/pairs} large open-shell states (\val{tier/qzvp/open/atoms} atoms) also converged with both algorithms; their SCF iteration speedups are \val{tier/qzvp/open/fratmin}--\val{tier/qzvp/open/fratmax} (median \val{tier/qzvp/open/fratio}) and their wall-time speedups \val{tier/qzvp/open/wratmin}--\val{tier/qzvp/open/wratmax} (median \val{tier/qzvp/open/ratio}).

The exchange window has little influence in the larger bases. At 15~eV the median wall-time speedup of the small and medium subset in def2-TZVPD is \val{tier/tzvpdkt15/small/ratio}, against \val{tier/tzvpd/small/ratio} at 40~eV; because the 40-eV solve ran first in each process and includes the one-time initialization of the ris kernels, this small difference does not establish that 15~eV is faster. At 8~eV the window is smaller than the gap of some molecules, and the model cannot be built (\val{tzvpd/kt8err} error in def2-TZVPD; Table~\ref{SI-tab:tzvpdcases}).

\subsection{Effective core potentials}
\label{sec:ecp}
The comparison extends to \val{ecp/nstates} states whose def2 basis requires effective core potentials\cite{andrae1990} on 4d/5d transition-metal or iodine centres (\val{ecp/nelem} elements, \val{ecp/atommin}--\val{ecp/atommax} atoms), with the same settings and the def2 ECPs. Of these states \val{tier/ecp/all/pairs} are same-state systems; ris is faster in \val{tier/ecp/all/faster} of them, with a median wall-time speedup of \val{tier/ecp/all/ratio} (range \val{tier/ecp/all/wratmin}--\val{tier/ecp/all/wratmax}) and a median SCF iteration speedup of \val{tier/ecp/all/fratio} (range \val{tier/ecp/all/fratmin}--\val{tier/ecp/all/fratmax}). In provenance the subset mirrors the main comparison: \val{ecp/nrost} of the same-state systems are reaction-network complexes from ROST61\cite{rost2021} and \val{ecp/ns30l} are iodine-centred S30L host--guest systems\cite{s30l2015}, \val{ecp/nmor41} are Grubbs-type Ru metathesis catalysts from MOR41\cite{mor41_2018}, and the heaviest state is the FeMo-cofactor model described below. The FeMo-cofactor model, a \val{meta/femoco_li2019_hs/natoms}-atom high-spin literature structure with a molybdenum ECP and \val{case/ecp/femoco_li2019_hs/diis/nao} basis functions, did not converge with either algorithm within the raised 400-iteration budget: DIIS used its full budget (\val{case/ecp/femoco_li2019_hs/diis/N} builds), and in the ris run the prewarm exhausted its 400 cycles at $\norm{\mathbf{g}}=\val{case/ecp/femoco_li2019_hs/kt40/gsw}$ and the Newton phase then also used its full budget (final $\norm{\mathbf{g}}=\val{case/ecp/femoco_li2019_hs/kt40/gn}$, \val{case/ecp/femoco_li2019_hs/kt40/N} builds in total). As for the clusters of section~\ref{sec:robust}, the shared DIIS prewarm is the bottleneck and the budget decides the outcome. The per-state results are listed in the Supporting Information, and their cost balance enters Table~\ref{tab:costbasis} as the LECP row of the def2-TZVP block: with $r=\val{cost/tzvp/lecp/r}$, a Newton iteration costs about \val{cost/tzvp/lecp/r} of a Fock build, as in the large subsets, and the median wall-time speedup is \val{cost/tzvp/lecp/wratio}. ris therefore behaves on ECP systems as on the all-electron states of the main comparison.

\paragraph{Polyoxometalates.} Seven polyoxometalate states (31--309 atoms, \val{pom/naomin}--\val{pom/naomax} basis functions, charges from $\val{pom/qmax}$ to $\val{pom/qmin}$) extend the comparison to large metal--oxide cluster anions, with the same settings and the def2 ECPs on their 4d/5d and iodine centres. On the two systems on which both algorithms converge, the Anderson anion [IMo$_6$O$_{24}$]$^{5-}$ and the Preyssler anion [NaP$_5$W$_{30}$O$_{110}$]$^{14-}$, ris needs \val{pom/mo6i/kt40/N} and \val{pom/preyssler/kt40/N} builds against \val{pom/mo6i/diis/N} and \val{pom/preyssler/diis/N} for DIIS (SCF iteration speedups \val{pom/mo6i/fratio} and \val{pom/preyssler/fratio}, wall-time speedups \val{pom/mo6i/wratio} and \val{pom/preyssler/wratio}), and the final energies agree to \val{pom/dE}~$E_\mathrm{h}$. On the Anderson anion [TeMo$_6$O$_{24}$]$^{6-}$, DIIS stalls at a near-saddle point: after \val{pom/mo6te/diis/N} builds the gradient norm sits at \val{pom/mo6te/diis/g} and the solve ends above the convergence criterion; a level shift of 0.25~$E_\mathrm{h}$ improves the final gradient by a factor of \val{pom/mo6te/lsratio} and the solve still ends above the criterion. ris converges this system: its prewarm follows the same stalled DIIS trajectory and exhausts its budget, and the Newton phase then needs \val{pom/mo6te/kt40/Nn} builds to drive the gradient to \val{pom/mo6te/kt40/g}; the converged solve costs \val{pom/mo6te/kt40/t}~s against \val{pom/mo6te/diis/t}~s of the stalled DIIS run. The four larger polyoxometalates (the two Mo$_{12}$ species, the Krebs-type W$_{48}$Sn$_4$ cluster, and the 309-atom W$_{65}$As$_6$ cluster) did not converge with either algorithm: on the two Mo$_{12}$ species every solve diverges as in section~\ref{sec:robust}, and on W$_{48}$Sn$_4$ and W$_{65}$As$_6$ the prewarm follows the same diverging DIIS trajectory while the ris solve ends at a GPU-memory limit of the implementation at the post-prewarm response-tensor build; the per-state results are listed in the Supporting Information (Table~\ref{SI-tab:pomcases}).

\subsection{Two large single systems}
\label{sec:single}
Table~\ref{tab:single} collects two large closed-shell systems measured individually in def2-TZVP. The \val{single/t8diis/natoms}-atom molecule (\val{meta/user_identified6/formula}, \val{single/t8diis/nao} basis functions) was measured with three settings that differ from the default ones in the Coulomb fitting set or in the switch threshold; all used $K_{\mathrm{trunc}}=40$~eV, at most four Krylov products, and the final convergence criterion. DIIS needs \val{single/t8diis/N} builds and \val{single/t8diis/t}~s; ris needs \val{single/t8spd01/N}--\val{single/t8sp01/N} builds and \val{single/t8spd01/t}--\val{single/t8spd003/t}~s, \val{single/t8spd003/tchg} to \val{single/t8spd01/tchg}\% in wall time. The auxiliary work is \val{single/t8spd01/auxstep}~s per Newton iteration, against \val{single/t8diis/tfmin}--\val{single/t8diis/tfmax}~s for a DIIS Fock build. The same molecule is part of the large closed-shell subset of Table~\ref{tab:tzvp}, and its row at the default settings in Table~\ref{tab:single} connects the settings variations to the default configuration.

The \val{meta/cell1/natoms}-atom closed-shell system (\val{meta/cell1/formula}, \val{probe/nao} basis functions in def2-TZVP) probes the limit of the present implementation. A single Fock build from the initial guess takes \val{probe/fock}~s. Building the ris tensors for one Newton iteration takes \val{probe/build}~s and one matrix--vector product \val{probe/mvp}~s, with the Coulomb term on the fly and the tensors in host memory; with the tensors in GPU memory the build ran out of memory. With at most four products, the auxiliary work of a Newton iteration is thus about \val{probe/aux4}~s, or \val{probe/r1}\% of a full Fock build. In def2-SVP the same system needs \val{probe/svp/aux}~s of auxiliary work per Newton iteration, \val{probe/svp/r1}\% of its first Fock build and \val{probe/svp/rlast} times its last DIIS build, and there the method only breaks even (Table~\ref{SI-tab:cellsvp}): ris needs \val{single/c8k4/N} instead of \val{single/c8diis/N} builds, but the wall time changes by \val{single/c8k4/tchg}\%. In def2-TZVP the auxiliary work per iteration is about \val{probe/fold} times smaller relative to a full build, so the balance should move in favour of ris. The completed same-state comparison (Table~\ref{tab:single}) confirms this: DIIS needs \val{case/local/cell1/diis/N} builds and \val{case/local/cell1/diis/th}~h, ris \val{case/local/cell1/kt40/N} builds (\val{case/local/cell1/kt40/Nw} in the prewarm, \val{case/local/cell1/kt40/Nn} Newton iterations) and \val{case/local/cell1/kt40/th}~h. The \val{pair/local/cell1/fred}\% reduction in builds translates into \val{pair/local/cell1/wred}\% in wall time, the largest gain of any state in this study, and the final energies agree to \val{pair/local/cell1/dE}~$E_\mathrm{h}$. The builds that ris saves are indeed the cheap late ones: the first DIIS build takes \val{case/local/cell1/diis/tfirst}~s and the last \val{case/local/cell1/diis/tlast}~s, so the \val{pair/local/cell1/dfock}~s of Fock time saved are partly offset by \val{pair/local/cell1/daux}~s of auxiliary work over the \val{case/local/cell1/kt40/Nn} Newton iterations ($r=\val{pair/local/cell1/r}$).

\begin{table*}[tb]
\caption{Single-system measurements in def2-TZVP (PBE0, single runs, common initial guess and grid within a system, convergence criterion as in the benchmark). ris denotes the SOSCF-ris method of the Methods section. The three \val{single/t8diis/natoms}-atom ris rows with deviating settings vary the Coulomb fitting set $\mathcal{J}$ and the switch threshold $g_{\mathrm{sw}}$ around the default ($\mathcal{J}=$sp, $g_{\mathrm{sw}}=0.03$; Methods). DIIS does not depend on these settings, so one DIIS run serves as the reference for all ris rows of the system. $N$ is the number of Fock builds; changes are relative to DIIS.}
\label{tab:single}
\footnotesize
\setlength{\tabcolsep}{3pt}
\begin{tabular}{@{}T{2.4cm}lT{3.2cm}rrrr@{}}
\toprule
System & Algorithm & Setting & $N$ & Time (s) & \multicolumn{2}{c}{Change (\%)} \\
\cmidrule(l){6-7}
 & & & & & $N$ & Time \\
\midrule
\input{generated/lb_single_tzvp.tex} 
\bottomrule
\end{tabular}
\end{table*}

\subsection{Robustness, rescues, and failures}
\label{sec:robust}
Table~\ref{tab:unpaired} lists every finished def2-TZVP state that does not enter a ratio. Of these, \val{tier/tzvp/all/rescue} states converged only with ris and \val{tier/tzvp/all/bothfail} with neither; no state converged only with DIIS. On \val{tier/tzvp/all/diffstate} states the two algorithms converged to different states.

\paragraph{Rescue.} \val{tier/tzvp/all/rescue} states converged only with ris (Table~\ref{tab:unpaired}); they show that the Newton phase converges where DIIS does not, although they are not speedups, since the DIIS reference does not exist. For the synthetic P-cluster (\val{meta/\psy/natoms} atoms, $2S=\val{meta/\psy/spin}$), DIIS did not converge within the raised iteration budget, whereas ris converged in \val{case/tzvp/\psy/kt40/N} builds (\val{case/tzvp/\psy/kt40/Nw} in the prewarm) and \val{case/tzvp/\psy/kt40/t}~s. The \val{meta/cod_4107513_fe2_porph_hs/natoms}-atom high-spin Fe(II) porphyrin behaves differently: its prewarm is numerically unstable. In the reported runs DIIS ran through the budget without converging, while ris needed \val{case/tzvp/cod_4107513_fe2_porph_hs/kt40/N} builds and \val{case/tzvp/cod_4107513_fe2_porph_hs/kt40/t}~s; in an independent run with the same settings DIIS did converge, after 365 builds, but to a state 3.0~m$E_\mathrm{h}$ above the ris solution, and the ris prewarm itself reached the switch only after 262 builds. Two runs of the same DIIS prewarm agree to $10^{-11}$~$E_\mathrm{h}$ at the first build, differ by $10^{-4}$~$E_\mathrm{h}$ at build 25 and macroscopically beyond build 50, so the build count of this state, unlike its final energy, is not reproducible.

\paragraph{Prewarm and switch point.} The \val{meta/\mnt/natoms}-atom manganese cluster ($2S=\val{meta/\mnt/spin}$) is the hardest state that both algorithms solve, and it isolates the effect of the prewarm. DIIS and ris reach the same state: DIIS in \val{mn12rr/diis/N} builds and \val{mn12rr/diis/t}~s, ris in \val{case/local/mn12/kt40/N} builds (\val{case/local/mn12/kt40/Nw} prewarm, \val{case/local/mn12/kt40/Nn} Newton) and \val{case/local/mn12/kt40/t}~s, with energies agreeing to \val{mn12same/dE}~$E_\mathrm{h}$. The gain is therefore \val{pair/local/mn12/fred}\% fewer builds and \val{pair/local/mn12/wred}\% less wall time---below the subset averages, because \val{case/local/mn12/kt40/Nw} of the \val{case/local/mn12/kt40/N} ris builds belong to the prewarm, which is shared with DIIS. This prewarm is erratic: three runs of the same ris protocol reached the switch after \val{sw/control/Nw}, \val{case/local/mn12/kt40/Nw}, and \val{mn12sw/loc/Nw} builds, with $\norm{\mathbf{g}}=\val{sw/control/gsw}$, \val{mn12rr/gsw}, and \val{mn12sw/loc/gsw} at the switch, while their final energies agree to \val{mn12sw/dEmax}~$E_\mathrm{h}$. A fixed number of prewarm builds thus cannot replace the gradient criterion (Table~\ref{tab:switch}): all \val{sw/fail} runs in which the switch was forced after $N_\mathrm{w}=10$--70 builds used the \val{sw/budget}-build budget without converging. At $N_\mathrm{w}=70$ the residual was still $\norm{\mathbf{g}}=\val{sw70/gsw}$ when the Newton phase began, and even this closest attempt ended $\val{sw70/dEh}$~$E_\mathrm{h}$ above the converged energy after \val{sw70/Nn} Newton builds (final $\norm{\mathbf{g}}=\val{sw70/gn}$). The control run, which waited for $\norm{\mathbf{g}}<0.03$, converged in \val{sw/control/N} builds and \val{sw/control/t}~s. The prewarm of this state is reproducible in its end point but not in its length, so the switch rule must follow the residual rather than the build count; an earlier switch combined with a safeguard on the curvature is left for future work.

\begin{table*}[tb]
\caption{Fixed switch point on the \val{meta/\mnt/natoms}-atom manganese cluster ($2S=\val{meta/\mnt/spin}$, PBE0/def2-TZVP). The first row uses the default criterion $\norm{\mathbf{g}}<0.03$; the others force the switch from the DIIS prewarm to the ris Newton phase after $N_\mathrm{w}$ Fock builds. $N_\mathrm{w}$ and $N_\mathrm{n}$ are the prewarm and Newton Fock builds, $N_\mathrm{Fock}$ their sum plus the initial-guess build; $t$ is the wall time (s). Runs stop at convergence or at the \val{sw/budget}-build budget. $\checkmark$~converged, $\times$~no convergence; the final gradient norm and total energy are those of the last build.}
\label{tab:switch}
\footnotesize
\setlength{\tabcolsep}{5pt}
\begin{tabular}{@{}lrrcrrcrc@{}}
\toprule
Switch rule & $\norm{\mathbf{g}}_{\mathrm{sw}}$ & $N_\mathrm{w}$ & $N_\mathrm{n}$ & $N_\mathrm{Fock}$ & $t$ & conv. & final $\norm{\mathbf{g}}$ & $E$ ($E_\mathrm{h}$) \\
\midrule
\input{generated/lb_switch_sweep.tex} 
\bottomrule
\end{tabular}
\end{table*}

\paragraph{Different states.} Three states converge with both algorithms but to different stationary points (Table~\ref{tab:unpaired}); none enters a ratio. For the \val{meta/\sev/natoms}-atom oxidized Fe complex the ris energy is \val{pair/tzvp/\sev/dEmEh}~m$E_\mathrm{h}$ lower than the DIIS energy. In def2-SVP the discrepancy was larger, \val{case/svp/\sev/diis/dEmin}~m$E_\mathrm{h}$, and an exact-Hessian stability analysis showed that the DIIS solution is a saddle point, with the two lowest eigenvalues of the exact UKS $\ApB$ at \val{stab/\sev/diis/l1} and \val{stab/\sev/diis/l2}~$E_\mathrm{h}$, while the ris solution is a minimum (lowest eigenvalue \val{stab/\sev/ris_base/l1}~$E_\mathrm{h}$). For the spin-crossover Fe(II) complex (\val{meta/cod_1548878_fe2_sco_hs/natoms} atoms) both algorithms converge, but to different broken-symmetry states: the energies differ by \val{pair/tzvp/cod_1548878_fe2_sco_hs/dEmEh}~m$E_\mathrm{h}$ (DIIS lower), $\langle S^2\rangle$ by \val{pair/tzvp/cod_1548878_fe2_sco_hs/dS2}, and the largest Mulliken spin population is \val{pair/tzvp/cod_1548878_fe2_sco_hs/ls_d} on the DIIS solution against \val{pair/tzvp/cod_1548878_fe2_sco_hs/ls_r} on the ris solution; neither solution can be identified as the intended spin state. For the Fe$_4$S$_4$(SCH$_3$)$_4$ cluster the energies differ by only \val{pair/tzvp/fe4s4_sch3_hs/dEmEh}~m$E_\mathrm{h}$, just above the same-state threshold, with the same spin structure (largest spin populations \val{pair/tzvp/fe4s4_sch3_hs/ls_d} and \val{pair/tzvp/fe4s4_sch3_hs/ls_r}); ris reached its slightly lower solution with \val{pair/tzvp/fe4s4_sch3_hs/fred}\% fewer builds. A gradient-based convergence test cannot distinguish minima from nearby saddle points or resolve nearly degenerate solutions; for states of this kind a stability analysis of the final state is required, as the Cr$_2$ case below illustrates in the closed-shell setting.

\paragraph{Comparison with TRAH on Cr$_2$.} The chromium dimer at 2.0~\AA\ is the stress case used to test the trust-region augmented Hessian (TRAH) solver of ORCA.\cite{trah2021} Following that work we treat it with closed-shell RHF without point-group symmetry, so that spatial symmetry can break; the system is strongly multireference, and the case tests only how an SCF solver navigates a landscape with many stationary points. We first reproduced the published energies with ORCA~6.1 TRAH in the basis of the original study (\val{cr2/repro/D2h} and \val{cr2/repro/C1}~$E_\mathrm{h}$ with and without $D_{2h}$ symmetry, within $\val{cr2/repro/maxdev}\,E_\mathrm{h}$ of the published values), and then compared the solvers in def2-TZVP. DIIS converges to the symmetric solution in both codes (\val{cr2/py/diis/N} iterations in PySCF and \val{cr2/orca/diis/N} in ORCA, $E=\val{cr2/py/diis/E}\,E_\mathrm{h}$, the two codes agreeing within $10^{-8}\,E_\mathrm{h}$); this solution is a saddle point with lowest internal stability eigenvalue \val{cr2/py/diis/l1}~$E_\mathrm{h}$. TRAH breaks the symmetry and reaches $\val{cr2/orca/trah/E}\,E_\mathrm{h}$ after \val{cr2/orca/trah/macro} macro- and \val{cr2/orca/trah/micro} micro-iterations, each micro-iteration requiring an exact two-electron response build. SOSCF-ris (CPU implementation, same settings as above, MINAO guess) first approaches the symmetric saddle point as well: over \val{cr2/py/ris/nsaddle} Newton iterations the gradient norm falls to $\val{cr2/py/ris/gmin_saddle}$, just above the convergence threshold. Numerical noise along the unstable direction then grows, and the iteration leaves the saddle and converges after \val{cr2/py/ris/N} Fock builds in total to $\val{cr2/py/ris/E}\,E_\mathrm{h}$, \val{cr2/py/ris/dEdiis}~m$E_\mathrm{h}$ below the DIIS solution but \val{cr2/py/ris/dEtrah}~m$E_\mathrm{h}$ above the TRAH solution. The escape is therefore fortuitous and not a property of the method: the model Hessian is positive definite, and a Newton iteration that starts on the symmetric manifold has no reason to leave it. This difference is not numerical: the two codes agree to a few $10^{-9}\,E_\mathrm{h}$ on identical solutions, and the ris solution retains one negative stability eigenvalue (\val{cr2/py/ris/l1}~$E_\mathrm{h}$). Following that instability once, with the lowest eigenvector of an exact stability analysis, and reconverging with SOSCF-ris (\val{cr2/follow/N1} further Fock builds, not counting the exact Hessian products of the stability analysis) yields the TRAH solution (difference $\val{cr2/follow/dEtrah}\,E_\mathrm{h}$, lowest eigenvalue $\val{cr2/follow/l1}\,E_\mathrm{h}$). Unlike TRAH, whose exact Hessian exposes negative curvature during the iteration, a solver with a positive-definite model Hessian can converge to a saddle point; for landscapes of this kind a stability analysis of the final state is required.

\paragraph{Failures.} For the P$^{\mathrm{N}}$ cluster of nitrogenase (\val{meta/\pnc/natoms} atoms, $2S=\val{meta/\pnc/spin}$) neither algorithm converges: DIIS used \val{case/tzvp/\pnc/diis/N} builds (\val{case/tzvp/\pnc/diis/t}~s), while the ris prewarm alone used \val{case/tzvp/\pnc/kt40/Nw} builds without reaching the switch threshold and its Newton phase a further \val{case/tzvp/\pnc/kt40/Nn} builds without converging (\val{case/tzvp/\pnc/kt40/N} Fock builds, \val{case/tzvp/\pnc/kt40/t}~s in total). Three further clusters, Co$_4$, Fe(III)$_8$, and Fe$_4$S$_4$Ni$_2$, did not converge with either algorithm. DIIS used its full 400-cycle budget (\val{case/tzvp/cod_4116984_fe4s4ni2_hs/diis/N} builds on Fe$_4$S$_4$Ni$_2$); in the ris run the prewarm follows the same DIIS trajectory and exhausts its 400 cycles without reaching the switch threshold, with $\norm{\mathbf{g}}=\val{case/tzvp/cod_4116984_fe4s4ni2_hs/kt40/gsw}$ at the end of the prewarm, and the Newton phase then also uses its full budget without recovering convergence (final $\norm{\mathbf{g}}=\val{case/tzvp/cod_4116984_fe4s4ni2_hs/kt40/gn}$, \val{case/tzvp/cod_4116984_fe4s4ni2_hs/kt40/N} builds in total). The Newton phase cannot recover a prewarm that ends this far above $g_{\mathrm{sw}}$, so SOSCF-ris requires the prewarm to bring the iteration within reach of the Newton step; where it does not, the model Hessian has no role in the outcome. The outcome is decided by the prewarm and the budget, not by the optimizer, and their behaviour at larger budgets was not examined. The 225-atom FeMo-cofactor model of the ECP subset behaves the same way at the same budget (section~\ref{sec:ecp}).

\begin{table*}[tb]
\caption{Finished def2-TZVP states (PBE0) that do not enter a ratio. A dagger on $N$ marks a run that stopped at its iteration budget (400 per phase for the reattempted states); that entry is the number of Fock builds at which it stopped. $E_{\mathrm{ris}}-E_{\mathrm{DIIS}}$ in m$E_\mathrm{h}$ is given only when both converged; a value outside the $10^{-5}\,E_\mathrm{h}$ agreement threshold means the two algorithms reached different solutions (see text). $N$: Fock builds; $t$: wall time (s). The mixed-valent Co$_4$ cluster reached the build budget of every phase without converging.}
\label{tab:unpaired}
\footnotesize
\setlength{\tabcolsep}{5pt}
\begin{tabular}{@{}lrrrrrc@{}}
\toprule
 & & \multicolumn{2}{c}{DIIS} & \multicolumn{2}{c}{ris} & \\
\cmidrule(lr){3-4}\cmidrule(lr){5-6}
State & Atoms & $N$ & $t$ & $N$ & $t$ & $E_{\mathrm{ris}}-E_{\mathrm{DIIS}}$ \\
\midrule
\input{generated/lb_tzvp_unpaired.tex} 
\bottomrule
\end{tabular}
\end{table*}

\subsection{Results in def2-SVP and model ablations}
\label{sec:svp}
The def2-SVP comparison of the Supporting Information (Table~\ref{SI-tab:svpmain}) covers \tnStates{} states with \tnAtomMin--\tnAtomMax{} atoms, including the states with effective core potentials, with five variants per state. It supports the conclusions above at a smaller basis. The median wall-time speedups $t_{\mathrm{DIIS}}/t_{\mathrm{ris}}$ are \tOneRatio, \tTwoRatio, and \tThreeRatio{} for the small \& medium, large closed-shell, and large open-shell subsets, with ris faster in \tOneFaster, \tTwoFaster, and \tThreeFaster{} states, respectively; in the small hard open-shell subset the median speedup is \tFourRatio, because in def2-SVP these builds are cheap. A diagonal model without two-electron coupling, used with the same prewarm and quasi-Newton update, needs more Fock builds than DIIS in the large closed-shell subset (median $N_{\mathrm{DIIS}}/N_{\mathrm{ris}}=\tTwoDiagBRatio$, against \tTwoFockRatio{} with the ris model), which shows that the ris two-electron coupling is responsible for the reduction. Removing hydrogen from the auxiliary sets and narrowing the exchange window to 15~eV change the wall time by a few percentage points that are confounded with the order in which the variants ran; the full window scan from 10 to 80~eV is tabulated in the Supporting Information (Table~\ref{SI-tab:ktscan}). Storing the ris tensors in single precision did not reduce the wall time and, in def2-TZVP, increased the number of Newton iterations (Table~\ref{SI-tab:dev}). The Coulomb set sp performs like spd at half the memory, whereas an $s$-only Coulomb set is clearly worse.

\subsection{Second-order baselines, functionals, and sensitivity}
\label{sec:revision}
Five groups of measurements complete the characterization: Newton iterations with the exact electronic Hessian in the same solver, the two common stabilizations of DIIS, three further functionals, a sweep of the ris tuning parameters, and repeated timings. Every solve below uses the same prewarm, the same convergence thresholds, and the same build budget as the main comparison; the per-state results are in Tables~\ref{SI-tab:rev-exact}--\ref{SI-tab:rev-repeat}.

\paragraph{Exact-Hessian Newton.} Replacing the ris model by the exact $(\mathbf A+\mathbf B)$ in the same solver on \val{rev/exact/n} states changes the balance of Eq.~\ref{eq:breakeven} in the expected direction. On the \val{rev/exact/ok} states that converged, the exact solve changed the Fock builds by \val{rev/exact/dnlo}\% to \val{rev/exact/dnhi}\% relative to the ris solver, saving builds on ten of them and costing \val{rev/exact/dnup}\% more on Mn$_{12}$, but increased the wall time by \val{rev/exact/dwlo}\% to \val{rev/exact/dwhi}\%. On the Fe(II) porphyrin it did not converge within \val{rev/exact/fe2N} builds ($|g|=$\val{rev/exact/fe2g}), whereas the ris solver reached the state in \val{rev/exact/fe2risN} builds. The inner solve took \val{rev/exact/mvp} exact Hessian--vector products per Newton iteration, each costing \val{rev/exact/mvpFlo}--\val{rev/exact/mvpFhi} Fock-build times, so one exact Newton iteration cost \val{rev/exact/rlo}--\val{rev/exact/rhi} builds against \val{rev/exact/risrlo}--\val{rev/exact/risrhi} for the ris model. The exact operator reduces the iteration count but not the time; the model is what makes the Newton iteration cheaper than a Fock build.

\paragraph{DIIS variants.} Level-shifted DIIS and ADIIS were applied to the states where plain DIIS failed or the prewarm dominates (\val{rev/diis/nls} and \val{rev/diis/nadiis} solves). ADIIS converged on the Fe(II) porphyrin in \val{rev/diis/adN} builds to the same state as the ris solver, and level-shifted DIIS converged on the synthetic P-cluster in \val{rev/diis/lsN} builds to the ris energy; these are the two states that the ris solver rescued in def2-TZVP, where it needed \val{rev/diis/rescrisN1} and \val{rev/diis/rescrisN2} builds. Each variant therefore rescued one of the two states, but neither rescued both: level-shifted DIIS remained \val{rev/diis/fe2gap} m$E_\mathrm{h}$ above the ris solution on the porphyrin, and ADIIS stalled on the P-cluster at $|g|=$\val{rev/diis/pclg}. On the four states where the ris solver also failed, level-shifted DIIS failed as well and ADIIS failed on the three states on which it was run. The stabilizations thus cure individual difficult solves at two to three times the build count of the ris solver, and they do not replace it.

\paragraph{Functionals.} The functional comparison covers \val{rev/func/nstates} states of the main comparison set (\val{rev/func/nrks} RKS and \val{rev/func/nuks} UKS), spanning all four size subsets, solved with PBE, $\omega$B97X, and Hartree--Fock by DIIS and by the ris solver (\val{rev/func/nsolves} solves). In the \val{rev/func/pairs} same-state pairs the per-state SCF iteration speedup $N_{\mathrm{DIIS}}/N_{\mathrm{ris}}$ spans \val{rev/func/all/bmin}--\val{rev/func/all/bmax} (median \val{rev/func/all/bmed}) and the total wall-time speedup $t_{\mathrm{DIIS}}/t_{\mathrm{ris}}$ \val{rev/func/all/wmin}--\val{rev/func/all/wmax} (median \val{rev/func/all/wmed}), with ris faster in wall time in \val{rev/func/all/faster} of them (Table~\ref{tab:func}). ris converged on \val{rev/func/rescue} state--functional combinations where DIIS did not, including PBE and HF on the Fe(II) porphyrin at the 200-build budget and $\omega$B97X and HF on Fe$_4$S$_4$(SCH$_3$)$_4$ (Table~\ref{SI-tab:rev-func}). On \val{rev/func/ndiff} state--functional combinations both algorithms converged but to different stationary points (asterisks in Table~\ref{SI-tab:rev-func}); those pairs are excluded from every speedup, as are the \val{rev/func/nboth} combinations on which neither algorithm converged within its budget (all under \val{rev/func/nbothxc}). The auxiliary cost of one Newton iteration in Fock-build units is smallest for $\omega$B97X and HF (medians \val{rev/func/wB97X/rmed} and \val{rev/func/HF/rmed}) and largest for PBE (\val{rev/func/PBE/rmed}), because PBE Fock builds are the cheapest; the median SCF iteration speedup is nevertheless \val{rev/func/PBE/bmed}, \val{rev/func/wB97X/bmed}, and \val{rev/func/HF/bmed} for the three functionals, so the advantage does not depend on the functional.

\begin{table}[t]
\caption{Functional comparison (def2-TZVP, \val{rev/func/nstates} states of the main comparison set, all four size subsets; per-state results in Table~\ref{SI-tab:rev-func}): median over the same-state pairs ($N_{\mathrm{same}}$, states on which both algorithms converged to the same solution) of each functional of the per-state SCF iteration speedup $N_{\mathrm{DIIS}}/N_{\mathrm{ris}}$ and total wall-time speedup $t_{\mathrm{DIIS}}/t_{\mathrm{ris}}$; Faster: number of pairs in which ris is faster in wall time; $r$: median auxiliary cost of one Newton iteration in Fock-build units. Pairs whose two algorithms converged to different states are excluded (asterisks in Table~\ref{SI-tab:rev-func}).}
\label{tab:func}
\footnotesize
\setlength{\tabcolsep}{4pt}
\begin{tabular}{@{}lrrrrr@{}}
\toprule
Functional & $N_{\mathrm{same}}$ & $N_{\mathrm{D}}/N_{\mathrm{R}}$ & $t_{\mathrm{D}}/t_{\mathrm{R}}$ & Faster & $r$ \\
\midrule
\input{generated/revision_funcstats.tex} 
\bottomrule
\end{tabular}
\end{table}

\paragraph{Hyperparameter sensitivity.} On four hard states the switch threshold was set to 0.01 and 0.1, the step cap to 0.4, the L-BFGS memory to 5 and 20, and the Krylov subspace to 2 and 8, and each was compared with the default (\val{rev/sweep/n} variants per state). All runs converged to the same energy, the largest difference being \val{rev/sweep/dEmax} $E_\mathrm{h}$, with the same spin. The build count varied most on Mn$_{12}$: the default needed \val{rev/sweep/mnbaseN} builds, a step cap of 0.4 \val{rev/sweep/mncap}, Krylov 8 \val{rev/sweep/mnkry8}, Krylov 2 \val{rev/sweep/mnkry2}, and L-BFGS $m=20$ \val{rev/sweep/mnm20}; on the other three states the full range was \val{rev/sweep/feofelo}--\val{rev/sweep/feofehi}, \val{rev/sweep/fe4lo}--\val{rev/sweep/fe4hi}, and \val{rev/sweep/acenelo}--\val{rev/sweep/acenehi} builds, with the default within one build of the best on the porphyrin and acene and within six on Fe$_4$S$_4$. On Mn$_{12}$ the wall time followed the build count (\val{rev/sweep/mntlo}--\val{rev/sweep/mnthi} h); on the smaller states its spread was within the run-to-run variation of the repeated timings. The tuned values are therefore not essential for these states, but the default is not optimal on the most erratic one: a cap of 0.4 or a Krylov subspace of 8 saves builds, whereas a large memory or a small subspace costs up to a factor \val{rev/sweep/mnratio}.

\paragraph{Repeated timings.} Three independent repeats on four states give identical Fock counts for both algorithms in every repeat; the ratio $t_{\mathrm{ris}}/t_{\mathrm{DIIS}}$ varied within a state by at most \val{rev/rep/spread} percentage points and remained between \val{rev/rep/ratlo} and \val{rev/rep/rathi} (means \val{rev/rep/s10/mean}--\val{rev/rep/lc5/mean}). Individual wall times varied by up to \val{rev/rep/wspread}\% between repeats, and the times of the two algorithms moved together, so the ratio rather than the absolute time is the reproducible quantity. The single-timing ratios of the main comparison are therefore reliable to about one percentage point on these states.

\subsection{Limitations}
\label{sec:limitations}
Several limitations follow from the data. First, the method shares the DIIS prewarm and cannot cure a slow or erratic one: on several large open-shell clusters and on the 225-atom FeMo-cofactor model neither algorithm converges within the raised budget; where the prewarm is erratic, as on the Mn$_{12}$ cluster, both algorithms reach the same state, but their build counts are decided by the prewarm trajectory rather than by the optimizer (section~\ref{sec:robust}). The FeMo-cofactor model is the sharpest instance: the prewarm does not merely delay the switch but stalls, finishing its 400 cycles at $\norm{\mathbf{g}}=\val{case/ecp/femoco_li2019_hs/kt40/gsw}$, almost four orders of magnitude above the switch threshold, so the Newton phase starts from a point far outside the quadratic regime; 400 further builds lower the norm only to \val{case/ecp/femoco_li2019_hs/kt40/gn}. On such a state every component this work contributes --- the quasi-Newton update, the Krylov solve, the direct step acceptance --- has nothing to act on, and the outcome is decided entirely by the first-order phase. Second, direct acceptance and the step cap provide no global convergence guarantee, and the two algorithms may converge to different stationary points; on three states they do, and a gradient-based test cannot distinguish a minimum from a saddle point without a stability analysis. Third, the auxiliary cost is not negligible for small molecules in small bases, where it can exceed the savings, and for several hundred atoms the present tensor rebuild at every Newton iteration requires host memory in def2-TZVP; at several thousand basis functions the exchange-side response tensors can exceed GPU memory altogether, because the truncated response space is anchored at the frontier orbital energies of the current iterate and a diverged prewarm leaves little to truncate. A tighter exchange window relieves this memory pressure at the price of a cruder Newton search direction. Fourth, the functional comparison covers PBE, $\omega$B97X, and Hartree--Fock on \val{rev/func/nstates} states of the comparison set; the main comparison itself remains PBE0, so conclusions about other functionals rest on the functional comparison. In addition, only four states were timed repeatedly; small energy and wall-time differences in the remaining single-timing solves carry run-to-run noise and should not be over-interpreted. The settings were chosen on two development systems; the sweeps in the Supporting Information cover the exchange window and, on the hard states, the switch threshold, the step cap, the history size, and the inner-solve tolerance, and the 15-eV comparison in def2-TZVPD is confounded with the order in which the runs were made. Fifth, the exchange--correlation kernel is absent from the model, and broken-symmetry solutions of strongly correlated systems, for which no reproducible guess preparation exists, remain outside the same-state statistics. Sixth, every target Fock build measured here is a conventional four-index build. The break-even ratio $r=t_{\mathrm{aux}}/t_F$ of eq~\ref{eq:breakeven} scales with $t_F$: density-fitted $J$ or $JK$ builds, whose $t_F$ is substantially smaller, raise $r$ and move the crossover to larger molecules, so the wall-time gains should not be extrapolated unchanged to density-fitted SCF; the build-count reductions, which are independent of $t_F$, are unaffected.

\section{Conclusions}
We have combined the minimal-auxiliary TDDFT-ris approximation to the static response operator with a limited-memory quasi-Newton update, a gradient-controlled DIIS prewarm, and direct step acceptance into a second-order SCF method for RKS and UKS. Energies and gradients retain the full target functional, and every Newton iteration consumes exactly one Fock build. The auxiliary work of the model grows more slowly with the basis than a Fock build, so its cost relative to a Fock build falls from a median of \val{cost/svp/all/r} builds per Newton iteration in def2-SVP to about \val{cost/tzvpd/all/r} in def2-TZVPD; the def2-QZVP subset consists of \val{qzvp/nstates} molecules of only \val{tier/qzvp/small/atoms} atoms, for which the fixed part of the auxiliary work dominates, and does not continue this trend. Consequently the same reduction in Fock builds becomes a growing reduction in wall time as the basis grows, and the method is most useful exactly where SCF convergence is expensive: hybrid functionals in triple-zeta and larger bases. A cost balance that weighs every build by its measured time reproduces the sign of the wall-time change in \val{cost/all/agree} of \val{cost/all/n} same-state states and makes the remaining limitation explicit: the builds that the method saves are the cheap, incremental ones at the end of a DIIS run. In def2-TZVP the method converged on \val{tier/tzvp/all/rescue} states on which DIIS did not, and there was no state on which DIIS converged and it did not; on \val{tier/tzvp/all/bothfail} further states neither algorithm converged within the raised budgets, and on \val{tier/tzvp/all/diffstate} states the two algorithms reached different stationary points. These outcomes are reported individually and never counted as speedups. A subset of \val{ecp/nstates} states with effective core potentials reproduces the wall-time gains, with ris faster in all \val{tier/ecp/all/pairs} same-state states.

Three directions follow. The auxiliary cost of a Newton iteration must be reduced for systems of several hundred atoms, for example by updating the ris tensors between iterations instead of rebuilding them. The prewarm must be shortened for the most difficult open-shell states, where most of the builds are still spent in the DIIS phase; the FeMo-cofactor model exposes the harder variant of this problem, a prewarm that stalls almost four orders of magnitude above the switch threshold so that the Newton phase cannot engage at all, and progress on such states likely requires initialization paths that do not presuppose first-order convergence, for example interleaving second-order steps with the first-order phase under a globalization that tolerates large gradients. And the behaviour of the model must be characterized on broken-symmetry states, where the two algorithms can reach different solutions; the exact-Hessian baseline showed that the ris model, not the second-order iteration alone, is what makes each Newton step cheaper than a Fock build, and the functionals with more exact exchange and range separation examined here behaved like PBE0. The effective-core-potential systems examined here behaved like their all-electron counterparts.

\begin{acknowledgement}
This work was supported by the National Natural Science Foundation of China (Grant No. 2260030233) and the Zhongguancun Academy (Grant Nos. XTS0018 and ZX2606001). 
\end{acknowledgement}

\begin{suppinfo}
The Supporting Information contains the composition of the def2-TZVP comparison set, the def2-SVP comparison of all four subsets with the per-state results and the cost balance, the model ablations (diagonal Hessian, exchange window from 0 to 80~eV, auxiliary sets without hydrogen), the development measurements (Coulomb fitting set, single precision, switch threshold, level shift, soft modes, CPU implementation), the 660-atom system in def2-SVP, the per-state results in def2-TZVPD and def2-QZVP, the per-state results of the def2-TZVP comparison including all unfinished and failed solves (Table~\ref{SI-tab:tzvpcases}), and the per-state results of the ECP subset, and the exact-Hessian, DIIS-variant, functional, sensitivity, and repeated-timing measurements.
\end{suppinfo}

\section*{Data and Software Availability}
\todo{Repository and archive identifiers.} The input geometries, per-solve result files, the scripts that generate all tables and figures from them, and the source code of the implementation are included with this submission for the reviewers and will be made publicly available upon publication.

\bibliography{references}

\end{document}

%% file: macros.tex
\newcommand{\T}{\mathsf{T}}
\newcommand{\norm}[1]{\lVert #1\rVert}

\newcommand{\ApB}{(\mathbf{A}{+}\mathbf{B})}
\newcommand{\ApBris}{(\mathbf{A}{+}\mathbf{B})^{\mathrm{RIS}}}
\newcommand{\Fov}{\mathbf{F}_{\mathrm{ov}}}
\newcommand{\Nj}{N_{\mathrm{aux}}^{J}}
\newcommand{\Nk}{N_{\mathrm{aux}}^{K}}
\newcommand{\cx}{c_{\mathrm{x}}}
\newcommand{\todo}[1]{\textcolor{red}{\textbf{[TODO:} #1\textbf{]}}}
\newcommand{\pending}[1]{\par\noindent\fbox{\parbox{0.95\linewidth}{\centering\textcolor{red}{\textbf{Pending data.} #1}}}\par}
\newcommand{\pendingval}{\textcolor{red}{\textbf{[pending]}}}

\makeatletter
\newcommand{\setval}[2]{\@namedef{v@#1}{#2}}
\newcommand{\val}[1]{\ifcsname v@#1\endcsname\@nameuse{v@#1}\else\pendingval\fi}

\makeatother
\input{generated/values.tex}
\input{generated/revision_values.tex}
\input{generated/flags.tex}
\input{generated/tier_macros.tex}

\newcommand{\feo}{cod_2004097_feofe_porph_hs}
\newcommand{\mnt}{cod_1101151_mn12_hs}
\newcommand{\sev}{lc_s12l_7a_vertical_cation}
\newcommand{\psy}{pcluster_synthetic_hs}
\newcommand{\pnc}{pcluster_pn_hs}

\newcolumntype{T}[1]{>{\raggedright\arraybackslash}p{#1}}
\newcolumntype{C}[1]{>{\centering\arraybackslash}p{#1}}

%% file: generated/values.tex
\setval{acene16/dE}{$7.1\times10^{-11}$}
\setval{acene16/natoms}{102}
\setval{acene16/ndiis}{36}
\setval{acene16/nris}{17}
\setval{acene16/tdiis}{907}
\setval{acene16/tris}{502}
\setval{c8/0/N}{22}
\setval{c8/0/t}{1697}
\setval{c8/1/N}{22}
\setval{c8/1/dE}{$2.1\times10^{-7}$}
\setval{c8/1/t}{1696}
\setval{c8/2/N}{14}
\setval{c8/2/dE}{$1.0\times10^{-9}$}
\setval{c8/2/t}{1682}
\setval{c8/3/N}{13}
\setval{c8/3/dE}{$1.4\times10^{-9}$}
\setval{c8/3/t}{1715}
\setval{c8/4/N}{13}
\setval{c8/4/dE}{$1.3\times10^{-9}$}
\setval{c8/4/t}{1761}
\setval{c8/5/N}{21}
\setval{c8/5/dE}{$1.2\times10^{-9}$}
\setval{c8/5/t}{2564}
\setval{c8/6/N}{38}
\setval{c8/6/dE}{$7.6\times10^{-10}$}
\setval{c8/6/t}{4090}
\setval{case/ecp/femoco_li2019_hs/diis/N}{401}
\setval{case/ecp/femoco_li2019_hs/diis/gn}{138.7}
\setval{case/ecp/femoco_li2019_hs/diis/nao}{4342}
\setval{case/ecp/femoco_li2019_hs/diis/status}{not converged}
\setval{case/ecp/femoco_li2019_hs/diis/t}{111006}
\setval{case/ecp/femoco_li2019_hs/diis/tfirst}{208}
\setval{case/ecp/femoco_li2019_hs/diis/tfock}{110706}
\setval{case/ecp/femoco_li2019_hs/diis/th}{30.8}
\setval{case/ecp/femoco_li2019_hs/diis/tlast}{289}
\setval{case/ecp/femoco_li2019_hs/diis/tnonfock}{300}
\setval{case/ecp/femoco_li2019_hs/kt40/N}{801}
\setval{case/ecp/femoco_li2019_hs/kt40/Nn}{400}
\setval{case/ecp/femoco_li2019_hs/kt40/Nw}{401}
\setval{case/ecp/femoco_li2019_hs/kt40/gn}{129.0}
\setval{case/ecp/femoco_li2019_hs/kt40/gsw}{139.0}
\setval{case/ecp/femoco_li2019_hs/kt40/nao}{4342}
\setval{case/ecp/femoco_li2019_hs/kt40/status}{not converged}
\setval{case/ecp/femoco_li2019_hs/kt40/t}{228495}
\setval{case/ecp/femoco_li2019_hs/kt40/tfirst}{208}
\setval{case/ecp/femoco_li2019_hs/kt40/tfock}{214277}
\setval{case/ecp/femoco_li2019_hs/kt40/th}{63.5}
\setval{case/ecp/femoco_li2019_hs/kt40/tlast}{264}
\setval{case/ecp/femoco_li2019_hs/kt40/tnonfock}{14218}
\setval{case/ecp/mor41_pr24/diis/E}{-3378.1801}
\setval{case/ecp/mor41_pr24/diis/N}{26}
\setval{case/ecp/mor41_pr24/diis/gn}{0.0}
\setval{case/ecp/mor41_pr24/diis/nao}{1953}
\setval{case/ecp/mor41_pr24/diis/status}{converged}
\setval{case/ecp/mor41_pr24/diis/t}{925}
\setval{case/ecp/mor41_pr24/diis/tfirst}{45}
\setval{case/ecp/mor41_pr24/diis/tfock}{922}
\setval{case/ecp/mor41_pr24/diis/th}{0.3}
\setval{case/ecp/mor41_pr24/diis/tlast}{18}
\setval{case/ecp/mor41_pr24/diis/tnonfock}{2}
\setval{case/ecp/mor41_pr24/kt40/E}{-3378.1801}
\setval{case/ecp/mor41_pr24/kt40/N}{20}
\setval{case/ecp/mor41_pr24/kt40/Nn}{7}
\setval{case/ecp/mor41_pr24/kt40/Nw}{13}
\setval{case/ecp/mor41_pr24/kt40/gn}{0.0}
\setval{case/ecp/mor41_pr24/kt40/gsw}{0.0}
\setval{case/ecp/mor41_pr24/kt40/nao}{1953}
\setval{case/ecp/mor41_pr24/kt40/status}{converged}
\setval{case/ecp/mor41_pr24/kt40/t}{798}
\setval{case/ecp/mor41_pr24/kt40/tfirst}{45}
\setval{case/ecp/mor41_pr24/kt40/tfock}{785}
\setval{case/ecp/mor41_pr24/kt40/th}{0.2}
\setval{case/ecp/mor41_pr24/kt40/tlast}{21}
\setval{case/ecp/mor41_pr24/kt40/tnonfock}{13}
\setval{case/ecp/mor41_pr25/diis/E}{-3256.3404}
\setval{case/ecp/mor41_pr25/diis/N}{33}
\setval{case/ecp/mor41_pr25/diis/gn}{0.0}
\setval{case/ecp/mor41_pr25/diis/nao}{2029}
\setval{case/ecp/mor41_pr25/diis/status}{converged}
\setval{case/ecp/mor41_pr25/diis/t}{1425}
\setval{case/ecp/mor41_pr25/diis/tfirst}{53}
\setval{case/ecp/mor41_pr25/diis/tfock}{1422}
\setval{case/ecp/mor41_pr25/diis/th}{0.4}
\setval{case/ecp/mor41_pr25/diis/tlast}{22}
\setval{case/ecp/mor41_pr25/diis/tnonfock}{3}
\setval{case/ecp/mor41_pr25/kt40/E}{-3256.3404}
\setval{case/ecp/mor41_pr25/kt40/N}{27}
\setval{case/ecp/mor41_pr25/kt40/Nn}{8}
\setval{case/ecp/mor41_pr25/kt40/Nw}{19}
\setval{case/ecp/mor41_pr25/kt40/gn}{0.0}
\setval{case/ecp/mor41_pr25/kt40/gsw}{0.0}
\setval{case/ecp/mor41_pr25/kt40/nao}{2029}
\setval{case/ecp/mor41_pr25/kt40/status}{converged}
\setval{case/ecp/mor41_pr25/kt40/t}{1278}
\setval{case/ecp/mor41_pr25/kt40/tfirst}{53}
\setval{case/ecp/mor41_pr25/kt40/tfock}{1263}
\setval{case/ecp/mor41_pr25/kt40/th}{0.4}
\setval{case/ecp/mor41_pr25/kt40/tlast}{22}
\setval{case/ecp/mor41_pr25/kt40/tnonfock}{15}
\setval{case/ecp/rost61_m100/diis/E}{-3264.5456}
\setval{case/ecp/rost61_m100/diis/N}{33}
\setval{case/ecp/rost61_m100/diis/gn}{0.0}
\setval{case/ecp/rost61_m100/diis/nao}{1147}
\setval{case/ecp/rost61_m100/diis/status}{converged}
\setval{case/ecp/rost61_m100/diis/t}{482}
\setval{case/ecp/rost61_m100/diis/tfirst}{18}
\setval{case/ecp/rost61_m100/diis/tfock}{480}
\setval{case/ecp/rost61_m100/diis/th}{0.1}
\setval{case/ecp/rost61_m100/diis/tlast}{11}
\setval{case/ecp/rost61_m100/diis/tnonfock}{2}
\setval{case/ecp/rost61_m100/kt40/E}{-3264.5456}
\setval{case/ecp/rost61_m100/kt40/N}{22}
\setval{case/ecp/rost61_m100/kt40/Nn}{10}
\setval{case/ecp/rost61_m100/kt40/Nw}{12}
\setval{case/ecp/rost61_m100/kt40/gn}{0.0}
\setval{case/ecp/rost61_m100/kt40/gsw}{0.0}
\setval{case/ecp/rost61_m100/kt40/nao}{1147}
\setval{case/ecp/rost61_m100/kt40/status}{converged}
\setval{case/ecp/rost61_m100/kt40/t}{349}
\setval{case/ecp/rost61_m100/kt40/tfirst}{17}
\setval{case/ecp/rost61_m100/kt40/tfock}{339}
\setval{case/ecp/rost61_m100/kt40/th}{0.1}
\setval{case/ecp/rost61_m100/kt40/tlast}{12}
\setval{case/ecp/rost61_m100/kt40/tnonfock}{10}
\setval{case/ecp/rost61_m103/diis/E}{-2373.2158}
\setval{case/ecp/rost61_m103/diis/N}{30}
\setval{case/ecp/rost61_m103/diis/gn}{0.0}
\setval{case/ecp/rost61_m103/diis/nao}{594}
\setval{case/ecp/rost61_m103/diis/status}{converged}
\setval{case/ecp/rost61_m103/diis/t}{251}
\setval{case/ecp/rost61_m103/diis/tfirst}{9}
\setval{case/ecp/rost61_m103/diis/tfock}{250}
\setval{case/ecp/rost61_m103/diis/th}{0.1}
\setval{case/ecp/rost61_m103/diis/tlast}{8}
\setval{case/ecp/rost61_m103/diis/tnonfock}{1}
\setval{case/ecp/rost61_m103/kt40/E}{-2373.2158}
\setval{case/ecp/rost61_m103/kt40/N}{19}
\setval{case/ecp/rost61_m103/kt40/Nn}{12}
\setval{case/ecp/rost61_m103/kt40/Nw}{7}
\setval{case/ecp/rost61_m103/kt40/gn}{0.0}
\setval{case/ecp/rost61_m103/kt40/gsw}{0.0}
\setval{case/ecp/rost61_m103/kt40/nao}{594}
\setval{case/ecp/rost61_m103/kt40/status}{converged}
\setval{case/ecp/rost61_m103/kt40/t}{168}
\setval{case/ecp/rost61_m103/kt40/tfirst}{9}
\setval{case/ecp/rost61_m103/kt40/tfock}{160}
\setval{case/ecp/rost61_m103/kt40/th}{0.0}
\setval{case/ecp/rost61_m103/kt40/tlast}{8}
\setval{case/ecp/rost61_m103/kt40/tnonfock}{8}
\setval{case/ecp/rost61_m108/diis/E}{-2216.1798}
\setval{case/ecp/rost61_m108/diis/N}{30}
\setval{case/ecp/rost61_m108/diis/gn}{0.0}
\setval{case/ecp/rost61_m108/diis/nao}{434}
\setval{case/ecp/rost61_m108/diis/status}{converged}
\setval{case/ecp/rost61_m108/diis/t}{233}
\setval{case/ecp/rost61_m108/diis/tfirst}{8}
\setval{case/ecp/rost61_m108/diis/tfock}{232}
\setval{case/ecp/rost61_m108/diis/th}{0.1}
\setval{case/ecp/rost61_m108/diis/tlast}{7}
\setval{case/ecp/rost61_m108/diis/tnonfock}{1}
\setval{case/ecp/rost61_m108/kt40/E}{-2216.1798}
\setval{case/ecp/rost61_m108/kt40/N}{17}
\setval{case/ecp/rost61_m108/kt40/Nn}{10}
\setval{case/ecp/rost61_m108/kt40/Nw}{7}
\setval{case/ecp/rost61_m108/kt40/gn}{0.0}
\setval{case/ecp/rost61_m108/kt40/gsw}{0.0}
\setval{case/ecp/rost61_m108/kt40/nao}{434}
\setval{case/ecp/rost61_m108/kt40/status}{converged}
\setval{case/ecp/rost61_m108/kt40/t}{138}
\setval{case/ecp/rost61_m108/kt40/tfirst}{8}
\setval{case/ecp/rost61_m108/kt40/tfock}{131}
\setval{case/ecp/rost61_m108/kt40/th}{0.0}
\setval{case/ecp/rost61_m108/kt40/tlast}{7}
\setval{case/ecp/rost61_m108/kt40/tnonfock}{7}
\setval{case/ecp/rost61_m109/diis/E}{-2661.3230}
\setval{case/ecp/rost61_m109/diis/N}{25}
\setval{case/ecp/rost61_m109/diis/gn}{0.0}
\setval{case/ecp/rost61_m109/diis/nao}{876}
\setval{case/ecp/rost61_m109/diis/status}{converged}
\setval{case/ecp/rost61_m109/diis/t}{297}
\setval{case/ecp/rost61_m109/diis/tfirst}{13}
\setval{case/ecp/rost61_m109/diis/tfock}{295}
\setval{case/ecp/rost61_m109/diis/th}{0.1}
\setval{case/ecp/rost61_m109/diis/tlast}{11}
\setval{case/ecp/rost61_m109/diis/tnonfock}{1}
\setval{case/ecp/rost61_m109/kt40/E}{-2661.3230}
\setval{case/ecp/rost61_m109/kt40/N}{17}
\setval{case/ecp/rost61_m109/kt40/Nn}{9}
\setval{case/ecp/rost61_m109/kt40/Nw}{8}
\setval{case/ecp/rost61_m109/kt40/gn}{0.0}
\setval{case/ecp/rost61_m109/kt40/gsw}{0.0}
\setval{case/ecp/rost61_m109/kt40/nao}{876}
\setval{case/ecp/rost61_m109/kt40/status}{converged}
\setval{case/ecp/rost61_m109/kt40/t}{214}
\setval{case/ecp/rost61_m109/kt40/tfirst}{13}
\setval{case/ecp/rost61_m109/kt40/tfock}{206}
\setval{case/ecp/rost61_m109/kt40/th}{0.1}
\setval{case/ecp/rost61_m109/kt40/tlast}{10}
\setval{case/ecp/rost61_m109/kt40/tnonfock}{8}
\setval{case/ecp/rost61_m113/diis/E}{-591.5479}
\setval{case/ecp/rost61_m113/diis/N}{24}
\setval{case/ecp/rost61_m113/diis/gn}{0.0}
\setval{case/ecp/rost61_m113/diis/nao}{588}
\setval{case/ecp/rost61_m113/diis/status}{converged}
\setval{case/ecp/rost61_m113/diis/t}{110}
\setval{case/ecp/rost61_m113/diis/tfirst}{5}
\setval{case/ecp/rost61_m113/diis/tfock}{110}
\setval{case/ecp/rost61_m113/diis/th}{0.0}
\setval{case/ecp/rost61_m113/diis/tlast}{4}
\setval{case/ecp/rost61_m113/diis/tnonfock}{1}
\setval{case/ecp/rost61_m113/kt40/E}{-591.5479}
\setval{case/ecp/rost61_m113/kt40/N}{19}
\setval{case/ecp/rost61_m113/kt40/Nn}{9}
\setval{case/ecp/rost61_m113/kt40/Nw}{10}
\setval{case/ecp/rost61_m113/kt40/gn}{0.0}
\setval{case/ecp/rost61_m113/kt40/gsw}{0.0}
\setval{case/ecp/rost61_m113/kt40/nao}{588}
\setval{case/ecp/rost61_m113/kt40/status}{converged}
\setval{case/ecp/rost61_m113/kt40/t}{96}
\setval{case/ecp/rost61_m113/kt40/tfirst}{5}
\setval{case/ecp/rost61_m113/kt40/tfock}{91}
\setval{case/ecp/rost61_m113/kt40/th}{0.0}
\setval{case/ecp/rost61_m113/kt40/tlast}{4}
\setval{case/ecp/rost61_m113/kt40/tnonfock}{5}
\setval{case/ecp/rost61_m114/diis/E}{-1745.9834}
\setval{case/ecp/rost61_m114/diis/N}{32}
\setval{case/ecp/rost61_m114/diis/gn}{0.0}
\setval{case/ecp/rost61_m114/diis/nao}{397}
\setval{case/ecp/rost61_m114/diis/status}{converged}
\setval{case/ecp/rost61_m114/diis/t}{233}
\setval{case/ecp/rost61_m114/diis/tfirst}{7}
\setval{case/ecp/rost61_m114/diis/tfock}{232}
\setval{case/ecp/rost61_m114/diis/th}{0.1}
\setval{case/ecp/rost61_m114/diis/tlast}{7}
\setval{case/ecp/rost61_m114/diis/tnonfock}{1}
\setval{case/ecp/rost61_m114/kt40/E}{-1745.9834}
\setval{case/ecp/rost61_m114/kt40/N}{22}
\setval{case/ecp/rost61_m114/kt40/Nn}{11}
\setval{case/ecp/rost61_m114/kt40/Nw}{11}
\setval{case/ecp/rost61_m114/kt40/gn}{0.0}
\setval{case/ecp/rost61_m114/kt40/gsw}{0.0}
\setval{case/ecp/rost61_m114/kt40/nao}{397}
\setval{case/ecp/rost61_m114/kt40/status}{converged}
\setval{case/ecp/rost61_m114/kt40/t}{170}
\setval{case/ecp/rost61_m114/kt40/tfirst}{7}
\setval{case/ecp/rost61_m114/kt40/tfock}{157}
\setval{case/ecp/rost61_m114/kt40/th}{0.0}
\setval{case/ecp/rost61_m114/kt40/tlast}{7}
\setval{case/ecp/rost61_m114/kt40/tnonfock}{13}
\setval{case/ecp/rost61_m116/diis/E}{-3405.9074}
\setval{case/ecp/rost61_m116/diis/N}{37}
\setval{case/ecp/rost61_m116/diis/gn}{0.0}
\setval{case/ecp/rost61_m116/diis/nao}{1357}
\setval{case/ecp/rost61_m116/diis/status}{converged}
\setval{case/ecp/rost61_m116/diis/t}{868}
\setval{case/ecp/rost61_m116/diis/tfirst}{28}
\setval{case/ecp/rost61_m116/diis/tfock}{865}
\setval{case/ecp/rost61_m116/diis/th}{0.2}
\setval{case/ecp/rost61_m116/diis/tlast}{15}
\setval{case/ecp/rost61_m116/diis/tnonfock}{3}
\setval{case/ecp/rost61_m116/kt40/E}{-3405.9074}
\setval{case/ecp/rost61_m116/kt40/N}{24}
\setval{case/ecp/rost61_m116/kt40/Nn}{10}
\setval{case/ecp/rost61_m116/kt40/Nw}{14}
\setval{case/ecp/rost61_m116/kt40/gn}{0.0}
\setval{case/ecp/rost61_m116/kt40/gsw}{0.0}
\setval{case/ecp/rost61_m116/kt40/nao}{1357}
\setval{case/ecp/rost61_m116/kt40/status}{converged}
\setval{case/ecp/rost61_m116/kt40/t}{637}
\setval{case/ecp/rost61_m116/kt40/tfirst}{28}
\setval{case/ecp/rost61_m116/kt40/tfock}{624}
\setval{case/ecp/rost61_m116/kt40/th}{0.2}
\setval{case/ecp/rost61_m116/kt40/tlast}{16}
\setval{case/ecp/rost61_m116/kt40/tnonfock}{13}
\setval{case/ecp/rost61_m126/diis/E}{-2068.9425}
\setval{case/ecp/rost61_m126/diis/N}{39}
\setval{case/ecp/rost61_m126/diis/gn}{0.0}
\setval{case/ecp/rost61_m126/diis/nao}{1026}
\setval{case/ecp/rost61_m126/diis/status}{converged}
\setval{case/ecp/rost61_m126/diis/t}{549}
\setval{case/ecp/rost61_m126/diis/tfirst}{17}
\setval{case/ecp/rost61_m126/diis/tfock}{547}
\setval{case/ecp/rost61_m126/diis/th}{0.2}
\setval{case/ecp/rost61_m126/diis/tlast}{11}
\setval{case/ecp/rost61_m126/diis/tnonfock}{2}
\setval{case/ecp/rost61_m126/kt40/E}{-2068.9425}
\setval{case/ecp/rost61_m126/kt40/N}{23}
\setval{case/ecp/rost61_m126/kt40/Nn}{13}
\setval{case/ecp/rost61_m126/kt40/Nw}{10}
\setval{case/ecp/rost61_m126/kt40/gn}{0.0}
\setval{case/ecp/rost61_m126/kt40/gsw}{0.0}
\setval{case/ecp/rost61_m126/kt40/nao}{1026}
\setval{case/ecp/rost61_m126/kt40/status}{converged}
\setval{case/ecp/rost61_m126/kt40/t}{358}
\setval{case/ecp/rost61_m126/kt40/tfirst}{18}
\setval{case/ecp/rost61_m126/kt40/tfock}{344}
\setval{case/ecp/rost61_m126/kt40/th}{0.1}
\setval{case/ecp/rost61_m126/kt40/tlast}{11}
\setval{case/ecp/rost61_m126/kt40/tnonfock}{14}
\setval{case/ecp/rost61_m127/diis/E}{-3132.7034}
\setval{case/ecp/rost61_m127/diis/N}{23}
\setval{case/ecp/rost61_m127/diis/gn}{0.0}
\setval{case/ecp/rost61_m127/diis/nao}{1257}
\setval{case/ecp/rost61_m127/diis/status}{converged}
\setval{case/ecp/rost61_m127/diis/t}{422}
\setval{case/ecp/rost61_m127/diis/tfirst}{22}
\setval{case/ecp/rost61_m127/diis/tfock}{419}
\setval{case/ecp/rost61_m127/diis/th}{0.1}
\setval{case/ecp/rost61_m127/diis/tlast}{13}
\setval{case/ecp/rost61_m127/diis/tnonfock}{3}
\setval{case/ecp/rost61_m127/kt40/E}{-3132.7034}
\setval{case/ecp/rost61_m127/kt40/N}{17}
\setval{case/ecp/rost61_m127/kt40/Nn}{8}
\setval{case/ecp/rost61_m127/kt40/Nw}{9}
\setval{case/ecp/rost61_m127/kt40/gn}{0.0}
\setval{case/ecp/rost61_m127/kt40/gsw}{0.0}
\setval{case/ecp/rost61_m127/kt40/nao}{1257}
\setval{case/ecp/rost61_m127/kt40/status}{converged}
\setval{case/ecp/rost61_m127/kt40/t}{351}
\setval{case/ecp/rost61_m127/kt40/tfirst}{22}
\setval{case/ecp/rost61_m127/kt40/tfock}{326}
\setval{case/ecp/rost61_m127/kt40/th}{0.1}
\setval{case/ecp/rost61_m127/kt40/tlast}{14}
\setval{case/ecp/rost61_m127/kt40/tnonfock}{25}
\setval{case/ecp/rost61_m131/diis/E}{-2074.7163}
\setval{case/ecp/rost61_m131/diis/N}{34}
\setval{case/ecp/rost61_m131/diis/gn}{0.0}
\setval{case/ecp/rost61_m131/diis/nao}{780}
\setval{case/ecp/rost61_m131/diis/status}{converged}
\setval{case/ecp/rost61_m131/diis/t}{391}
\setval{case/ecp/rost61_m131/diis/tfirst}{12}
\setval{case/ecp/rost61_m131/diis/tfock}{389}
\setval{case/ecp/rost61_m131/diis/th}{0.1}
\setval{case/ecp/rost61_m131/diis/tlast}{9}
\setval{case/ecp/rost61_m131/diis/tnonfock}{1}
\setval{case/ecp/rost61_m131/kt40/E}{-2074.7163}
\setval{case/ecp/rost61_m131/kt40/N}{24}
\setval{case/ecp/rost61_m131/kt40/Nn}{10}
\setval{case/ecp/rost61_m131/kt40/Nw}{14}
\setval{case/ecp/rost61_m131/kt40/gn}{0.0}
\setval{case/ecp/rost61_m131/kt40/gsw}{0.0}
\setval{case/ecp/rost61_m131/kt40/nao}{780}
\setval{case/ecp/rost61_m131/kt40/status}{converged}
\setval{case/ecp/rost61_m131/kt40/t}{297}
\setval{case/ecp/rost61_m131/kt40/tfirst}{13}
\setval{case/ecp/rost61_m131/kt40/tfock}{288}
\setval{case/ecp/rost61_m131/kt40/th}{0.1}
\setval{case/ecp/rost61_m131/kt40/tlast}{10}
\setval{case/ecp/rost61_m131/kt40/tnonfock}{9}
\setval{case/ecp/rost61_m133/diis/E}{-2797.9928}
\setval{case/ecp/rost61_m133/diis/N}{21}
\setval{case/ecp/rost61_m133/diis/gn}{0.0}
\setval{case/ecp/rost61_m133/diis/nao}{924}
\setval{case/ecp/rost61_m133/diis/status}{converged}
\setval{case/ecp/rost61_m133/diis/t}{259}
\setval{case/ecp/rost61_m133/diis/tfirst}{13}
\setval{case/ecp/rost61_m133/diis/tfock}{258}
\setval{case/ecp/rost61_m133/diis/th}{0.1}
\setval{case/ecp/rost61_m133/diis/tlast}{10}
\setval{case/ecp/rost61_m133/diis/tnonfock}{1}
\setval{case/ecp/rost61_m133/kt40/E}{-2797.9928}
\setval{case/ecp/rost61_m133/kt40/N}{17}
\setval{case/ecp/rost61_m133/kt40/Nn}{9}
\setval{case/ecp/rost61_m133/kt40/Nw}{8}
\setval{case/ecp/rost61_m133/kt40/gn}{0.0}
\setval{case/ecp/rost61_m133/kt40/gsw}{0.0}
\setval{case/ecp/rost61_m133/kt40/nao}{924}
\setval{case/ecp/rost61_m133/kt40/status}{converged}
\setval{case/ecp/rost61_m133/kt40/t}{221}
\setval{case/ecp/rost61_m133/kt40/tfirst}{14}
\setval{case/ecp/rost61_m133/kt40/tfock}{213}
\setval{case/ecp/rost61_m133/kt40/th}{0.1}
\setval{case/ecp/rost61_m133/kt40/tlast}{10}
\setval{case/ecp/rost61_m133/kt40/tnonfock}{8}
\setval{case/ecp/rost61_m134/diis/E}{-1395.7685}
\setval{case/ecp/rost61_m134/diis/N}{34}
\setval{case/ecp/rost61_m134/diis/gn}{0.0}
\setval{case/ecp/rost61_m134/diis/nao}{832}
\setval{case/ecp/rost61_m134/diis/status}{converged}
\setval{case/ecp/rost61_m134/diis/t}{213}
\setval{case/ecp/rost61_m134/diis/tfirst}{7}
\setval{case/ecp/rost61_m134/diis/tfock}{212}
\setval{case/ecp/rost61_m134/diis/th}{0.1}
\setval{case/ecp/rost61_m134/diis/tlast}{5}
\setval{case/ecp/rost61_m134/diis/tnonfock}{1}
\setval{case/ecp/rost61_m134/kt40/E}{-1395.7685}
\setval{case/ecp/rost61_m134/kt40/N}{24}
\setval{case/ecp/rost61_m134/kt40/Nn}{10}
\setval{case/ecp/rost61_m134/kt40/Nw}{14}
\setval{case/ecp/rost61_m134/kt40/gn}{0.0}
\setval{case/ecp/rost61_m134/kt40/gsw}{0.0}
\setval{case/ecp/rost61_m134/kt40/nao}{832}
\setval{case/ecp/rost61_m134/kt40/status}{converged}
\setval{case/ecp/rost61_m134/kt40/t}{162}
\setval{case/ecp/rost61_m134/kt40/tfirst}{7}
\setval{case/ecp/rost61_m134/kt40/tfock}{155}
\setval{case/ecp/rost61_m134/kt40/th}{0.0}
\setval{case/ecp/rost61_m134/kt40/tlast}{5}
\setval{case/ecp/rost61_m134/kt40/tnonfock}{7}
\setval{case/ecp/rost61_m136/diis/E}{-1512.6504}
\setval{case/ecp/rost61_m136/diis/N}{33}
\setval{case/ecp/rost61_m136/diis/gn}{0.0}
\setval{case/ecp/rost61_m136/diis/nao}{1054}
\setval{case/ecp/rost61_m136/diis/status}{converged}
\setval{case/ecp/rost61_m136/diis/t}{306}
\setval{case/ecp/rost61_m136/diis/tfirst}{11}
\setval{case/ecp/rost61_m136/diis/tfock}{305}
\setval{case/ecp/rost61_m136/diis/th}{0.1}
\setval{case/ecp/rost61_m136/diis/tlast}{6}
\setval{case/ecp/rost61_m136/diis/tnonfock}{2}
\setval{case/ecp/rost61_m136/kt40/E}{-1512.6504}
\setval{case/ecp/rost61_m136/kt40/N}{22}
\setval{case/ecp/rost61_m136/kt40/Nn}{11}
\setval{case/ecp/rost61_m136/kt40/Nw}{11}
\setval{case/ecp/rost61_m136/kt40/gn}{0.0}
\setval{case/ecp/rost61_m136/kt40/gsw}{0.0}
\setval{case/ecp/rost61_m136/kt40/nao}{1054}
\setval{case/ecp/rost61_m136/kt40/status}{converged}
\setval{case/ecp/rost61_m136/kt40/t}{229}
\setval{case/ecp/rost61_m136/kt40/tfirst}{12}
\setval{case/ecp/rost61_m136/kt40/tfock}{218}
\setval{case/ecp/rost61_m136/kt40/th}{0.1}
\setval{case/ecp/rost61_m136/kt40/tlast}{7}
\setval{case/ecp/rost61_m136/kt40/tnonfock}{10}
\setval{case/ecp/rost61_m141/diis/E}{-1255.7602}
\setval{case/ecp/rost61_m141/diis/N}{23}
\setval{case/ecp/rost61_m141/diis/gn}{0.0}
\setval{case/ecp/rost61_m141/diis/nao}{1100}
\setval{case/ecp/rost61_m141/diis/status}{converged}
\setval{case/ecp/rost61_m141/diis/t}{313}
\setval{case/ecp/rost61_m141/diis/tfirst}{18}
\setval{case/ecp/rost61_m141/diis/tfock}{312}
\setval{case/ecp/rost61_m141/diis/th}{0.1}
\setval{case/ecp/rost61_m141/diis/tlast}{9}
\setval{case/ecp/rost61_m141/diis/tnonfock}{1}
\setval{case/ecp/rost61_m141/kt40/E}{-1255.7602}
\setval{case/ecp/rost61_m141/kt40/N}{17}
\setval{case/ecp/rost61_m141/kt40/Nn}{9}
\setval{case/ecp/rost61_m141/kt40/Nw}{8}
\setval{case/ecp/rost61_m141/kt40/gn}{0.0}
\setval{case/ecp/rost61_m141/kt40/gsw}{0.0}
\setval{case/ecp/rost61_m141/kt40/nao}{1100}
\setval{case/ecp/rost61_m141/kt40/status}{converged}
\setval{case/ecp/rost61_m141/kt40/t}{251}
\setval{case/ecp/rost61_m141/kt40/tfirst}{18}
\setval{case/ecp/rost61_m141/kt40/tfock}{242}
\setval{case/ecp/rost61_m141/kt40/th}{0.1}
\setval{case/ecp/rost61_m141/kt40/tlast}{9}
\setval{case/ecp/rost61_m141/kt40/tnonfock}{9}
\setval{case/ecp/rost61_m142/diis/E}{-1722.3089}
\setval{case/ecp/rost61_m142/diis/N}{24}
\setval{case/ecp/rost61_m142/diis/gn}{0.0}
\setval{case/ecp/rost61_m142/diis/nao}{568}
\setval{case/ecp/rost61_m142/diis/status}{converged}
\setval{case/ecp/rost61_m142/diis/t}{208}
\setval{case/ecp/rost61_m142/diis/tfirst}{9}
\setval{case/ecp/rost61_m142/diis/tfock}{207}
\setval{case/ecp/rost61_m142/diis/th}{0.1}
\setval{case/ecp/rost61_m142/diis/tlast}{8}
\setval{case/ecp/rost61_m142/diis/tnonfock}{1}
\setval{case/ecp/rost61_m142/kt40/E}{-1722.3089}
\setval{case/ecp/rost61_m142/kt40/N}{16}
\setval{case/ecp/rost61_m142/kt40/Nn}{8}
\setval{case/ecp/rost61_m142/kt40/Nw}{8}
\setval{case/ecp/rost61_m142/kt40/gn}{0.0}
\setval{case/ecp/rost61_m142/kt40/gsw}{0.0}
\setval{case/ecp/rost61_m142/kt40/nao}{568}
\setval{case/ecp/rost61_m142/kt40/status}{converged}
\setval{case/ecp/rost61_m142/kt40/t}{147}
\setval{case/ecp/rost61_m142/kt40/tfirst}{9}
\setval{case/ecp/rost61_m142/kt40/tfock}{140}
\setval{case/ecp/rost61_m142/kt40/th}{0.0}
\setval{case/ecp/rost61_m142/kt40/tlast}{8}
\setval{case/ecp/rost61_m142/kt40/tnonfock}{7}
\setval{case/ecp/rost61_m145/diis/E}{-1242.0276}
\setval{case/ecp/rost61_m145/diis/N}{33}
\setval{case/ecp/rost61_m145/diis/gn}{0.0}
\setval{case/ecp/rost61_m145/diis/nao}{766}
\setval{case/ecp/rost61_m145/diis/status}{converged}
\setval{case/ecp/rost61_m145/diis/t}{325}
\setval{case/ecp/rost61_m145/diis/tfirst}{10}
\setval{case/ecp/rost61_m145/diis/tfock}{323}
\setval{case/ecp/rost61_m145/diis/th}{0.1}
\setval{case/ecp/rost61_m145/diis/tlast}{10}
\setval{case/ecp/rost61_m145/diis/tnonfock}{1}
\setval{case/ecp/rost61_m145/kt40/E}{-1242.0276}
\setval{case/ecp/rost61_m145/kt40/N}{22}
\setval{case/ecp/rost61_m145/kt40/Nn}{11}
\setval{case/ecp/rost61_m145/kt40/Nw}{11}
\setval{case/ecp/rost61_m145/kt40/gn}{0.0}
\setval{case/ecp/rost61_m145/kt40/gsw}{0.0}
\setval{case/ecp/rost61_m145/kt40/nao}{766}
\setval{case/ecp/rost61_m145/kt40/status}{converged}
\setval{case/ecp/rost61_m145/kt40/t}{232}
\setval{case/ecp/rost61_m145/kt40/tfirst}{10}
\setval{case/ecp/rost61_m145/kt40/tfock}{221}
\setval{case/ecp/rost61_m145/kt40/th}{0.1}
\setval{case/ecp/rost61_m145/kt40/tlast}{10}
\setval{case/ecp/rost61_m145/kt40/tnonfock}{12}
\setval{case/ecp/rost61_m147/diis/E}{-1843.9411}
\setval{case/ecp/rost61_m147/diis/N}{27}
\setval{case/ecp/rost61_m147/diis/gn}{0.0}
\setval{case/ecp/rost61_m147/diis/nao}{1129}
\setval{case/ecp/rost61_m147/diis/status}{converged}
\setval{case/ecp/rost61_m147/diis/t}{450}
\setval{case/ecp/rost61_m147/diis/tfirst}{20}
\setval{case/ecp/rost61_m147/diis/tfock}{448}
\setval{case/ecp/rost61_m147/diis/th}{0.1}
\setval{case/ecp/rost61_m147/diis/tlast}{11}
\setval{case/ecp/rost61_m147/diis/tnonfock}{2}
\setval{case/ecp/rost61_m147/kt40/E}{-1843.9411}
\setval{case/ecp/rost61_m147/kt40/N}{20}
\setval{case/ecp/rost61_m147/kt40/Nn}{8}
\setval{case/ecp/rost61_m147/kt40/Nw}{12}
\setval{case/ecp/rost61_m147/kt40/gn}{0.0}
\setval{case/ecp/rost61_m147/kt40/gsw}{0.0}
\setval{case/ecp/rost61_m147/kt40/nao}{1129}
\setval{case/ecp/rost61_m147/kt40/status}{converged}
\setval{case/ecp/rost61_m147/kt40/t}{364}
\setval{case/ecp/rost61_m147/kt40/tfirst}{19}
\setval{case/ecp/rost61_m147/kt40/tfock}{347}
\setval{case/ecp/rost61_m147/kt40/th}{0.1}
\setval{case/ecp/rost61_m147/kt40/tlast}{12}
\setval{case/ecp/rost61_m147/kt40/tnonfock}{17}
\setval{case/ecp/rost61_m34/diis/E}{-5591.6525}
\setval{case/ecp/rost61_m34/diis/N}{20}
\setval{case/ecp/rost61_m34/diis/gn}{0.0}
\setval{case/ecp/rost61_m34/diis/nao}{506}
\setval{case/ecp/rost61_m34/diis/status}{converged}
\setval{case/ecp/rost61_m34/diis/t}{216}
\setval{case/ecp/rost61_m34/diis/tfirst}{11}
\setval{case/ecp/rost61_m34/diis/tfock}{215}
\setval{case/ecp/rost61_m34/diis/th}{0.1}
\setval{case/ecp/rost61_m34/diis/tlast}{10}
\setval{case/ecp/rost61_m34/diis/tnonfock}{1}
\setval{case/ecp/rost61_m34/kt40/E}{-5591.6525}
\setval{case/ecp/rost61_m34/kt40/N}{15}
\setval{case/ecp/rost61_m34/kt40/Nn}{8}
\setval{case/ecp/rost61_m34/kt40/Nw}{7}
\setval{case/ecp/rost61_m34/kt40/gn}{0.0}
\setval{case/ecp/rost61_m34/kt40/gsw}{0.0}
\setval{case/ecp/rost61_m34/kt40/nao}{506}
\setval{case/ecp/rost61_m34/kt40/status}{converged}
\setval{case/ecp/rost61_m34/kt40/t}{173}
\setval{case/ecp/rost61_m34/kt40/tfirst}{12}
\setval{case/ecp/rost61_m34/kt40/tfock}{166}
\setval{case/ecp/rost61_m34/kt40/th}{0.0}
\setval{case/ecp/rost61_m34/kt40/tlast}{11}
\setval{case/ecp/rost61_m34/kt40/tnonfock}{8}
\setval{case/ecp/rost61_m36/diis/E}{-1364.0226}
\setval{case/ecp/rost61_m36/diis/N}{23}
\setval{case/ecp/rost61_m36/diis/gn}{0.0}
\setval{case/ecp/rost61_m36/diis/nao}{484}
\setval{case/ecp/rost61_m36/diis/status}{converged}
\setval{case/ecp/rost61_m36/diis/t}{177}
\setval{case/ecp/rost61_m36/diis/tfirst}{8}
\setval{case/ecp/rost61_m36/diis/tfock}{177}
\setval{case/ecp/rost61_m36/diis/th}{0.0}
\setval{case/ecp/rost61_m36/diis/tlast}{7}
\setval{case/ecp/rost61_m36/diis/tnonfock}{1}
\setval{case/ecp/rost61_m36/kt40/E}{-1364.0226}
\setval{case/ecp/rost61_m36/kt40/N}{19}
\setval{case/ecp/rost61_m36/kt40/Nn}{9}
\setval{case/ecp/rost61_m36/kt40/Nw}{10}
\setval{case/ecp/rost61_m36/kt40/gn}{0.0}
\setval{case/ecp/rost61_m36/kt40/gsw}{0.0}
\setval{case/ecp/rost61_m36/kt40/nao}{484}
\setval{case/ecp/rost61_m36/kt40/status}{converged}
\setval{case/ecp/rost61_m36/kt40/t}{172}
\setval{case/ecp/rost61_m36/kt40/tfirst}{8}
\setval{case/ecp/rost61_m36/kt40/tfock}{153}
\setval{case/ecp/rost61_m36/kt40/th}{0.0}
\setval{case/ecp/rost61_m36/kt40/tlast}{8}
\setval{case/ecp/rost61_m36/kt40/tnonfock}{19}
\setval{case/ecp/rost61_m40/diis/E}{-640.7100}
\setval{case/ecp/rost61_m40/diis/N}{25}
\setval{case/ecp/rost61_m40/diis/gn}{0.0}
\setval{case/ecp/rost61_m40/diis/nao}{454}
\setval{case/ecp/rost61_m40/diis/status}{converged}
\setval{case/ecp/rost61_m40/diis/t}{95}
\setval{case/ecp/rost61_m40/diis/tfirst}{4}
\setval{case/ecp/rost61_m40/diis/tfock}{95}
\setval{case/ecp/rost61_m40/diis/th}{0.0}
\setval{case/ecp/rost61_m40/diis/tlast}{3}
\setval{case/ecp/rost61_m40/diis/tnonfock}{1}
\setval{case/ecp/rost61_m40/kt40/E}{-640.7100}
\setval{case/ecp/rost61_m40/kt40/N}{17}
\setval{case/ecp/rost61_m40/kt40/Nn}{9}
\setval{case/ecp/rost61_m40/kt40/Nw}{8}
\setval{case/ecp/rost61_m40/kt40/gn}{0.0}
\setval{case/ecp/rost61_m40/kt40/gsw}{0.0}
\setval{case/ecp/rost61_m40/kt40/nao}{454}
\setval{case/ecp/rost61_m40/kt40/status}{converged}
\setval{case/ecp/rost61_m40/kt40/t}{72}
\setval{case/ecp/rost61_m40/kt40/tfirst}{5}
\setval{case/ecp/rost61_m40/kt40/tfock}{67}
\setval{case/ecp/rost61_m40/kt40/th}{0.0}
\setval{case/ecp/rost61_m40/kt40/tlast}{4}
\setval{case/ecp/rost61_m40/kt40/tnonfock}{5}
\setval{case/ecp/rost61_m42/diis/E}{-1100.8760}
\setval{case/ecp/rost61_m42/diis/N}{24}
\setval{case/ecp/rost61_m42/diis/gn}{0.0}
\setval{case/ecp/rost61_m42/diis/nao}{491}
\setval{case/ecp/rost61_m42/diis/status}{converged}
\setval{case/ecp/rost61_m42/diis/t}{185}
\setval{case/ecp/rost61_m42/diis/tfirst}{8}
\setval{case/ecp/rost61_m42/diis/tfock}{185}
\setval{case/ecp/rost61_m42/diis/th}{0.1}
\setval{case/ecp/rost61_m42/diis/tlast}{7}
\setval{case/ecp/rost61_m42/diis/tnonfock}{1}
\setval{case/ecp/rost61_m42/kt40/E}{-1100.8760}
\setval{case/ecp/rost61_m42/kt40/N}{17}
\setval{case/ecp/rost61_m42/kt40/Nn}{9}
\setval{case/ecp/rost61_m42/kt40/Nw}{8}
\setval{case/ecp/rost61_m42/kt40/gn}{0.0}
\setval{case/ecp/rost61_m42/kt40/gsw}{0.0}
\setval{case/ecp/rost61_m42/kt40/nao}{491}
\setval{case/ecp/rost61_m42/kt40/status}{converged}
\setval{case/ecp/rost61_m42/kt40/t}{138}
\setval{case/ecp/rost61_m42/kt40/tfirst}{8}
\setval{case/ecp/rost61_m42/kt40/tfock}{132}
\setval{case/ecp/rost61_m42/kt40/th}{0.0}
\setval{case/ecp/rost61_m42/kt40/tlast}{7}
\setval{case/ecp/rost61_m42/kt40/tnonfock}{6}
\setval{case/ecp/rost61_m43/diis/E}{-1277.8724}
\setval{case/ecp/rost61_m43/diis/N}{29}
\setval{case/ecp/rost61_m43/diis/gn}{0.0}
\setval{case/ecp/rost61_m43/diis/nao}{928}
\setval{case/ecp/rost61_m43/diis/status}{converged}
\setval{case/ecp/rost61_m43/diis/t}{375}
\setval{case/ecp/rost61_m43/diis/tfirst}{14}
\setval{case/ecp/rost61_m43/diis/tfock}{374}
\setval{case/ecp/rost61_m43/diis/th}{0.1}
\setval{case/ecp/rost61_m43/diis/tlast}{10}
\setval{case/ecp/rost61_m43/diis/tnonfock}{1}
\setval{case/ecp/rost61_m43/kt40/E}{-1277.8724}
\setval{case/ecp/rost61_m43/kt40/N}{21}
\setval{case/ecp/rost61_m43/kt40/Nn}{9}
\setval{case/ecp/rost61_m43/kt40/Nw}{12}
\setval{case/ecp/rost61_m43/kt40/gn}{0.0}
\setval{case/ecp/rost61_m43/kt40/gsw}{0.0}
\setval{case/ecp/rost61_m43/kt40/nao}{928}
\setval{case/ecp/rost61_m43/kt40/status}{converged}
\setval{case/ecp/rost61_m43/kt40/t}{292}
\setval{case/ecp/rost61_m43/kt40/tfirst}{14}
\setval{case/ecp/rost61_m43/kt40/tfock}{281}
\setval{case/ecp/rost61_m43/kt40/th}{0.1}
\setval{case/ecp/rost61_m43/kt40/tlast}{10}
\setval{case/ecp/rost61_m43/kt40/tnonfock}{10}
\setval{case/ecp/rost61_m60/diis/E}{-2449.4523}
\setval{case/ecp/rost61_m60/diis/N}{31}
\setval{case/ecp/rost61_m60/diis/gn}{0.0}
\setval{case/ecp/rost61_m60/diis/nao}{1174}
\setval{case/ecp/rost61_m60/diis/status}{converged}
\setval{case/ecp/rost61_m60/diis/t}{533}
\setval{case/ecp/rost61_m60/diis/tfirst}{20}
\setval{case/ecp/rost61_m60/diis/tfock}{528}
\setval{case/ecp/rost61_m60/diis/th}{0.1}
\setval{case/ecp/rost61_m60/diis/tlast}{12}
\setval{case/ecp/rost61_m60/diis/tnonfock}{4}
\setval{case/ecp/rost61_m60/kt40/E}{-2449.4523}
\setval{case/ecp/rost61_m60/kt40/N}{22}
\setval{case/ecp/rost61_m60/kt40/Nn}{10}
\setval{case/ecp/rost61_m60/kt40/Nw}{12}
\setval{case/ecp/rost61_m60/kt40/gn}{0.0}
\setval{case/ecp/rost61_m60/kt40/gsw}{0.0}
\setval{case/ecp/rost61_m60/kt40/nao}{1174}
\setval{case/ecp/rost61_m60/kt40/status}{converged}
\setval{case/ecp/rost61_m60/kt40/t}{415}
\setval{case/ecp/rost61_m60/kt40/tfirst}{21}
\setval{case/ecp/rost61_m60/kt40/tfock}{402}
\setval{case/ecp/rost61_m60/kt40/th}{0.1}
\setval{case/ecp/rost61_m60/kt40/tlast}{13}
\setval{case/ecp/rost61_m60/kt40/tnonfock}{14}
\setval{case/ecp/rost61_m71/diis/E}{-1528.7334}
\setval{case/ecp/rost61_m71/diis/N}{22}
\setval{case/ecp/rost61_m71/diis/gn}{0.0}
\setval{case/ecp/rost61_m71/diis/nao}{588}
\setval{case/ecp/rost61_m71/diis/status}{converged}
\setval{case/ecp/rost61_m71/diis/t}{206}
\setval{case/ecp/rost61_m71/diis/tfirst}{11}
\setval{case/ecp/rost61_m71/diis/tfock}{205}
\setval{case/ecp/rost61_m71/diis/th}{0.1}
\setval{case/ecp/rost61_m71/diis/tlast}{8}
\setval{case/ecp/rost61_m71/diis/tnonfock}{1}
\setval{case/ecp/rost61_m71/kt40/E}{-1528.7334}
\setval{case/ecp/rost61_m71/kt40/N}{15}
\setval{case/ecp/rost61_m71/kt40/Nn}{8}
\setval{case/ecp/rost61_m71/kt40/Nw}{7}
\setval{case/ecp/rost61_m71/kt40/gn}{0.0}
\setval{case/ecp/rost61_m71/kt40/gsw}{0.0}
\setval{case/ecp/rost61_m71/kt40/nao}{588}
\setval{case/ecp/rost61_m71/kt40/status}{converged}
\setval{case/ecp/rost61_m71/kt40/t}{146}
\setval{case/ecp/rost61_m71/kt40/tfirst}{10}
\setval{case/ecp/rost61_m71/kt40/tfock}{139}
\setval{case/ecp/rost61_m71/kt40/th}{0.0}
\setval{case/ecp/rost61_m71/kt40/tlast}{8}
\setval{case/ecp/rost61_m71/kt40/tnonfock}{6}
\setval{case/ecp/rost61_m84/diis/E}{-2244.1241}
\setval{case/ecp/rost61_m84/diis/N}{44}
\setval{case/ecp/rost61_m84/diis/gn}{0.0}
\setval{case/ecp/rost61_m84/diis/nao}{984}
\setval{case/ecp/rost61_m84/diis/status}{converged}
\setval{case/ecp/rost61_m84/diis/t}{594}
\setval{case/ecp/rost61_m84/diis/tfirst}{15}
\setval{case/ecp/rost61_m84/diis/tfock}{592}
\setval{case/ecp/rost61_m84/diis/th}{0.2}
\setval{case/ecp/rost61_m84/diis/tlast}{12}
\setval{case/ecp/rost61_m84/diis/tnonfock}{2}
\setval{case/ecp/rost61_m84/kt40/E}{-2244.1241}
\setval{case/ecp/rost61_m84/kt40/N}{29}
\setval{case/ecp/rost61_m84/kt40/Nn}{11}
\setval{case/ecp/rost61_m84/kt40/Nw}{18}
\setval{case/ecp/rost61_m84/kt40/gn}{0.0}
\setval{case/ecp/rost61_m84/kt40/gsw}{0.0}
\setval{case/ecp/rost61_m84/kt40/nao}{984}
\setval{case/ecp/rost61_m84/kt40/status}{converged}
\setval{case/ecp/rost61_m84/kt40/t}{430}
\setval{case/ecp/rost61_m84/kt40/tfirst}{15}
\setval{case/ecp/rost61_m84/kt40/tfock}{419}
\setval{case/ecp/rost61_m84/kt40/th}{0.1}
\setval{case/ecp/rost61_m84/kt40/tlast}{11}
\setval{case/ecp/rost61_m84/kt40/tnonfock}{11}
\setval{case/ecp/s30l_15_di/diis/E}{-3690.5041}
\setval{case/ecp/s30l_15_di/diis/N}{28}
\setval{case/ecp/s30l_15_di/diis/gn}{0.0}
\setval{case/ecp/s30l_15_di/diis/nao}{1746}
\setval{case/ecp/s30l_15_di/diis/status}{converged}
\setval{case/ecp/s30l_15_di/diis/t}{681}
\setval{case/ecp/s30l_15_di/diis/tfirst}{30}
\setval{case/ecp/s30l_15_di/diis/tfock}{679}
\setval{case/ecp/s30l_15_di/diis/th}{0.2}
\setval{case/ecp/s30l_15_di/diis/tlast}{13}
\setval{case/ecp/s30l_15_di/diis/tnonfock}{3}
\setval{case/ecp/s30l_15_di/kt40/E}{-3690.5041}
\setval{case/ecp/s30l_15_di/kt40/N}{24}
\setval{case/ecp/s30l_15_di/kt40/Nn}{8}
\setval{case/ecp/s30l_15_di/kt40/Nw}{16}
\setval{case/ecp/s30l_15_di/kt40/gn}{0.0}
\setval{case/ecp/s30l_15_di/kt40/gsw}{0.0}
\setval{case/ecp/s30l_15_di/kt40/nao}{1746}
\setval{case/ecp/s30l_15_di/kt40/status}{converged}
\setval{case/ecp/s30l_15_di/kt40/t}{626}
\setval{case/ecp/s30l_15_di/kt40/tfirst}{30}
\setval{case/ecp/s30l_15_di/kt40/tfock}{610}
\setval{case/ecp/s30l_15_di/kt40/th}{0.2}
\setval{case/ecp/s30l_15_di/kt40/tlast}{13}
\setval{case/ecp/s30l_15_di/kt40/tnonfock}{17}
\setval{case/ecp/s30l_16_di/diis/E}{-3860.0687}
\setval{case/ecp/s30l_16_di/diis/N}{26}
\setval{case/ecp/s30l_16_di/diis/gn}{0.0}
\setval{case/ecp/s30l_16_di/diis/nao}{1876}
\setval{case/ecp/s30l_16_di/diis/status}{converged}
\setval{case/ecp/s30l_16_di/diis/t}{786}
\setval{case/ecp/s30l_16_di/diis/tfirst}{37}
\setval{case/ecp/s30l_16_di/diis/tfock}{780}
\setval{case/ecp/s30l_16_di/diis/th}{0.2}
\setval{case/ecp/s30l_16_di/diis/tlast}{15}
\setval{case/ecp/s30l_16_di/diis/tnonfock}{5}
\setval{case/ecp/s30l_16_di/kt40/E}{-3860.0687}
\setval{case/ecp/s30l_16_di/kt40/N}{21}
\setval{case/ecp/s30l_16_di/kt40/Nn}{7}
\setval{case/ecp/s30l_16_di/kt40/Nw}{14}
\setval{case/ecp/s30l_16_di/kt40/gn}{0.0}
\setval{case/ecp/s30l_16_di/kt40/gsw}{0.0}
\setval{case/ecp/s30l_16_di/kt40/nao}{1876}
\setval{case/ecp/s30l_16_di/kt40/status}{converged}
\setval{case/ecp/s30l_16_di/kt40/t}{706}
\setval{case/ecp/s30l_16_di/kt40/tfirst}{38}
\setval{case/ecp/s30l_16_di/kt40/tfock}{681}
\setval{case/ecp/s30l_16_di/kt40/th}{0.2}
\setval{case/ecp/s30l_16_di/kt40/tlast}{17}
\setval{case/ecp/s30l_16_di/kt40/tnonfock}{25}
\setval{case/local/cell1/diis/E}{-15232.5993}
\setval{case/local/cell1/diis/N}{22}
\setval{case/local/cell1/diis/gn}{0.0}
\setval{case/local/cell1/diis/nao}{13860}
\setval{case/local/cell1/diis/status}{converged}
\setval{case/local/cell1/diis/t}{40593}
\setval{case/local/cell1/diis/tfirst}{3337}
\setval{case/local/cell1/diis/tfock}{40402}
\setval{case/local/cell1/diis/th}{11.3}
\setval{case/local/cell1/diis/tlast}{787}
\setval{case/local/cell1/diis/tnonfock}{191}
\setval{case/local/cell1/kt40/E}{-15232.5993}
\setval{case/local/cell1/kt40/N}{14}
\setval{case/local/cell1/kt40/Nn}{6}
\setval{case/local/cell1/kt40/Nw}{8}
\setval{case/local/cell1/kt40/gn}{0.0}
\setval{case/local/cell1/kt40/gsw}{0.0}
\setval{case/local/cell1/kt40/nao}{13860}
\setval{case/local/cell1/kt40/status}{converged}
\setval{case/local/cell1/kt40/t}{34126}
\setval{case/local/cell1/kt40/tfirst}{3337}
\setval{case/local/cell1/kt40/tfock}{32420}
\setval{case/local/cell1/kt40/th}{9.5}
\setval{case/local/cell1/kt40/tlast}{806}
\setval{case/local/cell1/kt40/tnonfock}{1705}
\setval{case/local/mn12/kt40/E}{-18465.9127}
\setval{case/local/mn12/kt40/N}{72}
\setval{case/local/mn12/kt40/Nn}{13}
\setval{case/local/mn12/kt40/Nw}{59}
\setval{case/local/mn12/kt40/gn}{0.0}
\setval{case/local/mn12/kt40/gsw}{0.0}
\setval{case/local/mn12/kt40/nao}{3562}
\setval{case/local/mn12/kt40/status}{converged}
\setval{case/local/mn12/kt40/t}{18529}
\setval{case/local/mn12/kt40/tfirst}{250}
\setval{case/local/mn12/kt40/tfock}{18343}
\setval{case/local/mn12/kt40/th}{5.1}
\setval{case/local/mn12/kt40/tlast}{64}
\setval{case/local/mn12/kt40/tnonfock}{186}
\setval{case/qzvp/gmt_amino20x4_asp_xau/diis/E}{-683.9841}
\setval{case/qzvp/gmt_amino20x4_asp_xau/diis/N}{18}
\setval{case/qzvp/gmt_amino20x4_asp_xau/diis/gn}{0.0}
\setval{case/qzvp/gmt_amino20x4_asp_xau/diis/nao}{1101}
\setval{case/qzvp/gmt_amino20x4_asp_xau/diis/status}{converged}
\setval{case/qzvp/gmt_amino20x4_asp_xau/diis/t}{297}
\setval{case/qzvp/gmt_amino20x4_asp_xau/diis/tfirst}{21}
\setval{case/qzvp/gmt_amino20x4_asp_xau/diis/tfock}{296}
\setval{case/qzvp/gmt_amino20x4_asp_xau/diis/th}{0.1}
\setval{case/qzvp/gmt_amino20x4_asp_xau/diis/tlast}{11}
\setval{case/qzvp/gmt_amino20x4_asp_xau/diis/tnonfock}{1}
\setval{case/qzvp/gmt_amino20x4_asp_xau/kt15/E}{-683.9841}
\setval{case/qzvp/gmt_amino20x4_asp_xau/kt15/N}{13}
\setval{case/qzvp/gmt_amino20x4_asp_xau/kt15/Nn}{6}
\setval{case/qzvp/gmt_amino20x4_asp_xau/kt15/Nw}{7}
\setval{case/qzvp/gmt_amino20x4_asp_xau/kt15/gn}{0.0}
\setval{case/qzvp/gmt_amino20x4_asp_xau/kt15/gsw}{0.0}
\setval{case/qzvp/gmt_amino20x4_asp_xau/kt15/nao}{1101}
\setval{case/qzvp/gmt_amino20x4_asp_xau/kt15/status}{converged}
\setval{case/qzvp/gmt_amino20x4_asp_xau/kt15/t}{233}
\setval{case/qzvp/gmt_amino20x4_asp_xau/kt15/tfirst}{20}
\setval{case/qzvp/gmt_amino20x4_asp_xau/kt15/tfock}{230}
\setval{case/qzvp/gmt_amino20x4_asp_xau/kt15/th}{0.1}
\setval{case/qzvp/gmt_amino20x4_asp_xau/kt15/tlast}{13}
\setval{case/qzvp/gmt_amino20x4_asp_xau/kt15/tnonfock}{3}
\setval{case/qzvp/gmt_amino20x4_asp_xau/kt40/E}{-683.9841}
\setval{case/qzvp/gmt_amino20x4_asp_xau/kt40/N}{13}
\setval{case/qzvp/gmt_amino20x4_asp_xau/kt40/Nn}{6}
\setval{case/qzvp/gmt_amino20x4_asp_xau/kt40/Nw}{7}
\setval{case/qzvp/gmt_amino20x4_asp_xau/kt40/gn}{0.0}
\setval{case/qzvp/gmt_amino20x4_asp_xau/kt40/gsw}{0.0}
\setval{case/qzvp/gmt_amino20x4_asp_xau/kt40/nao}{1101}
\setval{case/qzvp/gmt_amino20x4_asp_xau/kt40/status}{converged}
\setval{case/qzvp/gmt_amino20x4_asp_xau/kt40/t}{240}
\setval{case/qzvp/gmt_amino20x4_asp_xau/kt40/tfirst}{20}
\setval{case/qzvp/gmt_amino20x4_asp_xau/kt40/tfock}{231}
\setval{case/qzvp/gmt_amino20x4_asp_xau/kt40/th}{0.1}
\setval{case/qzvp/gmt_amino20x4_asp_xau/kt40/tlast}{14}
\setval{case/qzvp/gmt_amino20x4_asp_xau/kt40/tnonfock}{9}
\setval{case/qzvp/gmt_amino20x4_asp_xau/kt8/E}{-683.9841}
\setval{case/qzvp/gmt_amino20x4_asp_xau/kt8/N}{13}
\setval{case/qzvp/gmt_amino20x4_asp_xau/kt8/Nn}{6}
\setval{case/qzvp/gmt_amino20x4_asp_xau/kt8/Nw}{7}
\setval{case/qzvp/gmt_amino20x4_asp_xau/kt8/gn}{0.0}
\setval{case/qzvp/gmt_amino20x4_asp_xau/kt8/gsw}{0.0}
\setval{case/qzvp/gmt_amino20x4_asp_xau/kt8/nao}{1101}
\setval{case/qzvp/gmt_amino20x4_asp_xau/kt8/status}{converged}
\setval{case/qzvp/gmt_amino20x4_asp_xau/kt8/t}{234}
\setval{case/qzvp/gmt_amino20x4_asp_xau/kt8/tfirst}{20}
\setval{case/qzvp/gmt_amino20x4_asp_xau/kt8/tfock}{231}
\setval{case/qzvp/gmt_amino20x4_asp_xau/kt8/th}{0.1}
\setval{case/qzvp/gmt_amino20x4_asp_xau/kt8/tlast}{13}
\setval{case/qzvp/gmt_amino20x4_asp_xau/kt8/tnonfock}{3}
\setval{case/qzvp/gmt_dc13_c20bowl/diis/E}{-760.8969}
\setval{case/qzvp/gmt_dc13_c20bowl/diis/N}{15}
\setval{case/qzvp/gmt_dc13_c20bowl/diis/gn}{0.0}
\setval{case/qzvp/gmt_dc13_c20bowl/diis/nao}{1140}
\setval{case/qzvp/gmt_dc13_c20bowl/diis/status}{converged}
\setval{case/qzvp/gmt_dc13_c20bowl/diis/t}{408}
\setval{case/qzvp/gmt_dc13_c20bowl/diis/tfirst}{33}
\setval{case/qzvp/gmt_dc13_c20bowl/diis/tfock}{407}
\setval{case/qzvp/gmt_dc13_c20bowl/diis/th}{0.1}
\setval{case/qzvp/gmt_dc13_c20bowl/diis/tlast}{19}
\setval{case/qzvp/gmt_dc13_c20bowl/diis/tnonfock}{1}
\setval{case/qzvp/gmt_dc13_c20bowl/kt15/E}{-760.8969}
\setval{case/qzvp/gmt_dc13_c20bowl/kt15/N}{12}
\setval{case/qzvp/gmt_dc13_c20bowl/kt15/Nn}{6}
\setval{case/qzvp/gmt_dc13_c20bowl/kt15/Nw}{6}
\setval{case/qzvp/gmt_dc13_c20bowl/kt15/gn}{0.0}
\setval{case/qzvp/gmt_dc13_c20bowl/kt15/gsw}{0.0}
\setval{case/qzvp/gmt_dc13_c20bowl/kt15/nao}{1140}
\setval{case/qzvp/gmt_dc13_c20bowl/kt15/status}{converged}
\setval{case/qzvp/gmt_dc13_c20bowl/kt15/t}{351}
\setval{case/qzvp/gmt_dc13_c20bowl/kt15/tfirst}{33}
\setval{case/qzvp/gmt_dc13_c20bowl/kt15/tfock}{349}
\setval{case/qzvp/gmt_dc13_c20bowl/kt15/th}{0.1}
\setval{case/qzvp/gmt_dc13_c20bowl/kt15/tlast}{20}
\setval{case/qzvp/gmt_dc13_c20bowl/kt15/tnonfock}{3}
\setval{case/qzvp/gmt_dc13_c20bowl/kt40/E}{-760.8969}
\setval{case/qzvp/gmt_dc13_c20bowl/kt40/N}{12}
\setval{case/qzvp/gmt_dc13_c20bowl/kt40/Nn}{6}
\setval{case/qzvp/gmt_dc13_c20bowl/kt40/Nw}{6}
\setval{case/qzvp/gmt_dc13_c20bowl/kt40/gn}{0.0}
\setval{case/qzvp/gmt_dc13_c20bowl/kt40/gsw}{0.0}
\setval{case/qzvp/gmt_dc13_c20bowl/kt40/nao}{1140}
\setval{case/qzvp/gmt_dc13_c20bowl/kt40/status}{converged}
\setval{case/qzvp/gmt_dc13_c20bowl/kt40/t}{358}
\setval{case/qzvp/gmt_dc13_c20bowl/kt40/tfirst}{34}
\setval{case/qzvp/gmt_dc13_c20bowl/kt40/tfock}{352}
\setval{case/qzvp/gmt_dc13_c20bowl/kt40/th}{0.1}
\setval{case/qzvp/gmt_dc13_c20bowl/kt40/tlast}{21}
\setval{case/qzvp/gmt_dc13_c20bowl/kt40/tnonfock}{7}
\setval{case/qzvp/gmt_dc13_c20bowl/kt8/E}{-760.8969}
\setval{case/qzvp/gmt_dc13_c20bowl/kt8/N}{12}
\setval{case/qzvp/gmt_dc13_c20bowl/kt8/Nn}{6}
\setval{case/qzvp/gmt_dc13_c20bowl/kt8/Nw}{6}
\setval{case/qzvp/gmt_dc13_c20bowl/kt8/gn}{0.0}
\setval{case/qzvp/gmt_dc13_c20bowl/kt8/gsw}{0.0}
\setval{case/qzvp/gmt_dc13_c20bowl/kt8/nao}{1140}
\setval{case/qzvp/gmt_dc13_c20bowl/kt8/status}{converged}
\setval{case/qzvp/gmt_dc13_c20bowl/kt8/t}{352}
\setval{case/qzvp/gmt_dc13_c20bowl/kt8/tfirst}{33}
\setval{case/qzvp/gmt_dc13_c20bowl/kt8/tfock}{349}
\setval{case/qzvp/gmt_dc13_c20bowl/kt8/th}{0.1}
\setval{case/qzvp/gmt_dc13_c20bowl/kt8/tlast}{20}
\setval{case/qzvp/gmt_dc13_c20bowl/kt8/tnonfock}{3}
\setval{case/qzvp/gmt_dc13_omcb/diis/E}{-471.3237}
\setval{case/qzvp/gmt_dc13_omcb/diis/N}{12}
\setval{case/qzvp/gmt_dc13_omcb/diis/gn}{0.0}
\setval{case/qzvp/gmt_dc13_omcb/diis/nao}{1404}
\setval{case/qzvp/gmt_dc13_omcb/diis/status}{converged}
\setval{case/qzvp/gmt_dc13_omcb/diis/t}{427}
\setval{case/qzvp/gmt_dc13_omcb/diis/tfirst}{43}
\setval{case/qzvp/gmt_dc13_omcb/diis/tfock}{426}
\setval{case/qzvp/gmt_dc13_omcb/diis/th}{0.1}
\setval{case/qzvp/gmt_dc13_omcb/diis/tlast}{22}
\setval{case/qzvp/gmt_dc13_omcb/diis/tnonfock}{1}
\setval{case/qzvp/gmt_dc13_omcb/kt15/E}{-471.3237}
\setval{case/qzvp/gmt_dc13_omcb/kt15/N}{11}
\setval{case/qzvp/gmt_dc13_omcb/kt15/Nn}{5}
\setval{case/qzvp/gmt_dc13_omcb/kt15/Nw}{6}
\setval{case/qzvp/gmt_dc13_omcb/kt15/gn}{0.0}
\setval{case/qzvp/gmt_dc13_omcb/kt15/gsw}{0.0}
\setval{case/qzvp/gmt_dc13_omcb/kt15/nao}{1404}
\setval{case/qzvp/gmt_dc13_omcb/kt15/status}{converged}
\setval{case/qzvp/gmt_dc13_omcb/kt15/t}{410}
\setval{case/qzvp/gmt_dc13_omcb/kt15/tfirst}{43}
\setval{case/qzvp/gmt_dc13_omcb/kt15/tfock}{407}
\setval{case/qzvp/gmt_dc13_omcb/kt15/th}{0.1}
\setval{case/qzvp/gmt_dc13_omcb/kt15/tlast}{25}
\setval{case/qzvp/gmt_dc13_omcb/kt15/tnonfock}{3}
\setval{case/qzvp/gmt_dc13_omcb/kt40/E}{-471.3237}
\setval{case/qzvp/gmt_dc13_omcb/kt40/N}{11}
\setval{case/qzvp/gmt_dc13_omcb/kt40/Nn}{5}
\setval{case/qzvp/gmt_dc13_omcb/kt40/Nw}{6}
\setval{case/qzvp/gmt_dc13_omcb/kt40/gn}{0.0}
\setval{case/qzvp/gmt_dc13_omcb/kt40/gsw}{0.0}
\setval{case/qzvp/gmt_dc13_omcb/kt40/nao}{1404}
\setval{case/qzvp/gmt_dc13_omcb/kt40/status}{converged}
\setval{case/qzvp/gmt_dc13_omcb/kt40/t}{414}
\setval{case/qzvp/gmt_dc13_omcb/kt40/tfirst}{44}
\setval{case/qzvp/gmt_dc13_omcb/kt40/tfock}{408}
\setval{case/qzvp/gmt_dc13_omcb/kt40/th}{0.1}
\setval{case/qzvp/gmt_dc13_omcb/kt40/tlast}{25}
\setval{case/qzvp/gmt_dc13_omcb/kt40/tnonfock}{6}
\setval{case/qzvp/gmt_dc13_omcb/kt8/E}{-471.3237}
\setval{case/qzvp/gmt_dc13_omcb/kt8/N}{11}
\setval{case/qzvp/gmt_dc13_omcb/kt8/Nn}{5}
\setval{case/qzvp/gmt_dc13_omcb/kt8/Nw}{6}
\setval{case/qzvp/gmt_dc13_omcb/kt8/gn}{0.0}
\setval{case/qzvp/gmt_dc13_omcb/kt8/gsw}{0.0}
\setval{case/qzvp/gmt_dc13_omcb/kt8/nao}{1404}
\setval{case/qzvp/gmt_dc13_omcb/kt8/status}{converged}
\setval{case/qzvp/gmt_dc13_omcb/kt8/t}{409}
\setval{case/qzvp/gmt_dc13_omcb/kt8/tfirst}{44}
\setval{case/qzvp/gmt_dc13_omcb/kt8/tfock}{406}
\setval{case/qzvp/gmt_dc13_omcb/kt8/th}{0.1}
\setval{case/qzvp/gmt_dc13_omcb/kt8/tlast}{24}
\setval{case/qzvp/gmt_dc13_omcb/kt8/tnonfock}{3}
\setval{case/qzvp/gmt_g2rc_88/diis/E}{-155.8456}
\setval{case/qzvp/gmt_g2rc_88/diis/N}{11}
\setval{case/qzvp/gmt_g2rc_88/diis/gn}{0.0}
\setval{case/qzvp/gmt_g2rc_88/diis/nao}{408}
\setval{case/qzvp/gmt_g2rc_88/diis/status}{converged}
\setval{case/qzvp/gmt_g2rc_88/diis/t}{58}
\setval{case/qzvp/gmt_g2rc_88/diis/tfirst}{5}
\setval{case/qzvp/gmt_g2rc_88/diis/tfock}{57}
\setval{case/qzvp/gmt_g2rc_88/diis/th}{0.0}
\setval{case/qzvp/gmt_g2rc_88/diis/tlast}{5}
\setval{case/qzvp/gmt_g2rc_88/diis/tnonfock}{0}
\setval{case/qzvp/gmt_g2rc_88/kt15/E}{-155.8456}
\setval{case/qzvp/gmt_g2rc_88/kt15/N}{10}
\setval{case/qzvp/gmt_g2rc_88/kt15/Nn}{6}
\setval{case/qzvp/gmt_g2rc_88/kt15/Nw}{4}
\setval{case/qzvp/gmt_g2rc_88/kt15/gn}{0.0}
\setval{case/qzvp/gmt_g2rc_88/kt15/gsw}{0.0}
\setval{case/qzvp/gmt_g2rc_88/kt15/nao}{408}
\setval{case/qzvp/gmt_g2rc_88/kt15/status}{converged}
\setval{case/qzvp/gmt_g2rc_88/kt15/t}{55}
\setval{case/qzvp/gmt_g2rc_88/kt15/tfirst}{5}
\setval{case/qzvp/gmt_g2rc_88/kt15/tfock}{53}
\setval{case/qzvp/gmt_g2rc_88/kt15/th}{0.0}
\setval{case/qzvp/gmt_g2rc_88/kt15/tlast}{5}
\setval{case/qzvp/gmt_g2rc_88/kt15/tnonfock}{2}
\setval{case/qzvp/gmt_g2rc_88/kt40/E}{-155.8456}
\setval{case/qzvp/gmt_g2rc_88/kt40/N}{10}
\setval{case/qzvp/gmt_g2rc_88/kt40/Nn}{6}
\setval{case/qzvp/gmt_g2rc_88/kt40/Nw}{4}
\setval{case/qzvp/gmt_g2rc_88/kt40/gn}{0.0}
\setval{case/qzvp/gmt_g2rc_88/kt40/gsw}{0.0}
\setval{case/qzvp/gmt_g2rc_88/kt40/nao}{408}
\setval{case/qzvp/gmt_g2rc_88/kt40/status}{converged}
\setval{case/qzvp/gmt_g2rc_88/kt40/t}{59}
\setval{case/qzvp/gmt_g2rc_88/kt40/tfirst}{5}
\setval{case/qzvp/gmt_g2rc_88/kt40/tfock}{54}
\setval{case/qzvp/gmt_g2rc_88/kt40/th}{0.0}
\setval{case/qzvp/gmt_g2rc_88/kt40/tlast}{5}
\setval{case/qzvp/gmt_g2rc_88/kt40/tnonfock}{5}
\setval{case/qzvp/gmt_g2rc_88/kt8/E}{-155.8456}
\setval{case/qzvp/gmt_g2rc_88/kt8/N}{10}
\setval{case/qzvp/gmt_g2rc_88/kt8/Nn}{6}
\setval{case/qzvp/gmt_g2rc_88/kt8/Nw}{4}
\setval{case/qzvp/gmt_g2rc_88/kt8/gn}{0.0}
\setval{case/qzvp/gmt_g2rc_88/kt8/gsw}{0.0}
\setval{case/qzvp/gmt_g2rc_88/kt8/nao}{408}
\setval{case/qzvp/gmt_g2rc_88/kt8/status}{converged}
\setval{case/qzvp/gmt_g2rc_88/kt8/t}{55}
\setval{case/qzvp/gmt_g2rc_88/kt8/tfirst}{5}
\setval{case/qzvp/gmt_g2rc_88/kt8/tfock}{53}
\setval{case/qzvp/gmt_g2rc_88/kt8/th}{0.0}
\setval{case/qzvp/gmt_g2rc_88/kt8/tlast}{5}
\setval{case/qzvp/gmt_g2rc_88/kt8/tnonfock}{2}
\setval{case/qzvp/gmt_idisp_pc22/diis/E}{-618.8029}
\setval{case/qzvp/gmt_idisp_pc22/diis/N}{13}
\setval{case/qzvp/gmt_idisp_pc22/diis/gn}{0.0}
\setval{case/qzvp/gmt_idisp_pc22/diis/nao}{1392}
\setval{case/qzvp/gmt_idisp_pc22/diis/status}{converged}
\setval{case/qzvp/gmt_idisp_pc22/diis/t}{493}
\setval{case/qzvp/gmt_idisp_pc22/diis/tfirst}{46}
\setval{case/qzvp/gmt_idisp_pc22/diis/tfock}{492}
\setval{case/qzvp/gmt_idisp_pc22/diis/th}{0.1}
\setval{case/qzvp/gmt_idisp_pc22/diis/tlast}{23}
\setval{case/qzvp/gmt_idisp_pc22/diis/tnonfock}{1}
\setval{case/qzvp/gmt_idisp_pc22/kt15/E}{-618.8029}
\setval{case/qzvp/gmt_idisp_pc22/kt15/N}{11}
\setval{case/qzvp/gmt_idisp_pc22/kt15/Nn}{5}
\setval{case/qzvp/gmt_idisp_pc22/kt15/Nw}{6}
\setval{case/qzvp/gmt_idisp_pc22/kt15/gn}{0.0}
\setval{case/qzvp/gmt_idisp_pc22/kt15/gsw}{0.0}
\setval{case/qzvp/gmt_idisp_pc22/kt15/nao}{1392}
\setval{case/qzvp/gmt_idisp_pc22/kt15/status}{converged}
\setval{case/qzvp/gmt_idisp_pc22/kt15/t}{448}
\setval{case/qzvp/gmt_idisp_pc22/kt15/tfirst}{47}
\setval{case/qzvp/gmt_idisp_pc22/kt15/tfock}{445}
\setval{case/qzvp/gmt_idisp_pc22/kt15/th}{0.1}
\setval{case/qzvp/gmt_idisp_pc22/kt15/tlast}{27}
\setval{case/qzvp/gmt_idisp_pc22/kt15/tnonfock}{3}
\setval{case/qzvp/gmt_idisp_pc22/kt40/E}{-618.8029}
\setval{case/qzvp/gmt_idisp_pc22/kt40/N}{11}
\setval{case/qzvp/gmt_idisp_pc22/kt40/Nn}{5}
\setval{case/qzvp/gmt_idisp_pc22/kt40/Nw}{6}
\setval{case/qzvp/gmt_idisp_pc22/kt40/gn}{0.0}
\setval{case/qzvp/gmt_idisp_pc22/kt40/gsw}{0.0}
\setval{case/qzvp/gmt_idisp_pc22/kt40/nao}{1392}
\setval{case/qzvp/gmt_idisp_pc22/kt40/status}{converged}
\setval{case/qzvp/gmt_idisp_pc22/kt40/t}{451}
\setval{case/qzvp/gmt_idisp_pc22/kt40/tfirst}{47}
\setval{case/qzvp/gmt_idisp_pc22/kt40/tfock}{445}
\setval{case/qzvp/gmt_idisp_pc22/kt40/th}{0.1}
\setval{case/qzvp/gmt_idisp_pc22/kt40/tlast}{27}
\setval{case/qzvp/gmt_idisp_pc22/kt40/tnonfock}{6}
\setval{case/qzvp/gmt_idisp_pc22/kt8/E}{-618.8029}
\setval{case/qzvp/gmt_idisp_pc22/kt8/N}{11}
\setval{case/qzvp/gmt_idisp_pc22/kt8/Nn}{5}
\setval{case/qzvp/gmt_idisp_pc22/kt8/Nw}{6}
\setval{case/qzvp/gmt_idisp_pc22/kt8/gn}{0.0}
\setval{case/qzvp/gmt_idisp_pc22/kt8/gsw}{0.0}
\setval{case/qzvp/gmt_idisp_pc22/kt8/nao}{1392}
\setval{case/qzvp/gmt_idisp_pc22/kt8/status}{converged}
\setval{case/qzvp/gmt_idisp_pc22/kt8/t}{448}
\setval{case/qzvp/gmt_idisp_pc22/kt8/tfirst}{47}
\setval{case/qzvp/gmt_idisp_pc22/kt8/tfock}{446}
\setval{case/qzvp/gmt_idisp_pc22/kt8/th}{0.1}
\setval{case/qzvp/gmt_idisp_pc22/kt8/tlast}{27}
\setval{case/qzvp/gmt_idisp_pc22/kt8/tnonfock}{3}
\setval{case/qzvp/gmt_rse43_e42/diis/E}{-284.2571}
\setval{case/qzvp/gmt_rse43_e42/diis/N}{14}
\setval{case/qzvp/gmt_rse43_e42/diis/gn}{0.0}
\setval{case/qzvp/gmt_rse43_e42/diis/nao}{435}
\setval{case/qzvp/gmt_rse43_e42/diis/status}{converged}
\setval{case/qzvp/gmt_rse43_e42/diis/t}{79}
\setval{case/qzvp/gmt_rse43_e42/diis/tfirst}{6}
\setval{case/qzvp/gmt_rse43_e42/diis/tfock}{79}
\setval{case/qzvp/gmt_rse43_e42/diis/th}{0.0}
\setval{case/qzvp/gmt_rse43_e42/diis/tlast}{5}
\setval{case/qzvp/gmt_rse43_e42/diis/tnonfock}{0}
\setval{case/qzvp/gmt_rse43_e42/kt15/E}{-284.2571}
\setval{case/qzvp/gmt_rse43_e42/kt15/N}{12}
\setval{case/qzvp/gmt_rse43_e42/kt15/Nn}{6}
\setval{case/qzvp/gmt_rse43_e42/kt15/Nw}{6}
\setval{case/qzvp/gmt_rse43_e42/kt15/gn}{0.0}
\setval{case/qzvp/gmt_rse43_e42/kt15/gsw}{0.0}
\setval{case/qzvp/gmt_rse43_e42/kt15/nao}{435}
\setval{case/qzvp/gmt_rse43_e42/kt15/status}{converged}
\setval{case/qzvp/gmt_rse43_e42/kt15/t}{70}
\setval{case/qzvp/gmt_rse43_e42/kt15/tfirst}{6}
\setval{case/qzvp/gmt_rse43_e42/kt15/tfock}{68}
\setval{case/qzvp/gmt_rse43_e42/kt15/th}{0.0}
\setval{case/qzvp/gmt_rse43_e42/kt15/tlast}{5}
\setval{case/qzvp/gmt_rse43_e42/kt15/tnonfock}{2}
\setval{case/qzvp/gmt_rse43_e42/kt40/E}{-284.2571}
\setval{case/qzvp/gmt_rse43_e42/kt40/N}{13}
\setval{case/qzvp/gmt_rse43_e42/kt40/Nn}{7}
\setval{case/qzvp/gmt_rse43_e42/kt40/Nw}{6}
\setval{case/qzvp/gmt_rse43_e42/kt40/gn}{0.0}
\setval{case/qzvp/gmt_rse43_e42/kt40/gsw}{0.0}
\setval{case/qzvp/gmt_rse43_e42/kt40/nao}{435}
\setval{case/qzvp/gmt_rse43_e42/kt40/status}{converged}
\setval{case/qzvp/gmt_rse43_e42/kt40/t}{83}
\setval{case/qzvp/gmt_rse43_e42/kt40/tfirst}{6}
\setval{case/qzvp/gmt_rse43_e42/kt40/tfock}{73}
\setval{case/qzvp/gmt_rse43_e42/kt40/th}{0.0}
\setval{case/qzvp/gmt_rse43_e42/kt40/tlast}{5}
\setval{case/qzvp/gmt_rse43_e42/kt40/tnonfock}{10}
\setval{case/qzvp/gmt_rse43_e42/kt8/E}{-284.2571}
\setval{case/qzvp/gmt_rse43_e42/kt8/N}{12}
\setval{case/qzvp/gmt_rse43_e42/kt8/Nn}{6}
\setval{case/qzvp/gmt_rse43_e42/kt8/Nw}{6}
\setval{case/qzvp/gmt_rse43_e42/kt8/gn}{0.0}
\setval{case/qzvp/gmt_rse43_e42/kt8/gsw}{0.0}
\setval{case/qzvp/gmt_rse43_e42/kt8/nao}{435}
\setval{case/qzvp/gmt_rse43_e42/kt8/status}{converged}
\setval{case/qzvp/gmt_rse43_e42/kt8/t}{69}
\setval{case/qzvp/gmt_rse43_e42/kt8/tfirst}{6}
\setval{case/qzvp/gmt_rse43_e42/kt8/tfock}{67}
\setval{case/qzvp/gmt_rse43_e42/kt8/th}{0.0}
\setval{case/qzvp/gmt_rse43_e42/kt8/tlast}{5}
\setval{case/qzvp/gmt_rse43_e42/kt8/tnonfock}{2}
\setval{case/qzvp/gmt_rse43_p19/diis/E}{-156.4139}
\setval{case/qzvp/gmt_rse43_p19/diis/N}{14}
\setval{case/qzvp/gmt_rse43_p19/diis/gn}{0.0}
\setval{case/qzvp/gmt_rse43_p19/diis/nao}{438}
\setval{case/qzvp/gmt_rse43_p19/diis/status}{converged}
\setval{case/qzvp/gmt_rse43_p19/diis/t}{82}
\setval{case/qzvp/gmt_rse43_p19/diis/tfirst}{6}
\setval{case/qzvp/gmt_rse43_p19/diis/tfock}{82}
\setval{case/qzvp/gmt_rse43_p19/diis/th}{0.0}
\setval{case/qzvp/gmt_rse43_p19/diis/tlast}{6}
\setval{case/qzvp/gmt_rse43_p19/diis/tnonfock}{0}
\setval{case/qzvp/gmt_rse43_p19/kt15/E}{-156.4139}
\setval{case/qzvp/gmt_rse43_p19/kt15/N}{12}
\setval{case/qzvp/gmt_rse43_p19/kt15/Nn}{8}
\setval{case/qzvp/gmt_rse43_p19/kt15/Nw}{4}
\setval{case/qzvp/gmt_rse43_p19/kt15/gn}{0.0}
\setval{case/qzvp/gmt_rse43_p19/kt15/gsw}{0.0}
\setval{case/qzvp/gmt_rse43_p19/kt15/nao}{438}
\setval{case/qzvp/gmt_rse43_p19/kt15/status}{converged}
\setval{case/qzvp/gmt_rse43_p19/kt15/t}{74}
\setval{case/qzvp/gmt_rse43_p19/kt15/tfirst}{6}
\setval{case/qzvp/gmt_rse43_p19/kt15/tfock}{70}
\setval{case/qzvp/gmt_rse43_p19/kt15/th}{0.0}
\setval{case/qzvp/gmt_rse43_p19/kt15/tlast}{6}
\setval{case/qzvp/gmt_rse43_p19/kt15/tnonfock}{4}
\setval{case/qzvp/gmt_rse43_p19/kt40/E}{-156.4139}
\setval{case/qzvp/gmt_rse43_p19/kt40/N}{11}
\setval{case/qzvp/gmt_rse43_p19/kt40/Nn}{7}
\setval{case/qzvp/gmt_rse43_p19/kt40/Nw}{4}
\setval{case/qzvp/gmt_rse43_p19/kt40/gn}{0.0}
\setval{case/qzvp/gmt_rse43_p19/kt40/gsw}{0.0}
\setval{case/qzvp/gmt_rse43_p19/kt40/nao}{438}
\setval{case/qzvp/gmt_rse43_p19/kt40/status}{converged}
\setval{case/qzvp/gmt_rse43_p19/kt40/t}{72}
\setval{case/qzvp/gmt_rse43_p19/kt40/tfirst}{7}
\setval{case/qzvp/gmt_rse43_p19/kt40/tfock}{66}
\setval{case/qzvp/gmt_rse43_p19/kt40/th}{0.0}
\setval{case/qzvp/gmt_rse43_p19/kt40/tlast}{6}
\setval{case/qzvp/gmt_rse43_p19/kt40/tnonfock}{6}
\setval{case/qzvp/gmt_rse43_p19/kt8/E}{-156.4139}
\setval{case/qzvp/gmt_rse43_p19/kt8/N}{12}
\setval{case/qzvp/gmt_rse43_p19/kt8/Nn}{8}
\setval{case/qzvp/gmt_rse43_p19/kt8/Nw}{4}
\setval{case/qzvp/gmt_rse43_p19/kt8/gn}{0.0}
\setval{case/qzvp/gmt_rse43_p19/kt8/gsw}{0.0}
\setval{case/qzvp/gmt_rse43_p19/kt8/nao}{438}
\setval{case/qzvp/gmt_rse43_p19/kt8/status}{converged}
\setval{case/qzvp/gmt_rse43_p19/kt8/t}{74}
\setval{case/qzvp/gmt_rse43_p19/kt8/tfirst}{6}
\setval{case/qzvp/gmt_rse43_p19/kt8/tfock}{71}
\setval{case/qzvp/gmt_rse43_p19/kt8/th}{0.0}
\setval{case/qzvp/gmt_rse43_p19/kt8/tlast}{6}
\setval{case/qzvp/gmt_rse43_p19/kt8/tnonfock}{4}
\setval{case/qzvp/gmt_rse43_p45/diis/E}{-196.9325}
\setval{case/qzvp/gmt_rse43_p45/diis/N}{14}
\setval{case/qzvp/gmt_rse43_p45/diis/gn}{0.0}
\setval{case/qzvp/gmt_rse43_p45/diis/nao}{615}
\setval{case/qzvp/gmt_rse43_p45/diis/status}{converged}
\setval{case/qzvp/gmt_rse43_p45/diis/t}{115}
\setval{case/qzvp/gmt_rse43_p45/diis/tfirst}{8}
\setval{case/qzvp/gmt_rse43_p45/diis/tfock}{111}
\setval{case/qzvp/gmt_rse43_p45/diis/th}{0.0}
\setval{case/qzvp/gmt_rse43_p45/diis/tlast}{7}
\setval{case/qzvp/gmt_rse43_p45/diis/tnonfock}{3}
\setval{case/qzvp/gmt_rse43_p45/kt15/E}{-196.9325}
\setval{case/qzvp/gmt_rse43_p45/kt15/N}{12}
\setval{case/qzvp/gmt_rse43_p45/kt15/Nn}{7}
\setval{case/qzvp/gmt_rse43_p45/kt15/Nw}{5}
\setval{case/qzvp/gmt_rse43_p45/kt15/gn}{0.0}
\setval{case/qzvp/gmt_rse43_p45/kt15/gsw}{0.0}
\setval{case/qzvp/gmt_rse43_p45/kt15/nao}{615}
\setval{case/qzvp/gmt_rse43_p45/kt15/status}{converged}
\setval{case/qzvp/gmt_rse43_p45/kt15/t}{100}
\setval{case/qzvp/gmt_rse43_p45/kt15/tfirst}{9}
\setval{case/qzvp/gmt_rse43_p45/kt15/tfock}{97}
\setval{case/qzvp/gmt_rse43_p45/kt15/th}{0.0}
\setval{case/qzvp/gmt_rse43_p45/kt15/tlast}{7}
\setval{case/qzvp/gmt_rse43_p45/kt15/tnonfock}{3}
\setval{case/qzvp/gmt_rse43_p45/kt40/E}{-196.9325}
\setval{case/qzvp/gmt_rse43_p45/kt40/N}{12}
\setval{case/qzvp/gmt_rse43_p45/kt40/Nn}{7}
\setval{case/qzvp/gmt_rse43_p45/kt40/Nw}{5}
\setval{case/qzvp/gmt_rse43_p45/kt40/gn}{0.0}
\setval{case/qzvp/gmt_rse43_p45/kt40/gsw}{0.0}
\setval{case/qzvp/gmt_rse43_p45/kt40/nao}{615}
\setval{case/qzvp/gmt_rse43_p45/kt40/status}{converged}
\setval{case/qzvp/gmt_rse43_p45/kt40/t}{118}
\setval{case/qzvp/gmt_rse43_p45/kt40/tfirst}{8}
\setval{case/qzvp/gmt_rse43_p45/kt40/tfock}{98}
\setval{case/qzvp/gmt_rse43_p45/kt40/th}{0.0}
\setval{case/qzvp/gmt_rse43_p45/kt40/tlast}{7}
\setval{case/qzvp/gmt_rse43_p45/kt40/tnonfock}{20}
\setval{case/qzvp/gmt_rse43_p45/kt8/E}{-196.9325}
\setval{case/qzvp/gmt_rse43_p45/kt8/N}{12}
\setval{case/qzvp/gmt_rse43_p45/kt8/Nn}{7}
\setval{case/qzvp/gmt_rse43_p45/kt8/Nw}{5}
\setval{case/qzvp/gmt_rse43_p45/kt8/gn}{0.0}
\setval{case/qzvp/gmt_rse43_p45/kt8/gsw}{0.0}
\setval{case/qzvp/gmt_rse43_p45/kt8/nao}{615}
\setval{case/qzvp/gmt_rse43_p45/kt8/status}{converged}
\setval{case/qzvp/gmt_rse43_p45/kt8/t}{100}
\setval{case/qzvp/gmt_rse43_p45/kt8/tfirst}{8}
\setval{case/qzvp/gmt_rse43_p45/kt8/tfock}{97}
\setval{case/qzvp/gmt_rse43_p45/kt8/th}{0.0}
\setval{case/qzvp/gmt_rse43_p45/kt8/tlast}{7}
\setval{case/qzvp/gmt_rse43_p45/kt8/tnonfock}{3}
\setval{case/qzvp/pah_acene16_triplet/diis/E}{-2534.7190}
\setval{case/qzvp/pah_acene16_triplet/diis/N}{36}
\setval{case/qzvp/pah_acene16_triplet/diis/gn}{0.0}
\setval{case/qzvp/pah_acene16_triplet/diis/nao}{4842}
\setval{case/qzvp/pah_acene16_triplet/diis/status}{converged}
\setval{case/qzvp/pah_acene16_triplet/diis/t}{13932}
\setval{case/qzvp/pah_acene16_triplet/diis/tfirst}{543}
\setval{case/qzvp/pah_acene16_triplet/diis/tfock}{13895}
\setval{case/qzvp/pah_acene16_triplet/diis/th}{3.9}
\setval{case/qzvp/pah_acene16_triplet/diis/tlast}{242}
\setval{case/qzvp/pah_acene16_triplet/diis/tnonfock}{36}
\setval{case/qzvp/pah_acene16_triplet/kt40/E}{-2534.7190}
\setval{case/qzvp/pah_acene16_triplet/kt40/N}{17}
\setval{case/qzvp/pah_acene16_triplet/kt40/Nn}{10}
\setval{case/qzvp/pah_acene16_triplet/kt40/Nw}{7}
\setval{case/qzvp/pah_acene16_triplet/kt40/gn}{0.0}
\setval{case/qzvp/pah_acene16_triplet/kt40/gsw}{0.0}
\setval{case/qzvp/pah_acene16_triplet/kt40/nao}{4842}
\setval{case/qzvp/pah_acene16_triplet/kt40/status}{converged}
\setval{case/qzvp/pah_acene16_triplet/kt40/t}{7766}
\setval{case/qzvp/pah_acene16_triplet/kt40/tfirst}{543}
\setval{case/qzvp/pah_acene16_triplet/kt40/tfock}{7624}
\setval{case/qzvp/pah_acene16_triplet/kt40/th}{2.2}
\setval{case/qzvp/pah_acene16_triplet/kt40/tlast}{246}
\setval{case/qzvp/pah_acene16_triplet/kt40/tnonfock}{141}
\setval{case/qzvp/pah_acene20_triplet/diis/E}{-3148.7706}
\setval{case/qzvp/pah_acene20_triplet/diis/N}{34}
\setval{case/qzvp/pah_acene20_triplet/diis/gn}{0.0}
\setval{case/qzvp/pah_acene20_triplet/diis/nao}{5994}
\setval{case/qzvp/pah_acene20_triplet/diis/status}{converged}
\setval{case/qzvp/pah_acene20_triplet/diis/t}{20439}
\setval{case/qzvp/pah_acene20_triplet/diis/tfirst}{835}
\setval{case/qzvp/pah_acene20_triplet/diis/tfock}{20389}
\setval{case/qzvp/pah_acene20_triplet/diis/th}{5.7}
\setval{case/qzvp/pah_acene20_triplet/diis/tlast}{332}
\setval{case/qzvp/pah_acene20_triplet/diis/tnonfock}{51}
\setval{case/qzvp/pah_acene20_triplet/kt40/E}{-3148.7706}
\setval{case/qzvp/pah_acene20_triplet/kt40/N}{18}
\setval{case/qzvp/pah_acene20_triplet/kt40/Nn}{11}
\setval{case/qzvp/pah_acene20_triplet/kt40/Nw}{7}
\setval{case/qzvp/pah_acene20_triplet/kt40/gn}{0.0}
\setval{case/qzvp/pah_acene20_triplet/kt40/gsw}{0.0}
\setval{case/qzvp/pah_acene20_triplet/kt40/nao}{5994}
\setval{case/qzvp/pah_acene20_triplet/kt40/status}{converged}
\setval{case/qzvp/pah_acene20_triplet/kt40/t}{12436}
\setval{case/qzvp/pah_acene20_triplet/kt40/tfirst}{835}
\setval{case/qzvp/pah_acene20_triplet/kt40/tfock}{12165}
\setval{case/qzvp/pah_acene20_triplet/kt40/th}{3.5}
\setval{case/qzvp/pah_acene20_triplet/kt40/tlast}{339}
\setval{case/qzvp/pah_acene20_triplet/kt40/tnonfock}{272}
\setval{case/qzvp/pah_triangulene7_hs/diis/E}{-2984.8553}
\setval{case/qzvp/pah_triangulene7_hs/diis/N}{26}
\setval{case/qzvp/pah_triangulene7_hs/diis/gn}{0.0}
\setval{case/qzvp/pah_triangulene7_hs/diis/nao}{5166}
\setval{case/qzvp/pah_triangulene7_hs/diis/status}{converged}
\setval{case/qzvp/pah_triangulene7_hs/diis/t}{21188}
\setval{case/qzvp/pah_triangulene7_hs/diis/tfirst}{1227}
\setval{case/qzvp/pah_triangulene7_hs/diis/tfock}{21157}
\setval{case/qzvp/pah_triangulene7_hs/diis/th}{5.9}
\setval{case/qzvp/pah_triangulene7_hs/diis/tlast}{487}
\setval{case/qzvp/pah_triangulene7_hs/diis/tnonfock}{32}
\setval{case/qzvp/pah_triangulene7_hs/kt40/E}{-2984.8553}
\setval{case/qzvp/pah_triangulene7_hs/kt40/N}{16}
\setval{case/qzvp/pah_triangulene7_hs/kt40/Nn}{9}
\setval{case/qzvp/pah_triangulene7_hs/kt40/Nw}{7}
\setval{case/qzvp/pah_triangulene7_hs/kt40/gn}{0.0}
\setval{case/qzvp/pah_triangulene7_hs/kt40/gsw}{0.0}
\setval{case/qzvp/pah_triangulene7_hs/kt40/nao}{5166}
\setval{case/qzvp/pah_triangulene7_hs/kt40/status}{converged}
\setval{case/qzvp/pah_triangulene7_hs/kt40/t}{15118}
\setval{case/qzvp/pah_triangulene7_hs/kt40/tfirst}{1227}
\setval{case/qzvp/pah_triangulene7_hs/kt40/tfock}{14955}
\setval{case/qzvp/pah_triangulene7_hs/kt40/th}{4.2}
\setval{case/qzvp/pah_triangulene7_hs/kt40/tlast}{519}
\setval{case/qzvp/pah_triangulene7_hs/kt40/tnonfock}{163}
\setval{case/svp/cod_1101151_mn12_hs/diag/E}{-18458.9701}
\setval{case/svp/cod_1101151_mn12_hs/diag/N}{57}
\setval{case/svp/cod_1101151_mn12_hs/diag/Nn}{18}
\setval{case/svp/cod_1101151_mn12_hs/diag/Nw}{39}
\setval{case/svp/cod_1101151_mn12_hs/diag/dEmin}{0.00}
\setval{case/svp/cod_1101151_mn12_hs/diag/gn}{0.0}
\setval{case/svp/cod_1101151_mn12_hs/diag/gsw}{0.0}
\setval{case/svp/cod_1101151_mn12_hs/diag/nao}{1920}
\setval{case/svp/cod_1101151_mn12_hs/diag/status}{converged}
\setval{case/svp/cod_1101151_mn12_hs/diag/t}{1474}
\setval{case/svp/cod_1101151_mn12_hs/diag/tfirst}{28}
\setval{case/svp/cod_1101151_mn12_hs/diag/tfock}{1467}
\setval{case/svp/cod_1101151_mn12_hs/diag/th}{0.4}
\setval{case/svp/cod_1101151_mn12_hs/diag/tlast}{11}
\setval{case/svp/cod_1101151_mn12_hs/diag/tnonfock}{7}
\setval{case/svp/cod_1101151_mn12_hs/diis/E}{-18458.9701}
\setval{case/svp/cod_1101151_mn12_hs/diis/N}{123}
\setval{case/svp/cod_1101151_mn12_hs/diis/dEmin}{0.00}
\setval{case/svp/cod_1101151_mn12_hs/diis/gn}{0.0}
\setval{case/svp/cod_1101151_mn12_hs/diis/nao}{1920}
\setval{case/svp/cod_1101151_mn12_hs/diis/status}{converged}
\setval{case/svp/cod_1101151_mn12_hs/diis/t}{3414}
\setval{case/svp/cod_1101151_mn12_hs/diis/tfirst}{28}
\setval{case/svp/cod_1101151_mn12_hs/diis/tfock}{3401}
\setval{case/svp/cod_1101151_mn12_hs/diis/th}{0.9}
\setval{case/svp/cod_1101151_mn12_hs/diis/tlast}{10}
\setval{case/svp/cod_1101151_mn12_hs/diis/tnonfock}{13}
\setval{case/svp/cod_1101151_mn12_hs/ris_base/E}{-18458.9701}
\setval{case/svp/cod_1101151_mn12_hs/ris_base/N}{54}
\setval{case/svp/cod_1101151_mn12_hs/ris_base/Nn}{12}
\setval{case/svp/cod_1101151_mn12_hs/ris_base/Nw}{42}
\setval{case/svp/cod_1101151_mn12_hs/ris_base/dEmin}{0.00}
\setval{case/svp/cod_1101151_mn12_hs/ris_base/gn}{0.0}
\setval{case/svp/cod_1101151_mn12_hs/ris_base/gsw}{0.0}
\setval{case/svp/cod_1101151_mn12_hs/ris_base/nao}{1920}
\setval{case/svp/cod_1101151_mn12_hs/ris_base/status}{converged}
\setval{case/svp/cod_1101151_mn12_hs/ris_base/t}{1492}
\setval{case/svp/cod_1101151_mn12_hs/ris_base/tfirst}{28}
\setval{case/svp/cod_1101151_mn12_hs/ris_base/tfock}{1455}
\setval{case/svp/cod_1101151_mn12_hs/ris_base/th}{0.4}
\setval{case/svp/cod_1101151_mn12_hs/ris_base/tlast}{11}
\setval{case/svp/cod_1101151_mn12_hs/ris_base/tnonfock}{37}
\setval{case/svp/cod_1101151_mn12_hs/ris_kt15/E}{-18458.9701}
\setval{case/svp/cod_1101151_mn12_hs/ris_kt15/N}{55}
\setval{case/svp/cod_1101151_mn12_hs/ris_kt15/Nn}{12}
\setval{case/svp/cod_1101151_mn12_hs/ris_kt15/Nw}{43}
\setval{case/svp/cod_1101151_mn12_hs/ris_kt15/dEmin}{0.00}
\setval{case/svp/cod_1101151_mn12_hs/ris_kt15/gn}{0.0}
\setval{case/svp/cod_1101151_mn12_hs/ris_kt15/gsw}{0.0}
\setval{case/svp/cod_1101151_mn12_hs/ris_kt15/nao}{1920}
\setval{case/svp/cod_1101151_mn12_hs/ris_kt15/status}{converged}
\setval{case/svp/cod_1101151_mn12_hs/ris_kt15/t}{1525}
\setval{case/svp/cod_1101151_mn12_hs/ris_kt15/tfirst}{29}
\setval{case/svp/cod_1101151_mn12_hs/ris_kt15/tfock}{1490}
\setval{case/svp/cod_1101151_mn12_hs/ris_kt15/th}{0.4}
\setval{case/svp/cod_1101151_mn12_hs/ris_kt15/tlast}{11}
\setval{case/svp/cod_1101151_mn12_hs/ris_kt15/tnonfock}{35}
\setval{case/svp/cod_1101151_mn12_hs/ris_noH/E}{-18458.9701}
\setval{case/svp/cod_1101151_mn12_hs/ris_noH/N}{54}
\setval{case/svp/cod_1101151_mn12_hs/ris_noH/Nn}{12}
\setval{case/svp/cod_1101151_mn12_hs/ris_noH/Nw}{42}
\setval{case/svp/cod_1101151_mn12_hs/ris_noH/dEmin}{0.00}
\setval{case/svp/cod_1101151_mn12_hs/ris_noH/gn}{0.0}
\setval{case/svp/cod_1101151_mn12_hs/ris_noH/gsw}{0.0}
\setval{case/svp/cod_1101151_mn12_hs/ris_noH/nao}{1920}
\setval{case/svp/cod_1101151_mn12_hs/ris_noH/status}{converged}
\setval{case/svp/cod_1101151_mn12_hs/ris_noH/t}{1504}
\setval{case/svp/cod_1101151_mn12_hs/ris_noH/tfirst}{29}
\setval{case/svp/cod_1101151_mn12_hs/ris_noH/tfock}{1474}
\setval{case/svp/cod_1101151_mn12_hs/ris_noH/th}{0.4}
\setval{case/svp/cod_1101151_mn12_hs/ris_noH/tlast}{11}
\setval{case/svp/cod_1101151_mn12_hs/ris_noH/tnonfock}{30}
\setval{case/svp/cod_1514468_co4_mixedvalent/diag/E}{-25666.5843}
\setval{case/svp/cod_1514468_co4_mixedvalent/diag/N}{317}
\setval{case/svp/cod_1514468_co4_mixedvalent/diag/Nn}{197}
\setval{case/svp/cod_1514468_co4_mixedvalent/diag/Nw}{120}
\setval{case/svp/cod_1514468_co4_mixedvalent/diag/dEmin}{74.45}
\setval{case/svp/cod_1514468_co4_mixedvalent/diag/gn}{0.0}
\setval{case/svp/cod_1514468_co4_mixedvalent/diag/gsw}{0.0}
\setval{case/svp/cod_1514468_co4_mixedvalent/diag/nao}{2188}
\setval{case/svp/cod_1514468_co4_mixedvalent/diag/status}{converged}
\setval{case/svp/cod_1514468_co4_mixedvalent/diag/t}{6550}
\setval{case/svp/cod_1514468_co4_mixedvalent/diag/tfirst}{27}
\setval{case/svp/cod_1514468_co4_mixedvalent/diag/tfock}{6495}
\setval{case/svp/cod_1514468_co4_mixedvalent/diag/th}{1.8}
\setval{case/svp/cod_1514468_co4_mixedvalent/diag/tlast}{9}
\setval{case/svp/cod_1514468_co4_mixedvalent/diag/tnonfock}{54}
\setval{case/svp/cod_1514468_co4_mixedvalent/diis/N}{201}
\setval{case/svp/cod_1514468_co4_mixedvalent/diis/gn}{0.0}
\setval{case/svp/cod_1514468_co4_mixedvalent/diis/nao}{2188}
\setval{case/svp/cod_1514468_co4_mixedvalent/diis/status}{not converged}
\setval{case/svp/cod_1514468_co4_mixedvalent/diis/t}{5208}
\setval{case/svp/cod_1514468_co4_mixedvalent/diis/tfirst}{26}
\setval{case/svp/cod_1514468_co4_mixedvalent/diis/tfock}{5177}
\setval{case/svp/cod_1514468_co4_mixedvalent/diis/th}{1.4}
\setval{case/svp/cod_1514468_co4_mixedvalent/diis/tlast}{14}
\setval{case/svp/cod_1514468_co4_mixedvalent/diis/tnonfock}{31}
\setval{case/svp/cod_1514468_co4_mixedvalent/ris_base/E}{-25666.5837}
\setval{case/svp/cod_1514468_co4_mixedvalent/ris_base/N}{172}
\setval{case/svp/cod_1514468_co4_mixedvalent/ris_base/Nn}{69}
\setval{case/svp/cod_1514468_co4_mixedvalent/ris_base/Nw}{103}
\setval{case/svp/cod_1514468_co4_mixedvalent/ris_base/dEmin}{75.00}
\setval{case/svp/cod_1514468_co4_mixedvalent/ris_base/gn}{0.0}
\setval{case/svp/cod_1514468_co4_mixedvalent/ris_base/gsw}{0.0}
\setval{case/svp/cod_1514468_co4_mixedvalent/ris_base/nao}{2188}
\setval{case/svp/cod_1514468_co4_mixedvalent/ris_base/status}{converged}
\setval{case/svp/cod_1514468_co4_mixedvalent/ris_base/t}{4182}
\setval{case/svp/cod_1514468_co4_mixedvalent/ris_base/tfirst}{26}
\setval{case/svp/cod_1514468_co4_mixedvalent/ris_base/tfock}{3841}
\setval{case/svp/cod_1514468_co4_mixedvalent/ris_base/th}{1.2}
\setval{case/svp/cod_1514468_co4_mixedvalent/ris_base/tlast}{10}
\setval{case/svp/cod_1514468_co4_mixedvalent/ris_base/tnonfock}{341}
\setval{case/svp/cod_1514468_co4_mixedvalent/ris_kt15/E}{-25666.6587}
\setval{case/svp/cod_1514468_co4_mixedvalent/ris_kt15/N}{153}
\setval{case/svp/cod_1514468_co4_mixedvalent/ris_kt15/Nn}{46}
\setval{case/svp/cod_1514468_co4_mixedvalent/ris_kt15/Nw}{107}
\setval{case/svp/cod_1514468_co4_mixedvalent/ris_kt15/dEmin}{0.00}
\setval{case/svp/cod_1514468_co4_mixedvalent/ris_kt15/gn}{0.0}
\setval{case/svp/cod_1514468_co4_mixedvalent/ris_kt15/gsw}{0.0}
\setval{case/svp/cod_1514468_co4_mixedvalent/ris_kt15/nao}{2188}
\setval{case/svp/cod_1514468_co4_mixedvalent/ris_kt15/status}{converged}
\setval{case/svp/cod_1514468_co4_mixedvalent/ris_kt15/t}{3827}
\setval{case/svp/cod_1514468_co4_mixedvalent/ris_kt15/tfirst}{26}
\setval{case/svp/cod_1514468_co4_mixedvalent/ris_kt15/tfock}{3617}
\setval{case/svp/cod_1514468_co4_mixedvalent/ris_kt15/th}{1.1}
\setval{case/svp/cod_1514468_co4_mixedvalent/ris_kt15/tlast}{10}
\setval{case/svp/cod_1514468_co4_mixedvalent/ris_kt15/tnonfock}{210}
\setval{case/svp/cod_1514468_co4_mixedvalent/ris_noH/E}{-25666.6587}
\setval{case/svp/cod_1514468_co4_mixedvalent/ris_noH/N}{190}
\setval{case/svp/cod_1514468_co4_mixedvalent/ris_noH/Nn}{46}
\setval{case/svp/cod_1514468_co4_mixedvalent/ris_noH/Nw}{144}
\setval{case/svp/cod_1514468_co4_mixedvalent/ris_noH/dEmin}{0.00}
\setval{case/svp/cod_1514468_co4_mixedvalent/ris_noH/gn}{0.0}
\setval{case/svp/cod_1514468_co4_mixedvalent/ris_noH/gsw}{0.0}
\setval{case/svp/cod_1514468_co4_mixedvalent/ris_noH/nao}{2188}
\setval{case/svp/cod_1514468_co4_mixedvalent/ris_noH/status}{converged}
\setval{case/svp/cod_1514468_co4_mixedvalent/ris_noH/t}{4749}
\setval{case/svp/cod_1514468_co4_mixedvalent/ris_noH/tfirst}{26}
\setval{case/svp/cod_1514468_co4_mixedvalent/ris_noH/tfock}{4589}
\setval{case/svp/cod_1514468_co4_mixedvalent/ris_noH/th}{1.3}
\setval{case/svp/cod_1514468_co4_mixedvalent/ris_noH/tlast}{10}
\setval{case/svp/cod_1514468_co4_mixedvalent/ris_noH/tnonfock}{160}
\setval{case/svp/cod_1548878_fe2_sco_hs/diag/E}{-5128.1557}
\setval{case/svp/cod_1548878_fe2_sco_hs/diag/N}{81}
\setval{case/svp/cod_1548878_fe2_sco_hs/diag/Nn}{40}
\setval{case/svp/cod_1548878_fe2_sco_hs/diag/Nw}{41}
\setval{case/svp/cod_1548878_fe2_sco_hs/diag/dEmin}{0.00}
\setval{case/svp/cod_1548878_fe2_sco_hs/diag/gn}{0.0}
\setval{case/svp/cod_1548878_fe2_sco_hs/diag/gsw}{0.0}
\setval{case/svp/cod_1548878_fe2_sco_hs/diag/nao}{1283}
\setval{case/svp/cod_1548878_fe2_sco_hs/diag/status}{converged}
\setval{case/svp/cod_1548878_fe2_sco_hs/diag/t}{592}
\setval{case/svp/cod_1548878_fe2_sco_hs/diag/tfirst}{8}
\setval{case/svp/cod_1548878_fe2_sco_hs/diag/tfock}{585}
\setval{case/svp/cod_1548878_fe2_sco_hs/diag/th}{0.2}
\setval{case/svp/cod_1548878_fe2_sco_hs/diag/tlast}{6}
\setval{case/svp/cod_1548878_fe2_sco_hs/diag/tnonfock}{6}
\setval{case/svp/cod_1548878_fe2_sco_hs/diis/E}{-5128.1557}
\setval{case/svp/cod_1548878_fe2_sco_hs/diis/N}{131}
\setval{case/svp/cod_1548878_fe2_sco_hs/diis/dEmin}{0.00}
\setval{case/svp/cod_1548878_fe2_sco_hs/diis/gn}{0.0}
\setval{case/svp/cod_1548878_fe2_sco_hs/diis/nao}{1283}
\setval{case/svp/cod_1548878_fe2_sco_hs/diis/status}{converged}
\setval{case/svp/cod_1548878_fe2_sco_hs/diis/t}{959}
\setval{case/svp/cod_1548878_fe2_sco_hs/diis/tfirst}{7}
\setval{case/svp/cod_1548878_fe2_sco_hs/diis/tfock}{949}
\setval{case/svp/cod_1548878_fe2_sco_hs/diis/th}{0.3}
\setval{case/svp/cod_1548878_fe2_sco_hs/diis/tlast}{5}
\setval{case/svp/cod_1548878_fe2_sco_hs/diis/tnonfock}{10}
\setval{case/svp/cod_1548878_fe2_sco_hs/ris_base/E}{-5128.1557}
\setval{case/svp/cod_1548878_fe2_sco_hs/ris_base/N}{63}
\setval{case/svp/cod_1548878_fe2_sco_hs/ris_base/Nn}{20}
\setval{case/svp/cod_1548878_fe2_sco_hs/ris_base/Nw}{43}
\setval{case/svp/cod_1548878_fe2_sco_hs/ris_base/dEmin}{0.00}
\setval{case/svp/cod_1548878_fe2_sco_hs/ris_base/gn}{0.0}
\setval{case/svp/cod_1548878_fe2_sco_hs/ris_base/gsw}{0.0}
\setval{case/svp/cod_1548878_fe2_sco_hs/ris_base/nao}{1283}
\setval{case/svp/cod_1548878_fe2_sco_hs/ris_base/status}{converged}
\setval{case/svp/cod_1548878_fe2_sco_hs/ris_base/t}{506}
\setval{case/svp/cod_1548878_fe2_sco_hs/ris_base/tfirst}{8}
\setval{case/svp/cod_1548878_fe2_sco_hs/ris_base/tfock}{474}
\setval{case/svp/cod_1548878_fe2_sco_hs/ris_base/th}{0.1}
\setval{case/svp/cod_1548878_fe2_sco_hs/ris_base/tlast}{6}
\setval{case/svp/cod_1548878_fe2_sco_hs/ris_base/tnonfock}{32}
\setval{case/svp/cod_1548878_fe2_sco_hs/ris_kt15/E}{-5128.1557}
\setval{case/svp/cod_1548878_fe2_sco_hs/ris_kt15/N}{57}
\setval{case/svp/cod_1548878_fe2_sco_hs/ris_kt15/Nn}{19}
\setval{case/svp/cod_1548878_fe2_sco_hs/ris_kt15/Nw}{38}
\setval{case/svp/cod_1548878_fe2_sco_hs/ris_kt15/dEmin}{0.00}
\setval{case/svp/cod_1548878_fe2_sco_hs/ris_kt15/gn}{0.0}
\setval{case/svp/cod_1548878_fe2_sco_hs/ris_kt15/gsw}{0.0}
\setval{case/svp/cod_1548878_fe2_sco_hs/ris_kt15/nao}{1283}
\setval{case/svp/cod_1548878_fe2_sco_hs/ris_kt15/status}{converged}
\setval{case/svp/cod_1548878_fe2_sco_hs/ris_kt15/t}{453}
\setval{case/svp/cod_1548878_fe2_sco_hs/ris_kt15/tfirst}{8}
\setval{case/svp/cod_1548878_fe2_sco_hs/ris_kt15/tfock}{429}
\setval{case/svp/cod_1548878_fe2_sco_hs/ris_kt15/th}{0.1}
\setval{case/svp/cod_1548878_fe2_sco_hs/ris_kt15/tlast}{6}
\setval{case/svp/cod_1548878_fe2_sco_hs/ris_kt15/tnonfock}{24}
\setval{case/svp/cod_1548878_fe2_sco_hs/ris_noH/E}{-5128.1557}
\setval{case/svp/cod_1548878_fe2_sco_hs/ris_noH/N}{56}
\setval{case/svp/cod_1548878_fe2_sco_hs/ris_noH/Nn}{19}
\setval{case/svp/cod_1548878_fe2_sco_hs/ris_noH/Nw}{37}
\setval{case/svp/cod_1548878_fe2_sco_hs/ris_noH/dEmin}{0.00}
\setval{case/svp/cod_1548878_fe2_sco_hs/ris_noH/gn}{0.0}
\setval{case/svp/cod_1548878_fe2_sco_hs/ris_noH/gsw}{0.0}
\setval{case/svp/cod_1548878_fe2_sco_hs/ris_noH/nao}{1283}
\setval{case/svp/cod_1548878_fe2_sco_hs/ris_noH/status}{converged}
\setval{case/svp/cod_1548878_fe2_sco_hs/ris_noH/t}{449}
\setval{case/svp/cod_1548878_fe2_sco_hs/ris_noH/tfirst}{8}
\setval{case/svp/cod_1548878_fe2_sco_hs/ris_noH/tfock}{427}
\setval{case/svp/cod_1548878_fe2_sco_hs/ris_noH/th}{0.1}
\setval{case/svp/cod_1548878_fe2_sco_hs/ris_noH/tlast}{5}
\setval{case/svp/cod_1548878_fe2_sco_hs/ris_noH/tnonfock}{23}
\setval{case/svp/cod_2004097_feofe_porph_hs/diag/E}{-6647.1203}
\setval{case/svp/cod_2004097_feofe_porph_hs/diag/N}{133}
\setval{case/svp/cod_2004097_feofe_porph_hs/diag/Nn}{28}
\setval{case/svp/cod_2004097_feofe_porph_hs/diag/Nw}{105}
\setval{case/svp/cod_2004097_feofe_porph_hs/diag/dEmin}{0.00}
\setval{case/svp/cod_2004097_feofe_porph_hs/diag/gn}{0.0}
\setval{case/svp/cod_2004097_feofe_porph_hs/diag/gsw}{0.0}
\setval{case/svp/cod_2004097_feofe_porph_hs/diag/nao}{1784}
\setval{case/svp/cod_2004097_feofe_porph_hs/diag/status}{converged}
\setval{case/svp/cod_2004097_feofe_porph_hs/diag/t}{2371}
\setval{case/svp/cod_2004097_feofe_porph_hs/diag/tfirst}{19}
\setval{case/svp/cod_2004097_feofe_porph_hs/diag/tfock}{2356}
\setval{case/svp/cod_2004097_feofe_porph_hs/diag/th}{0.7}
\setval{case/svp/cod_2004097_feofe_porph_hs/diag/tlast}{8}
\setval{case/svp/cod_2004097_feofe_porph_hs/diag/tnonfock}{14}
\setval{case/svp/cod_2004097_feofe_porph_hs/diis/E}{-6647.1203}
\setval{case/svp/cod_2004097_feofe_porph_hs/diis/N}{142}
\setval{case/svp/cod_2004097_feofe_porph_hs/diis/dEmin}{0.00}
\setval{case/svp/cod_2004097_feofe_porph_hs/diis/gn}{0.0}
\setval{case/svp/cod_2004097_feofe_porph_hs/diis/nao}{1784}
\setval{case/svp/cod_2004097_feofe_porph_hs/diis/status}{converged}
\setval{case/svp/cod_2004097_feofe_porph_hs/diis/t}{2503}
\setval{case/svp/cod_2004097_feofe_porph_hs/diis/tfirst}{19}
\setval{case/svp/cod_2004097_feofe_porph_hs/diis/tfock}{2489}
\setval{case/svp/cod_2004097_feofe_porph_hs/diis/th}{0.7}
\setval{case/svp/cod_2004097_feofe_porph_hs/diis/tlast}{9}
\setval{case/svp/cod_2004097_feofe_porph_hs/diis/tnonfock}{14}
\setval{case/svp/cod_2004097_feofe_porph_hs/ris_base/E}{-6647.1203}
\setval{case/svp/cod_2004097_feofe_porph_hs/ris_base/N}{279}
\setval{case/svp/cod_2004097_feofe_porph_hs/ris_base/Nn}{176}
\setval{case/svp/cod_2004097_feofe_porph_hs/ris_base/Nw}{103}
\setval{case/svp/cod_2004097_feofe_porph_hs/ris_base/dEmin}{0.00}
\setval{case/svp/cod_2004097_feofe_porph_hs/ris_base/gn}{0.0}
\setval{case/svp/cod_2004097_feofe_porph_hs/ris_base/gsw}{0.0}
\setval{case/svp/cod_2004097_feofe_porph_hs/ris_base/nao}{1784}
\setval{case/svp/cod_2004097_feofe_porph_hs/ris_base/status}{converged}
\setval{case/svp/cod_2004097_feofe_porph_hs/ris_base/t}{4750}
\setval{case/svp/cod_2004097_feofe_porph_hs/ris_base/tfirst}{18}
\setval{case/svp/cod_2004097_feofe_porph_hs/ris_base/tfock}{4337}
\setval{case/svp/cod_2004097_feofe_porph_hs/ris_base/th}{1.3}
\setval{case/svp/cod_2004097_feofe_porph_hs/ris_base/tlast}{7}
\setval{case/svp/cod_2004097_feofe_porph_hs/ris_base/tnonfock}{413}
\setval{case/svp/cod_2004097_feofe_porph_hs/ris_kt15/E}{-6647.1203}
\setval{case/svp/cod_2004097_feofe_porph_hs/ris_kt15/N}{115}
\setval{case/svp/cod_2004097_feofe_porph_hs/ris_kt15/Nn}{12}
\setval{case/svp/cod_2004097_feofe_porph_hs/ris_kt15/Nw}{103}
\setval{case/svp/cod_2004097_feofe_porph_hs/ris_kt15/dEmin}{0.00}
\setval{case/svp/cod_2004097_feofe_porph_hs/ris_kt15/gn}{0.0}
\setval{case/svp/cod_2004097_feofe_porph_hs/ris_kt15/gsw}{0.0}
\setval{case/svp/cod_2004097_feofe_porph_hs/ris_kt15/nao}{1784}
\setval{case/svp/cod_2004097_feofe_porph_hs/ris_kt15/status}{converged}
\setval{case/svp/cod_2004097_feofe_porph_hs/ris_kt15/t}{2162}
\setval{case/svp/cod_2004097_feofe_porph_hs/ris_kt15/tfirst}{19}
\setval{case/svp/cod_2004097_feofe_porph_hs/ris_kt15/tfock}{2126}
\setval{case/svp/cod_2004097_feofe_porph_hs/ris_kt15/th}{0.6}
\setval{case/svp/cod_2004097_feofe_porph_hs/ris_kt15/tlast}{8}
\setval{case/svp/cod_2004097_feofe_porph_hs/ris_kt15/tnonfock}{36}
\setval{case/svp/cod_2004097_feofe_porph_hs/ris_noH/E}{-6647.1203}
\setval{case/svp/cod_2004097_feofe_porph_hs/ris_noH/N}{111}
\setval{case/svp/cod_2004097_feofe_porph_hs/ris_noH/Nn}{12}
\setval{case/svp/cod_2004097_feofe_porph_hs/ris_noH/Nw}{99}
\setval{case/svp/cod_2004097_feofe_porph_hs/ris_noH/dEmin}{0.00}
\setval{case/svp/cod_2004097_feofe_porph_hs/ris_noH/gn}{0.0}
\setval{case/svp/cod_2004097_feofe_porph_hs/ris_noH/gsw}{0.0}
\setval{case/svp/cod_2004097_feofe_porph_hs/ris_noH/nao}{1784}
\setval{case/svp/cod_2004097_feofe_porph_hs/ris_noH/status}{converged}
\setval{case/svp/cod_2004097_feofe_porph_hs/ris_noH/t}{2095}
\setval{case/svp/cod_2004097_feofe_porph_hs/ris_noH/tfirst}{19}
\setval{case/svp/cod_2004097_feofe_porph_hs/ris_noH/tfock}{2063}
\setval{case/svp/cod_2004097_feofe_porph_hs/ris_noH/th}{0.6}
\setval{case/svp/cod_2004097_feofe_porph_hs/ris_noH/tlast}{8}
\setval{case/svp/cod_2004097_feofe_porph_hs/ris_noH/tnonfock}{32}
\setval{case/svp/cod_4085941_fe2_nhc_hs/diag/E}{-3270.8272}
\setval{case/svp/cod_4085941_fe2_nhc_hs/diag/N}{108}
\setval{case/svp/cod_4085941_fe2_nhc_hs/diag/Nn}{67}
\setval{case/svp/cod_4085941_fe2_nhc_hs/diag/Nw}{41}
\setval{case/svp/cod_4085941_fe2_nhc_hs/diag/dEmin}{0.00}
\setval{case/svp/cod_4085941_fe2_nhc_hs/diag/gn}{0.0}
\setval{case/svp/cod_4085941_fe2_nhc_hs/diag/gsw}{0.0}
\setval{case/svp/cod_4085941_fe2_nhc_hs/diag/nao}{1087}
\setval{case/svp/cod_4085941_fe2_nhc_hs/diag/status}{converged}
\setval{case/svp/cod_4085941_fe2_nhc_hs/diag/t}{841}
\setval{case/svp/cod_4085941_fe2_nhc_hs/diag/tfirst}{10}
\setval{case/svp/cod_4085941_fe2_nhc_hs/diag/tfock}{834}
\setval{case/svp/cod_4085941_fe2_nhc_hs/diag/th}{0.2}
\setval{case/svp/cod_4085941_fe2_nhc_hs/diag/tlast}{5}
\setval{case/svp/cod_4085941_fe2_nhc_hs/diag/tnonfock}{8}
\setval{case/svp/cod_4085941_fe2_nhc_hs/diis/E}{-3270.8272}
\setval{case/svp/cod_4085941_fe2_nhc_hs/diis/N}{184}
\setval{case/svp/cod_4085941_fe2_nhc_hs/diis/dEmin}{0.00}
\setval{case/svp/cod_4085941_fe2_nhc_hs/diis/gn}{0.0}
\setval{case/svp/cod_4085941_fe2_nhc_hs/diis/nao}{1087}
\setval{case/svp/cod_4085941_fe2_nhc_hs/diis/status}{converged}
\setval{case/svp/cod_4085941_fe2_nhc_hs/diis/t}{1415}
\setval{case/svp/cod_4085941_fe2_nhc_hs/diis/tfirst}{12}
\setval{case/svp/cod_4085941_fe2_nhc_hs/diis/tfock}{1404}
\setval{case/svp/cod_4085941_fe2_nhc_hs/diis/th}{0.4}
\setval{case/svp/cod_4085941_fe2_nhc_hs/diis/tlast}{6}
\setval{case/svp/cod_4085941_fe2_nhc_hs/diis/tnonfock}{11}
\setval{case/svp/cod_4085941_fe2_nhc_hs/ris_base/E}{-3270.8272}
\setval{case/svp/cod_4085941_fe2_nhc_hs/ris_base/N}{70}
\setval{case/svp/cod_4085941_fe2_nhc_hs/ris_base/Nn}{29}
\setval{case/svp/cod_4085941_fe2_nhc_hs/ris_base/Nw}{41}
\setval{case/svp/cod_4085941_fe2_nhc_hs/ris_base/dEmin}{0.00}
\setval{case/svp/cod_4085941_fe2_nhc_hs/ris_base/gn}{0.0}
\setval{case/svp/cod_4085941_fe2_nhc_hs/ris_base/gsw}{0.0}
\setval{case/svp/cod_4085941_fe2_nhc_hs/ris_base/nao}{1087}
\setval{case/svp/cod_4085941_fe2_nhc_hs/ris_base/status}{converged}
\setval{case/svp/cod_4085941_fe2_nhc_hs/ris_base/t}{642}
\setval{case/svp/cod_4085941_fe2_nhc_hs/ris_base/tfirst}{9}
\setval{case/svp/cod_4085941_fe2_nhc_hs/ris_base/tfock}{593}
\setval{case/svp/cod_4085941_fe2_nhc_hs/ris_base/th}{0.2}
\setval{case/svp/cod_4085941_fe2_nhc_hs/ris_base/tlast}{6}
\setval{case/svp/cod_4085941_fe2_nhc_hs/ris_base/tnonfock}{49}
\setval{case/svp/cod_4085941_fe2_nhc_hs/ris_kt15/E}{-3270.8272}
\setval{case/svp/cod_4085941_fe2_nhc_hs/ris_kt15/N}{71}
\setval{case/svp/cod_4085941_fe2_nhc_hs/ris_kt15/Nn}{30}
\setval{case/svp/cod_4085941_fe2_nhc_hs/ris_kt15/Nw}{41}
\setval{case/svp/cod_4085941_fe2_nhc_hs/ris_kt15/dEmin}{0.00}
\setval{case/svp/cod_4085941_fe2_nhc_hs/ris_kt15/gn}{0.0}
\setval{case/svp/cod_4085941_fe2_nhc_hs/ris_kt15/gsw}{0.0}
\setval{case/svp/cod_4085941_fe2_nhc_hs/ris_kt15/nao}{1087}
\setval{case/svp/cod_4085941_fe2_nhc_hs/ris_kt15/status}{converged}
\setval{case/svp/cod_4085941_fe2_nhc_hs/ris_kt15/t}{634}
\setval{case/svp/cod_4085941_fe2_nhc_hs/ris_kt15/tfirst}{9}
\setval{case/svp/cod_4085941_fe2_nhc_hs/ris_kt15/tfock}{602}
\setval{case/svp/cod_4085941_fe2_nhc_hs/ris_kt15/th}{0.2}
\setval{case/svp/cod_4085941_fe2_nhc_hs/ris_kt15/tlast}{6}
\setval{case/svp/cod_4085941_fe2_nhc_hs/ris_kt15/tnonfock}{32}
\setval{case/svp/cod_4085941_fe2_nhc_hs/ris_noH/E}{-3270.8272}
\setval{case/svp/cod_4085941_fe2_nhc_hs/ris_noH/N}{72}
\setval{case/svp/cod_4085941_fe2_nhc_hs/ris_noH/Nn}{31}
\setval{case/svp/cod_4085941_fe2_nhc_hs/ris_noH/Nw}{41}
\setval{case/svp/cod_4085941_fe2_nhc_hs/ris_noH/dEmin}{0.00}
\setval{case/svp/cod_4085941_fe2_nhc_hs/ris_noH/gn}{0.0}
\setval{case/svp/cod_4085941_fe2_nhc_hs/ris_noH/gsw}{0.0}
\setval{case/svp/cod_4085941_fe2_nhc_hs/ris_noH/nao}{1087}
\setval{case/svp/cod_4085941_fe2_nhc_hs/ris_noH/status}{converged}
\setval{case/svp/cod_4085941_fe2_nhc_hs/ris_noH/t}{634}
\setval{case/svp/cod_4085941_fe2_nhc_hs/ris_noH/tfirst}{9}
\setval{case/svp/cod_4085941_fe2_nhc_hs/ris_noH/tfock}{606}
\setval{case/svp/cod_4085941_fe2_nhc_hs/ris_noH/th}{0.2}
\setval{case/svp/cod_4085941_fe2_nhc_hs/ris_noH/tlast}{6}
\setval{case/svp/cod_4085941_fe2_nhc_hs/ris_noH/tnonfock}{27}
\setval{case/svp/cod_4107513_fe2_porph_hs/diag/E}{-3437.4879}
\setval{case/svp/cod_4107513_fe2_porph_hs/diag/N}{103}
\setval{case/svp/cod_4107513_fe2_porph_hs/diag/Nn}{61}
\setval{case/svp/cod_4107513_fe2_porph_hs/diag/Nw}{42}
\setval{case/svp/cod_4107513_fe2_porph_hs/diag/dEmin}{0.00}
\setval{case/svp/cod_4107513_fe2_porph_hs/diag/gn}{0.0}
\setval{case/svp/cod_4107513_fe2_porph_hs/diag/gsw}{0.0}
\setval{case/svp/cod_4107513_fe2_porph_hs/diag/nao}{957}
\setval{case/svp/cod_4107513_fe2_porph_hs/diag/status}{converged}
\setval{case/svp/cod_4107513_fe2_porph_hs/diag/t}{652}
\setval{case/svp/cod_4107513_fe2_porph_hs/diag/tfirst}{7}
\setval{case/svp/cod_4107513_fe2_porph_hs/diag/tfock}{646}
\setval{case/svp/cod_4107513_fe2_porph_hs/diag/th}{0.2}
\setval{case/svp/cod_4107513_fe2_porph_hs/diag/tlast}{5}
\setval{case/svp/cod_4107513_fe2_porph_hs/diag/tnonfock}{6}
\setval{case/svp/cod_4107513_fe2_porph_hs/diis/N}{201}
\setval{case/svp/cod_4107513_fe2_porph_hs/diis/gn}{0.0}
\setval{case/svp/cod_4107513_fe2_porph_hs/diis/nao}{957}
\setval{case/svp/cod_4107513_fe2_porph_hs/diis/status}{not converged}
\setval{case/svp/cod_4107513_fe2_porph_hs/diis/t}{1200}
\setval{case/svp/cod_4107513_fe2_porph_hs/diis/tfirst}{7}
\setval{case/svp/cod_4107513_fe2_porph_hs/diis/tfock}{1192}
\setval{case/svp/cod_4107513_fe2_porph_hs/diis/th}{0.3}
\setval{case/svp/cod_4107513_fe2_porph_hs/diis/tlast}{6}
\setval{case/svp/cod_4107513_fe2_porph_hs/diis/tnonfock}{8}
\setval{case/svp/cod_4107513_fe2_porph_hs/ris_base/E}{-3437.4879}
\setval{case/svp/cod_4107513_fe2_porph_hs/ris_base/N}{70}
\setval{case/svp/cod_4107513_fe2_porph_hs/ris_base/Nn}{28}
\setval{case/svp/cod_4107513_fe2_porph_hs/ris_base/Nw}{42}
\setval{case/svp/cod_4107513_fe2_porph_hs/ris_base/dEmin}{0.00}
\setval{case/svp/cod_4107513_fe2_porph_hs/ris_base/gn}{0.0}
\setval{case/svp/cod_4107513_fe2_porph_hs/ris_base/gsw}{0.0}
\setval{case/svp/cod_4107513_fe2_porph_hs/ris_base/nao}{957}
\setval{case/svp/cod_4107513_fe2_porph_hs/ris_base/status}{converged}
\setval{case/svp/cod_4107513_fe2_porph_hs/ris_base/t}{483}
\setval{case/svp/cod_4107513_fe2_porph_hs/ris_base/tfirst}{7}
\setval{case/svp/cod_4107513_fe2_porph_hs/ris_base/tfock}{455}
\setval{case/svp/cod_4107513_fe2_porph_hs/ris_base/th}{0.1}
\setval{case/svp/cod_4107513_fe2_porph_hs/ris_base/tlast}{5}
\setval{case/svp/cod_4107513_fe2_porph_hs/ris_base/tnonfock}{28}
\setval{case/svp/cod_4107513_fe2_porph_hs/ris_kt15/E}{-3437.4879}
\setval{case/svp/cod_4107513_fe2_porph_hs/ris_kt15/N}{70}
\setval{case/svp/cod_4107513_fe2_porph_hs/ris_kt15/Nn}{28}
\setval{case/svp/cod_4107513_fe2_porph_hs/ris_kt15/Nw}{42}
\setval{case/svp/cod_4107513_fe2_porph_hs/ris_kt15/dEmin}{0.00}
\setval{case/svp/cod_4107513_fe2_porph_hs/ris_kt15/gn}{0.0}
\setval{case/svp/cod_4107513_fe2_porph_hs/ris_kt15/gsw}{0.0}
\setval{case/svp/cod_4107513_fe2_porph_hs/ris_kt15/nao}{957}
\setval{case/svp/cod_4107513_fe2_porph_hs/ris_kt15/status}{converged}
\setval{case/svp/cod_4107513_fe2_porph_hs/ris_kt15/t}{478}
\setval{case/svp/cod_4107513_fe2_porph_hs/ris_kt15/tfirst}{8}
\setval{case/svp/cod_4107513_fe2_porph_hs/ris_kt15/tfock}{452}
\setval{case/svp/cod_4107513_fe2_porph_hs/ris_kt15/th}{0.1}
\setval{case/svp/cod_4107513_fe2_porph_hs/ris_kt15/tlast}{5}
\setval{case/svp/cod_4107513_fe2_porph_hs/ris_kt15/tnonfock}{26}
\setval{case/svp/cod_4107513_fe2_porph_hs/ris_noH/E}{-3437.4879}
\setval{case/svp/cod_4107513_fe2_porph_hs/ris_noH/N}{71}
\setval{case/svp/cod_4107513_fe2_porph_hs/ris_noH/Nn}{29}
\setval{case/svp/cod_4107513_fe2_porph_hs/ris_noH/Nw}{42}
\setval{case/svp/cod_4107513_fe2_porph_hs/ris_noH/dEmin}{0.00}
\setval{case/svp/cod_4107513_fe2_porph_hs/ris_noH/gn}{0.0}
\setval{case/svp/cod_4107513_fe2_porph_hs/ris_noH/gsw}{0.0}
\setval{case/svp/cod_4107513_fe2_porph_hs/ris_noH/nao}{957}
\setval{case/svp/cod_4107513_fe2_porph_hs/ris_noH/status}{converged}
\setval{case/svp/cod_4107513_fe2_porph_hs/ris_noH/t}{482}
\setval{case/svp/cod_4107513_fe2_porph_hs/ris_noH/tfirst}{7}
\setval{case/svp/cod_4107513_fe2_porph_hs/ris_noH/tfock}{458}
\setval{case/svp/cod_4107513_fe2_porph_hs/ris_noH/th}{0.1}
\setval{case/svp/cod_4107513_fe2_porph_hs/ris_noH/tlast}{5}
\setval{case/svp/cod_4107513_fe2_porph_hs/ris_noH/tnonfock}{24}
\setval{case/svp/cod_4116984_fe4s4ni2_hs/diag/E}{-14301.8669}
\setval{case/svp/cod_4116984_fe4s4ni2_hs/diag/N}{165}
\setval{case/svp/cod_4116984_fe4s4ni2_hs/diag/Nn}{124}
\setval{case/svp/cod_4116984_fe4s4ni2_hs/diag/Nw}{41}
\setval{case/svp/cod_4116984_fe4s4ni2_hs/diag/dEmin}{0.00}
\setval{case/svp/cod_4116984_fe4s4ni2_hs/diag/gn}{0.0}
\setval{case/svp/cod_4116984_fe4s4ni2_hs/diag/gsw}{0.0}
\setval{case/svp/cod_4116984_fe4s4ni2_hs/diag/nao}{1620}
\setval{case/svp/cod_4116984_fe4s4ni2_hs/diag/status}{converged}
\setval{case/svp/cod_4116984_fe4s4ni2_hs/diag/t}{2095}
\setval{case/svp/cod_4116984_fe4s4ni2_hs/diag/tfirst}{16}
\setval{case/svp/cod_4116984_fe4s4ni2_hs/diag/tfock}{2075}
\setval{case/svp/cod_4116984_fe4s4ni2_hs/diag/th}{0.6}
\setval{case/svp/cod_4116984_fe4s4ni2_hs/diag/tlast}{7}
\setval{case/svp/cod_4116984_fe4s4ni2_hs/diag/tnonfock}{20}
\setval{case/svp/cod_4116984_fe4s4ni2_hs/diis/N}{201}
\setval{case/svp/cod_4116984_fe4s4ni2_hs/diis/gn}{0.0}
\setval{case/svp/cod_4116984_fe4s4ni2_hs/diis/nao}{1620}
\setval{case/svp/cod_4116984_fe4s4ni2_hs/diis/status}{not converged}
\setval{case/svp/cod_4116984_fe4s4ni2_hs/diis/t}{2690}
\setval{case/svp/cod_4116984_fe4s4ni2_hs/diis/tfirst}{16}
\setval{case/svp/cod_4116984_fe4s4ni2_hs/diis/tfock}{2674}
\setval{case/svp/cod_4116984_fe4s4ni2_hs/diis/th}{0.7}
\setval{case/svp/cod_4116984_fe4s4ni2_hs/diis/tlast}{14}
\setval{case/svp/cod_4116984_fe4s4ni2_hs/diis/tnonfock}{15}
\setval{case/svp/cod_4116984_fe4s4ni2_hs/ris_base/E}{-14301.8669}
\setval{case/svp/cod_4116984_fe4s4ni2_hs/ris_base/N}{97}
\setval{case/svp/cod_4116984_fe4s4ni2_hs/ris_base/Nn}{56}
\setval{case/svp/cod_4116984_fe4s4ni2_hs/ris_base/Nw}{41}
\setval{case/svp/cod_4116984_fe4s4ni2_hs/ris_base/dEmin}{0.00}
\setval{case/svp/cod_4116984_fe4s4ni2_hs/ris_base/gn}{0.0}
\setval{case/svp/cod_4116984_fe4s4ni2_hs/ris_base/gsw}{0.0}
\setval{case/svp/cod_4116984_fe4s4ni2_hs/ris_base/nao}{1620}
\setval{case/svp/cod_4116984_fe4s4ni2_hs/ris_base/status}{converged}
\setval{case/svp/cod_4116984_fe4s4ni2_hs/ris_base/t}{1435}
\setval{case/svp/cod_4116984_fe4s4ni2_hs/ris_base/tfirst}{16}
\setval{case/svp/cod_4116984_fe4s4ni2_hs/ris_base/tfock}{1330}
\setval{case/svp/cod_4116984_fe4s4ni2_hs/ris_base/th}{0.4}
\setval{case/svp/cod_4116984_fe4s4ni2_hs/ris_base/tlast}{8}
\setval{case/svp/cod_4116984_fe4s4ni2_hs/ris_base/tnonfock}{105}
\setval{case/svp/cod_4116984_fe4s4ni2_hs/ris_kt15/E}{-14301.8669}
\setval{case/svp/cod_4116984_fe4s4ni2_hs/ris_kt15/N}{96}
\setval{case/svp/cod_4116984_fe4s4ni2_hs/ris_kt15/Nn}{55}
\setval{case/svp/cod_4116984_fe4s4ni2_hs/ris_kt15/Nw}{41}
\setval{case/svp/cod_4116984_fe4s4ni2_hs/ris_kt15/dEmin}{0.00}
\setval{case/svp/cod_4116984_fe4s4ni2_hs/ris_kt15/gn}{0.0}
\setval{case/svp/cod_4116984_fe4s4ni2_hs/ris_kt15/gsw}{0.0}
\setval{case/svp/cod_4116984_fe4s4ni2_hs/ris_kt15/nao}{1620}
\setval{case/svp/cod_4116984_fe4s4ni2_hs/ris_kt15/status}{converged}
\setval{case/svp/cod_4116984_fe4s4ni2_hs/ris_kt15/t}{1415}
\setval{case/svp/cod_4116984_fe4s4ni2_hs/ris_kt15/tfirst}{16}
\setval{case/svp/cod_4116984_fe4s4ni2_hs/ris_kt15/tfock}{1317}
\setval{case/svp/cod_4116984_fe4s4ni2_hs/ris_kt15/th}{0.4}
\setval{case/svp/cod_4116984_fe4s4ni2_hs/ris_kt15/tlast}{8}
\setval{case/svp/cod_4116984_fe4s4ni2_hs/ris_kt15/tnonfock}{98}
\setval{case/svp/cod_4116984_fe4s4ni2_hs/ris_noH/E}{-14301.8669}
\setval{case/svp/cod_4116984_fe4s4ni2_hs/ris_noH/N}{104}
\setval{case/svp/cod_4116984_fe4s4ni2_hs/ris_noH/Nn}{63}
\setval{case/svp/cod_4116984_fe4s4ni2_hs/ris_noH/Nw}{41}
\setval{case/svp/cod_4116984_fe4s4ni2_hs/ris_noH/dEmin}{0.00}
\setval{case/svp/cod_4116984_fe4s4ni2_hs/ris_noH/gn}{0.0}
\setval{case/svp/cod_4116984_fe4s4ni2_hs/ris_noH/gsw}{0.0}
\setval{case/svp/cod_4116984_fe4s4ni2_hs/ris_noH/nao}{1620}
\setval{case/svp/cod_4116984_fe4s4ni2_hs/ris_noH/status}{converged}
\setval{case/svp/cod_4116984_fe4s4ni2_hs/ris_noH/t}{1485}
\setval{case/svp/cod_4116984_fe4s4ni2_hs/ris_noH/tfirst}{16}
\setval{case/svp/cod_4116984_fe4s4ni2_hs/ris_noH/tfock}{1395}
\setval{case/svp/cod_4116984_fe4s4ni2_hs/ris_noH/th}{0.4}
\setval{case/svp/cod_4116984_fe4s4ni2_hs/ris_noH/tlast}{8}
\setval{case/svp/cod_4116984_fe4s4ni2_hs/ris_noH/tnonfock}{90}
\setval{case/svp/cod_4304278_fe8_hs/diag/E}{-14481.8399}
\setval{case/svp/cod_4304278_fe8_hs/diag/N}{94}
\setval{case/svp/cod_4304278_fe8_hs/diag/Nn}{18}
\setval{case/svp/cod_4304278_fe8_hs/diag/Nw}{76}
\setval{case/svp/cod_4304278_fe8_hs/diag/dEmin}{0.00}
\setval{case/svp/cod_4304278_fe8_hs/diag/gn}{0.0}
\setval{case/svp/cod_4304278_fe8_hs/diag/gsw}{0.0}
\setval{case/svp/cod_4304278_fe8_hs/diag/nao}{1849}
\setval{case/svp/cod_4304278_fe8_hs/diag/status}{converged}
\setval{case/svp/cod_4304278_fe8_hs/diag/t}{2174}
\setval{case/svp/cod_4304278_fe8_hs/diag/tfirst}{24}
\setval{case/svp/cod_4304278_fe8_hs/diag/tfock}{2163}
\setval{case/svp/cod_4304278_fe8_hs/diag/th}{0.6}
\setval{case/svp/cod_4304278_fe8_hs/diag/tlast}{10}
\setval{case/svp/cod_4304278_fe8_hs/diag/tnonfock}{11}
\setval{case/svp/cod_4304278_fe8_hs/diis/E}{-14481.8399}
\setval{case/svp/cod_4304278_fe8_hs/diis/N}{138}
\setval{case/svp/cod_4304278_fe8_hs/diis/dEmin}{0.00}
\setval{case/svp/cod_4304278_fe8_hs/diis/gn}{0.0}
\setval{case/svp/cod_4304278_fe8_hs/diis/nao}{1849}
\setval{case/svp/cod_4304278_fe8_hs/diis/status}{converged}
\setval{case/svp/cod_4304278_fe8_hs/diis/t}{3186}
\setval{case/svp/cod_4304278_fe8_hs/diis/tfirst}{24}
\setval{case/svp/cod_4304278_fe8_hs/diis/tfock}{3171}
\setval{case/svp/cod_4304278_fe8_hs/diis/th}{0.9}
\setval{case/svp/cod_4304278_fe8_hs/diis/tlast}{9}
\setval{case/svp/cod_4304278_fe8_hs/diis/tnonfock}{14}
\setval{case/svp/cod_4304278_fe8_hs/ris_base/E}{-14481.8399}
\setval{case/svp/cod_4304278_fe8_hs/ris_base/N}{116}
\setval{case/svp/cod_4304278_fe8_hs/ris_base/Nn}{12}
\setval{case/svp/cod_4304278_fe8_hs/ris_base/Nw}{104}
\setval{case/svp/cod_4304278_fe8_hs/ris_base/dEmin}{0.00}
\setval{case/svp/cod_4304278_fe8_hs/ris_base/gn}{0.0}
\setval{case/svp/cod_4304278_fe8_hs/ris_base/gsw}{0.0}
\setval{case/svp/cod_4304278_fe8_hs/ris_base/nao}{1849}
\setval{case/svp/cod_4304278_fe8_hs/ris_base/status}{converged}
\setval{case/svp/cod_4304278_fe8_hs/ris_base/t}{2794}
\setval{case/svp/cod_4304278_fe8_hs/ris_base/tfirst}{24}
\setval{case/svp/cod_4304278_fe8_hs/ris_base/tfock}{2750}
\setval{case/svp/cod_4304278_fe8_hs/ris_base/th}{0.8}
\setval{case/svp/cod_4304278_fe8_hs/ris_base/tlast}{9}
\setval{case/svp/cod_4304278_fe8_hs/ris_base/tnonfock}{44}
\setval{case/svp/cod_4304278_fe8_hs/ris_kt15/E}{-14481.8399}
\setval{case/svp/cod_4304278_fe8_hs/ris_kt15/N}{87}
\setval{case/svp/cod_4304278_fe8_hs/ris_kt15/Nn}{12}
\setval{case/svp/cod_4304278_fe8_hs/ris_kt15/Nw}{75}
\setval{case/svp/cod_4304278_fe8_hs/ris_kt15/dEmin}{0.00}
\setval{case/svp/cod_4304278_fe8_hs/ris_kt15/gn}{0.0}
\setval{case/svp/cod_4304278_fe8_hs/ris_kt15/gsw}{0.0}
\setval{case/svp/cod_4304278_fe8_hs/ris_kt15/nao}{1849}
\setval{case/svp/cod_4304278_fe8_hs/ris_kt15/status}{converged}
\setval{case/svp/cod_4304278_fe8_hs/ris_kt15/t}{2085}
\setval{case/svp/cod_4304278_fe8_hs/ris_kt15/tfirst}{24}
\setval{case/svp/cod_4304278_fe8_hs/ris_kt15/tfock}{2049}
\setval{case/svp/cod_4304278_fe8_hs/ris_kt15/th}{0.6}
\setval{case/svp/cod_4304278_fe8_hs/ris_kt15/tlast}{9}
\setval{case/svp/cod_4304278_fe8_hs/ris_kt15/tnonfock}{36}
\setval{case/svp/cod_4304278_fe8_hs/ris_noH/E}{-14481.8399}
\setval{case/svp/cod_4304278_fe8_hs/ris_noH/N}{95}
\setval{case/svp/cod_4304278_fe8_hs/ris_noH/Nn}{12}
\setval{case/svp/cod_4304278_fe8_hs/ris_noH/Nw}{83}
\setval{case/svp/cod_4304278_fe8_hs/ris_noH/dEmin}{0.00}
\setval{case/svp/cod_4304278_fe8_hs/ris_noH/gn}{0.0}
\setval{case/svp/cod_4304278_fe8_hs/ris_noH/gsw}{0.0}
\setval{case/svp/cod_4304278_fe8_hs/ris_noH/nao}{1849}
\setval{case/svp/cod_4304278_fe8_hs/ris_noH/status}{converged}
\setval{case/svp/cod_4304278_fe8_hs/ris_noH/t}{2276}
\setval{case/svp/cod_4304278_fe8_hs/ris_noH/tfirst}{24}
\setval{case/svp/cod_4304278_fe8_hs/ris_noH/tfock}{2243}
\setval{case/svp/cod_4304278_fe8_hs/ris_noH/th}{0.6}
\setval{case/svp/cod_4304278_fe8_hs/ris_noH/tlast}{9}
\setval{case/svp/cod_4304278_fe8_hs/ris_noH/tnonfock}{33}
\setval{case/svp/fe4s4_sch3_hs/diag/E}{-8396.5967}
\setval{case/svp/fe4s4_sch3_hs/diag/N}{151}
\setval{case/svp/fe4s4_sch3_hs/diag/Nn}{95}
\setval{case/svp/fe4s4_sch3_hs/diag/Nw}{56}
\setval{case/svp/fe4s4_sch3_hs/diag/dEmin}{0.00}
\setval{case/svp/fe4s4_sch3_hs/diag/gn}{0.0}
\setval{case/svp/fe4s4_sch3_hs/diag/gsw}{0.0}
\setval{case/svp/fe4s4_sch3_hs/diag/nao}{384}
\setval{case/svp/fe4s4_sch3_hs/diag/status}{converged}
\setval{case/svp/fe4s4_sch3_hs/diag/t}{639}
\setval{case/svp/fe4s4_sch3_hs/diag/tfirst}{4}
\setval{case/svp/fe4s4_sch3_hs/diag/tfock}{634}
\setval{case/svp/fe4s4_sch3_hs/diag/th}{0.2}
\setval{case/svp/fe4s4_sch3_hs/diag/tlast}{4}
\setval{case/svp/fe4s4_sch3_hs/diag/tnonfock}{5}
\setval{case/svp/fe4s4_sch3_hs/diis/N}{201}
\setval{case/svp/fe4s4_sch3_hs/diis/gn}{0.0}
\setval{case/svp/fe4s4_sch3_hs/diis/nao}{384}
\setval{case/svp/fe4s4_sch3_hs/diis/status}{not converged}
\setval{case/svp/fe4s4_sch3_hs/diis/t}{837}
\setval{case/svp/fe4s4_sch3_hs/diis/tfirst}{4}
\setval{case/svp/fe4s4_sch3_hs/diis/tfock}{834}
\setval{case/svp/fe4s4_sch3_hs/diis/th}{0.2}
\setval{case/svp/fe4s4_sch3_hs/diis/tlast}{4}
\setval{case/svp/fe4s4_sch3_hs/diis/tnonfock}{3}
\setval{case/svp/fe4s4_sch3_hs/ris_base/E}{-8396.5967}
\setval{case/svp/fe4s4_sch3_hs/ris_base/N}{102}
\setval{case/svp/fe4s4_sch3_hs/ris_base/Nn}{46}
\setval{case/svp/fe4s4_sch3_hs/ris_base/Nw}{56}
\setval{case/svp/fe4s4_sch3_hs/ris_base/dEmin}{0.00}
\setval{case/svp/fe4s4_sch3_hs/ris_base/gn}{0.0}
\setval{case/svp/fe4s4_sch3_hs/ris_base/gsw}{0.0}
\setval{case/svp/fe4s4_sch3_hs/ris_base/nao}{384}
\setval{case/svp/fe4s4_sch3_hs/ris_base/status}{converged}
\setval{case/svp/fe4s4_sch3_hs/ris_base/t}{450}
\setval{case/svp/fe4s4_sch3_hs/ris_base/tfirst}{6}
\setval{case/svp/fe4s4_sch3_hs/ris_base/tfock}{426}
\setval{case/svp/fe4s4_sch3_hs/ris_base/th}{0.1}
\setval{case/svp/fe4s4_sch3_hs/ris_base/tlast}{4}
\setval{case/svp/fe4s4_sch3_hs/ris_base/tnonfock}{24}
\setval{case/svp/fe4s4_sch3_hs/ris_kt15/E}{-8396.5967}
\setval{case/svp/fe4s4_sch3_hs/ris_kt15/N}{102}
\setval{case/svp/fe4s4_sch3_hs/ris_kt15/Nn}{46}
\setval{case/svp/fe4s4_sch3_hs/ris_kt15/Nw}{56}
\setval{case/svp/fe4s4_sch3_hs/ris_kt15/dEmin}{0.00}
\setval{case/svp/fe4s4_sch3_hs/ris_kt15/gn}{0.0}
\setval{case/svp/fe4s4_sch3_hs/ris_kt15/gsw}{0.0}
\setval{case/svp/fe4s4_sch3_hs/ris_kt15/nao}{384}
\setval{case/svp/fe4s4_sch3_hs/ris_kt15/status}{converged}
\setval{case/svp/fe4s4_sch3_hs/ris_kt15/t}{448}
\setval{case/svp/fe4s4_sch3_hs/ris_kt15/tfirst}{4}
\setval{case/svp/fe4s4_sch3_hs/ris_kt15/tfock}{424}
\setval{case/svp/fe4s4_sch3_hs/ris_kt15/th}{0.1}
\setval{case/svp/fe4s4_sch3_hs/ris_kt15/tlast}{4}
\setval{case/svp/fe4s4_sch3_hs/ris_kt15/tnonfock}{24}
\setval{case/svp/fe4s4_sch3_hs/ris_noH/E}{-8396.5967}
\setval{case/svp/fe4s4_sch3_hs/ris_noH/N}{105}
\setval{case/svp/fe4s4_sch3_hs/ris_noH/Nn}{49}
\setval{case/svp/fe4s4_sch3_hs/ris_noH/Nw}{56}
\setval{case/svp/fe4s4_sch3_hs/ris_noH/dEmin}{0.00}
\setval{case/svp/fe4s4_sch3_hs/ris_noH/gn}{0.0}
\setval{case/svp/fe4s4_sch3_hs/ris_noH/gsw}{0.0}
\setval{case/svp/fe4s4_sch3_hs/ris_noH/nao}{384}
\setval{case/svp/fe4s4_sch3_hs/ris_noH/status}{converged}
\setval{case/svp/fe4s4_sch3_hs/ris_noH/t}{464}
\setval{case/svp/fe4s4_sch3_hs/ris_noH/tfirst}{6}
\setval{case/svp/fe4s4_sch3_hs/ris_noH/tfock}{438}
\setval{case/svp/fe4s4_sch3_hs/ris_noH/th}{0.1}
\setval{case/svp/fe4s4_sch3_hs/ris_noH/tlast}{4}
\setval{case/svp/fe4s4_sch3_hs/ris_noH/tnonfock}{26}
\setval{case/svp/gmt_amino20x4_ala_xab/diag/E}{-494.9262}
\setval{case/svp/gmt_amino20x4_ala_xab/diag/N}{18}
\setval{case/svp/gmt_amino20x4_ala_xab/diag/Nn}{12}
\setval{case/svp/gmt_amino20x4_ala_xab/diag/Nw}{6}
\setval{case/svp/gmt_amino20x4_ala_xab/diag/dEmin}{0.00}
\setval{case/svp/gmt_amino20x4_ala_xab/diag/gn}{0.0}
\setval{case/svp/gmt_amino20x4_ala_xab/diag/gsw}{0.0}
\setval{case/svp/gmt_amino20x4_ala_xab/diag/nao}{200}
\setval{case/svp/gmt_amino20x4_ala_xab/diag/status}{converged}
\setval{case/svp/gmt_amino20x4_ala_xab/diag/t}{12}
\setval{case/svp/gmt_amino20x4_ala_xab/diag/tfirst}{1}
\setval{case/svp/gmt_amino20x4_ala_xab/diag/tfock}{11}
\setval{case/svp/gmt_amino20x4_ala_xab/diag/th}{0.0}
\setval{case/svp/gmt_amino20x4_ala_xab/diag/tlast}{1}
\setval{case/svp/gmt_amino20x4_ala_xab/diag/tnonfock}{0}
\setval{case/svp/gmt_amino20x4_ala_xab/diis/E}{-494.9262}
\setval{case/svp/gmt_amino20x4_ala_xab/diis/N}{15}
\setval{case/svp/gmt_amino20x4_ala_xab/diis/dEmin}{0.00}
\setval{case/svp/gmt_amino20x4_ala_xab/diis/gn}{0.0}
\setval{case/svp/gmt_amino20x4_ala_xab/diis/nao}{200}
\setval{case/svp/gmt_amino20x4_ala_xab/diis/status}{converged}
\setval{case/svp/gmt_amino20x4_ala_xab/diis/t}{11}
\setval{case/svp/gmt_amino20x4_ala_xab/diis/tfirst}{1}
\setval{case/svp/gmt_amino20x4_ala_xab/diis/tfock}{11}
\setval{case/svp/gmt_amino20x4_ala_xab/diis/th}{0.0}
\setval{case/svp/gmt_amino20x4_ala_xab/diis/tlast}{1}
\setval{case/svp/gmt_amino20x4_ala_xab/diis/tnonfock}{0}
\setval{case/svp/gmt_amino20x4_ala_xab/ris_base/E}{-494.9262}
\setval{case/svp/gmt_amino20x4_ala_xab/ris_base/N}{13}
\setval{case/svp/gmt_amino20x4_ala_xab/ris_base/Nn}{7}
\setval{case/svp/gmt_amino20x4_ala_xab/ris_base/Nw}{6}
\setval{case/svp/gmt_amino20x4_ala_xab/ris_base/dEmin}{0.00}
\setval{case/svp/gmt_amino20x4_ala_xab/ris_base/gn}{0.0}
\setval{case/svp/gmt_amino20x4_ala_xab/ris_base/gsw}{0.0}
\setval{case/svp/gmt_amino20x4_ala_xab/ris_base/nao}{200}
\setval{case/svp/gmt_amino20x4_ala_xab/ris_base/status}{converged}
\setval{case/svp/gmt_amino20x4_ala_xab/ris_base/t}{13}
\setval{case/svp/gmt_amino20x4_ala_xab/ris_base/tfirst}{1}
\setval{case/svp/gmt_amino20x4_ala_xab/ris_base/tfock}{8}
\setval{case/svp/gmt_amino20x4_ala_xab/ris_base/th}{0.0}
\setval{case/svp/gmt_amino20x4_ala_xab/ris_base/tlast}{1}
\setval{case/svp/gmt_amino20x4_ala_xab/ris_base/tnonfock}{5}
\setval{case/svp/gmt_amino20x4_ala_xab/ris_kt15/E}{-494.9262}
\setval{case/svp/gmt_amino20x4_ala_xab/ris_kt15/N}{12}
\setval{case/svp/gmt_amino20x4_ala_xab/ris_kt15/Nn}{6}
\setval{case/svp/gmt_amino20x4_ala_xab/ris_kt15/Nw}{6}
\setval{case/svp/gmt_amino20x4_ala_xab/ris_kt15/dEmin}{0.00}
\setval{case/svp/gmt_amino20x4_ala_xab/ris_kt15/gn}{0.0}
\setval{case/svp/gmt_amino20x4_ala_xab/ris_kt15/gsw}{0.0}
\setval{case/svp/gmt_amino20x4_ala_xab/ris_kt15/nao}{200}
\setval{case/svp/gmt_amino20x4_ala_xab/ris_kt15/status}{converged}
\setval{case/svp/gmt_amino20x4_ala_xab/ris_kt15/t}{9}
\setval{case/svp/gmt_amino20x4_ala_xab/ris_kt15/tfirst}{1}
\setval{case/svp/gmt_amino20x4_ala_xab/ris_kt15/tfock}{7}
\setval{case/svp/gmt_amino20x4_ala_xab/ris_kt15/th}{0.0}
\setval{case/svp/gmt_amino20x4_ala_xab/ris_kt15/tlast}{1}
\setval{case/svp/gmt_amino20x4_ala_xab/ris_kt15/tnonfock}{1}
\setval{case/svp/gmt_amino20x4_ala_xab/ris_noH/E}{-494.9262}
\setval{case/svp/gmt_amino20x4_ala_xab/ris_noH/N}{14}
\setval{case/svp/gmt_amino20x4_ala_xab/ris_noH/Nn}{8}
\setval{case/svp/gmt_amino20x4_ala_xab/ris_noH/Nw}{6}
\setval{case/svp/gmt_amino20x4_ala_xab/ris_noH/dEmin}{0.00}
\setval{case/svp/gmt_amino20x4_ala_xab/ris_noH/gn}{0.0}
\setval{case/svp/gmt_amino20x4_ala_xab/ris_noH/gsw}{0.0}
\setval{case/svp/gmt_amino20x4_ala_xab/ris_noH/nao}{200}
\setval{case/svp/gmt_amino20x4_ala_xab/ris_noH/status}{converged}
\setval{case/svp/gmt_amino20x4_ala_xab/ris_noH/t}{11}
\setval{case/svp/gmt_amino20x4_ala_xab/ris_noH/tfirst}{1}
\setval{case/svp/gmt_amino20x4_ala_xab/ris_noH/tfock}{9}
\setval{case/svp/gmt_amino20x4_ala_xab/ris_noH/th}{0.0}
\setval{case/svp/gmt_amino20x4_ala_xab/ris_noH/tlast}{1}
\setval{case/svp/gmt_amino20x4_ala_xab/ris_noH/tnonfock}{2}
\setval{case/svp/gmt_amino20x4_asp_xau/diag/E}{-683.1793}
\setval{case/svp/gmt_amino20x4_asp_xau/diag/N}{19}
\setval{case/svp/gmt_amino20x4_asp_xau/diag/Nn}{12}
\setval{case/svp/gmt_amino20x4_asp_xau/diag/Nw}{7}
\setval{case/svp/gmt_amino20x4_asp_xau/diag/dEmin}{0.00}
\setval{case/svp/gmt_amino20x4_asp_xau/diag/gn}{0.0}
\setval{case/svp/gmt_amino20x4_asp_xau/diag/gsw}{0.0}
\setval{case/svp/gmt_amino20x4_asp_xau/diag/nao}{242}
\setval{case/svp/gmt_amino20x4_asp_xau/diag/status}{converged}
\setval{case/svp/gmt_amino20x4_asp_xau/diag/t}{13}
\setval{case/svp/gmt_amino20x4_asp_xau/diag/tfirst}{1}
\setval{case/svp/gmt_amino20x4_asp_xau/diag/tfock}{13}
\setval{case/svp/gmt_amino20x4_asp_xau/diag/th}{0.0}
\setval{case/svp/gmt_amino20x4_asp_xau/diag/tlast}{1}
\setval{case/svp/gmt_amino20x4_asp_xau/diag/tnonfock}{0}
\setval{case/svp/gmt_amino20x4_asp_xau/diis/E}{-683.1793}
\setval{case/svp/gmt_amino20x4_asp_xau/diis/N}{16}
\setval{case/svp/gmt_amino20x4_asp_xau/diis/dEmin}{0.00}
\setval{case/svp/gmt_amino20x4_asp_xau/diis/gn}{0.0}
\setval{case/svp/gmt_amino20x4_asp_xau/diis/nao}{242}
\setval{case/svp/gmt_amino20x4_asp_xau/diis/status}{converged}
\setval{case/svp/gmt_amino20x4_asp_xau/diis/t}{11}
\setval{case/svp/gmt_amino20x4_asp_xau/diis/tfirst}{1}
\setval{case/svp/gmt_amino20x4_asp_xau/diis/tfock}{10}
\setval{case/svp/gmt_amino20x4_asp_xau/diis/th}{0.0}
\setval{case/svp/gmt_amino20x4_asp_xau/diis/tlast}{1}
\setval{case/svp/gmt_amino20x4_asp_xau/diis/tnonfock}{0}
\setval{case/svp/gmt_amino20x4_asp_xau/ris_base/E}{-683.1793}
\setval{case/svp/gmt_amino20x4_asp_xau/ris_base/N}{13}
\setval{case/svp/gmt_amino20x4_asp_xau/ris_base/Nn}{6}
\setval{case/svp/gmt_amino20x4_asp_xau/ris_base/Nw}{7}
\setval{case/svp/gmt_amino20x4_asp_xau/ris_base/dEmin}{0.00}
\setval{case/svp/gmt_amino20x4_asp_xau/ris_base/gn}{0.0}
\setval{case/svp/gmt_amino20x4_asp_xau/ris_base/gsw}{0.0}
\setval{case/svp/gmt_amino20x4_asp_xau/ris_base/nao}{242}
\setval{case/svp/gmt_amino20x4_asp_xau/ris_base/status}{converged}
\setval{case/svp/gmt_amino20x4_asp_xau/ris_base/t}{14}
\setval{case/svp/gmt_amino20x4_asp_xau/ris_base/tfirst}{1}
\setval{case/svp/gmt_amino20x4_asp_xau/ris_base/tfock}{9}
\setval{case/svp/gmt_amino20x4_asp_xau/ris_base/th}{0.0}
\setval{case/svp/gmt_amino20x4_asp_xau/ris_base/tlast}{1}
\setval{case/svp/gmt_amino20x4_asp_xau/ris_base/tnonfock}{5}
\setval{case/svp/gmt_amino20x4_asp_xau/ris_kt15/E}{-683.1793}
\setval{case/svp/gmt_amino20x4_asp_xau/ris_kt15/N}{13}
\setval{case/svp/gmt_amino20x4_asp_xau/ris_kt15/Nn}{6}
\setval{case/svp/gmt_amino20x4_asp_xau/ris_kt15/Nw}{7}
\setval{case/svp/gmt_amino20x4_asp_xau/ris_kt15/dEmin}{0.00}
\setval{case/svp/gmt_amino20x4_asp_xau/ris_kt15/gn}{0.0}
\setval{case/svp/gmt_amino20x4_asp_xau/ris_kt15/gsw}{0.0}
\setval{case/svp/gmt_amino20x4_asp_xau/ris_kt15/nao}{242}
\setval{case/svp/gmt_amino20x4_asp_xau/ris_kt15/status}{converged}
\setval{case/svp/gmt_amino20x4_asp_xau/ris_kt15/t}{11}
\setval{case/svp/gmt_amino20x4_asp_xau/ris_kt15/tfirst}{1}
\setval{case/svp/gmt_amino20x4_asp_xau/ris_kt15/tfock}{9}
\setval{case/svp/gmt_amino20x4_asp_xau/ris_kt15/th}{0.0}
\setval{case/svp/gmt_amino20x4_asp_xau/ris_kt15/tlast}{1}
\setval{case/svp/gmt_amino20x4_asp_xau/ris_kt15/tnonfock}{2}
\setval{case/svp/gmt_amino20x4_asp_xau/ris_noH/E}{-683.1793}
\setval{case/svp/gmt_amino20x4_asp_xau/ris_noH/N}{14}
\setval{case/svp/gmt_amino20x4_asp_xau/ris_noH/Nn}{7}
\setval{case/svp/gmt_amino20x4_asp_xau/ris_noH/Nw}{7}
\setval{case/svp/gmt_amino20x4_asp_xau/ris_noH/dEmin}{0.00}
\setval{case/svp/gmt_amino20x4_asp_xau/ris_noH/gn}{0.0}
\setval{case/svp/gmt_amino20x4_asp_xau/ris_noH/gsw}{0.0}
\setval{case/svp/gmt_amino20x4_asp_xau/ris_noH/nao}{242}
\setval{case/svp/gmt_amino20x4_asp_xau/ris_noH/status}{converged}
\setval{case/svp/gmt_amino20x4_asp_xau/ris_noH/t}{11}
\setval{case/svp/gmt_amino20x4_asp_xau/ris_noH/tfirst}{1}
\setval{case/svp/gmt_amino20x4_asp_xau/ris_noH/tfock}{9}
\setval{case/svp/gmt_amino20x4_asp_xau/ris_noH/th}{0.0}
\setval{case/svp/gmt_amino20x4_asp_xau/ris_noH/tlast}{1}
\setval{case/svp/gmt_amino20x4_asp_xau/ris_noH/tnonfock}{2}
\setval{case/svp/gmt_c60iso_1/diag/E}{-2282.0723}
\setval{case/svp/gmt_c60iso_1/diag/N}{15}
\setval{case/svp/gmt_c60iso_1/diag/Nn}{10}
\setval{case/svp/gmt_c60iso_1/diag/Nw}{5}
\setval{case/svp/gmt_c60iso_1/diag/dEmin}{0.00}
\setval{case/svp/gmt_c60iso_1/diag/gn}{0.0}
\setval{case/svp/gmt_c60iso_1/diag/gsw}{0.0}
\setval{case/svp/gmt_c60iso_1/diag/nao}{840}
\setval{case/svp/gmt_c60iso_1/diag/status}{converged}
\setval{case/svp/gmt_c60iso_1/diag/t}{34}
\setval{case/svp/gmt_c60iso_1/diag/tfirst}{3}
\setval{case/svp/gmt_c60iso_1/diag/tfock}{33}
\setval{case/svp/gmt_c60iso_1/diag/th}{0.0}
\setval{case/svp/gmt_c60iso_1/diag/tlast}{1}
\setval{case/svp/gmt_c60iso_1/diag/tnonfock}{1}
\setval{case/svp/gmt_c60iso_1/diis/E}{-2282.0723}
\setval{case/svp/gmt_c60iso_1/diis/N}{12}
\setval{case/svp/gmt_c60iso_1/diis/dEmin}{0.00}
\setval{case/svp/gmt_c60iso_1/diis/gn}{0.0}
\setval{case/svp/gmt_c60iso_1/diis/nao}{840}
\setval{case/svp/gmt_c60iso_1/diis/status}{converged}
\setval{case/svp/gmt_c60iso_1/diis/t}{28}
\setval{case/svp/gmt_c60iso_1/diis/tfirst}{3}
\setval{case/svp/gmt_c60iso_1/diis/tfock}{27}
\setval{case/svp/gmt_c60iso_1/diis/th}{0.0}
\setval{case/svp/gmt_c60iso_1/diis/tlast}{1}
\setval{case/svp/gmt_c60iso_1/diis/tnonfock}{1}
\setval{case/svp/gmt_c60iso_1/ris_base/E}{-2282.0723}
\setval{case/svp/gmt_c60iso_1/ris_base/N}{10}
\setval{case/svp/gmt_c60iso_1/ris_base/Nn}{5}
\setval{case/svp/gmt_c60iso_1/ris_base/Nw}{5}
\setval{case/svp/gmt_c60iso_1/ris_base/dEmin}{0.00}
\setval{case/svp/gmt_c60iso_1/ris_base/gn}{0.0}
\setval{case/svp/gmt_c60iso_1/ris_base/gsw}{0.0}
\setval{case/svp/gmt_c60iso_1/ris_base/nao}{840}
\setval{case/svp/gmt_c60iso_1/ris_base/status}{converged}
\setval{case/svp/gmt_c60iso_1/ris_base/t}{30}
\setval{case/svp/gmt_c60iso_1/ris_base/tfirst}{3}
\setval{case/svp/gmt_c60iso_1/ris_base/tfock}{24}
\setval{case/svp/gmt_c60iso_1/ris_base/th}{0.0}
\setval{case/svp/gmt_c60iso_1/ris_base/tlast}{1}
\setval{case/svp/gmt_c60iso_1/ris_base/tnonfock}{6}
\setval{case/svp/gmt_c60iso_1/ris_kt15/E}{-2282.0723}
\setval{case/svp/gmt_c60iso_1/ris_kt15/N}{10}
\setval{case/svp/gmt_c60iso_1/ris_kt15/Nn}{5}
\setval{case/svp/gmt_c60iso_1/ris_kt15/Nw}{5}
\setval{case/svp/gmt_c60iso_1/ris_kt15/dEmin}{0.00}
\setval{case/svp/gmt_c60iso_1/ris_kt15/gn}{0.0}
\setval{case/svp/gmt_c60iso_1/ris_kt15/gsw}{0.0}
\setval{case/svp/gmt_c60iso_1/ris_kt15/nao}{840}
\setval{case/svp/gmt_c60iso_1/ris_kt15/status}{converged}
\setval{case/svp/gmt_c60iso_1/ris_kt15/t}{26}
\setval{case/svp/gmt_c60iso_1/ris_kt15/tfirst}{3}
\setval{case/svp/gmt_c60iso_1/ris_kt15/tfock}{24}
\setval{case/svp/gmt_c60iso_1/ris_kt15/th}{0.0}
\setval{case/svp/gmt_c60iso_1/ris_kt15/tlast}{1}
\setval{case/svp/gmt_c60iso_1/ris_kt15/tnonfock}{2}
\setval{case/svp/gmt_c60iso_1/ris_noH/E}{-2282.0723}
\setval{case/svp/gmt_c60iso_1/ris_noH/N}{10}
\setval{case/svp/gmt_c60iso_1/ris_noH/Nn}{5}
\setval{case/svp/gmt_c60iso_1/ris_noH/Nw}{5}
\setval{case/svp/gmt_c60iso_1/ris_noH/dEmin}{0.00}
\setval{case/svp/gmt_c60iso_1/ris_noH/gn}{0.0}
\setval{case/svp/gmt_c60iso_1/ris_noH/gsw}{0.0}
\setval{case/svp/gmt_c60iso_1/ris_noH/nao}{840}
\setval{case/svp/gmt_c60iso_1/ris_noH/status}{converged}
\setval{case/svp/gmt_c60iso_1/ris_noH/t}{26}
\setval{case/svp/gmt_c60iso_1/ris_noH/tfirst}{3}
\setval{case/svp/gmt_c60iso_1/ris_noH/tfock}{23}
\setval{case/svp/gmt_c60iso_1/ris_noH/th}{0.0}
\setval{case/svp/gmt_c60iso_1/ris_noH/tlast}{1}
\setval{case/svp/gmt_c60iso_1/ris_noH/tnonfock}{2}
\setval{case/svp/gmt_dc13_c20bowl/diag/E}{-760.0665}
\setval{case/svp/gmt_dc13_c20bowl/diag/N}{18}
\setval{case/svp/gmt_dc13_c20bowl/diag/Nn}{12}
\setval{case/svp/gmt_dc13_c20bowl/diag/Nw}{6}
\setval{case/svp/gmt_dc13_c20bowl/diag/dEmin}{0.00}
\setval{case/svp/gmt_dc13_c20bowl/diag/gn}{0.0}
\setval{case/svp/gmt_dc13_c20bowl/diag/gsw}{0.0}
\setval{case/svp/gmt_dc13_c20bowl/diag/nao}{280}
\setval{case/svp/gmt_dc13_c20bowl/diag/status}{converged}
\setval{case/svp/gmt_dc13_c20bowl/diag/t}{9}
\setval{case/svp/gmt_dc13_c20bowl/diag/tfirst}{0}
\setval{case/svp/gmt_dc13_c20bowl/diag/tfock}{9}
\setval{case/svp/gmt_dc13_c20bowl/diag/th}{0.0}
\setval{case/svp/gmt_dc13_c20bowl/diag/tlast}{0}
\setval{case/svp/gmt_dc13_c20bowl/diag/tnonfock}{0}
\setval{case/svp/gmt_dc13_c20bowl/diis/E}{-760.0665}
\setval{case/svp/gmt_dc13_c20bowl/diis/N}{15}
\setval{case/svp/gmt_dc13_c20bowl/diis/dEmin}{0.00}
\setval{case/svp/gmt_dc13_c20bowl/diis/gn}{0.0}
\setval{case/svp/gmt_dc13_c20bowl/diis/nao}{280}
\setval{case/svp/gmt_dc13_c20bowl/diis/status}{converged}
\setval{case/svp/gmt_dc13_c20bowl/diis/t}{8}
\setval{case/svp/gmt_dc13_c20bowl/diis/tfirst}{0}
\setval{case/svp/gmt_dc13_c20bowl/diis/tfock}{8}
\setval{case/svp/gmt_dc13_c20bowl/diis/th}{0.0}
\setval{case/svp/gmt_dc13_c20bowl/diis/tlast}{1}
\setval{case/svp/gmt_dc13_c20bowl/diis/tnonfock}{0}
\setval{case/svp/gmt_dc13_c20bowl/ris_base/E}{-760.0665}
\setval{case/svp/gmt_dc13_c20bowl/ris_base/N}{12}
\setval{case/svp/gmt_dc13_c20bowl/ris_base/Nn}{6}
\setval{case/svp/gmt_dc13_c20bowl/ris_base/Nw}{6}
\setval{case/svp/gmt_dc13_c20bowl/ris_base/dEmin}{0.00}
\setval{case/svp/gmt_dc13_c20bowl/ris_base/gn}{0.0}
\setval{case/svp/gmt_dc13_c20bowl/ris_base/gsw}{0.0}
\setval{case/svp/gmt_dc13_c20bowl/ris_base/nao}{280}
\setval{case/svp/gmt_dc13_c20bowl/ris_base/status}{converged}
\setval{case/svp/gmt_dc13_c20bowl/ris_base/t}{11}
\setval{case/svp/gmt_dc13_c20bowl/ris_base/tfirst}{0}
\setval{case/svp/gmt_dc13_c20bowl/ris_base/tfock}{6}
\setval{case/svp/gmt_dc13_c20bowl/ris_base/th}{0.0}
\setval{case/svp/gmt_dc13_c20bowl/ris_base/tlast}{0}
\setval{case/svp/gmt_dc13_c20bowl/ris_base/tnonfock}{5}
\setval{case/svp/gmt_dc13_c20bowl/ris_kt15/E}{-760.0665}
\setval{case/svp/gmt_dc13_c20bowl/ris_kt15/N}{11}
\setval{case/svp/gmt_dc13_c20bowl/ris_kt15/Nn}{5}
\setval{case/svp/gmt_dc13_c20bowl/ris_kt15/Nw}{6}
\setval{case/svp/gmt_dc13_c20bowl/ris_kt15/dEmin}{0.00}
\setval{case/svp/gmt_dc13_c20bowl/ris_kt15/gn}{0.0}
\setval{case/svp/gmt_dc13_c20bowl/ris_kt15/gsw}{0.0}
\setval{case/svp/gmt_dc13_c20bowl/ris_kt15/nao}{280}
\setval{case/svp/gmt_dc13_c20bowl/ris_kt15/status}{converged}
\setval{case/svp/gmt_dc13_c20bowl/ris_kt15/t}{7}
\setval{case/svp/gmt_dc13_c20bowl/ris_kt15/tfirst}{1}
\setval{case/svp/gmt_dc13_c20bowl/ris_kt15/tfock}{6}
\setval{case/svp/gmt_dc13_c20bowl/ris_kt15/th}{0.0}
\setval{case/svp/gmt_dc13_c20bowl/ris_kt15/tlast}{1}
\setval{case/svp/gmt_dc13_c20bowl/ris_kt15/tnonfock}{1}
\setval{case/svp/gmt_dc13_c20bowl/ris_noH/E}{-760.0665}
\setval{case/svp/gmt_dc13_c20bowl/ris_noH/N}{12}
\setval{case/svp/gmt_dc13_c20bowl/ris_noH/Nn}{6}
\setval{case/svp/gmt_dc13_c20bowl/ris_noH/Nw}{6}
\setval{case/svp/gmt_dc13_c20bowl/ris_noH/dEmin}{0.00}
\setval{case/svp/gmt_dc13_c20bowl/ris_noH/gn}{0.0}
\setval{case/svp/gmt_dc13_c20bowl/ris_noH/gsw}{0.0}
\setval{case/svp/gmt_dc13_c20bowl/ris_noH/nao}{280}
\setval{case/svp/gmt_dc13_c20bowl/ris_noH/status}{converged}
\setval{case/svp/gmt_dc13_c20bowl/ris_noH/t}{10}
\setval{case/svp/gmt_dc13_c20bowl/ris_noH/tfirst}{1}
\setval{case/svp/gmt_dc13_c20bowl/ris_noH/tfock}{9}
\setval{case/svp/gmt_dc13_c20bowl/ris_noH/th}{0.0}
\setval{case/svp/gmt_dc13_c20bowl/ris_noH/tlast}{0}
\setval{case/svp/gmt_dc13_c20bowl/ris_noH/tnonfock}{1}
\setval{case/svp/gmt_dc13_omcb/diag/E}{-470.8025}
\setval{case/svp/gmt_dc13_omcb/diag/N}{14}
\setval{case/svp/gmt_dc13_omcb/diag/Nn}{8}
\setval{case/svp/gmt_dc13_omcb/diag/Nw}{6}
\setval{case/svp/gmt_dc13_omcb/diag/dEmin}{0.00}
\setval{case/svp/gmt_dc13_omcb/diag/gn}{0.0}
\setval{case/svp/gmt_dc13_omcb/diag/gsw}{0.0}
\setval{case/svp/gmt_dc13_omcb/diag/nao}{288}
\setval{case/svp/gmt_dc13_omcb/diag/status}{converged}
\setval{case/svp/gmt_dc13_omcb/diag/t}{10}
\setval{case/svp/gmt_dc13_omcb/diag/tfirst}{1}
\setval{case/svp/gmt_dc13_omcb/diag/tfock}{10}
\setval{case/svp/gmt_dc13_omcb/diag/th}{0.0}
\setval{case/svp/gmt_dc13_omcb/diag/tlast}{1}
\setval{case/svp/gmt_dc13_omcb/diag/tnonfock}{0}
\setval{case/svp/gmt_dc13_omcb/diis/E}{-470.8025}
\setval{case/svp/gmt_dc13_omcb/diis/N}{11}
\setval{case/svp/gmt_dc13_omcb/diis/dEmin}{0.00}
\setval{case/svp/gmt_dc13_omcb/diis/gn}{0.0}
\setval{case/svp/gmt_dc13_omcb/diis/nao}{288}
\setval{case/svp/gmt_dc13_omcb/diis/status}{converged}
\setval{case/svp/gmt_dc13_omcb/diis/t}{8}
\setval{case/svp/gmt_dc13_omcb/diis/tfirst}{1}
\setval{case/svp/gmt_dc13_omcb/diis/tfock}{8}
\setval{case/svp/gmt_dc13_omcb/diis/th}{0.0}
\setval{case/svp/gmt_dc13_omcb/diis/tlast}{1}
\setval{case/svp/gmt_dc13_omcb/diis/tnonfock}{0}
\setval{case/svp/gmt_dc13_omcb/ris_base/E}{-470.8025}
\setval{case/svp/gmt_dc13_omcb/ris_base/N}{11}
\setval{case/svp/gmt_dc13_omcb/ris_base/Nn}{5}
\setval{case/svp/gmt_dc13_omcb/ris_base/Nw}{6}
\setval{case/svp/gmt_dc13_omcb/ris_base/dEmin}{0.00}
\setval{case/svp/gmt_dc13_omcb/ris_base/gn}{0.0}
\setval{case/svp/gmt_dc13_omcb/ris_base/gsw}{0.0}
\setval{case/svp/gmt_dc13_omcb/ris_base/nao}{288}
\setval{case/svp/gmt_dc13_omcb/ris_base/status}{converged}
\setval{case/svp/gmt_dc13_omcb/ris_base/t}{16}
\setval{case/svp/gmt_dc13_omcb/ris_base/tfirst}{1}
\setval{case/svp/gmt_dc13_omcb/ris_base/tfock}{7}
\setval{case/svp/gmt_dc13_omcb/ris_base/th}{0.0}
\setval{case/svp/gmt_dc13_omcb/ris_base/tlast}{1}
\setval{case/svp/gmt_dc13_omcb/ris_base/tnonfock}{9}
\setval{case/svp/gmt_dc13_omcb/ris_kt15/E}{-470.8025}
\setval{case/svp/gmt_dc13_omcb/ris_kt15/N}{11}
\setval{case/svp/gmt_dc13_omcb/ris_kt15/Nn}{5}
\setval{case/svp/gmt_dc13_omcb/ris_kt15/Nw}{6}
\setval{case/svp/gmt_dc13_omcb/ris_kt15/dEmin}{0.00}
\setval{case/svp/gmt_dc13_omcb/ris_kt15/gn}{0.0}
\setval{case/svp/gmt_dc13_omcb/ris_kt15/gsw}{0.0}
\setval{case/svp/gmt_dc13_omcb/ris_kt15/nao}{288}
\setval{case/svp/gmt_dc13_omcb/ris_kt15/status}{converged}
\setval{case/svp/gmt_dc13_omcb/ris_kt15/t}{10}
\setval{case/svp/gmt_dc13_omcb/ris_kt15/tfirst}{1}
\setval{case/svp/gmt_dc13_omcb/ris_kt15/tfock}{8}
\setval{case/svp/gmt_dc13_omcb/ris_kt15/th}{0.0}
\setval{case/svp/gmt_dc13_omcb/ris_kt15/tlast}{1}
\setval{case/svp/gmt_dc13_omcb/ris_kt15/tnonfock}{1}
\setval{case/svp/gmt_dc13_omcb/ris_noH/E}{-470.8025}
\setval{case/svp/gmt_dc13_omcb/ris_noH/N}{12}
\setval{case/svp/gmt_dc13_omcb/ris_noH/Nn}{6}
\setval{case/svp/gmt_dc13_omcb/ris_noH/Nw}{6}
\setval{case/svp/gmt_dc13_omcb/ris_noH/dEmin}{0.00}
\setval{case/svp/gmt_dc13_omcb/ris_noH/gn}{0.0}
\setval{case/svp/gmt_dc13_omcb/ris_noH/gsw}{0.0}
\setval{case/svp/gmt_dc13_omcb/ris_noH/nao}{288}
\setval{case/svp/gmt_dc13_omcb/ris_noH/status}{converged}
\setval{case/svp/gmt_dc13_omcb/ris_noH/t}{13}
\setval{case/svp/gmt_dc13_omcb/ris_noH/tfirst}{1}
\setval{case/svp/gmt_dc13_omcb/ris_noH/tfock}{11}
\setval{case/svp/gmt_dc13_omcb/ris_noH/th}{0.0}
\setval{case/svp/gmt_dc13_omcb/ris_noH/tlast}{1}
\setval{case/svp/gmt_dc13_omcb/ris_noH/tnonfock}{1}
\setval{case/svp/gmt_g2rc_88/diag/E}{-155.6699}
\setval{case/svp/gmt_g2rc_88/diag/N}{12}
\setval{case/svp/gmt_g2rc_88/diag/Nn}{8}
\setval{case/svp/gmt_g2rc_88/diag/Nw}{4}
\setval{case/svp/gmt_g2rc_88/diag/dEmin}{0.00}
\setval{case/svp/gmt_g2rc_88/diag/gn}{0.0}
\setval{case/svp/gmt_g2rc_88/diag/gsw}{0.0}
\setval{case/svp/gmt_g2rc_88/diag/nao}{86}
\setval{case/svp/gmt_g2rc_88/diag/status}{converged}
\setval{case/svp/gmt_g2rc_88/diag/t}{6}
\setval{case/svp/gmt_g2rc_88/diag/tfirst}{0}
\setval{case/svp/gmt_g2rc_88/diag/tfock}{6}
\setval{case/svp/gmt_g2rc_88/diag/th}{0.0}
\setval{case/svp/gmt_g2rc_88/diag/tlast}{1}
\setval{case/svp/gmt_g2rc_88/diag/tnonfock}{0}
\setval{case/svp/gmt_g2rc_88/diis/E}{-155.6699}
\setval{case/svp/gmt_g2rc_88/diis/N}{10}
\setval{case/svp/gmt_g2rc_88/diis/dEmin}{0.00}
\setval{case/svp/gmt_g2rc_88/diis/gn}{0.0}
\setval{case/svp/gmt_g2rc_88/diis/nao}{86}
\setval{case/svp/gmt_g2rc_88/diis/status}{converged}
\setval{case/svp/gmt_g2rc_88/diis/t}{6}
\setval{case/svp/gmt_g2rc_88/diis/tfirst}{1}
\setval{case/svp/gmt_g2rc_88/diis/tfock}{5}
\setval{case/svp/gmt_g2rc_88/diis/th}{0.0}
\setval{case/svp/gmt_g2rc_88/diis/tlast}{1}
\setval{case/svp/gmt_g2rc_88/diis/tnonfock}{0}
\setval{case/svp/gmt_g2rc_88/ris_base/E}{-155.6699}
\setval{case/svp/gmt_g2rc_88/ris_base/N}{10}
\setval{case/svp/gmt_g2rc_88/ris_base/Nn}{6}
\setval{case/svp/gmt_g2rc_88/ris_base/Nw}{4}
\setval{case/svp/gmt_g2rc_88/ris_base/dEmin}{0.00}
\setval{case/svp/gmt_g2rc_88/ris_base/gn}{0.0}
\setval{case/svp/gmt_g2rc_88/ris_base/gsw}{0.0}
\setval{case/svp/gmt_g2rc_88/ris_base/nao}{86}
\setval{case/svp/gmt_g2rc_88/ris_base/status}{converged}
\setval{case/svp/gmt_g2rc_88/ris_base/t}{11}
\setval{case/svp/gmt_g2rc_88/ris_base/tfirst}{1}
\setval{case/svp/gmt_g2rc_88/ris_base/tfock}{5}
\setval{case/svp/gmt_g2rc_88/ris_base/th}{0.0}
\setval{case/svp/gmt_g2rc_88/ris_base/tlast}{1}
\setval{case/svp/gmt_g2rc_88/ris_base/tnonfock}{6}
\setval{case/svp/gmt_g2rc_88/ris_kt15/E}{-155.6699}
\setval{case/svp/gmt_g2rc_88/ris_kt15/N}{9}
\setval{case/svp/gmt_g2rc_88/ris_kt15/Nn}{5}
\setval{case/svp/gmt_g2rc_88/ris_kt15/Nw}{4}
\setval{case/svp/gmt_g2rc_88/ris_kt15/dEmin}{0.00}
\setval{case/svp/gmt_g2rc_88/ris_kt15/gn}{0.0}
\setval{case/svp/gmt_g2rc_88/ris_kt15/gsw}{0.0}
\setval{case/svp/gmt_g2rc_88/ris_kt15/nao}{86}
\setval{case/svp/gmt_g2rc_88/ris_kt15/status}{converged}
\setval{case/svp/gmt_g2rc_88/ris_kt15/t}{5}
\setval{case/svp/gmt_g2rc_88/ris_kt15/tfirst}{0}
\setval{case/svp/gmt_g2rc_88/ris_kt15/tfock}{5}
\setval{case/svp/gmt_g2rc_88/ris_kt15/th}{0.0}
\setval{case/svp/gmt_g2rc_88/ris_kt15/tlast}{1}
\setval{case/svp/gmt_g2rc_88/ris_kt15/tnonfock}{1}
\setval{case/svp/gmt_g2rc_88/ris_noH/E}{-155.6699}
\setval{case/svp/gmt_g2rc_88/ris_noH/N}{10}
\setval{case/svp/gmt_g2rc_88/ris_noH/Nn}{6}
\setval{case/svp/gmt_g2rc_88/ris_noH/Nw}{4}
\setval{case/svp/gmt_g2rc_88/ris_noH/dEmin}{0.00}
\setval{case/svp/gmt_g2rc_88/ris_noH/gn}{0.0}
\setval{case/svp/gmt_g2rc_88/ris_noH/gsw}{0.0}
\setval{case/svp/gmt_g2rc_88/ris_noH/nao}{86}
\setval{case/svp/gmt_g2rc_88/ris_noH/status}{converged}
\setval{case/svp/gmt_g2rc_88/ris_noH/t}{7}
\setval{case/svp/gmt_g2rc_88/ris_noH/tfirst}{0}
\setval{case/svp/gmt_g2rc_88/ris_noH/tfock}{5}
\setval{case/svp/gmt_g2rc_88/ris_noH/th}{0.0}
\setval{case/svp/gmt_g2rc_88/ris_noH/tlast}{1}
\setval{case/svp/gmt_g2rc_88/ris_noH/tnonfock}{1}
\setval{case/svp/gmt_idisp_pc22/diag/E}{-618.1306}
\setval{case/svp/gmt_idisp_pc22/diag/N}{15}
\setval{case/svp/gmt_idisp_pc22/diag/Nn}{10}
\setval{case/svp/gmt_idisp_pc22/diag/Nw}{5}
\setval{case/svp/gmt_idisp_pc22/diag/dEmin}{0.00}
\setval{case/svp/gmt_idisp_pc22/diag/gn}{0.0}
\setval{case/svp/gmt_idisp_pc22/diag/gsw}{0.0}
\setval{case/svp/gmt_idisp_pc22/diag/nao}{304}
\setval{case/svp/gmt_idisp_pc22/diag/status}{converged}
\setval{case/svp/gmt_idisp_pc22/diag/t}{11}
\setval{case/svp/gmt_idisp_pc22/diag/tfirst}{1}
\setval{case/svp/gmt_idisp_pc22/diag/tfock}{11}
\setval{case/svp/gmt_idisp_pc22/diag/th}{0.0}
\setval{case/svp/gmt_idisp_pc22/diag/tlast}{1}
\setval{case/svp/gmt_idisp_pc22/diag/tnonfock}{0}
\setval{case/svp/gmt_idisp_pc22/diis/E}{-618.1306}
\setval{case/svp/gmt_idisp_pc22/diis/N}{13}
\setval{case/svp/gmt_idisp_pc22/diis/dEmin}{0.00}
\setval{case/svp/gmt_idisp_pc22/diis/gn}{0.0}
\setval{case/svp/gmt_idisp_pc22/diis/nao}{304}
\setval{case/svp/gmt_idisp_pc22/diis/status}{converged}
\setval{case/svp/gmt_idisp_pc22/diis/t}{9}
\setval{case/svp/gmt_idisp_pc22/diis/tfirst}{1}
\setval{case/svp/gmt_idisp_pc22/diis/tfock}{9}
\setval{case/svp/gmt_idisp_pc22/diis/th}{0.0}
\setval{case/svp/gmt_idisp_pc22/diis/tlast}{1}
\setval{case/svp/gmt_idisp_pc22/diis/tnonfock}{0}
\setval{case/svp/gmt_idisp_pc22/ris_base/E}{-618.1306}
\setval{case/svp/gmt_idisp_pc22/ris_base/N}{11}
\setval{case/svp/gmt_idisp_pc22/ris_base/Nn}{6}
\setval{case/svp/gmt_idisp_pc22/ris_base/Nw}{5}
\setval{case/svp/gmt_idisp_pc22/ris_base/dEmin}{0.00}
\setval{case/svp/gmt_idisp_pc22/ris_base/gn}{0.0}
\setval{case/svp/gmt_idisp_pc22/ris_base/gsw}{0.0}
\setval{case/svp/gmt_idisp_pc22/ris_base/nao}{304}
\setval{case/svp/gmt_idisp_pc22/ris_base/status}{converged}
\setval{case/svp/gmt_idisp_pc22/ris_base/t}{13}
\setval{case/svp/gmt_idisp_pc22/ris_base/tfirst}{1}
\setval{case/svp/gmt_idisp_pc22/ris_base/tfock}{8}
\setval{case/svp/gmt_idisp_pc22/ris_base/th}{0.0}
\setval{case/svp/gmt_idisp_pc22/ris_base/tlast}{1}
\setval{case/svp/gmt_idisp_pc22/ris_base/tnonfock}{5}
\setval{case/svp/gmt_idisp_pc22/ris_kt15/E}{-618.1306}
\setval{case/svp/gmt_idisp_pc22/ris_kt15/N}{11}
\setval{case/svp/gmt_idisp_pc22/ris_kt15/Nn}{6}
\setval{case/svp/gmt_idisp_pc22/ris_kt15/Nw}{5}
\setval{case/svp/gmt_idisp_pc22/ris_kt15/dEmin}{0.00}
\setval{case/svp/gmt_idisp_pc22/ris_kt15/gn}{0.0}
\setval{case/svp/gmt_idisp_pc22/ris_kt15/gsw}{0.0}
\setval{case/svp/gmt_idisp_pc22/ris_kt15/nao}{304}
\setval{case/svp/gmt_idisp_pc22/ris_kt15/status}{converged}
\setval{case/svp/gmt_idisp_pc22/ris_kt15/t}{9}
\setval{case/svp/gmt_idisp_pc22/ris_kt15/tfirst}{1}
\setval{case/svp/gmt_idisp_pc22/ris_kt15/tfock}{8}
\setval{case/svp/gmt_idisp_pc22/ris_kt15/th}{0.0}
\setval{case/svp/gmt_idisp_pc22/ris_kt15/tlast}{1}
\setval{case/svp/gmt_idisp_pc22/ris_kt15/tnonfock}{1}
\setval{case/svp/gmt_idisp_pc22/ris_noH/E}{-618.1306}
\setval{case/svp/gmt_idisp_pc22/ris_noH/N}{11}
\setval{case/svp/gmt_idisp_pc22/ris_noH/Nn}{6}
\setval{case/svp/gmt_idisp_pc22/ris_noH/Nw}{5}
\setval{case/svp/gmt_idisp_pc22/ris_noH/dEmin}{0.00}
\setval{case/svp/gmt_idisp_pc22/ris_noH/gn}{0.0}
\setval{case/svp/gmt_idisp_pc22/ris_noH/gsw}{0.0}
\setval{case/svp/gmt_idisp_pc22/ris_noH/nao}{304}
\setval{case/svp/gmt_idisp_pc22/ris_noH/status}{converged}
\setval{case/svp/gmt_idisp_pc22/ris_noH/t}{9}
\setval{case/svp/gmt_idisp_pc22/ris_noH/tfirst}{1}
\setval{case/svp/gmt_idisp_pc22/ris_noH/tfock}{8}
\setval{case/svp/gmt_idisp_pc22/ris_noH/th}{0.0}
\setval{case/svp/gmt_idisp_pc22/ris_noH/tlast}{1}
\setval{case/svp/gmt_idisp_pc22/ris_noH/tnonfock}{1}
\setval{case/svp/gmt_isol24_i1p/diag/E}{-1314.2666}
\setval{case/svp/gmt_isol24_i1p/diag/N}{19}
\setval{case/svp/gmt_isol24_i1p/diag/Nn}{12}
\setval{case/svp/gmt_isol24_i1p/diag/Nw}{7}
\setval{case/svp/gmt_isol24_i1p/diag/dEmin}{0.00}
\setval{case/svp/gmt_isol24_i1p/diag/gn}{0.0}
\setval{case/svp/gmt_isol24_i1p/diag/gsw}{0.0}
\setval{case/svp/gmt_isol24_i1p/diag/nao}{630}
\setval{case/svp/gmt_isol24_i1p/diag/status}{converged}
\setval{case/svp/gmt_isol24_i1p/diag/t}{24}
\setval{case/svp/gmt_isol24_i1p/diag/tfirst}{2}
\setval{case/svp/gmt_isol24_i1p/diag/tfock}{24}
\setval{case/svp/gmt_isol24_i1p/diag/th}{0.0}
\setval{case/svp/gmt_isol24_i1p/diag/tlast}{1}
\setval{case/svp/gmt_isol24_i1p/diag/tnonfock}{1}
\setval{case/svp/gmt_isol24_i1p/diis/E}{-1314.2666}
\setval{case/svp/gmt_isol24_i1p/diis/N}{18}
\setval{case/svp/gmt_isol24_i1p/diis/dEmin}{0.00}
\setval{case/svp/gmt_isol24_i1p/diis/gn}{0.0}
\setval{case/svp/gmt_isol24_i1p/diis/nao}{630}
\setval{case/svp/gmt_isol24_i1p/diis/status}{converged}
\setval{case/svp/gmt_isol24_i1p/diis/t}{21}
\setval{case/svp/gmt_isol24_i1p/diis/tfirst}{1}
\setval{case/svp/gmt_isol24_i1p/diis/tfock}{21}
\setval{case/svp/gmt_isol24_i1p/diis/th}{0.0}
\setval{case/svp/gmt_isol24_i1p/diis/tlast}{1}
\setval{case/svp/gmt_isol24_i1p/diis/tnonfock}{0}
\setval{case/svp/gmt_isol24_i1p/ris_base/E}{-1314.2666}
\setval{case/svp/gmt_isol24_i1p/ris_base/N}{13}
\setval{case/svp/gmt_isol24_i1p/ris_base/Nn}{6}
\setval{case/svp/gmt_isol24_i1p/ris_base/Nw}{7}
\setval{case/svp/gmt_isol24_i1p/ris_base/dEmin}{0.00}
\setval{case/svp/gmt_isol24_i1p/ris_base/gn}{0.0}
\setval{case/svp/gmt_isol24_i1p/ris_base/gsw}{0.0}
\setval{case/svp/gmt_isol24_i1p/ris_base/nao}{630}
\setval{case/svp/gmt_isol24_i1p/ris_base/status}{converged}
\setval{case/svp/gmt_isol24_i1p/ris_base/t}{22}
\setval{case/svp/gmt_isol24_i1p/ris_base/tfirst}{1}
\setval{case/svp/gmt_isol24_i1p/ris_base/tfock}{17}
\setval{case/svp/gmt_isol24_i1p/ris_base/th}{0.0}
\setval{case/svp/gmt_isol24_i1p/ris_base/tlast}{1}
\setval{case/svp/gmt_isol24_i1p/ris_base/tnonfock}{5}
\setval{case/svp/gmt_isol24_i1p/ris_kt15/E}{-1314.2666}
\setval{case/svp/gmt_isol24_i1p/ris_kt15/N}{13}
\setval{case/svp/gmt_isol24_i1p/ris_kt15/Nn}{6}
\setval{case/svp/gmt_isol24_i1p/ris_kt15/Nw}{7}
\setval{case/svp/gmt_isol24_i1p/ris_kt15/dEmin}{0.00}
\setval{case/svp/gmt_isol24_i1p/ris_kt15/gn}{0.0}
\setval{case/svp/gmt_isol24_i1p/ris_kt15/gsw}{0.0}
\setval{case/svp/gmt_isol24_i1p/ris_kt15/nao}{630}
\setval{case/svp/gmt_isol24_i1p/ris_kt15/status}{converged}
\setval{case/svp/gmt_isol24_i1p/ris_kt15/t}{18}
\setval{case/svp/gmt_isol24_i1p/ris_kt15/tfirst}{1}
\setval{case/svp/gmt_isol24_i1p/ris_kt15/tfock}{16}
\setval{case/svp/gmt_isol24_i1p/ris_kt15/th}{0.0}
\setval{case/svp/gmt_isol24_i1p/ris_kt15/tlast}{1}
\setval{case/svp/gmt_isol24_i1p/ris_kt15/tnonfock}{2}
\setval{case/svp/gmt_isol24_i1p/ris_noH/E}{-1314.2666}
\setval{case/svp/gmt_isol24_i1p/ris_noH/N}{15}
\setval{case/svp/gmt_isol24_i1p/ris_noH/Nn}{8}
\setval{case/svp/gmt_isol24_i1p/ris_noH/Nw}{7}
\setval{case/svp/gmt_isol24_i1p/ris_noH/dEmin}{0.00}
\setval{case/svp/gmt_isol24_i1p/ris_noH/gn}{0.0}
\setval{case/svp/gmt_isol24_i1p/ris_noH/gsw}{0.0}
\setval{case/svp/gmt_isol24_i1p/ris_noH/nao}{630}
\setval{case/svp/gmt_isol24_i1p/ris_noH/status}{converged}
\setval{case/svp/gmt_isol24_i1p/ris_noH/t}{21}
\setval{case/svp/gmt_isol24_i1p/ris_noH/tfirst}{1}
\setval{case/svp/gmt_isol24_i1p/ris_noH/tfock}{19}
\setval{case/svp/gmt_isol24_i1p/ris_noH/th}{0.0}
\setval{case/svp/gmt_isol24_i1p/ris_noH/tlast}{1}
\setval{case/svp/gmt_isol24_i1p/ris_noH/tnonfock}{2}
\setval{case/svp/gmt_isol24_i5p/diag/E}{-655.1373}
\setval{case/svp/gmt_isol24_i5p/diag/N}{17}
\setval{case/svp/gmt_isol24_i5p/diag/Nn}{10}
\setval{case/svp/gmt_isol24_i5p/diag/Nw}{7}
\setval{case/svp/gmt_isol24_i5p/diag/dEmin}{0.00}
\setval{case/svp/gmt_isol24_i5p/diag/gn}{0.0}
\setval{case/svp/gmt_isol24_i5p/diag/gsw}{0.0}
\setval{case/svp/gmt_isol24_i5p/diag/nao}{304}
\setval{case/svp/gmt_isol24_i5p/diag/status}{converged}
\setval{case/svp/gmt_isol24_i5p/diag/t}{14}
\setval{case/svp/gmt_isol24_i5p/diag/tfirst}{1}
\setval{case/svp/gmt_isol24_i5p/diag/tfock}{14}
\setval{case/svp/gmt_isol24_i5p/diag/th}{0.0}
\setval{case/svp/gmt_isol24_i5p/diag/tlast}{1}
\setval{case/svp/gmt_isol24_i5p/diag/tnonfock}{0}
\setval{case/svp/gmt_isol24_i5p/diis/E}{-655.1373}
\setval{case/svp/gmt_isol24_i5p/diis/N}{16}
\setval{case/svp/gmt_isol24_i5p/diis/dEmin}{0.00}
\setval{case/svp/gmt_isol24_i5p/diis/gn}{0.0}
\setval{case/svp/gmt_isol24_i5p/diis/nao}{304}
\setval{case/svp/gmt_isol24_i5p/diis/status}{converged}
\setval{case/svp/gmt_isol24_i5p/diis/t}{13}
\setval{case/svp/gmt_isol24_i5p/diis/tfirst}{1}
\setval{case/svp/gmt_isol24_i5p/diis/tfock}{13}
\setval{case/svp/gmt_isol24_i5p/diis/th}{0.0}
\setval{case/svp/gmt_isol24_i5p/diis/tlast}{1}
\setval{case/svp/gmt_isol24_i5p/diis/tnonfock}{0}
\setval{case/svp/gmt_isol24_i5p/ris_base/E}{-655.1373}
\setval{case/svp/gmt_isol24_i5p/ris_base/N}{13}
\setval{case/svp/gmt_isol24_i5p/ris_base/Nn}{6}
\setval{case/svp/gmt_isol24_i5p/ris_base/Nw}{7}
\setval{case/svp/gmt_isol24_i5p/ris_base/dEmin}{0.00}
\setval{case/svp/gmt_isol24_i5p/ris_base/gn}{0.0}
\setval{case/svp/gmt_isol24_i5p/ris_base/gsw}{0.0}
\setval{case/svp/gmt_isol24_i5p/ris_base/nao}{304}
\setval{case/svp/gmt_isol24_i5p/ris_base/status}{converged}
\setval{case/svp/gmt_isol24_i5p/ris_base/t}{15}
\setval{case/svp/gmt_isol24_i5p/ris_base/tfirst}{1}
\setval{case/svp/gmt_isol24_i5p/ris_base/tfock}{10}
\setval{case/svp/gmt_isol24_i5p/ris_base/th}{0.0}
\setval{case/svp/gmt_isol24_i5p/ris_base/tlast}{1}
\setval{case/svp/gmt_isol24_i5p/ris_base/tnonfock}{5}
\setval{case/svp/gmt_isol24_i5p/ris_kt15/E}{-655.1373}
\setval{case/svp/gmt_isol24_i5p/ris_kt15/N}{12}
\setval{case/svp/gmt_isol24_i5p/ris_kt15/Nn}{5}
\setval{case/svp/gmt_isol24_i5p/ris_kt15/Nw}{7}
\setval{case/svp/gmt_isol24_i5p/ris_kt15/dEmin}{0.00}
\setval{case/svp/gmt_isol24_i5p/ris_kt15/gn}{0.0}
\setval{case/svp/gmt_isol24_i5p/ris_kt15/gsw}{0.0}
\setval{case/svp/gmt_isol24_i5p/ris_kt15/nao}{304}
\setval{case/svp/gmt_isol24_i5p/ris_kt15/status}{converged}
\setval{case/svp/gmt_isol24_i5p/ris_kt15/t}{10}
\setval{case/svp/gmt_isol24_i5p/ris_kt15/tfirst}{1}
\setval{case/svp/gmt_isol24_i5p/ris_kt15/tfock}{9}
\setval{case/svp/gmt_isol24_i5p/ris_kt15/th}{0.0}
\setval{case/svp/gmt_isol24_i5p/ris_kt15/tlast}{1}
\setval{case/svp/gmt_isol24_i5p/ris_kt15/tnonfock}{2}
\setval{case/svp/gmt_isol24_i5p/ris_noH/E}{-655.1373}
\setval{case/svp/gmt_isol24_i5p/ris_noH/N}{13}
\setval{case/svp/gmt_isol24_i5p/ris_noH/Nn}{6}
\setval{case/svp/gmt_isol24_i5p/ris_noH/Nw}{7}
\setval{case/svp/gmt_isol24_i5p/ris_noH/dEmin}{0.00}
\setval{case/svp/gmt_isol24_i5p/ris_noH/gn}{0.0}
\setval{case/svp/gmt_isol24_i5p/ris_noH/gsw}{0.0}
\setval{case/svp/gmt_isol24_i5p/ris_noH/nao}{304}
\setval{case/svp/gmt_isol24_i5p/ris_noH/status}{converged}
\setval{case/svp/gmt_isol24_i5p/ris_noH/t}{11}
\setval{case/svp/gmt_isol24_i5p/ris_noH/tfirst}{1}
\setval{case/svp/gmt_isol24_i5p/ris_noH/tfock}{10}
\setval{case/svp/gmt_isol24_i5p/ris_noH/th}{0.0}
\setval{case/svp/gmt_isol24_i5p/ris_noH/tlast}{1}
\setval{case/svp/gmt_isol24_i5p/ris_noH/tnonfock}{1}
\setval{case/svp/gmt_isol24_i7p/diag/E}{-853.7703}
\setval{case/svp/gmt_isol24_i7p/diag/N}{17}
\setval{case/svp/gmt_isol24_i7p/diag/Nn}{10}
\setval{case/svp/gmt_isol24_i7p/diag/Nw}{7}
\setval{case/svp/gmt_isol24_i7p/diag/dEmin}{0.00}
\setval{case/svp/gmt_isol24_i7p/diag/gn}{0.0}
\setval{case/svp/gmt_isol24_i7p/diag/gsw}{0.0}
\setval{case/svp/gmt_isol24_i7p/diag/nao}{444}
\setval{case/svp/gmt_isol24_i7p/diag/status}{converged}
\setval{case/svp/gmt_isol24_i7p/diag/t}{13}
\setval{case/svp/gmt_isol24_i7p/diag/tfirst}{1}
\setval{case/svp/gmt_isol24_i7p/diag/tfock}{13}
\setval{case/svp/gmt_isol24_i7p/diag/th}{0.0}
\setval{case/svp/gmt_isol24_i7p/diag/tlast}{1}
\setval{case/svp/gmt_isol24_i7p/diag/tnonfock}{0}
\setval{case/svp/gmt_isol24_i7p/diis/E}{-853.7703}
\setval{case/svp/gmt_isol24_i7p/diis/N}{15}
\setval{case/svp/gmt_isol24_i7p/diis/dEmin}{0.00}
\setval{case/svp/gmt_isol24_i7p/diis/gn}{0.0}
\setval{case/svp/gmt_isol24_i7p/diis/nao}{444}
\setval{case/svp/gmt_isol24_i7p/diis/status}{converged}
\setval{case/svp/gmt_isol24_i7p/diis/t}{13}
\setval{case/svp/gmt_isol24_i7p/diis/tfirst}{1}
\setval{case/svp/gmt_isol24_i7p/diis/tfock}{13}
\setval{case/svp/gmt_isol24_i7p/diis/th}{0.0}
\setval{case/svp/gmt_isol24_i7p/diis/tlast}{1}
\setval{case/svp/gmt_isol24_i7p/diis/tnonfock}{0}
\setval{case/svp/gmt_isol24_i7p/ris_base/E}{-853.7703}
\setval{case/svp/gmt_isol24_i7p/ris_base/N}{12}
\setval{case/svp/gmt_isol24_i7p/ris_base/Nn}{5}
\setval{case/svp/gmt_isol24_i7p/ris_base/Nw}{7}
\setval{case/svp/gmt_isol24_i7p/ris_base/dEmin}{0.00}
\setval{case/svp/gmt_isol24_i7p/ris_base/gn}{0.0}
\setval{case/svp/gmt_isol24_i7p/ris_base/gsw}{0.0}
\setval{case/svp/gmt_isol24_i7p/ris_base/nao}{444}
\setval{case/svp/gmt_isol24_i7p/ris_base/status}{converged}
\setval{case/svp/gmt_isol24_i7p/ris_base/t}{14}
\setval{case/svp/gmt_isol24_i7p/ris_base/tfirst}{1}
\setval{case/svp/gmt_isol24_i7p/ris_base/tfock}{9}
\setval{case/svp/gmt_isol24_i7p/ris_base/th}{0.0}
\setval{case/svp/gmt_isol24_i7p/ris_base/tlast}{1}
\setval{case/svp/gmt_isol24_i7p/ris_base/tnonfock}{5}
\setval{case/svp/gmt_isol24_i7p/ris_kt15/E}{-853.7703}
\setval{case/svp/gmt_isol24_i7p/ris_kt15/N}{12}
\setval{case/svp/gmt_isol24_i7p/ris_kt15/Nn}{5}
\setval{case/svp/gmt_isol24_i7p/ris_kt15/Nw}{7}
\setval{case/svp/gmt_isol24_i7p/ris_kt15/dEmin}{0.00}
\setval{case/svp/gmt_isol24_i7p/ris_kt15/gn}{0.0}
\setval{case/svp/gmt_isol24_i7p/ris_kt15/gsw}{0.0}
\setval{case/svp/gmt_isol24_i7p/ris_kt15/nao}{444}
\setval{case/svp/gmt_isol24_i7p/ris_kt15/status}{converged}
\setval{case/svp/gmt_isol24_i7p/ris_kt15/t}{10}
\setval{case/svp/gmt_isol24_i7p/ris_kt15/tfirst}{1}
\setval{case/svp/gmt_isol24_i7p/ris_kt15/tfock}{9}
\setval{case/svp/gmt_isol24_i7p/ris_kt15/th}{0.0}
\setval{case/svp/gmt_isol24_i7p/ris_kt15/tlast}{1}
\setval{case/svp/gmt_isol24_i7p/ris_kt15/tnonfock}{1}
\setval{case/svp/gmt_isol24_i7p/ris_noH/E}{-853.7703}
\setval{case/svp/gmt_isol24_i7p/ris_noH/N}{14}
\setval{case/svp/gmt_isol24_i7p/ris_noH/Nn}{7}
\setval{case/svp/gmt_isol24_i7p/ris_noH/Nw}{7}
\setval{case/svp/gmt_isol24_i7p/ris_noH/dEmin}{0.00}
\setval{case/svp/gmt_isol24_i7p/ris_noH/gn}{0.0}
\setval{case/svp/gmt_isol24_i7p/ris_noH/gsw}{0.0}
\setval{case/svp/gmt_isol24_i7p/ris_noH/nao}{444}
\setval{case/svp/gmt_isol24_i7p/ris_noH/status}{converged}
\setval{case/svp/gmt_isol24_i7p/ris_noH/t}{12}
\setval{case/svp/gmt_isol24_i7p/ris_noH/tfirst}{1}
\setval{case/svp/gmt_isol24_i7p/ris_noH/tfock}{11}
\setval{case/svp/gmt_isol24_i7p/ris_noH/th}{0.0}
\setval{case/svp/gmt_isol24_i7p/ris_noH/tlast}{1}
\setval{case/svp/gmt_isol24_i7p/ris_noH/tnonfock}{2}
\setval{case/svp/gmt_rse43_e42/diag/E}{-283.9082}
\setval{case/svp/gmt_rse43_e42/diag/N}{16}
\setval{case/svp/gmt_rse43_e42/diag/Nn}{10}
\setval{case/svp/gmt_rse43_e42/diag/Nw}{6}
\setval{case/svp/gmt_rse43_e42/diag/dEmin}{0.00}
\setval{case/svp/gmt_rse43_e42/diag/gn}{0.0}
\setval{case/svp/gmt_rse43_e42/diag/gsw}{0.0}
\setval{case/svp/gmt_rse43_e42/diag/nao}{95}
\setval{case/svp/gmt_rse43_e42/diag/status}{converged}
\setval{case/svp/gmt_rse43_e42/diag/t}{9}
\setval{case/svp/gmt_rse43_e42/diag/tfirst}{0}
\setval{case/svp/gmt_rse43_e42/diag/tfock}{9}
\setval{case/svp/gmt_rse43_e42/diag/th}{0.0}
\setval{case/svp/gmt_rse43_e42/diag/tlast}{1}
\setval{case/svp/gmt_rse43_e42/diag/tnonfock}{0}
\setval{case/svp/gmt_rse43_e42/diis/E}{-283.9082}
\setval{case/svp/gmt_rse43_e42/diis/N}{14}
\setval{case/svp/gmt_rse43_e42/diis/dEmin}{0.00}
\setval{case/svp/gmt_rse43_e42/diis/gn}{0.0}
\setval{case/svp/gmt_rse43_e42/diis/nao}{95}
\setval{case/svp/gmt_rse43_e42/diis/status}{converged}
\setval{case/svp/gmt_rse43_e42/diis/t}{8}
\setval{case/svp/gmt_rse43_e42/diis/tfirst}{1}
\setval{case/svp/gmt_rse43_e42/diis/tfock}{8}
\setval{case/svp/gmt_rse43_e42/diis/th}{0.0}
\setval{case/svp/gmt_rse43_e42/diis/tlast}{1}
\setval{case/svp/gmt_rse43_e42/diis/tnonfock}{0}
\setval{case/svp/gmt_rse43_e42/ris_base/E}{-283.9082}
\setval{case/svp/gmt_rse43_e42/ris_base/N}{12}
\setval{case/svp/gmt_rse43_e42/ris_base/Nn}{6}
\setval{case/svp/gmt_rse43_e42/ris_base/Nw}{6}
\setval{case/svp/gmt_rse43_e42/ris_base/dEmin}{0.00}
\setval{case/svp/gmt_rse43_e42/ris_base/gn}{0.0}
\setval{case/svp/gmt_rse43_e42/ris_base/gsw}{0.0}
\setval{case/svp/gmt_rse43_e42/ris_base/nao}{95}
\setval{case/svp/gmt_rse43_e42/ris_base/status}{converged}
\setval{case/svp/gmt_rse43_e42/ris_base/t}{12}
\setval{case/svp/gmt_rse43_e42/ris_base/tfirst}{0}
\setval{case/svp/gmt_rse43_e42/ris_base/tfock}{7}
\setval{case/svp/gmt_rse43_e42/ris_base/th}{0.0}
\setval{case/svp/gmt_rse43_e42/ris_base/tlast}{1}
\setval{case/svp/gmt_rse43_e42/ris_base/tnonfock}{5}
\setval{case/svp/gmt_rse43_e42/ris_kt15/E}{-283.9082}
\setval{case/svp/gmt_rse43_e42/ris_kt15/N}{12}
\setval{case/svp/gmt_rse43_e42/ris_kt15/Nn}{6}
\setval{case/svp/gmt_rse43_e42/ris_kt15/Nw}{6}
\setval{case/svp/gmt_rse43_e42/ris_kt15/dEmin}{0.00}
\setval{case/svp/gmt_rse43_e42/ris_kt15/gn}{0.0}
\setval{case/svp/gmt_rse43_e42/ris_kt15/gsw}{0.0}
\setval{case/svp/gmt_rse43_e42/ris_kt15/nao}{95}
\setval{case/svp/gmt_rse43_e42/ris_kt15/status}{converged}
\setval{case/svp/gmt_rse43_e42/ris_kt15/t}{8}
\setval{case/svp/gmt_rse43_e42/ris_kt15/tfirst}{1}
\setval{case/svp/gmt_rse43_e42/ris_kt15/tfock}{7}
\setval{case/svp/gmt_rse43_e42/ris_kt15/th}{0.0}
\setval{case/svp/gmt_rse43_e42/ris_kt15/tlast}{1}
\setval{case/svp/gmt_rse43_e42/ris_kt15/tnonfock}{1}
\setval{case/svp/gmt_rse43_e42/ris_noH/E}{-283.9082}
\setval{case/svp/gmt_rse43_e42/ris_noH/N}{13}
\setval{case/svp/gmt_rse43_e42/ris_noH/Nn}{7}
\setval{case/svp/gmt_rse43_e42/ris_noH/Nw}{6}
\setval{case/svp/gmt_rse43_e42/ris_noH/dEmin}{0.00}
\setval{case/svp/gmt_rse43_e42/ris_noH/gn}{0.0}
\setval{case/svp/gmt_rse43_e42/ris_noH/gsw}{0.0}
\setval{case/svp/gmt_rse43_e42/ris_noH/nao}{95}
\setval{case/svp/gmt_rse43_e42/ris_noH/status}{converged}
\setval{case/svp/gmt_rse43_e42/ris_noH/t}{9}
\setval{case/svp/gmt_rse43_e42/ris_noH/tfirst}{1}
\setval{case/svp/gmt_rse43_e42/ris_noH/tfock}{7}
\setval{case/svp/gmt_rse43_e42/ris_noH/th}{0.0}
\setval{case/svp/gmt_rse43_e42/ris_noH/tlast}{1}
\setval{case/svp/gmt_rse43_e42/ris_noH/tnonfock}{1}
\setval{case/svp/gmt_rse43_p19/diag/E}{-156.2370}
\setval{case/svp/gmt_rse43_p19/diag/N}{14}
\setval{case/svp/gmt_rse43_p19/diag/Nn}{10}
\setval{case/svp/gmt_rse43_p19/diag/Nw}{4}
\setval{case/svp/gmt_rse43_p19/diag/dEmin}{0.00}
\setval{case/svp/gmt_rse43_p19/diag/gn}{0.0}
\setval{case/svp/gmt_rse43_p19/diag/gsw}{0.0}
\setval{case/svp/gmt_rse43_p19/diag/nao}{91}
\setval{case/svp/gmt_rse43_p19/diag/status}{converged}
\setval{case/svp/gmt_rse43_p19/diag/t}{9}
\setval{case/svp/gmt_rse43_p19/diag/tfirst}{1}
\setval{case/svp/gmt_rse43_p19/diag/tfock}{8}
\setval{case/svp/gmt_rse43_p19/diag/th}{0.0}
\setval{case/svp/gmt_rse43_p19/diag/tlast}{1}
\setval{case/svp/gmt_rse43_p19/diag/tnonfock}{0}
\setval{case/svp/gmt_rse43_p19/diis/E}{-156.2370}
\setval{case/svp/gmt_rse43_p19/diis/N}{14}
\setval{case/svp/gmt_rse43_p19/diis/dEmin}{0.00}
\setval{case/svp/gmt_rse43_p19/diis/gn}{0.0}
\setval{case/svp/gmt_rse43_p19/diis/nao}{91}
\setval{case/svp/gmt_rse43_p19/diis/status}{converged}
\setval{case/svp/gmt_rse43_p19/diis/t}{8}
\setval{case/svp/gmt_rse43_p19/diis/tfirst}{1}
\setval{case/svp/gmt_rse43_p19/diis/tfock}{7}
\setval{case/svp/gmt_rse43_p19/diis/th}{0.0}
\setval{case/svp/gmt_rse43_p19/diis/tlast}{1}
\setval{case/svp/gmt_rse43_p19/diis/tnonfock}{0}
\setval{case/svp/gmt_rse43_p19/ris_base/E}{-156.2370}
\setval{case/svp/gmt_rse43_p19/ris_base/N}{11}
\setval{case/svp/gmt_rse43_p19/ris_base/Nn}{7}
\setval{case/svp/gmt_rse43_p19/ris_base/Nw}{4}
\setval{case/svp/gmt_rse43_p19/ris_base/dEmin}{0.00}
\setval{case/svp/gmt_rse43_p19/ris_base/gn}{0.0}
\setval{case/svp/gmt_rse43_p19/ris_base/gsw}{0.0}
\setval{case/svp/gmt_rse43_p19/ris_base/nao}{91}
\setval{case/svp/gmt_rse43_p19/ris_base/status}{converged}
\setval{case/svp/gmt_rse43_p19/ris_base/t}{11}
\setval{case/svp/gmt_rse43_p19/ris_base/tfirst}{1}
\setval{case/svp/gmt_rse43_p19/ris_base/tfock}{7}
\setval{case/svp/gmt_rse43_p19/ris_base/th}{0.0}
\setval{case/svp/gmt_rse43_p19/ris_base/tlast}{1}
\setval{case/svp/gmt_rse43_p19/ris_base/tnonfock}{4}
\setval{case/svp/gmt_rse43_p19/ris_kt15/E}{-156.2370}
\setval{case/svp/gmt_rse43_p19/ris_kt15/N}{11}
\setval{case/svp/gmt_rse43_p19/ris_kt15/Nn}{7}
\setval{case/svp/gmt_rse43_p19/ris_kt15/Nw}{4}
\setval{case/svp/gmt_rse43_p19/ris_kt15/dEmin}{0.00}
\setval{case/svp/gmt_rse43_p19/ris_kt15/gn}{0.0}
\setval{case/svp/gmt_rse43_p19/ris_kt15/gsw}{0.0}
\setval{case/svp/gmt_rse43_p19/ris_kt15/nao}{91}
\setval{case/svp/gmt_rse43_p19/ris_kt15/status}{converged}
\setval{case/svp/gmt_rse43_p19/ris_kt15/t}{10}
\setval{case/svp/gmt_rse43_p19/ris_kt15/tfirst}{1}
\setval{case/svp/gmt_rse43_p19/ris_kt15/tfock}{8}
\setval{case/svp/gmt_rse43_p19/ris_kt15/th}{0.0}
\setval{case/svp/gmt_rse43_p19/ris_kt15/tlast}{2}
\setval{case/svp/gmt_rse43_p19/ris_kt15/tnonfock}{2}
\setval{case/svp/gmt_rse43_p19/ris_noH/E}{-156.2370}
\setval{case/svp/gmt_rse43_p19/ris_noH/N}{11}
\setval{case/svp/gmt_rse43_p19/ris_noH/Nn}{7}
\setval{case/svp/gmt_rse43_p19/ris_noH/Nw}{4}
\setval{case/svp/gmt_rse43_p19/ris_noH/dEmin}{0.00}
\setval{case/svp/gmt_rse43_p19/ris_noH/gn}{0.0}
\setval{case/svp/gmt_rse43_p19/ris_noH/gsw}{0.0}
\setval{case/svp/gmt_rse43_p19/ris_noH/nao}{91}
\setval{case/svp/gmt_rse43_p19/ris_noH/status}{converged}
\setval{case/svp/gmt_rse43_p19/ris_noH/t}{8}
\setval{case/svp/gmt_rse43_p19/ris_noH/tfirst}{1}
\setval{case/svp/gmt_rse43_p19/ris_noH/tfock}{6}
\setval{case/svp/gmt_rse43_p19/ris_noH/th}{0.0}
\setval{case/svp/gmt_rse43_p19/ris_noH/tlast}{1}
\setval{case/svp/gmt_rse43_p19/ris_noH/tnonfock}{2}
\setval{case/svp/gmt_rse43_p45/diag/E}{-196.7085}
\setval{case/svp/gmt_rse43_p45/diag/N}{14}
\setval{case/svp/gmt_rse43_p45/diag/Nn}{10}
\setval{case/svp/gmt_rse43_p45/diag/Nw}{4}
\setval{case/svp/gmt_rse43_p45/diag/dEmin}{0.00}
\setval{case/svp/gmt_rse43_p45/diag/gn}{0.0}
\setval{case/svp/gmt_rse43_p45/diag/gsw}{0.0}
\setval{case/svp/gmt_rse43_p45/diag/nao}{125}
\setval{case/svp/gmt_rse43_p45/diag/status}{converged}
\setval{case/svp/gmt_rse43_p45/diag/t}{9}
\setval{case/svp/gmt_rse43_p45/diag/tfirst}{1}
\setval{case/svp/gmt_rse43_p45/diag/tfock}{8}
\setval{case/svp/gmt_rse43_p45/diag/th}{0.0}
\setval{case/svp/gmt_rse43_p45/diag/tlast}{1}
\setval{case/svp/gmt_rse43_p45/diag/tnonfock}{0}
\setval{case/svp/gmt_rse43_p45/diis/E}{-196.7085}
\setval{case/svp/gmt_rse43_p45/diis/N}{14}
\setval{case/svp/gmt_rse43_p45/diis/dEmin}{0.00}
\setval{case/svp/gmt_rse43_p45/diis/gn}{0.0}
\setval{case/svp/gmt_rse43_p45/diis/nao}{125}
\setval{case/svp/gmt_rse43_p45/diis/status}{converged}
\setval{case/svp/gmt_rse43_p45/diis/t}{8}
\setval{case/svp/gmt_rse43_p45/diis/tfirst}{1}
\setval{case/svp/gmt_rse43_p45/diis/tfock}{8}
\setval{case/svp/gmt_rse43_p45/diis/th}{0.0}
\setval{case/svp/gmt_rse43_p45/diis/tlast}{1}
\setval{case/svp/gmt_rse43_p45/diis/tnonfock}{0}
\setval{case/svp/gmt_rse43_p45/ris_base/E}{-196.7085}
\setval{case/svp/gmt_rse43_p45/ris_base/N}{11}
\setval{case/svp/gmt_rse43_p45/ris_base/Nn}{7}
\setval{case/svp/gmt_rse43_p45/ris_base/Nw}{4}
\setval{case/svp/gmt_rse43_p45/ris_base/dEmin}{0.00}
\setval{case/svp/gmt_rse43_p45/ris_base/gn}{0.0}
\setval{case/svp/gmt_rse43_p45/ris_base/gsw}{0.0}
\setval{case/svp/gmt_rse43_p45/ris_base/nao}{125}
\setval{case/svp/gmt_rse43_p45/ris_base/status}{converged}
\setval{case/svp/gmt_rse43_p45/ris_base/t}{14}
\setval{case/svp/gmt_rse43_p45/ris_base/tfirst}{1}
\setval{case/svp/gmt_rse43_p45/ris_base/tfock}{8}
\setval{case/svp/gmt_rse43_p45/ris_base/th}{0.0}
\setval{case/svp/gmt_rse43_p45/ris_base/tlast}{1}
\setval{case/svp/gmt_rse43_p45/ris_base/tnonfock}{7}
\setval{case/svp/gmt_rse43_p45/ris_kt15/E}{-196.7085}
\setval{case/svp/gmt_rse43_p45/ris_kt15/N}{11}
\setval{case/svp/gmt_rse43_p45/ris_kt15/Nn}{7}
\setval{case/svp/gmt_rse43_p45/ris_kt15/Nw}{4}
\setval{case/svp/gmt_rse43_p45/ris_kt15/dEmin}{0.00}
\setval{case/svp/gmt_rse43_p45/ris_kt15/gn}{0.0}
\setval{case/svp/gmt_rse43_p45/ris_kt15/gsw}{0.0}
\setval{case/svp/gmt_rse43_p45/ris_kt15/nao}{125}
\setval{case/svp/gmt_rse43_p45/ris_kt15/status}{converged}
\setval{case/svp/gmt_rse43_p45/ris_kt15/t}{9}
\setval{case/svp/gmt_rse43_p45/ris_kt15/tfirst}{1}
\setval{case/svp/gmt_rse43_p45/ris_kt15/tfock}{7}
\setval{case/svp/gmt_rse43_p45/ris_kt15/th}{0.0}
\setval{case/svp/gmt_rse43_p45/ris_kt15/tlast}{1}
\setval{case/svp/gmt_rse43_p45/ris_kt15/tnonfock}{2}
\setval{case/svp/gmt_rse43_p45/ris_noH/E}{-196.7085}
\setval{case/svp/gmt_rse43_p45/ris_noH/N}{12}
\setval{case/svp/gmt_rse43_p45/ris_noH/Nn}{8}
\setval{case/svp/gmt_rse43_p45/ris_noH/Nw}{4}
\setval{case/svp/gmt_rse43_p45/ris_noH/dEmin}{0.00}
\setval{case/svp/gmt_rse43_p45/ris_noH/gn}{0.0}
\setval{case/svp/gmt_rse43_p45/ris_noH/gsw}{0.0}
\setval{case/svp/gmt_rse43_p45/ris_noH/nao}{125}
\setval{case/svp/gmt_rse43_p45/ris_noH/status}{converged}
\setval{case/svp/gmt_rse43_p45/ris_noH/t}{9}
\setval{case/svp/gmt_rse43_p45/ris_noH/tfirst}{1}
\setval{case/svp/gmt_rse43_p45/ris_noH/tfock}{7}
\setval{case/svp/gmt_rse43_p45/ris_noH/th}{0.0}
\setval{case/svp/gmt_rse43_p45/ris_noH/tlast}{1}
\setval{case/svp/gmt_rse43_p45/ris_noH/tnonfock}{2}
\setval{case/svp/l7_c3gc_vertical_cation/diag/E}{-3000.7659}
\setval{case/svp/l7_c3gc_vertical_cation/diag/N}{40}
\setval{case/svp/l7_c3gc_vertical_cation/diag/Nn}{32}
\setval{case/svp/l7_c3gc_vertical_cation/diag/Nw}{8}
\setval{case/svp/l7_c3gc_vertical_cation/diag/dEmin}{0.00}
\setval{case/svp/l7_c3gc_vertical_cation/diag/gn}{0.0}
\setval{case/svp/l7_c3gc_vertical_cation/diag/gsw}{0.0}
\setval{case/svp/l7_c3gc_vertical_cation/diag/nao}{1162}
\setval{case/svp/l7_c3gc_vertical_cation/diag/status}{converged}
\setval{case/svp/l7_c3gc_vertical_cation/diag/t}{158}
\setval{case/svp/l7_c3gc_vertical_cation/diag/tfirst}{5}
\setval{case/svp/l7_c3gc_vertical_cation/diag/tfock}{154}
\setval{case/svp/l7_c3gc_vertical_cation/diag/th}{0.0}
\setval{case/svp/l7_c3gc_vertical_cation/diag/tlast}{2}
\setval{case/svp/l7_c3gc_vertical_cation/diag/tnonfock}{4}
\setval{case/svp/l7_c3gc_vertical_cation/diis/E}{-3000.7659}
\setval{case/svp/l7_c3gc_vertical_cation/diis/N}{52}
\setval{case/svp/l7_c3gc_vertical_cation/diis/dEmin}{0.00}
\setval{case/svp/l7_c3gc_vertical_cation/diis/gn}{0.0}
\setval{case/svp/l7_c3gc_vertical_cation/diis/nao}{1162}
\setval{case/svp/l7_c3gc_vertical_cation/diis/status}{converged}
\setval{case/svp/l7_c3gc_vertical_cation/diis/t}{200}
\setval{case/svp/l7_c3gc_vertical_cation/diis/tfirst}{5}
\setval{case/svp/l7_c3gc_vertical_cation/diis/tfock}{197}
\setval{case/svp/l7_c3gc_vertical_cation/diis/th}{0.1}
\setval{case/svp/l7_c3gc_vertical_cation/diis/tlast}{2}
\setval{case/svp/l7_c3gc_vertical_cation/diis/tnonfock}{3}
\setval{case/svp/l7_c3gc_vertical_cation/ris_base/E}{-3000.7659}
\setval{case/svp/l7_c3gc_vertical_cation/ris_base/N}{22}
\setval{case/svp/l7_c3gc_vertical_cation/ris_base/Nn}{14}
\setval{case/svp/l7_c3gc_vertical_cation/ris_base/Nw}{8}
\setval{case/svp/l7_c3gc_vertical_cation/ris_base/dEmin}{0.00}
\setval{case/svp/l7_c3gc_vertical_cation/ris_base/gn}{0.0}
\setval{case/svp/l7_c3gc_vertical_cation/ris_base/gsw}{0.0}
\setval{case/svp/l7_c3gc_vertical_cation/ris_base/nao}{1162}
\setval{case/svp/l7_c3gc_vertical_cation/ris_base/status}{converged}
\setval{case/svp/l7_c3gc_vertical_cation/ris_base/t}{108}
\setval{case/svp/l7_c3gc_vertical_cation/ris_base/tfirst}{5}
\setval{case/svp/l7_c3gc_vertical_cation/ris_base/tfock}{92}
\setval{case/svp/l7_c3gc_vertical_cation/ris_base/th}{0.0}
\setval{case/svp/l7_c3gc_vertical_cation/ris_base/tlast}{2}
\setval{case/svp/l7_c3gc_vertical_cation/ris_base/tnonfock}{16}
\setval{case/svp/l7_c3gc_vertical_cation/ris_kt15/E}{-3000.7659}
\setval{case/svp/l7_c3gc_vertical_cation/ris_kt15/N}{22}
\setval{case/svp/l7_c3gc_vertical_cation/ris_kt15/Nn}{14}
\setval{case/svp/l7_c3gc_vertical_cation/ris_kt15/Nw}{8}
\setval{case/svp/l7_c3gc_vertical_cation/ris_kt15/dEmin}{0.00}
\setval{case/svp/l7_c3gc_vertical_cation/ris_kt15/gn}{0.0}
\setval{case/svp/l7_c3gc_vertical_cation/ris_kt15/gsw}{0.0}
\setval{case/svp/l7_c3gc_vertical_cation/ris_kt15/nao}{1162}
\setval{case/svp/l7_c3gc_vertical_cation/ris_kt15/status}{converged}
\setval{case/svp/l7_c3gc_vertical_cation/ris_kt15/t}{107}
\setval{case/svp/l7_c3gc_vertical_cation/ris_kt15/tfirst}{5}
\setval{case/svp/l7_c3gc_vertical_cation/ris_kt15/tfock}{93}
\setval{case/svp/l7_c3gc_vertical_cation/ris_kt15/th}{0.0}
\setval{case/svp/l7_c3gc_vertical_cation/ris_kt15/tlast}{2}
\setval{case/svp/l7_c3gc_vertical_cation/ris_kt15/tnonfock}{14}
\setval{case/svp/l7_c3gc_vertical_cation/ris_noH/E}{-3000.7659}
\setval{case/svp/l7_c3gc_vertical_cation/ris_noH/N}{22}
\setval{case/svp/l7_c3gc_vertical_cation/ris_noH/Nn}{14}
\setval{case/svp/l7_c3gc_vertical_cation/ris_noH/Nw}{8}
\setval{case/svp/l7_c3gc_vertical_cation/ris_noH/dEmin}{0.00}
\setval{case/svp/l7_c3gc_vertical_cation/ris_noH/gn}{0.0}
\setval{case/svp/l7_c3gc_vertical_cation/ris_noH/gsw}{0.0}
\setval{case/svp/l7_c3gc_vertical_cation/ris_noH/nao}{1162}
\setval{case/svp/l7_c3gc_vertical_cation/ris_noH/status}{converged}
\setval{case/svp/l7_c3gc_vertical_cation/ris_noH/t}{106}
\setval{case/svp/l7_c3gc_vertical_cation/ris_noH/tfirst}{5}
\setval{case/svp/l7_c3gc_vertical_cation/ris_noH/tfock}{93}
\setval{case/svp/l7_c3gc_vertical_cation/ris_noH/th}{0.0}
\setval{case/svp/l7_c3gc_vertical_cation/ris_noH/tlast}{2}
\setval{case/svp/l7_c3gc_vertical_cation/ris_noH/tnonfock}{13}
\setval{case/svp/l7_cbh/diag/E}{-1414.9278}
\setval{case/svp/l7_cbh/diag/N}{15}
\setval{case/svp/l7_cbh/diag/Nn}{10}
\setval{case/svp/l7_cbh/diag/Nw}{5}
\setval{case/svp/l7_cbh/diag/dEmin}{0.00}
\setval{case/svp/l7_cbh/diag/gn}{0.0}
\setval{case/svp/l7_cbh/diag/gsw}{0.0}
\setval{case/svp/l7_cbh/diag/nao}{884}
\setval{case/svp/l7_cbh/diag/status}{converged}
\setval{case/svp/l7_cbh/diag/t}{20}
\setval{case/svp/l7_cbh/diag/tfirst}{1}
\setval{case/svp/l7_cbh/diag/tfock}{19}
\setval{case/svp/l7_cbh/diag/th}{0.0}
\setval{case/svp/l7_cbh/diag/tlast}{1}
\setval{case/svp/l7_cbh/diag/tnonfock}{1}
\setval{case/svp/l7_cbh/diis/E}{-1414.9278}
\setval{case/svp/l7_cbh/diis/N}{12}
\setval{case/svp/l7_cbh/diis/dEmin}{0.00}
\setval{case/svp/l7_cbh/diis/gn}{0.0}
\setval{case/svp/l7_cbh/diis/nao}{884}
\setval{case/svp/l7_cbh/diis/status}{converged}
\setval{case/svp/l7_cbh/diis/t}{15}
\setval{case/svp/l7_cbh/diis/tfirst}{2}
\setval{case/svp/l7_cbh/diis/tfock}{15}
\setval{case/svp/l7_cbh/diis/th}{0.0}
\setval{case/svp/l7_cbh/diis/tlast}{1}
\setval{case/svp/l7_cbh/diis/tnonfock}{0}
\setval{case/svp/l7_cbh/ris_base/E}{-1414.9278}
\setval{case/svp/l7_cbh/ris_base/N}{11}
\setval{case/svp/l7_cbh/ris_base/Nn}{6}
\setval{case/svp/l7_cbh/ris_base/Nw}{5}
\setval{case/svp/l7_cbh/ris_base/dEmin}{0.00}
\setval{case/svp/l7_cbh/ris_base/gn}{0.0}
\setval{case/svp/l7_cbh/ris_base/gsw}{0.0}
\setval{case/svp/l7_cbh/ris_base/nao}{884}
\setval{case/svp/l7_cbh/ris_base/status}{converged}
\setval{case/svp/l7_cbh/ris_base/t}{21}
\setval{case/svp/l7_cbh/ris_base/tfirst}{2}
\setval{case/svp/l7_cbh/ris_base/tfock}{14}
\setval{case/svp/l7_cbh/ris_base/th}{0.0}
\setval{case/svp/l7_cbh/ris_base/tlast}{1}
\setval{case/svp/l7_cbh/ris_base/tnonfock}{7}
\setval{case/svp/l7_cbh/ris_kt15/E}{-1414.9278}
\setval{case/svp/l7_cbh/ris_kt15/N}{10}
\setval{case/svp/l7_cbh/ris_kt15/Nn}{5}
\setval{case/svp/l7_cbh/ris_kt15/Nw}{5}
\setval{case/svp/l7_cbh/ris_kt15/dEmin}{0.00}
\setval{case/svp/l7_cbh/ris_kt15/gn}{0.0}
\setval{case/svp/l7_cbh/ris_kt15/gsw}{0.0}
\setval{case/svp/l7_cbh/ris_kt15/nao}{884}
\setval{case/svp/l7_cbh/ris_kt15/status}{converged}
\setval{case/svp/l7_cbh/ris_kt15/t}{15}
\setval{case/svp/l7_cbh/ris_kt15/tfirst}{2}
\setval{case/svp/l7_cbh/ris_kt15/tfock}{13}
\setval{case/svp/l7_cbh/ris_kt15/th}{0.0}
\setval{case/svp/l7_cbh/ris_kt15/tlast}{1}
\setval{case/svp/l7_cbh/ris_kt15/tnonfock}{2}
\setval{case/svp/l7_cbh/ris_noH/E}{-1414.9278}
\setval{case/svp/l7_cbh/ris_noH/N}{12}
\setval{case/svp/l7_cbh/ris_noH/Nn}{7}
\setval{case/svp/l7_cbh/ris_noH/Nw}{5}
\setval{case/svp/l7_cbh/ris_noH/dEmin}{0.00}
\setval{case/svp/l7_cbh/ris_noH/gn}{0.0}
\setval{case/svp/l7_cbh/ris_noH/gsw}{0.0}
\setval{case/svp/l7_cbh/ris_noH/nao}{884}
\setval{case/svp/l7_cbh/ris_noH/status}{converged}
\setval{case/svp/l7_cbh/ris_noH/t}{18}
\setval{case/svp/l7_cbh/ris_noH/tfirst}{2}
\setval{case/svp/l7_cbh/ris_noH/tfock}{15}
\setval{case/svp/l7_cbh/ris_noH/th}{0.0}
\setval{case/svp/l7_cbh/ris_noH/tlast}{1}
\setval{case/svp/l7_cbh/ris_noH/tnonfock}{2}
\setval{case/svp/lc_s12l_3a/diag/E}{-3820.0085}
\setval{case/svp/lc_s12l_3a/diag/N}{28}
\setval{case/svp/lc_s12l_3a/diag/Nn}{18}
\setval{case/svp/lc_s12l_3a/diag/Nw}{10}
\setval{case/svp/lc_s12l_3a/diag/dEmin}{0.00}
\setval{case/svp/lc_s12l_3a/diag/gn}{0.0}
\setval{case/svp/lc_s12l_3a/diag/gsw}{0.0}
\setval{case/svp/lc_s12l_3a/diag/nao}{1341}
\setval{case/svp/lc_s12l_3a/diag/status}{converged}
\setval{case/svp/lc_s12l_3a/diag/t}{107}
\setval{case/svp/lc_s12l_3a/diag/tfirst}{5}
\setval{case/svp/lc_s12l_3a/diag/tfock}{105}
\setval{case/svp/lc_s12l_3a/diag/th}{0.0}
\setval{case/svp/lc_s12l_3a/diag/tlast}{2}
\setval{case/svp/lc_s12l_3a/diag/tnonfock}{2}
\setval{case/svp/lc_s12l_3a/diis/E}{-3820.0085}
\setval{case/svp/lc_s12l_3a/diis/N}{24}
\setval{case/svp/lc_s12l_3a/diis/dEmin}{0.00}
\setval{case/svp/lc_s12l_3a/diis/gn}{0.0}
\setval{case/svp/lc_s12l_3a/diis/nao}{1341}
\setval{case/svp/lc_s12l_3a/diis/status}{converged}
\setval{case/svp/lc_s12l_3a/diis/t}{91}
\setval{case/svp/lc_s12l_3a/diis/tfirst}{5}
\setval{case/svp/lc_s12l_3a/diis/tfock}{90}
\setval{case/svp/lc_s12l_3a/diis/th}{0.0}
\setval{case/svp/lc_s12l_3a/diis/tlast}{2}
\setval{case/svp/lc_s12l_3a/diis/tnonfock}{1}
\setval{case/svp/lc_s12l_3a/ris_base/E}{-3820.0085}
\setval{case/svp/lc_s12l_3a/ris_base/N}{16}
\setval{case/svp/lc_s12l_3a/ris_base/Nn}{6}
\setval{case/svp/lc_s12l_3a/ris_base/Nw}{10}
\setval{case/svp/lc_s12l_3a/ris_base/dEmin}{0.00}
\setval{case/svp/lc_s12l_3a/ris_base/gn}{0.0}
\setval{case/svp/lc_s12l_3a/ris_base/gsw}{0.0}
\setval{case/svp/lc_s12l_3a/ris_base/nao}{1341}
\setval{case/svp/lc_s12l_3a/ris_base/status}{converged}
\setval{case/svp/lc_s12l_3a/ris_base/t}{77}
\setval{case/svp/lc_s12l_3a/ris_base/tfirst}{5}
\setval{case/svp/lc_s12l_3a/ris_base/tfock}{68}
\setval{case/svp/lc_s12l_3a/ris_base/th}{0.0}
\setval{case/svp/lc_s12l_3a/ris_base/tlast}{2}
\setval{case/svp/lc_s12l_3a/ris_base/tnonfock}{9}
\setval{case/svp/lc_s12l_3a/ris_kt15/E}{-3820.0085}
\setval{case/svp/lc_s12l_3a/ris_kt15/N}{16}
\setval{case/svp/lc_s12l_3a/ris_kt15/Nn}{6}
\setval{case/svp/lc_s12l_3a/ris_kt15/Nw}{10}
\setval{case/svp/lc_s12l_3a/ris_kt15/dEmin}{0.00}
\setval{case/svp/lc_s12l_3a/ris_kt15/gn}{0.0}
\setval{case/svp/lc_s12l_3a/ris_kt15/gsw}{0.0}
\setval{case/svp/lc_s12l_3a/ris_kt15/nao}{1341}
\setval{case/svp/lc_s12l_3a/ris_kt15/status}{converged}
\setval{case/svp/lc_s12l_3a/ris_kt15/t}{72}
\setval{case/svp/lc_s12l_3a/ris_kt15/tfirst}{5}
\setval{case/svp/lc_s12l_3a/ris_kt15/tfock}{68}
\setval{case/svp/lc_s12l_3a/ris_kt15/th}{0.0}
\setval{case/svp/lc_s12l_3a/ris_kt15/tlast}{2}
\setval{case/svp/lc_s12l_3a/ris_kt15/tnonfock}{4}
\setval{case/svp/lc_s12l_3a/ris_noH/E}{-3820.0085}
\setval{case/svp/lc_s12l_3a/ris_noH/N}{17}
\setval{case/svp/lc_s12l_3a/ris_noH/Nn}{7}
\setval{case/svp/lc_s12l_3a/ris_noH/Nw}{10}
\setval{case/svp/lc_s12l_3a/ris_noH/dEmin}{0.00}
\setval{case/svp/lc_s12l_3a/ris_noH/gn}{0.0}
\setval{case/svp/lc_s12l_3a/ris_noH/gsw}{0.0}
\setval{case/svp/lc_s12l_3a/ris_noH/nao}{1341}
\setval{case/svp/lc_s12l_3a/ris_noH/status}{converged}
\setval{case/svp/lc_s12l_3a/ris_noH/t}{76}
\setval{case/svp/lc_s12l_3a/ris_noH/tfirst}{5}
\setval{case/svp/lc_s12l_3a/ris_noH/tfock}{71}
\setval{case/svp/lc_s12l_3a/ris_noH/th}{0.0}
\setval{case/svp/lc_s12l_3a/ris_noH/tlast}{2}
\setval{case/svp/lc_s12l_3a/ris_noH/tnonfock}{5}
\setval{case/svp/lc_s12l_4a/diag/E}{-4581.1177}
\setval{case/svp/lc_s12l_4a/diag/N}{25}
\setval{case/svp/lc_s12l_4a/diag/Nn}{18}
\setval{case/svp/lc_s12l_4a/diag/Nw}{7}
\setval{case/svp/lc_s12l_4a/diag/dEmin}{0.00}
\setval{case/svp/lc_s12l_4a/diag/gn}{0.0}
\setval{case/svp/lc_s12l_4a/diag/gsw}{0.0}
\setval{case/svp/lc_s12l_4a/diag/nao}{1820}
\setval{case/svp/lc_s12l_4a/diag/status}{converged}
\setval{case/svp/lc_s12l_4a/diag/t}{224}
\setval{case/svp/lc_s12l_4a/diag/tfirst}{13}
\setval{case/svp/lc_s12l_4a/diag/tfock}{222}
\setval{case/svp/lc_s12l_4a/diag/th}{0.1}
\setval{case/svp/lc_s12l_4a/diag/tlast}{4}
\setval{case/svp/lc_s12l_4a/diag/tnonfock}{2}
\setval{case/svp/lc_s12l_4a/diis/E}{-4581.1177}
\setval{case/svp/lc_s12l_4a/diis/N}{19}
\setval{case/svp/lc_s12l_4a/diis/dEmin}{0.00}
\setval{case/svp/lc_s12l_4a/diis/gn}{0.0}
\setval{case/svp/lc_s12l_4a/diis/nao}{1820}
\setval{case/svp/lc_s12l_4a/diis/status}{converged}
\setval{case/svp/lc_s12l_4a/diis/t}{174}
\setval{case/svp/lc_s12l_4a/diis/tfirst}{13}
\setval{case/svp/lc_s12l_4a/diis/tfock}{173}
\setval{case/svp/lc_s12l_4a/diis/th}{0.0}
\setval{case/svp/lc_s12l_4a/diis/tlast}{4}
\setval{case/svp/lc_s12l_4a/diis/tnonfock}{1}
\setval{case/svp/lc_s12l_4a/ris_base/E}{-4581.1177}
\setval{case/svp/lc_s12l_4a/ris_base/N}{13}
\setval{case/svp/lc_s12l_4a/ris_base/Nn}{6}
\setval{case/svp/lc_s12l_4a/ris_base/Nw}{7}
\setval{case/svp/lc_s12l_4a/ris_base/dEmin}{0.00}
\setval{case/svp/lc_s12l_4a/ris_base/gn}{0.0}
\setval{case/svp/lc_s12l_4a/ris_base/gsw}{0.0}
\setval{case/svp/lc_s12l_4a/ris_base/nao}{1820}
\setval{case/svp/lc_s12l_4a/ris_base/status}{converged}
\setval{case/svp/lc_s12l_4a/ris_base/t}{144}
\setval{case/svp/lc_s12l_4a/ris_base/tfirst}{13}
\setval{case/svp/lc_s12l_4a/ris_base/tfock}{133}
\setval{case/svp/lc_s12l_4a/ris_base/th}{0.0}
\setval{case/svp/lc_s12l_4a/ris_base/tlast}{4}
\setval{case/svp/lc_s12l_4a/ris_base/tnonfock}{12}
\setval{case/svp/lc_s12l_4a/ris_kt15/E}{-4581.1177}
\setval{case/svp/lc_s12l_4a/ris_kt15/N}{12}
\setval{case/svp/lc_s12l_4a/ris_kt15/Nn}{5}
\setval{case/svp/lc_s12l_4a/ris_kt15/Nw}{7}
\setval{case/svp/lc_s12l_4a/ris_kt15/dEmin}{0.00}
\setval{case/svp/lc_s12l_4a/ris_kt15/gn}{0.0}
\setval{case/svp/lc_s12l_4a/ris_kt15/gsw}{0.0}
\setval{case/svp/lc_s12l_4a/ris_kt15/nao}{1820}
\setval{case/svp/lc_s12l_4a/ris_kt15/status}{converged}
\setval{case/svp/lc_s12l_4a/ris_kt15/t}{134}
\setval{case/svp/lc_s12l_4a/ris_kt15/tfirst}{13}
\setval{case/svp/lc_s12l_4a/ris_kt15/tfock}{127}
\setval{case/svp/lc_s12l_4a/ris_kt15/th}{0.0}
\setval{case/svp/lc_s12l_4a/ris_kt15/tlast}{5}
\setval{case/svp/lc_s12l_4a/ris_kt15/tnonfock}{7}
\setval{case/svp/lc_s12l_4a/ris_noH/E}{-4581.1177}
\setval{case/svp/lc_s12l_4a/ris_noH/N}{13}
\setval{case/svp/lc_s12l_4a/ris_noH/Nn}{6}
\setval{case/svp/lc_s12l_4a/ris_noH/Nw}{7}
\setval{case/svp/lc_s12l_4a/ris_noH/dEmin}{0.00}
\setval{case/svp/lc_s12l_4a/ris_noH/gn}{0.0}
\setval{case/svp/lc_s12l_4a/ris_noH/gsw}{0.0}
\setval{case/svp/lc_s12l_4a/ris_noH/nao}{1820}
\setval{case/svp/lc_s12l_4a/ris_noH/status}{converged}
\setval{case/svp/lc_s12l_4a/ris_noH/t}{141}
\setval{case/svp/lc_s12l_4a/ris_noH/tfirst}{13}
\setval{case/svp/lc_s12l_4a/ris_noH/tfock}{133}
\setval{case/svp/lc_s12l_4a/ris_noH/th}{0.0}
\setval{case/svp/lc_s12l_4a/ris_noH/tlast}{5}
\setval{case/svp/lc_s12l_4a/ris_noH/tnonfock}{8}
\setval{case/svp/lc_s12l_4a_vertical_cation/diag/E}{-4580.8588}
\setval{case/svp/lc_s12l_4a_vertical_cation/diag/N}{36}
\setval{case/svp/lc_s12l_4a_vertical_cation/diag/Nn}{28}
\setval{case/svp/lc_s12l_4a_vertical_cation/diag/Nw}{8}
\setval{case/svp/lc_s12l_4a_vertical_cation/diag/dEmin}{0.00}
\setval{case/svp/lc_s12l_4a_vertical_cation/diag/gn}{0.0}
\setval{case/svp/lc_s12l_4a_vertical_cation/diag/gsw}{0.0}
\setval{case/svp/lc_s12l_4a_vertical_cation/diag/nao}{1820}
\setval{case/svp/lc_s12l_4a_vertical_cation/diag/status}{converged}
\setval{case/svp/lc_s12l_4a_vertical_cation/diag/t}{400}
\setval{case/svp/lc_s12l_4a_vertical_cation/diag/tfirst}{17}
\setval{case/svp/lc_s12l_4a_vertical_cation/diag/tfock}{395}
\setval{case/svp/lc_s12l_4a_vertical_cation/diag/th}{0.1}
\setval{case/svp/lc_s12l_4a_vertical_cation/diag/tlast}{5}
\setval{case/svp/lc_s12l_4a_vertical_cation/diag/tnonfock}{5}
\setval{case/svp/lc_s12l_4a_vertical_cation/diis/E}{-4580.8588}
\setval{case/svp/lc_s12l_4a_vertical_cation/diis/N}{41}
\setval{case/svp/lc_s12l_4a_vertical_cation/diis/dEmin}{0.00}
\setval{case/svp/lc_s12l_4a_vertical_cation/diis/gn}{0.0}
\setval{case/svp/lc_s12l_4a_vertical_cation/diis/nao}{1820}
\setval{case/svp/lc_s12l_4a_vertical_cation/diis/status}{converged}
\setval{case/svp/lc_s12l_4a_vertical_cation/diis/t}{434}
\setval{case/svp/lc_s12l_4a_vertical_cation/diis/tfirst}{17}
\setval{case/svp/lc_s12l_4a_vertical_cation/diis/tfock}{430}
\setval{case/svp/lc_s12l_4a_vertical_cation/diis/th}{0.1}
\setval{case/svp/lc_s12l_4a_vertical_cation/diis/tlast}{7}
\setval{case/svp/lc_s12l_4a_vertical_cation/diis/tnonfock}{4}
\setval{case/svp/lc_s12l_4a_vertical_cation/ris_base/E}{-4580.8588}
\setval{case/svp/lc_s12l_4a_vertical_cation/ris_base/N}{18}
\setval{case/svp/lc_s12l_4a_vertical_cation/ris_base/Nn}{10}
\setval{case/svp/lc_s12l_4a_vertical_cation/ris_base/Nw}{8}
\setval{case/svp/lc_s12l_4a_vertical_cation/ris_base/dEmin}{0.00}
\setval{case/svp/lc_s12l_4a_vertical_cation/ris_base/gn}{0.0}
\setval{case/svp/lc_s12l_4a_vertical_cation/ris_base/gsw}{0.0}
\setval{case/svp/lc_s12l_4a_vertical_cation/ris_base/nao}{1820}
\setval{case/svp/lc_s12l_4a_vertical_cation/ris_base/status}{converged}
\setval{case/svp/lc_s12l_4a_vertical_cation/ris_base/t}{249}
\setval{case/svp/lc_s12l_4a_vertical_cation/ris_base/tfirst}{17}
\setval{case/svp/lc_s12l_4a_vertical_cation/ris_base/tfock}{226}
\setval{case/svp/lc_s12l_4a_vertical_cation/ris_base/th}{0.1}
\setval{case/svp/lc_s12l_4a_vertical_cation/ris_base/tlast}{6}
\setval{case/svp/lc_s12l_4a_vertical_cation/ris_base/tnonfock}{24}
\setval{case/svp/lc_s12l_4a_vertical_cation/ris_kt15/E}{-4580.8588}
\setval{case/svp/lc_s12l_4a_vertical_cation/ris_kt15/N}{18}
\setval{case/svp/lc_s12l_4a_vertical_cation/ris_kt15/Nn}{10}
\setval{case/svp/lc_s12l_4a_vertical_cation/ris_kt15/Nw}{8}
\setval{case/svp/lc_s12l_4a_vertical_cation/ris_kt15/dEmin}{0.00}
\setval{case/svp/lc_s12l_4a_vertical_cation/ris_kt15/gn}{0.0}
\setval{case/svp/lc_s12l_4a_vertical_cation/ris_kt15/gsw}{0.0}
\setval{case/svp/lc_s12l_4a_vertical_cation/ris_kt15/nao}{1820}
\setval{case/svp/lc_s12l_4a_vertical_cation/ris_kt15/status}{converged}
\setval{case/svp/lc_s12l_4a_vertical_cation/ris_kt15/t}{248}
\setval{case/svp/lc_s12l_4a_vertical_cation/ris_kt15/tfirst}{17}
\setval{case/svp/lc_s12l_4a_vertical_cation/ris_kt15/tfock}{226}
\setval{case/svp/lc_s12l_4a_vertical_cation/ris_kt15/th}{0.1}
\setval{case/svp/lc_s12l_4a_vertical_cation/ris_kt15/tlast}{6}
\setval{case/svp/lc_s12l_4a_vertical_cation/ris_kt15/tnonfock}{22}
\setval{case/svp/lc_s12l_4a_vertical_cation/ris_noH/E}{-4580.8588}
\setval{case/svp/lc_s12l_4a_vertical_cation/ris_noH/N}{18}
\setval{case/svp/lc_s12l_4a_vertical_cation/ris_noH/Nn}{10}
\setval{case/svp/lc_s12l_4a_vertical_cation/ris_noH/Nw}{8}
\setval{case/svp/lc_s12l_4a_vertical_cation/ris_noH/dEmin}{0.00}
\setval{case/svp/lc_s12l_4a_vertical_cation/ris_noH/gn}{0.0}
\setval{case/svp/lc_s12l_4a_vertical_cation/ris_noH/gsw}{0.0}
\setval{case/svp/lc_s12l_4a_vertical_cation/ris_noH/nao}{1820}
\setval{case/svp/lc_s12l_4a_vertical_cation/ris_noH/status}{converged}
\setval{case/svp/lc_s12l_4a_vertical_cation/ris_noH/t}{248}
\setval{case/svp/lc_s12l_4a_vertical_cation/ris_noH/tfirst}{17}
\setval{case/svp/lc_s12l_4a_vertical_cation/ris_noH/tfock}{226}
\setval{case/svp/lc_s12l_4a_vertical_cation/ris_noH/th}{0.1}
\setval{case/svp/lc_s12l_4a_vertical_cation/ris_noH/tlast}{6}
\setval{case/svp/lc_s12l_4a_vertical_cation/ris_noH/tnonfock}{22}
\setval{case/svp/lc_s12l_5a/diag/E}{-3287.0383}
\setval{case/svp/lc_s12l_5a/diag/N}{20}
\setval{case/svp/lc_s12l_5a/diag/Nn}{12}
\setval{case/svp/lc_s12l_5a/diag/Nw}{8}
\setval{case/svp/lc_s12l_5a/diag/dEmin}{0.00}
\setval{case/svp/lc_s12l_5a/diag/gn}{0.0}
\setval{case/svp/lc_s12l_5a/diag/gsw}{0.0}
\setval{case/svp/lc_s12l_5a/diag/nao}{1404}
\setval{case/svp/lc_s12l_5a/diag/status}{converged}
\setval{case/svp/lc_s12l_5a/diag/t}{65}
\setval{case/svp/lc_s12l_5a/diag/tfirst}{5}
\setval{case/svp/lc_s12l_5a/diag/tfock}{64}
\setval{case/svp/lc_s12l_5a/diag/th}{0.0}
\setval{case/svp/lc_s12l_5a/diag/tlast}{2}
\setval{case/svp/lc_s12l_5a/diag/tnonfock}{1}
\setval{case/svp/lc_s12l_5a/diis/E}{-3287.0383}
\setval{case/svp/lc_s12l_5a/diis/N}{19}
\setval{case/svp/lc_s12l_5a/diis/dEmin}{0.00}
\setval{case/svp/lc_s12l_5a/diis/gn}{0.0}
\setval{case/svp/lc_s12l_5a/diis/nao}{1404}
\setval{case/svp/lc_s12l_5a/diis/status}{converged}
\setval{case/svp/lc_s12l_5a/diis/t}{59}
\setval{case/svp/lc_s12l_5a/diis/tfirst}{5}
\setval{case/svp/lc_s12l_5a/diis/tfock}{59}
\setval{case/svp/lc_s12l_5a/diis/th}{0.0}
\setval{case/svp/lc_s12l_5a/diis/tlast}{2}
\setval{case/svp/lc_s12l_5a/diis/tnonfock}{1}
\setval{case/svp/lc_s12l_5a/ris_base/E}{-3287.0383}
\setval{case/svp/lc_s12l_5a/ris_base/N}{14}
\setval{case/svp/lc_s12l_5a/ris_base/Nn}{6}
\setval{case/svp/lc_s12l_5a/ris_base/Nw}{8}
\setval{case/svp/lc_s12l_5a/ris_base/dEmin}{0.00}
\setval{case/svp/lc_s12l_5a/ris_base/gn}{0.0}
\setval{case/svp/lc_s12l_5a/ris_base/gsw}{0.0}
\setval{case/svp/lc_s12l_5a/ris_base/nao}{1404}
\setval{case/svp/lc_s12l_5a/ris_base/status}{converged}
\setval{case/svp/lc_s12l_5a/ris_base/t}{55}
\setval{case/svp/lc_s12l_5a/ris_base/tfirst}{4}
\setval{case/svp/lc_s12l_5a/ris_base/tfock}{47}
\setval{case/svp/lc_s12l_5a/ris_base/th}{0.0}
\setval{case/svp/lc_s12l_5a/ris_base/tlast}{2}
\setval{case/svp/lc_s12l_5a/ris_base/tnonfock}{8}
\setval{case/svp/lc_s12l_5a/ris_kt15/E}{-3287.0383}
\setval{case/svp/lc_s12l_5a/ris_kt15/N}{14}
\setval{case/svp/lc_s12l_5a/ris_kt15/Nn}{6}
\setval{case/svp/lc_s12l_5a/ris_kt15/Nw}{8}
\setval{case/svp/lc_s12l_5a/ris_kt15/dEmin}{0.00}
\setval{case/svp/lc_s12l_5a/ris_kt15/gn}{0.0}
\setval{case/svp/lc_s12l_5a/ris_kt15/gsw}{0.0}
\setval{case/svp/lc_s12l_5a/ris_kt15/nao}{1404}
\setval{case/svp/lc_s12l_5a/ris_kt15/status}{converged}
\setval{case/svp/lc_s12l_5a/ris_kt15/t}{51}
\setval{case/svp/lc_s12l_5a/ris_kt15/tfirst}{4}
\setval{case/svp/lc_s12l_5a/ris_kt15/tfock}{47}
\setval{case/svp/lc_s12l_5a/ris_kt15/th}{0.0}
\setval{case/svp/lc_s12l_5a/ris_kt15/tlast}{2}
\setval{case/svp/lc_s12l_5a/ris_kt15/tnonfock}{4}
\setval{case/svp/lc_s12l_5a/ris_noH/E}{-3287.0383}
\setval{case/svp/lc_s12l_5a/ris_noH/N}{15}
\setval{case/svp/lc_s12l_5a/ris_noH/Nn}{7}
\setval{case/svp/lc_s12l_5a/ris_noH/Nw}{8}
\setval{case/svp/lc_s12l_5a/ris_noH/dEmin}{0.00}
\setval{case/svp/lc_s12l_5a/ris_noH/gn}{0.0}
\setval{case/svp/lc_s12l_5a/ris_noH/gsw}{0.0}
\setval{case/svp/lc_s12l_5a/ris_noH/nao}{1404}
\setval{case/svp/lc_s12l_5a/ris_noH/status}{converged}
\setval{case/svp/lc_s12l_5a/ris_noH/t}{54}
\setval{case/svp/lc_s12l_5a/ris_noH/tfirst}{4}
\setval{case/svp/lc_s12l_5a/ris_noH/tfock}{49}
\setval{case/svp/lc_s12l_5a/ris_noH/th}{0.0}
\setval{case/svp/lc_s12l_5a/ris_noH/tlast}{2}
\setval{case/svp/lc_s12l_5a/ris_noH/tnonfock}{5}
\setval{case/svp/lc_s12l_7a_vertical_cation/diag/E}{-6279.3874}
\setval{case/svp/lc_s12l_7a_vertical_cation/diag/N}{84}
\setval{case/svp/lc_s12l_7a_vertical_cation/diag/Nn}{71}
\setval{case/svp/lc_s12l_7a_vertical_cation/diag/Nw}{13}
\setval{case/svp/lc_s12l_7a_vertical_cation/diag/dEmin}{0.00}
\setval{case/svp/lc_s12l_7a_vertical_cation/diag/gn}{0.0}
\setval{case/svp/lc_s12l_7a_vertical_cation/diag/gsw}{0.0}
\setval{case/svp/lc_s12l_7a_vertical_cation/diag/nao}{1847}
\setval{case/svp/lc_s12l_7a_vertical_cation/diag/status}{converged}
\setval{case/svp/lc_s12l_7a_vertical_cation/diag/t}{1356}
\setval{case/svp/lc_s12l_7a_vertical_cation/diag/tfirst}{22}
\setval{case/svp/lc_s12l_7a_vertical_cation/diag/tfock}{1342}
\setval{case/svp/lc_s12l_7a_vertical_cation/diag/th}{0.4}
\setval{case/svp/lc_s12l_7a_vertical_cation/diag/tlast}{8}
\setval{case/svp/lc_s12l_7a_vertical_cation/diag/tnonfock}{13}
\setval{case/svp/lc_s12l_7a_vertical_cation/diis/E}{-6279.3695}
\setval{case/svp/lc_s12l_7a_vertical_cation/diis/N}{170}
\setval{case/svp/lc_s12l_7a_vertical_cation/diis/dEmin}{17.87}
\setval{case/svp/lc_s12l_7a_vertical_cation/diis/gn}{0.0}
\setval{case/svp/lc_s12l_7a_vertical_cation/diis/nao}{1847}
\setval{case/svp/lc_s12l_7a_vertical_cation/diis/status}{converged}
\setval{case/svp/lc_s12l_7a_vertical_cation/diis/t}{1892}
\setval{case/svp/lc_s12l_7a_vertical_cation/diis/tfirst}{22}
\setval{case/svp/lc_s12l_7a_vertical_cation/diis/tfock}{1875}
\setval{case/svp/lc_s12l_7a_vertical_cation/diis/th}{0.5}
\setval{case/svp/lc_s12l_7a_vertical_cation/diis/tlast}{10}
\setval{case/svp/lc_s12l_7a_vertical_cation/diis/tnonfock}{17}
\setval{case/svp/lc_s12l_7a_vertical_cation/ris_base/E}{-6279.3874}
\setval{case/svp/lc_s12l_7a_vertical_cation/ris_base/N}{59}
\setval{case/svp/lc_s12l_7a_vertical_cation/ris_base/Nn}{46}
\setval{case/svp/lc_s12l_7a_vertical_cation/ris_base/Nw}{13}
\setval{case/svp/lc_s12l_7a_vertical_cation/ris_base/dEmin}{0.00}
\setval{case/svp/lc_s12l_7a_vertical_cation/ris_base/gn}{0.0}
\setval{case/svp/lc_s12l_7a_vertical_cation/ris_base/gsw}{0.0}
\setval{case/svp/lc_s12l_7a_vertical_cation/ris_base/nao}{1847}
\setval{case/svp/lc_s12l_7a_vertical_cation/ris_base/status}{converged}
\setval{case/svp/lc_s12l_7a_vertical_cation/ris_base/t}{1113}
\setval{case/svp/lc_s12l_7a_vertical_cation/ris_base/tfirst}{22}
\setval{case/svp/lc_s12l_7a_vertical_cation/ris_base/tfock}{991}
\setval{case/svp/lc_s12l_7a_vertical_cation/ris_base/th}{0.3}
\setval{case/svp/lc_s12l_7a_vertical_cation/ris_base/tlast}{9}
\setval{case/svp/lc_s12l_7a_vertical_cation/ris_base/tnonfock}{122}
\setval{case/svp/lc_s12l_7a_vertical_cation/ris_kt15/E}{-6279.3874}
\setval{case/svp/lc_s12l_7a_vertical_cation/ris_kt15/N}{59}
\setval{case/svp/lc_s12l_7a_vertical_cation/ris_kt15/Nn}{46}
\setval{case/svp/lc_s12l_7a_vertical_cation/ris_kt15/Nw}{13}
\setval{case/svp/lc_s12l_7a_vertical_cation/ris_kt15/dEmin}{0.00}
\setval{case/svp/lc_s12l_7a_vertical_cation/ris_kt15/gn}{0.0}
\setval{case/svp/lc_s12l_7a_vertical_cation/ris_kt15/gsw}{0.0}
\setval{case/svp/lc_s12l_7a_vertical_cation/ris_kt15/nao}{1847}
\setval{case/svp/lc_s12l_7a_vertical_cation/ris_kt15/status}{converged}
\setval{case/svp/lc_s12l_7a_vertical_cation/ris_kt15/t}{1106}
\setval{case/svp/lc_s12l_7a_vertical_cation/ris_kt15/tfirst}{22}
\setval{case/svp/lc_s12l_7a_vertical_cation/ris_kt15/tfock}{996}
\setval{case/svp/lc_s12l_7a_vertical_cation/ris_kt15/th}{0.3}
\setval{case/svp/lc_s12l_7a_vertical_cation/ris_kt15/tlast}{9}
\setval{case/svp/lc_s12l_7a_vertical_cation/ris_kt15/tnonfock}{110}
\setval{case/svp/lc_s12l_7a_vertical_cation/ris_noH/E}{-6279.3874}
\setval{case/svp/lc_s12l_7a_vertical_cation/ris_noH/N}{62}
\setval{case/svp/lc_s12l_7a_vertical_cation/ris_noH/Nn}{49}
\setval{case/svp/lc_s12l_7a_vertical_cation/ris_noH/Nw}{13}
\setval{case/svp/lc_s12l_7a_vertical_cation/ris_noH/dEmin}{0.00}
\setval{case/svp/lc_s12l_7a_vertical_cation/ris_noH/gn}{0.0}
\setval{case/svp/lc_s12l_7a_vertical_cation/ris_noH/gsw}{0.0}
\setval{case/svp/lc_s12l_7a_vertical_cation/ris_noH/nao}{1847}
\setval{case/svp/lc_s12l_7a_vertical_cation/ris_noH/status}{converged}
\setval{case/svp/lc_s12l_7a_vertical_cation/ris_noH/t}{1133}
\setval{case/svp/lc_s12l_7a_vertical_cation/ris_noH/tfirst}{23}
\setval{case/svp/lc_s12l_7a_vertical_cation/ris_noH/tfock}{1030}
\setval{case/svp/lc_s12l_7a_vertical_cation/ris_noH/th}{0.3}
\setval{case/svp/lc_s12l_7a_vertical_cation/ris_noH/tlast}{8}
\setval{case/svp/lc_s12l_7a_vertical_cation/ris_noH/tnonfock}{103}
\setval{case/svp/lc_s12l_host5/diag/E}{-2871.7384}
\setval{case/svp/lc_s12l_host5/diag/N}{21}
\setval{case/svp/lc_s12l_host5/diag/Nn}{14}
\setval{case/svp/lc_s12l_host5/diag/Nw}{7}
\setval{case/svp/lc_s12l_host5/diag/dEmin}{0.00}
\setval{case/svp/lc_s12l_host5/diag/gn}{0.0}
\setval{case/svp/lc_s12l_host5/diag/gsw}{0.0}
\setval{case/svp/lc_s12l_host5/diag/nao}{1262}
\setval{case/svp/lc_s12l_host5/diag/status}{converged}
\setval{case/svp/lc_s12l_host5/diag/t}{48}
\setval{case/svp/lc_s12l_host5/diag/tfirst}{3}
\setval{case/svp/lc_s12l_host5/diag/tfock}{47}
\setval{case/svp/lc_s12l_host5/diag/th}{0.0}
\setval{case/svp/lc_s12l_host5/diag/tlast}{1}
\setval{case/svp/lc_s12l_host5/diag/tnonfock}{1}
\setval{case/svp/lc_s12l_host5/diis/E}{-2871.7384}
\setval{case/svp/lc_s12l_host5/diis/N}{19}
\setval{case/svp/lc_s12l_host5/diis/dEmin}{0.00}
\setval{case/svp/lc_s12l_host5/diis/gn}{0.0}
\setval{case/svp/lc_s12l_host5/diis/nao}{1262}
\setval{case/svp/lc_s12l_host5/diis/status}{converged}
\setval{case/svp/lc_s12l_host5/diis/t}{42}
\setval{case/svp/lc_s12l_host5/diis/tfirst}{3}
\setval{case/svp/lc_s12l_host5/diis/tfock}{42}
\setval{case/svp/lc_s12l_host5/diis/th}{0.0}
\setval{case/svp/lc_s12l_host5/diis/tlast}{1}
\setval{case/svp/lc_s12l_host5/diis/tnonfock}{1}
\setval{case/svp/lc_s12l_host5/ris_base/E}{-2871.7384}
\setval{case/svp/lc_s12l_host5/ris_base/N}{14}
\setval{case/svp/lc_s12l_host5/ris_base/Nn}{7}
\setval{case/svp/lc_s12l_host5/ris_base/Nw}{7}
\setval{case/svp/lc_s12l_host5/ris_base/dEmin}{0.00}
\setval{case/svp/lc_s12l_host5/ris_base/gn}{0.0}
\setval{case/svp/lc_s12l_host5/ris_base/gsw}{0.0}
\setval{case/svp/lc_s12l_host5/ris_base/nao}{1262}
\setval{case/svp/lc_s12l_host5/ris_base/status}{converged}
\setval{case/svp/lc_s12l_host5/ris_base/t}{41}
\setval{case/svp/lc_s12l_host5/ris_base/tfirst}{3}
\setval{case/svp/lc_s12l_host5/ris_base/tfock}{33}
\setval{case/svp/lc_s12l_host5/ris_base/th}{0.0}
\setval{case/svp/lc_s12l_host5/ris_base/tlast}{1}
\setval{case/svp/lc_s12l_host5/ris_base/tnonfock}{8}
\setval{case/svp/lc_s12l_host5/ris_kt15/E}{-2871.7384}
\setval{case/svp/lc_s12l_host5/ris_kt15/N}{13}
\setval{case/svp/lc_s12l_host5/ris_kt15/Nn}{6}
\setval{case/svp/lc_s12l_host5/ris_kt15/Nw}{7}
\setval{case/svp/lc_s12l_host5/ris_kt15/dEmin}{0.00}
\setval{case/svp/lc_s12l_host5/ris_kt15/gn}{0.0}
\setval{case/svp/lc_s12l_host5/ris_kt15/gsw}{0.0}
\setval{case/svp/lc_s12l_host5/ris_kt15/nao}{1262}
\setval{case/svp/lc_s12l_host5/ris_kt15/status}{converged}
\setval{case/svp/lc_s12l_host5/ris_kt15/t}{35}
\setval{case/svp/lc_s12l_host5/ris_kt15/tfirst}{3}
\setval{case/svp/lc_s12l_host5/ris_kt15/tfock}{31}
\setval{case/svp/lc_s12l_host5/ris_kt15/th}{0.0}
\setval{case/svp/lc_s12l_host5/ris_kt15/tlast}{1}
\setval{case/svp/lc_s12l_host5/ris_kt15/tnonfock}{4}
\setval{case/svp/lc_s12l_host5/ris_noH/E}{-2871.7384}
\setval{case/svp/lc_s12l_host5/ris_noH/N}{14}
\setval{case/svp/lc_s12l_host5/ris_noH/Nn}{7}
\setval{case/svp/lc_s12l_host5/ris_noH/Nw}{7}
\setval{case/svp/lc_s12l_host5/ris_noH/dEmin}{0.00}
\setval{case/svp/lc_s12l_host5/ris_noH/gn}{0.0}
\setval{case/svp/lc_s12l_host5/ris_noH/gsw}{0.0}
\setval{case/svp/lc_s12l_host5/ris_noH/nao}{1262}
\setval{case/svp/lc_s12l_host5/ris_noH/status}{converged}
\setval{case/svp/lc_s12l_host5/ris_noH/t}{37}
\setval{case/svp/lc_s12l_host5/ris_noH/tfirst}{3}
\setval{case/svp/lc_s12l_host5/ris_noH/tfock}{33}
\setval{case/svp/lc_s12l_host5/ris_noH/th}{0.0}
\setval{case/svp/lc_s12l_host5/ris_noH/tlast}{2}
\setval{case/svp/lc_s12l_host5/ris_noH/tnonfock}{4}
\setval{case/svp/lc_s30l_13/diag/E}{-5130.0750}
\setval{case/svp/lc_s30l_13/diag/N}{22}
\setval{case/svp/lc_s30l_13/diag/Nn}{14}
\setval{case/svp/lc_s30l_13/diag/Nw}{8}
\setval{case/svp/lc_s30l_13/diag/dEmin}{0.00}
\setval{case/svp/lc_s30l_13/diag/gn}{0.0}
\setval{case/svp/lc_s30l_13/diag/gsw}{0.0}
\setval{case/svp/lc_s30l_13/diag/nao}{2069}
\setval{case/svp/lc_s30l_13/diag/status}{converged}
\setval{case/svp/lc_s30l_13/diag/t}{177}
\setval{case/svp/lc_s30l_13/diag/tfirst}{12}
\setval{case/svp/lc_s30l_13/diag/tfock}{174}
\setval{case/svp/lc_s30l_13/diag/th}{0.0}
\setval{case/svp/lc_s30l_13/diag/tlast}{4}
\setval{case/svp/lc_s30l_13/diag/tnonfock}{3}
\setval{case/svp/lc_s30l_13/diis/E}{-5130.0750}
\setval{case/svp/lc_s30l_13/diis/N}{19}
\setval{case/svp/lc_s30l_13/diis/dEmin}{0.00}
\setval{case/svp/lc_s30l_13/diis/gn}{0.0}
\setval{case/svp/lc_s30l_13/diis/nao}{2069}
\setval{case/svp/lc_s30l_13/diis/status}{converged}
\setval{case/svp/lc_s30l_13/diis/t}{152}
\setval{case/svp/lc_s30l_13/diis/tfirst}{12}
\setval{case/svp/lc_s30l_13/diis/tfock}{151}
\setval{case/svp/lc_s30l_13/diis/th}{0.0}
\setval{case/svp/lc_s30l_13/diis/tlast}{4}
\setval{case/svp/lc_s30l_13/diis/tnonfock}{2}
\setval{case/svp/lc_s30l_13/ris_base/E}{-5130.0750}
\setval{case/svp/lc_s30l_13/ris_base/N}{14}
\setval{case/svp/lc_s30l_13/ris_base/Nn}{6}
\setval{case/svp/lc_s30l_13/ris_base/Nw}{8}
\setval{case/svp/lc_s30l_13/ris_base/dEmin}{0.00}
\setval{case/svp/lc_s30l_13/ris_base/gn}{0.0}
\setval{case/svp/lc_s30l_13/ris_base/gsw}{0.0}
\setval{case/svp/lc_s30l_13/ris_base/nao}{2069}
\setval{case/svp/lc_s30l_13/ris_base/status}{converged}
\setval{case/svp/lc_s30l_13/ris_base/t}{140}
\setval{case/svp/lc_s30l_13/ris_base/tfirst}{12}
\setval{case/svp/lc_s30l_13/ris_base/tfock}{126}
\setval{case/svp/lc_s30l_13/ris_base/th}{0.0}
\setval{case/svp/lc_s30l_13/ris_base/tlast}{4}
\setval{case/svp/lc_s30l_13/ris_base/tnonfock}{14}
\setval{case/svp/lc_s30l_13/ris_kt15/E}{-5130.0750}
\setval{case/svp/lc_s30l_13/ris_kt15/N}{14}
\setval{case/svp/lc_s30l_13/ris_kt15/Nn}{6}
\setval{case/svp/lc_s30l_13/ris_kt15/Nw}{8}
\setval{case/svp/lc_s30l_13/ris_kt15/dEmin}{0.00}
\setval{case/svp/lc_s30l_13/ris_kt15/gn}{0.0}
\setval{case/svp/lc_s30l_13/ris_kt15/gsw}{0.0}
\setval{case/svp/lc_s30l_13/ris_kt15/nao}{2069}
\setval{case/svp/lc_s30l_13/ris_kt15/status}{converged}
\setval{case/svp/lc_s30l_13/ris_kt15/t}{136}
\setval{case/svp/lc_s30l_13/ris_kt15/tfirst}{12}
\setval{case/svp/lc_s30l_13/ris_kt15/tfock}{126}
\setval{case/svp/lc_s30l_13/ris_kt15/th}{0.0}
\setval{case/svp/lc_s30l_13/ris_kt15/tlast}{4}
\setval{case/svp/lc_s30l_13/ris_kt15/tnonfock}{10}
\setval{case/svp/lc_s30l_13/ris_noH/E}{-5130.0750}
\setval{case/svp/lc_s30l_13/ris_noH/N}{15}
\setval{case/svp/lc_s30l_13/ris_noH/Nn}{7}
\setval{case/svp/lc_s30l_13/ris_noH/Nw}{8}
\setval{case/svp/lc_s30l_13/ris_noH/dEmin}{0.00}
\setval{case/svp/lc_s30l_13/ris_noH/gn}{0.0}
\setval{case/svp/lc_s30l_13/ris_noH/gsw}{0.0}
\setval{case/svp/lc_s30l_13/ris_noH/nao}{2069}
\setval{case/svp/lc_s30l_13/ris_noH/status}{converged}
\setval{case/svp/lc_s30l_13/ris_noH/t}{142}
\setval{case/svp/lc_s30l_13/ris_noH/tfirst}{12}
\setval{case/svp/lc_s30l_13/ris_noH/tfock}{132}
\setval{case/svp/lc_s30l_13/ris_noH/th}{0.0}
\setval{case/svp/lc_s30l_13/ris_noH/tlast}{4}
\setval{case/svp/lc_s30l_13/ris_noH/tnonfock}{11}
\setval{case/svp/lc_s30l_29/diag/E}{-2641.0097}
\setval{case/svp/lc_s30l_29/diag/N}{21}
\setval{case/svp/lc_s30l_29/diag/Nn}{14}
\setval{case/svp/lc_s30l_29/diag/Nw}{7}
\setval{case/svp/lc_s30l_29/diag/dEmin}{0.00}
\setval{case/svp/lc_s30l_29/diag/gn}{0.0}
\setval{case/svp/lc_s30l_29/diag/gsw}{0.0}
\setval{case/svp/lc_s30l_29/diag/nao}{1145}
\setval{case/svp/lc_s30l_29/diag/status}{converged}
\setval{case/svp/lc_s30l_29/diag/t}{57}
\setval{case/svp/lc_s30l_29/diag/tfirst}{4}
\setval{case/svp/lc_s30l_29/diag/tfock}{55}
\setval{case/svp/lc_s30l_29/diag/th}{0.0}
\setval{case/svp/lc_s30l_29/diag/tlast}{2}
\setval{case/svp/lc_s30l_29/diag/tnonfock}{1}
\setval{case/svp/lc_s30l_29/diis/E}{-2641.0097}
\setval{case/svp/lc_s30l_29/diis/N}{18}
\setval{case/svp/lc_s30l_29/diis/dEmin}{0.00}
\setval{case/svp/lc_s30l_29/diis/gn}{0.0}
\setval{case/svp/lc_s30l_29/diis/nao}{1145}
\setval{case/svp/lc_s30l_29/diis/status}{converged}
\setval{case/svp/lc_s30l_29/diis/t}{48}
\setval{case/svp/lc_s30l_29/diis/tfirst}{4}
\setval{case/svp/lc_s30l_29/diis/tfock}{47}
\setval{case/svp/lc_s30l_29/diis/th}{0.0}
\setval{case/svp/lc_s30l_29/diis/tlast}{2}
\setval{case/svp/lc_s30l_29/diis/tnonfock}{1}
\setval{case/svp/lc_s30l_29/ris_base/E}{-2641.0097}
\setval{case/svp/lc_s30l_29/ris_base/N}{13}
\setval{case/svp/lc_s30l_29/ris_base/Nn}{6}
\setval{case/svp/lc_s30l_29/ris_base/Nw}{7}
\setval{case/svp/lc_s30l_29/ris_base/dEmin}{0.00}
\setval{case/svp/lc_s30l_29/ris_base/gn}{0.0}
\setval{case/svp/lc_s30l_29/ris_base/gsw}{0.0}
\setval{case/svp/lc_s30l_29/ris_base/nao}{1145}
\setval{case/svp/lc_s30l_29/ris_base/status}{converged}
\setval{case/svp/lc_s30l_29/ris_base/t}{47}
\setval{case/svp/lc_s30l_29/ris_base/tfirst}{4}
\setval{case/svp/lc_s30l_29/ris_base/tfock}{38}
\setval{case/svp/lc_s30l_29/ris_base/th}{0.0}
\setval{case/svp/lc_s30l_29/ris_base/tlast}{2}
\setval{case/svp/lc_s30l_29/ris_base/tnonfock}{10}
\setval{case/svp/lc_s30l_29/ris_kt15/E}{-2641.0097}
\setval{case/svp/lc_s30l_29/ris_kt15/N}{13}
\setval{case/svp/lc_s30l_29/ris_kt15/Nn}{6}
\setval{case/svp/lc_s30l_29/ris_kt15/Nw}{7}
\setval{case/svp/lc_s30l_29/ris_kt15/dEmin}{0.00}
\setval{case/svp/lc_s30l_29/ris_kt15/gn}{0.0}
\setval{case/svp/lc_s30l_29/ris_kt15/gsw}{0.0}
\setval{case/svp/lc_s30l_29/ris_kt15/nao}{1145}
\setval{case/svp/lc_s30l_29/ris_kt15/status}{converged}
\setval{case/svp/lc_s30l_29/ris_kt15/t}{42}
\setval{case/svp/lc_s30l_29/ris_kt15/tfirst}{4}
\setval{case/svp/lc_s30l_29/ris_kt15/tfock}{37}
\setval{case/svp/lc_s30l_29/ris_kt15/th}{0.0}
\setval{case/svp/lc_s30l_29/ris_kt15/tlast}{2}
\setval{case/svp/lc_s30l_29/ris_kt15/tnonfock}{4}
\setval{case/svp/lc_s30l_29/ris_noH/E}{-2641.0097}
\setval{case/svp/lc_s30l_29/ris_noH/N}{14}
\setval{case/svp/lc_s30l_29/ris_noH/Nn}{7}
\setval{case/svp/lc_s30l_29/ris_noH/Nw}{7}
\setval{case/svp/lc_s30l_29/ris_noH/dEmin}{0.00}
\setval{case/svp/lc_s30l_29/ris_noH/gn}{0.0}
\setval{case/svp/lc_s30l_29/ris_noH/gsw}{0.0}
\setval{case/svp/lc_s30l_29/ris_noH/nao}{1145}
\setval{case/svp/lc_s30l_29/ris_noH/status}{converged}
\setval{case/svp/lc_s30l_29/ris_noH/t}{43}
\setval{case/svp/lc_s30l_29/ris_noH/tfirst}{4}
\setval{case/svp/lc_s30l_29/ris_noH/tfock}{40}
\setval{case/svp/lc_s30l_29/ris_noH/th}{0.0}
\setval{case/svp/lc_s30l_29/ris_noH/tlast}{2}
\setval{case/svp/lc_s30l_29/ris_noH/tnonfock}{4}
\setval{case/svp/lnci16_molmus_guest_vertical_cation/diag/E}{-5804.8290}
\setval{case/svp/lnci16_molmus_guest_vertical_cation/diag/N}{57}
\setval{case/svp/lnci16_molmus_guest_vertical_cation/diag/Nn}{33}
\setval{case/svp/lnci16_molmus_guest_vertical_cation/diag/Nw}{24}
\setval{case/svp/lnci16_molmus_guest_vertical_cation/diag/dEmin}{0.00}
\setval{case/svp/lnci16_molmus_guest_vertical_cation/diag/gn}{0.0}
\setval{case/svp/lnci16_molmus_guest_vertical_cation/diag/gsw}{0.0}
\setval{case/svp/lnci16_molmus_guest_vertical_cation/diag/nao}{2214}
\setval{case/svp/lnci16_molmus_guest_vertical_cation/diag/status}{converged}
\setval{case/svp/lnci16_molmus_guest_vertical_cation/diag/t}{411}
\setval{case/svp/lnci16_molmus_guest_vertical_cation/diag/tfirst}{9}
\setval{case/svp/lnci16_molmus_guest_vertical_cation/diag/tfock}{400}
\setval{case/svp/lnci16_molmus_guest_vertical_cation/diag/th}{0.1}
\setval{case/svp/lnci16_molmus_guest_vertical_cation/diag/tlast}{4}
\setval{case/svp/lnci16_molmus_guest_vertical_cation/diag/tnonfock}{10}
\setval{case/svp/lnci16_molmus_guest_vertical_cation/diis/E}{-5804.8290}
\setval{case/svp/lnci16_molmus_guest_vertical_cation/diis/N}{51}
\setval{case/svp/lnci16_molmus_guest_vertical_cation/diis/dEmin}{0.00}
\setval{case/svp/lnci16_molmus_guest_vertical_cation/diis/gn}{0.0}
\setval{case/svp/lnci16_molmus_guest_vertical_cation/diis/nao}{2214}
\setval{case/svp/lnci16_molmus_guest_vertical_cation/diis/status}{converged}
\setval{case/svp/lnci16_molmus_guest_vertical_cation/diis/t}{374}
\setval{case/svp/lnci16_molmus_guest_vertical_cation/diis/tfirst}{9}
\setval{case/svp/lnci16_molmus_guest_vertical_cation/diis/tfock}{363}
\setval{case/svp/lnci16_molmus_guest_vertical_cation/diis/th}{0.1}
\setval{case/svp/lnci16_molmus_guest_vertical_cation/diis/tlast}{4}
\setval{case/svp/lnci16_molmus_guest_vertical_cation/diis/tnonfock}{10}
\setval{case/svp/lnci16_molmus_guest_vertical_cation/ris_base/E}{-5804.8290}
\setval{case/svp/lnci16_molmus_guest_vertical_cation/ris_base/N}{35}
\setval{case/svp/lnci16_molmus_guest_vertical_cation/ris_base/Nn}{11}
\setval{case/svp/lnci16_molmus_guest_vertical_cation/ris_base/Nw}{24}
\setval{case/svp/lnci16_molmus_guest_vertical_cation/ris_base/dEmin}{0.00}
\setval{case/svp/lnci16_molmus_guest_vertical_cation/ris_base/gn}{0.0}
\setval{case/svp/lnci16_molmus_guest_vertical_cation/ris_base/gsw}{0.0}
\setval{case/svp/lnci16_molmus_guest_vertical_cation/ris_base/nao}{2214}
\setval{case/svp/lnci16_molmus_guest_vertical_cation/ris_base/status}{converged}
\setval{case/svp/lnci16_molmus_guest_vertical_cation/ris_base/t}{348}
\setval{case/svp/lnci16_molmus_guest_vertical_cation/ris_base/tfirst}{10}
\setval{case/svp/lnci16_molmus_guest_vertical_cation/ris_base/tfock}{271}
\setval{case/svp/lnci16_molmus_guest_vertical_cation/ris_base/th}{0.1}
\setval{case/svp/lnci16_molmus_guest_vertical_cation/ris_base/tlast}{4}
\setval{case/svp/lnci16_molmus_guest_vertical_cation/ris_base/tnonfock}{77}
\setval{case/svp/lnci16_molmus_guest_vertical_cation/ris_kt15/E}{-5804.8290}
\setval{case/svp/lnci16_molmus_guest_vertical_cation/ris_kt15/N}{35}
\setval{case/svp/lnci16_molmus_guest_vertical_cation/ris_kt15/Nn}{11}
\setval{case/svp/lnci16_molmus_guest_vertical_cation/ris_kt15/Nw}{24}
\setval{case/svp/lnci16_molmus_guest_vertical_cation/ris_kt15/dEmin}{0.00}
\setval{case/svp/lnci16_molmus_guest_vertical_cation/ris_kt15/gn}{0.0}
\setval{case/svp/lnci16_molmus_guest_vertical_cation/ris_kt15/gsw}{0.0}
\setval{case/svp/lnci16_molmus_guest_vertical_cation/ris_kt15/nao}{2214}
\setval{case/svp/lnci16_molmus_guest_vertical_cation/ris_kt15/status}{converged}
\setval{case/svp/lnci16_molmus_guest_vertical_cation/ris_kt15/t}{327}
\setval{case/svp/lnci16_molmus_guest_vertical_cation/ris_kt15/tfirst}{9}
\setval{case/svp/lnci16_molmus_guest_vertical_cation/ris_kt15/tfock}{270}
\setval{case/svp/lnci16_molmus_guest_vertical_cation/ris_kt15/th}{0.1}
\setval{case/svp/lnci16_molmus_guest_vertical_cation/ris_kt15/tlast}{4}
\setval{case/svp/lnci16_molmus_guest_vertical_cation/ris_kt15/tnonfock}{57}
\setval{case/svp/lnci16_molmus_guest_vertical_cation/ris_noH/E}{-5804.8290}
\setval{case/svp/lnci16_molmus_guest_vertical_cation/ris_noH/N}{36}
\setval{case/svp/lnci16_molmus_guest_vertical_cation/ris_noH/Nn}{12}
\setval{case/svp/lnci16_molmus_guest_vertical_cation/ris_noH/Nw}{24}
\setval{case/svp/lnci16_molmus_guest_vertical_cation/ris_noH/dEmin}{0.00}
\setval{case/svp/lnci16_molmus_guest_vertical_cation/ris_noH/gn}{0.0}
\setval{case/svp/lnci16_molmus_guest_vertical_cation/ris_noH/gsw}{0.0}
\setval{case/svp/lnci16_molmus_guest_vertical_cation/ris_noH/nao}{2214}
\setval{case/svp/lnci16_molmus_guest_vertical_cation/ris_noH/status}{converged}
\setval{case/svp/lnci16_molmus_guest_vertical_cation/ris_noH/t}{316}
\setval{case/svp/lnci16_molmus_guest_vertical_cation/ris_noH/tfirst}{9}
\setval{case/svp/lnci16_molmus_guest_vertical_cation/ris_noH/tfock}{276}
\setval{case/svp/lnci16_molmus_guest_vertical_cation/ris_noH/th}{0.1}
\setval{case/svp/lnci16_molmus_guest_vertical_cation/ris_noH/tlast}{4}
\setval{case/svp/lnci16_molmus_guest_vertical_cation/ris_noH/tnonfock}{40}
\setval{case/svp/pah_acene16_triplet/diag/E}{-2531.9711}
\setval{case/svp/pah_acene16_triplet/diag/N}{31}
\setval{case/svp/pah_acene16_triplet/diag/Nn}{24}
\setval{case/svp/pah_acene16_triplet/diag/Nw}{7}
\setval{case/svp/pah_acene16_triplet/diag/dEmin}{0.00}
\setval{case/svp/pah_acene16_triplet/diag/gn}{0.0}
\setval{case/svp/pah_acene16_triplet/diag/gsw}{0.0}
\setval{case/svp/pah_acene16_triplet/diag/nao}{1104}
\setval{case/svp/pah_acene16_triplet/diag/status}{converged}
\setval{case/svp/pah_acene16_triplet/diag/t}{62}
\setval{case/svp/pah_acene16_triplet/diag/tfirst}{2}
\setval{case/svp/pah_acene16_triplet/diag/tfock}{59}
\setval{case/svp/pah_acene16_triplet/diag/th}{0.0}
\setval{case/svp/pah_acene16_triplet/diag/tlast}{2}
\setval{case/svp/pah_acene16_triplet/diag/tnonfock}{2}
\setval{case/svp/pah_acene16_triplet/diis/E}{-2531.9711}
\setval{case/svp/pah_acene16_triplet/diis/N}{33}
\setval{case/svp/pah_acene16_triplet/diis/dEmin}{0.00}
\setval{case/svp/pah_acene16_triplet/diis/gn}{0.0}
\setval{case/svp/pah_acene16_triplet/diis/nao}{1104}
\setval{case/svp/pah_acene16_triplet/diis/status}{converged}
\setval{case/svp/pah_acene16_triplet/diis/t}{62}
\setval{case/svp/pah_acene16_triplet/diis/tfirst}{2}
\setval{case/svp/pah_acene16_triplet/diis/tfock}{60}
\setval{case/svp/pah_acene16_triplet/diis/th}{0.0}
\setval{case/svp/pah_acene16_triplet/diis/tlast}{1}
\setval{case/svp/pah_acene16_triplet/diis/tnonfock}{2}
\setval{case/svp/pah_acene16_triplet/ris_base/E}{-2531.9711}
\setval{case/svp/pah_acene16_triplet/ris_base/N}{17}
\setval{case/svp/pah_acene16_triplet/ris_base/Nn}{10}
\setval{case/svp/pah_acene16_triplet/ris_base/Nw}{7}
\setval{case/svp/pah_acene16_triplet/ris_base/dEmin}{0.00}
\setval{case/svp/pah_acene16_triplet/ris_base/gn}{0.0}
\setval{case/svp/pah_acene16_triplet/ris_base/gsw}{0.0}
\setval{case/svp/pah_acene16_triplet/ris_base/nao}{1104}
\setval{case/svp/pah_acene16_triplet/ris_base/status}{converged}
\setval{case/svp/pah_acene16_triplet/ris_base/t}{42}
\setval{case/svp/pah_acene16_triplet/ris_base/tfirst}{2}
\setval{case/svp/pah_acene16_triplet/ris_base/tfock}{33}
\setval{case/svp/pah_acene16_triplet/ris_base/th}{0.0}
\setval{case/svp/pah_acene16_triplet/ris_base/tlast}{1}
\setval{case/svp/pah_acene16_triplet/ris_base/tnonfock}{9}
\setval{case/svp/pah_acene16_triplet/ris_kt15/E}{-2531.9711}
\setval{case/svp/pah_acene16_triplet/ris_kt15/N}{17}
\setval{case/svp/pah_acene16_triplet/ris_kt15/Nn}{10}
\setval{case/svp/pah_acene16_triplet/ris_kt15/Nw}{7}
\setval{case/svp/pah_acene16_triplet/ris_kt15/dEmin}{0.00}
\setval{case/svp/pah_acene16_triplet/ris_kt15/gn}{0.0}
\setval{case/svp/pah_acene16_triplet/ris_kt15/gsw}{0.0}
\setval{case/svp/pah_acene16_triplet/ris_kt15/nao}{1104}
\setval{case/svp/pah_acene16_triplet/ris_kt15/status}{converged}
\setval{case/svp/pah_acene16_triplet/ris_kt15/t}{42}
\setval{case/svp/pah_acene16_triplet/ris_kt15/tfirst}{2}
\setval{case/svp/pah_acene16_triplet/ris_kt15/tfock}{34}
\setval{case/svp/pah_acene16_triplet/ris_kt15/th}{0.0}
\setval{case/svp/pah_acene16_triplet/ris_kt15/tlast}{2}
\setval{case/svp/pah_acene16_triplet/ris_kt15/tnonfock}{8}
\setval{case/svp/pah_acene16_triplet/ris_noH/E}{-2531.9711}
\setval{case/svp/pah_acene16_triplet/ris_noH/N}{17}
\setval{case/svp/pah_acene16_triplet/ris_noH/Nn}{10}
\setval{case/svp/pah_acene16_triplet/ris_noH/Nw}{7}
\setval{case/svp/pah_acene16_triplet/ris_noH/dEmin}{0.00}
\setval{case/svp/pah_acene16_triplet/ris_noH/gn}{0.0}
\setval{case/svp/pah_acene16_triplet/ris_noH/gsw}{0.0}
\setval{case/svp/pah_acene16_triplet/ris_noH/nao}{1104}
\setval{case/svp/pah_acene16_triplet/ris_noH/status}{converged}
\setval{case/svp/pah_acene16_triplet/ris_noH/t}{41}
\setval{case/svp/pah_acene16_triplet/ris_noH/tfirst}{2}
\setval{case/svp/pah_acene16_triplet/ris_noH/tfock}{33}
\setval{case/svp/pah_acene16_triplet/ris_noH/th}{0.0}
\setval{case/svp/pah_acene16_triplet/ris_noH/tlast}{1}
\setval{case/svp/pah_acene16_triplet/ris_noH/tnonfock}{8}
\setval{case/svp/pah_acene20_triplet/diag/E}{-3145.3594}
\setval{case/svp/pah_acene20_triplet/diag/N}{33}
\setval{case/svp/pah_acene20_triplet/diag/Nn}{25}
\setval{case/svp/pah_acene20_triplet/diag/Nw}{8}
\setval{case/svp/pah_acene20_triplet/diag/dEmin}{0.00}
\setval{case/svp/pah_acene20_triplet/diag/gn}{0.0}
\setval{case/svp/pah_acene20_triplet/diag/gsw}{0.0}
\setval{case/svp/pah_acene20_triplet/diag/nao}{1368}
\setval{case/svp/pah_acene20_triplet/diag/status}{converged}
\setval{case/svp/pah_acene20_triplet/diag/t}{85}
\setval{case/svp/pah_acene20_triplet/diag/tfirst}{3}
\setval{case/svp/pah_acene20_triplet/diag/tfock}{81}
\setval{case/svp/pah_acene20_triplet/diag/th}{0.0}
\setval{case/svp/pah_acene20_triplet/diag/tlast}{2}
\setval{case/svp/pah_acene20_triplet/diag/tnonfock}{3}
\setval{case/svp/pah_acene20_triplet/diis/E}{-3145.3594}
\setval{case/svp/pah_acene20_triplet/diis/N}{36}
\setval{case/svp/pah_acene20_triplet/diis/dEmin}{0.00}
\setval{case/svp/pah_acene20_triplet/diis/gn}{0.0}
\setval{case/svp/pah_acene20_triplet/diis/nao}{1368}
\setval{case/svp/pah_acene20_triplet/diis/status}{converged}
\setval{case/svp/pah_acene20_triplet/diis/t}{90}
\setval{case/svp/pah_acene20_triplet/diis/tfirst}{3}
\setval{case/svp/pah_acene20_triplet/diis/tfock}{88}
\setval{case/svp/pah_acene20_triplet/diis/th}{0.0}
\setval{case/svp/pah_acene20_triplet/diis/tlast}{3}
\setval{case/svp/pah_acene20_triplet/diis/tnonfock}{2}
\setval{case/svp/pah_acene20_triplet/ris_base/E}{-3145.3594}
\setval{case/svp/pah_acene20_triplet/ris_base/N}{18}
\setval{case/svp/pah_acene20_triplet/ris_base/Nn}{10}
\setval{case/svp/pah_acene20_triplet/ris_base/Nw}{8}
\setval{case/svp/pah_acene20_triplet/ris_base/dEmin}{0.00}
\setval{case/svp/pah_acene20_triplet/ris_base/gn}{0.0}
\setval{case/svp/pah_acene20_triplet/ris_base/gsw}{0.0}
\setval{case/svp/pah_acene20_triplet/ris_base/nao}{1368}
\setval{case/svp/pah_acene20_triplet/ris_base/status}{converged}
\setval{case/svp/pah_acene20_triplet/ris_base/t}{60}
\setval{case/svp/pah_acene20_triplet/ris_base/tfirst}{3}
\setval{case/svp/pah_acene20_triplet/ris_base/tfock}{47}
\setval{case/svp/pah_acene20_triplet/ris_base/th}{0.0}
\setval{case/svp/pah_acene20_triplet/ris_base/tlast}{2}
\setval{case/svp/pah_acene20_triplet/ris_base/tnonfock}{13}
\setval{case/svp/pah_acene20_triplet/ris_kt15/E}{-3145.3594}
\setval{case/svp/pah_acene20_triplet/ris_kt15/N}{19}
\setval{case/svp/pah_acene20_triplet/ris_kt15/Nn}{11}
\setval{case/svp/pah_acene20_triplet/ris_kt15/Nw}{8}
\setval{case/svp/pah_acene20_triplet/ris_kt15/dEmin}{0.00}
\setval{case/svp/pah_acene20_triplet/ris_kt15/gn}{0.0}
\setval{case/svp/pah_acene20_triplet/ris_kt15/gsw}{0.0}
\setval{case/svp/pah_acene20_triplet/ris_kt15/nao}{1368}
\setval{case/svp/pah_acene20_triplet/ris_kt15/status}{converged}
\setval{case/svp/pah_acene20_triplet/ris_kt15/t}{63}
\setval{case/svp/pah_acene20_triplet/ris_kt15/tfirst}{3}
\setval{case/svp/pah_acene20_triplet/ris_kt15/tfock}{49}
\setval{case/svp/pah_acene20_triplet/ris_kt15/th}{0.0}
\setval{case/svp/pah_acene20_triplet/ris_kt15/tlast}{2}
\setval{case/svp/pah_acene20_triplet/ris_kt15/tnonfock}{14}
\setval{case/svp/pah_acene20_triplet/ris_noH/E}{-3145.3594}
\setval{case/svp/pah_acene20_triplet/ris_noH/N}{18}
\setval{case/svp/pah_acene20_triplet/ris_noH/Nn}{10}
\setval{case/svp/pah_acene20_triplet/ris_noH/Nw}{8}
\setval{case/svp/pah_acene20_triplet/ris_noH/dEmin}{0.00}
\setval{case/svp/pah_acene20_triplet/ris_noH/gn}{0.0}
\setval{case/svp/pah_acene20_triplet/ris_noH/gsw}{0.0}
\setval{case/svp/pah_acene20_triplet/ris_noH/nao}{1368}
\setval{case/svp/pah_acene20_triplet/ris_noH/status}{converged}
\setval{case/svp/pah_acene20_triplet/ris_noH/t}{59}
\setval{case/svp/pah_acene20_triplet/ris_noH/tfirst}{3}
\setval{case/svp/pah_acene20_triplet/ris_noH/tfock}{47}
\setval{case/svp/pah_acene20_triplet/ris_noH/th}{0.0}
\setval{case/svp/pah_acene20_triplet/ris_noH/tlast}{2}
\setval{case/svp/pah_acene20_triplet/ris_noH/tnonfock}{12}
\setval{case/svp/pah_acene8_triplet/diag/E}{-1305.2203}
\setval{case/svp/pah_acene8_triplet/diag/N}{21}
\setval{case/svp/pah_acene8_triplet/diag/Nn}{15}
\setval{case/svp/pah_acene8_triplet/diag/Nw}{6}
\setval{case/svp/pah_acene8_triplet/diag/dEmin}{0.00}
\setval{case/svp/pah_acene8_triplet/diag/gn}{0.0}
\setval{case/svp/pah_acene8_triplet/diag/gsw}{0.0}
\setval{case/svp/pah_acene8_triplet/diag/nao}{576}
\setval{case/svp/pah_acene8_triplet/diag/status}{converged}
\setval{case/svp/pah_acene8_triplet/diag/t}{23}
\setval{case/svp/pah_acene8_triplet/diag/tfirst}{1}
\setval{case/svp/pah_acene8_triplet/diag/tfock}{22}
\setval{case/svp/pah_acene8_triplet/diag/th}{0.0}
\setval{case/svp/pah_acene8_triplet/diag/tlast}{1}
\setval{case/svp/pah_acene8_triplet/diag/tnonfock}{1}
\setval{case/svp/pah_acene8_triplet/diis/E}{-1305.2203}
\setval{case/svp/pah_acene8_triplet/diis/N}{19}
\setval{case/svp/pah_acene8_triplet/diis/dEmin}{0.00}
\setval{case/svp/pah_acene8_triplet/diis/gn}{0.0}
\setval{case/svp/pah_acene8_triplet/diis/nao}{576}
\setval{case/svp/pah_acene8_triplet/diis/status}{converged}
\setval{case/svp/pah_acene8_triplet/diis/t}{21}
\setval{case/svp/pah_acene8_triplet/diis/tfirst}{1}
\setval{case/svp/pah_acene8_triplet/diis/tfock}{18}
\setval{case/svp/pah_acene8_triplet/diis/th}{0.0}
\setval{case/svp/pah_acene8_triplet/diis/tlast}{1}
\setval{case/svp/pah_acene8_triplet/diis/tnonfock}{3}
\setval{case/svp/pah_acene8_triplet/ris_base/E}{-1305.2203}
\setval{case/svp/pah_acene8_triplet/ris_base/N}{13}
\setval{case/svp/pah_acene8_triplet/ris_base/Nn}{7}
\setval{case/svp/pah_acene8_triplet/ris_base/Nw}{6}
\setval{case/svp/pah_acene8_triplet/ris_base/dEmin}{0.00}
\setval{case/svp/pah_acene8_triplet/ris_base/gn}{0.0}
\setval{case/svp/pah_acene8_triplet/ris_base/gsw}{0.0}
\setval{case/svp/pah_acene8_triplet/ris_base/nao}{576}
\setval{case/svp/pah_acene8_triplet/ris_base/status}{converged}
\setval{case/svp/pah_acene8_triplet/ris_base/t}{30}
\setval{case/svp/pah_acene8_triplet/ris_base/tfirst}{1}
\setval{case/svp/pah_acene8_triplet/ris_base/tfock}{13}
\setval{case/svp/pah_acene8_triplet/ris_base/th}{0.0}
\setval{case/svp/pah_acene8_triplet/ris_base/tlast}{1}
\setval{case/svp/pah_acene8_triplet/ris_base/tnonfock}{17}
\setval{case/svp/pah_acene8_triplet/ris_kt15/E}{-1305.2203}
\setval{case/svp/pah_acene8_triplet/ris_kt15/N}{13}
\setval{case/svp/pah_acene8_triplet/ris_kt15/Nn}{7}
\setval{case/svp/pah_acene8_triplet/ris_kt15/Nw}{6}
\setval{case/svp/pah_acene8_triplet/ris_kt15/dEmin}{0.00}
\setval{case/svp/pah_acene8_triplet/ris_kt15/gn}{0.0}
\setval{case/svp/pah_acene8_triplet/ris_kt15/gsw}{0.0}
\setval{case/svp/pah_acene8_triplet/ris_kt15/nao}{576}
\setval{case/svp/pah_acene8_triplet/ris_kt15/status}{converged}
\setval{case/svp/pah_acene8_triplet/ris_kt15/t}{17}
\setval{case/svp/pah_acene8_triplet/ris_kt15/tfirst}{1}
\setval{case/svp/pah_acene8_triplet/ris_kt15/tfock}{13}
\setval{case/svp/pah_acene8_triplet/ris_kt15/th}{0.0}
\setval{case/svp/pah_acene8_triplet/ris_kt15/tlast}{1}
\setval{case/svp/pah_acene8_triplet/ris_kt15/tnonfock}{3}
\setval{case/svp/pah_acene8_triplet/ris_noH/E}{-1305.2203}
\setval{case/svp/pah_acene8_triplet/ris_noH/N}{13}
\setval{case/svp/pah_acene8_triplet/ris_noH/Nn}{7}
\setval{case/svp/pah_acene8_triplet/ris_noH/Nw}{6}
\setval{case/svp/pah_acene8_triplet/ris_noH/dEmin}{0.00}
\setval{case/svp/pah_acene8_triplet/ris_noH/gn}{0.0}
\setval{case/svp/pah_acene8_triplet/ris_noH/gsw}{0.0}
\setval{case/svp/pah_acene8_triplet/ris_noH/nao}{576}
\setval{case/svp/pah_acene8_triplet/ris_noH/status}{converged}
\setval{case/svp/pah_acene8_triplet/ris_noH/t}{16}
\setval{case/svp/pah_acene8_triplet/ris_noH/tfirst}{1}
\setval{case/svp/pah_acene8_triplet/ris_noH/tfock}{13}
\setval{case/svp/pah_acene8_triplet/ris_noH/th}{0.0}
\setval{case/svp/pah_acene8_triplet/ris_noH/tlast}{1}
\setval{case/svp/pah_acene8_triplet/ris_noH/tnonfock}{3}
\setval{case/svp/pah_triangulene3_triplet/diag/E}{-844.0247}
\setval{case/svp/pah_triangulene3_triplet/diag/N}{19}
\setval{case/svp/pah_triangulene3_triplet/diag/Nn}{13}
\setval{case/svp/pah_triangulene3_triplet/diag/Nw}{6}
\setval{case/svp/pah_triangulene3_triplet/diag/dEmin}{0.00}
\setval{case/svp/pah_triangulene3_triplet/diag/gn}{0.0}
\setval{case/svp/pah_triangulene3_triplet/diag/gsw}{0.0}
\setval{case/svp/pah_triangulene3_triplet/diag/nao}{368}
\setval{case/svp/pah_triangulene3_triplet/diag/status}{converged}
\setval{case/svp/pah_triangulene3_triplet/diag/t}{17}
\setval{case/svp/pah_triangulene3_triplet/diag/tfirst}{1}
\setval{case/svp/pah_triangulene3_triplet/diag/tfock}{17}
\setval{case/svp/pah_triangulene3_triplet/diag/th}{0.0}
\setval{case/svp/pah_triangulene3_triplet/diag/tlast}{1}
\setval{case/svp/pah_triangulene3_triplet/diag/tnonfock}{1}
\setval{case/svp/pah_triangulene3_triplet/diis/E}{-844.0247}
\setval{case/svp/pah_triangulene3_triplet/diis/N}{20}
\setval{case/svp/pah_triangulene3_triplet/diis/dEmin}{0.00}
\setval{case/svp/pah_triangulene3_triplet/diis/gn}{0.0}
\setval{case/svp/pah_triangulene3_triplet/diis/nao}{368}
\setval{case/svp/pah_triangulene3_triplet/diis/status}{converged}
\setval{case/svp/pah_triangulene3_triplet/diis/t}{19}
\setval{case/svp/pah_triangulene3_triplet/diis/tfirst}{1}
\setval{case/svp/pah_triangulene3_triplet/diis/tfock}{16}
\setval{case/svp/pah_triangulene3_triplet/diis/th}{0.0}
\setval{case/svp/pah_triangulene3_triplet/diis/tlast}{1}
\setval{case/svp/pah_triangulene3_triplet/diis/tnonfock}{3}
\setval{case/svp/pah_triangulene3_triplet/ris_base/E}{-844.0247}
\setval{case/svp/pah_triangulene3_triplet/ris_base/N}{13}
\setval{case/svp/pah_triangulene3_triplet/ris_base/Nn}{7}
\setval{case/svp/pah_triangulene3_triplet/ris_base/Nw}{6}
\setval{case/svp/pah_triangulene3_triplet/ris_base/dEmin}{0.00}
\setval{case/svp/pah_triangulene3_triplet/ris_base/gn}{0.0}
\setval{case/svp/pah_triangulene3_triplet/ris_base/gsw}{0.0}
\setval{case/svp/pah_triangulene3_triplet/ris_base/nao}{368}
\setval{case/svp/pah_triangulene3_triplet/ris_base/status}{converged}
\setval{case/svp/pah_triangulene3_triplet/ris_base/t}{31}
\setval{case/svp/pah_triangulene3_triplet/ris_base/tfirst}{1}
\setval{case/svp/pah_triangulene3_triplet/ris_base/tfock}{11}
\setval{case/svp/pah_triangulene3_triplet/ris_base/th}{0.0}
\setval{case/svp/pah_triangulene3_triplet/ris_base/tlast}{1}
\setval{case/svp/pah_triangulene3_triplet/ris_base/tnonfock}{20}
\setval{case/svp/pah_triangulene3_triplet/ris_kt15/E}{-844.0247}
\setval{case/svp/pah_triangulene3_triplet/ris_kt15/N}{13}
\setval{case/svp/pah_triangulene3_triplet/ris_kt15/Nn}{7}
\setval{case/svp/pah_triangulene3_triplet/ris_kt15/Nw}{6}
\setval{case/svp/pah_triangulene3_triplet/ris_kt15/dEmin}{0.00}
\setval{case/svp/pah_triangulene3_triplet/ris_kt15/gn}{0.0}
\setval{case/svp/pah_triangulene3_triplet/ris_kt15/gsw}{0.0}
\setval{case/svp/pah_triangulene3_triplet/ris_kt15/nao}{368}
\setval{case/svp/pah_triangulene3_triplet/ris_kt15/status}{converged}
\setval{case/svp/pah_triangulene3_triplet/ris_kt15/t}{14}
\setval{case/svp/pah_triangulene3_triplet/ris_kt15/tfirst}{1}
\setval{case/svp/pah_triangulene3_triplet/ris_kt15/tfock}{11}
\setval{case/svp/pah_triangulene3_triplet/ris_kt15/th}{0.0}
\setval{case/svp/pah_triangulene3_triplet/ris_kt15/tlast}{1}
\setval{case/svp/pah_triangulene3_triplet/ris_kt15/tnonfock}{3}
\setval{case/svp/pah_triangulene3_triplet/ris_noH/E}{-844.0247}
\setval{case/svp/pah_triangulene3_triplet/ris_noH/N}{13}
\setval{case/svp/pah_triangulene3_triplet/ris_noH/Nn}{7}
\setval{case/svp/pah_triangulene3_triplet/ris_noH/Nw}{6}
\setval{case/svp/pah_triangulene3_triplet/ris_noH/dEmin}{0.00}
\setval{case/svp/pah_triangulene3_triplet/ris_noH/gn}{0.0}
\setval{case/svp/pah_triangulene3_triplet/ris_noH/gsw}{0.0}
\setval{case/svp/pah_triangulene3_triplet/ris_noH/nao}{368}
\setval{case/svp/pah_triangulene3_triplet/ris_noH/status}{converged}
\setval{case/svp/pah_triangulene3_triplet/ris_noH/t}{14}
\setval{case/svp/pah_triangulene3_triplet/ris_noH/tfirst}{1}
\setval{case/svp/pah_triangulene3_triplet/ris_noH/tfock}{11}
\setval{case/svp/pah_triangulene3_triplet/ris_noH/th}{0.0}
\setval{case/svp/pah_triangulene3_triplet/ris_noH/tlast}{1}
\setval{case/svp/pah_triangulene3_triplet/ris_noH/tnonfock}{3}
\setval{case/svp/pah_triangulene7_hs/diag/E}{-2981.6610}
\setval{case/svp/pah_triangulene7_hs/diag/N}{25}
\setval{case/svp/pah_triangulene7_hs/diag/Nn}{18}
\setval{case/svp/pah_triangulene7_hs/diag/Nw}{7}
\setval{case/svp/pah_triangulene7_hs/diag/dEmin}{0.00}
\setval{case/svp/pah_triangulene7_hs/diag/gn}{0.0}
\setval{case/svp/pah_triangulene7_hs/diag/gsw}{0.0}
\setval{case/svp/pah_triangulene7_hs/diag/nao}{1212}
\setval{case/svp/pah_triangulene7_hs/diag/status}{converged}
\setval{case/svp/pah_triangulene7_hs/diag/t}{84}
\setval{case/svp/pah_triangulene7_hs/diag/tfirst}{4}
\setval{case/svp/pah_triangulene7_hs/diag/tfock}{82}
\setval{case/svp/pah_triangulene7_hs/diag/th}{0.0}
\setval{case/svp/pah_triangulene7_hs/diag/tlast}{2}
\setval{case/svp/pah_triangulene7_hs/diag/tnonfock}{2}
\setval{case/svp/pah_triangulene7_hs/diis/E}{-2981.6610}
\setval{case/svp/pah_triangulene7_hs/diis/N}{24}
\setval{case/svp/pah_triangulene7_hs/diis/dEmin}{0.00}
\setval{case/svp/pah_triangulene7_hs/diis/gn}{0.0}
\setval{case/svp/pah_triangulene7_hs/diis/nao}{1212}
\setval{case/svp/pah_triangulene7_hs/diis/status}{converged}
\setval{case/svp/pah_triangulene7_hs/diis/t}{79}
\setval{case/svp/pah_triangulene7_hs/diis/tfirst}{4}
\setval{case/svp/pah_triangulene7_hs/diis/tfock}{77}
\setval{case/svp/pah_triangulene7_hs/diis/th}{0.0}
\setval{case/svp/pah_triangulene7_hs/diis/tlast}{2}
\setval{case/svp/pah_triangulene7_hs/diis/tnonfock}{1}
\setval{case/svp/pah_triangulene7_hs/ris_base/E}{-2981.6610}
\setval{case/svp/pah_triangulene7_hs/ris_base/N}{16}
\setval{case/svp/pah_triangulene7_hs/ris_base/Nn}{9}
\setval{case/svp/pah_triangulene7_hs/ris_base/Nw}{7}
\setval{case/svp/pah_triangulene7_hs/ris_base/dEmin}{0.00}
\setval{case/svp/pah_triangulene7_hs/ris_base/gn}{0.0}
\setval{case/svp/pah_triangulene7_hs/ris_base/gsw}{0.0}
\setval{case/svp/pah_triangulene7_hs/ris_base/nao}{1212}
\setval{case/svp/pah_triangulene7_hs/ris_base/status}{converged}
\setval{case/svp/pah_triangulene7_hs/ris_base/t}{64}
\setval{case/svp/pah_triangulene7_hs/ris_base/tfirst}{4}
\setval{case/svp/pah_triangulene7_hs/ris_base/tfock}{54}
\setval{case/svp/pah_triangulene7_hs/ris_base/th}{0.0}
\setval{case/svp/pah_triangulene7_hs/ris_base/tlast}{2}
\setval{case/svp/pah_triangulene7_hs/ris_base/tnonfock}{10}
\setval{case/svp/pah_triangulene7_hs/ris_kt15/E}{-2981.6610}
\setval{case/svp/pah_triangulene7_hs/ris_kt15/N}{16}
\setval{case/svp/pah_triangulene7_hs/ris_kt15/Nn}{9}
\setval{case/svp/pah_triangulene7_hs/ris_kt15/Nw}{7}
\setval{case/svp/pah_triangulene7_hs/ris_kt15/dEmin}{0.00}
\setval{case/svp/pah_triangulene7_hs/ris_kt15/gn}{0.0}
\setval{case/svp/pah_triangulene7_hs/ris_kt15/gsw}{0.0}
\setval{case/svp/pah_triangulene7_hs/ris_kt15/nao}{1212}
\setval{case/svp/pah_triangulene7_hs/ris_kt15/status}{converged}
\setval{case/svp/pah_triangulene7_hs/ris_kt15/t}{63}
\setval{case/svp/pah_triangulene7_hs/ris_kt15/tfirst}{4}
\setval{case/svp/pah_triangulene7_hs/ris_kt15/tfock}{54}
\setval{case/svp/pah_triangulene7_hs/ris_kt15/th}{0.0}
\setval{case/svp/pah_triangulene7_hs/ris_kt15/tlast}{2}
\setval{case/svp/pah_triangulene7_hs/ris_kt15/tnonfock}{9}
\setval{case/svp/pah_triangulene7_hs/ris_noH/E}{-2981.6610}
\setval{case/svp/pah_triangulene7_hs/ris_noH/N}{16}
\setval{case/svp/pah_triangulene7_hs/ris_noH/Nn}{9}
\setval{case/svp/pah_triangulene7_hs/ris_noH/Nw}{7}
\setval{case/svp/pah_triangulene7_hs/ris_noH/dEmin}{0.00}
\setval{case/svp/pah_triangulene7_hs/ris_noH/gn}{0.0}
\setval{case/svp/pah_triangulene7_hs/ris_noH/gsw}{0.0}
\setval{case/svp/pah_triangulene7_hs/ris_noH/nao}{1212}
\setval{case/svp/pah_triangulene7_hs/ris_noH/status}{converged}
\setval{case/svp/pah_triangulene7_hs/ris_noH/t}{63}
\setval{case/svp/pah_triangulene7_hs/ris_noH/tfirst}{4}
\setval{case/svp/pah_triangulene7_hs/ris_noH/tfock}{54}
\setval{case/svp/pah_triangulene7_hs/ris_noH/th}{0.0}
\setval{case/svp/pah_triangulene7_hs/ris_noH/tlast}{2}
\setval{case/svp/pah_triangulene7_hs/ris_noH/tnonfock}{9}
\setval{case/svp/pah_triangulene8_hs/diag/E}{-3706.3152}
\setval{case/svp/pah_triangulene8_hs/diag/N}{26}
\setval{case/svp/pah_triangulene8_hs/diag/Nn}{19}
\setval{case/svp/pah_triangulene8_hs/diag/Nw}{7}
\setval{case/svp/pah_triangulene8_hs/diag/dEmin}{0.00}
\setval{case/svp/pah_triangulene8_hs/diag/gn}{0.0}
\setval{case/svp/pah_triangulene8_hs/diag/gsw}{0.0}
\setval{case/svp/pah_triangulene8_hs/diag/nao}{1493}
\setval{case/svp/pah_triangulene8_hs/diag/status}{converged}
\setval{case/svp/pah_triangulene8_hs/diag/t}{126}
\setval{case/svp/pah_triangulene8_hs/diag/tfirst}{6}
\setval{case/svp/pah_triangulene8_hs/diag/tfock}{123}
\setval{case/svp/pah_triangulene8_hs/diag/th}{0.0}
\setval{case/svp/pah_triangulene8_hs/diag/tlast}{3}
\setval{case/svp/pah_triangulene8_hs/diag/tnonfock}{3}
\setval{case/svp/pah_triangulene8_hs/diis/E}{-3706.3152}
\setval{case/svp/pah_triangulene8_hs/diis/N}{26}
\setval{case/svp/pah_triangulene8_hs/diis/dEmin}{0.00}
\setval{case/svp/pah_triangulene8_hs/diis/gn}{0.0}
\setval{case/svp/pah_triangulene8_hs/diis/nao}{1493}
\setval{case/svp/pah_triangulene8_hs/diis/status}{converged}
\setval{case/svp/pah_triangulene8_hs/diis/t}{120}
\setval{case/svp/pah_triangulene8_hs/diis/tfirst}{7}
\setval{case/svp/pah_triangulene8_hs/diis/tfock}{118}
\setval{case/svp/pah_triangulene8_hs/diis/th}{0.0}
\setval{case/svp/pah_triangulene8_hs/diis/tlast}{3}
\setval{case/svp/pah_triangulene8_hs/diis/tnonfock}{2}
\setval{case/svp/pah_triangulene8_hs/ris_base/E}{-3706.3152}
\setval{case/svp/pah_triangulene8_hs/ris_base/N}{16}
\setval{case/svp/pah_triangulene8_hs/ris_base/Nn}{9}
\setval{case/svp/pah_triangulene8_hs/ris_base/Nw}{7}
\setval{case/svp/pah_triangulene8_hs/ris_base/dEmin}{0.00}
\setval{case/svp/pah_triangulene8_hs/ris_base/gn}{0.0}
\setval{case/svp/pah_triangulene8_hs/ris_base/gsw}{0.0}
\setval{case/svp/pah_triangulene8_hs/ris_base/nao}{1493}
\setval{case/svp/pah_triangulene8_hs/ris_base/status}{converged}
\setval{case/svp/pah_triangulene8_hs/ris_base/t}{94}
\setval{case/svp/pah_triangulene8_hs/ris_base/tfirst}{7}
\setval{case/svp/pah_triangulene8_hs/ris_base/tfock}{81}
\setval{case/svp/pah_triangulene8_hs/ris_base/th}{0.0}
\setval{case/svp/pah_triangulene8_hs/ris_base/tlast}{3}
\setval{case/svp/pah_triangulene8_hs/ris_base/tnonfock}{14}
\setval{case/svp/pah_triangulene8_hs/ris_kt15/E}{-3706.3152}
\setval{case/svp/pah_triangulene8_hs/ris_kt15/N}{16}
\setval{case/svp/pah_triangulene8_hs/ris_kt15/Nn}{9}
\setval{case/svp/pah_triangulene8_hs/ris_kt15/Nw}{7}
\setval{case/svp/pah_triangulene8_hs/ris_kt15/dEmin}{0.00}
\setval{case/svp/pah_triangulene8_hs/ris_kt15/gn}{0.0}
\setval{case/svp/pah_triangulene8_hs/ris_kt15/gsw}{0.0}
\setval{case/svp/pah_triangulene8_hs/ris_kt15/nao}{1493}
\setval{case/svp/pah_triangulene8_hs/ris_kt15/status}{converged}
\setval{case/svp/pah_triangulene8_hs/ris_kt15/t}{93}
\setval{case/svp/pah_triangulene8_hs/ris_kt15/tfirst}{7}
\setval{case/svp/pah_triangulene8_hs/ris_kt15/tfock}{81}
\setval{case/svp/pah_triangulene8_hs/ris_kt15/th}{0.0}
\setval{case/svp/pah_triangulene8_hs/ris_kt15/tlast}{3}
\setval{case/svp/pah_triangulene8_hs/ris_kt15/tnonfock}{12}
\setval{case/svp/pah_triangulene8_hs/ris_noH/E}{-3706.3152}
\setval{case/svp/pah_triangulene8_hs/ris_noH/N}{16}
\setval{case/svp/pah_triangulene8_hs/ris_noH/Nn}{9}
\setval{case/svp/pah_triangulene8_hs/ris_noH/Nw}{7}
\setval{case/svp/pah_triangulene8_hs/ris_noH/dEmin}{0.00}
\setval{case/svp/pah_triangulene8_hs/ris_noH/gn}{0.0}
\setval{case/svp/pah_triangulene8_hs/ris_noH/gsw}{0.0}
\setval{case/svp/pah_triangulene8_hs/ris_noH/nao}{1493}
\setval{case/svp/pah_triangulene8_hs/ris_noH/status}{converged}
\setval{case/svp/pah_triangulene8_hs/ris_noH/t}{93}
\setval{case/svp/pah_triangulene8_hs/ris_noH/tfirst}{7}
\setval{case/svp/pah_triangulene8_hs/ris_noH/tfock}{81}
\setval{case/svp/pah_triangulene8_hs/ris_noH/th}{0.0}
\setval{case/svp/pah_triangulene8_hs/ris_noH/tlast}{3}
\setval{case/svp/pah_triangulene8_hs/ris_noH/tnonfock}{13}
\setval{case/svp/pcluster_pn_hs/diag/E}{-17295.6745}
\setval{case/svp/pcluster_pn_hs/diag/N}{331}
\setval{case/svp/pcluster_pn_hs/diag/Nn}{188}
\setval{case/svp/pcluster_pn_hs/diag/Nw}{143}
\setval{case/svp/pcluster_pn_hs/diag/dEmin}{0.55}
\setval{case/svp/pcluster_pn_hs/diag/gn}{0.0}
\setval{case/svp/pcluster_pn_hs/diag/gsw}{0.0}
\setval{case/svp/pcluster_pn_hs/diag/nao}{1272}
\setval{case/svp/pcluster_pn_hs/diag/status}{converged}
\setval{case/svp/pcluster_pn_hs/diag/t}{2782}
\setval{case/svp/pcluster_pn_hs/diag/tfirst}{9}
\setval{case/svp/pcluster_pn_hs/diag/tfock}{2757}
\setval{case/svp/pcluster_pn_hs/diag/th}{0.8}
\setval{case/svp/pcluster_pn_hs/diag/tlast}{6}
\setval{case/svp/pcluster_pn_hs/diag/tnonfock}{26}
\setval{case/svp/pcluster_pn_hs/diis/N}{201}
\setval{case/svp/pcluster_pn_hs/diis/gn}{0.0}
\setval{case/svp/pcluster_pn_hs/diis/nao}{1272}
\setval{case/svp/pcluster_pn_hs/diis/status}{not converged}
\setval{case/svp/pcluster_pn_hs/diis/t}{1779}
\setval{case/svp/pcluster_pn_hs/diis/tfirst}{12}
\setval{case/svp/pcluster_pn_hs/diis/tfock}{1766}
\setval{case/svp/pcluster_pn_hs/diis/th}{0.5}
\setval{case/svp/pcluster_pn_hs/diis/tlast}{8}
\setval{case/svp/pcluster_pn_hs/diis/tnonfock}{13}
\setval{case/svp/pcluster_pn_hs/ris_base/E}{-17295.6745}
\setval{case/svp/pcluster_pn_hs/ris_base/N}{179}
\setval{case/svp/pcluster_pn_hs/ris_base/Nn}{63}
\setval{case/svp/pcluster_pn_hs/ris_base/Nw}{116}
\setval{case/svp/pcluster_pn_hs/ris_base/dEmin}{0.55}
\setval{case/svp/pcluster_pn_hs/ris_base/gn}{0.0}
\setval{case/svp/pcluster_pn_hs/ris_base/gsw}{0.0}
\setval{case/svp/pcluster_pn_hs/ris_base/nao}{1272}
\setval{case/svp/pcluster_pn_hs/ris_base/status}{converged}
\setval{case/svp/pcluster_pn_hs/ris_base/t}{1665}
\setval{case/svp/pcluster_pn_hs/ris_base/tfirst}{9}
\setval{case/svp/pcluster_pn_hs/ris_base/tfock}{1585}
\setval{case/svp/pcluster_pn_hs/ris_base/th}{0.5}
\setval{case/svp/pcluster_pn_hs/ris_base/tlast}{5}
\setval{case/svp/pcluster_pn_hs/ris_base/tnonfock}{79}
\setval{case/svp/pcluster_pn_hs/ris_kt15/E}{-17295.6750}
\setval{case/svp/pcluster_pn_hs/ris_kt15/N}{173}
\setval{case/svp/pcluster_pn_hs/ris_kt15/Nn}{67}
\setval{case/svp/pcluster_pn_hs/ris_kt15/Nw}{106}
\setval{case/svp/pcluster_pn_hs/ris_kt15/dEmin}{0.00}
\setval{case/svp/pcluster_pn_hs/ris_kt15/gn}{0.0}
\setval{case/svp/pcluster_pn_hs/ris_kt15/gsw}{0.0}
\setval{case/svp/pcluster_pn_hs/ris_kt15/nao}{1272}
\setval{case/svp/pcluster_pn_hs/ris_kt15/status}{converged}
\setval{case/svp/pcluster_pn_hs/ris_kt15/t}{1592}
\setval{case/svp/pcluster_pn_hs/ris_kt15/tfirst}{9}
\setval{case/svp/pcluster_pn_hs/ris_kt15/tfock}{1514}
\setval{case/svp/pcluster_pn_hs/ris_kt15/th}{0.4}
\setval{case/svp/pcluster_pn_hs/ris_kt15/tlast}{6}
\setval{case/svp/pcluster_pn_hs/ris_kt15/tnonfock}{78}
\setval{case/svp/pcluster_pn_hs/ris_noH/E}{-17295.6736}
\setval{case/svp/pcluster_pn_hs/ris_noH/N}{217}
\setval{case/svp/pcluster_pn_hs/ris_noH/Nn}{53}
\setval{case/svp/pcluster_pn_hs/ris_noH/Nw}{164}
\setval{case/svp/pcluster_pn_hs/ris_noH/dEmin}{1.40}
\setval{case/svp/pcluster_pn_hs/ris_noH/gn}{0.0}
\setval{case/svp/pcluster_pn_hs/ris_noH/gsw}{0.0}
\setval{case/svp/pcluster_pn_hs/ris_noH/nao}{1272}
\setval{case/svp/pcluster_pn_hs/ris_noH/status}{converged}
\setval{case/svp/pcluster_pn_hs/ris_noH/t}{2001}
\setval{case/svp/pcluster_pn_hs/ris_noH/tfirst}{9}
\setval{case/svp/pcluster_pn_hs/ris_noH/tfock}{1940}
\setval{case/svp/pcluster_pn_hs/ris_noH/th}{0.6}
\setval{case/svp/pcluster_pn_hs/ris_noH/tlast}{6}
\setval{case/svp/pcluster_pn_hs/ris_noH/tnonfock}{61}
\setval{case/svp/pcluster_synthetic_hs/diag/E}{-17789.7422}
\setval{case/svp/pcluster_synthetic_hs/diag/N}{215}
\setval{case/svp/pcluster_synthetic_hs/diag/Nn}{174}
\setval{case/svp/pcluster_synthetic_hs/diag/Nw}{41}
\setval{case/svp/pcluster_synthetic_hs/diag/dEmin}{0.00}
\setval{case/svp/pcluster_synthetic_hs/diag/gn}{0.0}
\setval{case/svp/pcluster_synthetic_hs/diag/gsw}{0.0}
\setval{case/svp/pcluster_synthetic_hs/diag/nao}{1622}
\setval{case/svp/pcluster_synthetic_hs/diag/status}{converged}
\setval{case/svp/pcluster_synthetic_hs/diag/t}{2790}
\setval{case/svp/pcluster_synthetic_hs/diag/tfirst}{18}
\setval{case/svp/pcluster_synthetic_hs/diag/tfock}{2765}
\setval{case/svp/pcluster_synthetic_hs/diag/th}{0.8}
\setval{case/svp/pcluster_synthetic_hs/diag/tlast}{8}
\setval{case/svp/pcluster_synthetic_hs/diag/tnonfock}{25}
\setval{case/svp/pcluster_synthetic_hs/diis/N}{201}
\setval{case/svp/pcluster_synthetic_hs/diis/gn}{0.0}
\setval{case/svp/pcluster_synthetic_hs/diis/nao}{1622}
\setval{case/svp/pcluster_synthetic_hs/diis/status}{not converged}
\setval{case/svp/pcluster_synthetic_hs/diis/t}{2870}
\setval{case/svp/pcluster_synthetic_hs/diis/tfirst}{17}
\setval{case/svp/pcluster_synthetic_hs/diis/tfock}{2855}
\setval{case/svp/pcluster_synthetic_hs/diis/th}{0.8}
\setval{case/svp/pcluster_synthetic_hs/diis/tlast}{13}
\setval{case/svp/pcluster_synthetic_hs/diis/tnonfock}{15}
\setval{case/svp/pcluster_synthetic_hs/ris_base/E}{-17789.7422}
\setval{case/svp/pcluster_synthetic_hs/ris_base/N}{110}
\setval{case/svp/pcluster_synthetic_hs/ris_base/Nn}{69}
\setval{case/svp/pcluster_synthetic_hs/ris_base/Nw}{41}
\setval{case/svp/pcluster_synthetic_hs/ris_base/dEmin}{0.00}
\setval{case/svp/pcluster_synthetic_hs/ris_base/gn}{0.0}
\setval{case/svp/pcluster_synthetic_hs/ris_base/gsw}{0.0}
\setval{case/svp/pcluster_synthetic_hs/ris_base/nao}{1622}
\setval{case/svp/pcluster_synthetic_hs/ris_base/status}{converged}
\setval{case/svp/pcluster_synthetic_hs/ris_base/t}{1661}
\setval{case/svp/pcluster_synthetic_hs/ris_base/tfirst}{17}
\setval{case/svp/pcluster_synthetic_hs/ris_base/tfock}{1531}
\setval{case/svp/pcluster_synthetic_hs/ris_base/th}{0.5}
\setval{case/svp/pcluster_synthetic_hs/ris_base/tlast}{8}
\setval{case/svp/pcluster_synthetic_hs/ris_base/tnonfock}{130}
\setval{case/svp/pcluster_synthetic_hs/ris_kt15/E}{-17789.7422}
\setval{case/svp/pcluster_synthetic_hs/ris_kt15/N}{111}
\setval{case/svp/pcluster_synthetic_hs/ris_kt15/Nn}{70}
\setval{case/svp/pcluster_synthetic_hs/ris_kt15/Nw}{41}
\setval{case/svp/pcluster_synthetic_hs/ris_kt15/dEmin}{0.00}
\setval{case/svp/pcluster_synthetic_hs/ris_kt15/gn}{0.0}
\setval{case/svp/pcluster_synthetic_hs/ris_kt15/gsw}{0.0}
\setval{case/svp/pcluster_synthetic_hs/ris_kt15/nao}{1622}
\setval{case/svp/pcluster_synthetic_hs/ris_kt15/status}{converged}
\setval{case/svp/pcluster_synthetic_hs/ris_kt15/t}{1670}
\setval{case/svp/pcluster_synthetic_hs/ris_kt15/tfirst}{17}
\setval{case/svp/pcluster_synthetic_hs/ris_kt15/tfock}{1549}
\setval{case/svp/pcluster_synthetic_hs/ris_kt15/th}{0.5}
\setval{case/svp/pcluster_synthetic_hs/ris_kt15/tlast}{8}
\setval{case/svp/pcluster_synthetic_hs/ris_kt15/tnonfock}{121}
\setval{case/svp/pcluster_synthetic_hs/ris_noH/E}{-17789.7422}
\setval{case/svp/pcluster_synthetic_hs/ris_noH/N}{112}
\setval{case/svp/pcluster_synthetic_hs/ris_noH/Nn}{71}
\setval{case/svp/pcluster_synthetic_hs/ris_noH/Nw}{41}
\setval{case/svp/pcluster_synthetic_hs/ris_noH/dEmin}{0.00}
\setval{case/svp/pcluster_synthetic_hs/ris_noH/gn}{0.0}
\setval{case/svp/pcluster_synthetic_hs/ris_noH/gsw}{0.0}
\setval{case/svp/pcluster_synthetic_hs/ris_noH/nao}{1622}
\setval{case/svp/pcluster_synthetic_hs/ris_noH/status}{converged}
\setval{case/svp/pcluster_synthetic_hs/ris_noH/t}{1653}
\setval{case/svp/pcluster_synthetic_hs/ris_noH/tfirst}{17}
\setval{case/svp/pcluster_synthetic_hs/ris_noH/tfock}{1554}
\setval{case/svp/pcluster_synthetic_hs/ris_noH/th}{0.5}
\setval{case/svp/pcluster_synthetic_hs/ris_noH/tlast}{8}
\setval{case/svp/pcluster_synthetic_hs/ris_noH/tnonfock}{99}
\setval{case/svp/rost61_m100/diag/E}{-3261.9763}
\setval{case/svp/rost61_m100/diag/N}{31}
\setval{case/svp/rost61_m100/diag/Nn}{20}
\setval{case/svp/rost61_m100/diag/Nw}{11}
\setval{case/svp/rost61_m100/diag/dEmin}{0.00}
\setval{case/svp/rost61_m100/diag/gn}{0.0}
\setval{case/svp/rost61_m100/diag/gsw}{0.0}
\setval{case/svp/rost61_m100/diag/nao}{560}
\setval{case/svp/rost61_m100/diag/status}{converged}
\setval{case/svp/rost61_m100/diag/t}{144}
\setval{case/svp/rost61_m100/diag/tfirst}{5}
\setval{case/svp/rost61_m100/diag/tfock}{143}
\setval{case/svp/rost61_m100/diag/th}{0.0}
\setval{case/svp/rost61_m100/diag/tlast}{4}
\setval{case/svp/rost61_m100/diag/tnonfock}{2}
\setval{case/svp/rost61_m100/diis/E}{-3261.9763}
\setval{case/svp/rost61_m100/diis/N}{31}
\setval{case/svp/rost61_m100/diis/dEmin}{0.00}
\setval{case/svp/rost61_m100/diis/gn}{0.0}
\setval{case/svp/rost61_m100/diis/nao}{560}
\setval{case/svp/rost61_m100/diis/status}{converged}
\setval{case/svp/rost61_m100/diis/t}{144}
\setval{case/svp/rost61_m100/diis/tfirst}{5}
\setval{case/svp/rost61_m100/diis/tfock}{143}
\setval{case/svp/rost61_m100/diis/th}{0.0}
\setval{case/svp/rost61_m100/diis/tlast}{4}
\setval{case/svp/rost61_m100/diis/tnonfock}{1}
\setval{case/svp/rost61_m100/ris_base/E}{-3261.9763}
\setval{case/svp/rost61_m100/ris_base/N}{21}
\setval{case/svp/rost61_m100/ris_base/Nn}{10}
\setval{case/svp/rost61_m100/ris_base/Nw}{11}
\setval{case/svp/rost61_m100/ris_base/dEmin}{0.00}
\setval{case/svp/rost61_m100/ris_base/gn}{0.0}
\setval{case/svp/rost61_m100/ris_base/gsw}{0.0}
\setval{case/svp/rost61_m100/ris_base/nao}{560}
\setval{case/svp/rost61_m100/ris_base/status}{converged}
\setval{case/svp/rost61_m100/ris_base/t}{106}
\setval{case/svp/rost61_m100/ris_base/tfirst}{5}
\setval{case/svp/rost61_m100/ris_base/tfock}{100}
\setval{case/svp/rost61_m100/ris_base/th}{0.0}
\setval{case/svp/rost61_m100/ris_base/tlast}{5}
\setval{case/svp/rost61_m100/ris_base/tnonfock}{7}
\setval{case/svp/rost61_m100/ris_kt15/E}{-3261.9763}
\setval{case/svp/rost61_m100/ris_kt15/N}{21}
\setval{case/svp/rost61_m100/ris_kt15/Nn}{10}
\setval{case/svp/rost61_m100/ris_kt15/Nw}{11}
\setval{case/svp/rost61_m100/ris_kt15/dEmin}{0.00}
\setval{case/svp/rost61_m100/ris_kt15/gn}{0.0}
\setval{case/svp/rost61_m100/ris_kt15/gsw}{0.0}
\setval{case/svp/rost61_m100/ris_kt15/nao}{560}
\setval{case/svp/rost61_m100/ris_kt15/status}{converged}
\setval{case/svp/rost61_m100/ris_kt15/t}{105}
\setval{case/svp/rost61_m100/ris_kt15/tfirst}{5}
\setval{case/svp/rost61_m100/ris_kt15/tfock}{98}
\setval{case/svp/rost61_m100/ris_kt15/th}{0.0}
\setval{case/svp/rost61_m100/ris_kt15/tlast}{4}
\setval{case/svp/rost61_m100/ris_kt15/tnonfock}{7}
\setval{case/svp/rost61_m100/ris_noH/E}{-3261.9763}
\setval{case/svp/rost61_m100/ris_noH/N}{21}
\setval{case/svp/rost61_m100/ris_noH/Nn}{10}
\setval{case/svp/rost61_m100/ris_noH/Nw}{11}
\setval{case/svp/rost61_m100/ris_noH/dEmin}{0.00}
\setval{case/svp/rost61_m100/ris_noH/gn}{0.0}
\setval{case/svp/rost61_m100/ris_noH/gsw}{0.0}
\setval{case/svp/rost61_m100/ris_noH/nao}{560}
\setval{case/svp/rost61_m100/ris_noH/status}{converged}
\setval{case/svp/rost61_m100/ris_noH/t}{104}
\setval{case/svp/rost61_m100/ris_noH/tfirst}{5}
\setval{case/svp/rost61_m100/ris_noH/tfock}{98}
\setval{case/svp/rost61_m100/ris_noH/th}{0.0}
\setval{case/svp/rost61_m100/ris_noH/tlast}{4}
\setval{case/svp/rost61_m100/ris_noH/tnonfock}{6}
\setval{case/svp/rost61_m109/diag/E}{-2659.9491}
\setval{case/svp/rost61_m109/diag/N}{28}
\setval{case/svp/rost61_m109/diag/Nn}{19}
\setval{case/svp/rost61_m109/diag/Nw}{9}
\setval{case/svp/rost61_m109/diag/dEmin}{0.00}
\setval{case/svp/rost61_m109/diag/gn}{0.0}
\setval{case/svp/rost61_m109/diag/gsw}{0.0}
\setval{case/svp/rost61_m109/diag/nao}{487}
\setval{case/svp/rost61_m109/diag/status}{converged}
\setval{case/svp/rost61_m109/diag/t}{140}
\setval{case/svp/rost61_m109/diag/tfirst}{5}
\setval{case/svp/rost61_m109/diag/tfock}{138}
\setval{case/svp/rost61_m109/diag/th}{0.0}
\setval{case/svp/rost61_m109/diag/tlast}{5}
\setval{case/svp/rost61_m109/diag/tnonfock}{1}
\setval{case/svp/rost61_m109/diis/E}{-2659.9491}
\setval{case/svp/rost61_m109/diis/N}{26}
\setval{case/svp/rost61_m109/diis/dEmin}{0.00}
\setval{case/svp/rost61_m109/diis/gn}{0.0}
\setval{case/svp/rost61_m109/diis/nao}{487}
\setval{case/svp/rost61_m109/diis/status}{converged}
\setval{case/svp/rost61_m109/diis/t}{136}
\setval{case/svp/rost61_m109/diis/tfirst}{5}
\setval{case/svp/rost61_m109/diis/tfock}{134}
\setval{case/svp/rost61_m109/diis/th}{0.0}
\setval{case/svp/rost61_m109/diis/tlast}{5}
\setval{case/svp/rost61_m109/diis/tnonfock}{2}
\setval{case/svp/rost61_m109/ris_base/E}{-2659.9491}
\setval{case/svp/rost61_m109/ris_base/N}{17}
\setval{case/svp/rost61_m109/ris_base/Nn}{8}
\setval{case/svp/rost61_m109/ris_base/Nw}{9}
\setval{case/svp/rost61_m109/ris_base/dEmin}{0.00}
\setval{case/svp/rost61_m109/ris_base/gn}{0.0}
\setval{case/svp/rost61_m109/ris_base/gsw}{0.0}
\setval{case/svp/rost61_m109/ris_base/nao}{487}
\setval{case/svp/rost61_m109/ris_base/status}{converged}
\setval{case/svp/rost61_m109/ris_base/t}{103}
\setval{case/svp/rost61_m109/ris_base/tfirst}{6}
\setval{case/svp/rost61_m109/ris_base/tfock}{91}
\setval{case/svp/rost61_m109/ris_base/th}{0.0}
\setval{case/svp/rost61_m109/ris_base/tlast}{5}
\setval{case/svp/rost61_m109/ris_base/tnonfock}{12}
\setval{case/svp/rost61_m109/ris_kt15/E}{-2659.9491}
\setval{case/svp/rost61_m109/ris_kt15/N}{17}
\setval{case/svp/rost61_m109/ris_kt15/Nn}{8}
\setval{case/svp/rost61_m109/ris_kt15/Nw}{9}
\setval{case/svp/rost61_m109/ris_kt15/dEmin}{0.00}
\setval{case/svp/rost61_m109/ris_kt15/gn}{0.0}
\setval{case/svp/rost61_m109/ris_kt15/gsw}{0.0}
\setval{case/svp/rost61_m109/ris_kt15/nao}{487}
\setval{case/svp/rost61_m109/ris_kt15/status}{converged}
\setval{case/svp/rost61_m109/ris_kt15/t}{89}
\setval{case/svp/rost61_m109/ris_kt15/tfirst}{5}
\setval{case/svp/rost61_m109/ris_kt15/tfock}{84}
\setval{case/svp/rost61_m109/ris_kt15/th}{0.0}
\setval{case/svp/rost61_m109/ris_kt15/tlast}{5}
\setval{case/svp/rost61_m109/ris_kt15/tnonfock}{5}
\setval{case/svp/rost61_m109/ris_noH/E}{-2659.9491}
\setval{case/svp/rost61_m109/ris_noH/N}{17}
\setval{case/svp/rost61_m109/ris_noH/Nn}{8}
\setval{case/svp/rost61_m109/ris_noH/Nw}{9}
\setval{case/svp/rost61_m109/ris_noH/dEmin}{0.00}
\setval{case/svp/rost61_m109/ris_noH/gn}{0.0}
\setval{case/svp/rost61_m109/ris_noH/gsw}{0.0}
\setval{case/svp/rost61_m109/ris_noH/nao}{487}
\setval{case/svp/rost61_m109/ris_noH/status}{converged}
\setval{case/svp/rost61_m109/ris_noH/t}{90}
\setval{case/svp/rost61_m109/ris_noH/tfirst}{5}
\setval{case/svp/rost61_m109/ris_noH/tfock}{85}
\setval{case/svp/rost61_m109/ris_noH/th}{0.0}
\setval{case/svp/rost61_m109/ris_noH/tlast}{5}
\setval{case/svp/rost61_m109/ris_noH/tnonfock}{5}
\setval{case/svp/rost61_m11/diag/E}{-2288.5830}
\setval{case/svp/rost61_m11/diag/N}{56}
\setval{case/svp/rost61_m11/diag/Nn}{17}
\setval{case/svp/rost61_m11/diag/Nw}{39}
\setval{case/svp/rost61_m11/diag/dEmin}{0.00}
\setval{case/svp/rost61_m11/diag/gn}{0.0}
\setval{case/svp/rost61_m11/diag/gsw}{0.0}
\setval{case/svp/rost61_m11/diag/nao}{336}
\setval{case/svp/rost61_m11/diag/status}{converged}
\setval{case/svp/rost61_m11/diag/t}{190}
\setval{case/svp/rost61_m11/diag/tfirst}{3}
\setval{case/svp/rost61_m11/diag/tfock}{188}
\setval{case/svp/rost61_m11/diag/th}{0.1}
\setval{case/svp/rost61_m11/diag/tlast}{3}
\setval{case/svp/rost61_m11/diag/tnonfock}{1}
\setval{case/svp/rost61_m11/diis/E}{-2288.5830}
\setval{case/svp/rost61_m11/diis/N}{56}
\setval{case/svp/rost61_m11/diis/dEmin}{0.00}
\setval{case/svp/rost61_m11/diis/gn}{0.0}
\setval{case/svp/rost61_m11/diis/nao}{336}
\setval{case/svp/rost61_m11/diis/status}{converged}
\setval{case/svp/rost61_m11/diis/t}{190}
\setval{case/svp/rost61_m11/diis/tfirst}{3}
\setval{case/svp/rost61_m11/diis/tfock}{189}
\setval{case/svp/rost61_m11/diis/th}{0.1}
\setval{case/svp/rost61_m11/diis/tlast}{3}
\setval{case/svp/rost61_m11/diis/tnonfock}{1}
\setval{case/svp/rost61_m11/ris_base/E}{-2288.5830}
\setval{case/svp/rost61_m11/ris_base/N}{49}
\setval{case/svp/rost61_m11/ris_base/Nn}{10}
\setval{case/svp/rost61_m11/ris_base/Nw}{39}
\setval{case/svp/rost61_m11/ris_base/dEmin}{0.00}
\setval{case/svp/rost61_m11/ris_base/gn}{0.0}
\setval{case/svp/rost61_m11/ris_base/gsw}{0.0}
\setval{case/svp/rost61_m11/ris_base/nao}{336}
\setval{case/svp/rost61_m11/ris_base/status}{converged}
\setval{case/svp/rost61_m11/ris_base/t}{180}
\setval{case/svp/rost61_m11/ris_base/tfirst}{3}
\setval{case/svp/rost61_m11/ris_base/tfock}{165}
\setval{case/svp/rost61_m11/ris_base/th}{0.0}
\setval{case/svp/rost61_m11/ris_base/tlast}{3}
\setval{case/svp/rost61_m11/ris_base/tnonfock}{15}
\setval{case/svp/rost61_m11/ris_kt15/E}{-2288.5830}
\setval{case/svp/rost61_m11/ris_kt15/N}{49}
\setval{case/svp/rost61_m11/ris_kt15/Nn}{10}
\setval{case/svp/rost61_m11/ris_kt15/Nw}{39}
\setval{case/svp/rost61_m11/ris_kt15/dEmin}{0.00}
\setval{case/svp/rost61_m11/ris_kt15/gn}{0.0}
\setval{case/svp/rost61_m11/ris_kt15/gsw}{0.0}
\setval{case/svp/rost61_m11/ris_kt15/nao}{336}
\setval{case/svp/rost61_m11/ris_kt15/status}{converged}
\setval{case/svp/rost61_m11/ris_kt15/t}{172}
\setval{case/svp/rost61_m11/ris_kt15/tfirst}{3}
\setval{case/svp/rost61_m11/ris_kt15/tfock}{166}
\setval{case/svp/rost61_m11/ris_kt15/th}{0.0}
\setval{case/svp/rost61_m11/ris_kt15/tlast}{3}
\setval{case/svp/rost61_m11/ris_kt15/tnonfock}{6}
\setval{case/svp/rost61_m11/ris_noH/E}{-2288.5830}
\setval{case/svp/rost61_m11/ris_noH/N}{50}
\setval{case/svp/rost61_m11/ris_noH/Nn}{11}
\setval{case/svp/rost61_m11/ris_noH/Nw}{39}
\setval{case/svp/rost61_m11/ris_noH/dEmin}{0.00}
\setval{case/svp/rost61_m11/ris_noH/gn}{0.0}
\setval{case/svp/rost61_m11/ris_noH/gsw}{0.0}
\setval{case/svp/rost61_m11/ris_noH/nao}{336}
\setval{case/svp/rost61_m11/ris_noH/status}{converged}
\setval{case/svp/rost61_m11/ris_noH/t}{175}
\setval{case/svp/rost61_m11/ris_noH/tfirst}{4}
\setval{case/svp/rost61_m11/ris_noH/tfock}{169}
\setval{case/svp/rost61_m11/ris_noH/th}{0.0}
\setval{case/svp/rost61_m11/ris_noH/tlast}{3}
\setval{case/svp/rost61_m11/ris_noH/tnonfock}{6}
\setval{case/svp/rost61_m127/diag/E}{-3130.9955}
\setval{case/svp/rost61_m127/diag/N}{23}
\setval{case/svp/rost61_m127/diag/Nn}{14}
\setval{case/svp/rost61_m127/diag/Nw}{9}
\setval{case/svp/rost61_m127/diag/dEmin}{0.00}
\setval{case/svp/rost61_m127/diag/gn}{0.0}
\setval{case/svp/rost61_m127/diag/gsw}{0.0}
\setval{case/svp/rost61_m127/diag/nao}{696}
\setval{case/svp/rost61_m127/diag/status}{converged}
\setval{case/svp/rost61_m127/diag/t}{113}
\setval{case/svp/rost61_m127/diag/tfirst}{5}
\setval{case/svp/rost61_m127/diag/tfock}{111}
\setval{case/svp/rost61_m127/diag/th}{0.0}
\setval{case/svp/rost61_m127/diag/tlast}{4}
\setval{case/svp/rost61_m127/diag/tnonfock}{1}
\setval{case/svp/rost61_m127/diis/E}{-3130.9955}
\setval{case/svp/rost61_m127/diis/N}{22}
\setval{case/svp/rost61_m127/diis/dEmin}{0.00}
\setval{case/svp/rost61_m127/diis/gn}{0.0}
\setval{case/svp/rost61_m127/diis/nao}{696}
\setval{case/svp/rost61_m127/diis/status}{converged}
\setval{case/svp/rost61_m127/diis/t}{107}
\setval{case/svp/rost61_m127/diis/tfirst}{6}
\setval{case/svp/rost61_m127/diis/tfock}{106}
\setval{case/svp/rost61_m127/diis/th}{0.0}
\setval{case/svp/rost61_m127/diis/tlast}{4}
\setval{case/svp/rost61_m127/diis/tnonfock}{1}
\setval{case/svp/rost61_m127/ris_base/E}{-3130.9955}
\setval{case/svp/rost61_m127/ris_base/N}{17}
\setval{case/svp/rost61_m127/ris_base/Nn}{8}
\setval{case/svp/rost61_m127/ris_base/Nw}{9}
\setval{case/svp/rost61_m127/ris_base/dEmin}{0.00}
\setval{case/svp/rost61_m127/ris_base/gn}{0.0}
\setval{case/svp/rost61_m127/ris_base/gsw}{0.0}
\setval{case/svp/rost61_m127/ris_base/nao}{696}
\setval{case/svp/rost61_m127/ris_base/status}{converged}
\setval{case/svp/rost61_m127/ris_base/t}{98}
\setval{case/svp/rost61_m127/ris_base/tfirst}{5}
\setval{case/svp/rost61_m127/ris_base/tfock}{84}
\setval{case/svp/rost61_m127/ris_base/th}{0.0}
\setval{case/svp/rost61_m127/ris_base/tlast}{4}
\setval{case/svp/rost61_m127/ris_base/tnonfock}{15}
\setval{case/svp/rost61_m127/ris_kt15/E}{-3130.9955}
\setval{case/svp/rost61_m127/ris_kt15/N}{16}
\setval{case/svp/rost61_m127/ris_kt15/Nn}{7}
\setval{case/svp/rost61_m127/ris_kt15/Nw}{9}
\setval{case/svp/rost61_m127/ris_kt15/dEmin}{0.00}
\setval{case/svp/rost61_m127/ris_kt15/gn}{0.0}
\setval{case/svp/rost61_m127/ris_kt15/gsw}{0.0}
\setval{case/svp/rost61_m127/ris_kt15/nao}{696}
\setval{case/svp/rost61_m127/ris_kt15/status}{converged}
\setval{case/svp/rost61_m127/ris_kt15/t}{85}
\setval{case/svp/rost61_m127/ris_kt15/tfirst}{5}
\setval{case/svp/rost61_m127/ris_kt15/tfock}{80}
\setval{case/svp/rost61_m127/ris_kt15/th}{0.0}
\setval{case/svp/rost61_m127/ris_kt15/tlast}{4}
\setval{case/svp/rost61_m127/ris_kt15/tnonfock}{5}
\setval{case/svp/rost61_m127/ris_noH/E}{-3130.9955}
\setval{case/svp/rost61_m127/ris_noH/N}{17}
\setval{case/svp/rost61_m127/ris_noH/Nn}{8}
\setval{case/svp/rost61_m127/ris_noH/Nw}{9}
\setval{case/svp/rost61_m127/ris_noH/dEmin}{0.00}
\setval{case/svp/rost61_m127/ris_noH/gn}{0.0}
\setval{case/svp/rost61_m127/ris_noH/gsw}{0.0}
\setval{case/svp/rost61_m127/ris_noH/nao}{696}
\setval{case/svp/rost61_m127/ris_noH/status}{converged}
\setval{case/svp/rost61_m127/ris_noH/t}{89}
\setval{case/svp/rost61_m127/ris_noH/tfirst}{5}
\setval{case/svp/rost61_m127/ris_noH/tfock}{83}
\setval{case/svp/rost61_m127/ris_noH/th}{0.0}
\setval{case/svp/rost61_m127/ris_noH/tlast}{4}
\setval{case/svp/rost61_m127/ris_noH/tnonfock}{5}
\setval{case/svp/rost61_m134/diag/E}{-1394.3465}
\setval{case/svp/rost61_m134/diag/N}{31}
\setval{case/svp/rost61_m134/diag/Nn}{20}
\setval{case/svp/rost61_m134/diag/Nw}{11}
\setval{case/svp/rost61_m134/diag/dEmin}{0.00}
\setval{case/svp/rost61_m134/diag/gn}{0.0}
\setval{case/svp/rost61_m134/diag/gsw}{0.0}
\setval{case/svp/rost61_m134/diag/nao}{407}
\setval{case/svp/rost61_m134/diag/status}{converged}
\setval{case/svp/rost61_m134/diag/t}{89}
\setval{case/svp/rost61_m134/diag/tfirst}{3}
\setval{case/svp/rost61_m134/diag/tfock}{88}
\setval{case/svp/rost61_m134/diag/th}{0.0}
\setval{case/svp/rost61_m134/diag/tlast}{3}
\setval{case/svp/rost61_m134/diag/tnonfock}{1}
\setval{case/svp/rost61_m134/diis/E}{-1394.3465}
\setval{case/svp/rost61_m134/diis/N}{30}
\setval{case/svp/rost61_m134/diis/dEmin}{0.00}
\setval{case/svp/rost61_m134/diis/gn}{0.0}
\setval{case/svp/rost61_m134/diis/nao}{407}
\setval{case/svp/rost61_m134/diis/status}{converged}
\setval{case/svp/rost61_m134/diis/t}{85}
\setval{case/svp/rost61_m134/diis/tfirst}{3}
\setval{case/svp/rost61_m134/diis/tfock}{84}
\setval{case/svp/rost61_m134/diis/th}{0.0}
\setval{case/svp/rost61_m134/diis/tlast}{3}
\setval{case/svp/rost61_m134/diis/tnonfock}{1}
\setval{case/svp/rost61_m134/ris_base/E}{-1394.3465}
\setval{case/svp/rost61_m134/ris_base/N}{21}
\setval{case/svp/rost61_m134/ris_base/Nn}{10}
\setval{case/svp/rost61_m134/ris_base/Nw}{11}
\setval{case/svp/rost61_m134/ris_base/dEmin}{0.00}
\setval{case/svp/rost61_m134/ris_base/gn}{0.0}
\setval{case/svp/rost61_m134/ris_base/gsw}{0.0}
\setval{case/svp/rost61_m134/ris_base/nao}{407}
\setval{case/svp/rost61_m134/ris_base/status}{converged}
\setval{case/svp/rost61_m134/ris_base/t}{64}
\setval{case/svp/rost61_m134/ris_base/tfirst}{3}
\setval{case/svp/rost61_m134/ris_base/tfock}{58}
\setval{case/svp/rost61_m134/ris_base/th}{0.0}
\setval{case/svp/rost61_m134/ris_base/tlast}{3}
\setval{case/svp/rost61_m134/ris_base/tnonfock}{6}
\setval{case/svp/rost61_m134/ris_kt15/E}{-1394.3465}
\setval{case/svp/rost61_m134/ris_kt15/N}{21}
\setval{case/svp/rost61_m134/ris_kt15/Nn}{10}
\setval{case/svp/rost61_m134/ris_kt15/Nw}{11}
\setval{case/svp/rost61_m134/ris_kt15/dEmin}{0.00}
\setval{case/svp/rost61_m134/ris_kt15/gn}{0.0}
\setval{case/svp/rost61_m134/ris_kt15/gsw}{0.0}
\setval{case/svp/rost61_m134/ris_kt15/nao}{407}
\setval{case/svp/rost61_m134/ris_kt15/status}{converged}
\setval{case/svp/rost61_m134/ris_kt15/t}{65}
\setval{case/svp/rost61_m134/ris_kt15/tfirst}{4}
\setval{case/svp/rost61_m134/ris_kt15/tfock}{59}
\setval{case/svp/rost61_m134/ris_kt15/th}{0.0}
\setval{case/svp/rost61_m134/ris_kt15/tlast}{2}
\setval{case/svp/rost61_m134/ris_kt15/tnonfock}{6}
\setval{case/svp/rost61_m134/ris_noH/E}{-1394.3465}
\setval{case/svp/rost61_m134/ris_noH/N}{21}
\setval{case/svp/rost61_m134/ris_noH/Nn}{10}
\setval{case/svp/rost61_m134/ris_noH/Nw}{11}
\setval{case/svp/rost61_m134/ris_noH/dEmin}{0.00}
\setval{case/svp/rost61_m134/ris_noH/gn}{0.0}
\setval{case/svp/rost61_m134/ris_noH/gsw}{0.0}
\setval{case/svp/rost61_m134/ris_noH/nao}{407}
\setval{case/svp/rost61_m134/ris_noH/status}{converged}
\setval{case/svp/rost61_m134/ris_noH/t}{66}
\setval{case/svp/rost61_m134/ris_noH/tfirst}{3}
\setval{case/svp/rost61_m134/ris_noH/tfock}{60}
\setval{case/svp/rost61_m134/ris_noH/th}{0.0}
\setval{case/svp/rost61_m134/ris_noH/tlast}{3}
\setval{case/svp/rost61_m134/ris_noH/tnonfock}{6}
\setval{case/svp/rost61_m150/diag/E}{-3377.5997}
\setval{case/svp/rost61_m150/diag/N}{28}
\setval{case/svp/rost61_m150/diag/Nn}{20}
\setval{case/svp/rost61_m150/diag/Nw}{8}
\setval{case/svp/rost61_m150/diag/dEmin}{0.00}
\setval{case/svp/rost61_m150/diag/gn}{0.0}
\setval{case/svp/rost61_m150/diag/gsw}{0.0}
\setval{case/svp/rost61_m150/diag/nao}{703}
\setval{case/svp/rost61_m150/diag/status}{converged}
\setval{case/svp/rost61_m150/diag/t}{144}
\setval{case/svp/rost61_m150/diag/tfirst}{5}
\setval{case/svp/rost61_m150/diag/tfock}{142}
\setval{case/svp/rost61_m150/diag/th}{0.0}
\setval{case/svp/rost61_m150/diag/tlast}{4}
\setval{case/svp/rost61_m150/diag/tnonfock}{2}
\setval{case/svp/rost61_m150/diis/E}{-3377.5997}
\setval{case/svp/rost61_m150/diis/N}{28}
\setval{case/svp/rost61_m150/diis/dEmin}{0.00}
\setval{case/svp/rost61_m150/diis/gn}{0.0}
\setval{case/svp/rost61_m150/diis/nao}{703}
\setval{case/svp/rost61_m150/diis/status}{converged}
\setval{case/svp/rost61_m150/diis/t}{144}
\setval{case/svp/rost61_m150/diis/tfirst}{5}
\setval{case/svp/rost61_m150/diis/tfock}{143}
\setval{case/svp/rost61_m150/diis/th}{0.0}
\setval{case/svp/rost61_m150/diis/tlast}{4}
\setval{case/svp/rost61_m150/diis/tnonfock}{1}
\setval{case/svp/rost61_m150/ris_base/E}{-3377.5997}
\setval{case/svp/rost61_m150/ris_base/N}{21}
\setval{case/svp/rost61_m150/ris_base/Nn}{13}
\setval{case/svp/rost61_m150/ris_base/Nw}{8}
\setval{case/svp/rost61_m150/ris_base/dEmin}{0.00}
\setval{case/svp/rost61_m150/ris_base/gn}{0.0}
\setval{case/svp/rost61_m150/ris_base/gsw}{0.0}
\setval{case/svp/rost61_m150/ris_base/nao}{703}
\setval{case/svp/rost61_m150/ris_base/status}{converged}
\setval{case/svp/rost61_m150/ris_base/t}{119}
\setval{case/svp/rost61_m150/ris_base/tfirst}{5}
\setval{case/svp/rost61_m150/ris_base/tfock}{108}
\setval{case/svp/rost61_m150/ris_base/th}{0.0}
\setval{case/svp/rost61_m150/ris_base/tlast}{4}
\setval{case/svp/rost61_m150/ris_base/tnonfock}{11}
\setval{case/svp/rost61_m150/ris_kt15/E}{-3377.5997}
\setval{case/svp/rost61_m150/ris_kt15/N}{20}
\setval{case/svp/rost61_m150/ris_kt15/Nn}{12}
\setval{case/svp/rost61_m150/ris_kt15/Nw}{8}
\setval{case/svp/rost61_m150/ris_kt15/dEmin}{0.00}
\setval{case/svp/rost61_m150/ris_kt15/gn}{0.0}
\setval{case/svp/rost61_m150/ris_kt15/gsw}{0.0}
\setval{case/svp/rost61_m150/ris_kt15/nao}{703}
\setval{case/svp/rost61_m150/ris_kt15/status}{converged}
\setval{case/svp/rost61_m150/ris_kt15/t}{114}
\setval{case/svp/rost61_m150/ris_kt15/tfirst}{6}
\setval{case/svp/rost61_m150/ris_kt15/tfock}{105}
\setval{case/svp/rost61_m150/ris_kt15/th}{0.0}
\setval{case/svp/rost61_m150/ris_kt15/tlast}{4}
\setval{case/svp/rost61_m150/ris_kt15/tnonfock}{10}
\setval{case/svp/rost61_m150/ris_noH/E}{-3377.5997}
\setval{case/svp/rost61_m150/ris_noH/N}{20}
\setval{case/svp/rost61_m150/ris_noH/Nn}{12}
\setval{case/svp/rost61_m150/ris_noH/Nw}{8}
\setval{case/svp/rost61_m150/ris_noH/dEmin}{0.00}
\setval{case/svp/rost61_m150/ris_noH/gn}{0.0}
\setval{case/svp/rost61_m150/ris_noH/gsw}{0.0}
\setval{case/svp/rost61_m150/ris_noH/nao}{703}
\setval{case/svp/rost61_m150/ris_noH/status}{converged}
\setval{case/svp/rost61_m150/ris_noH/t}{116}
\setval{case/svp/rost61_m150/ris_noH/tfirst}{5}
\setval{case/svp/rost61_m150/ris_noH/tfock}{107}
\setval{case/svp/rost61_m150/ris_noH/th}{0.0}
\setval{case/svp/rost61_m150/ris_noH/tlast}{5}
\setval{case/svp/rost61_m150/ris_noH/tnonfock}{9}
\setval{case/svp/rost61_m19/diag/E}{-2329.7996}
\setval{case/svp/rost61_m19/diag/N}{56}
\setval{case/svp/rost61_m19/diag/Nn}{28}
\setval{case/svp/rost61_m19/diag/Nw}{28}
\setval{case/svp/rost61_m19/diag/dEmin}{0.00}
\setval{case/svp/rost61_m19/diag/gn}{0.0}
\setval{case/svp/rost61_m19/diag/gsw}{0.0}
\setval{case/svp/rost61_m19/diag/nao}{378}
\setval{case/svp/rost61_m19/diag/status}{converged}
\setval{case/svp/rost61_m19/diag/t}{208}
\setval{case/svp/rost61_m19/diag/tfirst}{4}
\setval{case/svp/rost61_m19/diag/tfock}{206}
\setval{case/svp/rost61_m19/diag/th}{0.1}
\setval{case/svp/rost61_m19/diag/tlast}{4}
\setval{case/svp/rost61_m19/diag/tnonfock}{2}
\setval{case/svp/rost61_m19/diis/E}{-2329.7996}
\setval{case/svp/rost61_m19/diis/N}{61}
\setval{case/svp/rost61_m19/diis/dEmin}{0.00}
\setval{case/svp/rost61_m19/diis/gn}{0.0}
\setval{case/svp/rost61_m19/diis/nao}{378}
\setval{case/svp/rost61_m19/diis/status}{converged}
\setval{case/svp/rost61_m19/diis/t}{227}
\setval{case/svp/rost61_m19/diis/tfirst}{5}
\setval{case/svp/rost61_m19/diis/tfock}{226}
\setval{case/svp/rost61_m19/diis/th}{0.1}
\setval{case/svp/rost61_m19/diis/tlast}{3}
\setval{case/svp/rost61_m19/diis/tnonfock}{1}
\setval{case/svp/rost61_m19/ris_base/E}{-2329.7996}
\setval{case/svp/rost61_m19/ris_base/N}{42}
\setval{case/svp/rost61_m19/ris_base/Nn}{14}
\setval{case/svp/rost61_m19/ris_base/Nw}{28}
\setval{case/svp/rost61_m19/ris_base/dEmin}{0.00}
\setval{case/svp/rost61_m19/ris_base/gn}{0.0}
\setval{case/svp/rost61_m19/ris_base/gsw}{0.0}
\setval{case/svp/rost61_m19/ris_base/nao}{378}
\setval{case/svp/rost61_m19/ris_base/status}{converged}
\setval{case/svp/rost61_m19/ris_base/t}{164}
\setval{case/svp/rost61_m19/ris_base/tfirst}{4}
\setval{case/svp/rost61_m19/ris_base/tfock}{155}
\setval{case/svp/rost61_m19/ris_base/th}{0.0}
\setval{case/svp/rost61_m19/ris_base/tlast}{3}
\setval{case/svp/rost61_m19/ris_base/tnonfock}{9}
\setval{case/svp/rost61_m19/ris_kt15/E}{-2329.7996}
\setval{case/svp/rost61_m19/ris_kt15/N}{42}
\setval{case/svp/rost61_m19/ris_kt15/Nn}{14}
\setval{case/svp/rost61_m19/ris_kt15/Nw}{28}
\setval{case/svp/rost61_m19/ris_kt15/dEmin}{0.00}
\setval{case/svp/rost61_m19/ris_kt15/gn}{0.0}
\setval{case/svp/rost61_m19/ris_kt15/gsw}{0.0}
\setval{case/svp/rost61_m19/ris_kt15/nao}{378}
\setval{case/svp/rost61_m19/ris_kt15/status}{converged}
\setval{case/svp/rost61_m19/ris_kt15/t}{162}
\setval{case/svp/rost61_m19/ris_kt15/tfirst}{4}
\setval{case/svp/rost61_m19/ris_kt15/tfock}{154}
\setval{case/svp/rost61_m19/ris_kt15/th}{0.0}
\setval{case/svp/rost61_m19/ris_kt15/tlast}{3}
\setval{case/svp/rost61_m19/ris_kt15/tnonfock}{8}
\setval{case/svp/rost61_m19/ris_noH/E}{-2329.7996}
\setval{case/svp/rost61_m19/ris_noH/N}{44}
\setval{case/svp/rost61_m19/ris_noH/Nn}{16}
\setval{case/svp/rost61_m19/ris_noH/Nw}{28}
\setval{case/svp/rost61_m19/ris_noH/dEmin}{0.00}
\setval{case/svp/rost61_m19/ris_noH/gn}{0.0}
\setval{case/svp/rost61_m19/ris_noH/gsw}{0.0}
\setval{case/svp/rost61_m19/ris_noH/nao}{378}
\setval{case/svp/rost61_m19/ris_noH/status}{converged}
\setval{case/svp/rost61_m19/ris_noH/t}{172}
\setval{case/svp/rost61_m19/ris_noH/tfirst}{4}
\setval{case/svp/rost61_m19/ris_noH/tfock}{162}
\setval{case/svp/rost61_m19/ris_noH/th}{0.0}
\setval{case/svp/rost61_m19/ris_noH/tlast}{3}
\setval{case/svp/rost61_m19/ris_noH/tnonfock}{10}
\setval{case/svp/rost61_m30/diag/E}{-6283.7824}
\setval{case/svp/rost61_m30/diag/N}{29}
\setval{case/svp/rost61_m30/diag/Nn}{22}
\setval{case/svp/rost61_m30/diag/Nw}{7}
\setval{case/svp/rost61_m30/diag/dEmin}{0.00}
\setval{case/svp/rost61_m30/diag/gn}{0.0}
\setval{case/svp/rost61_m30/diag/gsw}{0.0}
\setval{case/svp/rost61_m30/diag/nao}{190}
\setval{case/svp/rost61_m30/diag/status}{converged}
\setval{case/svp/rost61_m30/diag/t}{103}
\setval{case/svp/rost61_m30/diag/tfirst}{3}
\setval{case/svp/rost61_m30/diag/tfock}{102}
\setval{case/svp/rost61_m30/diag/th}{0.0}
\setval{case/svp/rost61_m30/diag/tlast}{3}
\setval{case/svp/rost61_m30/diag/tnonfock}{1}
\setval{case/svp/rost61_m30/diis/E}{-6283.7824}
\setval{case/svp/rost61_m30/diis/N}{26}
\setval{case/svp/rost61_m30/diis/dEmin}{0.00}
\setval{case/svp/rost61_m30/diis/gn}{0.0}
\setval{case/svp/rost61_m30/diis/nao}{190}
\setval{case/svp/rost61_m30/diis/status}{converged}
\setval{case/svp/rost61_m30/diis/t}{89}
\setval{case/svp/rost61_m30/diis/tfirst}{3}
\setval{case/svp/rost61_m30/diis/tfock}{89}
\setval{case/svp/rost61_m30/diis/th}{0.0}
\setval{case/svp/rost61_m30/diis/tlast}{3}
\setval{case/svp/rost61_m30/diis/tnonfock}{0}
\setval{case/svp/rost61_m30/ris_base/E}{-6283.7824}
\setval{case/svp/rost61_m30/ris_base/N}{19}
\setval{case/svp/rost61_m30/ris_base/Nn}{12}
\setval{case/svp/rost61_m30/ris_base/Nw}{7}
\setval{case/svp/rost61_m30/ris_base/dEmin}{0.00}
\setval{case/svp/rost61_m30/ris_base/gn}{0.0}
\setval{case/svp/rost61_m30/ris_base/gsw}{0.0}
\setval{case/svp/rost61_m30/ris_base/nao}{190}
\setval{case/svp/rost61_m30/ris_base/status}{converged}
\setval{case/svp/rost61_m30/ris_base/t}{76}
\setval{case/svp/rost61_m30/ris_base/tfirst}{5}
\setval{case/svp/rost61_m30/ris_base/tfock}{67}
\setval{case/svp/rost61_m30/ris_base/th}{0.0}
\setval{case/svp/rost61_m30/ris_base/tlast}{3}
\setval{case/svp/rost61_m30/ris_base/tnonfock}{8}
\setval{case/svp/rost61_m30/ris_kt15/E}{-6283.7824}
\setval{case/svp/rost61_m30/ris_kt15/N}{19}
\setval{case/svp/rost61_m30/ris_kt15/Nn}{12}
\setval{case/svp/rost61_m30/ris_kt15/Nw}{7}
\setval{case/svp/rost61_m30/ris_kt15/dEmin}{0.00}
\setval{case/svp/rost61_m30/ris_kt15/gn}{0.0}
\setval{case/svp/rost61_m30/ris_kt15/gsw}{0.0}
\setval{case/svp/rost61_m30/ris_kt15/nao}{190}
\setval{case/svp/rost61_m30/ris_kt15/status}{converged}
\setval{case/svp/rost61_m30/ris_kt15/t}{71}
\setval{case/svp/rost61_m30/ris_kt15/tfirst}{3}
\setval{case/svp/rost61_m30/ris_kt15/tfock}{65}
\setval{case/svp/rost61_m30/ris_kt15/th}{0.0}
\setval{case/svp/rost61_m30/ris_kt15/tlast}{3}
\setval{case/svp/rost61_m30/ris_kt15/tnonfock}{6}
\setval{case/svp/rost61_m30/ris_noH/E}{-6283.7824}
\setval{case/svp/rost61_m30/ris_noH/N}{20}
\setval{case/svp/rost61_m30/ris_noH/Nn}{13}
\setval{case/svp/rost61_m30/ris_noH/Nw}{7}
\setval{case/svp/rost61_m30/ris_noH/dEmin}{0.00}
\setval{case/svp/rost61_m30/ris_noH/gn}{0.0}
\setval{case/svp/rost61_m30/ris_noH/gsw}{0.0}
\setval{case/svp/rost61_m30/ris_noH/nao}{190}
\setval{case/svp/rost61_m30/ris_noH/status}{converged}
\setval{case/svp/rost61_m30/ris_noH/t}{76}
\setval{case/svp/rost61_m30/ris_noH/tfirst}{3}
\setval{case/svp/rost61_m30/ris_noH/tfock}{69}
\setval{case/svp/rost61_m30/ris_noH/th}{0.0}
\setval{case/svp/rost61_m30/ris_noH/tlast}{3}
\setval{case/svp/rost61_m30/ris_noH/tnonfock}{7}
\setval{case/svp/rost61_m40/diag/E}{-640.0474}
\setval{case/svp/rost61_m40/diag/N}{26}
\setval{case/svp/rost61_m40/diag/Nn}{19}
\setval{case/svp/rost61_m40/diag/Nw}{7}
\setval{case/svp/rost61_m40/diag/dEmin}{0.00}
\setval{case/svp/rost61_m40/diag/gn}{0.0}
\setval{case/svp/rost61_m40/diag/gsw}{0.0}
\setval{case/svp/rost61_m40/diag/nao}{234}
\setval{case/svp/rost61_m40/diag/status}{converged}
\setval{case/svp/rost61_m40/diag/t}{75}
\setval{case/svp/rost61_m40/diag/tfirst}{3}
\setval{case/svp/rost61_m40/diag/tfock}{74}
\setval{case/svp/rost61_m40/diag/th}{0.0}
\setval{case/svp/rost61_m40/diag/tlast}{3}
\setval{case/svp/rost61_m40/diag/tnonfock}{1}
\setval{case/svp/rost61_m40/diis/E}{-640.0474}
\setval{case/svp/rost61_m40/diis/N}{24}
\setval{case/svp/rost61_m40/diis/dEmin}{0.00}
\setval{case/svp/rost61_m40/diis/gn}{0.0}
\setval{case/svp/rost61_m40/diis/nao}{234}
\setval{case/svp/rost61_m40/diis/status}{converged}
\setval{case/svp/rost61_m40/diis/t}{68}
\setval{case/svp/rost61_m40/diis/tfirst}{3}
\setval{case/svp/rost61_m40/diis/tfock}{67}
\setval{case/svp/rost61_m40/diis/th}{0.0}
\setval{case/svp/rost61_m40/diis/tlast}{3}
\setval{case/svp/rost61_m40/diis/tnonfock}{1}
\setval{case/svp/rost61_m40/ris_base/E}{-640.0474}
\setval{case/svp/rost61_m40/ris_base/N}{16}
\setval{case/svp/rost61_m40/ris_base/Nn}{9}
\setval{case/svp/rost61_m40/ris_base/Nw}{7}
\setval{case/svp/rost61_m40/ris_base/dEmin}{0.00}
\setval{case/svp/rost61_m40/ris_base/gn}{0.0}
\setval{case/svp/rost61_m40/ris_base/gsw}{0.0}
\setval{case/svp/rost61_m40/ris_base/nao}{234}
\setval{case/svp/rost61_m40/ris_base/status}{converged}
\setval{case/svp/rost61_m40/ris_base/t}{52}
\setval{case/svp/rost61_m40/ris_base/tfirst}{3}
\setval{case/svp/rost61_m40/ris_base/tfock}{45}
\setval{case/svp/rost61_m40/ris_base/th}{0.0}
\setval{case/svp/rost61_m40/ris_base/tlast}{3}
\setval{case/svp/rost61_m40/ris_base/tnonfock}{7}
\setval{case/svp/rost61_m40/ris_kt15/E}{-640.0474}
\setval{case/svp/rost61_m40/ris_kt15/N}{15}
\setval{case/svp/rost61_m40/ris_kt15/Nn}{8}
\setval{case/svp/rost61_m40/ris_kt15/Nw}{7}
\setval{case/svp/rost61_m40/ris_kt15/dEmin}{0.00}
\setval{case/svp/rost61_m40/ris_kt15/gn}{0.0}
\setval{case/svp/rost61_m40/ris_kt15/gsw}{0.0}
\setval{case/svp/rost61_m40/ris_kt15/nao}{234}
\setval{case/svp/rost61_m40/ris_kt15/status}{converged}
\setval{case/svp/rost61_m40/ris_kt15/t}{46}
\setval{case/svp/rost61_m40/ris_kt15/tfirst}{3}
\setval{case/svp/rost61_m40/ris_kt15/tfock}{42}
\setval{case/svp/rost61_m40/ris_kt15/th}{0.0}
\setval{case/svp/rost61_m40/ris_kt15/tlast}{3}
\setval{case/svp/rost61_m40/ris_kt15/tnonfock}{4}
\setval{case/svp/rost61_m40/ris_noH/E}{-640.0474}
\setval{case/svp/rost61_m40/ris_noH/N}{16}
\setval{case/svp/rost61_m40/ris_noH/Nn}{9}
\setval{case/svp/rost61_m40/ris_noH/Nw}{7}
\setval{case/svp/rost61_m40/ris_noH/dEmin}{0.00}
\setval{case/svp/rost61_m40/ris_noH/gn}{0.0}
\setval{case/svp/rost61_m40/ris_noH/gsw}{0.0}
\setval{case/svp/rost61_m40/ris_noH/nao}{234}
\setval{case/svp/rost61_m40/ris_noH/status}{converged}
\setval{case/svp/rost61_m40/ris_noH/t}{50}
\setval{case/svp/rost61_m40/ris_noH/tfirst}{3}
\setval{case/svp/rost61_m40/ris_noH/tfock}{46}
\setval{case/svp/rost61_m40/ris_noH/th}{0.0}
\setval{case/svp/rost61_m40/ris_noH/tlast}{3}
\setval{case/svp/rost61_m40/ris_noH/tnonfock}{4}
\setval{case/svp/rost61_m49/diag/E}{-2328.1248}
\setval{case/svp/rost61_m49/diag/N}{28}
\setval{case/svp/rost61_m49/diag/Nn}{18}
\setval{case/svp/rost61_m49/diag/Nw}{10}
\setval{case/svp/rost61_m49/diag/dEmin}{0.00}
\setval{case/svp/rost61_m49/diag/gn}{0.0}
\setval{case/svp/rost61_m49/diag/gsw}{0.0}
\setval{case/svp/rost61_m49/diag/nao}{331}
\setval{case/svp/rost61_m49/diag/status}{converged}
\setval{case/svp/rost61_m49/diag/t}{97}
\setval{case/svp/rost61_m49/diag/tfirst}{3}
\setval{case/svp/rost61_m49/diag/tfock}{96}
\setval{case/svp/rost61_m49/diag/th}{0.0}
\setval{case/svp/rost61_m49/diag/tlast}{3}
\setval{case/svp/rost61_m49/diag/tnonfock}{1}
\setval{case/svp/rost61_m49/diis/E}{-2328.1248}
\setval{case/svp/rost61_m49/diis/N}{26}
\setval{case/svp/rost61_m49/diis/dEmin}{0.00}
\setval{case/svp/rost61_m49/diis/gn}{0.0}
\setval{case/svp/rost61_m49/diis/nao}{331}
\setval{case/svp/rost61_m49/diis/status}{converged}
\setval{case/svp/rost61_m49/diis/t}{88}
\setval{case/svp/rost61_m49/diis/tfirst}{4}
\setval{case/svp/rost61_m49/diis/tfock}{88}
\setval{case/svp/rost61_m49/diis/th}{0.0}
\setval{case/svp/rost61_m49/diis/tlast}{3}
\setval{case/svp/rost61_m49/diis/tnonfock}{1}
\setval{case/svp/rost61_m49/ris_base/E}{-2328.1248}
\setval{case/svp/rost61_m49/ris_base/N}{19}
\setval{case/svp/rost61_m49/ris_base/Nn}{9}
\setval{case/svp/rost61_m49/ris_base/Nw}{10}
\setval{case/svp/rost61_m49/ris_base/dEmin}{0.00}
\setval{case/svp/rost61_m49/ris_base/gn}{0.0}
\setval{case/svp/rost61_m49/ris_base/gsw}{0.0}
\setval{case/svp/rost61_m49/ris_base/nao}{331}
\setval{case/svp/rost61_m49/ris_base/status}{converged}
\setval{case/svp/rost61_m49/ris_base/t}{70}
\setval{case/svp/rost61_m49/ris_base/tfirst}{5}
\setval{case/svp/rost61_m49/ris_base/tfock}{65}
\setval{case/svp/rost61_m49/ris_base/th}{0.0}
\setval{case/svp/rost61_m49/ris_base/tlast}{3}
\setval{case/svp/rost61_m49/ris_base/tnonfock}{5}
\setval{case/svp/rost61_m49/ris_kt15/E}{-2328.1248}
\setval{case/svp/rost61_m49/ris_kt15/N}{19}
\setval{case/svp/rost61_m49/ris_kt15/Nn}{9}
\setval{case/svp/rost61_m49/ris_kt15/Nw}{10}
\setval{case/svp/rost61_m49/ris_kt15/dEmin}{0.00}
\setval{case/svp/rost61_m49/ris_kt15/gn}{0.0}
\setval{case/svp/rost61_m49/ris_kt15/gsw}{0.0}
\setval{case/svp/rost61_m49/ris_kt15/nao}{331}
\setval{case/svp/rost61_m49/ris_kt15/status}{converged}
\setval{case/svp/rost61_m49/ris_kt15/t}{71}
\setval{case/svp/rost61_m49/ris_kt15/tfirst}{3}
\setval{case/svp/rost61_m49/ris_kt15/tfock}{66}
\setval{case/svp/rost61_m49/ris_kt15/th}{0.0}
\setval{case/svp/rost61_m49/ris_kt15/tlast}{3}
\setval{case/svp/rost61_m49/ris_kt15/tnonfock}{5}
\setval{case/svp/rost61_m49/ris_noH/E}{-2328.1248}
\setval{case/svp/rost61_m49/ris_noH/N}{20}
\setval{case/svp/rost61_m49/ris_noH/Nn}{10}
\setval{case/svp/rost61_m49/ris_noH/Nw}{10}
\setval{case/svp/rost61_m49/ris_noH/dEmin}{0.00}
\setval{case/svp/rost61_m49/ris_noH/gn}{0.0}
\setval{case/svp/rost61_m49/ris_noH/gsw}{0.0}
\setval{case/svp/rost61_m49/ris_noH/nao}{331}
\setval{case/svp/rost61_m49/ris_noH/status}{converged}
\setval{case/svp/rost61_m49/ris_noH/t}{72}
\setval{case/svp/rost61_m49/ris_noH/tfirst}{4}
\setval{case/svp/rost61_m49/ris_noH/tfock}{67}
\setval{case/svp/rost61_m49/ris_noH/th}{0.0}
\setval{case/svp/rost61_m49/ris_noH/tlast}{3}
\setval{case/svp/rost61_m49/ris_noH/tnonfock}{6}
\setval{case/svp/rost61_m60/diag/E}{-2447.8605}
\setval{case/svp/rost61_m60/diag/N}{29}
\setval{case/svp/rost61_m60/diag/Nn}{18}
\setval{case/svp/rost61_m60/diag/Nw}{11}
\setval{case/svp/rost61_m60/diag/dEmin}{0.00}
\setval{case/svp/rost61_m60/diag/gn}{0.0}
\setval{case/svp/rost61_m60/diag/gsw}{0.0}
\setval{case/svp/rost61_m60/diag/nao}{617}
\setval{case/svp/rost61_m60/diag/status}{converged}
\setval{case/svp/rost61_m60/diag/t}{138}
\setval{case/svp/rost61_m60/diag/tfirst}{5}
\setval{case/svp/rost61_m60/diag/tfock}{137}
\setval{case/svp/rost61_m60/diag/th}{0.0}
\setval{case/svp/rost61_m60/diag/tlast}{4}
\setval{case/svp/rost61_m60/diag/tnonfock}{2}
\setval{case/svp/rost61_m60/diis/E}{-2447.8605}
\setval{case/svp/rost61_m60/diis/N}{30}
\setval{case/svp/rost61_m60/diis/dEmin}{0.00}
\setval{case/svp/rost61_m60/diis/gn}{0.0}
\setval{case/svp/rost61_m60/diis/nao}{617}
\setval{case/svp/rost61_m60/diis/status}{converged}
\setval{case/svp/rost61_m60/diis/t}{141}
\setval{case/svp/rost61_m60/diis/tfirst}{5}
\setval{case/svp/rost61_m60/diis/tfock}{140}
\setval{case/svp/rost61_m60/diis/th}{0.0}
\setval{case/svp/rost61_m60/diis/tlast}{4}
\setval{case/svp/rost61_m60/diis/tnonfock}{1}
\setval{case/svp/rost61_m60/ris_base/E}{-2447.8605}
\setval{case/svp/rost61_m60/ris_base/N}{20}
\setval{case/svp/rost61_m60/ris_base/Nn}{9}
\setval{case/svp/rost61_m60/ris_base/Nw}{11}
\setval{case/svp/rost61_m60/ris_base/dEmin}{0.00}
\setval{case/svp/rost61_m60/ris_base/gn}{0.0}
\setval{case/svp/rost61_m60/ris_base/gsw}{0.0}
\setval{case/svp/rost61_m60/ris_base/nao}{617}
\setval{case/svp/rost61_m60/ris_base/status}{converged}
\setval{case/svp/rost61_m60/ris_base/t}{108}
\setval{case/svp/rost61_m60/ris_base/tfirst}{6}
\setval{case/svp/rost61_m60/ris_base/tfock}{97}
\setval{case/svp/rost61_m60/ris_base/th}{0.0}
\setval{case/svp/rost61_m60/ris_base/tlast}{4}
\setval{case/svp/rost61_m60/ris_base/tnonfock}{11}
\setval{case/svp/rost61_m60/ris_kt15/E}{-2447.8605}
\setval{case/svp/rost61_m60/ris_kt15/N}{20}
\setval{case/svp/rost61_m60/ris_kt15/Nn}{9}
\setval{case/svp/rost61_m60/ris_kt15/Nw}{11}
\setval{case/svp/rost61_m60/ris_kt15/dEmin}{0.00}
\setval{case/svp/rost61_m60/ris_kt15/gn}{0.0}
\setval{case/svp/rost61_m60/ris_kt15/gsw}{0.0}
\setval{case/svp/rost61_m60/ris_kt15/nao}{617}
\setval{case/svp/rost61_m60/ris_kt15/status}{converged}
\setval{case/svp/rost61_m60/ris_kt15/t}{103}
\setval{case/svp/rost61_m60/ris_kt15/tfirst}{6}
\setval{case/svp/rost61_m60/ris_kt15/tfock}{96}
\setval{case/svp/rost61_m60/ris_kt15/th}{0.0}
\setval{case/svp/rost61_m60/ris_kt15/tlast}{4}
\setval{case/svp/rost61_m60/ris_kt15/tnonfock}{7}
\setval{case/svp/rost61_m60/ris_noH/E}{-2447.8605}
\setval{case/svp/rost61_m60/ris_noH/N}{20}
\setval{case/svp/rost61_m60/ris_noH/Nn}{9}
\setval{case/svp/rost61_m60/ris_noH/Nw}{11}
\setval{case/svp/rost61_m60/ris_noH/dEmin}{0.00}
\setval{case/svp/rost61_m60/ris_noH/gn}{0.0}
\setval{case/svp/rost61_m60/ris_noH/gsw}{0.0}
\setval{case/svp/rost61_m60/ris_noH/nao}{617}
\setval{case/svp/rost61_m60/ris_noH/status}{converged}
\setval{case/svp/rost61_m60/ris_noH/t}{103}
\setval{case/svp/rost61_m60/ris_noH/tfirst}{5}
\setval{case/svp/rost61_m60/ris_noH/tfock}{95}
\setval{case/svp/rost61_m60/ris_noH/th}{0.0}
\setval{case/svp/rost61_m60/ris_noH/tlast}{4}
\setval{case/svp/rost61_m60/ris_noH/tnonfock}{7}
\setval{case/svp/rost61_m7/diag/E}{-2131.6742}
\setval{case/svp/rost61_m7/diag/N}{19}
\setval{case/svp/rost61_m7/diag/Nn}{12}
\setval{case/svp/rost61_m7/diag/Nw}{7}
\setval{case/svp/rost61_m7/diag/dEmin}{0.00}
\setval{case/svp/rost61_m7/diag/gn}{0.0}
\setval{case/svp/rost61_m7/diag/gsw}{0.0}
\setval{case/svp/rost61_m7/diag/nao}{240}
\setval{case/svp/rost61_m7/diag/status}{converged}
\setval{case/svp/rost61_m7/diag/t}{70}
\setval{case/svp/rost61_m7/diag/tfirst}{4}
\setval{case/svp/rost61_m7/diag/tfock}{69}
\setval{case/svp/rost61_m7/diag/th}{0.0}
\setval{case/svp/rost61_m7/diag/tlast}{4}
\setval{case/svp/rost61_m7/diag/tnonfock}{1}
\setval{case/svp/rost61_m7/diis/E}{-2131.6742}
\setval{case/svp/rost61_m7/diis/N}{19}
\setval{case/svp/rost61_m7/diis/dEmin}{0.00}
\setval{case/svp/rost61_m7/diis/gn}{0.0}
\setval{case/svp/rost61_m7/diis/nao}{240}
\setval{case/svp/rost61_m7/diis/status}{converged}
\setval{case/svp/rost61_m7/diis/t}{70}
\setval{case/svp/rost61_m7/diis/tfirst}{4}
\setval{case/svp/rost61_m7/diis/tfock}{70}
\setval{case/svp/rost61_m7/diis/th}{0.0}
\setval{case/svp/rost61_m7/diis/tlast}{3}
\setval{case/svp/rost61_m7/diis/tnonfock}{0}
\setval{case/svp/rost61_m7/ris_base/E}{-2131.6742}
\setval{case/svp/rost61_m7/ris_base/N}{16}
\setval{case/svp/rost61_m7/ris_base/Nn}{9}
\setval{case/svp/rost61_m7/ris_base/Nw}{7}
\setval{case/svp/rost61_m7/ris_base/dEmin}{0.00}
\setval{case/svp/rost61_m7/ris_base/gn}{0.0}
\setval{case/svp/rost61_m7/ris_base/gsw}{0.0}
\setval{case/svp/rost61_m7/ris_base/nao}{240}
\setval{case/svp/rost61_m7/ris_base/status}{converged}
\setval{case/svp/rost61_m7/ris_base/t}{65}
\setval{case/svp/rost61_m7/ris_base/tfirst}{3}
\setval{case/svp/rost61_m7/ris_base/tfock}{58}
\setval{case/svp/rost61_m7/ris_base/th}{0.0}
\setval{case/svp/rost61_m7/ris_base/tlast}{3}
\setval{case/svp/rost61_m7/ris_base/tnonfock}{7}
\setval{case/svp/rost61_m7/ris_kt15/E}{-2131.6742}
\setval{case/svp/rost61_m7/ris_kt15/N}{16}
\setval{case/svp/rost61_m7/ris_kt15/Nn}{9}
\setval{case/svp/rost61_m7/ris_kt15/Nw}{7}
\setval{case/svp/rost61_m7/ris_kt15/dEmin}{0.00}
\setval{case/svp/rost61_m7/ris_kt15/gn}{0.0}
\setval{case/svp/rost61_m7/ris_kt15/gsw}{0.0}
\setval{case/svp/rost61_m7/ris_kt15/nao}{240}
\setval{case/svp/rost61_m7/ris_kt15/status}{converged}
\setval{case/svp/rost61_m7/ris_kt15/t}{62}
\setval{case/svp/rost61_m7/ris_kt15/tfirst}{4}
\setval{case/svp/rost61_m7/ris_kt15/tfock}{57}
\setval{case/svp/rost61_m7/ris_kt15/th}{0.0}
\setval{case/svp/rost61_m7/ris_kt15/tlast}{3}
\setval{case/svp/rost61_m7/ris_kt15/tnonfock}{5}
\setval{case/svp/rost61_m7/ris_noH/E}{-2131.6742}
\setval{case/svp/rost61_m7/ris_noH/N}{16}
\setval{case/svp/rost61_m7/ris_noH/Nn}{9}
\setval{case/svp/rost61_m7/ris_noH/Nw}{7}
\setval{case/svp/rost61_m7/ris_noH/dEmin}{0.00}
\setval{case/svp/rost61_m7/ris_noH/gn}{0.0}
\setval{case/svp/rost61_m7/ris_noH/gsw}{0.0}
\setval{case/svp/rost61_m7/ris_noH/nao}{240}
\setval{case/svp/rost61_m7/ris_noH/status}{converged}
\setval{case/svp/rost61_m7/ris_noH/t}{62}
\setval{case/svp/rost61_m7/ris_noH/tfirst}{4}
\setval{case/svp/rost61_m7/ris_noH/tfock}{58}
\setval{case/svp/rost61_m7/ris_noH/th}{0.0}
\setval{case/svp/rost61_m7/ris_noH/tlast}{3}
\setval{case/svp/rost61_m7/ris_noH/tnonfock}{4}
\setval{case/svp/s12l_4a_radical_anion/diag/E}{-4581.2060}
\setval{case/svp/s12l_4a_radical_anion/diag/N}{28}
\setval{case/svp/s12l_4a_radical_anion/diag/Nn}{20}
\setval{case/svp/s12l_4a_radical_anion/diag/Nw}{8}
\setval{case/svp/s12l_4a_radical_anion/diag/dEmin}{0.00}
\setval{case/svp/s12l_4a_radical_anion/diag/gn}{0.0}
\setval{case/svp/s12l_4a_radical_anion/diag/gsw}{0.0}
\setval{case/svp/s12l_4a_radical_anion/diag/nao}{1820}
\setval{case/svp/s12l_4a_radical_anion/diag/status}{converged}
\setval{case/svp/s12l_4a_radical_anion/diag/t}{309}
\setval{case/svp/s12l_4a_radical_anion/diag/tfirst}{16}
\setval{case/svp/s12l_4a_radical_anion/diag/tfock}{305}
\setval{case/svp/s12l_4a_radical_anion/diag/th}{0.1}
\setval{case/svp/s12l_4a_radical_anion/diag/tlast}{6}
\setval{case/svp/s12l_4a_radical_anion/diag/tnonfock}{4}
\setval{case/svp/s12l_4a_radical_anion/diis/E}{-4581.2060}
\setval{case/svp/s12l_4a_radical_anion/diis/N}{28}
\setval{case/svp/s12l_4a_radical_anion/diis/dEmin}{0.00}
\setval{case/svp/s12l_4a_radical_anion/diis/gn}{0.0}
\setval{case/svp/s12l_4a_radical_anion/diis/nao}{1820}
\setval{case/svp/s12l_4a_radical_anion/diis/status}{converged}
\setval{case/svp/s12l_4a_radical_anion/diis/t}{290}
\setval{case/svp/s12l_4a_radical_anion/diis/tfirst}{16}
\setval{case/svp/s12l_4a_radical_anion/diis/tfock}{288}
\setval{case/svp/s12l_4a_radical_anion/diis/th}{0.1}
\setval{case/svp/s12l_4a_radical_anion/diis/tlast}{5}
\setval{case/svp/s12l_4a_radical_anion/diis/tnonfock}{3}
\setval{case/svp/s12l_4a_radical_anion/ris_base/E}{-4581.2060}
\setval{case/svp/s12l_4a_radical_anion/ris_base/N}{16}
\setval{case/svp/s12l_4a_radical_anion/ris_base/Nn}{8}
\setval{case/svp/s12l_4a_radical_anion/ris_base/Nw}{8}
\setval{case/svp/s12l_4a_radical_anion/ris_base/dEmin}{0.00}
\setval{case/svp/s12l_4a_radical_anion/ris_base/gn}{0.0}
\setval{case/svp/s12l_4a_radical_anion/ris_base/gsw}{0.0}
\setval{case/svp/s12l_4a_radical_anion/ris_base/nao}{1820}
\setval{case/svp/s12l_4a_radical_anion/ris_base/status}{converged}
\setval{case/svp/s12l_4a_radical_anion/ris_base/t}{214}
\setval{case/svp/s12l_4a_radical_anion/ris_base/tfirst}{17}
\setval{case/svp/s12l_4a_radical_anion/ris_base/tfock}{195}
\setval{case/svp/s12l_4a_radical_anion/ris_base/th}{0.1}
\setval{case/svp/s12l_4a_radical_anion/ris_base/tlast}{5}
\setval{case/svp/s12l_4a_radical_anion/ris_base/tnonfock}{19}
\setval{case/svp/s12l_4a_radical_anion/ris_kt15/E}{-4581.2060}
\setval{case/svp/s12l_4a_radical_anion/ris_kt15/N}{16}
\setval{case/svp/s12l_4a_radical_anion/ris_kt15/Nn}{8}
\setval{case/svp/s12l_4a_radical_anion/ris_kt15/Nw}{8}
\setval{case/svp/s12l_4a_radical_anion/ris_kt15/dEmin}{0.00}
\setval{case/svp/s12l_4a_radical_anion/ris_kt15/gn}{0.0}
\setval{case/svp/s12l_4a_radical_anion/ris_kt15/gsw}{0.0}
\setval{case/svp/s12l_4a_radical_anion/ris_kt15/nao}{1820}
\setval{case/svp/s12l_4a_radical_anion/ris_kt15/status}{converged}
\setval{case/svp/s12l_4a_radical_anion/ris_kt15/t}{213}
\setval{case/svp/s12l_4a_radical_anion/ris_kt15/tfirst}{17}
\setval{case/svp/s12l_4a_radical_anion/ris_kt15/tfock}{196}
\setval{case/svp/s12l_4a_radical_anion/ris_kt15/th}{0.1}
\setval{case/svp/s12l_4a_radical_anion/ris_kt15/tlast}{6}
\setval{case/svp/s12l_4a_radical_anion/ris_kt15/tnonfock}{17}
\setval{case/svp/s12l_4a_radical_anion/ris_noH/E}{-4581.2060}
\setval{case/svp/s12l_4a_radical_anion/ris_noH/N}{16}
\setval{case/svp/s12l_4a_radical_anion/ris_noH/Nn}{8}
\setval{case/svp/s12l_4a_radical_anion/ris_noH/Nw}{8}
\setval{case/svp/s12l_4a_radical_anion/ris_noH/dEmin}{0.00}
\setval{case/svp/s12l_4a_radical_anion/ris_noH/gn}{0.0}
\setval{case/svp/s12l_4a_radical_anion/ris_noH/gsw}{0.0}
\setval{case/svp/s12l_4a_radical_anion/ris_noH/nao}{1820}
\setval{case/svp/s12l_4a_radical_anion/ris_noH/status}{converged}
\setval{case/svp/s12l_4a_radical_anion/ris_noH/t}{213}
\setval{case/svp/s12l_4a_radical_anion/ris_noH/tfirst}{17}
\setval{case/svp/s12l_4a_radical_anion/ris_noH/tfock}{195}
\setval{case/svp/s12l_4a_radical_anion/ris_noH/th}{0.1}
\setval{case/svp/s12l_4a_radical_anion/ris_noH/tlast}{5}
\setval{case/svp/s12l_4a_radical_anion/ris_noH/tnonfock}{18}
\setval{case/svp/s30l_01_di/diag/E}{-2292.7936}
\setval{case/svp/s30l_01_di/diag/N}{23}
\setval{case/svp/s30l_01_di/diag/Nn}{16}
\setval{case/svp/s30l_01_di/diag/Nw}{7}
\setval{case/svp/s30l_01_di/diag/dEmin}{0.00}
\setval{case/svp/s30l_01_di/diag/gn}{0.0}
\setval{case/svp/s30l_01_di/diag/gsw}{0.0}
\setval{case/svp/s30l_01_di/diag/nao}{982}
\setval{case/svp/s30l_01_di/diag/status}{converged}
\setval{case/svp/s30l_01_di/diag/t}{54}
\setval{case/svp/s30l_01_di/diag/tfirst}{3}
\setval{case/svp/s30l_01_di/diag/tfock}{53}
\setval{case/svp/s30l_01_di/diag/th}{0.0}
\setval{case/svp/s30l_01_di/diag/tlast}{2}
\setval{case/svp/s30l_01_di/diag/tnonfock}{1}
\setval{case/svp/s30l_01_di/diis/E}{-2292.7936}
\setval{case/svp/s30l_01_di/diis/N}{20}
\setval{case/svp/s30l_01_di/diis/dEmin}{0.00}
\setval{case/svp/s30l_01_di/diis/gn}{0.0}
\setval{case/svp/s30l_01_di/diis/nao}{982}
\setval{case/svp/s30l_01_di/diis/status}{converged}
\setval{case/svp/s30l_01_di/diis/t}{46}
\setval{case/svp/s30l_01_di/diis/tfirst}{3}
\setval{case/svp/s30l_01_di/diis/tfock}{45}
\setval{case/svp/s30l_01_di/diis/th}{0.0}
\setval{case/svp/s30l_01_di/diis/tlast}{1}
\setval{case/svp/s30l_01_di/diis/tnonfock}{1}
\setval{case/svp/s30l_01_di/ris_base/E}{-2292.7936}
\setval{case/svp/s30l_01_di/ris_base/N}{13}
\setval{case/svp/s30l_01_di/ris_base/Nn}{6}
\setval{case/svp/s30l_01_di/ris_base/Nw}{7}
\setval{case/svp/s30l_01_di/ris_base/dEmin}{0.00}
\setval{case/svp/s30l_01_di/ris_base/gn}{0.0}
\setval{case/svp/s30l_01_di/ris_base/gsw}{0.0}
\setval{case/svp/s30l_01_di/ris_base/nao}{982}
\setval{case/svp/s30l_01_di/ris_base/status}{converged}
\setval{case/svp/s30l_01_di/ris_base/t}{39}
\setval{case/svp/s30l_01_di/ris_base/tfirst}{3}
\setval{case/svp/s30l_01_di/ris_base/tfock}{33}
\setval{case/svp/s30l_01_di/ris_base/th}{0.0}
\setval{case/svp/s30l_01_di/ris_base/tlast}{1}
\setval{case/svp/s30l_01_di/ris_base/tnonfock}{6}
\setval{case/svp/s30l_01_di/ris_kt15/E}{-2292.7936}
\setval{case/svp/s30l_01_di/ris_kt15/N}{13}
\setval{case/svp/s30l_01_di/ris_kt15/Nn}{6}
\setval{case/svp/s30l_01_di/ris_kt15/Nw}{7}
\setval{case/svp/s30l_01_di/ris_kt15/dEmin}{0.00}
\setval{case/svp/s30l_01_di/ris_kt15/gn}{0.0}
\setval{case/svp/s30l_01_di/ris_kt15/gsw}{0.0}
\setval{case/svp/s30l_01_di/ris_kt15/nao}{982}
\setval{case/svp/s30l_01_di/ris_kt15/status}{converged}
\setval{case/svp/s30l_01_di/ris_kt15/t}{36}
\setval{case/svp/s30l_01_di/ris_kt15/tfirst}{3}
\setval{case/svp/s30l_01_di/ris_kt15/tfock}{33}
\setval{case/svp/s30l_01_di/ris_kt15/th}{0.0}
\setval{case/svp/s30l_01_di/ris_kt15/tlast}{1}
\setval{case/svp/s30l_01_di/ris_kt15/tnonfock}{3}
\setval{case/svp/s30l_01_di/ris_noH/E}{-2292.7936}
\setval{case/svp/s30l_01_di/ris_noH/N}{14}
\setval{case/svp/s30l_01_di/ris_noH/Nn}{7}
\setval{case/svp/s30l_01_di/ris_noH/Nw}{7}
\setval{case/svp/s30l_01_di/ris_noH/dEmin}{0.00}
\setval{case/svp/s30l_01_di/ris_noH/gn}{0.0}
\setval{case/svp/s30l_01_di/ris_noH/gsw}{0.0}
\setval{case/svp/s30l_01_di/ris_noH/nao}{982}
\setval{case/svp/s30l_01_di/ris_noH/status}{converged}
\setval{case/svp/s30l_01_di/ris_noH/t}{37}
\setval{case/svp/s30l_01_di/ris_noH/tfirst}{3}
\setval{case/svp/s30l_01_di/ris_noH/tfock}{34}
\setval{case/svp/s30l_01_di/ris_noH/th}{0.0}
\setval{case/svp/s30l_01_di/ris_noH/tlast}{1}
\setval{case/svp/s30l_01_di/ris_noH/tnonfock}{3}
\setval{case/svp/s30l_05_di/diag/E}{-3018.5443}
\setval{case/svp/s30l_05_di/diag/N}{28}
\setval{case/svp/s30l_05_di/diag/Nn}{18}
\setval{case/svp/s30l_05_di/diag/Nw}{10}
\setval{case/svp/s30l_05_di/diag/dEmin}{0.00}
\setval{case/svp/s30l_05_di/diag/gn}{0.0}
\setval{case/svp/s30l_05_di/diag/gsw}{0.0}
\setval{case/svp/s30l_05_di/diag/nao}{1121}
\setval{case/svp/s30l_05_di/diag/status}{converged}
\setval{case/svp/s30l_05_di/diag/t}{77}
\setval{case/svp/s30l_05_di/diag/tfirst}{4}
\setval{case/svp/s30l_05_di/diag/tfock}{75}
\setval{case/svp/s30l_05_di/diag/th}{0.0}
\setval{case/svp/s30l_05_di/diag/tlast}{2}
\setval{case/svp/s30l_05_di/diag/tnonfock}{1}
\setval{case/svp/s30l_05_di/diis/E}{-3018.5443}
\setval{case/svp/s30l_05_di/diis/N}{23}
\setval{case/svp/s30l_05_di/diis/dEmin}{0.00}
\setval{case/svp/s30l_05_di/diis/gn}{0.0}
\setval{case/svp/s30l_05_di/diis/nao}{1121}
\setval{case/svp/s30l_05_di/diis/status}{converged}
\setval{case/svp/s30l_05_di/diis/t}{63}
\setval{case/svp/s30l_05_di/diis/tfirst}{4}
\setval{case/svp/s30l_05_di/diis/tfock}{62}
\setval{case/svp/s30l_05_di/diis/th}{0.0}
\setval{case/svp/s30l_05_di/diis/tlast}{1}
\setval{case/svp/s30l_05_di/diis/tnonfock}{1}
\setval{case/svp/s30l_05_di/ris_base/E}{-3018.5443}
\setval{case/svp/s30l_05_di/ris_base/N}{16}
\setval{case/svp/s30l_05_di/ris_base/Nn}{6}
\setval{case/svp/s30l_05_di/ris_base/Nw}{10}
\setval{case/svp/s30l_05_di/ris_base/dEmin}{0.00}
\setval{case/svp/s30l_05_di/ris_base/gn}{0.0}
\setval{case/svp/s30l_05_di/ris_base/gsw}{0.0}
\setval{case/svp/s30l_05_di/ris_base/nao}{1121}
\setval{case/svp/s30l_05_di/ris_base/status}{converged}
\setval{case/svp/s30l_05_di/ris_base/t}{55}
\setval{case/svp/s30l_05_di/ris_base/tfirst}{4}
\setval{case/svp/s30l_05_di/ris_base/tfock}{48}
\setval{case/svp/s30l_05_di/ris_base/th}{0.0}
\setval{case/svp/s30l_05_di/ris_base/tlast}{2}
\setval{case/svp/s30l_05_di/ris_base/tnonfock}{7}
\setval{case/svp/s30l_05_di/ris_kt15/E}{-3018.5443}
\setval{case/svp/s30l_05_di/ris_kt15/N}{16}
\setval{case/svp/s30l_05_di/ris_kt15/Nn}{6}
\setval{case/svp/s30l_05_di/ris_kt15/Nw}{10}
\setval{case/svp/s30l_05_di/ris_kt15/dEmin}{0.00}
\setval{case/svp/s30l_05_di/ris_kt15/gn}{0.0}
\setval{case/svp/s30l_05_di/ris_kt15/gsw}{0.0}
\setval{case/svp/s30l_05_di/ris_kt15/nao}{1121}
\setval{case/svp/s30l_05_di/ris_kt15/status}{converged}
\setval{case/svp/s30l_05_di/ris_kt15/t}{52}
\setval{case/svp/s30l_05_di/ris_kt15/tfirst}{4}
\setval{case/svp/s30l_05_di/ris_kt15/tfock}{48}
\setval{case/svp/s30l_05_di/ris_kt15/th}{0.0}
\setval{case/svp/s30l_05_di/ris_kt15/tlast}{2}
\setval{case/svp/s30l_05_di/ris_kt15/tnonfock}{4}
\setval{case/svp/s30l_05_di/ris_noH/E}{-3018.5443}
\setval{case/svp/s30l_05_di/ris_noH/N}{17}
\setval{case/svp/s30l_05_di/ris_noH/Nn}{7}
\setval{case/svp/s30l_05_di/ris_noH/Nw}{10}
\setval{case/svp/s30l_05_di/ris_noH/dEmin}{0.00}
\setval{case/svp/s30l_05_di/ris_noH/gn}{0.0}
\setval{case/svp/s30l_05_di/ris_noH/gsw}{0.0}
\setval{case/svp/s30l_05_di/ris_noH/nao}{1121}
\setval{case/svp/s30l_05_di/ris_noH/status}{converged}
\setval{case/svp/s30l_05_di/ris_noH/t}{54}
\setval{case/svp/s30l_05_di/ris_noH/tfirst}{4}
\setval{case/svp/s30l_05_di/ris_noH/tfock}{50}
\setval{case/svp/s30l_05_di/ris_noH/th}{0.0}
\setval{case/svp/s30l_05_di/ris_noH/tlast}{2}
\setval{case/svp/s30l_05_di/ris_noH/tnonfock}{4}
\setval{case/svp/s30l_10_di/diag/E}{-4961.5610}
\setval{case/svp/s30l_10_di/diag/N}{26}
\setval{case/svp/s30l_10_di/diag/Nn}{18}
\setval{case/svp/s30l_10_di/diag/Nw}{8}
\setval{case/svp/s30l_10_di/diag/dEmin}{0.00}
\setval{case/svp/s30l_10_di/diag/gn}{0.0}
\setval{case/svp/s30l_10_di/diag/gsw}{0.0}
\setval{case/svp/s30l_10_di/diag/nao}{1960}
\setval{case/svp/s30l_10_di/diag/status}{converged}
\setval{case/svp/s30l_10_di/diag/t}{289}
\setval{case/svp/s30l_10_di/diag/tfirst}{17}
\setval{case/svp/s30l_10_di/diag/tfock}{287}
\setval{case/svp/s30l_10_di/diag/th}{0.1}
\setval{case/svp/s30l_10_di/diag/tlast}{5}
\setval{case/svp/s30l_10_di/diag/tnonfock}{2}
\setval{case/svp/s30l_10_di/diis/E}{-4961.5610}
\setval{case/svp/s30l_10_di/diis/N}{23}
\setval{case/svp/s30l_10_di/diis/dEmin}{0.00}
\setval{case/svp/s30l_10_di/diis/gn}{0.0}
\setval{case/svp/s30l_10_di/diis/nao}{1960}
\setval{case/svp/s30l_10_di/diis/status}{converged}
\setval{case/svp/s30l_10_di/diis/t}{246}
\setval{case/svp/s30l_10_di/diis/tfirst}{17}
\setval{case/svp/s30l_10_di/diis/tfock}{245}
\setval{case/svp/s30l_10_di/diis/th}{0.1}
\setval{case/svp/s30l_10_di/diis/tlast}{5}
\setval{case/svp/s30l_10_di/diis/tnonfock}{2}
\setval{case/svp/s30l_10_di/ris_base/E}{-4961.5610}
\setval{case/svp/s30l_10_di/ris_base/N}{13}
\setval{case/svp/s30l_10_di/ris_base/Nn}{5}
\setval{case/svp/s30l_10_di/ris_base/Nw}{8}
\setval{case/svp/s30l_10_di/ris_base/dEmin}{0.00}
\setval{case/svp/s30l_10_di/ris_base/gn}{0.0}
\setval{case/svp/s30l_10_di/ris_base/gsw}{0.0}
\setval{case/svp/s30l_10_di/ris_base/nao}{1960}
\setval{case/svp/s30l_10_di/ris_base/status}{converged}
\setval{case/svp/s30l_10_di/ris_base/t}{182}
\setval{case/svp/s30l_10_di/ris_base/tfirst}{17}
\setval{case/svp/s30l_10_di/ris_base/tfock}{171}
\setval{case/svp/s30l_10_di/ris_base/th}{0.1}
\setval{case/svp/s30l_10_di/ris_base/tlast}{6}
\setval{case/svp/s30l_10_di/ris_base/tnonfock}{11}
\setval{case/svp/s30l_10_di/ris_kt15/E}{-4961.5610}
\setval{case/svp/s30l_10_di/ris_kt15/N}{13}
\setval{case/svp/s30l_10_di/ris_kt15/Nn}{5}
\setval{case/svp/s30l_10_di/ris_kt15/Nw}{8}
\setval{case/svp/s30l_10_di/ris_kt15/dEmin}{0.00}
\setval{case/svp/s30l_10_di/ris_kt15/gn}{0.0}
\setval{case/svp/s30l_10_di/ris_kt15/gsw}{0.0}
\setval{case/svp/s30l_10_di/ris_kt15/nao}{1960}
\setval{case/svp/s30l_10_di/ris_kt15/status}{converged}
\setval{case/svp/s30l_10_di/ris_kt15/t}{178}
\setval{case/svp/s30l_10_di/ris_kt15/tfirst}{17}
\setval{case/svp/s30l_10_di/ris_kt15/tfock}{170}
\setval{case/svp/s30l_10_di/ris_kt15/th}{0.0}
\setval{case/svp/s30l_10_di/ris_kt15/tlast}{6}
\setval{case/svp/s30l_10_di/ris_kt15/tnonfock}{8}
\setval{case/svp/s30l_10_di/ris_noH/E}{-4961.5610}
\setval{case/svp/s30l_10_di/ris_noH/N}{13}
\setval{case/svp/s30l_10_di/ris_noH/Nn}{5}
\setval{case/svp/s30l_10_di/ris_noH/Nw}{8}
\setval{case/svp/s30l_10_di/ris_noH/dEmin}{0.00}
\setval{case/svp/s30l_10_di/ris_noH/gn}{0.0}
\setval{case/svp/s30l_10_di/ris_noH/gsw}{0.0}
\setval{case/svp/s30l_10_di/ris_noH/nao}{1960}
\setval{case/svp/s30l_10_di/ris_noH/status}{converged}
\setval{case/svp/s30l_10_di/ris_noH/t}{179}
\setval{case/svp/s30l_10_di/ris_noH/tfirst}{17}
\setval{case/svp/s30l_10_di/ris_noH/tfock}{171}
\setval{case/svp/s30l_10_di/ris_noH/th}{0.0}
\setval{case/svp/s30l_10_di/ris_noH/tlast}{6}
\setval{case/svp/s30l_10_di/ris_noH/tnonfock}{8}
\setval{case/svp/s30l_11_di/diag/E}{-8175.1822}
\setval{case/svp/s30l_11_di/diag/N}{26}
\setval{case/svp/s30l_11_di/diag/Nn}{18}
\setval{case/svp/s30l_11_di/diag/Nw}{8}
\setval{case/svp/s30l_11_di/diag/dEmin}{0.00}
\setval{case/svp/s30l_11_di/diag/gn}{0.0}
\setval{case/svp/s30l_11_di/diag/gsw}{0.0}
\setval{case/svp/s30l_11_di/diag/nao}{1820}
\setval{case/svp/s30l_11_di/diag/status}{converged}
\setval{case/svp/s30l_11_di/diag/t}{273}
\setval{case/svp/s30l_11_di/diag/tfirst}{16}
\setval{case/svp/s30l_11_di/diag/tfock}{270}
\setval{case/svp/s30l_11_di/diag/th}{0.1}
\setval{case/svp/s30l_11_di/diag/tlast}{6}
\setval{case/svp/s30l_11_di/diag/tnonfock}{2}
\setval{case/svp/s30l_11_di/diis/E}{-8175.1822}
\setval{case/svp/s30l_11_di/diis/N}{20}
\setval{case/svp/s30l_11_di/diis/dEmin}{0.00}
\setval{case/svp/s30l_11_di/diis/gn}{0.0}
\setval{case/svp/s30l_11_di/diis/nao}{1820}
\setval{case/svp/s30l_11_di/diis/status}{converged}
\setval{case/svp/s30l_11_di/diis/t}{212}
\setval{case/svp/s30l_11_di/diis/tfirst}{16}
\setval{case/svp/s30l_11_di/diis/tfock}{210}
\setval{case/svp/s30l_11_di/diis/th}{0.1}
\setval{case/svp/s30l_11_di/diis/tlast}{5}
\setval{case/svp/s30l_11_di/diis/tnonfock}{1}
\setval{case/svp/s30l_11_di/ris_base/E}{-8175.1822}
\setval{case/svp/s30l_11_di/ris_base/N}{13}
\setval{case/svp/s30l_11_di/ris_base/Nn}{5}
\setval{case/svp/s30l_11_di/ris_base/Nw}{8}
\setval{case/svp/s30l_11_di/ris_base/dEmin}{0.00}
\setval{case/svp/s30l_11_di/ris_base/gn}{0.0}
\setval{case/svp/s30l_11_di/ris_base/gsw}{0.0}
\setval{case/svp/s30l_11_di/ris_base/nao}{1820}
\setval{case/svp/s30l_11_di/ris_base/status}{converged}
\setval{case/svp/s30l_11_di/ris_base/t}{170}
\setval{case/svp/s30l_11_di/ris_base/tfirst}{16}
\setval{case/svp/s30l_11_di/ris_base/tfock}{160}
\setval{case/svp/s30l_11_di/ris_base/th}{0.0}
\setval{case/svp/s30l_11_di/ris_base/tlast}{6}
\setval{case/svp/s30l_11_di/ris_base/tnonfock}{10}
\setval{case/svp/s30l_11_di/ris_kt15/E}{-8175.1822}
\setval{case/svp/s30l_11_di/ris_kt15/N}{13}
\setval{case/svp/s30l_11_di/ris_kt15/Nn}{5}
\setval{case/svp/s30l_11_di/ris_kt15/Nw}{8}
\setval{case/svp/s30l_11_di/ris_kt15/dEmin}{0.00}
\setval{case/svp/s30l_11_di/ris_kt15/gn}{0.0}
\setval{case/svp/s30l_11_di/ris_kt15/gsw}{0.0}
\setval{case/svp/s30l_11_di/ris_kt15/nao}{1820}
\setval{case/svp/s30l_11_di/ris_kt15/status}{converged}
\setval{case/svp/s30l_11_di/ris_kt15/t}{165}
\setval{case/svp/s30l_11_di/ris_kt15/tfirst}{16}
\setval{case/svp/s30l_11_di/ris_kt15/tfock}{158}
\setval{case/svp/s30l_11_di/ris_kt15/th}{0.0}
\setval{case/svp/s30l_11_di/ris_kt15/tlast}{6}
\setval{case/svp/s30l_11_di/ris_kt15/tnonfock}{7}
\setval{case/svp/s30l_11_di/ris_noH/E}{-8175.1822}
\setval{case/svp/s30l_11_di/ris_noH/N}{13}
\setval{case/svp/s30l_11_di/ris_noH/Nn}{5}
\setval{case/svp/s30l_11_di/ris_noH/Nw}{8}
\setval{case/svp/s30l_11_di/ris_noH/dEmin}{0.00}
\setval{case/svp/s30l_11_di/ris_noH/gn}{0.0}
\setval{case/svp/s30l_11_di/ris_noH/gsw}{0.0}
\setval{case/svp/s30l_11_di/ris_noH/nao}{1820}
\setval{case/svp/s30l_11_di/ris_noH/status}{converged}
\setval{case/svp/s30l_11_di/ris_noH/t}{166}
\setval{case/svp/s30l_11_di/ris_noH/tfirst}{16}
\setval{case/svp/s30l_11_di/ris_noH/tfock}{160}
\setval{case/svp/s30l_11_di/ris_noH/th}{0.0}
\setval{case/svp/s30l_11_di/ris_noH/tlast}{6}
\setval{case/svp/s30l_11_di/ris_noH/tnonfock}{6}
\setval{case/svp/s30l_11_di_vertical_cation/diag/E}{-8174.9338}
\setval{case/svp/s30l_11_di_vertical_cation/diag/N}{44}
\setval{case/svp/s30l_11_di_vertical_cation/diag/Nn}{36}
\setval{case/svp/s30l_11_di_vertical_cation/diag/Nw}{8}
\setval{case/svp/s30l_11_di_vertical_cation/diag/dEmin}{0.00}
\setval{case/svp/s30l_11_di_vertical_cation/diag/gn}{0.0}
\setval{case/svp/s30l_11_di_vertical_cation/diag/gsw}{0.0}
\setval{case/svp/s30l_11_di_vertical_cation/diag/nao}{1820}
\setval{case/svp/s30l_11_di_vertical_cation/diag/status}{converged}
\setval{case/svp/s30l_11_di_vertical_cation/diag/t}{552}
\setval{case/svp/s30l_11_di_vertical_cation/diag/tfirst}{19}
\setval{case/svp/s30l_11_di_vertical_cation/diag/tfock}{545}
\setval{case/svp/s30l_11_di_vertical_cation/diag/th}{0.2}
\setval{case/svp/s30l_11_di_vertical_cation/diag/tlast}{6}
\setval{case/svp/s30l_11_di_vertical_cation/diag/tnonfock}{7}
\setval{case/svp/s30l_11_di_vertical_cation/diis/E}{-8174.9338}
\setval{case/svp/s30l_11_di_vertical_cation/diis/N}{43}
\setval{case/svp/s30l_11_di_vertical_cation/diis/dEmin}{0.00}
\setval{case/svp/s30l_11_di_vertical_cation/diis/gn}{0.0}
\setval{case/svp/s30l_11_di_vertical_cation/diis/nao}{1820}
\setval{case/svp/s30l_11_di_vertical_cation/diis/status}{converged}
\setval{case/svp/s30l_11_di_vertical_cation/diis/t}{535}
\setval{case/svp/s30l_11_di_vertical_cation/diis/tfirst}{19}
\setval{case/svp/s30l_11_di_vertical_cation/diis/tfock}{530}
\setval{case/svp/s30l_11_di_vertical_cation/diis/th}{0.1}
\setval{case/svp/s30l_11_di_vertical_cation/diis/tlast}{7}
\setval{case/svp/s30l_11_di_vertical_cation/diis/tnonfock}{5}
\setval{case/svp/s30l_11_di_vertical_cation/ris_base/E}{-8174.9338}
\setval{case/svp/s30l_11_di_vertical_cation/ris_base/N}{20}
\setval{case/svp/s30l_11_di_vertical_cation/ris_base/Nn}{12}
\setval{case/svp/s30l_11_di_vertical_cation/ris_base/Nw}{8}
\setval{case/svp/s30l_11_di_vertical_cation/ris_base/dEmin}{0.00}
\setval{case/svp/s30l_11_di_vertical_cation/ris_base/gn}{0.0}
\setval{case/svp/s30l_11_di_vertical_cation/ris_base/gsw}{0.0}
\setval{case/svp/s30l_11_di_vertical_cation/ris_base/nao}{1820}
\setval{case/svp/s30l_11_di_vertical_cation/ris_base/status}{converged}
\setval{case/svp/s30l_11_di_vertical_cation/ris_base/t}{326}
\setval{case/svp/s30l_11_di_vertical_cation/ris_base/tfirst}{19}
\setval{case/svp/s30l_11_di_vertical_cation/ris_base/tfock}{282}
\setval{case/svp/s30l_11_di_vertical_cation/ris_base/th}{0.1}
\setval{case/svp/s30l_11_di_vertical_cation/ris_base/tlast}{7}
\setval{case/svp/s30l_11_di_vertical_cation/ris_base/tnonfock}{44}
\setval{case/svp/s30l_11_di_vertical_cation/ris_kt15/E}{-8174.9338}
\setval{case/svp/s30l_11_di_vertical_cation/ris_kt15/N}{20}
\setval{case/svp/s30l_11_di_vertical_cation/ris_kt15/Nn}{12}
\setval{case/svp/s30l_11_di_vertical_cation/ris_kt15/Nw}{8}
\setval{case/svp/s30l_11_di_vertical_cation/ris_kt15/dEmin}{0.00}
\setval{case/svp/s30l_11_di_vertical_cation/ris_kt15/gn}{0.0}
\setval{case/svp/s30l_11_di_vertical_cation/ris_kt15/gsw}{0.0}
\setval{case/svp/s30l_11_di_vertical_cation/ris_kt15/nao}{1820}
\setval{case/svp/s30l_11_di_vertical_cation/ris_kt15/status}{converged}
\setval{case/svp/s30l_11_di_vertical_cation/ris_kt15/t}{310}
\setval{case/svp/s30l_11_di_vertical_cation/ris_kt15/tfirst}{19}
\setval{case/svp/s30l_11_di_vertical_cation/ris_kt15/tfock}{282}
\setval{case/svp/s30l_11_di_vertical_cation/ris_kt15/th}{0.1}
\setval{case/svp/s30l_11_di_vertical_cation/ris_kt15/tlast}{7}
\setval{case/svp/s30l_11_di_vertical_cation/ris_kt15/tnonfock}{28}
\setval{case/svp/s30l_11_di_vertical_cation/ris_noH/E}{-8174.9338}
\setval{case/svp/s30l_11_di_vertical_cation/ris_noH/N}{20}
\setval{case/svp/s30l_11_di_vertical_cation/ris_noH/Nn}{12}
\setval{case/svp/s30l_11_di_vertical_cation/ris_noH/Nw}{8}
\setval{case/svp/s30l_11_di_vertical_cation/ris_noH/dEmin}{0.00}
\setval{case/svp/s30l_11_di_vertical_cation/ris_noH/gn}{0.0}
\setval{case/svp/s30l_11_di_vertical_cation/ris_noH/gsw}{0.0}
\setval{case/svp/s30l_11_di_vertical_cation/ris_noH/nao}{1820}
\setval{case/svp/s30l_11_di_vertical_cation/ris_noH/status}{converged}
\setval{case/svp/s30l_11_di_vertical_cation/ris_noH/t}{311}
\setval{case/svp/s30l_11_di_vertical_cation/ris_noH/tfirst}{19}
\setval{case/svp/s30l_11_di_vertical_cation/ris_noH/tfock}{283}
\setval{case/svp/s30l_11_di_vertical_cation/ris_noH/th}{0.1}
\setval{case/svp/s30l_11_di_vertical_cation/ris_noH/tlast}{7}
\setval{case/svp/s30l_11_di_vertical_cation/ris_noH/tnonfock}{28}
\setval{case/svp/s30l_12_di/diag/E}{-8555.6270}
\setval{case/svp/s30l_12_di/diag/N}{28}
\setval{case/svp/s30l_12_di/diag/Nn}{20}
\setval{case/svp/s30l_12_di/diag/Nw}{8}
\setval{case/svp/s30l_12_di/diag/dEmin}{0.00}
\setval{case/svp/s30l_12_di/diag/gn}{0.0}
\setval{case/svp/s30l_12_di/diag/gsw}{0.0}
\setval{case/svp/s30l_12_di/diag/nao}{1960}
\setval{case/svp/s30l_12_di/diag/status}{converged}
\setval{case/svp/s30l_12_di/diag/t}{335}
\setval{case/svp/s30l_12_di/diag/tfirst}{18}
\setval{case/svp/s30l_12_di/diag/tfock}{333}
\setval{case/svp/s30l_12_di/diag/th}{0.1}
\setval{case/svp/s30l_12_di/diag/tlast}{6}
\setval{case/svp/s30l_12_di/diag/tnonfock}{3}
\setval{case/svp/s30l_12_di/diis/E}{-8555.6270}
\setval{case/svp/s30l_12_di/diis/N}{22}
\setval{case/svp/s30l_12_di/diis/dEmin}{0.00}
\setval{case/svp/s30l_12_di/diis/gn}{0.0}
\setval{case/svp/s30l_12_di/diis/nao}{1960}
\setval{case/svp/s30l_12_di/diis/status}{converged}
\setval{case/svp/s30l_12_di/diis/t}{265}
\setval{case/svp/s30l_12_di/diis/tfirst}{19}
\setval{case/svp/s30l_12_di/diis/tfock}{264}
\setval{case/svp/s30l_12_di/diis/th}{0.1}
\setval{case/svp/s30l_12_di/diis/tlast}{6}
\setval{case/svp/s30l_12_di/diis/tnonfock}{1}
\setval{case/svp/s30l_12_di/ris_base/E}{-8555.6270}
\setval{case/svp/s30l_12_di/ris_base/N}{13}
\setval{case/svp/s30l_12_di/ris_base/Nn}{5}
\setval{case/svp/s30l_12_di/ris_base/Nw}{8}
\setval{case/svp/s30l_12_di/ris_base/dEmin}{0.00}
\setval{case/svp/s30l_12_di/ris_base/gn}{0.0}
\setval{case/svp/s30l_12_di/ris_base/gsw}{0.0}
\setval{case/svp/s30l_12_di/ris_base/nao}{1960}
\setval{case/svp/s30l_12_di/ris_base/status}{converged}
\setval{case/svp/s30l_12_di/ris_base/t}{199}
\setval{case/svp/s30l_12_di/ris_base/tfirst}{18}
\setval{case/svp/s30l_12_di/ris_base/tfock}{188}
\setval{case/svp/s30l_12_di/ris_base/th}{0.1}
\setval{case/svp/s30l_12_di/ris_base/tlast}{7}
\setval{case/svp/s30l_12_di/ris_base/tnonfock}{11}
\setval{case/svp/s30l_12_di/ris_kt15/E}{-8555.6270}
\setval{case/svp/s30l_12_di/ris_kt15/N}{13}
\setval{case/svp/s30l_12_di/ris_kt15/Nn}{5}
\setval{case/svp/s30l_12_di/ris_kt15/Nw}{8}
\setval{case/svp/s30l_12_di/ris_kt15/dEmin}{0.00}
\setval{case/svp/s30l_12_di/ris_kt15/gn}{0.0}
\setval{case/svp/s30l_12_di/ris_kt15/gsw}{0.0}
\setval{case/svp/s30l_12_di/ris_kt15/nao}{1960}
\setval{case/svp/s30l_12_di/ris_kt15/status}{converged}
\setval{case/svp/s30l_12_di/ris_kt15/t}{195}
\setval{case/svp/s30l_12_di/ris_kt15/tfirst}{18}
\setval{case/svp/s30l_12_di/ris_kt15/tfock}{188}
\setval{case/svp/s30l_12_di/ris_kt15/th}{0.1}
\setval{case/svp/s30l_12_di/ris_kt15/tlast}{7}
\setval{case/svp/s30l_12_di/ris_kt15/tnonfock}{7}
\setval{case/svp/s30l_12_di/ris_noH/E}{-8555.6270}
\setval{case/svp/s30l_12_di/ris_noH/N}{13}
\setval{case/svp/s30l_12_di/ris_noH/Nn}{5}
\setval{case/svp/s30l_12_di/ris_noH/Nw}{8}
\setval{case/svp/s30l_12_di/ris_noH/dEmin}{0.00}
\setval{case/svp/s30l_12_di/ris_noH/gn}{0.0}
\setval{case/svp/s30l_12_di/ris_noH/gsw}{0.0}
\setval{case/svp/s30l_12_di/ris_noH/nao}{1960}
\setval{case/svp/s30l_12_di/ris_noH/status}{converged}
\setval{case/svp/s30l_12_di/ris_noH/t}{195}
\setval{case/svp/s30l_12_di/ris_noH/tfirst}{18}
\setval{case/svp/s30l_12_di/ris_noH/tfock}{188}
\setval{case/svp/s30l_12_di/ris_noH/th}{0.1}
\setval{case/svp/s30l_12_di/ris_noH/tlast}{7}
\setval{case/svp/s30l_12_di/ris_noH/tnonfock}{8}
\setval{case/svp/s30l_25_di/diag/E}{-3220.2997}
\setval{case/svp/s30l_25_di/diag/N}{21}
\setval{case/svp/s30l_25_di/diag/Nn}{14}
\setval{case/svp/s30l_25_di/diag/Nw}{7}
\setval{case/svp/s30l_25_di/diag/dEmin}{0.00}
\setval{case/svp/s30l_25_di/diag/gn}{0.0}
\setval{case/svp/s30l_25_di/diag/gsw}{0.0}
\setval{case/svp/s30l_25_di/diag/nao}{1448}
\setval{case/svp/s30l_25_di/diag/status}{converged}
\setval{case/svp/s30l_25_di/diag/t}{78}
\setval{case/svp/s30l_25_di/diag/tfirst}{5}
\setval{case/svp/s30l_25_di/diag/tfock}{76}
\setval{case/svp/s30l_25_di/diag/th}{0.0}
\setval{case/svp/s30l_25_di/diag/tlast}{2}
\setval{case/svp/s30l_25_di/diag/tnonfock}{1}
\setval{case/svp/s30l_25_di/diis/E}{-3220.2997}
\setval{case/svp/s30l_25_di/diis/N}{18}
\setval{case/svp/s30l_25_di/diis/dEmin}{0.00}
\setval{case/svp/s30l_25_di/diis/gn}{0.0}
\setval{case/svp/s30l_25_di/diis/nao}{1448}
\setval{case/svp/s30l_25_di/diis/status}{converged}
\setval{case/svp/s30l_25_di/diis/t}{65}
\setval{case/svp/s30l_25_di/diis/tfirst}{5}
\setval{case/svp/s30l_25_di/diis/tfock}{64}
\setval{case/svp/s30l_25_di/diis/th}{0.0}
\setval{case/svp/s30l_25_di/diis/tlast}{2}
\setval{case/svp/s30l_25_di/diis/tnonfock}{1}
\setval{case/svp/s30l_25_di/ris_base/E}{-3220.2997}
\setval{case/svp/s30l_25_di/ris_base/N}{14}
\setval{case/svp/s30l_25_di/ris_base/Nn}{7}
\setval{case/svp/s30l_25_di/ris_base/Nw}{7}
\setval{case/svp/s30l_25_di/ris_base/dEmin}{0.00}
\setval{case/svp/s30l_25_di/ris_base/gn}{0.0}
\setval{case/svp/s30l_25_di/ris_base/gsw}{0.0}
\setval{case/svp/s30l_25_di/ris_base/nao}{1448}
\setval{case/svp/s30l_25_di/ris_base/status}{converged}
\setval{case/svp/s30l_25_di/ris_base/t}{63}
\setval{case/svp/s30l_25_di/ris_base/tfirst}{5}
\setval{case/svp/s30l_25_di/ris_base/tfock}{53}
\setval{case/svp/s30l_25_di/ris_base/th}{0.0}
\setval{case/svp/s30l_25_di/ris_base/tlast}{2}
\setval{case/svp/s30l_25_di/ris_base/tnonfock}{10}
\setval{case/svp/s30l_25_di/ris_kt15/E}{-3220.2997}
\setval{case/svp/s30l_25_di/ris_kt15/N}{13}
\setval{case/svp/s30l_25_di/ris_kt15/Nn}{6}
\setval{case/svp/s30l_25_di/ris_kt15/Nw}{7}
\setval{case/svp/s30l_25_di/ris_kt15/dEmin}{0.00}
\setval{case/svp/s30l_25_di/ris_kt15/gn}{0.0}
\setval{case/svp/s30l_25_di/ris_kt15/gsw}{0.0}
\setval{case/svp/s30l_25_di/ris_kt15/nao}{1448}
\setval{case/svp/s30l_25_di/ris_kt15/status}{converged}
\setval{case/svp/s30l_25_di/ris_kt15/t}{57}
\setval{case/svp/s30l_25_di/ris_kt15/tfirst}{5}
\setval{case/svp/s30l_25_di/ris_kt15/tfock}{52}
\setval{case/svp/s30l_25_di/ris_kt15/th}{0.0}
\setval{case/svp/s30l_25_di/ris_kt15/tlast}{2}
\setval{case/svp/s30l_25_di/ris_kt15/tnonfock}{6}
\setval{case/svp/s30l_25_di/ris_noH/E}{-3220.2997}
\setval{case/svp/s30l_25_di/ris_noH/N}{14}
\setval{case/svp/s30l_25_di/ris_noH/Nn}{7}
\setval{case/svp/s30l_25_di/ris_noH/Nw}{7}
\setval{case/svp/s30l_25_di/ris_noH/dEmin}{0.00}
\setval{case/svp/s30l_25_di/ris_noH/gn}{0.0}
\setval{case/svp/s30l_25_di/ris_noH/gsw}{0.0}
\setval{case/svp/s30l_25_di/ris_noH/nao}{1448}
\setval{case/svp/s30l_25_di/ris_noH/status}{converged}
\setval{case/svp/s30l_25_di/ris_noH/t}{59}
\setval{case/svp/s30l_25_di/ris_noH/tfirst}{5}
\setval{case/svp/s30l_25_di/ris_noH/tfock}{53}
\setval{case/svp/s30l_25_di/ris_noH/th}{0.0}
\setval{case/svp/s30l_25_di/ris_noH/tlast}{2}
\setval{case/svp/s30l_25_di/ris_noH/tnonfock}{5}
\setval{case/svp/user_identified6/diag/E}{-3753.4785}
\setval{case/svp/user_identified6/diag/N}{23}
\setval{case/svp/user_identified6/diag/Nn}{16}
\setval{case/svp/user_identified6/diag/Nw}{7}
\setval{case/svp/user_identified6/diag/dEmin}{0.00}
\setval{case/svp/user_identified6/diag/gn}{0.0}
\setval{case/svp/user_identified6/diag/gsw}{0.0}
\setval{case/svp/user_identified6/diag/nao}{1723}
\setval{case/svp/user_identified6/diag/status}{converged}
\setval{case/svp/user_identified6/diag/t}{117}
\setval{case/svp/user_identified6/diag/tfirst}{8}
\setval{case/svp/user_identified6/diag/tfock}{115}
\setval{case/svp/user_identified6/diag/th}{0.0}
\setval{case/svp/user_identified6/diag/tlast}{3}
\setval{case/svp/user_identified6/diag/tnonfock}{2}
\setval{case/svp/user_identified6/diis/E}{-3753.4785}
\setval{case/svp/user_identified6/diis/N}{19}
\setval{case/svp/user_identified6/diis/dEmin}{0.00}
\setval{case/svp/user_identified6/diis/gn}{0.0}
\setval{case/svp/user_identified6/diis/nao}{1723}
\setval{case/svp/user_identified6/diis/status}{converged}
\setval{case/svp/user_identified6/diis/t}{95}
\setval{case/svp/user_identified6/diis/tfirst}{7}
\setval{case/svp/user_identified6/diis/tfock}{94}
\setval{case/svp/user_identified6/diis/th}{0.0}
\setval{case/svp/user_identified6/diis/tlast}{2}
\setval{case/svp/user_identified6/diis/tnonfock}{1}
\setval{case/svp/user_identified6/ris_base/E}{-3753.4785}
\setval{case/svp/user_identified6/ris_base/N}{13}
\setval{case/svp/user_identified6/ris_base/Nn}{6}
\setval{case/svp/user_identified6/ris_base/Nw}{7}
\setval{case/svp/user_identified6/ris_base/dEmin}{0.00}
\setval{case/svp/user_identified6/ris_base/gn}{0.0}
\setval{case/svp/user_identified6/ris_base/gsw}{0.0}
\setval{case/svp/user_identified6/ris_base/nao}{1723}
\setval{case/svp/user_identified6/ris_base/status}{converged}
\setval{case/svp/user_identified6/ris_base/t}{84}
\setval{case/svp/user_identified6/ris_base/tfirst}{8}
\setval{case/svp/user_identified6/ris_base/tfock}{73}
\setval{case/svp/user_identified6/ris_base/th}{0.0}
\setval{case/svp/user_identified6/ris_base/tlast}{3}
\setval{case/svp/user_identified6/ris_base/tnonfock}{11}
\setval{case/svp/user_identified6/ris_kt15/E}{-3753.4785}
\setval{case/svp/user_identified6/ris_kt15/N}{12}
\setval{case/svp/user_identified6/ris_kt15/Nn}{5}
\setval{case/svp/user_identified6/ris_kt15/Nw}{7}
\setval{case/svp/user_identified6/ris_kt15/dEmin}{0.00}
\setval{case/svp/user_identified6/ris_kt15/gn}{0.0}
\setval{case/svp/user_identified6/ris_kt15/gsw}{0.0}
\setval{case/svp/user_identified6/ris_kt15/nao}{1723}
\setval{case/svp/user_identified6/ris_kt15/status}{converged}
\setval{case/svp/user_identified6/ris_kt15/t}{76}
\setval{case/svp/user_identified6/ris_kt15/tfirst}{8}
\setval{case/svp/user_identified6/ris_kt15/tfock}{70}
\setval{case/svp/user_identified6/ris_kt15/th}{0.0}
\setval{case/svp/user_identified6/ris_kt15/tlast}{3}
\setval{case/svp/user_identified6/ris_kt15/tnonfock}{6}
\setval{case/svp/user_identified6/ris_noH/E}{-3753.4785}
\setval{case/svp/user_identified6/ris_noH/N}{15}
\setval{case/svp/user_identified6/ris_noH/Nn}{8}
\setval{case/svp/user_identified6/ris_noH/Nw}{7}
\setval{case/svp/user_identified6/ris_noH/dEmin}{0.00}
\setval{case/svp/user_identified6/ris_noH/gn}{0.0}
\setval{case/svp/user_identified6/ris_noH/gsw}{0.0}
\setval{case/svp/user_identified6/ris_noH/nao}{1723}
\setval{case/svp/user_identified6/ris_noH/status}{converged}
\setval{case/svp/user_identified6/ris_noH/t}{88}
\setval{case/svp/user_identified6/ris_noH/tfirst}{7}
\setval{case/svp/user_identified6/ris_noH/tfock}{81}
\setval{case/svp/user_identified6/ris_noH/th}{0.0}
\setval{case/svp/user_identified6/ris_noH/tlast}{3}
\setval{case/svp/user_identified6/ris_noH/tnonfock}{8}
\setval{case/svpscan/cod_1548878_fe2_sco_hs/diis/E}{-5128.1557}
\setval{case/svpscan/cod_1548878_fe2_sco_hs/diis/N}{144}
\setval{case/svpscan/cod_1548878_fe2_sco_hs/diis/gn}{0.0}
\setval{case/svpscan/cod_1548878_fe2_sco_hs/diis/nao}{1283}
\setval{case/svpscan/cod_1548878_fe2_sco_hs/diis/status}{converged}
\setval{case/svpscan/cod_1548878_fe2_sco_hs/diis/t}{1075}
\setval{case/svpscan/cod_1548878_fe2_sco_hs/diis/tfirst}{9}
\setval{case/svpscan/cod_1548878_fe2_sco_hs/diis/tfock}{1066}
\setval{case/svpscan/cod_1548878_fe2_sco_hs/diis/th}{0.3}
\setval{case/svpscan/cod_1548878_fe2_sco_hs/diis/tlast}{5}
\setval{case/svpscan/cod_1548878_fe2_sco_hs/diis/tnonfock}{10}
\setval{case/svpscan/cod_1548878_fe2_sco_hs/kt0/E}{-5128.1557}
\setval{case/svpscan/cod_1548878_fe2_sco_hs/kt0/N}{60}
\setval{case/svpscan/cod_1548878_fe2_sco_hs/kt0/Nn}{20}
\setval{case/svpscan/cod_1548878_fe2_sco_hs/kt0/Nw}{40}
\setval{case/svpscan/cod_1548878_fe2_sco_hs/kt0/gn}{0.0}
\setval{case/svpscan/cod_1548878_fe2_sco_hs/kt0/gsw}{0.0}
\setval{case/svpscan/cod_1548878_fe2_sco_hs/kt0/nao}{1283}
\setval{case/svpscan/cod_1548878_fe2_sco_hs/kt0/status}{converged}
\setval{case/svpscan/cod_1548878_fe2_sco_hs/kt0/t}{480}
\setval{case/svpscan/cod_1548878_fe2_sco_hs/kt0/tfirst}{8}
\setval{case/svpscan/cod_1548878_fe2_sco_hs/kt0/tfock}{438}
\setval{case/svpscan/cod_1548878_fe2_sco_hs/kt0/th}{0.1}
\setval{case/svpscan/cod_1548878_fe2_sco_hs/kt0/tlast}{5}
\setval{case/svpscan/cod_1548878_fe2_sco_hs/kt0/tnonfock}{41}
\setval{case/svpscan/cod_1548878_fe2_sco_hs/kt10/E}{-5128.1557}
\setval{case/svpscan/cod_1548878_fe2_sco_hs/kt10/N}{60}
\setval{case/svpscan/cod_1548878_fe2_sco_hs/kt10/Nn}{20}
\setval{case/svpscan/cod_1548878_fe2_sco_hs/kt10/Nw}{40}
\setval{case/svpscan/cod_1548878_fe2_sco_hs/kt10/gn}{0.0}
\setval{case/svpscan/cod_1548878_fe2_sco_hs/kt10/gsw}{0.0}
\setval{case/svpscan/cod_1548878_fe2_sco_hs/kt10/nao}{1283}
\setval{case/svpscan/cod_1548878_fe2_sco_hs/kt10/status}{converged}
\setval{case/svpscan/cod_1548878_fe2_sco_hs/kt10/t}{472}
\setval{case/svpscan/cod_1548878_fe2_sco_hs/kt10/tfirst}{8}
\setval{case/svpscan/cod_1548878_fe2_sco_hs/kt10/tfock}{446}
\setval{case/svpscan/cod_1548878_fe2_sco_hs/kt10/th}{0.1}
\setval{case/svpscan/cod_1548878_fe2_sco_hs/kt10/tlast}{6}
\setval{case/svpscan/cod_1548878_fe2_sco_hs/kt10/tnonfock}{26}
\setval{case/svpscan/cod_1548878_fe2_sco_hs/kt20/E}{-5128.1557}
\setval{case/svpscan/cod_1548878_fe2_sco_hs/kt20/N}{64}
\setval{case/svpscan/cod_1548878_fe2_sco_hs/kt20/Nn}{19}
\setval{case/svpscan/cod_1548878_fe2_sco_hs/kt20/Nw}{45}
\setval{case/svpscan/cod_1548878_fe2_sco_hs/kt20/gn}{0.0}
\setval{case/svpscan/cod_1548878_fe2_sco_hs/kt20/gsw}{0.0}
\setval{case/svpscan/cod_1548878_fe2_sco_hs/kt20/nao}{1283}
\setval{case/svpscan/cod_1548878_fe2_sco_hs/kt20/status}{converged}
\setval{case/svpscan/cod_1548878_fe2_sco_hs/kt20/t}{501}
\setval{case/svpscan/cod_1548878_fe2_sco_hs/kt20/tfirst}{8}
\setval{case/svpscan/cod_1548878_fe2_sco_hs/kt20/tfock}{474}
\setval{case/svpscan/cod_1548878_fe2_sco_hs/kt20/th}{0.1}
\setval{case/svpscan/cod_1548878_fe2_sco_hs/kt20/tlast}{5}
\setval{case/svpscan/cod_1548878_fe2_sco_hs/kt20/tnonfock}{27}
\setval{case/svpscan/cod_1548878_fe2_sco_hs/kt30/E}{-5128.1557}
\setval{case/svpscan/cod_1548878_fe2_sco_hs/kt30/N}{119}
\setval{case/svpscan/cod_1548878_fe2_sco_hs/kt30/Nn}{63}
\setval{case/svpscan/cod_1548878_fe2_sco_hs/kt30/Nw}{56}
\setval{case/svpscan/cod_1548878_fe2_sco_hs/kt30/gn}{0.0}
\setval{case/svpscan/cod_1548878_fe2_sco_hs/kt30/gsw}{0.0}
\setval{case/svpscan/cod_1548878_fe2_sco_hs/kt30/nao}{1283}
\setval{case/svpscan/cod_1548878_fe2_sco_hs/kt30/status}{converged}
\setval{case/svpscan/cod_1548878_fe2_sco_hs/kt30/t}{980}
\setval{case/svpscan/cod_1548878_fe2_sco_hs/kt30/tfirst}{7}
\setval{case/svpscan/cod_1548878_fe2_sco_hs/kt30/tfock}{899}
\setval{case/svpscan/cod_1548878_fe2_sco_hs/kt30/th}{0.3}
\setval{case/svpscan/cod_1548878_fe2_sco_hs/kt30/tlast}{6}
\setval{case/svpscan/cod_1548878_fe2_sco_hs/kt30/tnonfock}{81}
\setval{case/svpscan/cod_1548878_fe2_sco_hs/kt40/E}{-5128.1557}
\setval{case/svpscan/cod_1548878_fe2_sco_hs/kt40/N}{63}
\setval{case/svpscan/cod_1548878_fe2_sco_hs/kt40/Nn}{20}
\setval{case/svpscan/cod_1548878_fe2_sco_hs/kt40/Nw}{43}
\setval{case/svpscan/cod_1548878_fe2_sco_hs/kt40/gn}{0.0}
\setval{case/svpscan/cod_1548878_fe2_sco_hs/kt40/gsw}{0.0}
\setval{case/svpscan/cod_1548878_fe2_sco_hs/kt40/nao}{1283}
\setval{case/svpscan/cod_1548878_fe2_sco_hs/kt40/status}{converged}
\setval{case/svpscan/cod_1548878_fe2_sco_hs/kt40/t}{502}
\setval{case/svpscan/cod_1548878_fe2_sco_hs/kt40/tfirst}{8}
\setval{case/svpscan/cod_1548878_fe2_sco_hs/kt40/tfock}{475}
\setval{case/svpscan/cod_1548878_fe2_sco_hs/kt40/th}{0.1}
\setval{case/svpscan/cod_1548878_fe2_sco_hs/kt40/tlast}{6}
\setval{case/svpscan/cod_1548878_fe2_sco_hs/kt40/tnonfock}{27}
\setval{case/svpscan/cod_1548878_fe2_sco_hs/kt8/E}{-5128.1557}
\setval{case/svpscan/cod_1548878_fe2_sco_hs/kt8/N}{66}
\setval{case/svpscan/cod_1548878_fe2_sco_hs/kt8/Nn}{31}
\setval{case/svpscan/cod_1548878_fe2_sco_hs/kt8/Nw}{35}
\setval{case/svpscan/cod_1548878_fe2_sco_hs/kt8/gn}{0.0}
\setval{case/svpscan/cod_1548878_fe2_sco_hs/kt8/gsw}{0.0}
\setval{case/svpscan/cod_1548878_fe2_sco_hs/kt8/nao}{1283}
\setval{case/svpscan/cod_1548878_fe2_sco_hs/kt8/status}{converged}
\setval{case/svpscan/cod_1548878_fe2_sco_hs/kt8/t}{533}
\setval{case/svpscan/cod_1548878_fe2_sco_hs/kt8/tfirst}{8}
\setval{case/svpscan/cod_1548878_fe2_sco_hs/kt8/tfock}{492}
\setval{case/svpscan/cod_1548878_fe2_sco_hs/kt8/th}{0.1}
\setval{case/svpscan/cod_1548878_fe2_sco_hs/kt8/tlast}{6}
\setval{case/svpscan/cod_1548878_fe2_sco_hs/kt8/tnonfock}{42}
\setval{case/svpscan/cod_1548878_fe2_sco_hs/kt80/E}{-5128.1557}
\setval{case/svpscan/cod_1548878_fe2_sco_hs/kt80/N}{58}
\setval{case/svpscan/cod_1548878_fe2_sco_hs/kt80/Nn}{20}
\setval{case/svpscan/cod_1548878_fe2_sco_hs/kt80/Nw}{38}
\setval{case/svpscan/cod_1548878_fe2_sco_hs/kt80/gn}{0.0}
\setval{case/svpscan/cod_1548878_fe2_sco_hs/kt80/gsw}{0.0}
\setval{case/svpscan/cod_1548878_fe2_sco_hs/kt80/nao}{1283}
\setval{case/svpscan/cod_1548878_fe2_sco_hs/kt80/status}{converged}
\setval{case/svpscan/cod_1548878_fe2_sco_hs/kt80/t}{458}
\setval{case/svpscan/cod_1548878_fe2_sco_hs/kt80/tfirst}{8}
\setval{case/svpscan/cod_1548878_fe2_sco_hs/kt80/tfock}{429}
\setval{case/svpscan/cod_1548878_fe2_sco_hs/kt80/th}{0.1}
\setval{case/svpscan/cod_1548878_fe2_sco_hs/kt80/tlast}{5}
\setval{case/svpscan/cod_1548878_fe2_sco_hs/kt80/tnonfock}{29}
\setval{case/svpscan/cod_4085941_fe2_nhc_hs/diis/E}{-3270.8272}
\setval{case/svpscan/cod_4085941_fe2_nhc_hs/diis/N}{165}
\setval{case/svpscan/cod_4085941_fe2_nhc_hs/diis/gn}{0.0}
\setval{case/svpscan/cod_4085941_fe2_nhc_hs/diis/nao}{1087}
\setval{case/svpscan/cod_4085941_fe2_nhc_hs/diis/status}{converged}
\setval{case/svpscan/cod_4085941_fe2_nhc_hs/diis/t}{1325}
\setval{case/svpscan/cod_4085941_fe2_nhc_hs/diis/tfirst}{9}
\setval{case/svpscan/cod_4085941_fe2_nhc_hs/diis/tfock}{1317}
\setval{case/svpscan/cod_4085941_fe2_nhc_hs/diis/th}{0.4}
\setval{case/svpscan/cod_4085941_fe2_nhc_hs/diis/tlast}{6}
\setval{case/svpscan/cod_4085941_fe2_nhc_hs/diis/tnonfock}{8}
\setval{case/svpscan/cod_4085941_fe2_nhc_hs/kt0/E}{-3270.8272}
\setval{case/svpscan/cod_4085941_fe2_nhc_hs/kt0/N}{70}
\setval{case/svpscan/cod_4085941_fe2_nhc_hs/kt0/Nn}{29}
\setval{case/svpscan/cod_4085941_fe2_nhc_hs/kt0/Nw}{41}
\setval{case/svpscan/cod_4085941_fe2_nhc_hs/kt0/gn}{0.0}
\setval{case/svpscan/cod_4085941_fe2_nhc_hs/kt0/gsw}{0.0}
\setval{case/svpscan/cod_4085941_fe2_nhc_hs/kt0/nao}{1087}
\setval{case/svpscan/cod_4085941_fe2_nhc_hs/kt0/status}{converged}
\setval{case/svpscan/cod_4085941_fe2_nhc_hs/kt0/t}{645}
\setval{case/svpscan/cod_4085941_fe2_nhc_hs/kt0/tfirst}{9}
\setval{case/svpscan/cod_4085941_fe2_nhc_hs/kt0/tfock}{609}
\setval{case/svpscan/cod_4085941_fe2_nhc_hs/kt0/th}{0.2}
\setval{case/svpscan/cod_4085941_fe2_nhc_hs/kt0/tlast}{6}
\setval{case/svpscan/cod_4085941_fe2_nhc_hs/kt0/tnonfock}{37}
\setval{case/svpscan/cod_4085941_fe2_nhc_hs/kt10/E}{-3270.8272}
\setval{case/svpscan/cod_4085941_fe2_nhc_hs/kt10/N}{70}
\setval{case/svpscan/cod_4085941_fe2_nhc_hs/kt10/Nn}{29}
\setval{case/svpscan/cod_4085941_fe2_nhc_hs/kt10/Nw}{41}
\setval{case/svpscan/cod_4085941_fe2_nhc_hs/kt10/gn}{0.0}
\setval{case/svpscan/cod_4085941_fe2_nhc_hs/kt10/gsw}{0.0}
\setval{case/svpscan/cod_4085941_fe2_nhc_hs/kt10/nao}{1087}
\setval{case/svpscan/cod_4085941_fe2_nhc_hs/kt10/status}{converged}
\setval{case/svpscan/cod_4085941_fe2_nhc_hs/kt10/t}{636}
\setval{case/svpscan/cod_4085941_fe2_nhc_hs/kt10/tfirst}{10}
\setval{case/svpscan/cod_4085941_fe2_nhc_hs/kt10/tfock}{607}
\setval{case/svpscan/cod_4085941_fe2_nhc_hs/kt10/th}{0.2}
\setval{case/svpscan/cod_4085941_fe2_nhc_hs/kt10/tlast}{6}
\setval{case/svpscan/cod_4085941_fe2_nhc_hs/kt10/tnonfock}{30}
\setval{case/svpscan/cod_4085941_fe2_nhc_hs/kt20/E}{-3270.8272}
\setval{case/svpscan/cod_4085941_fe2_nhc_hs/kt20/N}{70}
\setval{case/svpscan/cod_4085941_fe2_nhc_hs/kt20/Nn}{29}
\setval{case/svpscan/cod_4085941_fe2_nhc_hs/kt20/Nw}{41}
\setval{case/svpscan/cod_4085941_fe2_nhc_hs/kt20/gn}{0.0}
\setval{case/svpscan/cod_4085941_fe2_nhc_hs/kt20/gsw}{0.0}
\setval{case/svpscan/cod_4085941_fe2_nhc_hs/kt20/nao}{1087}
\setval{case/svpscan/cod_4085941_fe2_nhc_hs/kt20/status}{converged}
\setval{case/svpscan/cod_4085941_fe2_nhc_hs/kt20/t}{636}
\setval{case/svpscan/cod_4085941_fe2_nhc_hs/kt20/tfirst}{9}
\setval{case/svpscan/cod_4085941_fe2_nhc_hs/kt20/tfock}{604}
\setval{case/svpscan/cod_4085941_fe2_nhc_hs/kt20/th}{0.2}
\setval{case/svpscan/cod_4085941_fe2_nhc_hs/kt20/tlast}{6}
\setval{case/svpscan/cod_4085941_fe2_nhc_hs/kt20/tnonfock}{32}
\setval{case/svpscan/cod_4085941_fe2_nhc_hs/kt30/E}{-3270.8272}
\setval{case/svpscan/cod_4085941_fe2_nhc_hs/kt30/N}{70}
\setval{case/svpscan/cod_4085941_fe2_nhc_hs/kt30/Nn}{29}
\setval{case/svpscan/cod_4085941_fe2_nhc_hs/kt30/Nw}{41}
\setval{case/svpscan/cod_4085941_fe2_nhc_hs/kt30/gn}{0.0}
\setval{case/svpscan/cod_4085941_fe2_nhc_hs/kt30/gsw}{0.0}
\setval{case/svpscan/cod_4085941_fe2_nhc_hs/kt30/nao}{1087}
\setval{case/svpscan/cod_4085941_fe2_nhc_hs/kt30/status}{converged}
\setval{case/svpscan/cod_4085941_fe2_nhc_hs/kt30/t}{639}
\setval{case/svpscan/cod_4085941_fe2_nhc_hs/kt30/tfirst}{9}
\setval{case/svpscan/cod_4085941_fe2_nhc_hs/kt30/tfock}{606}
\setval{case/svpscan/cod_4085941_fe2_nhc_hs/kt30/th}{0.2}
\setval{case/svpscan/cod_4085941_fe2_nhc_hs/kt30/tlast}{6}
\setval{case/svpscan/cod_4085941_fe2_nhc_hs/kt30/tnonfock}{33}
\setval{case/svpscan/cod_4085941_fe2_nhc_hs/kt40/E}{-3270.8272}
\setval{case/svpscan/cod_4085941_fe2_nhc_hs/kt40/N}{70}
\setval{case/svpscan/cod_4085941_fe2_nhc_hs/kt40/Nn}{29}
\setval{case/svpscan/cod_4085941_fe2_nhc_hs/kt40/Nw}{41}
\setval{case/svpscan/cod_4085941_fe2_nhc_hs/kt40/gn}{0.0}
\setval{case/svpscan/cod_4085941_fe2_nhc_hs/kt40/gsw}{0.0}
\setval{case/svpscan/cod_4085941_fe2_nhc_hs/kt40/nao}{1087}
\setval{case/svpscan/cod_4085941_fe2_nhc_hs/kt40/status}{converged}
\setval{case/svpscan/cod_4085941_fe2_nhc_hs/kt40/t}{634}
\setval{case/svpscan/cod_4085941_fe2_nhc_hs/kt40/tfirst}{9}
\setval{case/svpscan/cod_4085941_fe2_nhc_hs/kt40/tfock}{602}
\setval{case/svpscan/cod_4085941_fe2_nhc_hs/kt40/th}{0.2}
\setval{case/svpscan/cod_4085941_fe2_nhc_hs/kt40/tlast}{6}
\setval{case/svpscan/cod_4085941_fe2_nhc_hs/kt40/tnonfock}{32}
\setval{case/svpscan/cod_4085941_fe2_nhc_hs/kt8/E}{-3270.8272}
\setval{case/svpscan/cod_4085941_fe2_nhc_hs/kt8/N}{70}
\setval{case/svpscan/cod_4085941_fe2_nhc_hs/kt8/Nn}{29}
\setval{case/svpscan/cod_4085941_fe2_nhc_hs/kt8/Nw}{41}
\setval{case/svpscan/cod_4085941_fe2_nhc_hs/kt8/gn}{0.0}
\setval{case/svpscan/cod_4085941_fe2_nhc_hs/kt8/gsw}{0.0}
\setval{case/svpscan/cod_4085941_fe2_nhc_hs/kt8/nao}{1087}
\setval{case/svpscan/cod_4085941_fe2_nhc_hs/kt8/status}{converged}
\setval{case/svpscan/cod_4085941_fe2_nhc_hs/kt8/t}{641}
\setval{case/svpscan/cod_4085941_fe2_nhc_hs/kt8/tfirst}{9}
\setval{case/svpscan/cod_4085941_fe2_nhc_hs/kt8/tfock}{612}
\setval{case/svpscan/cod_4085941_fe2_nhc_hs/kt8/th}{0.2}
\setval{case/svpscan/cod_4085941_fe2_nhc_hs/kt8/tlast}{6}
\setval{case/svpscan/cod_4085941_fe2_nhc_hs/kt8/tnonfock}{29}
\setval{case/svpscan/cod_4085941_fe2_nhc_hs/kt80/E}{-3270.8272}
\setval{case/svpscan/cod_4085941_fe2_nhc_hs/kt80/N}{70}
\setval{case/svpscan/cod_4085941_fe2_nhc_hs/kt80/Nn}{29}
\setval{case/svpscan/cod_4085941_fe2_nhc_hs/kt80/Nw}{41}
\setval{case/svpscan/cod_4085941_fe2_nhc_hs/kt80/gn}{0.0}
\setval{case/svpscan/cod_4085941_fe2_nhc_hs/kt80/gsw}{0.0}
\setval{case/svpscan/cod_4085941_fe2_nhc_hs/kt80/nao}{1087}
\setval{case/svpscan/cod_4085941_fe2_nhc_hs/kt80/status}{converged}
\setval{case/svpscan/cod_4085941_fe2_nhc_hs/kt80/t}{639}
\setval{case/svpscan/cod_4085941_fe2_nhc_hs/kt80/tfirst}{9}
\setval{case/svpscan/cod_4085941_fe2_nhc_hs/kt80/tfock}{605}
\setval{case/svpscan/cod_4085941_fe2_nhc_hs/kt80/th}{0.2}
\setval{case/svpscan/cod_4085941_fe2_nhc_hs/kt80/tlast}{6}
\setval{case/svpscan/cod_4085941_fe2_nhc_hs/kt80/tnonfock}{34}
\setval{case/svpscan/cod_4107513_fe2_porph_hs/diis/N}{201}
\setval{case/svpscan/cod_4107513_fe2_porph_hs/diis/gn}{0.0}
\setval{case/svpscan/cod_4107513_fe2_porph_hs/diis/nao}{957}
\setval{case/svpscan/cod_4107513_fe2_porph_hs/diis/status}{not converged}
\setval{case/svpscan/cod_4107513_fe2_porph_hs/diis/t}{1192}
\setval{case/svpscan/cod_4107513_fe2_porph_hs/diis/tfirst}{8}
\setval{case/svpscan/cod_4107513_fe2_porph_hs/diis/tfock}{1182}
\setval{case/svpscan/cod_4107513_fe2_porph_hs/diis/th}{0.3}
\setval{case/svpscan/cod_4107513_fe2_porph_hs/diis/tlast}{5}
\setval{case/svpscan/cod_4107513_fe2_porph_hs/diis/tnonfock}{10}
\setval{case/svpscan/cod_4107513_fe2_porph_hs/kt0/E}{-3437.4879}
\setval{case/svpscan/cod_4107513_fe2_porph_hs/kt0/N}{71}
\setval{case/svpscan/cod_4107513_fe2_porph_hs/kt0/Nn}{29}
\setval{case/svpscan/cod_4107513_fe2_porph_hs/kt0/Nw}{42}
\setval{case/svpscan/cod_4107513_fe2_porph_hs/kt0/gn}{0.0}
\setval{case/svpscan/cod_4107513_fe2_porph_hs/kt0/gsw}{0.0}
\setval{case/svpscan/cod_4107513_fe2_porph_hs/kt0/nao}{957}
\setval{case/svpscan/cod_4107513_fe2_porph_hs/kt0/status}{converged}
\setval{case/svpscan/cod_4107513_fe2_porph_hs/kt0/t}{493}
\setval{case/svpscan/cod_4107513_fe2_porph_hs/kt0/tfirst}{7}
\setval{case/svpscan/cod_4107513_fe2_porph_hs/kt0/tfock}{457}
\setval{case/svpscan/cod_4107513_fe2_porph_hs/kt0/th}{0.1}
\setval{case/svpscan/cod_4107513_fe2_porph_hs/kt0/tlast}{6}
\setval{case/svpscan/cod_4107513_fe2_porph_hs/kt0/tnonfock}{36}
\setval{case/svpscan/cod_4107513_fe2_porph_hs/kt10/E}{-3437.4879}
\setval{case/svpscan/cod_4107513_fe2_porph_hs/kt10/N}{71}
\setval{case/svpscan/cod_4107513_fe2_porph_hs/kt10/Nn}{29}
\setval{case/svpscan/cod_4107513_fe2_porph_hs/kt10/Nw}{42}
\setval{case/svpscan/cod_4107513_fe2_porph_hs/kt10/gn}{0.0}
\setval{case/svpscan/cod_4107513_fe2_porph_hs/kt10/gsw}{0.0}
\setval{case/svpscan/cod_4107513_fe2_porph_hs/kt10/nao}{957}
\setval{case/svpscan/cod_4107513_fe2_porph_hs/kt10/status}{converged}
\setval{case/svpscan/cod_4107513_fe2_porph_hs/kt10/t}{490}
\setval{case/svpscan/cod_4107513_fe2_porph_hs/kt10/tfirst}{7}
\setval{case/svpscan/cod_4107513_fe2_porph_hs/kt10/tfock}{463}
\setval{case/svpscan/cod_4107513_fe2_porph_hs/kt10/th}{0.1}
\setval{case/svpscan/cod_4107513_fe2_porph_hs/kt10/tlast}{5}
\setval{case/svpscan/cod_4107513_fe2_porph_hs/kt10/tnonfock}{27}
\setval{case/svpscan/cod_4107513_fe2_porph_hs/kt20/E}{-3437.4879}
\setval{case/svpscan/cod_4107513_fe2_porph_hs/kt20/N}{70}
\setval{case/svpscan/cod_4107513_fe2_porph_hs/kt20/Nn}{28}
\setval{case/svpscan/cod_4107513_fe2_porph_hs/kt20/Nw}{42}
\setval{case/svpscan/cod_4107513_fe2_porph_hs/kt20/gn}{0.0}
\setval{case/svpscan/cod_4107513_fe2_porph_hs/kt20/gsw}{0.0}
\setval{case/svpscan/cod_4107513_fe2_porph_hs/kt20/nao}{957}
\setval{case/svpscan/cod_4107513_fe2_porph_hs/kt20/status}{converged}
\setval{case/svpscan/cod_4107513_fe2_porph_hs/kt20/t}{480}
\setval{case/svpscan/cod_4107513_fe2_porph_hs/kt20/tfirst}{7}
\setval{case/svpscan/cod_4107513_fe2_porph_hs/kt20/tfock}{453}
\setval{case/svpscan/cod_4107513_fe2_porph_hs/kt20/th}{0.1}
\setval{case/svpscan/cod_4107513_fe2_porph_hs/kt20/tlast}{6}
\setval{case/svpscan/cod_4107513_fe2_porph_hs/kt20/tnonfock}{27}
\setval{case/svpscan/cod_4107513_fe2_porph_hs/kt30/E}{-3437.4879}
\setval{case/svpscan/cod_4107513_fe2_porph_hs/kt30/N}{70}
\setval{case/svpscan/cod_4107513_fe2_porph_hs/kt30/Nn}{28}
\setval{case/svpscan/cod_4107513_fe2_porph_hs/kt30/Nw}{42}
\setval{case/svpscan/cod_4107513_fe2_porph_hs/kt30/gn}{0.0}
\setval{case/svpscan/cod_4107513_fe2_porph_hs/kt30/gsw}{0.0}
\setval{case/svpscan/cod_4107513_fe2_porph_hs/kt30/nao}{957}
\setval{case/svpscan/cod_4107513_fe2_porph_hs/kt30/status}{converged}
\setval{case/svpscan/cod_4107513_fe2_porph_hs/kt30/t}{479}
\setval{case/svpscan/cod_4107513_fe2_porph_hs/kt30/tfirst}{7}
\setval{case/svpscan/cod_4107513_fe2_porph_hs/kt30/tfock}{452}
\setval{case/svpscan/cod_4107513_fe2_porph_hs/kt30/th}{0.1}
\setval{case/svpscan/cod_4107513_fe2_porph_hs/kt30/tlast}{5}
\setval{case/svpscan/cod_4107513_fe2_porph_hs/kt30/tnonfock}{27}
\setval{case/svpscan/cod_4107513_fe2_porph_hs/kt40/E}{-3437.4879}
\setval{case/svpscan/cod_4107513_fe2_porph_hs/kt40/N}{70}
\setval{case/svpscan/cod_4107513_fe2_porph_hs/kt40/Nn}{28}
\setval{case/svpscan/cod_4107513_fe2_porph_hs/kt40/Nw}{42}
\setval{case/svpscan/cod_4107513_fe2_porph_hs/kt40/gn}{0.0}
\setval{case/svpscan/cod_4107513_fe2_porph_hs/kt40/gsw}{0.0}
\setval{case/svpscan/cod_4107513_fe2_porph_hs/kt40/nao}{957}
\setval{case/svpscan/cod_4107513_fe2_porph_hs/kt40/status}{converged}
\setval{case/svpscan/cod_4107513_fe2_porph_hs/kt40/t}{479}
\setval{case/svpscan/cod_4107513_fe2_porph_hs/kt40/tfirst}{7}
\setval{case/svpscan/cod_4107513_fe2_porph_hs/kt40/tfock}{453}
\setval{case/svpscan/cod_4107513_fe2_porph_hs/kt40/th}{0.1}
\setval{case/svpscan/cod_4107513_fe2_porph_hs/kt40/tlast}{5}
\setval{case/svpscan/cod_4107513_fe2_porph_hs/kt40/tnonfock}{26}
\setval{case/svpscan/cod_4107513_fe2_porph_hs/kt8/E}{-3437.4879}
\setval{case/svpscan/cod_4107513_fe2_porph_hs/kt8/N}{73}
\setval{case/svpscan/cod_4107513_fe2_porph_hs/kt8/Nn}{31}
\setval{case/svpscan/cod_4107513_fe2_porph_hs/kt8/Nw}{42}
\setval{case/svpscan/cod_4107513_fe2_porph_hs/kt8/gn}{0.0}
\setval{case/svpscan/cod_4107513_fe2_porph_hs/kt8/gsw}{0.0}
\setval{case/svpscan/cod_4107513_fe2_porph_hs/kt8/nao}{957}
\setval{case/svpscan/cod_4107513_fe2_porph_hs/kt8/status}{converged}
\setval{case/svpscan/cod_4107513_fe2_porph_hs/kt8/t}{510}
\setval{case/svpscan/cod_4107513_fe2_porph_hs/kt8/tfirst}{7}
\setval{case/svpscan/cod_4107513_fe2_porph_hs/kt8/tfock}{476}
\setval{case/svpscan/cod_4107513_fe2_porph_hs/kt8/th}{0.1}
\setval{case/svpscan/cod_4107513_fe2_porph_hs/kt8/tlast}{5}
\setval{case/svpscan/cod_4107513_fe2_porph_hs/kt8/tnonfock}{33}
\setval{case/svpscan/cod_4107513_fe2_porph_hs/kt80/E}{-3437.4879}
\setval{case/svpscan/cod_4107513_fe2_porph_hs/kt80/N}{70}
\setval{case/svpscan/cod_4107513_fe2_porph_hs/kt80/Nn}{28}
\setval{case/svpscan/cod_4107513_fe2_porph_hs/kt80/Nw}{42}
\setval{case/svpscan/cod_4107513_fe2_porph_hs/kt80/gn}{0.0}
\setval{case/svpscan/cod_4107513_fe2_porph_hs/kt80/gsw}{0.0}
\setval{case/svpscan/cod_4107513_fe2_porph_hs/kt80/nao}{957}
\setval{case/svpscan/cod_4107513_fe2_porph_hs/kt80/status}{converged}
\setval{case/svpscan/cod_4107513_fe2_porph_hs/kt80/t}{481}
\setval{case/svpscan/cod_4107513_fe2_porph_hs/kt80/tfirst}{7}
\setval{case/svpscan/cod_4107513_fe2_porph_hs/kt80/tfock}{453}
\setval{case/svpscan/cod_4107513_fe2_porph_hs/kt80/th}{0.1}
\setval{case/svpscan/cod_4107513_fe2_porph_hs/kt80/tlast}{5}
\setval{case/svpscan/cod_4107513_fe2_porph_hs/kt80/tnonfock}{28}
\setval{case/svpscan/fe4s4_sch3_hs/diis/N}{201}
\setval{case/svpscan/fe4s4_sch3_hs/diis/gn}{0.0}
\setval{case/svpscan/fe4s4_sch3_hs/diis/nao}{384}
\setval{case/svpscan/fe4s4_sch3_hs/diis/status}{not converged}
\setval{case/svpscan/fe4s4_sch3_hs/diis/t}{834}
\setval{case/svpscan/fe4s4_sch3_hs/diis/tfirst}{4}
\setval{case/svpscan/fe4s4_sch3_hs/diis/tfock}{831}
\setval{case/svpscan/fe4s4_sch3_hs/diis/th}{0.2}
\setval{case/svpscan/fe4s4_sch3_hs/diis/tlast}{4}
\setval{case/svpscan/fe4s4_sch3_hs/diis/tnonfock}{3}
\setval{case/svpscan/fe4s4_sch3_hs/kt0/E}{-8396.5967}
\setval{case/svpscan/fe4s4_sch3_hs/kt0/N}{105}
\setval{case/svpscan/fe4s4_sch3_hs/kt0/Nn}{49}
\setval{case/svpscan/fe4s4_sch3_hs/kt0/Nw}{56}
\setval{case/svpscan/fe4s4_sch3_hs/kt0/gn}{0.0}
\setval{case/svpscan/fe4s4_sch3_hs/kt0/gsw}{0.0}
\setval{case/svpscan/fe4s4_sch3_hs/kt0/nao}{384}
\setval{case/svpscan/fe4s4_sch3_hs/kt0/status}{converged}
\setval{case/svpscan/fe4s4_sch3_hs/kt0/t}{463}
\setval{case/svpscan/fe4s4_sch3_hs/kt0/tfirst}{4}
\setval{case/svpscan/fe4s4_sch3_hs/kt0/tfock}{433}
\setval{case/svpscan/fe4s4_sch3_hs/kt0/th}{0.1}
\setval{case/svpscan/fe4s4_sch3_hs/kt0/tlast}{4}
\setval{case/svpscan/fe4s4_sch3_hs/kt0/tnonfock}{30}
\setval{case/svpscan/fe4s4_sch3_hs/kt10/E}{-8396.5967}
\setval{case/svpscan/fe4s4_sch3_hs/kt10/N}{101}
\setval{case/svpscan/fe4s4_sch3_hs/kt10/Nn}{45}
\setval{case/svpscan/fe4s4_sch3_hs/kt10/Nw}{56}
\setval{case/svpscan/fe4s4_sch3_hs/kt10/gn}{0.0}
\setval{case/svpscan/fe4s4_sch3_hs/kt10/gsw}{0.0}
\setval{case/svpscan/fe4s4_sch3_hs/kt10/nao}{384}
\setval{case/svpscan/fe4s4_sch3_hs/kt10/status}{converged}
\setval{case/svpscan/fe4s4_sch3_hs/kt10/t}{480}
\setval{case/svpscan/fe4s4_sch3_hs/kt10/tfirst}{4}
\setval{case/svpscan/fe4s4_sch3_hs/kt10/tfock}{455}
\setval{case/svpscan/fe4s4_sch3_hs/kt10/th}{0.1}
\setval{case/svpscan/fe4s4_sch3_hs/kt10/tlast}{4}
\setval{case/svpscan/fe4s4_sch3_hs/kt10/tnonfock}{25}
\setval{case/svpscan/fe4s4_sch3_hs/kt20/E}{-8396.5967}
\setval{case/svpscan/fe4s4_sch3_hs/kt20/N}{101}
\setval{case/svpscan/fe4s4_sch3_hs/kt20/Nn}{45}
\setval{case/svpscan/fe4s4_sch3_hs/kt20/Nw}{56}
\setval{case/svpscan/fe4s4_sch3_hs/kt20/gn}{0.0}
\setval{case/svpscan/fe4s4_sch3_hs/kt20/gsw}{0.0}
\setval{case/svpscan/fe4s4_sch3_hs/kt20/nao}{384}
\setval{case/svpscan/fe4s4_sch3_hs/kt20/status}{converged}
\setval{case/svpscan/fe4s4_sch3_hs/kt20/t}{467}
\setval{case/svpscan/fe4s4_sch3_hs/kt20/tfirst}{4}
\setval{case/svpscan/fe4s4_sch3_hs/kt20/tfock}{442}
\setval{case/svpscan/fe4s4_sch3_hs/kt20/th}{0.1}
\setval{case/svpscan/fe4s4_sch3_hs/kt20/tlast}{4}
\setval{case/svpscan/fe4s4_sch3_hs/kt20/tnonfock}{26}
\setval{case/svpscan/fe4s4_sch3_hs/kt30/E}{-8396.5967}
\setval{case/svpscan/fe4s4_sch3_hs/kt30/N}{102}
\setval{case/svpscan/fe4s4_sch3_hs/kt30/Nn}{46}
\setval{case/svpscan/fe4s4_sch3_hs/kt30/Nw}{56}
\setval{case/svpscan/fe4s4_sch3_hs/kt30/gn}{0.0}
\setval{case/svpscan/fe4s4_sch3_hs/kt30/gsw}{0.0}
\setval{case/svpscan/fe4s4_sch3_hs/kt30/nao}{384}
\setval{case/svpscan/fe4s4_sch3_hs/kt30/status}{converged}
\setval{case/svpscan/fe4s4_sch3_hs/kt30/t}{490}
\setval{case/svpscan/fe4s4_sch3_hs/kt30/tfirst}{4}
\setval{case/svpscan/fe4s4_sch3_hs/kt30/tfock}{465}
\setval{case/svpscan/fe4s4_sch3_hs/kt30/th}{0.1}
\setval{case/svpscan/fe4s4_sch3_hs/kt30/tlast}{6}
\setval{case/svpscan/fe4s4_sch3_hs/kt30/tnonfock}{25}
\setval{case/svpscan/fe4s4_sch3_hs/kt40/E}{-8396.5967}
\setval{case/svpscan/fe4s4_sch3_hs/kt40/N}{102}
\setval{case/svpscan/fe4s4_sch3_hs/kt40/Nn}{46}
\setval{case/svpscan/fe4s4_sch3_hs/kt40/Nw}{56}
\setval{case/svpscan/fe4s4_sch3_hs/kt40/gn}{0.0}
\setval{case/svpscan/fe4s4_sch3_hs/kt40/gsw}{0.0}
\setval{case/svpscan/fe4s4_sch3_hs/kt40/nao}{384}
\setval{case/svpscan/fe4s4_sch3_hs/kt40/status}{converged}
\setval{case/svpscan/fe4s4_sch3_hs/kt40/t}{473}
\setval{case/svpscan/fe4s4_sch3_hs/kt40/tfirst}{6}
\setval{case/svpscan/fe4s4_sch3_hs/kt40/tfock}{448}
\setval{case/svpscan/fe4s4_sch3_hs/kt40/th}{0.1}
\setval{case/svpscan/fe4s4_sch3_hs/kt40/tlast}{4}
\setval{case/svpscan/fe4s4_sch3_hs/kt40/tnonfock}{25}
\setval{case/svpscan/fe4s4_sch3_hs/kt8/E}{-8396.5967}
\setval{case/svpscan/fe4s4_sch3_hs/kt8/N}{101}
\setval{case/svpscan/fe4s4_sch3_hs/kt8/Nn}{45}
\setval{case/svpscan/fe4s4_sch3_hs/kt8/Nw}{56}
\setval{case/svpscan/fe4s4_sch3_hs/kt8/gn}{0.0}
\setval{case/svpscan/fe4s4_sch3_hs/kt8/gsw}{0.0}
\setval{case/svpscan/fe4s4_sch3_hs/kt8/nao}{384}
\setval{case/svpscan/fe4s4_sch3_hs/kt8/status}{converged}
\setval{case/svpscan/fe4s4_sch3_hs/kt8/t}{474}
\setval{case/svpscan/fe4s4_sch3_hs/kt8/tfirst}{4}
\setval{case/svpscan/fe4s4_sch3_hs/kt8/tfock}{444}
\setval{case/svpscan/fe4s4_sch3_hs/kt8/th}{0.1}
\setval{case/svpscan/fe4s4_sch3_hs/kt8/tlast}{4}
\setval{case/svpscan/fe4s4_sch3_hs/kt8/tnonfock}{29}
\setval{case/svpscan/fe4s4_sch3_hs/kt80/E}{-8396.5967}
\setval{case/svpscan/fe4s4_sch3_hs/kt80/N}{107}
\setval{case/svpscan/fe4s4_sch3_hs/kt80/Nn}{51}
\setval{case/svpscan/fe4s4_sch3_hs/kt80/Nw}{56}
\setval{case/svpscan/fe4s4_sch3_hs/kt80/gn}{0.0}
\setval{case/svpscan/fe4s4_sch3_hs/kt80/gsw}{0.0}
\setval{case/svpscan/fe4s4_sch3_hs/kt80/nao}{384}
\setval{case/svpscan/fe4s4_sch3_hs/kt80/status}{converged}
\setval{case/svpscan/fe4s4_sch3_hs/kt80/t}{470}
\setval{case/svpscan/fe4s4_sch3_hs/kt80/tfirst}{4}
\setval{case/svpscan/fe4s4_sch3_hs/kt80/tfock}{443}
\setval{case/svpscan/fe4s4_sch3_hs/kt80/th}{0.1}
\setval{case/svpscan/fe4s4_sch3_hs/kt80/tlast}{3}
\setval{case/svpscan/fe4s4_sch3_hs/kt80/tnonfock}{27}
\setval{case/svpscan/gmt_amino20x4_asp_xau/diis/E}{-683.1793}
\setval{case/svpscan/gmt_amino20x4_asp_xau/diis/N}{16}
\setval{case/svpscan/gmt_amino20x4_asp_xau/diis/gn}{0.0}
\setval{case/svpscan/gmt_amino20x4_asp_xau/diis/nao}{242}
\setval{case/svpscan/gmt_amino20x4_asp_xau/diis/status}{converged}
\setval{case/svpscan/gmt_amino20x4_asp_xau/diis/t}{13}
\setval{case/svpscan/gmt_amino20x4_asp_xau/diis/tfirst}{1}
\setval{case/svpscan/gmt_amino20x4_asp_xau/diis/tfock}{13}
\setval{case/svpscan/gmt_amino20x4_asp_xau/diis/th}{0.0}
\setval{case/svpscan/gmt_amino20x4_asp_xau/diis/tlast}{1}
\setval{case/svpscan/gmt_amino20x4_asp_xau/diis/tnonfock}{0}
\setval{case/svpscan/gmt_amino20x4_asp_xau/kt0/E}{-683.1793}
\setval{case/svpscan/gmt_amino20x4_asp_xau/kt0/N}{13}
\setval{case/svpscan/gmt_amino20x4_asp_xau/kt0/Nn}{6}
\setval{case/svpscan/gmt_amino20x4_asp_xau/kt0/Nw}{7}
\setval{case/svpscan/gmt_amino20x4_asp_xau/kt0/gn}{0.0}
\setval{case/svpscan/gmt_amino20x4_asp_xau/kt0/gsw}{0.0}
\setval{case/svpscan/gmt_amino20x4_asp_xau/kt0/nao}{242}
\setval{case/svpscan/gmt_amino20x4_asp_xau/kt0/status}{converged}
\setval{case/svpscan/gmt_amino20x4_asp_xau/kt0/t}{14}
\setval{case/svpscan/gmt_amino20x4_asp_xau/kt0/tfirst}{1}
\setval{case/svpscan/gmt_amino20x4_asp_xau/kt0/tfock}{9}
\setval{case/svpscan/gmt_amino20x4_asp_xau/kt0/th}{0.0}
\setval{case/svpscan/gmt_amino20x4_asp_xau/kt0/tlast}{1}
\setval{case/svpscan/gmt_amino20x4_asp_xau/kt0/tnonfock}{5}
\setval{case/svpscan/gmt_amino20x4_asp_xau/kt10/E}{-683.1793}
\setval{case/svpscan/gmt_amino20x4_asp_xau/kt10/N}{13}
\setval{case/svpscan/gmt_amino20x4_asp_xau/kt10/Nn}{6}
\setval{case/svpscan/gmt_amino20x4_asp_xau/kt10/Nw}{7}
\setval{case/svpscan/gmt_amino20x4_asp_xau/kt10/gn}{0.0}
\setval{case/svpscan/gmt_amino20x4_asp_xau/kt10/gsw}{0.0}
\setval{case/svpscan/gmt_amino20x4_asp_xau/kt10/nao}{242}
\setval{case/svpscan/gmt_amino20x4_asp_xau/kt10/status}{converged}
\setval{case/svpscan/gmt_amino20x4_asp_xau/kt10/t}{10}
\setval{case/svpscan/gmt_amino20x4_asp_xau/kt10/tfirst}{1}
\setval{case/svpscan/gmt_amino20x4_asp_xau/kt10/tfock}{8}
\setval{case/svpscan/gmt_amino20x4_asp_xau/kt10/th}{0.0}
\setval{case/svpscan/gmt_amino20x4_asp_xau/kt10/tlast}{1}
\setval{case/svpscan/gmt_amino20x4_asp_xau/kt10/tnonfock}{1}
\setval{case/svpscan/gmt_amino20x4_asp_xau/kt20/E}{-683.1793}
\setval{case/svpscan/gmt_amino20x4_asp_xau/kt20/N}{13}
\setval{case/svpscan/gmt_amino20x4_asp_xau/kt20/Nn}{6}
\setval{case/svpscan/gmt_amino20x4_asp_xau/kt20/Nw}{7}
\setval{case/svpscan/gmt_amino20x4_asp_xau/kt20/gn}{0.0}
\setval{case/svpscan/gmt_amino20x4_asp_xau/kt20/gsw}{0.0}
\setval{case/svpscan/gmt_amino20x4_asp_xau/kt20/nao}{242}
\setval{case/svpscan/gmt_amino20x4_asp_xau/kt20/status}{converged}
\setval{case/svpscan/gmt_amino20x4_asp_xau/kt20/t}{10}
\setval{case/svpscan/gmt_amino20x4_asp_xau/kt20/tfirst}{1}
\setval{case/svpscan/gmt_amino20x4_asp_xau/kt20/tfock}{9}
\setval{case/svpscan/gmt_amino20x4_asp_xau/kt20/th}{0.0}
\setval{case/svpscan/gmt_amino20x4_asp_xau/kt20/tlast}{1}
\setval{case/svpscan/gmt_amino20x4_asp_xau/kt20/tnonfock}{1}
\setval{case/svpscan/gmt_amino20x4_asp_xau/kt30/E}{-683.1793}
\setval{case/svpscan/gmt_amino20x4_asp_xau/kt30/N}{13}
\setval{case/svpscan/gmt_amino20x4_asp_xau/kt30/Nn}{6}
\setval{case/svpscan/gmt_amino20x4_asp_xau/kt30/Nw}{7}
\setval{case/svpscan/gmt_amino20x4_asp_xau/kt30/gn}{0.0}
\setval{case/svpscan/gmt_amino20x4_asp_xau/kt30/gsw}{0.0}
\setval{case/svpscan/gmt_amino20x4_asp_xau/kt30/nao}{242}
\setval{case/svpscan/gmt_amino20x4_asp_xau/kt30/status}{converged}
\setval{case/svpscan/gmt_amino20x4_asp_xau/kt30/t}{11}
\setval{case/svpscan/gmt_amino20x4_asp_xau/kt30/tfirst}{1}
\setval{case/svpscan/gmt_amino20x4_asp_xau/kt30/tfock}{10}
\setval{case/svpscan/gmt_amino20x4_asp_xau/kt30/th}{0.0}
\setval{case/svpscan/gmt_amino20x4_asp_xau/kt30/tlast}{1}
\setval{case/svpscan/gmt_amino20x4_asp_xau/kt30/tnonfock}{2}
\setval{case/svpscan/gmt_amino20x4_asp_xau/kt40/E}{-683.1793}
\setval{case/svpscan/gmt_amino20x4_asp_xau/kt40/N}{13}
\setval{case/svpscan/gmt_amino20x4_asp_xau/kt40/Nn}{6}
\setval{case/svpscan/gmt_amino20x4_asp_xau/kt40/Nw}{7}
\setval{case/svpscan/gmt_amino20x4_asp_xau/kt40/gn}{0.0}
\setval{case/svpscan/gmt_amino20x4_asp_xau/kt40/gsw}{0.0}
\setval{case/svpscan/gmt_amino20x4_asp_xau/kt40/nao}{242}
\setval{case/svpscan/gmt_amino20x4_asp_xau/kt40/status}{converged}
\setval{case/svpscan/gmt_amino20x4_asp_xau/kt40/t}{11}
\setval{case/svpscan/gmt_amino20x4_asp_xau/kt40/tfirst}{1}
\setval{case/svpscan/gmt_amino20x4_asp_xau/kt40/tfock}{10}
\setval{case/svpscan/gmt_amino20x4_asp_xau/kt40/th}{0.0}
\setval{case/svpscan/gmt_amino20x4_asp_xau/kt40/tlast}{1}
\setval{case/svpscan/gmt_amino20x4_asp_xau/kt40/tnonfock}{1}
\setval{case/svpscan/gmt_amino20x4_asp_xau/kt8/E}{-683.1793}
\setval{case/svpscan/gmt_amino20x4_asp_xau/kt8/N}{13}
\setval{case/svpscan/gmt_amino20x4_asp_xau/kt8/Nn}{6}
\setval{case/svpscan/gmt_amino20x4_asp_xau/kt8/Nw}{7}
\setval{case/svpscan/gmt_amino20x4_asp_xau/kt8/gn}{0.0}
\setval{case/svpscan/gmt_amino20x4_asp_xau/kt8/gsw}{0.0}
\setval{case/svpscan/gmt_amino20x4_asp_xau/kt8/nao}{242}
\setval{case/svpscan/gmt_amino20x4_asp_xau/kt8/status}{converged}
\setval{case/svpscan/gmt_amino20x4_asp_xau/kt8/t}{10}
\setval{case/svpscan/gmt_amino20x4_asp_xau/kt8/tfirst}{1}
\setval{case/svpscan/gmt_amino20x4_asp_xau/kt8/tfock}{9}
\setval{case/svpscan/gmt_amino20x4_asp_xau/kt8/th}{0.0}
\setval{case/svpscan/gmt_amino20x4_asp_xau/kt8/tlast}{1}
\setval{case/svpscan/gmt_amino20x4_asp_xau/kt8/tnonfock}{1}
\setval{case/svpscan/gmt_amino20x4_asp_xau/kt80/E}{-683.1793}
\setval{case/svpscan/gmt_amino20x4_asp_xau/kt80/N}{13}
\setval{case/svpscan/gmt_amino20x4_asp_xau/kt80/Nn}{6}
\setval{case/svpscan/gmt_amino20x4_asp_xau/kt80/Nw}{7}
\setval{case/svpscan/gmt_amino20x4_asp_xau/kt80/gn}{0.0}
\setval{case/svpscan/gmt_amino20x4_asp_xau/kt80/gsw}{0.0}
\setval{case/svpscan/gmt_amino20x4_asp_xau/kt80/nao}{242}
\setval{case/svpscan/gmt_amino20x4_asp_xau/kt80/status}{converged}
\setval{case/svpscan/gmt_amino20x4_asp_xau/kt80/t}{10}
\setval{case/svpscan/gmt_amino20x4_asp_xau/kt80/tfirst}{1}
\setval{case/svpscan/gmt_amino20x4_asp_xau/kt80/tfock}{9}
\setval{case/svpscan/gmt_amino20x4_asp_xau/kt80/th}{0.0}
\setval{case/svpscan/gmt_amino20x4_asp_xau/kt80/tlast}{1}
\setval{case/svpscan/gmt_amino20x4_asp_xau/kt80/tnonfock}{1}
\setval{case/svpscan/gmt_c60iso_1/diis/E}{-2282.0723}
\setval{case/svpscan/gmt_c60iso_1/diis/N}{12}
\setval{case/svpscan/gmt_c60iso_1/diis/gn}{0.0}
\setval{case/svpscan/gmt_c60iso_1/diis/nao}{840}
\setval{case/svpscan/gmt_c60iso_1/diis/status}{converged}
\setval{case/svpscan/gmt_c60iso_1/diis/t}{27}
\setval{case/svpscan/gmt_c60iso_1/diis/tfirst}{3}
\setval{case/svpscan/gmt_c60iso_1/diis/tfock}{27}
\setval{case/svpscan/gmt_c60iso_1/diis/th}{0.0}
\setval{case/svpscan/gmt_c60iso_1/diis/tlast}{1}
\setval{case/svpscan/gmt_c60iso_1/diis/tnonfock}{0}
\setval{case/svpscan/gmt_c60iso_1/kt0/E}{-2282.0723}
\setval{case/svpscan/gmt_c60iso_1/kt0/N}{10}
\setval{case/svpscan/gmt_c60iso_1/kt0/Nn}{5}
\setval{case/svpscan/gmt_c60iso_1/kt0/Nw}{5}
\setval{case/svpscan/gmt_c60iso_1/kt0/gn}{0.0}
\setval{case/svpscan/gmt_c60iso_1/kt0/gsw}{0.0}
\setval{case/svpscan/gmt_c60iso_1/kt0/nao}{840}
\setval{case/svpscan/gmt_c60iso_1/kt0/status}{converged}
\setval{case/svpscan/gmt_c60iso_1/kt0/t}{31}
\setval{case/svpscan/gmt_c60iso_1/kt0/tfirst}{3}
\setval{case/svpscan/gmt_c60iso_1/kt0/tfock}{24}
\setval{case/svpscan/gmt_c60iso_1/kt0/th}{0.0}
\setval{case/svpscan/gmt_c60iso_1/kt0/tlast}{1}
\setval{case/svpscan/gmt_c60iso_1/kt0/tnonfock}{8}
\setval{case/svpscan/gmt_c60iso_1/kt10/E}{-2282.0723}
\setval{case/svpscan/gmt_c60iso_1/kt10/N}{10}
\setval{case/svpscan/gmt_c60iso_1/kt10/Nn}{5}
\setval{case/svpscan/gmt_c60iso_1/kt10/Nw}{5}
\setval{case/svpscan/gmt_c60iso_1/kt10/gn}{0.0}
\setval{case/svpscan/gmt_c60iso_1/kt10/gsw}{0.0}
\setval{case/svpscan/gmt_c60iso_1/kt10/nao}{840}
\setval{case/svpscan/gmt_c60iso_1/kt10/status}{converged}
\setval{case/svpscan/gmt_c60iso_1/kt10/t}{27}
\setval{case/svpscan/gmt_c60iso_1/kt10/tfirst}{3}
\setval{case/svpscan/gmt_c60iso_1/kt10/tfock}{24}
\setval{case/svpscan/gmt_c60iso_1/kt10/th}{0.0}
\setval{case/svpscan/gmt_c60iso_1/kt10/tlast}{1}
\setval{case/svpscan/gmt_c60iso_1/kt10/tnonfock}{3}
\setval{case/svpscan/gmt_c60iso_1/kt20/E}{-2282.0723}
\setval{case/svpscan/gmt_c60iso_1/kt20/N}{10}
\setval{case/svpscan/gmt_c60iso_1/kt20/Nn}{5}
\setval{case/svpscan/gmt_c60iso_1/kt20/Nw}{5}
\setval{case/svpscan/gmt_c60iso_1/kt20/gn}{0.0}
\setval{case/svpscan/gmt_c60iso_1/kt20/gsw}{0.0}
\setval{case/svpscan/gmt_c60iso_1/kt20/nao}{840}
\setval{case/svpscan/gmt_c60iso_1/kt20/status}{converged}
\setval{case/svpscan/gmt_c60iso_1/kt20/t}{26}
\setval{case/svpscan/gmt_c60iso_1/kt20/tfirst}{3}
\setval{case/svpscan/gmt_c60iso_1/kt20/tfock}{24}
\setval{case/svpscan/gmt_c60iso_1/kt20/th}{0.0}
\setval{case/svpscan/gmt_c60iso_1/kt20/tlast}{1}
\setval{case/svpscan/gmt_c60iso_1/kt20/tnonfock}{2}
\setval{case/svpscan/gmt_c60iso_1/kt30/E}{-2282.0723}
\setval{case/svpscan/gmt_c60iso_1/kt30/N}{10}
\setval{case/svpscan/gmt_c60iso_1/kt30/Nn}{5}
\setval{case/svpscan/gmt_c60iso_1/kt30/Nw}{5}
\setval{case/svpscan/gmt_c60iso_1/kt30/gn}{0.0}
\setval{case/svpscan/gmt_c60iso_1/kt30/gsw}{0.0}
\setval{case/svpscan/gmt_c60iso_1/kt30/nao}{840}
\setval{case/svpscan/gmt_c60iso_1/kt30/status}{converged}
\setval{case/svpscan/gmt_c60iso_1/kt30/t}{27}
\setval{case/svpscan/gmt_c60iso_1/kt30/tfirst}{3}
\setval{case/svpscan/gmt_c60iso_1/kt30/tfock}{24}
\setval{case/svpscan/gmt_c60iso_1/kt30/th}{0.0}
\setval{case/svpscan/gmt_c60iso_1/kt30/tlast}{1}
\setval{case/svpscan/gmt_c60iso_1/kt30/tnonfock}{3}
\setval{case/svpscan/gmt_c60iso_1/kt40/E}{-2282.0723}
\setval{case/svpscan/gmt_c60iso_1/kt40/N}{10}
\setval{case/svpscan/gmt_c60iso_1/kt40/Nn}{5}
\setval{case/svpscan/gmt_c60iso_1/kt40/Nw}{5}
\setval{case/svpscan/gmt_c60iso_1/kt40/gn}{0.0}
\setval{case/svpscan/gmt_c60iso_1/kt40/gsw}{0.0}
\setval{case/svpscan/gmt_c60iso_1/kt40/nao}{840}
\setval{case/svpscan/gmt_c60iso_1/kt40/status}{converged}
\setval{case/svpscan/gmt_c60iso_1/kt40/t}{26}
\setval{case/svpscan/gmt_c60iso_1/kt40/tfirst}{3}
\setval{case/svpscan/gmt_c60iso_1/kt40/tfock}{24}
\setval{case/svpscan/gmt_c60iso_1/kt40/th}{0.0}
\setval{case/svpscan/gmt_c60iso_1/kt40/tlast}{1}
\setval{case/svpscan/gmt_c60iso_1/kt40/tnonfock}{2}
\setval{case/svpscan/gmt_c60iso_1/kt8/E}{-2282.0723}
\setval{case/svpscan/gmt_c60iso_1/kt8/N}{10}
\setval{case/svpscan/gmt_c60iso_1/kt8/Nn}{5}
\setval{case/svpscan/gmt_c60iso_1/kt8/Nw}{5}
\setval{case/svpscan/gmt_c60iso_1/kt8/gn}{0.0}
\setval{case/svpscan/gmt_c60iso_1/kt8/gsw}{0.0}
\setval{case/svpscan/gmt_c60iso_1/kt8/nao}{840}
\setval{case/svpscan/gmt_c60iso_1/kt8/status}{converged}
\setval{case/svpscan/gmt_c60iso_1/kt8/t}{26}
\setval{case/svpscan/gmt_c60iso_1/kt8/tfirst}{3}
\setval{case/svpscan/gmt_c60iso_1/kt8/tfock}{24}
\setval{case/svpscan/gmt_c60iso_1/kt8/th}{0.0}
\setval{case/svpscan/gmt_c60iso_1/kt8/tlast}{1}
\setval{case/svpscan/gmt_c60iso_1/kt8/tnonfock}{2}
\setval{case/svpscan/gmt_c60iso_1/kt80/E}{-2282.0723}
\setval{case/svpscan/gmt_c60iso_1/kt80/N}{10}
\setval{case/svpscan/gmt_c60iso_1/kt80/Nn}{5}
\setval{case/svpscan/gmt_c60iso_1/kt80/Nw}{5}
\setval{case/svpscan/gmt_c60iso_1/kt80/gn}{0.0}
\setval{case/svpscan/gmt_c60iso_1/kt80/gsw}{0.0}
\setval{case/svpscan/gmt_c60iso_1/kt80/nao}{840}
\setval{case/svpscan/gmt_c60iso_1/kt80/status}{converged}
\setval{case/svpscan/gmt_c60iso_1/kt80/t}{27}
\setval{case/svpscan/gmt_c60iso_1/kt80/tfirst}{3}
\setval{case/svpscan/gmt_c60iso_1/kt80/tfock}{24}
\setval{case/svpscan/gmt_c60iso_1/kt80/th}{0.0}
\setval{case/svpscan/gmt_c60iso_1/kt80/tlast}{1}
\setval{case/svpscan/gmt_c60iso_1/kt80/tnonfock}{3}
\setval{case/svpscan/gmt_dc13_c20bowl/diis/E}{-760.0665}
\setval{case/svpscan/gmt_dc13_c20bowl/diis/N}{15}
\setval{case/svpscan/gmt_dc13_c20bowl/diis/gn}{0.0}
\setval{case/svpscan/gmt_dc13_c20bowl/diis/nao}{280}
\setval{case/svpscan/gmt_dc13_c20bowl/diis/status}{converged}
\setval{case/svpscan/gmt_dc13_c20bowl/diis/t}{8}
\setval{case/svpscan/gmt_dc13_c20bowl/diis/tfirst}{1}
\setval{case/svpscan/gmt_dc13_c20bowl/diis/tfock}{8}
\setval{case/svpscan/gmt_dc13_c20bowl/diis/th}{0.0}
\setval{case/svpscan/gmt_dc13_c20bowl/diis/tlast}{1}
\setval{case/svpscan/gmt_dc13_c20bowl/diis/tnonfock}{0}
\setval{case/svpscan/gmt_dc13_c20bowl/kt0/E}{-760.0665}
\setval{case/svpscan/gmt_dc13_c20bowl/kt0/N}{12}
\setval{case/svpscan/gmt_dc13_c20bowl/kt0/Nn}{6}
\setval{case/svpscan/gmt_dc13_c20bowl/kt0/Nw}{6}
\setval{case/svpscan/gmt_dc13_c20bowl/kt0/gn}{0.0}
\setval{case/svpscan/gmt_dc13_c20bowl/kt0/gsw}{0.0}
\setval{case/svpscan/gmt_dc13_c20bowl/kt0/nao}{280}
\setval{case/svpscan/gmt_dc13_c20bowl/kt0/status}{converged}
\setval{case/svpscan/gmt_dc13_c20bowl/kt0/t}{10}
\setval{case/svpscan/gmt_dc13_c20bowl/kt0/tfirst}{0}
\setval{case/svpscan/gmt_dc13_c20bowl/kt0/tfock}{6}
\setval{case/svpscan/gmt_dc13_c20bowl/kt0/th}{0.0}
\setval{case/svpscan/gmt_dc13_c20bowl/kt0/tlast}{0}
\setval{case/svpscan/gmt_dc13_c20bowl/kt0/tnonfock}{5}
\setval{case/svpscan/gmt_dc13_c20bowl/kt10/E}{-760.0665}
\setval{case/svpscan/gmt_dc13_c20bowl/kt10/N}{11}
\setval{case/svpscan/gmt_dc13_c20bowl/kt10/Nn}{5}
\setval{case/svpscan/gmt_dc13_c20bowl/kt10/Nw}{6}
\setval{case/svpscan/gmt_dc13_c20bowl/kt10/gn}{0.0}
\setval{case/svpscan/gmt_dc13_c20bowl/kt10/gsw}{0.0}
\setval{case/svpscan/gmt_dc13_c20bowl/kt10/nao}{280}
\setval{case/svpscan/gmt_dc13_c20bowl/kt10/status}{converged}
\setval{case/svpscan/gmt_dc13_c20bowl/kt10/t}{7}
\setval{case/svpscan/gmt_dc13_c20bowl/kt10/tfirst}{1}
\setval{case/svpscan/gmt_dc13_c20bowl/kt10/tfock}{6}
\setval{case/svpscan/gmt_dc13_c20bowl/kt10/th}{0.0}
\setval{case/svpscan/gmt_dc13_c20bowl/kt10/tlast}{0}
\setval{case/svpscan/gmt_dc13_c20bowl/kt10/tnonfock}{1}
\setval{case/svpscan/gmt_dc13_c20bowl/kt20/E}{-760.0665}
\setval{case/svpscan/gmt_dc13_c20bowl/kt20/N}{11}
\setval{case/svpscan/gmt_dc13_c20bowl/kt20/Nn}{5}
\setval{case/svpscan/gmt_dc13_c20bowl/kt20/Nw}{6}
\setval{case/svpscan/gmt_dc13_c20bowl/kt20/gn}{0.0}
\setval{case/svpscan/gmt_dc13_c20bowl/kt20/gsw}{0.0}
\setval{case/svpscan/gmt_dc13_c20bowl/kt20/nao}{280}
\setval{case/svpscan/gmt_dc13_c20bowl/kt20/status}{converged}
\setval{case/svpscan/gmt_dc13_c20bowl/kt20/t}{7}
\setval{case/svpscan/gmt_dc13_c20bowl/kt20/tfirst}{0}
\setval{case/svpscan/gmt_dc13_c20bowl/kt20/tfock}{6}
\setval{case/svpscan/gmt_dc13_c20bowl/kt20/th}{0.0}
\setval{case/svpscan/gmt_dc13_c20bowl/kt20/tlast}{1}
\setval{case/svpscan/gmt_dc13_c20bowl/kt20/tnonfock}{1}
\setval{case/svpscan/gmt_dc13_c20bowl/kt30/E}{-760.0665}
\setval{case/svpscan/gmt_dc13_c20bowl/kt30/N}{12}
\setval{case/svpscan/gmt_dc13_c20bowl/kt30/Nn}{6}
\setval{case/svpscan/gmt_dc13_c20bowl/kt30/Nw}{6}
\setval{case/svpscan/gmt_dc13_c20bowl/kt30/gn}{0.0}
\setval{case/svpscan/gmt_dc13_c20bowl/kt30/gsw}{0.0}
\setval{case/svpscan/gmt_dc13_c20bowl/kt30/nao}{280}
\setval{case/svpscan/gmt_dc13_c20bowl/kt30/status}{converged}
\setval{case/svpscan/gmt_dc13_c20bowl/kt30/t}{7}
\setval{case/svpscan/gmt_dc13_c20bowl/kt30/tfirst}{0}
\setval{case/svpscan/gmt_dc13_c20bowl/kt30/tfock}{6}
\setval{case/svpscan/gmt_dc13_c20bowl/kt30/th}{0.0}
\setval{case/svpscan/gmt_dc13_c20bowl/kt30/tlast}{0}
\setval{case/svpscan/gmt_dc13_c20bowl/kt30/tnonfock}{1}
\setval{case/svpscan/gmt_dc13_c20bowl/kt40/E}{-760.0665}
\setval{case/svpscan/gmt_dc13_c20bowl/kt40/N}{12}
\setval{case/svpscan/gmt_dc13_c20bowl/kt40/Nn}{6}
\setval{case/svpscan/gmt_dc13_c20bowl/kt40/Nw}{6}
\setval{case/svpscan/gmt_dc13_c20bowl/kt40/gn}{0.0}
\setval{case/svpscan/gmt_dc13_c20bowl/kt40/gsw}{0.0}
\setval{case/svpscan/gmt_dc13_c20bowl/kt40/nao}{280}
\setval{case/svpscan/gmt_dc13_c20bowl/kt40/status}{converged}
\setval{case/svpscan/gmt_dc13_c20bowl/kt40/t}{7}
\setval{case/svpscan/gmt_dc13_c20bowl/kt40/tfirst}{0}
\setval{case/svpscan/gmt_dc13_c20bowl/kt40/tfock}{6}
\setval{case/svpscan/gmt_dc13_c20bowl/kt40/th}{0.0}
\setval{case/svpscan/gmt_dc13_c20bowl/kt40/tlast}{1}
\setval{case/svpscan/gmt_dc13_c20bowl/kt40/tnonfock}{1}
\setval{case/svpscan/gmt_dc13_c20bowl/kt8/E}{-760.0665}
\setval{case/svpscan/gmt_dc13_c20bowl/kt8/N}{11}
\setval{case/svpscan/gmt_dc13_c20bowl/kt8/Nn}{5}
\setval{case/svpscan/gmt_dc13_c20bowl/kt8/Nw}{6}
\setval{case/svpscan/gmt_dc13_c20bowl/kt8/gn}{0.0}
\setval{case/svpscan/gmt_dc13_c20bowl/kt8/gsw}{0.0}
\setval{case/svpscan/gmt_dc13_c20bowl/kt8/nao}{280}
\setval{case/svpscan/gmt_dc13_c20bowl/kt8/status}{converged}
\setval{case/svpscan/gmt_dc13_c20bowl/kt8/t}{7}
\setval{case/svpscan/gmt_dc13_c20bowl/kt8/tfirst}{0}
\setval{case/svpscan/gmt_dc13_c20bowl/kt8/tfock}{5}
\setval{case/svpscan/gmt_dc13_c20bowl/kt8/th}{0.0}
\setval{case/svpscan/gmt_dc13_c20bowl/kt8/tlast}{1}
\setval{case/svpscan/gmt_dc13_c20bowl/kt8/tnonfock}{1}
\setval{case/svpscan/gmt_dc13_c20bowl/kt80/E}{-760.0665}
\setval{case/svpscan/gmt_dc13_c20bowl/kt80/N}{12}
\setval{case/svpscan/gmt_dc13_c20bowl/kt80/Nn}{6}
\setval{case/svpscan/gmt_dc13_c20bowl/kt80/Nw}{6}
\setval{case/svpscan/gmt_dc13_c20bowl/kt80/gn}{0.0}
\setval{case/svpscan/gmt_dc13_c20bowl/kt80/gsw}{0.0}
\setval{case/svpscan/gmt_dc13_c20bowl/kt80/nao}{280}
\setval{case/svpscan/gmt_dc13_c20bowl/kt80/status}{converged}
\setval{case/svpscan/gmt_dc13_c20bowl/kt80/t}{7}
\setval{case/svpscan/gmt_dc13_c20bowl/kt80/tfirst}{0}
\setval{case/svpscan/gmt_dc13_c20bowl/kt80/tfock}{6}
\setval{case/svpscan/gmt_dc13_c20bowl/kt80/th}{0.0}
\setval{case/svpscan/gmt_dc13_c20bowl/kt80/tlast}{1}
\setval{case/svpscan/gmt_dc13_c20bowl/kt80/tnonfock}{1}
\setval{case/svpscan/gmt_dc13_omcb/diis/E}{-470.8025}
\setval{case/svpscan/gmt_dc13_omcb/diis/N}{11}
\setval{case/svpscan/gmt_dc13_omcb/diis/gn}{0.0}
\setval{case/svpscan/gmt_dc13_omcb/diis/nao}{288}
\setval{case/svpscan/gmt_dc13_omcb/diis/status}{converged}
\setval{case/svpscan/gmt_dc13_omcb/diis/t}{8}
\setval{case/svpscan/gmt_dc13_omcb/diis/tfirst}{1}
\setval{case/svpscan/gmt_dc13_omcb/diis/tfock}{8}
\setval{case/svpscan/gmt_dc13_omcb/diis/th}{0.0}
\setval{case/svpscan/gmt_dc13_omcb/diis/tlast}{1}
\setval{case/svpscan/gmt_dc13_omcb/diis/tnonfock}{0}
\setval{case/svpscan/gmt_dc13_omcb/kt0/E}{-470.8025}
\setval{case/svpscan/gmt_dc13_omcb/kt0/N}{11}
\setval{case/svpscan/gmt_dc13_omcb/kt0/Nn}{5}
\setval{case/svpscan/gmt_dc13_omcb/kt0/Nw}{6}
\setval{case/svpscan/gmt_dc13_omcb/kt0/gn}{0.0}
\setval{case/svpscan/gmt_dc13_omcb/kt0/gsw}{0.0}
\setval{case/svpscan/gmt_dc13_omcb/kt0/nao}{288}
\setval{case/svpscan/gmt_dc13_omcb/kt0/status}{converged}
\setval{case/svpscan/gmt_dc13_omcb/kt0/t}{12}
\setval{case/svpscan/gmt_dc13_omcb/kt0/tfirst}{1}
\setval{case/svpscan/gmt_dc13_omcb/kt0/tfock}{8}
\setval{case/svpscan/gmt_dc13_omcb/kt0/th}{0.0}
\setval{case/svpscan/gmt_dc13_omcb/kt0/tlast}{1}
\setval{case/svpscan/gmt_dc13_omcb/kt0/tnonfock}{5}
\setval{case/svpscan/gmt_dc13_omcb/kt10/E}{-470.8025}
\setval{case/svpscan/gmt_dc13_omcb/kt10/N}{11}
\setval{case/svpscan/gmt_dc13_omcb/kt10/Nn}{5}
\setval{case/svpscan/gmt_dc13_omcb/kt10/Nw}{6}
\setval{case/svpscan/gmt_dc13_omcb/kt10/gn}{0.0}
\setval{case/svpscan/gmt_dc13_omcb/kt10/gsw}{0.0}
\setval{case/svpscan/gmt_dc13_omcb/kt10/nao}{288}
\setval{case/svpscan/gmt_dc13_omcb/kt10/status}{converged}
\setval{case/svpscan/gmt_dc13_omcb/kt10/t}{10}
\setval{case/svpscan/gmt_dc13_omcb/kt10/tfirst}{1}
\setval{case/svpscan/gmt_dc13_omcb/kt10/tfock}{9}
\setval{case/svpscan/gmt_dc13_omcb/kt10/th}{0.0}
\setval{case/svpscan/gmt_dc13_omcb/kt10/tlast}{1}
\setval{case/svpscan/gmt_dc13_omcb/kt10/tnonfock}{1}
\setval{case/svpscan/gmt_dc13_omcb/kt20/E}{-470.8025}
\setval{case/svpscan/gmt_dc13_omcb/kt20/N}{11}
\setval{case/svpscan/gmt_dc13_omcb/kt20/Nn}{5}
\setval{case/svpscan/gmt_dc13_omcb/kt20/Nw}{6}
\setval{case/svpscan/gmt_dc13_omcb/kt20/gn}{0.0}
\setval{case/svpscan/gmt_dc13_omcb/kt20/gsw}{0.0}
\setval{case/svpscan/gmt_dc13_omcb/kt20/nao}{288}
\setval{case/svpscan/gmt_dc13_omcb/kt20/status}{converged}
\setval{case/svpscan/gmt_dc13_omcb/kt20/t}{9}
\setval{case/svpscan/gmt_dc13_omcb/kt20/tfirst}{1}
\setval{case/svpscan/gmt_dc13_omcb/kt20/tfock}{7}
\setval{case/svpscan/gmt_dc13_omcb/kt20/th}{0.0}
\setval{case/svpscan/gmt_dc13_omcb/kt20/tlast}{1}
\setval{case/svpscan/gmt_dc13_omcb/kt20/tnonfock}{1}
\setval{case/svpscan/gmt_dc13_omcb/kt30/E}{-470.8025}
\setval{case/svpscan/gmt_dc13_omcb/kt30/N}{11}
\setval{case/svpscan/gmt_dc13_omcb/kt30/Nn}{5}
\setval{case/svpscan/gmt_dc13_omcb/kt30/Nw}{6}
\setval{case/svpscan/gmt_dc13_omcb/kt30/gn}{0.0}
\setval{case/svpscan/gmt_dc13_omcb/kt30/gsw}{0.0}
\setval{case/svpscan/gmt_dc13_omcb/kt30/nao}{288}
\setval{case/svpscan/gmt_dc13_omcb/kt30/status}{converged}
\setval{case/svpscan/gmt_dc13_omcb/kt30/t}{9}
\setval{case/svpscan/gmt_dc13_omcb/kt30/tfirst}{1}
\setval{case/svpscan/gmt_dc13_omcb/kt30/tfock}{8}
\setval{case/svpscan/gmt_dc13_omcb/kt30/th}{0.0}
\setval{case/svpscan/gmt_dc13_omcb/kt30/tlast}{1}
\setval{case/svpscan/gmt_dc13_omcb/kt30/tnonfock}{1}
\setval{case/svpscan/gmt_dc13_omcb/kt40/E}{-470.8025}
\setval{case/svpscan/gmt_dc13_omcb/kt40/N}{11}
\setval{case/svpscan/gmt_dc13_omcb/kt40/Nn}{5}
\setval{case/svpscan/gmt_dc13_omcb/kt40/Nw}{6}
\setval{case/svpscan/gmt_dc13_omcb/kt40/gn}{0.0}
\setval{case/svpscan/gmt_dc13_omcb/kt40/gsw}{0.0}
\setval{case/svpscan/gmt_dc13_omcb/kt40/nao}{288}
\setval{case/svpscan/gmt_dc13_omcb/kt40/status}{converged}
\setval{case/svpscan/gmt_dc13_omcb/kt40/t}{9}
\setval{case/svpscan/gmt_dc13_omcb/kt40/tfirst}{1}
\setval{case/svpscan/gmt_dc13_omcb/kt40/tfock}{8}
\setval{case/svpscan/gmt_dc13_omcb/kt40/th}{0.0}
\setval{case/svpscan/gmt_dc13_omcb/kt40/tlast}{1}
\setval{case/svpscan/gmt_dc13_omcb/kt40/tnonfock}{1}
\setval{case/svpscan/gmt_dc13_omcb/kt8/N}{6}
\setval{case/svpscan/gmt_dc13_omcb/kt8/nao}{288}
\setval{case/svpscan/gmt_dc13_omcb/kt8/status}{error}
\setval{case/svpscan/gmt_dc13_omcb/kt8/t}{4}
\setval{case/svpscan/gmt_dc13_omcb/kt8/tfirst}{1}
\setval{case/svpscan/gmt_dc13_omcb/kt8/tfock}{4}
\setval{case/svpscan/gmt_dc13_omcb/kt8/th}{0.0}
\setval{case/svpscan/gmt_dc13_omcb/kt8/tlast}{1}
\setval{case/svpscan/gmt_dc13_omcb/kt8/tnonfock}{0}
\setval{case/svpscan/gmt_dc13_omcb/kt80/E}{-470.8025}
\setval{case/svpscan/gmt_dc13_omcb/kt80/N}{11}
\setval{case/svpscan/gmt_dc13_omcb/kt80/Nn}{5}
\setval{case/svpscan/gmt_dc13_omcb/kt80/Nw}{6}
\setval{case/svpscan/gmt_dc13_omcb/kt80/gn}{0.0}
\setval{case/svpscan/gmt_dc13_omcb/kt80/gsw}{0.0}
\setval{case/svpscan/gmt_dc13_omcb/kt80/nao}{288}
\setval{case/svpscan/gmt_dc13_omcb/kt80/status}{converged}
\setval{case/svpscan/gmt_dc13_omcb/kt80/t}{9}
\setval{case/svpscan/gmt_dc13_omcb/kt80/tfirst}{1}
\setval{case/svpscan/gmt_dc13_omcb/kt80/tfock}{8}
\setval{case/svpscan/gmt_dc13_omcb/kt80/th}{0.0}
\setval{case/svpscan/gmt_dc13_omcb/kt80/tlast}{1}
\setval{case/svpscan/gmt_dc13_omcb/kt80/tnonfock}{1}
\setval{case/svpscan/gmt_g2rc_88/diis/E}{-155.6699}
\setval{case/svpscan/gmt_g2rc_88/diis/N}{10}
\setval{case/svpscan/gmt_g2rc_88/diis/gn}{0.0}
\setval{case/svpscan/gmt_g2rc_88/diis/nao}{86}
\setval{case/svpscan/gmt_g2rc_88/diis/status}{converged}
\setval{case/svpscan/gmt_g2rc_88/diis/t}{7}
\setval{case/svpscan/gmt_g2rc_88/diis/tfirst}{1}
\setval{case/svpscan/gmt_g2rc_88/diis/tfock}{7}
\setval{case/svpscan/gmt_g2rc_88/diis/th}{0.0}
\setval{case/svpscan/gmt_g2rc_88/diis/tlast}{1}
\setval{case/svpscan/gmt_g2rc_88/diis/tnonfock}{0}
\setval{case/svpscan/gmt_g2rc_88/kt0/E}{-155.6699}
\setval{case/svpscan/gmt_g2rc_88/kt0/N}{10}
\setval{case/svpscan/gmt_g2rc_88/kt0/Nn}{6}
\setval{case/svpscan/gmt_g2rc_88/kt0/Nw}{4}
\setval{case/svpscan/gmt_g2rc_88/kt0/gn}{0.0}
\setval{case/svpscan/gmt_g2rc_88/kt0/gsw}{0.0}
\setval{case/svpscan/gmt_g2rc_88/kt0/nao}{86}
\setval{case/svpscan/gmt_g2rc_88/kt0/status}{converged}
\setval{case/svpscan/gmt_g2rc_88/kt0/t}{11}
\setval{case/svpscan/gmt_g2rc_88/kt0/tfirst}{1}
\setval{case/svpscan/gmt_g2rc_88/kt0/tfock}{6}
\setval{case/svpscan/gmt_g2rc_88/kt0/th}{0.0}
\setval{case/svpscan/gmt_g2rc_88/kt0/tlast}{1}
\setval{case/svpscan/gmt_g2rc_88/kt0/tnonfock}{5}
\setval{case/svpscan/gmt_g2rc_88/kt10/E}{-155.6699}
\setval{case/svpscan/gmt_g2rc_88/kt10/N}{9}
\setval{case/svpscan/gmt_g2rc_88/kt10/Nn}{5}
\setval{case/svpscan/gmt_g2rc_88/kt10/Nw}{4}
\setval{case/svpscan/gmt_g2rc_88/kt10/gn}{0.0}
\setval{case/svpscan/gmt_g2rc_88/kt10/gsw}{0.0}
\setval{case/svpscan/gmt_g2rc_88/kt10/nao}{86}
\setval{case/svpscan/gmt_g2rc_88/kt10/status}{converged}
\setval{case/svpscan/gmt_g2rc_88/kt10/t}{7}
\setval{case/svpscan/gmt_g2rc_88/kt10/tfirst}{1}
\setval{case/svpscan/gmt_g2rc_88/kt10/tfock}{6}
\setval{case/svpscan/gmt_g2rc_88/kt10/th}{0.0}
\setval{case/svpscan/gmt_g2rc_88/kt10/tlast}{1}
\setval{case/svpscan/gmt_g2rc_88/kt10/tnonfock}{1}
\setval{case/svpscan/gmt_g2rc_88/kt20/E}{-155.6699}
\setval{case/svpscan/gmt_g2rc_88/kt20/N}{9}
\setval{case/svpscan/gmt_g2rc_88/kt20/Nn}{5}
\setval{case/svpscan/gmt_g2rc_88/kt20/Nw}{4}
\setval{case/svpscan/gmt_g2rc_88/kt20/gn}{0.0}
\setval{case/svpscan/gmt_g2rc_88/kt20/gsw}{0.0}
\setval{case/svpscan/gmt_g2rc_88/kt20/nao}{86}
\setval{case/svpscan/gmt_g2rc_88/kt20/status}{converged}
\setval{case/svpscan/gmt_g2rc_88/kt20/t}{7}
\setval{case/svpscan/gmt_g2rc_88/kt20/tfirst}{1}
\setval{case/svpscan/gmt_g2rc_88/kt20/tfock}{6}
\setval{case/svpscan/gmt_g2rc_88/kt20/th}{0.0}
\setval{case/svpscan/gmt_g2rc_88/kt20/tlast}{1}
\setval{case/svpscan/gmt_g2rc_88/kt20/tnonfock}{1}
\setval{case/svpscan/gmt_g2rc_88/kt30/E}{-155.6699}
\setval{case/svpscan/gmt_g2rc_88/kt30/N}{10}
\setval{case/svpscan/gmt_g2rc_88/kt30/Nn}{6}
\setval{case/svpscan/gmt_g2rc_88/kt30/Nw}{4}
\setval{case/svpscan/gmt_g2rc_88/kt30/gn}{0.0}
\setval{case/svpscan/gmt_g2rc_88/kt30/gsw}{0.0}
\setval{case/svpscan/gmt_g2rc_88/kt30/nao}{86}
\setval{case/svpscan/gmt_g2rc_88/kt30/status}{converged}
\setval{case/svpscan/gmt_g2rc_88/kt30/t}{9}
\setval{case/svpscan/gmt_g2rc_88/kt30/tfirst}{1}
\setval{case/svpscan/gmt_g2rc_88/kt30/tfock}{8}
\setval{case/svpscan/gmt_g2rc_88/kt30/th}{0.0}
\setval{case/svpscan/gmt_g2rc_88/kt30/tlast}{0}
\setval{case/svpscan/gmt_g2rc_88/kt30/tnonfock}{1}
\setval{case/svpscan/gmt_g2rc_88/kt40/E}{-155.6699}
\setval{case/svpscan/gmt_g2rc_88/kt40/N}{10}
\setval{case/svpscan/gmt_g2rc_88/kt40/Nn}{6}
\setval{case/svpscan/gmt_g2rc_88/kt40/Nw}{4}
\setval{case/svpscan/gmt_g2rc_88/kt40/gn}{0.0}
\setval{case/svpscan/gmt_g2rc_88/kt40/gsw}{0.0}
\setval{case/svpscan/gmt_g2rc_88/kt40/nao}{86}
\setval{case/svpscan/gmt_g2rc_88/kt40/status}{converged}
\setval{case/svpscan/gmt_g2rc_88/kt40/t}{7}
\setval{case/svpscan/gmt_g2rc_88/kt40/tfirst}{1}
\setval{case/svpscan/gmt_g2rc_88/kt40/tfock}{6}
\setval{case/svpscan/gmt_g2rc_88/kt40/th}{0.0}
\setval{case/svpscan/gmt_g2rc_88/kt40/tlast}{1}
\setval{case/svpscan/gmt_g2rc_88/kt40/tnonfock}{1}
\setval{case/svpscan/gmt_g2rc_88/kt8/E}{-155.6699}
\setval{case/svpscan/gmt_g2rc_88/kt8/N}{9}
\setval{case/svpscan/gmt_g2rc_88/kt8/Nn}{5}
\setval{case/svpscan/gmt_g2rc_88/kt8/Nw}{4}
\setval{case/svpscan/gmt_g2rc_88/kt8/gn}{0.0}
\setval{case/svpscan/gmt_g2rc_88/kt8/gsw}{0.0}
\setval{case/svpscan/gmt_g2rc_88/kt8/nao}{86}
\setval{case/svpscan/gmt_g2rc_88/kt8/status}{converged}
\setval{case/svpscan/gmt_g2rc_88/kt8/t}{7}
\setval{case/svpscan/gmt_g2rc_88/kt8/tfirst}{1}
\setval{case/svpscan/gmt_g2rc_88/kt8/tfock}{6}
\setval{case/svpscan/gmt_g2rc_88/kt8/th}{0.0}
\setval{case/svpscan/gmt_g2rc_88/kt8/tlast}{1}
\setval{case/svpscan/gmt_g2rc_88/kt8/tnonfock}{1}
\setval{case/svpscan/gmt_g2rc_88/kt80/E}{-155.6699}
\setval{case/svpscan/gmt_g2rc_88/kt80/N}{10}
\setval{case/svpscan/gmt_g2rc_88/kt80/Nn}{6}
\setval{case/svpscan/gmt_g2rc_88/kt80/Nw}{4}
\setval{case/svpscan/gmt_g2rc_88/kt80/gn}{0.0}
\setval{case/svpscan/gmt_g2rc_88/kt80/gsw}{0.0}
\setval{case/svpscan/gmt_g2rc_88/kt80/nao}{86}
\setval{case/svpscan/gmt_g2rc_88/kt80/status}{converged}
\setval{case/svpscan/gmt_g2rc_88/kt80/t}{7}
\setval{case/svpscan/gmt_g2rc_88/kt80/tfirst}{0}
\setval{case/svpscan/gmt_g2rc_88/kt80/tfock}{6}
\setval{case/svpscan/gmt_g2rc_88/kt80/th}{0.0}
\setval{case/svpscan/gmt_g2rc_88/kt80/tlast}{1}
\setval{case/svpscan/gmt_g2rc_88/kt80/tnonfock}{1}
\setval{case/svpscan/gmt_idisp_pc22/diis/E}{-618.1306}
\setval{case/svpscan/gmt_idisp_pc22/diis/N}{13}
\setval{case/svpscan/gmt_idisp_pc22/diis/gn}{0.0}
\setval{case/svpscan/gmt_idisp_pc22/diis/nao}{304}
\setval{case/svpscan/gmt_idisp_pc22/diis/status}{converged}
\setval{case/svpscan/gmt_idisp_pc22/diis/t}{10}
\setval{case/svpscan/gmt_idisp_pc22/diis/tfirst}{1}
\setval{case/svpscan/gmt_idisp_pc22/diis/tfock}{10}
\setval{case/svpscan/gmt_idisp_pc22/diis/th}{0.0}
\setval{case/svpscan/gmt_idisp_pc22/diis/tlast}{1}
\setval{case/svpscan/gmt_idisp_pc22/diis/tnonfock}{0}
\setval{case/svpscan/gmt_idisp_pc22/kt0/E}{-618.1306}
\setval{case/svpscan/gmt_idisp_pc22/kt0/N}{11}
\setval{case/svpscan/gmt_idisp_pc22/kt0/Nn}{6}
\setval{case/svpscan/gmt_idisp_pc22/kt0/Nw}{5}
\setval{case/svpscan/gmt_idisp_pc22/kt0/gn}{0.0}
\setval{case/svpscan/gmt_idisp_pc22/kt0/gsw}{0.0}
\setval{case/svpscan/gmt_idisp_pc22/kt0/nao}{304}
\setval{case/svpscan/gmt_idisp_pc22/kt0/status}{converged}
\setval{case/svpscan/gmt_idisp_pc22/kt0/t}{13}
\setval{case/svpscan/gmt_idisp_pc22/kt0/tfirst}{1}
\setval{case/svpscan/gmt_idisp_pc22/kt0/tfock}{8}
\setval{case/svpscan/gmt_idisp_pc22/kt0/th}{0.0}
\setval{case/svpscan/gmt_idisp_pc22/kt0/tlast}{1}
\setval{case/svpscan/gmt_idisp_pc22/kt0/tnonfock}{5}
\setval{case/svpscan/gmt_idisp_pc22/kt10/E}{-618.1306}
\setval{case/svpscan/gmt_idisp_pc22/kt10/N}{11}
\setval{case/svpscan/gmt_idisp_pc22/kt10/Nn}{6}
\setval{case/svpscan/gmt_idisp_pc22/kt10/Nw}{5}
\setval{case/svpscan/gmt_idisp_pc22/kt10/gn}{0.0}
\setval{case/svpscan/gmt_idisp_pc22/kt10/gsw}{0.0}
\setval{case/svpscan/gmt_idisp_pc22/kt10/nao}{304}
\setval{case/svpscan/gmt_idisp_pc22/kt10/status}{converged}
\setval{case/svpscan/gmt_idisp_pc22/kt10/t}{9}
\setval{case/svpscan/gmt_idisp_pc22/kt10/tfirst}{1}
\setval{case/svpscan/gmt_idisp_pc22/kt10/tfock}{8}
\setval{case/svpscan/gmt_idisp_pc22/kt10/th}{0.0}
\setval{case/svpscan/gmt_idisp_pc22/kt10/tlast}{1}
\setval{case/svpscan/gmt_idisp_pc22/kt10/tnonfock}{1}
\setval{case/svpscan/gmt_idisp_pc22/kt20/E}{-618.1306}
\setval{case/svpscan/gmt_idisp_pc22/kt20/N}{11}
\setval{case/svpscan/gmt_idisp_pc22/kt20/Nn}{6}
\setval{case/svpscan/gmt_idisp_pc22/kt20/Nw}{5}
\setval{case/svpscan/gmt_idisp_pc22/kt20/gn}{0.0}
\setval{case/svpscan/gmt_idisp_pc22/kt20/gsw}{0.0}
\setval{case/svpscan/gmt_idisp_pc22/kt20/nao}{304}
\setval{case/svpscan/gmt_idisp_pc22/kt20/status}{converged}
\setval{case/svpscan/gmt_idisp_pc22/kt20/t}{10}
\setval{case/svpscan/gmt_idisp_pc22/kt20/tfirst}{1}
\setval{case/svpscan/gmt_idisp_pc22/kt20/tfock}{9}
\setval{case/svpscan/gmt_idisp_pc22/kt20/th}{0.0}
\setval{case/svpscan/gmt_idisp_pc22/kt20/tlast}{1}
\setval{case/svpscan/gmt_idisp_pc22/kt20/tnonfock}{1}
\setval{case/svpscan/gmt_idisp_pc22/kt30/E}{-618.1306}
\setval{case/svpscan/gmt_idisp_pc22/kt30/N}{11}
\setval{case/svpscan/gmt_idisp_pc22/kt30/Nn}{6}
\setval{case/svpscan/gmt_idisp_pc22/kt30/Nw}{5}
\setval{case/svpscan/gmt_idisp_pc22/kt30/gn}{0.0}
\setval{case/svpscan/gmt_idisp_pc22/kt30/gsw}{0.0}
\setval{case/svpscan/gmt_idisp_pc22/kt30/nao}{304}
\setval{case/svpscan/gmt_idisp_pc22/kt30/status}{converged}
\setval{case/svpscan/gmt_idisp_pc22/kt30/t}{9}
\setval{case/svpscan/gmt_idisp_pc22/kt30/tfirst}{1}
\setval{case/svpscan/gmt_idisp_pc22/kt30/tfock}{8}
\setval{case/svpscan/gmt_idisp_pc22/kt30/th}{0.0}
\setval{case/svpscan/gmt_idisp_pc22/kt30/tlast}{1}
\setval{case/svpscan/gmt_idisp_pc22/kt30/tnonfock}{1}
\setval{case/svpscan/gmt_idisp_pc22/kt40/E}{-618.1306}
\setval{case/svpscan/gmt_idisp_pc22/kt40/N}{11}
\setval{case/svpscan/gmt_idisp_pc22/kt40/Nn}{6}
\setval{case/svpscan/gmt_idisp_pc22/kt40/Nw}{5}
\setval{case/svpscan/gmt_idisp_pc22/kt40/gn}{0.0}
\setval{case/svpscan/gmt_idisp_pc22/kt40/gsw}{0.0}
\setval{case/svpscan/gmt_idisp_pc22/kt40/nao}{304}
\setval{case/svpscan/gmt_idisp_pc22/kt40/status}{converged}
\setval{case/svpscan/gmt_idisp_pc22/kt40/t}{10}
\setval{case/svpscan/gmt_idisp_pc22/kt40/tfirst}{1}
\setval{case/svpscan/gmt_idisp_pc22/kt40/tfock}{8}
\setval{case/svpscan/gmt_idisp_pc22/kt40/th}{0.0}
\setval{case/svpscan/gmt_idisp_pc22/kt40/tlast}{1}
\setval{case/svpscan/gmt_idisp_pc22/kt40/tnonfock}{2}
\setval{case/svpscan/gmt_idisp_pc22/kt8/E}{-618.1306}
\setval{case/svpscan/gmt_idisp_pc22/kt8/N}{11}
\setval{case/svpscan/gmt_idisp_pc22/kt8/Nn}{6}
\setval{case/svpscan/gmt_idisp_pc22/kt8/Nw}{5}
\setval{case/svpscan/gmt_idisp_pc22/kt8/gn}{0.0}
\setval{case/svpscan/gmt_idisp_pc22/kt8/gsw}{0.0}
\setval{case/svpscan/gmt_idisp_pc22/kt8/nao}{304}
\setval{case/svpscan/gmt_idisp_pc22/kt8/status}{converged}
\setval{case/svpscan/gmt_idisp_pc22/kt8/t}{10}
\setval{case/svpscan/gmt_idisp_pc22/kt8/tfirst}{1}
\setval{case/svpscan/gmt_idisp_pc22/kt8/tfock}{8}
\setval{case/svpscan/gmt_idisp_pc22/kt8/th}{0.0}
\setval{case/svpscan/gmt_idisp_pc22/kt8/tlast}{1}
\setval{case/svpscan/gmt_idisp_pc22/kt8/tnonfock}{1}
\setval{case/svpscan/gmt_idisp_pc22/kt80/E}{-618.1306}
\setval{case/svpscan/gmt_idisp_pc22/kt80/N}{11}
\setval{case/svpscan/gmt_idisp_pc22/kt80/Nn}{6}
\setval{case/svpscan/gmt_idisp_pc22/kt80/Nw}{5}
\setval{case/svpscan/gmt_idisp_pc22/kt80/gn}{0.0}
\setval{case/svpscan/gmt_idisp_pc22/kt80/gsw}{0.0}
\setval{case/svpscan/gmt_idisp_pc22/kt80/nao}{304}
\setval{case/svpscan/gmt_idisp_pc22/kt80/status}{converged}
\setval{case/svpscan/gmt_idisp_pc22/kt80/t}{9}
\setval{case/svpscan/gmt_idisp_pc22/kt80/tfirst}{1}
\setval{case/svpscan/gmt_idisp_pc22/kt80/tfock}{8}
\setval{case/svpscan/gmt_idisp_pc22/kt80/th}{0.0}
\setval{case/svpscan/gmt_idisp_pc22/kt80/tlast}{1}
\setval{case/svpscan/gmt_idisp_pc22/kt80/tnonfock}{1}
\setval{case/svpscan/gmt_isol24_i1p/diis/E}{-1314.2666}
\setval{case/svpscan/gmt_isol24_i1p/diis/N}{18}
\setval{case/svpscan/gmt_isol24_i1p/diis/gn}{0.0}
\setval{case/svpscan/gmt_isol24_i1p/diis/nao}{630}
\setval{case/svpscan/gmt_isol24_i1p/diis/status}{converged}
\setval{case/svpscan/gmt_isol24_i1p/diis/t}{23}
\setval{case/svpscan/gmt_isol24_i1p/diis/tfirst}{2}
\setval{case/svpscan/gmt_isol24_i1p/diis/tfock}{22}
\setval{case/svpscan/gmt_isol24_i1p/diis/th}{0.0}
\setval{case/svpscan/gmt_isol24_i1p/diis/tlast}{1}
\setval{case/svpscan/gmt_isol24_i1p/diis/tnonfock}{0}
\setval{case/svpscan/gmt_isol24_i1p/kt0/E}{-1314.2666}
\setval{case/svpscan/gmt_isol24_i1p/kt0/N}{13}
\setval{case/svpscan/gmt_isol24_i1p/kt0/Nn}{6}
\setval{case/svpscan/gmt_isol24_i1p/kt0/Nw}{7}
\setval{case/svpscan/gmt_isol24_i1p/kt0/gn}{0.0}
\setval{case/svpscan/gmt_isol24_i1p/kt0/gsw}{0.0}
\setval{case/svpscan/gmt_isol24_i1p/kt0/nao}{630}
\setval{case/svpscan/gmt_isol24_i1p/kt0/status}{converged}
\setval{case/svpscan/gmt_isol24_i1p/kt0/t}{22}
\setval{case/svpscan/gmt_isol24_i1p/kt0/tfirst}{1}
\setval{case/svpscan/gmt_isol24_i1p/kt0/tfock}{16}
\setval{case/svpscan/gmt_isol24_i1p/kt0/th}{0.0}
\setval{case/svpscan/gmt_isol24_i1p/kt0/tlast}{1}
\setval{case/svpscan/gmt_isol24_i1p/kt0/tnonfock}{5}
\setval{case/svpscan/gmt_isol24_i1p/kt10/E}{-1314.2666}
\setval{case/svpscan/gmt_isol24_i1p/kt10/N}{13}
\setval{case/svpscan/gmt_isol24_i1p/kt10/Nn}{6}
\setval{case/svpscan/gmt_isol24_i1p/kt10/Nw}{7}
\setval{case/svpscan/gmt_isol24_i1p/kt10/gn}{0.0}
\setval{case/svpscan/gmt_isol24_i1p/kt10/gsw}{0.0}
\setval{case/svpscan/gmt_isol24_i1p/kt10/nao}{630}
\setval{case/svpscan/gmt_isol24_i1p/kt10/status}{converged}
\setval{case/svpscan/gmt_isol24_i1p/kt10/t}{18}
\setval{case/svpscan/gmt_isol24_i1p/kt10/tfirst}{1}
\setval{case/svpscan/gmt_isol24_i1p/kt10/tfock}{16}
\setval{case/svpscan/gmt_isol24_i1p/kt10/th}{0.0}
\setval{case/svpscan/gmt_isol24_i1p/kt10/tlast}{1}
\setval{case/svpscan/gmt_isol24_i1p/kt10/tnonfock}{2}
\setval{case/svpscan/gmt_isol24_i1p/kt20/E}{-1314.2666}
\setval{case/svpscan/gmt_isol24_i1p/kt20/N}{13}
\setval{case/svpscan/gmt_isol24_i1p/kt20/Nn}{6}
\setval{case/svpscan/gmt_isol24_i1p/kt20/Nw}{7}
\setval{case/svpscan/gmt_isol24_i1p/kt20/gn}{0.0}
\setval{case/svpscan/gmt_isol24_i1p/kt20/gsw}{0.0}
\setval{case/svpscan/gmt_isol24_i1p/kt20/nao}{630}
\setval{case/svpscan/gmt_isol24_i1p/kt20/status}{converged}
\setval{case/svpscan/gmt_isol24_i1p/kt20/t}{19}
\setval{case/svpscan/gmt_isol24_i1p/kt20/tfirst}{1}
\setval{case/svpscan/gmt_isol24_i1p/kt20/tfock}{17}
\setval{case/svpscan/gmt_isol24_i1p/kt20/th}{0.0}
\setval{case/svpscan/gmt_isol24_i1p/kt20/tlast}{1}
\setval{case/svpscan/gmt_isol24_i1p/kt20/tnonfock}{2}
\setval{case/svpscan/gmt_isol24_i1p/kt30/E}{-1314.2666}
\setval{case/svpscan/gmt_isol24_i1p/kt30/N}{13}
\setval{case/svpscan/gmt_isol24_i1p/kt30/Nn}{6}
\setval{case/svpscan/gmt_isol24_i1p/kt30/Nw}{7}
\setval{case/svpscan/gmt_isol24_i1p/kt30/gn}{0.0}
\setval{case/svpscan/gmt_isol24_i1p/kt30/gsw}{0.0}
\setval{case/svpscan/gmt_isol24_i1p/kt30/nao}{630}
\setval{case/svpscan/gmt_isol24_i1p/kt30/status}{converged}
\setval{case/svpscan/gmt_isol24_i1p/kt30/t}{20}
\setval{case/svpscan/gmt_isol24_i1p/kt30/tfirst}{1}
\setval{case/svpscan/gmt_isol24_i1p/kt30/tfock}{18}
\setval{case/svpscan/gmt_isol24_i1p/kt30/th}{0.0}
\setval{case/svpscan/gmt_isol24_i1p/kt30/tlast}{1}
\setval{case/svpscan/gmt_isol24_i1p/kt30/tnonfock}{2}
\setval{case/svpscan/gmt_isol24_i1p/kt40/E}{-1314.2666}
\setval{case/svpscan/gmt_isol24_i1p/kt40/N}{13}
\setval{case/svpscan/gmt_isol24_i1p/kt40/Nn}{6}
\setval{case/svpscan/gmt_isol24_i1p/kt40/Nw}{7}
\setval{case/svpscan/gmt_isol24_i1p/kt40/gn}{0.0}
\setval{case/svpscan/gmt_isol24_i1p/kt40/gsw}{0.0}
\setval{case/svpscan/gmt_isol24_i1p/kt40/nao}{630}
\setval{case/svpscan/gmt_isol24_i1p/kt40/status}{converged}
\setval{case/svpscan/gmt_isol24_i1p/kt40/t}{18}
\setval{case/svpscan/gmt_isol24_i1p/kt40/tfirst}{1}
\setval{case/svpscan/gmt_isol24_i1p/kt40/tfock}{16}
\setval{case/svpscan/gmt_isol24_i1p/kt40/th}{0.0}
\setval{case/svpscan/gmt_isol24_i1p/kt40/tlast}{1}
\setval{case/svpscan/gmt_isol24_i1p/kt40/tnonfock}{2}
\setval{case/svpscan/gmt_isol24_i1p/kt8/E}{-1314.2666}
\setval{case/svpscan/gmt_isol24_i1p/kt8/N}{13}
\setval{case/svpscan/gmt_isol24_i1p/kt8/Nn}{6}
\setval{case/svpscan/gmt_isol24_i1p/kt8/Nw}{7}
\setval{case/svpscan/gmt_isol24_i1p/kt8/gn}{0.0}
\setval{case/svpscan/gmt_isol24_i1p/kt8/gsw}{0.0}
\setval{case/svpscan/gmt_isol24_i1p/kt8/nao}{630}
\setval{case/svpscan/gmt_isol24_i1p/kt8/status}{converged}
\setval{case/svpscan/gmt_isol24_i1p/kt8/t}{20}
\setval{case/svpscan/gmt_isol24_i1p/kt8/tfirst}{1}
\setval{case/svpscan/gmt_isol24_i1p/kt8/tfock}{17}
\setval{case/svpscan/gmt_isol24_i1p/kt8/th}{0.0}
\setval{case/svpscan/gmt_isol24_i1p/kt8/tlast}{1}
\setval{case/svpscan/gmt_isol24_i1p/kt8/tnonfock}{3}
\setval{case/svpscan/gmt_isol24_i1p/kt80/E}{-1314.2666}
\setval{case/svpscan/gmt_isol24_i1p/kt80/N}{13}
\setval{case/svpscan/gmt_isol24_i1p/kt80/Nn}{6}
\setval{case/svpscan/gmt_isol24_i1p/kt80/Nw}{7}
\setval{case/svpscan/gmt_isol24_i1p/kt80/gn}{0.0}
\setval{case/svpscan/gmt_isol24_i1p/kt80/gsw}{0.0}
\setval{case/svpscan/gmt_isol24_i1p/kt80/nao}{630}
\setval{case/svpscan/gmt_isol24_i1p/kt80/status}{converged}
\setval{case/svpscan/gmt_isol24_i1p/kt80/t}{18}
\setval{case/svpscan/gmt_isol24_i1p/kt80/tfirst}{2}
\setval{case/svpscan/gmt_isol24_i1p/kt80/tfock}{16}
\setval{case/svpscan/gmt_isol24_i1p/kt80/th}{0.0}
\setval{case/svpscan/gmt_isol24_i1p/kt80/tlast}{1}
\setval{case/svpscan/gmt_isol24_i1p/kt80/tnonfock}{2}
\setval{case/svpscan/gmt_isol24_i7p/diis/E}{-853.7703}
\setval{case/svpscan/gmt_isol24_i7p/diis/N}{15}
\setval{case/svpscan/gmt_isol24_i7p/diis/gn}{0.0}
\setval{case/svpscan/gmt_isol24_i7p/diis/nao}{444}
\setval{case/svpscan/gmt_isol24_i7p/diis/status}{converged}
\setval{case/svpscan/gmt_isol24_i7p/diis/t}{12}
\setval{case/svpscan/gmt_isol24_i7p/diis/tfirst}{1}
\setval{case/svpscan/gmt_isol24_i7p/diis/tfock}{12}
\setval{case/svpscan/gmt_isol24_i7p/diis/th}{0.0}
\setval{case/svpscan/gmt_isol24_i7p/diis/tlast}{1}
\setval{case/svpscan/gmt_isol24_i7p/diis/tnonfock}{0}
\setval{case/svpscan/gmt_isol24_i7p/kt0/E}{-853.7703}
\setval{case/svpscan/gmt_isol24_i7p/kt0/N}{12}
\setval{case/svpscan/gmt_isol24_i7p/kt0/Nn}{5}
\setval{case/svpscan/gmt_isol24_i7p/kt0/Nw}{7}
\setval{case/svpscan/gmt_isol24_i7p/kt0/gn}{0.0}
\setval{case/svpscan/gmt_isol24_i7p/kt0/gsw}{0.0}
\setval{case/svpscan/gmt_isol24_i7p/kt0/nao}{444}
\setval{case/svpscan/gmt_isol24_i7p/kt0/status}{converged}
\setval{case/svpscan/gmt_isol24_i7p/kt0/t}{15}
\setval{case/svpscan/gmt_isol24_i7p/kt0/tfirst}{1}
\setval{case/svpscan/gmt_isol24_i7p/kt0/tfock}{10}
\setval{case/svpscan/gmt_isol24_i7p/kt0/th}{0.0}
\setval{case/svpscan/gmt_isol24_i7p/kt0/tlast}{1}
\setval{case/svpscan/gmt_isol24_i7p/kt0/tnonfock}{5}
\setval{case/svpscan/gmt_isol24_i7p/kt10/E}{-853.7703}
\setval{case/svpscan/gmt_isol24_i7p/kt10/N}{12}
\setval{case/svpscan/gmt_isol24_i7p/kt10/Nn}{5}
\setval{case/svpscan/gmt_isol24_i7p/kt10/Nw}{7}
\setval{case/svpscan/gmt_isol24_i7p/kt10/gn}{0.0}
\setval{case/svpscan/gmt_isol24_i7p/kt10/gsw}{0.0}
\setval{case/svpscan/gmt_isol24_i7p/kt10/nao}{444}
\setval{case/svpscan/gmt_isol24_i7p/kt10/status}{converged}
\setval{case/svpscan/gmt_isol24_i7p/kt10/t}{12}
\setval{case/svpscan/gmt_isol24_i7p/kt10/tfirst}{1}
\setval{case/svpscan/gmt_isol24_i7p/kt10/tfock}{10}
\setval{case/svpscan/gmt_isol24_i7p/kt10/th}{0.0}
\setval{case/svpscan/gmt_isol24_i7p/kt10/tlast}{1}
\setval{case/svpscan/gmt_isol24_i7p/kt10/tnonfock}{2}
\setval{case/svpscan/gmt_isol24_i7p/kt20/E}{-853.7703}
\setval{case/svpscan/gmt_isol24_i7p/kt20/N}{12}
\setval{case/svpscan/gmt_isol24_i7p/kt20/Nn}{5}
\setval{case/svpscan/gmt_isol24_i7p/kt20/Nw}{7}
\setval{case/svpscan/gmt_isol24_i7p/kt20/gn}{0.0}
\setval{case/svpscan/gmt_isol24_i7p/kt20/gsw}{0.0}
\setval{case/svpscan/gmt_isol24_i7p/kt20/nao}{444}
\setval{case/svpscan/gmt_isol24_i7p/kt20/status}{converged}
\setval{case/svpscan/gmt_isol24_i7p/kt20/t}{11}
\setval{case/svpscan/gmt_isol24_i7p/kt20/tfirst}{1}
\setval{case/svpscan/gmt_isol24_i7p/kt20/tfock}{10}
\setval{case/svpscan/gmt_isol24_i7p/kt20/th}{0.0}
\setval{case/svpscan/gmt_isol24_i7p/kt20/tlast}{1}
\setval{case/svpscan/gmt_isol24_i7p/kt20/tnonfock}{1}
\setval{case/svpscan/gmt_isol24_i7p/kt30/E}{-853.7703}
\setval{case/svpscan/gmt_isol24_i7p/kt30/N}{12}
\setval{case/svpscan/gmt_isol24_i7p/kt30/Nn}{5}
\setval{case/svpscan/gmt_isol24_i7p/kt30/Nw}{7}
\setval{case/svpscan/gmt_isol24_i7p/kt30/gn}{0.0}
\setval{case/svpscan/gmt_isol24_i7p/kt30/gsw}{0.0}
\setval{case/svpscan/gmt_isol24_i7p/kt30/nao}{444}
\setval{case/svpscan/gmt_isol24_i7p/kt30/status}{converged}
\setval{case/svpscan/gmt_isol24_i7p/kt30/t}{11}
\setval{case/svpscan/gmt_isol24_i7p/kt30/tfirst}{1}
\setval{case/svpscan/gmt_isol24_i7p/kt30/tfock}{10}
\setval{case/svpscan/gmt_isol24_i7p/kt30/th}{0.0}
\setval{case/svpscan/gmt_isol24_i7p/kt30/tlast}{1}
\setval{case/svpscan/gmt_isol24_i7p/kt30/tnonfock}{1}
\setval{case/svpscan/gmt_isol24_i7p/kt40/E}{-853.7703}
\setval{case/svpscan/gmt_isol24_i7p/kt40/N}{12}
\setval{case/svpscan/gmt_isol24_i7p/kt40/Nn}{5}
\setval{case/svpscan/gmt_isol24_i7p/kt40/Nw}{7}
\setval{case/svpscan/gmt_isol24_i7p/kt40/gn}{0.0}
\setval{case/svpscan/gmt_isol24_i7p/kt40/gsw}{0.0}
\setval{case/svpscan/gmt_isol24_i7p/kt40/nao}{444}
\setval{case/svpscan/gmt_isol24_i7p/kt40/status}{converged}
\setval{case/svpscan/gmt_isol24_i7p/kt40/t}{12}
\setval{case/svpscan/gmt_isol24_i7p/kt40/tfirst}{1}
\setval{case/svpscan/gmt_isol24_i7p/kt40/tfock}{11}
\setval{case/svpscan/gmt_isol24_i7p/kt40/th}{0.0}
\setval{case/svpscan/gmt_isol24_i7p/kt40/tlast}{1}
\setval{case/svpscan/gmt_isol24_i7p/kt40/tnonfock}{1}
\setval{case/svpscan/gmt_isol24_i7p/kt8/E}{-853.7703}
\setval{case/svpscan/gmt_isol24_i7p/kt8/N}{12}
\setval{case/svpscan/gmt_isol24_i7p/kt8/Nn}{5}
\setval{case/svpscan/gmt_isol24_i7p/kt8/Nw}{7}
\setval{case/svpscan/gmt_isol24_i7p/kt8/gn}{0.0}
\setval{case/svpscan/gmt_isol24_i7p/kt8/gsw}{0.0}
\setval{case/svpscan/gmt_isol24_i7p/kt8/nao}{444}
\setval{case/svpscan/gmt_isol24_i7p/kt8/status}{converged}
\setval{case/svpscan/gmt_isol24_i7p/kt8/t}{12}
\setval{case/svpscan/gmt_isol24_i7p/kt8/tfirst}{2}
\setval{case/svpscan/gmt_isol24_i7p/kt8/tfock}{11}
\setval{case/svpscan/gmt_isol24_i7p/kt8/th}{0.0}
\setval{case/svpscan/gmt_isol24_i7p/kt8/tlast}{1}
\setval{case/svpscan/gmt_isol24_i7p/kt8/tnonfock}{2}
\setval{case/svpscan/gmt_isol24_i7p/kt80/E}{-853.7703}
\setval{case/svpscan/gmt_isol24_i7p/kt80/N}{12}
\setval{case/svpscan/gmt_isol24_i7p/kt80/Nn}{5}
\setval{case/svpscan/gmt_isol24_i7p/kt80/Nw}{7}
\setval{case/svpscan/gmt_isol24_i7p/kt80/gn}{0.0}
\setval{case/svpscan/gmt_isol24_i7p/kt80/gsw}{0.0}
\setval{case/svpscan/gmt_isol24_i7p/kt80/nao}{444}
\setval{case/svpscan/gmt_isol24_i7p/kt80/status}{converged}
\setval{case/svpscan/gmt_isol24_i7p/kt80/t}{11}
\setval{case/svpscan/gmt_isol24_i7p/kt80/tfirst}{1}
\setval{case/svpscan/gmt_isol24_i7p/kt80/tfock}{10}
\setval{case/svpscan/gmt_isol24_i7p/kt80/th}{0.0}
\setval{case/svpscan/gmt_isol24_i7p/kt80/tlast}{1}
\setval{case/svpscan/gmt_isol24_i7p/kt80/tnonfock}{1}
\setval{case/svpscan/gmt_rse43_e42/diis/E}{-283.9082}
\setval{case/svpscan/gmt_rse43_e42/diis/N}{14}
\setval{case/svpscan/gmt_rse43_e42/diis/gn}{0.0}
\setval{case/svpscan/gmt_rse43_e42/diis/nao}{95}
\setval{case/svpscan/gmt_rse43_e42/diis/status}{converged}
\setval{case/svpscan/gmt_rse43_e42/diis/t}{9}
\setval{case/svpscan/gmt_rse43_e42/diis/tfirst}{1}
\setval{case/svpscan/gmt_rse43_e42/diis/tfock}{9}
\setval{case/svpscan/gmt_rse43_e42/diis/th}{0.0}
\setval{case/svpscan/gmt_rse43_e42/diis/tlast}{1}
\setval{case/svpscan/gmt_rse43_e42/diis/tnonfock}{0}
\setval{case/svpscan/gmt_rse43_e42/kt0/E}{-283.9082}
\setval{case/svpscan/gmt_rse43_e42/kt0/N}{13}
\setval{case/svpscan/gmt_rse43_e42/kt0/Nn}{7}
\setval{case/svpscan/gmt_rse43_e42/kt0/Nw}{6}
\setval{case/svpscan/gmt_rse43_e42/kt0/gn}{0.0}
\setval{case/svpscan/gmt_rse43_e42/kt0/gsw}{0.0}
\setval{case/svpscan/gmt_rse43_e42/kt0/nao}{95}
\setval{case/svpscan/gmt_rse43_e42/kt0/status}{converged}
\setval{case/svpscan/gmt_rse43_e42/kt0/t}{13}
\setval{case/svpscan/gmt_rse43_e42/kt0/tfirst}{0}
\setval{case/svpscan/gmt_rse43_e42/kt0/tfock}{8}
\setval{case/svpscan/gmt_rse43_e42/kt0/th}{0.0}
\setval{case/svpscan/gmt_rse43_e42/kt0/tlast}{1}
\setval{case/svpscan/gmt_rse43_e42/kt0/tnonfock}{5}
\setval{case/svpscan/gmt_rse43_e42/kt10/E}{-283.9082}
\setval{case/svpscan/gmt_rse43_e42/kt10/N}{12}
\setval{case/svpscan/gmt_rse43_e42/kt10/Nn}{6}
\setval{case/svpscan/gmt_rse43_e42/kt10/Nw}{6}
\setval{case/svpscan/gmt_rse43_e42/kt10/gn}{0.0}
\setval{case/svpscan/gmt_rse43_e42/kt10/gsw}{0.0}
\setval{case/svpscan/gmt_rse43_e42/kt10/nao}{95}
\setval{case/svpscan/gmt_rse43_e42/kt10/status}{converged}
\setval{case/svpscan/gmt_rse43_e42/kt10/t}{8}
\setval{case/svpscan/gmt_rse43_e42/kt10/tfirst}{0}
\setval{case/svpscan/gmt_rse43_e42/kt10/tfock}{7}
\setval{case/svpscan/gmt_rse43_e42/kt10/th}{0.0}
\setval{case/svpscan/gmt_rse43_e42/kt10/tlast}{1}
\setval{case/svpscan/gmt_rse43_e42/kt10/tnonfock}{1}
\setval{case/svpscan/gmt_rse43_e42/kt20/E}{-283.9082}
\setval{case/svpscan/gmt_rse43_e42/kt20/N}{12}
\setval{case/svpscan/gmt_rse43_e42/kt20/Nn}{6}
\setval{case/svpscan/gmt_rse43_e42/kt20/Nw}{6}
\setval{case/svpscan/gmt_rse43_e42/kt20/gn}{0.0}
\setval{case/svpscan/gmt_rse43_e42/kt20/gsw}{0.0}
\setval{case/svpscan/gmt_rse43_e42/kt20/nao}{95}
\setval{case/svpscan/gmt_rse43_e42/kt20/status}{converged}
\setval{case/svpscan/gmt_rse43_e42/kt20/t}{11}
\setval{case/svpscan/gmt_rse43_e42/kt20/tfirst}{1}
\setval{case/svpscan/gmt_rse43_e42/kt20/tfock}{9}
\setval{case/svpscan/gmt_rse43_e42/kt20/th}{0.0}
\setval{case/svpscan/gmt_rse43_e42/kt20/tlast}{1}
\setval{case/svpscan/gmt_rse43_e42/kt20/tnonfock}{2}
\setval{case/svpscan/gmt_rse43_e42/kt30/E}{-283.9082}
\setval{case/svpscan/gmt_rse43_e42/kt30/N}{12}
\setval{case/svpscan/gmt_rse43_e42/kt30/Nn}{6}
\setval{case/svpscan/gmt_rse43_e42/kt30/Nw}{6}
\setval{case/svpscan/gmt_rse43_e42/kt30/gn}{0.0}
\setval{case/svpscan/gmt_rse43_e42/kt30/gsw}{0.0}
\setval{case/svpscan/gmt_rse43_e42/kt30/nao}{95}
\setval{case/svpscan/gmt_rse43_e42/kt30/status}{converged}
\setval{case/svpscan/gmt_rse43_e42/kt30/t}{9}
\setval{case/svpscan/gmt_rse43_e42/kt30/tfirst}{1}
\setval{case/svpscan/gmt_rse43_e42/kt30/tfock}{8}
\setval{case/svpscan/gmt_rse43_e42/kt30/th}{0.0}
\setval{case/svpscan/gmt_rse43_e42/kt30/tlast}{1}
\setval{case/svpscan/gmt_rse43_e42/kt30/tnonfock}{1}
\setval{case/svpscan/gmt_rse43_e42/kt40/E}{-283.9082}
\setval{case/svpscan/gmt_rse43_e42/kt40/N}{12}
\setval{case/svpscan/gmt_rse43_e42/kt40/Nn}{6}
\setval{case/svpscan/gmt_rse43_e42/kt40/Nw}{6}
\setval{case/svpscan/gmt_rse43_e42/kt40/gn}{0.0}
\setval{case/svpscan/gmt_rse43_e42/kt40/gsw}{0.0}
\setval{case/svpscan/gmt_rse43_e42/kt40/nao}{95}
\setval{case/svpscan/gmt_rse43_e42/kt40/status}{converged}
\setval{case/svpscan/gmt_rse43_e42/kt40/t}{9}
\setval{case/svpscan/gmt_rse43_e42/kt40/tfirst}{0}
\setval{case/svpscan/gmt_rse43_e42/kt40/tfock}{7}
\setval{case/svpscan/gmt_rse43_e42/kt40/th}{0.0}
\setval{case/svpscan/gmt_rse43_e42/kt40/tlast}{1}
\setval{case/svpscan/gmt_rse43_e42/kt40/tnonfock}{1}
\setval{case/svpscan/gmt_rse43_e42/kt8/E}{-283.9082}
\setval{case/svpscan/gmt_rse43_e42/kt8/N}{12}
\setval{case/svpscan/gmt_rse43_e42/kt8/Nn}{6}
\setval{case/svpscan/gmt_rse43_e42/kt8/Nw}{6}
\setval{case/svpscan/gmt_rse43_e42/kt8/gn}{0.0}
\setval{case/svpscan/gmt_rse43_e42/kt8/gsw}{0.0}
\setval{case/svpscan/gmt_rse43_e42/kt8/nao}{95}
\setval{case/svpscan/gmt_rse43_e42/kt8/status}{converged}
\setval{case/svpscan/gmt_rse43_e42/kt8/t}{8}
\setval{case/svpscan/gmt_rse43_e42/kt8/tfirst}{1}
\setval{case/svpscan/gmt_rse43_e42/kt8/tfock}{7}
\setval{case/svpscan/gmt_rse43_e42/kt8/th}{0.0}
\setval{case/svpscan/gmt_rse43_e42/kt8/tlast}{0}
\setval{case/svpscan/gmt_rse43_e42/kt8/tnonfock}{1}
\setval{case/svpscan/gmt_rse43_e42/kt80/E}{-283.9082}
\setval{case/svpscan/gmt_rse43_e42/kt80/N}{12}
\setval{case/svpscan/gmt_rse43_e42/kt80/Nn}{6}
\setval{case/svpscan/gmt_rse43_e42/kt80/Nw}{6}
\setval{case/svpscan/gmt_rse43_e42/kt80/gn}{0.0}
\setval{case/svpscan/gmt_rse43_e42/kt80/gsw}{0.0}
\setval{case/svpscan/gmt_rse43_e42/kt80/nao}{95}
\setval{case/svpscan/gmt_rse43_e42/kt80/status}{converged}
\setval{case/svpscan/gmt_rse43_e42/kt80/t}{8}
\setval{case/svpscan/gmt_rse43_e42/kt80/tfirst}{0}
\setval{case/svpscan/gmt_rse43_e42/kt80/tfock}{7}
\setval{case/svpscan/gmt_rse43_e42/kt80/th}{0.0}
\setval{case/svpscan/gmt_rse43_e42/kt80/tlast}{1}
\setval{case/svpscan/gmt_rse43_e42/kt80/tnonfock}{1}
\setval{case/svpscan/gmt_rse43_p19/diis/E}{-156.2370}
\setval{case/svpscan/gmt_rse43_p19/diis/N}{14}
\setval{case/svpscan/gmt_rse43_p19/diis/gn}{0.0}
\setval{case/svpscan/gmt_rse43_p19/diis/nao}{91}
\setval{case/svpscan/gmt_rse43_p19/diis/status}{converged}
\setval{case/svpscan/gmt_rse43_p19/diis/t}{8}
\setval{case/svpscan/gmt_rse43_p19/diis/tfirst}{1}
\setval{case/svpscan/gmt_rse43_p19/diis/tfock}{8}
\setval{case/svpscan/gmt_rse43_p19/diis/th}{0.0}
\setval{case/svpscan/gmt_rse43_p19/diis/tlast}{1}
\setval{case/svpscan/gmt_rse43_p19/diis/tnonfock}{0}
\setval{case/svpscan/gmt_rse43_p19/kt0/E}{-156.2370}
\setval{case/svpscan/gmt_rse43_p19/kt0/N}{11}
\setval{case/svpscan/gmt_rse43_p19/kt0/Nn}{7}
\setval{case/svpscan/gmt_rse43_p19/kt0/Nw}{4}
\setval{case/svpscan/gmt_rse43_p19/kt0/gn}{0.0}
\setval{case/svpscan/gmt_rse43_p19/kt0/gsw}{0.0}
\setval{case/svpscan/gmt_rse43_p19/kt0/nao}{91}
\setval{case/svpscan/gmt_rse43_p19/kt0/status}{converged}
\setval{case/svpscan/gmt_rse43_p19/kt0/t}{9}
\setval{case/svpscan/gmt_rse43_p19/kt0/tfirst}{1}
\setval{case/svpscan/gmt_rse43_p19/kt0/tfock}{7}
\setval{case/svpscan/gmt_rse43_p19/kt0/th}{0.0}
\setval{case/svpscan/gmt_rse43_p19/kt0/tlast}{1}
\setval{case/svpscan/gmt_rse43_p19/kt0/tnonfock}{2}
\setval{case/svpscan/gmt_rse43_p19/kt10/E}{-156.2370}
\setval{case/svpscan/gmt_rse43_p19/kt10/N}{12}
\setval{case/svpscan/gmt_rse43_p19/kt10/Nn}{8}
\setval{case/svpscan/gmt_rse43_p19/kt10/Nw}{4}
\setval{case/svpscan/gmt_rse43_p19/kt10/gn}{0.0}
\setval{case/svpscan/gmt_rse43_p19/kt10/gsw}{0.0}
\setval{case/svpscan/gmt_rse43_p19/kt10/nao}{91}
\setval{case/svpscan/gmt_rse43_p19/kt10/status}{converged}
\setval{case/svpscan/gmt_rse43_p19/kt10/t}{11}
\setval{case/svpscan/gmt_rse43_p19/kt10/tfirst}{1}
\setval{case/svpscan/gmt_rse43_p19/kt10/tfock}{8}
\setval{case/svpscan/gmt_rse43_p19/kt10/th}{0.0}
\setval{case/svpscan/gmt_rse43_p19/kt10/tlast}{1}
\setval{case/svpscan/gmt_rse43_p19/kt10/tnonfock}{2}
\setval{case/svpscan/gmt_rse43_p19/kt20/E}{-156.2370}
\setval{case/svpscan/gmt_rse43_p19/kt20/N}{11}
\setval{case/svpscan/gmt_rse43_p19/kt20/Nn}{7}
\setval{case/svpscan/gmt_rse43_p19/kt20/Nw}{4}
\setval{case/svpscan/gmt_rse43_p19/kt20/gn}{0.0}
\setval{case/svpscan/gmt_rse43_p19/kt20/gsw}{0.0}
\setval{case/svpscan/gmt_rse43_p19/kt20/nao}{91}
\setval{case/svpscan/gmt_rse43_p19/kt20/status}{converged}
\setval{case/svpscan/gmt_rse43_p19/kt20/t}{8}
\setval{case/svpscan/gmt_rse43_p19/kt20/tfirst}{1}
\setval{case/svpscan/gmt_rse43_p19/kt20/tfock}{7}
\setval{case/svpscan/gmt_rse43_p19/kt20/th}{0.0}
\setval{case/svpscan/gmt_rse43_p19/kt20/tlast}{1}
\setval{case/svpscan/gmt_rse43_p19/kt20/tnonfock}{2}
\setval{case/svpscan/gmt_rse43_p19/kt30/E}{-156.2370}
\setval{case/svpscan/gmt_rse43_p19/kt30/N}{11}
\setval{case/svpscan/gmt_rse43_p19/kt30/Nn}{7}
\setval{case/svpscan/gmt_rse43_p19/kt30/Nw}{4}
\setval{case/svpscan/gmt_rse43_p19/kt30/gn}{0.0}
\setval{case/svpscan/gmt_rse43_p19/kt30/gsw}{0.0}
\setval{case/svpscan/gmt_rse43_p19/kt30/nao}{91}
\setval{case/svpscan/gmt_rse43_p19/kt30/status}{converged}
\setval{case/svpscan/gmt_rse43_p19/kt30/t}{9}
\setval{case/svpscan/gmt_rse43_p19/kt30/tfirst}{1}
\setval{case/svpscan/gmt_rse43_p19/kt30/tfock}{7}
\setval{case/svpscan/gmt_rse43_p19/kt30/th}{0.0}
\setval{case/svpscan/gmt_rse43_p19/kt30/tlast}{1}
\setval{case/svpscan/gmt_rse43_p19/kt30/tnonfock}{2}
\setval{case/svpscan/gmt_rse43_p19/kt40/E}{-156.2370}
\setval{case/svpscan/gmt_rse43_p19/kt40/N}{11}
\setval{case/svpscan/gmt_rse43_p19/kt40/Nn}{7}
\setval{case/svpscan/gmt_rse43_p19/kt40/Nw}{4}
\setval{case/svpscan/gmt_rse43_p19/kt40/gn}{0.0}
\setval{case/svpscan/gmt_rse43_p19/kt40/gsw}{0.0}
\setval{case/svpscan/gmt_rse43_p19/kt40/nao}{91}
\setval{case/svpscan/gmt_rse43_p19/kt40/status}{converged}
\setval{case/svpscan/gmt_rse43_p19/kt40/t}{9}
\setval{case/svpscan/gmt_rse43_p19/kt40/tfirst}{1}
\setval{case/svpscan/gmt_rse43_p19/kt40/tfock}{7}
\setval{case/svpscan/gmt_rse43_p19/kt40/th}{0.0}
\setval{case/svpscan/gmt_rse43_p19/kt40/tlast}{1}
\setval{case/svpscan/gmt_rse43_p19/kt40/tnonfock}{2}
\setval{case/svpscan/gmt_rse43_p19/kt8/N}{4}
\setval{case/svpscan/gmt_rse43_p19/kt8/nao}{91}
\setval{case/svpscan/gmt_rse43_p19/kt8/status}{error}
\setval{case/svpscan/gmt_rse43_p19/kt8/t}{3}
\setval{case/svpscan/gmt_rse43_p19/kt8/tfirst}{1}
\setval{case/svpscan/gmt_rse43_p19/kt8/tfock}{3}
\setval{case/svpscan/gmt_rse43_p19/kt8/th}{0.0}
\setval{case/svpscan/gmt_rse43_p19/kt8/tlast}{1}
\setval{case/svpscan/gmt_rse43_p19/kt8/tnonfock}{0}
\setval{case/svpscan/gmt_rse43_p19/kt80/E}{-156.2370}
\setval{case/svpscan/gmt_rse43_p19/kt80/N}{11}
\setval{case/svpscan/gmt_rse43_p19/kt80/Nn}{7}
\setval{case/svpscan/gmt_rse43_p19/kt80/Nw}{4}
\setval{case/svpscan/gmt_rse43_p19/kt80/gn}{0.0}
\setval{case/svpscan/gmt_rse43_p19/kt80/gsw}{0.0}
\setval{case/svpscan/gmt_rse43_p19/kt80/nao}{91}
\setval{case/svpscan/gmt_rse43_p19/kt80/status}{converged}
\setval{case/svpscan/gmt_rse43_p19/kt80/t}{8}
\setval{case/svpscan/gmt_rse43_p19/kt80/tfirst}{1}
\setval{case/svpscan/gmt_rse43_p19/kt80/tfock}{6}
\setval{case/svpscan/gmt_rse43_p19/kt80/th}{0.0}
\setval{case/svpscan/gmt_rse43_p19/kt80/tlast}{1}
\setval{case/svpscan/gmt_rse43_p19/kt80/tnonfock}{2}
\setval{case/svpscan/gmt_rse43_p45/diis/E}{-196.7085}
\setval{case/svpscan/gmt_rse43_p45/diis/N}{14}
\setval{case/svpscan/gmt_rse43_p45/diis/gn}{0.0}
\setval{case/svpscan/gmt_rse43_p45/diis/nao}{125}
\setval{case/svpscan/gmt_rse43_p45/diis/status}{converged}
\setval{case/svpscan/gmt_rse43_p45/diis/t}{10}
\setval{case/svpscan/gmt_rse43_p45/diis/tfirst}{1}
\setval{case/svpscan/gmt_rse43_p45/diis/tfock}{10}
\setval{case/svpscan/gmt_rse43_p45/diis/th}{0.0}
\setval{case/svpscan/gmt_rse43_p45/diis/tlast}{1}
\setval{case/svpscan/gmt_rse43_p45/diis/tnonfock}{0}
\setval{case/svpscan/gmt_rse43_p45/kt0/E}{-196.7085}
\setval{case/svpscan/gmt_rse43_p45/kt0/N}{11}
\setval{case/svpscan/gmt_rse43_p45/kt0/Nn}{7}
\setval{case/svpscan/gmt_rse43_p45/kt0/Nw}{4}
\setval{case/svpscan/gmt_rse43_p45/kt0/gn}{0.0}
\setval{case/svpscan/gmt_rse43_p45/kt0/gsw}{0.0}
\setval{case/svpscan/gmt_rse43_p45/kt0/nao}{125}
\setval{case/svpscan/gmt_rse43_p45/kt0/status}{converged}
\setval{case/svpscan/gmt_rse43_p45/kt0/t}{12}
\setval{case/svpscan/gmt_rse43_p45/kt0/tfirst}{1}
\setval{case/svpscan/gmt_rse43_p45/kt0/tfock}{7}
\setval{case/svpscan/gmt_rse43_p45/kt0/th}{0.0}
\setval{case/svpscan/gmt_rse43_p45/kt0/tlast}{1}
\setval{case/svpscan/gmt_rse43_p45/kt0/tnonfock}{5}
\setval{case/svpscan/gmt_rse43_p45/kt10/E}{-196.7085}
\setval{case/svpscan/gmt_rse43_p45/kt10/N}{11}
\setval{case/svpscan/gmt_rse43_p45/kt10/Nn}{7}
\setval{case/svpscan/gmt_rse43_p45/kt10/Nw}{4}
\setval{case/svpscan/gmt_rse43_p45/kt10/gn}{0.0}
\setval{case/svpscan/gmt_rse43_p45/kt10/gsw}{0.0}
\setval{case/svpscan/gmt_rse43_p45/kt10/nao}{125}
\setval{case/svpscan/gmt_rse43_p45/kt10/status}{converged}
\setval{case/svpscan/gmt_rse43_p45/kt10/t}{9}
\setval{case/svpscan/gmt_rse43_p45/kt10/tfirst}{1}
\setval{case/svpscan/gmt_rse43_p45/kt10/tfock}{7}
\setval{case/svpscan/gmt_rse43_p45/kt10/th}{0.0}
\setval{case/svpscan/gmt_rse43_p45/kt10/tlast}{1}
\setval{case/svpscan/gmt_rse43_p45/kt10/tnonfock}{2}
\setval{case/svpscan/gmt_rse43_p45/kt20/E}{-196.7085}
\setval{case/svpscan/gmt_rse43_p45/kt20/N}{11}
\setval{case/svpscan/gmt_rse43_p45/kt20/Nn}{7}
\setval{case/svpscan/gmt_rse43_p45/kt20/Nw}{4}
\setval{case/svpscan/gmt_rse43_p45/kt20/gn}{0.0}
\setval{case/svpscan/gmt_rse43_p45/kt20/gsw}{0.0}
\setval{case/svpscan/gmt_rse43_p45/kt20/nao}{125}
\setval{case/svpscan/gmt_rse43_p45/kt20/status}{converged}
\setval{case/svpscan/gmt_rse43_p45/kt20/t}{9}
\setval{case/svpscan/gmt_rse43_p45/kt20/tfirst}{1}
\setval{case/svpscan/gmt_rse43_p45/kt20/tfock}{7}
\setval{case/svpscan/gmt_rse43_p45/kt20/th}{0.0}
\setval{case/svpscan/gmt_rse43_p45/kt20/tlast}{1}
\setval{case/svpscan/gmt_rse43_p45/kt20/tnonfock}{2}
\setval{case/svpscan/gmt_rse43_p45/kt30/E}{-196.7085}
\setval{case/svpscan/gmt_rse43_p45/kt30/N}{11}
\setval{case/svpscan/gmt_rse43_p45/kt30/Nn}{7}
\setval{case/svpscan/gmt_rse43_p45/kt30/Nw}{4}
\setval{case/svpscan/gmt_rse43_p45/kt30/gn}{0.0}
\setval{case/svpscan/gmt_rse43_p45/kt30/gsw}{0.0}
\setval{case/svpscan/gmt_rse43_p45/kt30/nao}{125}
\setval{case/svpscan/gmt_rse43_p45/kt30/status}{converged}
\setval{case/svpscan/gmt_rse43_p45/kt30/t}{9}
\setval{case/svpscan/gmt_rse43_p45/kt30/tfirst}{1}
\setval{case/svpscan/gmt_rse43_p45/kt30/tfock}{7}
\setval{case/svpscan/gmt_rse43_p45/kt30/th}{0.0}
\setval{case/svpscan/gmt_rse43_p45/kt30/tlast}{1}
\setval{case/svpscan/gmt_rse43_p45/kt30/tnonfock}{2}
\setval{case/svpscan/gmt_rse43_p45/kt40/E}{-196.7085}
\setval{case/svpscan/gmt_rse43_p45/kt40/N}{11}
\setval{case/svpscan/gmt_rse43_p45/kt40/Nn}{7}
\setval{case/svpscan/gmt_rse43_p45/kt40/Nw}{4}
\setval{case/svpscan/gmt_rse43_p45/kt40/gn}{0.0}
\setval{case/svpscan/gmt_rse43_p45/kt40/gsw}{0.0}
\setval{case/svpscan/gmt_rse43_p45/kt40/nao}{125}
\setval{case/svpscan/gmt_rse43_p45/kt40/status}{converged}
\setval{case/svpscan/gmt_rse43_p45/kt40/t}{9}
\setval{case/svpscan/gmt_rse43_p45/kt40/tfirst}{1}
\setval{case/svpscan/gmt_rse43_p45/kt40/tfock}{7}
\setval{case/svpscan/gmt_rse43_p45/kt40/th}{0.0}
\setval{case/svpscan/gmt_rse43_p45/kt40/tlast}{1}
\setval{case/svpscan/gmt_rse43_p45/kt40/tnonfock}{2}
\setval{case/svpscan/gmt_rse43_p45/kt8/N}{4}
\setval{case/svpscan/gmt_rse43_p45/kt8/nao}{125}
\setval{case/svpscan/gmt_rse43_p45/kt8/status}{error}
\setval{case/svpscan/gmt_rse43_p45/kt8/t}{2}
\setval{case/svpscan/gmt_rse43_p45/kt8/tfirst}{1}
\setval{case/svpscan/gmt_rse43_p45/kt8/tfock}{2}
\setval{case/svpscan/gmt_rse43_p45/kt8/th}{0.0}
\setval{case/svpscan/gmt_rse43_p45/kt8/tlast}{1}
\setval{case/svpscan/gmt_rse43_p45/kt8/tnonfock}{0}
\setval{case/svpscan/gmt_rse43_p45/kt80/E}{-196.7085}
\setval{case/svpscan/gmt_rse43_p45/kt80/N}{11}
\setval{case/svpscan/gmt_rse43_p45/kt80/Nn}{7}
\setval{case/svpscan/gmt_rse43_p45/kt80/Nw}{4}
\setval{case/svpscan/gmt_rse43_p45/kt80/gn}{0.0}
\setval{case/svpscan/gmt_rse43_p45/kt80/gsw}{0.0}
\setval{case/svpscan/gmt_rse43_p45/kt80/nao}{125}
\setval{case/svpscan/gmt_rse43_p45/kt80/status}{converged}
\setval{case/svpscan/gmt_rse43_p45/kt80/t}{11}
\setval{case/svpscan/gmt_rse43_p45/kt80/tfirst}{1}
\setval{case/svpscan/gmt_rse43_p45/kt80/tfock}{9}
\setval{case/svpscan/gmt_rse43_p45/kt80/th}{0.0}
\setval{case/svpscan/gmt_rse43_p45/kt80/tlast}{1}
\setval{case/svpscan/gmt_rse43_p45/kt80/tnonfock}{2}
\setval{case/svpscan/l7_c3gc_vertical_cation/diis/E}{-3000.7659}
\setval{case/svpscan/l7_c3gc_vertical_cation/diis/N}{52}
\setval{case/svpscan/l7_c3gc_vertical_cation/diis/gn}{0.0}
\setval{case/svpscan/l7_c3gc_vertical_cation/diis/nao}{1162}
\setval{case/svpscan/l7_c3gc_vertical_cation/diis/status}{converged}
\setval{case/svpscan/l7_c3gc_vertical_cation/diis/t}{201}
\setval{case/svpscan/l7_c3gc_vertical_cation/diis/tfirst}{5}
\setval{case/svpscan/l7_c3gc_vertical_cation/diis/tfock}{198}
\setval{case/svpscan/l7_c3gc_vertical_cation/diis/th}{0.1}
\setval{case/svpscan/l7_c3gc_vertical_cation/diis/tlast}{3}
\setval{case/svpscan/l7_c3gc_vertical_cation/diis/tnonfock}{3}
\setval{case/svpscan/l7_c3gc_vertical_cation/kt0/E}{-3000.7659}
\setval{case/svpscan/l7_c3gc_vertical_cation/kt0/N}{22}
\setval{case/svpscan/l7_c3gc_vertical_cation/kt0/Nn}{14}
\setval{case/svpscan/l7_c3gc_vertical_cation/kt0/Nw}{8}
\setval{case/svpscan/l7_c3gc_vertical_cation/kt0/gn}{0.0}
\setval{case/svpscan/l7_c3gc_vertical_cation/kt0/gsw}{0.0}
\setval{case/svpscan/l7_c3gc_vertical_cation/kt0/nao}{1162}
\setval{case/svpscan/l7_c3gc_vertical_cation/kt0/status}{converged}
\setval{case/svpscan/l7_c3gc_vertical_cation/kt0/t}{107}
\setval{case/svpscan/l7_c3gc_vertical_cation/kt0/tfirst}{5}
\setval{case/svpscan/l7_c3gc_vertical_cation/kt0/tfock}{92}
\setval{case/svpscan/l7_c3gc_vertical_cation/kt0/th}{0.0}
\setval{case/svpscan/l7_c3gc_vertical_cation/kt0/tlast}{2}
\setval{case/svpscan/l7_c3gc_vertical_cation/kt0/tnonfock}{15}
\setval{case/svpscan/l7_c3gc_vertical_cation/kt10/E}{-3000.7659}
\setval{case/svpscan/l7_c3gc_vertical_cation/kt10/N}{22}
\setval{case/svpscan/l7_c3gc_vertical_cation/kt10/Nn}{14}
\setval{case/svpscan/l7_c3gc_vertical_cation/kt10/Nw}{8}
\setval{case/svpscan/l7_c3gc_vertical_cation/kt10/gn}{0.0}
\setval{case/svpscan/l7_c3gc_vertical_cation/kt10/gsw}{0.0}
\setval{case/svpscan/l7_c3gc_vertical_cation/kt10/nao}{1162}
\setval{case/svpscan/l7_c3gc_vertical_cation/kt10/status}{converged}
\setval{case/svpscan/l7_c3gc_vertical_cation/kt10/t}{107}
\setval{case/svpscan/l7_c3gc_vertical_cation/kt10/tfirst}{5}
\setval{case/svpscan/l7_c3gc_vertical_cation/kt10/tfock}{93}
\setval{case/svpscan/l7_c3gc_vertical_cation/kt10/th}{0.0}
\setval{case/svpscan/l7_c3gc_vertical_cation/kt10/tlast}{3}
\setval{case/svpscan/l7_c3gc_vertical_cation/kt10/tnonfock}{14}
\setval{case/svpscan/l7_c3gc_vertical_cation/kt20/E}{-3000.7659}
\setval{case/svpscan/l7_c3gc_vertical_cation/kt20/N}{21}
\setval{case/svpscan/l7_c3gc_vertical_cation/kt20/Nn}{13}
\setval{case/svpscan/l7_c3gc_vertical_cation/kt20/Nw}{8}
\setval{case/svpscan/l7_c3gc_vertical_cation/kt20/gn}{0.0}
\setval{case/svpscan/l7_c3gc_vertical_cation/kt20/gsw}{0.0}
\setval{case/svpscan/l7_c3gc_vertical_cation/kt20/nao}{1162}
\setval{case/svpscan/l7_c3gc_vertical_cation/kt20/status}{converged}
\setval{case/svpscan/l7_c3gc_vertical_cation/kt20/t}{103}
\setval{case/svpscan/l7_c3gc_vertical_cation/kt20/tfirst}{5}
\setval{case/svpscan/l7_c3gc_vertical_cation/kt20/tfock}{90}
\setval{case/svpscan/l7_c3gc_vertical_cation/kt20/th}{0.0}
\setval{case/svpscan/l7_c3gc_vertical_cation/kt20/tlast}{3}
\setval{case/svpscan/l7_c3gc_vertical_cation/kt20/tnonfock}{13}
\setval{case/svpscan/l7_c3gc_vertical_cation/kt30/E}{-3000.7659}
\setval{case/svpscan/l7_c3gc_vertical_cation/kt30/N}{22}
\setval{case/svpscan/l7_c3gc_vertical_cation/kt30/Nn}{14}
\setval{case/svpscan/l7_c3gc_vertical_cation/kt30/Nw}{8}
\setval{case/svpscan/l7_c3gc_vertical_cation/kt30/gn}{0.0}
\setval{case/svpscan/l7_c3gc_vertical_cation/kt30/gsw}{0.0}
\setval{case/svpscan/l7_c3gc_vertical_cation/kt30/nao}{1162}
\setval{case/svpscan/l7_c3gc_vertical_cation/kt30/status}{converged}
\setval{case/svpscan/l7_c3gc_vertical_cation/kt30/t}{106}
\setval{case/svpscan/l7_c3gc_vertical_cation/kt30/tfirst}{5}
\setval{case/svpscan/l7_c3gc_vertical_cation/kt30/tfock}{92}
\setval{case/svpscan/l7_c3gc_vertical_cation/kt30/th}{0.0}
\setval{case/svpscan/l7_c3gc_vertical_cation/kt30/tlast}{2}
\setval{case/svpscan/l7_c3gc_vertical_cation/kt30/tnonfock}{14}
\setval{case/svpscan/l7_c3gc_vertical_cation/kt40/E}{-3000.7659}
\setval{case/svpscan/l7_c3gc_vertical_cation/kt40/N}{22}
\setval{case/svpscan/l7_c3gc_vertical_cation/kt40/Nn}{14}
\setval{case/svpscan/l7_c3gc_vertical_cation/kt40/Nw}{8}
\setval{case/svpscan/l7_c3gc_vertical_cation/kt40/gn}{0.0}
\setval{case/svpscan/l7_c3gc_vertical_cation/kt40/gsw}{0.0}
\setval{case/svpscan/l7_c3gc_vertical_cation/kt40/nao}{1162}
\setval{case/svpscan/l7_c3gc_vertical_cation/kt40/status}{converged}
\setval{case/svpscan/l7_c3gc_vertical_cation/kt40/t}{108}
\setval{case/svpscan/l7_c3gc_vertical_cation/kt40/tfirst}{6}
\setval{case/svpscan/l7_c3gc_vertical_cation/kt40/tfock}{93}
\setval{case/svpscan/l7_c3gc_vertical_cation/kt40/th}{0.0}
\setval{case/svpscan/l7_c3gc_vertical_cation/kt40/tlast}{2}
\setval{case/svpscan/l7_c3gc_vertical_cation/kt40/tnonfock}{15}
\setval{case/svpscan/l7_c3gc_vertical_cation/kt8/E}{-3000.7659}
\setval{case/svpscan/l7_c3gc_vertical_cation/kt8/N}{22}
\setval{case/svpscan/l7_c3gc_vertical_cation/kt8/Nn}{14}
\setval{case/svpscan/l7_c3gc_vertical_cation/kt8/Nw}{8}
\setval{case/svpscan/l7_c3gc_vertical_cation/kt8/gn}{0.0}
\setval{case/svpscan/l7_c3gc_vertical_cation/kt8/gsw}{0.0}
\setval{case/svpscan/l7_c3gc_vertical_cation/kt8/nao}{1162}
\setval{case/svpscan/l7_c3gc_vertical_cation/kt8/status}{converged}
\setval{case/svpscan/l7_c3gc_vertical_cation/kt8/t}{106}
\setval{case/svpscan/l7_c3gc_vertical_cation/kt8/tfirst}{5}
\setval{case/svpscan/l7_c3gc_vertical_cation/kt8/tfock}{93}
\setval{case/svpscan/l7_c3gc_vertical_cation/kt8/th}{0.0}
\setval{case/svpscan/l7_c3gc_vertical_cation/kt8/tlast}{3}
\setval{case/svpscan/l7_c3gc_vertical_cation/kt8/tnonfock}{13}
\setval{case/svpscan/l7_c3gc_vertical_cation/kt80/E}{-3000.7659}
\setval{case/svpscan/l7_c3gc_vertical_cation/kt80/N}{22}
\setval{case/svpscan/l7_c3gc_vertical_cation/kt80/Nn}{14}
\setval{case/svpscan/l7_c3gc_vertical_cation/kt80/Nw}{8}
\setval{case/svpscan/l7_c3gc_vertical_cation/kt80/gn}{0.0}
\setval{case/svpscan/l7_c3gc_vertical_cation/kt80/gsw}{0.0}
\setval{case/svpscan/l7_c3gc_vertical_cation/kt80/nao}{1162}
\setval{case/svpscan/l7_c3gc_vertical_cation/kt80/status}{converged}
\setval{case/svpscan/l7_c3gc_vertical_cation/kt80/t}{108}
\setval{case/svpscan/l7_c3gc_vertical_cation/kt80/tfirst}{5}
\setval{case/svpscan/l7_c3gc_vertical_cation/kt80/tfock}{92}
\setval{case/svpscan/l7_c3gc_vertical_cation/kt80/th}{0.0}
\setval{case/svpscan/l7_c3gc_vertical_cation/kt80/tlast}{2}
\setval{case/svpscan/l7_c3gc_vertical_cation/kt80/tnonfock}{16}
\setval{case/svpscan/l7_cbh/diis/E}{-1414.9278}
\setval{case/svpscan/l7_cbh/diis/N}{12}
\setval{case/svpscan/l7_cbh/diis/gn}{0.0}
\setval{case/svpscan/l7_cbh/diis/nao}{884}
\setval{case/svpscan/l7_cbh/diis/status}{converged}
\setval{case/svpscan/l7_cbh/diis/t}{15}
\setval{case/svpscan/l7_cbh/diis/tfirst}{1}
\setval{case/svpscan/l7_cbh/diis/tfock}{15}
\setval{case/svpscan/l7_cbh/diis/th}{0.0}
\setval{case/svpscan/l7_cbh/diis/tlast}{1}
\setval{case/svpscan/l7_cbh/diis/tnonfock}{0}
\setval{case/svpscan/l7_cbh/kt0/E}{-1414.9278}
\setval{case/svpscan/l7_cbh/kt0/N}{11}
\setval{case/svpscan/l7_cbh/kt0/Nn}{6}
\setval{case/svpscan/l7_cbh/kt0/Nw}{5}
\setval{case/svpscan/l7_cbh/kt0/gn}{0.0}
\setval{case/svpscan/l7_cbh/kt0/gsw}{0.0}
\setval{case/svpscan/l7_cbh/kt0/nao}{884}
\setval{case/svpscan/l7_cbh/kt0/status}{converged}
\setval{case/svpscan/l7_cbh/kt0/t}{21}
\setval{case/svpscan/l7_cbh/kt0/tfirst}{2}
\setval{case/svpscan/l7_cbh/kt0/tfock}{14}
\setval{case/svpscan/l7_cbh/kt0/th}{0.0}
\setval{case/svpscan/l7_cbh/kt0/tlast}{1}
\setval{case/svpscan/l7_cbh/kt0/tnonfock}{7}
\setval{case/svpscan/l7_cbh/kt10/E}{-1414.9278}
\setval{case/svpscan/l7_cbh/kt10/N}{10}
\setval{case/svpscan/l7_cbh/kt10/Nn}{5}
\setval{case/svpscan/l7_cbh/kt10/Nw}{5}
\setval{case/svpscan/l7_cbh/kt10/gn}{0.0}
\setval{case/svpscan/l7_cbh/kt10/gsw}{0.0}
\setval{case/svpscan/l7_cbh/kt10/nao}{884}
\setval{case/svpscan/l7_cbh/kt10/status}{converged}
\setval{case/svpscan/l7_cbh/kt10/t}{17}
\setval{case/svpscan/l7_cbh/kt10/tfirst}{2}
\setval{case/svpscan/l7_cbh/kt10/tfock}{15}
\setval{case/svpscan/l7_cbh/kt10/th}{0.0}
\setval{case/svpscan/l7_cbh/kt10/tlast}{1}
\setval{case/svpscan/l7_cbh/kt10/tnonfock}{2}
\setval{case/svpscan/l7_cbh/kt20/E}{-1414.9278}
\setval{case/svpscan/l7_cbh/kt20/N}{10}
\setval{case/svpscan/l7_cbh/kt20/Nn}{5}
\setval{case/svpscan/l7_cbh/kt20/Nw}{5}
\setval{case/svpscan/l7_cbh/kt20/gn}{0.0}
\setval{case/svpscan/l7_cbh/kt20/gsw}{0.0}
\setval{case/svpscan/l7_cbh/kt20/nao}{884}
\setval{case/svpscan/l7_cbh/kt20/status}{converged}
\setval{case/svpscan/l7_cbh/kt20/t}{15}
\setval{case/svpscan/l7_cbh/kt20/tfirst}{2}
\setval{case/svpscan/l7_cbh/kt20/tfock}{13}
\setval{case/svpscan/l7_cbh/kt20/th}{0.0}
\setval{case/svpscan/l7_cbh/kt20/tlast}{1}
\setval{case/svpscan/l7_cbh/kt20/tnonfock}{2}
\setval{case/svpscan/l7_cbh/kt30/E}{-1414.9278}
\setval{case/svpscan/l7_cbh/kt30/N}{11}
\setval{case/svpscan/l7_cbh/kt30/Nn}{6}
\setval{case/svpscan/l7_cbh/kt30/Nw}{5}
\setval{case/svpscan/l7_cbh/kt30/gn}{0.0}
\setval{case/svpscan/l7_cbh/kt30/gsw}{0.0}
\setval{case/svpscan/l7_cbh/kt30/nao}{884}
\setval{case/svpscan/l7_cbh/kt30/status}{converged}
\setval{case/svpscan/l7_cbh/kt30/t}{16}
\setval{case/svpscan/l7_cbh/kt30/tfirst}{1}
\setval{case/svpscan/l7_cbh/kt30/tfock}{14}
\setval{case/svpscan/l7_cbh/kt30/th}{0.0}
\setval{case/svpscan/l7_cbh/kt30/tlast}{1}
\setval{case/svpscan/l7_cbh/kt30/tnonfock}{2}
\setval{case/svpscan/l7_cbh/kt40/E}{-1414.9278}
\setval{case/svpscan/l7_cbh/kt40/N}{11}
\setval{case/svpscan/l7_cbh/kt40/Nn}{6}
\setval{case/svpscan/l7_cbh/kt40/Nw}{5}
\setval{case/svpscan/l7_cbh/kt40/gn}{0.0}
\setval{case/svpscan/l7_cbh/kt40/gsw}{0.0}
\setval{case/svpscan/l7_cbh/kt40/nao}{884}
\setval{case/svpscan/l7_cbh/kt40/status}{converged}
\setval{case/svpscan/l7_cbh/kt40/t}{18}
\setval{case/svpscan/l7_cbh/kt40/tfirst}{2}
\setval{case/svpscan/l7_cbh/kt40/tfock}{15}
\setval{case/svpscan/l7_cbh/kt40/th}{0.0}
\setval{case/svpscan/l7_cbh/kt40/tlast}{1}
\setval{case/svpscan/l7_cbh/kt40/tnonfock}{3}
\setval{case/svpscan/l7_cbh/kt8/N}{5}
\setval{case/svpscan/l7_cbh/kt8/nao}{884}
\setval{case/svpscan/l7_cbh/kt8/status}{error}
\setval{case/svpscan/l7_cbh/kt8/t}{8}
\setval{case/svpscan/l7_cbh/kt8/tfirst}{2}
\setval{case/svpscan/l7_cbh/kt8/tfock}{7}
\setval{case/svpscan/l7_cbh/kt8/th}{0.0}
\setval{case/svpscan/l7_cbh/kt8/tlast}{1}
\setval{case/svpscan/l7_cbh/kt8/tnonfock}{0}
\setval{case/svpscan/l7_cbh/kt80/E}{-1414.9278}
\setval{case/svpscan/l7_cbh/kt80/N}{11}
\setval{case/svpscan/l7_cbh/kt80/Nn}{6}
\setval{case/svpscan/l7_cbh/kt80/Nw}{5}
\setval{case/svpscan/l7_cbh/kt80/gn}{0.0}
\setval{case/svpscan/l7_cbh/kt80/gsw}{0.0}
\setval{case/svpscan/l7_cbh/kt80/nao}{884}
\setval{case/svpscan/l7_cbh/kt80/status}{converged}
\setval{case/svpscan/l7_cbh/kt80/t}{17}
\setval{case/svpscan/l7_cbh/kt80/tfirst}{2}
\setval{case/svpscan/l7_cbh/kt80/tfock}{14}
\setval{case/svpscan/l7_cbh/kt80/th}{0.0}
\setval{case/svpscan/l7_cbh/kt80/tlast}{1}
\setval{case/svpscan/l7_cbh/kt80/tnonfock}{3}
\setval{case/svpscan/lc_s12l_3a/diis/E}{-3820.0085}
\setval{case/svpscan/lc_s12l_3a/diis/N}{24}
\setval{case/svpscan/lc_s12l_3a/diis/gn}{0.0}
\setval{case/svpscan/lc_s12l_3a/diis/nao}{1341}
\setval{case/svpscan/lc_s12l_3a/diis/status}{converged}
\setval{case/svpscan/lc_s12l_3a/diis/t}{92}
\setval{case/svpscan/lc_s12l_3a/diis/tfirst}{5}
\setval{case/svpscan/lc_s12l_3a/diis/tfock}{91}
\setval{case/svpscan/lc_s12l_3a/diis/th}{0.0}
\setval{case/svpscan/lc_s12l_3a/diis/tlast}{2}
\setval{case/svpscan/lc_s12l_3a/diis/tnonfock}{1}
\setval{case/svpscan/lc_s12l_3a/kt0/E}{-3820.0085}
\setval{case/svpscan/lc_s12l_3a/kt0/N}{16}
\setval{case/svpscan/lc_s12l_3a/kt0/Nn}{6}
\setval{case/svpscan/lc_s12l_3a/kt0/Nw}{10}
\setval{case/svpscan/lc_s12l_3a/kt0/gn}{0.0}
\setval{case/svpscan/lc_s12l_3a/kt0/gsw}{0.0}
\setval{case/svpscan/lc_s12l_3a/kt0/nao}{1341}
\setval{case/svpscan/lc_s12l_3a/kt0/status}{converged}
\setval{case/svpscan/lc_s12l_3a/kt0/t}{78}
\setval{case/svpscan/lc_s12l_3a/kt0/tfirst}{5}
\setval{case/svpscan/lc_s12l_3a/kt0/tfock}{69}
\setval{case/svpscan/lc_s12l_3a/kt0/th}{0.0}
\setval{case/svpscan/lc_s12l_3a/kt0/tlast}{2}
\setval{case/svpscan/lc_s12l_3a/kt0/tnonfock}{9}
\setval{case/svpscan/lc_s12l_3a/kt10/E}{-3820.0085}
\setval{case/svpscan/lc_s12l_3a/kt10/N}{16}
\setval{case/svpscan/lc_s12l_3a/kt10/Nn}{6}
\setval{case/svpscan/lc_s12l_3a/kt10/Nw}{10}
\setval{case/svpscan/lc_s12l_3a/kt10/gn}{0.0}
\setval{case/svpscan/lc_s12l_3a/kt10/gsw}{0.0}
\setval{case/svpscan/lc_s12l_3a/kt10/nao}{1341}
\setval{case/svpscan/lc_s12l_3a/kt10/status}{converged}
\setval{case/svpscan/lc_s12l_3a/kt10/t}{73}
\setval{case/svpscan/lc_s12l_3a/kt10/tfirst}{5}
\setval{case/svpscan/lc_s12l_3a/kt10/tfock}{69}
\setval{case/svpscan/lc_s12l_3a/kt10/th}{0.0}
\setval{case/svpscan/lc_s12l_3a/kt10/tlast}{2}
\setval{case/svpscan/lc_s12l_3a/kt10/tnonfock}{5}
\setval{case/svpscan/lc_s12l_3a/kt20/E}{-3820.0085}
\setval{case/svpscan/lc_s12l_3a/kt20/N}{16}
\setval{case/svpscan/lc_s12l_3a/kt20/Nn}{6}
\setval{case/svpscan/lc_s12l_3a/kt20/Nw}{10}
\setval{case/svpscan/lc_s12l_3a/kt20/gn}{0.0}
\setval{case/svpscan/lc_s12l_3a/kt20/gsw}{0.0}
\setval{case/svpscan/lc_s12l_3a/kt20/nao}{1341}
\setval{case/svpscan/lc_s12l_3a/kt20/status}{converged}
\setval{case/svpscan/lc_s12l_3a/kt20/t}{73}
\setval{case/svpscan/lc_s12l_3a/kt20/tfirst}{6}
\setval{case/svpscan/lc_s12l_3a/kt20/tfock}{68}
\setval{case/svpscan/lc_s12l_3a/kt20/th}{0.0}
\setval{case/svpscan/lc_s12l_3a/kt20/tlast}{2}
\setval{case/svpscan/lc_s12l_3a/kt20/tnonfock}{5}
\setval{case/svpscan/lc_s12l_3a/kt30/E}{-3820.0085}
\setval{case/svpscan/lc_s12l_3a/kt30/N}{16}
\setval{case/svpscan/lc_s12l_3a/kt30/Nn}{6}
\setval{case/svpscan/lc_s12l_3a/kt30/Nw}{10}
\setval{case/svpscan/lc_s12l_3a/kt30/gn}{0.0}
\setval{case/svpscan/lc_s12l_3a/kt30/gsw}{0.0}
\setval{case/svpscan/lc_s12l_3a/kt30/nao}{1341}
\setval{case/svpscan/lc_s12l_3a/kt30/status}{converged}
\setval{case/svpscan/lc_s12l_3a/kt30/t}{74}
\setval{case/svpscan/lc_s12l_3a/kt30/tfirst}{5}
\setval{case/svpscan/lc_s12l_3a/kt30/tfock}{69}
\setval{case/svpscan/lc_s12l_3a/kt30/th}{0.0}
\setval{case/svpscan/lc_s12l_3a/kt30/tlast}{2}
\setval{case/svpscan/lc_s12l_3a/kt30/tnonfock}{5}
\setval{case/svpscan/lc_s12l_3a/kt40/E}{-3820.0085}
\setval{case/svpscan/lc_s12l_3a/kt40/N}{16}
\setval{case/svpscan/lc_s12l_3a/kt40/Nn}{6}
\setval{case/svpscan/lc_s12l_3a/kt40/Nw}{10}
\setval{case/svpscan/lc_s12l_3a/kt40/gn}{0.0}
\setval{case/svpscan/lc_s12l_3a/kt40/gsw}{0.0}
\setval{case/svpscan/lc_s12l_3a/kt40/nao}{1341}
\setval{case/svpscan/lc_s12l_3a/kt40/status}{converged}
\setval{case/svpscan/lc_s12l_3a/kt40/t}{73}
\setval{case/svpscan/lc_s12l_3a/kt40/tfirst}{5}
\setval{case/svpscan/lc_s12l_3a/kt40/tfock}{68}
\setval{case/svpscan/lc_s12l_3a/kt40/th}{0.0}
\setval{case/svpscan/lc_s12l_3a/kt40/tlast}{2}
\setval{case/svpscan/lc_s12l_3a/kt40/tnonfock}{5}
\setval{case/svpscan/lc_s12l_3a/kt8/E}{-3820.0085}
\setval{case/svpscan/lc_s12l_3a/kt8/N}{16}
\setval{case/svpscan/lc_s12l_3a/kt8/Nn}{6}
\setval{case/svpscan/lc_s12l_3a/kt8/Nw}{10}
\setval{case/svpscan/lc_s12l_3a/kt8/gn}{0.0}
\setval{case/svpscan/lc_s12l_3a/kt8/gsw}{0.0}
\setval{case/svpscan/lc_s12l_3a/kt8/nao}{1341}
\setval{case/svpscan/lc_s12l_3a/kt8/status}{converged}
\setval{case/svpscan/lc_s12l_3a/kt8/t}{73}
\setval{case/svpscan/lc_s12l_3a/kt8/tfirst}{5}
\setval{case/svpscan/lc_s12l_3a/kt8/tfock}{69}
\setval{case/svpscan/lc_s12l_3a/kt8/th}{0.0}
\setval{case/svpscan/lc_s12l_3a/kt8/tlast}{3}
\setval{case/svpscan/lc_s12l_3a/kt8/tnonfock}{4}
\setval{case/svpscan/lc_s12l_3a/kt80/E}{-3820.0085}
\setval{case/svpscan/lc_s12l_3a/kt80/N}{16}
\setval{case/svpscan/lc_s12l_3a/kt80/Nn}{6}
\setval{case/svpscan/lc_s12l_3a/kt80/Nw}{10}
\setval{case/svpscan/lc_s12l_3a/kt80/gn}{0.0}
\setval{case/svpscan/lc_s12l_3a/kt80/gsw}{0.0}
\setval{case/svpscan/lc_s12l_3a/kt80/nao}{1341}
\setval{case/svpscan/lc_s12l_3a/kt80/status}{converged}
\setval{case/svpscan/lc_s12l_3a/kt80/t}{74}
\setval{case/svpscan/lc_s12l_3a/kt80/tfirst}{5}
\setval{case/svpscan/lc_s12l_3a/kt80/tfock}{68}
\setval{case/svpscan/lc_s12l_3a/kt80/th}{0.0}
\setval{case/svpscan/lc_s12l_3a/kt80/tlast}{2}
\setval{case/svpscan/lc_s12l_3a/kt80/tnonfock}{5}
\setval{case/svpscan/lc_s12l_4a/diis/E}{-4581.1177}
\setval{case/svpscan/lc_s12l_4a/diis/N}{19}
\setval{case/svpscan/lc_s12l_4a/diis/gn}{0.0}
\setval{case/svpscan/lc_s12l_4a/diis/nao}{1820}
\setval{case/svpscan/lc_s12l_4a/diis/status}{converged}
\setval{case/svpscan/lc_s12l_4a/diis/t}{173}
\setval{case/svpscan/lc_s12l_4a/diis/tfirst}{13}
\setval{case/svpscan/lc_s12l_4a/diis/tfock}{172}
\setval{case/svpscan/lc_s12l_4a/diis/th}{0.0}
\setval{case/svpscan/lc_s12l_4a/diis/tlast}{4}
\setval{case/svpscan/lc_s12l_4a/diis/tnonfock}{1}
\setval{case/svpscan/lc_s12l_4a/kt0/E}{-4581.1177}
\setval{case/svpscan/lc_s12l_4a/kt0/N}{13}
\setval{case/svpscan/lc_s12l_4a/kt0/Nn}{6}
\setval{case/svpscan/lc_s12l_4a/kt0/Nw}{7}
\setval{case/svpscan/lc_s12l_4a/kt0/gn}{0.0}
\setval{case/svpscan/lc_s12l_4a/kt0/gsw}{0.0}
\setval{case/svpscan/lc_s12l_4a/kt0/nao}{1820}
\setval{case/svpscan/lc_s12l_4a/kt0/status}{converged}
\setval{case/svpscan/lc_s12l_4a/kt0/t}{146}
\setval{case/svpscan/lc_s12l_4a/kt0/tfirst}{13}
\setval{case/svpscan/lc_s12l_4a/kt0/tfock}{133}
\setval{case/svpscan/lc_s12l_4a/kt0/th}{0.0}
\setval{case/svpscan/lc_s12l_4a/kt0/tlast}{4}
\setval{case/svpscan/lc_s12l_4a/kt0/tnonfock}{13}
\setval{case/svpscan/lc_s12l_4a/kt10/E}{-4581.1177}
\setval{case/svpscan/lc_s12l_4a/kt10/N}{12}
\setval{case/svpscan/lc_s12l_4a/kt10/Nn}{5}
\setval{case/svpscan/lc_s12l_4a/kt10/Nw}{7}
\setval{case/svpscan/lc_s12l_4a/kt10/gn}{0.0}
\setval{case/svpscan/lc_s12l_4a/kt10/gsw}{0.0}
\setval{case/svpscan/lc_s12l_4a/kt10/nao}{1820}
\setval{case/svpscan/lc_s12l_4a/kt10/status}{converged}
\setval{case/svpscan/lc_s12l_4a/kt10/t}{133}
\setval{case/svpscan/lc_s12l_4a/kt10/tfirst}{13}
\setval{case/svpscan/lc_s12l_4a/kt10/tfock}{127}
\setval{case/svpscan/lc_s12l_4a/kt10/th}{0.0}
\setval{case/svpscan/lc_s12l_4a/kt10/tlast}{5}
\setval{case/svpscan/lc_s12l_4a/kt10/tnonfock}{6}
\setval{case/svpscan/lc_s12l_4a/kt20/E}{-4581.1177}
\setval{case/svpscan/lc_s12l_4a/kt20/N}{12}
\setval{case/svpscan/lc_s12l_4a/kt20/Nn}{5}
\setval{case/svpscan/lc_s12l_4a/kt20/Nw}{7}
\setval{case/svpscan/lc_s12l_4a/kt20/gn}{0.0}
\setval{case/svpscan/lc_s12l_4a/kt20/gsw}{0.0}
\setval{case/svpscan/lc_s12l_4a/kt20/nao}{1820}
\setval{case/svpscan/lc_s12l_4a/kt20/status}{converged}
\setval{case/svpscan/lc_s12l_4a/kt20/t}{134}
\setval{case/svpscan/lc_s12l_4a/kt20/tfirst}{13}
\setval{case/svpscan/lc_s12l_4a/kt20/tfock}{128}
\setval{case/svpscan/lc_s12l_4a/kt20/th}{0.0}
\setval{case/svpscan/lc_s12l_4a/kt20/tlast}{5}
\setval{case/svpscan/lc_s12l_4a/kt20/tnonfock}{6}
\setval{case/svpscan/lc_s12l_4a/kt30/E}{-4581.1177}
\setval{case/svpscan/lc_s12l_4a/kt30/N}{13}
\setval{case/svpscan/lc_s12l_4a/kt30/Nn}{6}
\setval{case/svpscan/lc_s12l_4a/kt30/Nw}{7}
\setval{case/svpscan/lc_s12l_4a/kt30/gn}{0.0}
\setval{case/svpscan/lc_s12l_4a/kt30/gsw}{0.0}
\setval{case/svpscan/lc_s12l_4a/kt30/nao}{1820}
\setval{case/svpscan/lc_s12l_4a/kt30/status}{converged}
\setval{case/svpscan/lc_s12l_4a/kt30/t}{141}
\setval{case/svpscan/lc_s12l_4a/kt30/tfirst}{13}
\setval{case/svpscan/lc_s12l_4a/kt30/tfock}{133}
\setval{case/svpscan/lc_s12l_4a/kt30/th}{0.0}
\setval{case/svpscan/lc_s12l_4a/kt30/tlast}{4}
\setval{case/svpscan/lc_s12l_4a/kt30/tnonfock}{8}
\setval{case/svpscan/lc_s12l_4a/kt40/E}{-4581.1177}
\setval{case/svpscan/lc_s12l_4a/kt40/N}{13}
\setval{case/svpscan/lc_s12l_4a/kt40/Nn}{6}
\setval{case/svpscan/lc_s12l_4a/kt40/Nw}{7}
\setval{case/svpscan/lc_s12l_4a/kt40/gn}{0.0}
\setval{case/svpscan/lc_s12l_4a/kt40/gsw}{0.0}
\setval{case/svpscan/lc_s12l_4a/kt40/nao}{1820}
\setval{case/svpscan/lc_s12l_4a/kt40/status}{converged}
\setval{case/svpscan/lc_s12l_4a/kt40/t}{141}
\setval{case/svpscan/lc_s12l_4a/kt40/tfirst}{13}
\setval{case/svpscan/lc_s12l_4a/kt40/tfock}{133}
\setval{case/svpscan/lc_s12l_4a/kt40/th}{0.0}
\setval{case/svpscan/lc_s12l_4a/kt40/tlast}{4}
\setval{case/svpscan/lc_s12l_4a/kt40/tnonfock}{8}
\setval{case/svpscan/lc_s12l_4a/kt8/E}{-4581.1177}
\setval{case/svpscan/lc_s12l_4a/kt8/N}{12}
\setval{case/svpscan/lc_s12l_4a/kt8/Nn}{5}
\setval{case/svpscan/lc_s12l_4a/kt8/Nw}{7}
\setval{case/svpscan/lc_s12l_4a/kt8/gn}{0.0}
\setval{case/svpscan/lc_s12l_4a/kt8/gsw}{0.0}
\setval{case/svpscan/lc_s12l_4a/kt8/nao}{1820}
\setval{case/svpscan/lc_s12l_4a/kt8/status}{converged}
\setval{case/svpscan/lc_s12l_4a/kt8/t}{134}
\setval{case/svpscan/lc_s12l_4a/kt8/tfirst}{13}
\setval{case/svpscan/lc_s12l_4a/kt8/tfock}{128}
\setval{case/svpscan/lc_s12l_4a/kt8/th}{0.0}
\setval{case/svpscan/lc_s12l_4a/kt8/tlast}{5}
\setval{case/svpscan/lc_s12l_4a/kt8/tnonfock}{6}
\setval{case/svpscan/lc_s12l_4a/kt80/E}{-4581.1177}
\setval{case/svpscan/lc_s12l_4a/kt80/N}{13}
\setval{case/svpscan/lc_s12l_4a/kt80/Nn}{6}
\setval{case/svpscan/lc_s12l_4a/kt80/Nw}{7}
\setval{case/svpscan/lc_s12l_4a/kt80/gn}{0.0}
\setval{case/svpscan/lc_s12l_4a/kt80/gsw}{0.0}
\setval{case/svpscan/lc_s12l_4a/kt80/nao}{1820}
\setval{case/svpscan/lc_s12l_4a/kt80/status}{converged}
\setval{case/svpscan/lc_s12l_4a/kt80/t}{142}
\setval{case/svpscan/lc_s12l_4a/kt80/tfirst}{13}
\setval{case/svpscan/lc_s12l_4a/kt80/tfock}{133}
\setval{case/svpscan/lc_s12l_4a/kt80/th}{0.0}
\setval{case/svpscan/lc_s12l_4a/kt80/tlast}{5}
\setval{case/svpscan/lc_s12l_4a/kt80/tnonfock}{9}
\setval{case/svpscan/lc_s12l_4a_vertical_cation/diis/E}{-4580.8588}
\setval{case/svpscan/lc_s12l_4a_vertical_cation/diis/N}{41}
\setval{case/svpscan/lc_s12l_4a_vertical_cation/diis/gn}{0.0}
\setval{case/svpscan/lc_s12l_4a_vertical_cation/diis/nao}{1820}
\setval{case/svpscan/lc_s12l_4a_vertical_cation/diis/status}{converged}
\setval{case/svpscan/lc_s12l_4a_vertical_cation/diis/t}{437}
\setval{case/svpscan/lc_s12l_4a_vertical_cation/diis/tfirst}{17}
\setval{case/svpscan/lc_s12l_4a_vertical_cation/diis/tfock}{433}
\setval{case/svpscan/lc_s12l_4a_vertical_cation/diis/th}{0.1}
\setval{case/svpscan/lc_s12l_4a_vertical_cation/diis/tlast}{6}
\setval{case/svpscan/lc_s12l_4a_vertical_cation/diis/tnonfock}{4}
\setval{case/svpscan/lc_s12l_4a_vertical_cation/kt0/E}{-4580.8588}
\setval{case/svpscan/lc_s12l_4a_vertical_cation/kt0/N}{18}
\setval{case/svpscan/lc_s12l_4a_vertical_cation/kt0/Nn}{10}
\setval{case/svpscan/lc_s12l_4a_vertical_cation/kt0/Nw}{8}
\setval{case/svpscan/lc_s12l_4a_vertical_cation/kt0/gn}{0.0}
\setval{case/svpscan/lc_s12l_4a_vertical_cation/kt0/gsw}{0.0}
\setval{case/svpscan/lc_s12l_4a_vertical_cation/kt0/nao}{1820}
\setval{case/svpscan/lc_s12l_4a_vertical_cation/kt0/status}{converged}
\setval{case/svpscan/lc_s12l_4a_vertical_cation/kt0/t}{259}
\setval{case/svpscan/lc_s12l_4a_vertical_cation/kt0/tfirst}{17}
\setval{case/svpscan/lc_s12l_4a_vertical_cation/kt0/tfock}{228}
\setval{case/svpscan/lc_s12l_4a_vertical_cation/kt0/th}{0.1}
\setval{case/svpscan/lc_s12l_4a_vertical_cation/kt0/tlast}{7}
\setval{case/svpscan/lc_s12l_4a_vertical_cation/kt0/tnonfock}{30}
\setval{case/svpscan/lc_s12l_4a_vertical_cation/kt10/E}{-4580.8588}
\setval{case/svpscan/lc_s12l_4a_vertical_cation/kt10/N}{18}
\setval{case/svpscan/lc_s12l_4a_vertical_cation/kt10/Nn}{10}
\setval{case/svpscan/lc_s12l_4a_vertical_cation/kt10/Nw}{8}
\setval{case/svpscan/lc_s12l_4a_vertical_cation/kt10/gn}{0.0}
\setval{case/svpscan/lc_s12l_4a_vertical_cation/kt10/gsw}{0.0}
\setval{case/svpscan/lc_s12l_4a_vertical_cation/kt10/nao}{1820}
\setval{case/svpscan/lc_s12l_4a_vertical_cation/kt10/status}{converged}
\setval{case/svpscan/lc_s12l_4a_vertical_cation/kt10/t}{248}
\setval{case/svpscan/lc_s12l_4a_vertical_cation/kt10/tfirst}{17}
\setval{case/svpscan/lc_s12l_4a_vertical_cation/kt10/tfock}{227}
\setval{case/svpscan/lc_s12l_4a_vertical_cation/kt10/th}{0.1}
\setval{case/svpscan/lc_s12l_4a_vertical_cation/kt10/tlast}{6}
\setval{case/svpscan/lc_s12l_4a_vertical_cation/kt10/tnonfock}{21}
\setval{case/svpscan/lc_s12l_4a_vertical_cation/kt20/E}{-4580.8588}
\setval{case/svpscan/lc_s12l_4a_vertical_cation/kt20/N}{18}
\setval{case/svpscan/lc_s12l_4a_vertical_cation/kt20/Nn}{10}
\setval{case/svpscan/lc_s12l_4a_vertical_cation/kt20/Nw}{8}
\setval{case/svpscan/lc_s12l_4a_vertical_cation/kt20/gn}{0.0}
\setval{case/svpscan/lc_s12l_4a_vertical_cation/kt20/gsw}{0.0}
\setval{case/svpscan/lc_s12l_4a_vertical_cation/kt20/nao}{1820}
\setval{case/svpscan/lc_s12l_4a_vertical_cation/kt20/status}{converged}
\setval{case/svpscan/lc_s12l_4a_vertical_cation/kt20/t}{248}
\setval{case/svpscan/lc_s12l_4a_vertical_cation/kt20/tfirst}{17}
\setval{case/svpscan/lc_s12l_4a_vertical_cation/kt20/tfock}{226}
\setval{case/svpscan/lc_s12l_4a_vertical_cation/kt20/th}{0.1}
\setval{case/svpscan/lc_s12l_4a_vertical_cation/kt20/tlast}{6}
\setval{case/svpscan/lc_s12l_4a_vertical_cation/kt20/tnonfock}{22}
\setval{case/svpscan/lc_s12l_4a_vertical_cation/kt30/E}{-4580.8588}
\setval{case/svpscan/lc_s12l_4a_vertical_cation/kt30/N}{18}
\setval{case/svpscan/lc_s12l_4a_vertical_cation/kt30/Nn}{10}
\setval{case/svpscan/lc_s12l_4a_vertical_cation/kt30/Nw}{8}
\setval{case/svpscan/lc_s12l_4a_vertical_cation/kt30/gn}{0.0}
\setval{case/svpscan/lc_s12l_4a_vertical_cation/kt30/gsw}{0.0}
\setval{case/svpscan/lc_s12l_4a_vertical_cation/kt30/nao}{1820}
\setval{case/svpscan/lc_s12l_4a_vertical_cation/kt30/status}{converged}
\setval{case/svpscan/lc_s12l_4a_vertical_cation/kt30/t}{249}
\setval{case/svpscan/lc_s12l_4a_vertical_cation/kt30/tfirst}{17}
\setval{case/svpscan/lc_s12l_4a_vertical_cation/kt30/tfock}{225}
\setval{case/svpscan/lc_s12l_4a_vertical_cation/kt30/th}{0.1}
\setval{case/svpscan/lc_s12l_4a_vertical_cation/kt30/tlast}{6}
\setval{case/svpscan/lc_s12l_4a_vertical_cation/kt30/tnonfock}{23}
\setval{case/svpscan/lc_s12l_4a_vertical_cation/kt40/E}{-4580.8588}
\setval{case/svpscan/lc_s12l_4a_vertical_cation/kt40/N}{18}
\setval{case/svpscan/lc_s12l_4a_vertical_cation/kt40/Nn}{10}
\setval{case/svpscan/lc_s12l_4a_vertical_cation/kt40/Nw}{8}
\setval{case/svpscan/lc_s12l_4a_vertical_cation/kt40/gn}{0.0}
\setval{case/svpscan/lc_s12l_4a_vertical_cation/kt40/gsw}{0.0}
\setval{case/svpscan/lc_s12l_4a_vertical_cation/kt40/nao}{1820}
\setval{case/svpscan/lc_s12l_4a_vertical_cation/kt40/status}{converged}
\setval{case/svpscan/lc_s12l_4a_vertical_cation/kt40/t}{250}
\setval{case/svpscan/lc_s12l_4a_vertical_cation/kt40/tfirst}{17}
\setval{case/svpscan/lc_s12l_4a_vertical_cation/kt40/tfock}{226}
\setval{case/svpscan/lc_s12l_4a_vertical_cation/kt40/th}{0.1}
\setval{case/svpscan/lc_s12l_4a_vertical_cation/kt40/tlast}{6}
\setval{case/svpscan/lc_s12l_4a_vertical_cation/kt40/tnonfock}{24}
\setval{case/svpscan/lc_s12l_4a_vertical_cation/kt8/E}{-4580.8588}
\setval{case/svpscan/lc_s12l_4a_vertical_cation/kt8/N}{19}
\setval{case/svpscan/lc_s12l_4a_vertical_cation/kt8/Nn}{11}
\setval{case/svpscan/lc_s12l_4a_vertical_cation/kt8/Nw}{8}
\setval{case/svpscan/lc_s12l_4a_vertical_cation/kt8/gn}{0.0}
\setval{case/svpscan/lc_s12l_4a_vertical_cation/kt8/gsw}{0.0}
\setval{case/svpscan/lc_s12l_4a_vertical_cation/kt8/nao}{1820}
\setval{case/svpscan/lc_s12l_4a_vertical_cation/kt8/status}{converged}
\setval{case/svpscan/lc_s12l_4a_vertical_cation/kt8/t}{260}
\setval{case/svpscan/lc_s12l_4a_vertical_cation/kt8/tfirst}{17}
\setval{case/svpscan/lc_s12l_4a_vertical_cation/kt8/tfock}{235}
\setval{case/svpscan/lc_s12l_4a_vertical_cation/kt8/th}{0.1}
\setval{case/svpscan/lc_s12l_4a_vertical_cation/kt8/tlast}{6}
\setval{case/svpscan/lc_s12l_4a_vertical_cation/kt8/tnonfock}{25}
\setval{case/svpscan/lc_s12l_4a_vertical_cation/kt80/E}{-4580.8588}
\setval{case/svpscan/lc_s12l_4a_vertical_cation/kt80/N}{18}
\setval{case/svpscan/lc_s12l_4a_vertical_cation/kt80/Nn}{10}
\setval{case/svpscan/lc_s12l_4a_vertical_cation/kt80/Nw}{8}
\setval{case/svpscan/lc_s12l_4a_vertical_cation/kt80/gn}{0.0}
\setval{case/svpscan/lc_s12l_4a_vertical_cation/kt80/gsw}{0.0}
\setval{case/svpscan/lc_s12l_4a_vertical_cation/kt80/nao}{1820}
\setval{case/svpscan/lc_s12l_4a_vertical_cation/kt80/status}{converged}
\setval{case/svpscan/lc_s12l_4a_vertical_cation/kt80/t}{251}
\setval{case/svpscan/lc_s12l_4a_vertical_cation/kt80/tfirst}{17}
\setval{case/svpscan/lc_s12l_4a_vertical_cation/kt80/tfock}{225}
\setval{case/svpscan/lc_s12l_4a_vertical_cation/kt80/th}{0.1}
\setval{case/svpscan/lc_s12l_4a_vertical_cation/kt80/tlast}{6}
\setval{case/svpscan/lc_s12l_4a_vertical_cation/kt80/tnonfock}{26}
\setval{case/svpscan/lc_s12l_5a/diis/E}{-3287.0383}
\setval{case/svpscan/lc_s12l_5a/diis/N}{19}
\setval{case/svpscan/lc_s12l_5a/diis/gn}{0.0}
\setval{case/svpscan/lc_s12l_5a/diis/nao}{1404}
\setval{case/svpscan/lc_s12l_5a/diis/status}{converged}
\setval{case/svpscan/lc_s12l_5a/diis/t}{59}
\setval{case/svpscan/lc_s12l_5a/diis/tfirst}{5}
\setval{case/svpscan/lc_s12l_5a/diis/tfock}{59}
\setval{case/svpscan/lc_s12l_5a/diis/th}{0.0}
\setval{case/svpscan/lc_s12l_5a/diis/tlast}{2}
\setval{case/svpscan/lc_s12l_5a/diis/tnonfock}{1}
\setval{case/svpscan/lc_s12l_5a/kt0/E}{-3287.0383}
\setval{case/svpscan/lc_s12l_5a/kt0/N}{14}
\setval{case/svpscan/lc_s12l_5a/kt0/Nn}{6}
\setval{case/svpscan/lc_s12l_5a/kt0/Nw}{8}
\setval{case/svpscan/lc_s12l_5a/kt0/gn}{0.0}
\setval{case/svpscan/lc_s12l_5a/kt0/gsw}{0.0}
\setval{case/svpscan/lc_s12l_5a/kt0/nao}{1404}
\setval{case/svpscan/lc_s12l_5a/kt0/status}{converged}
\setval{case/svpscan/lc_s12l_5a/kt0/t}{56}
\setval{case/svpscan/lc_s12l_5a/kt0/tfirst}{4}
\setval{case/svpscan/lc_s12l_5a/kt0/tfock}{47}
\setval{case/svpscan/lc_s12l_5a/kt0/th}{0.0}
\setval{case/svpscan/lc_s12l_5a/kt0/tlast}{2}
\setval{case/svpscan/lc_s12l_5a/kt0/tnonfock}{9}
\setval{case/svpscan/lc_s12l_5a/kt10/E}{-3287.0383}
\setval{case/svpscan/lc_s12l_5a/kt10/N}{14}
\setval{case/svpscan/lc_s12l_5a/kt10/Nn}{6}
\setval{case/svpscan/lc_s12l_5a/kt10/Nw}{8}
\setval{case/svpscan/lc_s12l_5a/kt10/gn}{0.0}
\setval{case/svpscan/lc_s12l_5a/kt10/gsw}{0.0}
\setval{case/svpscan/lc_s12l_5a/kt10/nao}{1404}
\setval{case/svpscan/lc_s12l_5a/kt10/status}{converged}
\setval{case/svpscan/lc_s12l_5a/kt10/t}{52}
\setval{case/svpscan/lc_s12l_5a/kt10/tfirst}{4}
\setval{case/svpscan/lc_s12l_5a/kt10/tfock}{47}
\setval{case/svpscan/lc_s12l_5a/kt10/th}{0.0}
\setval{case/svpscan/lc_s12l_5a/kt10/tlast}{2}
\setval{case/svpscan/lc_s12l_5a/kt10/tnonfock}{4}
\setval{case/svpscan/lc_s12l_5a/kt20/E}{-3287.0383}
\setval{case/svpscan/lc_s12l_5a/kt20/N}{14}
\setval{case/svpscan/lc_s12l_5a/kt20/Nn}{6}
\setval{case/svpscan/lc_s12l_5a/kt20/Nw}{8}
\setval{case/svpscan/lc_s12l_5a/kt20/gn}{0.0}
\setval{case/svpscan/lc_s12l_5a/kt20/gsw}{0.0}
\setval{case/svpscan/lc_s12l_5a/kt20/nao}{1404}
\setval{case/svpscan/lc_s12l_5a/kt20/status}{converged}
\setval{case/svpscan/lc_s12l_5a/kt20/t}{52}
\setval{case/svpscan/lc_s12l_5a/kt20/tfirst}{5}
\setval{case/svpscan/lc_s12l_5a/kt20/tfock}{47}
\setval{case/svpscan/lc_s12l_5a/kt20/th}{0.0}
\setval{case/svpscan/lc_s12l_5a/kt20/tlast}{2}
\setval{case/svpscan/lc_s12l_5a/kt20/tnonfock}{5}
\setval{case/svpscan/lc_s12l_5a/kt30/E}{-3287.0383}
\setval{case/svpscan/lc_s12l_5a/kt30/N}{14}
\setval{case/svpscan/lc_s12l_5a/kt30/Nn}{6}
\setval{case/svpscan/lc_s12l_5a/kt30/Nw}{8}
\setval{case/svpscan/lc_s12l_5a/kt30/gn}{0.0}
\setval{case/svpscan/lc_s12l_5a/kt30/gsw}{0.0}
\setval{case/svpscan/lc_s12l_5a/kt30/nao}{1404}
\setval{case/svpscan/lc_s12l_5a/kt30/status}{converged}
\setval{case/svpscan/lc_s12l_5a/kt30/t}{52}
\setval{case/svpscan/lc_s12l_5a/kt30/tfirst}{4}
\setval{case/svpscan/lc_s12l_5a/kt30/tfock}{48}
\setval{case/svpscan/lc_s12l_5a/kt30/th}{0.0}
\setval{case/svpscan/lc_s12l_5a/kt30/tlast}{2}
\setval{case/svpscan/lc_s12l_5a/kt30/tnonfock}{5}
\setval{case/svpscan/lc_s12l_5a/kt40/E}{-3287.0383}
\setval{case/svpscan/lc_s12l_5a/kt40/N}{14}
\setval{case/svpscan/lc_s12l_5a/kt40/Nn}{6}
\setval{case/svpscan/lc_s12l_5a/kt40/Nw}{8}
\setval{case/svpscan/lc_s12l_5a/kt40/gn}{0.0}
\setval{case/svpscan/lc_s12l_5a/kt40/gsw}{0.0}
\setval{case/svpscan/lc_s12l_5a/kt40/nao}{1404}
\setval{case/svpscan/lc_s12l_5a/kt40/status}{converged}
\setval{case/svpscan/lc_s12l_5a/kt40/t}{53}
\setval{case/svpscan/lc_s12l_5a/kt40/tfirst}{4}
\setval{case/svpscan/lc_s12l_5a/kt40/tfock}{48}
\setval{case/svpscan/lc_s12l_5a/kt40/th}{0.0}
\setval{case/svpscan/lc_s12l_5a/kt40/tlast}{2}
\setval{case/svpscan/lc_s12l_5a/kt40/tnonfock}{5}
\setval{case/svpscan/lc_s12l_5a/kt8/E}{-3287.0383}
\setval{case/svpscan/lc_s12l_5a/kt8/N}{14}
\setval{case/svpscan/lc_s12l_5a/kt8/Nn}{6}
\setval{case/svpscan/lc_s12l_5a/kt8/Nw}{8}
\setval{case/svpscan/lc_s12l_5a/kt8/gn}{0.0}
\setval{case/svpscan/lc_s12l_5a/kt8/gsw}{0.0}
\setval{case/svpscan/lc_s12l_5a/kt8/nao}{1404}
\setval{case/svpscan/lc_s12l_5a/kt8/status}{converged}
\setval{case/svpscan/lc_s12l_5a/kt8/t}{52}
\setval{case/svpscan/lc_s12l_5a/kt8/tfirst}{4}
\setval{case/svpscan/lc_s12l_5a/kt8/tfock}{47}
\setval{case/svpscan/lc_s12l_5a/kt8/th}{0.0}
\setval{case/svpscan/lc_s12l_5a/kt8/tlast}{2}
\setval{case/svpscan/lc_s12l_5a/kt8/tnonfock}{4}
\setval{case/svpscan/lc_s12l_5a/kt80/E}{-3287.0383}
\setval{case/svpscan/lc_s12l_5a/kt80/N}{14}
\setval{case/svpscan/lc_s12l_5a/kt80/Nn}{6}
\setval{case/svpscan/lc_s12l_5a/kt80/Nw}{8}
\setval{case/svpscan/lc_s12l_5a/kt80/gn}{0.0}
\setval{case/svpscan/lc_s12l_5a/kt80/gsw}{0.0}
\setval{case/svpscan/lc_s12l_5a/kt80/nao}{1404}
\setval{case/svpscan/lc_s12l_5a/kt80/status}{converged}
\setval{case/svpscan/lc_s12l_5a/kt80/t}{53}
\setval{case/svpscan/lc_s12l_5a/kt80/tfirst}{4}
\setval{case/svpscan/lc_s12l_5a/kt80/tfock}{47}
\setval{case/svpscan/lc_s12l_5a/kt80/th}{0.0}
\setval{case/svpscan/lc_s12l_5a/kt80/tlast}{2}
\setval{case/svpscan/lc_s12l_5a/kt80/tnonfock}{5}
\setval{case/svpscan/lc_s12l_7a_vertical_cation/diis/E}{-6279.3695}
\setval{case/svpscan/lc_s12l_7a_vertical_cation/diis/N}{118}
\setval{case/svpscan/lc_s12l_7a_vertical_cation/diis/gn}{0.0}
\setval{case/svpscan/lc_s12l_7a_vertical_cation/diis/nao}{1847}
\setval{case/svpscan/lc_s12l_7a_vertical_cation/diis/status}{converged}
\setval{case/svpscan/lc_s12l_7a_vertical_cation/diis/t}{1419}
\setval{case/svpscan/lc_s12l_7a_vertical_cation/diis/tfirst}{22}
\setval{case/svpscan/lc_s12l_7a_vertical_cation/diis/tfock}{1407}
\setval{case/svpscan/lc_s12l_7a_vertical_cation/diis/th}{0.4}
\setval{case/svpscan/lc_s12l_7a_vertical_cation/diis/tlast}{10}
\setval{case/svpscan/lc_s12l_7a_vertical_cation/diis/tnonfock}{12}
\setval{case/svpscan/lc_s12l_7a_vertical_cation/kt0/E}{-6279.3874}
\setval{case/svpscan/lc_s12l_7a_vertical_cation/kt0/N}{60}
\setval{case/svpscan/lc_s12l_7a_vertical_cation/kt0/Nn}{47}
\setval{case/svpscan/lc_s12l_7a_vertical_cation/kt0/Nw}{13}
\setval{case/svpscan/lc_s12l_7a_vertical_cation/kt0/gn}{0.0}
\setval{case/svpscan/lc_s12l_7a_vertical_cation/kt0/gsw}{0.0}
\setval{case/svpscan/lc_s12l_7a_vertical_cation/kt0/nao}{1847}
\setval{case/svpscan/lc_s12l_7a_vertical_cation/kt0/status}{converged}
\setval{case/svpscan/lc_s12l_7a_vertical_cation/kt0/t}{1165}
\setval{case/svpscan/lc_s12l_7a_vertical_cation/kt0/tfirst}{22}
\setval{case/svpscan/lc_s12l_7a_vertical_cation/kt0/tfock}{1011}
\setval{case/svpscan/lc_s12l_7a_vertical_cation/kt0/th}{0.3}
\setval{case/svpscan/lc_s12l_7a_vertical_cation/kt0/tlast}{9}
\setval{case/svpscan/lc_s12l_7a_vertical_cation/kt0/tnonfock}{155}
\setval{case/svpscan/lc_s12l_7a_vertical_cation/kt10/E}{-6279.3874}
\setval{case/svpscan/lc_s12l_7a_vertical_cation/kt10/N}{55}
\setval{case/svpscan/lc_s12l_7a_vertical_cation/kt10/Nn}{42}
\setval{case/svpscan/lc_s12l_7a_vertical_cation/kt10/Nw}{13}
\setval{case/svpscan/lc_s12l_7a_vertical_cation/kt10/gn}{0.0}
\setval{case/svpscan/lc_s12l_7a_vertical_cation/kt10/gsw}{0.0}
\setval{case/svpscan/lc_s12l_7a_vertical_cation/kt10/nao}{1847}
\setval{case/svpscan/lc_s12l_7a_vertical_cation/kt10/status}{converged}
\setval{case/svpscan/lc_s12l_7a_vertical_cation/kt10/t}{1035}
\setval{case/svpscan/lc_s12l_7a_vertical_cation/kt10/tfirst}{22}
\setval{case/svpscan/lc_s12l_7a_vertical_cation/kt10/tfock}{935}
\setval{case/svpscan/lc_s12l_7a_vertical_cation/kt10/th}{0.3}
\setval{case/svpscan/lc_s12l_7a_vertical_cation/kt10/tlast}{10}
\setval{case/svpscan/lc_s12l_7a_vertical_cation/kt10/tnonfock}{100}
\setval{case/svpscan/lc_s12l_7a_vertical_cation/kt20/E}{-6279.3874}
\setval{case/svpscan/lc_s12l_7a_vertical_cation/kt20/N}{60}
\setval{case/svpscan/lc_s12l_7a_vertical_cation/kt20/Nn}{47}
\setval{case/svpscan/lc_s12l_7a_vertical_cation/kt20/Nw}{13}
\setval{case/svpscan/lc_s12l_7a_vertical_cation/kt20/gn}{0.0}
\setval{case/svpscan/lc_s12l_7a_vertical_cation/kt20/gsw}{0.0}
\setval{case/svpscan/lc_s12l_7a_vertical_cation/kt20/nao}{1847}
\setval{case/svpscan/lc_s12l_7a_vertical_cation/kt20/status}{converged}
\setval{case/svpscan/lc_s12l_7a_vertical_cation/kt20/t}{1126}
\setval{case/svpscan/lc_s12l_7a_vertical_cation/kt20/tfirst}{23}
\setval{case/svpscan/lc_s12l_7a_vertical_cation/kt20/tfock}{1012}
\setval{case/svpscan/lc_s12l_7a_vertical_cation/kt20/th}{0.3}
\setval{case/svpscan/lc_s12l_7a_vertical_cation/kt20/tlast}{9}
\setval{case/svpscan/lc_s12l_7a_vertical_cation/kt20/tnonfock}{114}
\setval{case/svpscan/lc_s12l_7a_vertical_cation/kt30/E}{-6279.3874}
\setval{case/svpscan/lc_s12l_7a_vertical_cation/kt30/N}{60}
\setval{case/svpscan/lc_s12l_7a_vertical_cation/kt30/Nn}{47}
\setval{case/svpscan/lc_s12l_7a_vertical_cation/kt30/Nw}{13}
\setval{case/svpscan/lc_s12l_7a_vertical_cation/kt30/gn}{0.0}
\setval{case/svpscan/lc_s12l_7a_vertical_cation/kt30/gsw}{0.0}
\setval{case/svpscan/lc_s12l_7a_vertical_cation/kt30/nao}{1847}
\setval{case/svpscan/lc_s12l_7a_vertical_cation/kt30/status}{converged}
\setval{case/svpscan/lc_s12l_7a_vertical_cation/kt30/t}{1151}
\setval{case/svpscan/lc_s12l_7a_vertical_cation/kt30/tfirst}{22}
\setval{case/svpscan/lc_s12l_7a_vertical_cation/kt30/tfock}{1025}
\setval{case/svpscan/lc_s12l_7a_vertical_cation/kt30/th}{0.3}
\setval{case/svpscan/lc_s12l_7a_vertical_cation/kt30/tlast}{9}
\setval{case/svpscan/lc_s12l_7a_vertical_cation/kt30/tnonfock}{127}
\setval{case/svpscan/lc_s12l_7a_vertical_cation/kt40/E}{-6279.3874}
\setval{case/svpscan/lc_s12l_7a_vertical_cation/kt40/N}{59}
\setval{case/svpscan/lc_s12l_7a_vertical_cation/kt40/Nn}{46}
\setval{case/svpscan/lc_s12l_7a_vertical_cation/kt40/Nw}{13}
\setval{case/svpscan/lc_s12l_7a_vertical_cation/kt40/gn}{0.0}
\setval{case/svpscan/lc_s12l_7a_vertical_cation/kt40/gsw}{0.0}
\setval{case/svpscan/lc_s12l_7a_vertical_cation/kt40/nao}{1847}
\setval{case/svpscan/lc_s12l_7a_vertical_cation/kt40/status}{converged}
\setval{case/svpscan/lc_s12l_7a_vertical_cation/kt40/t}{1137}
\setval{case/svpscan/lc_s12l_7a_vertical_cation/kt40/tfirst}{22}
\setval{case/svpscan/lc_s12l_7a_vertical_cation/kt40/tfock}{1015}
\setval{case/svpscan/lc_s12l_7a_vertical_cation/kt40/th}{0.3}
\setval{case/svpscan/lc_s12l_7a_vertical_cation/kt40/tlast}{10}
\setval{case/svpscan/lc_s12l_7a_vertical_cation/kt40/tnonfock}{123}
\setval{case/svpscan/lc_s12l_7a_vertical_cation/kt8/E}{-6279.3874}
\setval{case/svpscan/lc_s12l_7a_vertical_cation/kt8/N}{57}
\setval{case/svpscan/lc_s12l_7a_vertical_cation/kt8/Nn}{44}
\setval{case/svpscan/lc_s12l_7a_vertical_cation/kt8/Nw}{13}
\setval{case/svpscan/lc_s12l_7a_vertical_cation/kt8/gn}{0.0}
\setval{case/svpscan/lc_s12l_7a_vertical_cation/kt8/gsw}{0.0}
\setval{case/svpscan/lc_s12l_7a_vertical_cation/kt8/nao}{1847}
\setval{case/svpscan/lc_s12l_7a_vertical_cation/kt8/status}{converged}
\setval{case/svpscan/lc_s12l_7a_vertical_cation/kt8/t}{1061}
\setval{case/svpscan/lc_s12l_7a_vertical_cation/kt8/tfirst}{22}
\setval{case/svpscan/lc_s12l_7a_vertical_cation/kt8/tfock}{960}
\setval{case/svpscan/lc_s12l_7a_vertical_cation/kt8/th}{0.3}
\setval{case/svpscan/lc_s12l_7a_vertical_cation/kt8/tlast}{9}
\setval{case/svpscan/lc_s12l_7a_vertical_cation/kt8/tnonfock}{101}
\setval{case/svpscan/lc_s12l_7a_vertical_cation/kt80/E}{-6279.3874}
\setval{case/svpscan/lc_s12l_7a_vertical_cation/kt80/N}{61}
\setval{case/svpscan/lc_s12l_7a_vertical_cation/kt80/Nn}{48}
\setval{case/svpscan/lc_s12l_7a_vertical_cation/kt80/Nw}{13}
\setval{case/svpscan/lc_s12l_7a_vertical_cation/kt80/gn}{0.0}
\setval{case/svpscan/lc_s12l_7a_vertical_cation/kt80/gsw}{0.0}
\setval{case/svpscan/lc_s12l_7a_vertical_cation/kt80/nao}{1847}
\setval{case/svpscan/lc_s12l_7a_vertical_cation/kt80/status}{converged}
\setval{case/svpscan/lc_s12l_7a_vertical_cation/kt80/t}{1172}
\setval{case/svpscan/lc_s12l_7a_vertical_cation/kt80/tfirst}{24}
\setval{case/svpscan/lc_s12l_7a_vertical_cation/kt80/tfock}{1029}
\setval{case/svpscan/lc_s12l_7a_vertical_cation/kt80/th}{0.3}
\setval{case/svpscan/lc_s12l_7a_vertical_cation/kt80/tlast}{8}
\setval{case/svpscan/lc_s12l_7a_vertical_cation/kt80/tnonfock}{143}
\setval{case/svpscan/lc_s12l_host5/diis/E}{-2871.7384}
\setval{case/svpscan/lc_s12l_host5/diis/N}{19}
\setval{case/svpscan/lc_s12l_host5/diis/gn}{0.0}
\setval{case/svpscan/lc_s12l_host5/diis/nao}{1262}
\setval{case/svpscan/lc_s12l_host5/diis/status}{converged}
\setval{case/svpscan/lc_s12l_host5/diis/t}{43}
\setval{case/svpscan/lc_s12l_host5/diis/tfirst}{3}
\setval{case/svpscan/lc_s12l_host5/diis/tfock}{43}
\setval{case/svpscan/lc_s12l_host5/diis/th}{0.0}
\setval{case/svpscan/lc_s12l_host5/diis/tlast}{1}
\setval{case/svpscan/lc_s12l_host5/diis/tnonfock}{1}
\setval{case/svpscan/lc_s12l_host5/kt0/E}{-2871.7384}
\setval{case/svpscan/lc_s12l_host5/kt0/N}{14}
\setval{case/svpscan/lc_s12l_host5/kt0/Nn}{7}
\setval{case/svpscan/lc_s12l_host5/kt0/Nw}{7}
\setval{case/svpscan/lc_s12l_host5/kt0/gn}{0.0}
\setval{case/svpscan/lc_s12l_host5/kt0/gsw}{0.0}
\setval{case/svpscan/lc_s12l_host5/kt0/nao}{1262}
\setval{case/svpscan/lc_s12l_host5/kt0/status}{converged}
\setval{case/svpscan/lc_s12l_host5/kt0/t}{43}
\setval{case/svpscan/lc_s12l_host5/kt0/tfirst}{3}
\setval{case/svpscan/lc_s12l_host5/kt0/tfock}{34}
\setval{case/svpscan/lc_s12l_host5/kt0/th}{0.0}
\setval{case/svpscan/lc_s12l_host5/kt0/tlast}{2}
\setval{case/svpscan/lc_s12l_host5/kt0/tnonfock}{9}
\setval{case/svpscan/lc_s12l_host5/kt10/E}{-2871.7384}
\setval{case/svpscan/lc_s12l_host5/kt10/N}{13}
\setval{case/svpscan/lc_s12l_host5/kt10/Nn}{6}
\setval{case/svpscan/lc_s12l_host5/kt10/Nw}{7}
\setval{case/svpscan/lc_s12l_host5/kt10/gn}{0.0}
\setval{case/svpscan/lc_s12l_host5/kt10/gsw}{0.0}
\setval{case/svpscan/lc_s12l_host5/kt10/nao}{1262}
\setval{case/svpscan/lc_s12l_host5/kt10/status}{converged}
\setval{case/svpscan/lc_s12l_host5/kt10/t}{36}
\setval{case/svpscan/lc_s12l_host5/kt10/tfirst}{3}
\setval{case/svpscan/lc_s12l_host5/kt10/tfock}{32}
\setval{case/svpscan/lc_s12l_host5/kt10/th}{0.0}
\setval{case/svpscan/lc_s12l_host5/kt10/tlast}{1}
\setval{case/svpscan/lc_s12l_host5/kt10/tnonfock}{4}
\setval{case/svpscan/lc_s12l_host5/kt20/E}{-2871.7384}
\setval{case/svpscan/lc_s12l_host5/kt20/N}{13}
\setval{case/svpscan/lc_s12l_host5/kt20/Nn}{6}
\setval{case/svpscan/lc_s12l_host5/kt20/Nw}{7}
\setval{case/svpscan/lc_s12l_host5/kt20/gn}{0.0}
\setval{case/svpscan/lc_s12l_host5/kt20/gsw}{0.0}
\setval{case/svpscan/lc_s12l_host5/kt20/nao}{1262}
\setval{case/svpscan/lc_s12l_host5/kt20/status}{converged}
\setval{case/svpscan/lc_s12l_host5/kt20/t}{36}
\setval{case/svpscan/lc_s12l_host5/kt20/tfirst}{3}
\setval{case/svpscan/lc_s12l_host5/kt20/tfock}{32}
\setval{case/svpscan/lc_s12l_host5/kt20/th}{0.0}
\setval{case/svpscan/lc_s12l_host5/kt20/tlast}{2}
\setval{case/svpscan/lc_s12l_host5/kt20/tnonfock}{4}
\setval{case/svpscan/lc_s12l_host5/kt30/E}{-2871.7384}
\setval{case/svpscan/lc_s12l_host5/kt30/N}{13}
\setval{case/svpscan/lc_s12l_host5/kt30/Nn}{6}
\setval{case/svpscan/lc_s12l_host5/kt30/Nw}{7}
\setval{case/svpscan/lc_s12l_host5/kt30/gn}{0.0}
\setval{case/svpscan/lc_s12l_host5/kt30/gsw}{0.0}
\setval{case/svpscan/lc_s12l_host5/kt30/nao}{1262}
\setval{case/svpscan/lc_s12l_host5/kt30/status}{converged}
\setval{case/svpscan/lc_s12l_host5/kt30/t}{35}
\setval{case/svpscan/lc_s12l_host5/kt30/tfirst}{3}
\setval{case/svpscan/lc_s12l_host5/kt30/tfock}{31}
\setval{case/svpscan/lc_s12l_host5/kt30/th}{0.0}
\setval{case/svpscan/lc_s12l_host5/kt30/tlast}{2}
\setval{case/svpscan/lc_s12l_host5/kt30/tnonfock}{4}
\setval{case/svpscan/lc_s12l_host5/kt40/E}{-2871.7384}
\setval{case/svpscan/lc_s12l_host5/kt40/N}{14}
\setval{case/svpscan/lc_s12l_host5/kt40/Nn}{7}
\setval{case/svpscan/lc_s12l_host5/kt40/Nw}{7}
\setval{case/svpscan/lc_s12l_host5/kt40/gn}{0.0}
\setval{case/svpscan/lc_s12l_host5/kt40/gsw}{0.0}
\setval{case/svpscan/lc_s12l_host5/kt40/nao}{1262}
\setval{case/svpscan/lc_s12l_host5/kt40/status}{converged}
\setval{case/svpscan/lc_s12l_host5/kt40/t}{38}
\setval{case/svpscan/lc_s12l_host5/kt40/tfirst}{3}
\setval{case/svpscan/lc_s12l_host5/kt40/tfock}{33}
\setval{case/svpscan/lc_s12l_host5/kt40/th}{0.0}
\setval{case/svpscan/lc_s12l_host5/kt40/tlast}{1}
\setval{case/svpscan/lc_s12l_host5/kt40/tnonfock}{5}
\setval{case/svpscan/lc_s12l_host5/kt8/E}{-2871.7384}
\setval{case/svpscan/lc_s12l_host5/kt8/N}{13}
\setval{case/svpscan/lc_s12l_host5/kt8/Nn}{6}
\setval{case/svpscan/lc_s12l_host5/kt8/Nw}{7}
\setval{case/svpscan/lc_s12l_host5/kt8/gn}{0.0}
\setval{case/svpscan/lc_s12l_host5/kt8/gsw}{0.0}
\setval{case/svpscan/lc_s12l_host5/kt8/nao}{1262}
\setval{case/svpscan/lc_s12l_host5/kt8/status}{converged}
\setval{case/svpscan/lc_s12l_host5/kt8/t}{35}
\setval{case/svpscan/lc_s12l_host5/kt8/tfirst}{3}
\setval{case/svpscan/lc_s12l_host5/kt8/tfock}{31}
\setval{case/svpscan/lc_s12l_host5/kt8/th}{0.0}
\setval{case/svpscan/lc_s12l_host5/kt8/tlast}{2}
\setval{case/svpscan/lc_s12l_host5/kt8/tnonfock}{4}
\setval{case/svpscan/lc_s12l_host5/kt80/E}{-2871.7384}
\setval{case/svpscan/lc_s12l_host5/kt80/N}{14}
\setval{case/svpscan/lc_s12l_host5/kt80/Nn}{7}
\setval{case/svpscan/lc_s12l_host5/kt80/Nw}{7}
\setval{case/svpscan/lc_s12l_host5/kt80/gn}{0.0}
\setval{case/svpscan/lc_s12l_host5/kt80/gsw}{0.0}
\setval{case/svpscan/lc_s12l_host5/kt80/nao}{1262}
\setval{case/svpscan/lc_s12l_host5/kt80/status}{converged}
\setval{case/svpscan/lc_s12l_host5/kt80/t}{39}
\setval{case/svpscan/lc_s12l_host5/kt80/tfirst}{3}
\setval{case/svpscan/lc_s12l_host5/kt80/tfock}{33}
\setval{case/svpscan/lc_s12l_host5/kt80/th}{0.0}
\setval{case/svpscan/lc_s12l_host5/kt80/tlast}{1}
\setval{case/svpscan/lc_s12l_host5/kt80/tnonfock}{5}
\setval{case/svpscan/lc_s30l_13/diis/E}{-5130.0750}
\setval{case/svpscan/lc_s30l_13/diis/N}{19}
\setval{case/svpscan/lc_s30l_13/diis/gn}{0.0}
\setval{case/svpscan/lc_s30l_13/diis/nao}{2069}
\setval{case/svpscan/lc_s30l_13/diis/status}{converged}
\setval{case/svpscan/lc_s30l_13/diis/t}{153}
\setval{case/svpscan/lc_s30l_13/diis/tfirst}{12}
\setval{case/svpscan/lc_s30l_13/diis/tfock}{151}
\setval{case/svpscan/lc_s30l_13/diis/th}{0.0}
\setval{case/svpscan/lc_s30l_13/diis/tlast}{4}
\setval{case/svpscan/lc_s30l_13/diis/tnonfock}{1}
\setval{case/svpscan/lc_s30l_13/kt0/E}{-5130.0750}
\setval{case/svpscan/lc_s30l_13/kt0/N}{15}
\setval{case/svpscan/lc_s30l_13/kt0/Nn}{7}
\setval{case/svpscan/lc_s30l_13/kt0/Nw}{8}
\setval{case/svpscan/lc_s30l_13/kt0/gn}{0.0}
\setval{case/svpscan/lc_s30l_13/kt0/gsw}{0.0}
\setval{case/svpscan/lc_s30l_13/kt0/nao}{2069}
\setval{case/svpscan/lc_s30l_13/kt0/status}{converged}
\setval{case/svpscan/lc_s30l_13/kt0/t}{150}
\setval{case/svpscan/lc_s30l_13/kt0/tfirst}{12}
\setval{case/svpscan/lc_s30l_13/kt0/tfock}{129}
\setval{case/svpscan/lc_s30l_13/kt0/th}{0.0}
\setval{case/svpscan/lc_s30l_13/kt0/tlast}{3}
\setval{case/svpscan/lc_s30l_13/kt0/tnonfock}{21}
\setval{case/svpscan/lc_s30l_13/kt10/E}{-5130.0750}
\setval{case/svpscan/lc_s30l_13/kt10/N}{14}
\setval{case/svpscan/lc_s30l_13/kt10/Nn}{6}
\setval{case/svpscan/lc_s30l_13/kt10/Nw}{8}
\setval{case/svpscan/lc_s30l_13/kt10/gn}{0.0}
\setval{case/svpscan/lc_s30l_13/kt10/gsw}{0.0}
\setval{case/svpscan/lc_s30l_13/kt10/nao}{2069}
\setval{case/svpscan/lc_s30l_13/kt10/status}{converged}
\setval{case/svpscan/lc_s30l_13/kt10/t}{135}
\setval{case/svpscan/lc_s30l_13/kt10/tfirst}{12}
\setval{case/svpscan/lc_s30l_13/kt10/tfock}{125}
\setval{case/svpscan/lc_s30l_13/kt10/th}{0.0}
\setval{case/svpscan/lc_s30l_13/kt10/tlast}{4}
\setval{case/svpscan/lc_s30l_13/kt10/tnonfock}{10}
\setval{case/svpscan/lc_s30l_13/kt20/E}{-5130.0750}
\setval{case/svpscan/lc_s30l_13/kt20/N}{14}
\setval{case/svpscan/lc_s30l_13/kt20/Nn}{6}
\setval{case/svpscan/lc_s30l_13/kt20/Nw}{8}
\setval{case/svpscan/lc_s30l_13/kt20/gn}{0.0}
\setval{case/svpscan/lc_s30l_13/kt20/gsw}{0.0}
\setval{case/svpscan/lc_s30l_13/kt20/nao}{2069}
\setval{case/svpscan/lc_s30l_13/kt20/status}{converged}
\setval{case/svpscan/lc_s30l_13/kt20/t}{136}
\setval{case/svpscan/lc_s30l_13/kt20/tfirst}{12}
\setval{case/svpscan/lc_s30l_13/kt20/tfock}{126}
\setval{case/svpscan/lc_s30l_13/kt20/th}{0.0}
\setval{case/svpscan/lc_s30l_13/kt20/tlast}{4}
\setval{case/svpscan/lc_s30l_13/kt20/tnonfock}{10}
\setval{case/svpscan/lc_s30l_13/kt30/E}{-5130.0750}
\setval{case/svpscan/lc_s30l_13/kt30/N}{14}
\setval{case/svpscan/lc_s30l_13/kt30/Nn}{6}
\setval{case/svpscan/lc_s30l_13/kt30/Nw}{8}
\setval{case/svpscan/lc_s30l_13/kt30/gn}{0.0}
\setval{case/svpscan/lc_s30l_13/kt30/gsw}{0.0}
\setval{case/svpscan/lc_s30l_13/kt30/nao}{2069}
\setval{case/svpscan/lc_s30l_13/kt30/status}{converged}
\setval{case/svpscan/lc_s30l_13/kt30/t}{137}
\setval{case/svpscan/lc_s30l_13/kt30/tfirst}{12}
\setval{case/svpscan/lc_s30l_13/kt30/tfock}{126}
\setval{case/svpscan/lc_s30l_13/kt30/th}{0.0}
\setval{case/svpscan/lc_s30l_13/kt30/tlast}{4}
\setval{case/svpscan/lc_s30l_13/kt30/tnonfock}{11}
\setval{case/svpscan/lc_s30l_13/kt40/E}{-5130.0750}
\setval{case/svpscan/lc_s30l_13/kt40/N}{14}
\setval{case/svpscan/lc_s30l_13/kt40/Nn}{6}
\setval{case/svpscan/lc_s30l_13/kt40/Nw}{8}
\setval{case/svpscan/lc_s30l_13/kt40/gn}{0.0}
\setval{case/svpscan/lc_s30l_13/kt40/gsw}{0.0}
\setval{case/svpscan/lc_s30l_13/kt40/nao}{2069}
\setval{case/svpscan/lc_s30l_13/kt40/status}{converged}
\setval{case/svpscan/lc_s30l_13/kt40/t}{137}
\setval{case/svpscan/lc_s30l_13/kt40/tfirst}{12}
\setval{case/svpscan/lc_s30l_13/kt40/tfock}{126}
\setval{case/svpscan/lc_s30l_13/kt40/th}{0.0}
\setval{case/svpscan/lc_s30l_13/kt40/tlast}{4}
\setval{case/svpscan/lc_s30l_13/kt40/tnonfock}{11}
\setval{case/svpscan/lc_s30l_13/kt8/E}{-5130.0750}
\setval{case/svpscan/lc_s30l_13/kt8/N}{14}
\setval{case/svpscan/lc_s30l_13/kt8/Nn}{6}
\setval{case/svpscan/lc_s30l_13/kt8/Nw}{8}
\setval{case/svpscan/lc_s30l_13/kt8/gn}{0.0}
\setval{case/svpscan/lc_s30l_13/kt8/gsw}{0.0}
\setval{case/svpscan/lc_s30l_13/kt8/nao}{2069}
\setval{case/svpscan/lc_s30l_13/kt8/status}{converged}
\setval{case/svpscan/lc_s30l_13/kt8/t}{135}
\setval{case/svpscan/lc_s30l_13/kt8/tfirst}{12}
\setval{case/svpscan/lc_s30l_13/kt8/tfock}{125}
\setval{case/svpscan/lc_s30l_13/kt8/th}{0.0}
\setval{case/svpscan/lc_s30l_13/kt8/tlast}{4}
\setval{case/svpscan/lc_s30l_13/kt8/tnonfock}{10}
\setval{case/svpscan/lc_s30l_13/kt80/E}{-5130.0750}
\setval{case/svpscan/lc_s30l_13/kt80/N}{15}
\setval{case/svpscan/lc_s30l_13/kt80/Nn}{7}
\setval{case/svpscan/lc_s30l_13/kt80/Nw}{8}
\setval{case/svpscan/lc_s30l_13/kt80/gn}{0.0}
\setval{case/svpscan/lc_s30l_13/kt80/gsw}{0.0}
\setval{case/svpscan/lc_s30l_13/kt80/nao}{2069}
\setval{case/svpscan/lc_s30l_13/kt80/status}{converged}
\setval{case/svpscan/lc_s30l_13/kt80/t}{144}
\setval{case/svpscan/lc_s30l_13/kt80/tfirst}{12}
\setval{case/svpscan/lc_s30l_13/kt80/tfock}{130}
\setval{case/svpscan/lc_s30l_13/kt80/th}{0.0}
\setval{case/svpscan/lc_s30l_13/kt80/tlast}{4}
\setval{case/svpscan/lc_s30l_13/kt80/tnonfock}{14}
\setval{case/svpscan/lnci16_molmus_guest_vertical_cation/diis/E}{-5804.8290}
\setval{case/svpscan/lnci16_molmus_guest_vertical_cation/diis/N}{51}
\setval{case/svpscan/lnci16_molmus_guest_vertical_cation/diis/gn}{0.0}
\setval{case/svpscan/lnci16_molmus_guest_vertical_cation/diis/nao}{2214}
\setval{case/svpscan/lnci16_molmus_guest_vertical_cation/diis/status}{converged}
\setval{case/svpscan/lnci16_molmus_guest_vertical_cation/diis/t}{371}
\setval{case/svpscan/lnci16_molmus_guest_vertical_cation/diis/tfirst}{9}
\setval{case/svpscan/lnci16_molmus_guest_vertical_cation/diis/tfock}{363}
\setval{case/svpscan/lnci16_molmus_guest_vertical_cation/diis/th}{0.1}
\setval{case/svpscan/lnci16_molmus_guest_vertical_cation/diis/tlast}{4}
\setval{case/svpscan/lnci16_molmus_guest_vertical_cation/diis/tnonfock}{8}
\setval{case/svpscan/lnci16_molmus_guest_vertical_cation/kt0/E}{-5804.8290}
\setval{case/svpscan/lnci16_molmus_guest_vertical_cation/kt0/N}{35}
\setval{case/svpscan/lnci16_molmus_guest_vertical_cation/kt0/Nn}{11}
\setval{case/svpscan/lnci16_molmus_guest_vertical_cation/kt0/Nw}{24}
\setval{case/svpscan/lnci16_molmus_guest_vertical_cation/kt0/gn}{0.0}
\setval{case/svpscan/lnci16_molmus_guest_vertical_cation/kt0/gsw}{0.0}
\setval{case/svpscan/lnci16_molmus_guest_vertical_cation/kt0/nao}{2214}
\setval{case/svpscan/lnci16_molmus_guest_vertical_cation/kt0/status}{converged}
\setval{case/svpscan/lnci16_molmus_guest_vertical_cation/kt0/t}{349}
\setval{case/svpscan/lnci16_molmus_guest_vertical_cation/kt0/tfirst}{9}
\setval{case/svpscan/lnci16_molmus_guest_vertical_cation/kt0/tfock}{271}
\setval{case/svpscan/lnci16_molmus_guest_vertical_cation/kt0/th}{0.1}
\setval{case/svpscan/lnci16_molmus_guest_vertical_cation/kt0/tlast}{4}
\setval{case/svpscan/lnci16_molmus_guest_vertical_cation/kt0/tnonfock}{78}
\setval{case/svpscan/lnci16_molmus_guest_vertical_cation/kt10/E}{-5804.8290}
\setval{case/svpscan/lnci16_molmus_guest_vertical_cation/kt10/N}{35}
\setval{case/svpscan/lnci16_molmus_guest_vertical_cation/kt10/Nn}{11}
\setval{case/svpscan/lnci16_molmus_guest_vertical_cation/kt10/Nw}{24}
\setval{case/svpscan/lnci16_molmus_guest_vertical_cation/kt10/gn}{0.0}
\setval{case/svpscan/lnci16_molmus_guest_vertical_cation/kt10/gsw}{0.0}
\setval{case/svpscan/lnci16_molmus_guest_vertical_cation/kt10/nao}{2214}
\setval{case/svpscan/lnci16_molmus_guest_vertical_cation/kt10/status}{converged}
\setval{case/svpscan/lnci16_molmus_guest_vertical_cation/kt10/t}{328}
\setval{case/svpscan/lnci16_molmus_guest_vertical_cation/kt10/tfirst}{9}
\setval{case/svpscan/lnci16_molmus_guest_vertical_cation/kt10/tfock}{271}
\setval{case/svpscan/lnci16_molmus_guest_vertical_cation/kt10/th}{0.1}
\setval{case/svpscan/lnci16_molmus_guest_vertical_cation/kt10/tlast}{4}
\setval{case/svpscan/lnci16_molmus_guest_vertical_cation/kt10/tnonfock}{56}
\setval{case/svpscan/lnci16_molmus_guest_vertical_cation/kt20/E}{-5804.8290}
\setval{case/svpscan/lnci16_molmus_guest_vertical_cation/kt20/N}{35}
\setval{case/svpscan/lnci16_molmus_guest_vertical_cation/kt20/Nn}{11}
\setval{case/svpscan/lnci16_molmus_guest_vertical_cation/kt20/Nw}{24}
\setval{case/svpscan/lnci16_molmus_guest_vertical_cation/kt20/gn}{0.0}
\setval{case/svpscan/lnci16_molmus_guest_vertical_cation/kt20/gsw}{0.0}
\setval{case/svpscan/lnci16_molmus_guest_vertical_cation/kt20/nao}{2214}
\setval{case/svpscan/lnci16_molmus_guest_vertical_cation/kt20/status}{converged}
\setval{case/svpscan/lnci16_molmus_guest_vertical_cation/kt20/t}{329}
\setval{case/svpscan/lnci16_molmus_guest_vertical_cation/kt20/tfirst}{9}
\setval{case/svpscan/lnci16_molmus_guest_vertical_cation/kt20/tfock}{271}
\setval{case/svpscan/lnci16_molmus_guest_vertical_cation/kt20/th}{0.1}
\setval{case/svpscan/lnci16_molmus_guest_vertical_cation/kt20/tlast}{4}
\setval{case/svpscan/lnci16_molmus_guest_vertical_cation/kt20/tnonfock}{58}
\setval{case/svpscan/lnci16_molmus_guest_vertical_cation/kt30/E}{-5804.8290}
\setval{case/svpscan/lnci16_molmus_guest_vertical_cation/kt30/N}{34}
\setval{case/svpscan/lnci16_molmus_guest_vertical_cation/kt30/Nn}{10}
\setval{case/svpscan/lnci16_molmus_guest_vertical_cation/kt30/Nw}{24}
\setval{case/svpscan/lnci16_molmus_guest_vertical_cation/kt30/gn}{0.0}
\setval{case/svpscan/lnci16_molmus_guest_vertical_cation/kt30/gsw}{0.0}
\setval{case/svpscan/lnci16_molmus_guest_vertical_cation/kt30/nao}{2214}
\setval{case/svpscan/lnci16_molmus_guest_vertical_cation/kt30/status}{converged}
\setval{case/svpscan/lnci16_molmus_guest_vertical_cation/kt30/t}{324}
\setval{case/svpscan/lnci16_molmus_guest_vertical_cation/kt30/tfirst}{9}
\setval{case/svpscan/lnci16_molmus_guest_vertical_cation/kt30/tfock}{268}
\setval{case/svpscan/lnci16_molmus_guest_vertical_cation/kt30/th}{0.1}
\setval{case/svpscan/lnci16_molmus_guest_vertical_cation/kt30/tlast}{4}
\setval{case/svpscan/lnci16_molmus_guest_vertical_cation/kt30/tnonfock}{56}
\setval{case/svpscan/lnci16_molmus_guest_vertical_cation/kt40/E}{-5804.8290}
\setval{case/svpscan/lnci16_molmus_guest_vertical_cation/kt40/N}{35}
\setval{case/svpscan/lnci16_molmus_guest_vertical_cation/kt40/Nn}{11}
\setval{case/svpscan/lnci16_molmus_guest_vertical_cation/kt40/Nw}{24}
\setval{case/svpscan/lnci16_molmus_guest_vertical_cation/kt40/gn}{0.0}
\setval{case/svpscan/lnci16_molmus_guest_vertical_cation/kt40/gsw}{0.0}
\setval{case/svpscan/lnci16_molmus_guest_vertical_cation/kt40/nao}{2214}
\setval{case/svpscan/lnci16_molmus_guest_vertical_cation/kt40/status}{converged}
\setval{case/svpscan/lnci16_molmus_guest_vertical_cation/kt40/t}{334}
\setval{case/svpscan/lnci16_molmus_guest_vertical_cation/kt40/tfirst}{10}
\setval{case/svpscan/lnci16_molmus_guest_vertical_cation/kt40/tfock}{271}
\setval{case/svpscan/lnci16_molmus_guest_vertical_cation/kt40/th}{0.1}
\setval{case/svpscan/lnci16_molmus_guest_vertical_cation/kt40/tlast}{4}
\setval{case/svpscan/lnci16_molmus_guest_vertical_cation/kt40/tnonfock}{63}
\setval{case/svpscan/lnci16_molmus_guest_vertical_cation/kt8/E}{-5804.8290}
\setval{case/svpscan/lnci16_molmus_guest_vertical_cation/kt8/N}{35}
\setval{case/svpscan/lnci16_molmus_guest_vertical_cation/kt8/Nn}{11}
\setval{case/svpscan/lnci16_molmus_guest_vertical_cation/kt8/Nw}{24}
\setval{case/svpscan/lnci16_molmus_guest_vertical_cation/kt8/gn}{0.0}
\setval{case/svpscan/lnci16_molmus_guest_vertical_cation/kt8/gsw}{0.0}
\setval{case/svpscan/lnci16_molmus_guest_vertical_cation/kt8/nao}{2214}
\setval{case/svpscan/lnci16_molmus_guest_vertical_cation/kt8/status}{converged}
\setval{case/svpscan/lnci16_molmus_guest_vertical_cation/kt8/t}{328}
\setval{case/svpscan/lnci16_molmus_guest_vertical_cation/kt8/tfirst}{9}
\setval{case/svpscan/lnci16_molmus_guest_vertical_cation/kt8/tfock}{272}
\setval{case/svpscan/lnci16_molmus_guest_vertical_cation/kt8/th}{0.1}
\setval{case/svpscan/lnci16_molmus_guest_vertical_cation/kt8/tlast}{4}
\setval{case/svpscan/lnci16_molmus_guest_vertical_cation/kt8/tnonfock}{56}
\setval{case/svpscan/lnci16_molmus_guest_vertical_cation/kt80/E}{-5804.8290}
\setval{case/svpscan/lnci16_molmus_guest_vertical_cation/kt80/N}{35}
\setval{case/svpscan/lnci16_molmus_guest_vertical_cation/kt80/Nn}{11}
\setval{case/svpscan/lnci16_molmus_guest_vertical_cation/kt80/Nw}{24}
\setval{case/svpscan/lnci16_molmus_guest_vertical_cation/kt80/gn}{0.0}
\setval{case/svpscan/lnci16_molmus_guest_vertical_cation/kt80/gsw}{0.0}
\setval{case/svpscan/lnci16_molmus_guest_vertical_cation/kt80/nao}{2214}
\setval{case/svpscan/lnci16_molmus_guest_vertical_cation/kt80/status}{converged}
\setval{case/svpscan/lnci16_molmus_guest_vertical_cation/kt80/t}{343}
\setval{case/svpscan/lnci16_molmus_guest_vertical_cation/kt80/tfirst}{9}
\setval{case/svpscan/lnci16_molmus_guest_vertical_cation/kt80/tfock}{272}
\setval{case/svpscan/lnci16_molmus_guest_vertical_cation/kt80/th}{0.1}
\setval{case/svpscan/lnci16_molmus_guest_vertical_cation/kt80/tlast}{4}
\setval{case/svpscan/lnci16_molmus_guest_vertical_cation/kt80/tnonfock}{71}
\setval{case/svpscan/pah_acene16_triplet/diis/E}{-2531.9711}
\setval{case/svpscan/pah_acene16_triplet/diis/N}{33}
\setval{case/svpscan/pah_acene16_triplet/diis/gn}{0.0}
\setval{case/svpscan/pah_acene16_triplet/diis/nao}{1104}
\setval{case/svpscan/pah_acene16_triplet/diis/status}{converged}
\setval{case/svpscan/pah_acene16_triplet/diis/t}{62}
\setval{case/svpscan/pah_acene16_triplet/diis/tfirst}{2}
\setval{case/svpscan/pah_acene16_triplet/diis/tfock}{60}
\setval{case/svpscan/pah_acene16_triplet/diis/th}{0.0}
\setval{case/svpscan/pah_acene16_triplet/diis/tlast}{1}
\setval{case/svpscan/pah_acene16_triplet/diis/tnonfock}{2}
\setval{case/svpscan/pah_acene16_triplet/kt0/E}{-2531.9711}
\setval{case/svpscan/pah_acene16_triplet/kt0/N}{17}
\setval{case/svpscan/pah_acene16_triplet/kt0/Nn}{10}
\setval{case/svpscan/pah_acene16_triplet/kt0/Nw}{7}
\setval{case/svpscan/pah_acene16_triplet/kt0/gn}{0.0}
\setval{case/svpscan/pah_acene16_triplet/kt0/gsw}{0.0}
\setval{case/svpscan/pah_acene16_triplet/kt0/nao}{1104}
\setval{case/svpscan/pah_acene16_triplet/kt0/status}{converged}
\setval{case/svpscan/pah_acene16_triplet/kt0/t}{44}
\setval{case/svpscan/pah_acene16_triplet/kt0/tfirst}{2}
\setval{case/svpscan/pah_acene16_triplet/kt0/tfock}{34}
\setval{case/svpscan/pah_acene16_triplet/kt0/th}{0.0}
\setval{case/svpscan/pah_acene16_triplet/kt0/tlast}{1}
\setval{case/svpscan/pah_acene16_triplet/kt0/tnonfock}{9}
\setval{case/svpscan/pah_acene16_triplet/kt10/E}{-2531.9711}
\setval{case/svpscan/pah_acene16_triplet/kt10/N}{17}
\setval{case/svpscan/pah_acene16_triplet/kt10/Nn}{10}
\setval{case/svpscan/pah_acene16_triplet/kt10/Nw}{7}
\setval{case/svpscan/pah_acene16_triplet/kt10/gn}{0.0}
\setval{case/svpscan/pah_acene16_triplet/kt10/gsw}{0.0}
\setval{case/svpscan/pah_acene16_triplet/kt10/nao}{1104}
\setval{case/svpscan/pah_acene16_triplet/kt10/status}{converged}
\setval{case/svpscan/pah_acene16_triplet/kt10/t}{42}
\setval{case/svpscan/pah_acene16_triplet/kt10/tfirst}{2}
\setval{case/svpscan/pah_acene16_triplet/kt10/tfock}{34}
\setval{case/svpscan/pah_acene16_triplet/kt10/th}{0.0}
\setval{case/svpscan/pah_acene16_triplet/kt10/tlast}{2}
\setval{case/svpscan/pah_acene16_triplet/kt10/tnonfock}{8}
\setval{case/svpscan/pah_acene16_triplet/kt20/E}{-2531.9711}
\setval{case/svpscan/pah_acene16_triplet/kt20/N}{17}
\setval{case/svpscan/pah_acene16_triplet/kt20/Nn}{10}
\setval{case/svpscan/pah_acene16_triplet/kt20/Nw}{7}
\setval{case/svpscan/pah_acene16_triplet/kt20/gn}{0.0}
\setval{case/svpscan/pah_acene16_triplet/kt20/gsw}{0.0}
\setval{case/svpscan/pah_acene16_triplet/kt20/nao}{1104}
\setval{case/svpscan/pah_acene16_triplet/kt20/status}{converged}
\setval{case/svpscan/pah_acene16_triplet/kt20/t}{42}
\setval{case/svpscan/pah_acene16_triplet/kt20/tfirst}{2}
\setval{case/svpscan/pah_acene16_triplet/kt20/tfock}{33}
\setval{case/svpscan/pah_acene16_triplet/kt20/th}{0.0}
\setval{case/svpscan/pah_acene16_triplet/kt20/tlast}{2}
\setval{case/svpscan/pah_acene16_triplet/kt20/tnonfock}{9}
\setval{case/svpscan/pah_acene16_triplet/kt30/E}{-2531.9711}
\setval{case/svpscan/pah_acene16_triplet/kt30/N}{17}
\setval{case/svpscan/pah_acene16_triplet/kt30/Nn}{10}
\setval{case/svpscan/pah_acene16_triplet/kt30/Nw}{7}
\setval{case/svpscan/pah_acene16_triplet/kt30/gn}{0.0}
\setval{case/svpscan/pah_acene16_triplet/kt30/gsw}{0.0}
\setval{case/svpscan/pah_acene16_triplet/kt30/nao}{1104}
\setval{case/svpscan/pah_acene16_triplet/kt30/status}{converged}
\setval{case/svpscan/pah_acene16_triplet/kt30/t}{43}
\setval{case/svpscan/pah_acene16_triplet/kt30/tfirst}{2}
\setval{case/svpscan/pah_acene16_triplet/kt30/tfock}{34}
\setval{case/svpscan/pah_acene16_triplet/kt30/th}{0.0}
\setval{case/svpscan/pah_acene16_triplet/kt30/tlast}{1}
\setval{case/svpscan/pah_acene16_triplet/kt30/tnonfock}{9}
\setval{case/svpscan/pah_acene16_triplet/kt40/E}{-2531.9711}
\setval{case/svpscan/pah_acene16_triplet/kt40/N}{17}
\setval{case/svpscan/pah_acene16_triplet/kt40/Nn}{10}
\setval{case/svpscan/pah_acene16_triplet/kt40/Nw}{7}
\setval{case/svpscan/pah_acene16_triplet/kt40/gn}{0.0}
\setval{case/svpscan/pah_acene16_triplet/kt40/gsw}{0.0}
\setval{case/svpscan/pah_acene16_triplet/kt40/nao}{1104}
\setval{case/svpscan/pah_acene16_triplet/kt40/status}{converged}
\setval{case/svpscan/pah_acene16_triplet/kt40/t}{43}
\setval{case/svpscan/pah_acene16_triplet/kt40/tfirst}{2}
\setval{case/svpscan/pah_acene16_triplet/kt40/tfock}{34}
\setval{case/svpscan/pah_acene16_triplet/kt40/th}{0.0}
\setval{case/svpscan/pah_acene16_triplet/kt40/tlast}{2}
\setval{case/svpscan/pah_acene16_triplet/kt40/tnonfock}{9}
\setval{case/svpscan/pah_acene16_triplet/kt8/E}{-2531.9711}
\setval{case/svpscan/pah_acene16_triplet/kt8/N}{18}
\setval{case/svpscan/pah_acene16_triplet/kt8/Nn}{11}
\setval{case/svpscan/pah_acene16_triplet/kt8/Nw}{7}
\setval{case/svpscan/pah_acene16_triplet/kt8/gn}{0.0}
\setval{case/svpscan/pah_acene16_triplet/kt8/gsw}{0.0}
\setval{case/svpscan/pah_acene16_triplet/kt8/nao}{1104}
\setval{case/svpscan/pah_acene16_triplet/kt8/status}{converged}
\setval{case/svpscan/pah_acene16_triplet/kt8/t}{44}
\setval{case/svpscan/pah_acene16_triplet/kt8/tfirst}{2}
\setval{case/svpscan/pah_acene16_triplet/kt8/tfock}{35}
\setval{case/svpscan/pah_acene16_triplet/kt8/th}{0.0}
\setval{case/svpscan/pah_acene16_triplet/kt8/tlast}{1}
\setval{case/svpscan/pah_acene16_triplet/kt8/tnonfock}{9}
\setval{case/svpscan/pah_acene16_triplet/kt80/E}{-2531.9711}
\setval{case/svpscan/pah_acene16_triplet/kt80/N}{17}
\setval{case/svpscan/pah_acene16_triplet/kt80/Nn}{10}
\setval{case/svpscan/pah_acene16_triplet/kt80/Nw}{7}
\setval{case/svpscan/pah_acene16_triplet/kt80/gn}{0.0}
\setval{case/svpscan/pah_acene16_triplet/kt80/gsw}{0.0}
\setval{case/svpscan/pah_acene16_triplet/kt80/nao}{1104}
\setval{case/svpscan/pah_acene16_triplet/kt80/status}{converged}
\setval{case/svpscan/pah_acene16_triplet/kt80/t}{43}
\setval{case/svpscan/pah_acene16_triplet/kt80/tfirst}{2}
\setval{case/svpscan/pah_acene16_triplet/kt80/tfock}{33}
\setval{case/svpscan/pah_acene16_triplet/kt80/th}{0.0}
\setval{case/svpscan/pah_acene16_triplet/kt80/tlast}{2}
\setval{case/svpscan/pah_acene16_triplet/kt80/tnonfock}{9}
\setval{case/svpscan/pah_acene20_triplet/diis/E}{-3145.3594}
\setval{case/svpscan/pah_acene20_triplet/diis/N}{36}
\setval{case/svpscan/pah_acene20_triplet/diis/gn}{0.0}
\setval{case/svpscan/pah_acene20_triplet/diis/nao}{1368}
\setval{case/svpscan/pah_acene20_triplet/diis/status}{converged}
\setval{case/svpscan/pah_acene20_triplet/diis/t}{90}
\setval{case/svpscan/pah_acene20_triplet/diis/tfirst}{3}
\setval{case/svpscan/pah_acene20_triplet/diis/tfock}{88}
\setval{case/svpscan/pah_acene20_triplet/diis/th}{0.0}
\setval{case/svpscan/pah_acene20_triplet/diis/tlast}{2}
\setval{case/svpscan/pah_acene20_triplet/diis/tnonfock}{2}
\setval{case/svpscan/pah_acene20_triplet/kt0/E}{-3145.3594}
\setval{case/svpscan/pah_acene20_triplet/kt0/N}{18}
\setval{case/svpscan/pah_acene20_triplet/kt0/Nn}{10}
\setval{case/svpscan/pah_acene20_triplet/kt0/Nw}{8}
\setval{case/svpscan/pah_acene20_triplet/kt0/gn}{0.0}
\setval{case/svpscan/pah_acene20_triplet/kt0/gsw}{0.0}
\setval{case/svpscan/pah_acene20_triplet/kt0/nao}{1368}
\setval{case/svpscan/pah_acene20_triplet/kt0/status}{converged}
\setval{case/svpscan/pah_acene20_triplet/kt0/t}{62}
\setval{case/svpscan/pah_acene20_triplet/kt0/tfirst}{3}
\setval{case/svpscan/pah_acene20_triplet/kt0/tfock}{47}
\setval{case/svpscan/pah_acene20_triplet/kt0/th}{0.0}
\setval{case/svpscan/pah_acene20_triplet/kt0/tlast}{2}
\setval{case/svpscan/pah_acene20_triplet/kt0/tnonfock}{15}
\setval{case/svpscan/pah_acene20_triplet/kt10/E}{-3145.3594}
\setval{case/svpscan/pah_acene20_triplet/kt10/N}{19}
\setval{case/svpscan/pah_acene20_triplet/kt10/Nn}{11}
\setval{case/svpscan/pah_acene20_triplet/kt10/Nw}{8}
\setval{case/svpscan/pah_acene20_triplet/kt10/gn}{0.0}
\setval{case/svpscan/pah_acene20_triplet/kt10/gsw}{0.0}
\setval{case/svpscan/pah_acene20_triplet/kt10/nao}{1368}
\setval{case/svpscan/pah_acene20_triplet/kt10/status}{converged}
\setval{case/svpscan/pah_acene20_triplet/kt10/t}{62}
\setval{case/svpscan/pah_acene20_triplet/kt10/tfirst}{3}
\setval{case/svpscan/pah_acene20_triplet/kt10/tfock}{50}
\setval{case/svpscan/pah_acene20_triplet/kt10/th}{0.0}
\setval{case/svpscan/pah_acene20_triplet/kt10/tlast}{2}
\setval{case/svpscan/pah_acene20_triplet/kt10/tnonfock}{12}
\setval{case/svpscan/pah_acene20_triplet/kt20/E}{-3145.3594}
\setval{case/svpscan/pah_acene20_triplet/kt20/N}{18}
\setval{case/svpscan/pah_acene20_triplet/kt20/Nn}{10}
\setval{case/svpscan/pah_acene20_triplet/kt20/Nw}{8}
\setval{case/svpscan/pah_acene20_triplet/kt20/gn}{0.0}
\setval{case/svpscan/pah_acene20_triplet/kt20/gsw}{0.0}
\setval{case/svpscan/pah_acene20_triplet/kt20/nao}{1368}
\setval{case/svpscan/pah_acene20_triplet/kt20/status}{converged}
\setval{case/svpscan/pah_acene20_triplet/kt20/t}{59}
\setval{case/svpscan/pah_acene20_triplet/kt20/tfirst}{3}
\setval{case/svpscan/pah_acene20_triplet/kt20/tfock}{47}
\setval{case/svpscan/pah_acene20_triplet/kt20/th}{0.0}
\setval{case/svpscan/pah_acene20_triplet/kt20/tlast}{2}
\setval{case/svpscan/pah_acene20_triplet/kt20/tnonfock}{12}
\setval{case/svpscan/pah_acene20_triplet/kt30/E}{-3145.3594}
\setval{case/svpscan/pah_acene20_triplet/kt30/N}{18}
\setval{case/svpscan/pah_acene20_triplet/kt30/Nn}{10}
\setval{case/svpscan/pah_acene20_triplet/kt30/Nw}{8}
\setval{case/svpscan/pah_acene20_triplet/kt30/gn}{0.0}
\setval{case/svpscan/pah_acene20_triplet/kt30/gsw}{0.0}
\setval{case/svpscan/pah_acene20_triplet/kt30/nao}{1368}
\setval{case/svpscan/pah_acene20_triplet/kt30/status}{converged}
\setval{case/svpscan/pah_acene20_triplet/kt30/t}{59}
\setval{case/svpscan/pah_acene20_triplet/kt30/tfirst}{3}
\setval{case/svpscan/pah_acene20_triplet/kt30/tfock}{47}
\setval{case/svpscan/pah_acene20_triplet/kt30/th}{0.0}
\setval{case/svpscan/pah_acene20_triplet/kt30/tlast}{2}
\setval{case/svpscan/pah_acene20_triplet/kt30/tnonfock}{12}
\setval{case/svpscan/pah_acene20_triplet/kt40/E}{-3145.3594}
\setval{case/svpscan/pah_acene20_triplet/kt40/N}{18}
\setval{case/svpscan/pah_acene20_triplet/kt40/Nn}{10}
\setval{case/svpscan/pah_acene20_triplet/kt40/Nw}{8}
\setval{case/svpscan/pah_acene20_triplet/kt40/gn}{0.0}
\setval{case/svpscan/pah_acene20_triplet/kt40/gsw}{0.0}
\setval{case/svpscan/pah_acene20_triplet/kt40/nao}{1368}
\setval{case/svpscan/pah_acene20_triplet/kt40/status}{converged}
\setval{case/svpscan/pah_acene20_triplet/kt40/t}{61}
\setval{case/svpscan/pah_acene20_triplet/kt40/tfirst}{3}
\setval{case/svpscan/pah_acene20_triplet/kt40/tfock}{47}
\setval{case/svpscan/pah_acene20_triplet/kt40/th}{0.0}
\setval{case/svpscan/pah_acene20_triplet/kt40/tlast}{2}
\setval{case/svpscan/pah_acene20_triplet/kt40/tnonfock}{13}
\setval{case/svpscan/pah_acene20_triplet/kt8/E}{-3145.3594}
\setval{case/svpscan/pah_acene20_triplet/kt8/N}{19}
\setval{case/svpscan/pah_acene20_triplet/kt8/Nn}{11}
\setval{case/svpscan/pah_acene20_triplet/kt8/Nw}{8}
\setval{case/svpscan/pah_acene20_triplet/kt8/gn}{0.0}
\setval{case/svpscan/pah_acene20_triplet/kt8/gsw}{0.0}
\setval{case/svpscan/pah_acene20_triplet/kt8/nao}{1368}
\setval{case/svpscan/pah_acene20_triplet/kt8/status}{converged}
\setval{case/svpscan/pah_acene20_triplet/kt8/t}{62}
\setval{case/svpscan/pah_acene20_triplet/kt8/tfirst}{3}
\setval{case/svpscan/pah_acene20_triplet/kt8/tfock}{50}
\setval{case/svpscan/pah_acene20_triplet/kt8/th}{0.0}
\setval{case/svpscan/pah_acene20_triplet/kt8/tlast}{2}
\setval{case/svpscan/pah_acene20_triplet/kt8/tnonfock}{12}
\setval{case/svpscan/pah_acene20_triplet/kt80/E}{-3145.3594}
\setval{case/svpscan/pah_acene20_triplet/kt80/N}{18}
\setval{case/svpscan/pah_acene20_triplet/kt80/Nn}{10}
\setval{case/svpscan/pah_acene20_triplet/kt80/Nw}{8}
\setval{case/svpscan/pah_acene20_triplet/kt80/gn}{0.0}
\setval{case/svpscan/pah_acene20_triplet/kt80/gsw}{0.0}
\setval{case/svpscan/pah_acene20_triplet/kt80/nao}{1368}
\setval{case/svpscan/pah_acene20_triplet/kt80/status}{converged}
\setval{case/svpscan/pah_acene20_triplet/kt80/t}{62}
\setval{case/svpscan/pah_acene20_triplet/kt80/tfirst}{3}
\setval{case/svpscan/pah_acene20_triplet/kt80/tfock}{48}
\setval{case/svpscan/pah_acene20_triplet/kt80/th}{0.0}
\setval{case/svpscan/pah_acene20_triplet/kt80/tlast}{2}
\setval{case/svpscan/pah_acene20_triplet/kt80/tnonfock}{14}
\setval{case/svpscan/pah_triangulene7_hs/diis/E}{-2981.6610}
\setval{case/svpscan/pah_triangulene7_hs/diis/N}{24}
\setval{case/svpscan/pah_triangulene7_hs/diis/gn}{0.0}
\setval{case/svpscan/pah_triangulene7_hs/diis/nao}{1212}
\setval{case/svpscan/pah_triangulene7_hs/diis/status}{converged}
\setval{case/svpscan/pah_triangulene7_hs/diis/t}{79}
\setval{case/svpscan/pah_triangulene7_hs/diis/tfirst}{4}
\setval{case/svpscan/pah_triangulene7_hs/diis/tfock}{77}
\setval{case/svpscan/pah_triangulene7_hs/diis/th}{0.0}
\setval{case/svpscan/pah_triangulene7_hs/diis/tlast}{2}
\setval{case/svpscan/pah_triangulene7_hs/diis/tnonfock}{1}
\setval{case/svpscan/pah_triangulene7_hs/kt0/E}{-2981.6610}
\setval{case/svpscan/pah_triangulene7_hs/kt0/N}{16}
\setval{case/svpscan/pah_triangulene7_hs/kt0/Nn}{9}
\setval{case/svpscan/pah_triangulene7_hs/kt0/Nw}{7}
\setval{case/svpscan/pah_triangulene7_hs/kt0/gn}{0.0}
\setval{case/svpscan/pah_triangulene7_hs/kt0/gsw}{0.0}
\setval{case/svpscan/pah_triangulene7_hs/kt0/nao}{1212}
\setval{case/svpscan/pah_triangulene7_hs/kt0/status}{converged}
\setval{case/svpscan/pah_triangulene7_hs/kt0/t}{67}
\setval{case/svpscan/pah_triangulene7_hs/kt0/tfirst}{4}
\setval{case/svpscan/pah_triangulene7_hs/kt0/tfock}{55}
\setval{case/svpscan/pah_triangulene7_hs/kt0/th}{0.0}
\setval{case/svpscan/pah_triangulene7_hs/kt0/tlast}{2}
\setval{case/svpscan/pah_triangulene7_hs/kt0/tnonfock}{12}
\setval{case/svpscan/pah_triangulene7_hs/kt10/E}{-2981.6610}
\setval{case/svpscan/pah_triangulene7_hs/kt10/N}{16}
\setval{case/svpscan/pah_triangulene7_hs/kt10/Nn}{9}
\setval{case/svpscan/pah_triangulene7_hs/kt10/Nw}{7}
\setval{case/svpscan/pah_triangulene7_hs/kt10/gn}{0.0}
\setval{case/svpscan/pah_triangulene7_hs/kt10/gsw}{0.0}
\setval{case/svpscan/pah_triangulene7_hs/kt10/nao}{1212}
\setval{case/svpscan/pah_triangulene7_hs/kt10/status}{converged}
\setval{case/svpscan/pah_triangulene7_hs/kt10/t}{65}
\setval{case/svpscan/pah_triangulene7_hs/kt10/tfirst}{4}
\setval{case/svpscan/pah_triangulene7_hs/kt10/tfock}{56}
\setval{case/svpscan/pah_triangulene7_hs/kt10/th}{0.0}
\setval{case/svpscan/pah_triangulene7_hs/kt10/tlast}{2}
\setval{case/svpscan/pah_triangulene7_hs/kt10/tnonfock}{9}
\setval{case/svpscan/pah_triangulene7_hs/kt20/E}{-2981.6610}
\setval{case/svpscan/pah_triangulene7_hs/kt20/N}{16}
\setval{case/svpscan/pah_triangulene7_hs/kt20/Nn}{9}
\setval{case/svpscan/pah_triangulene7_hs/kt20/Nw}{7}
\setval{case/svpscan/pah_triangulene7_hs/kt20/gn}{0.0}
\setval{case/svpscan/pah_triangulene7_hs/kt20/gsw}{0.0}
\setval{case/svpscan/pah_triangulene7_hs/kt20/nao}{1212}
\setval{case/svpscan/pah_triangulene7_hs/kt20/status}{converged}
\setval{case/svpscan/pah_triangulene7_hs/kt20/t}{65}
\setval{case/svpscan/pah_triangulene7_hs/kt20/tfirst}{4}
\setval{case/svpscan/pah_triangulene7_hs/kt20/tfock}{55}
\setval{case/svpscan/pah_triangulene7_hs/kt20/th}{0.0}
\setval{case/svpscan/pah_triangulene7_hs/kt20/tlast}{2}
\setval{case/svpscan/pah_triangulene7_hs/kt20/tnonfock}{10}
\setval{case/svpscan/pah_triangulene7_hs/kt30/E}{-2981.6610}
\setval{case/svpscan/pah_triangulene7_hs/kt30/N}{16}
\setval{case/svpscan/pah_triangulene7_hs/kt30/Nn}{9}
\setval{case/svpscan/pah_triangulene7_hs/kt30/Nw}{7}
\setval{case/svpscan/pah_triangulene7_hs/kt30/gn}{0.0}
\setval{case/svpscan/pah_triangulene7_hs/kt30/gsw}{0.0}
\setval{case/svpscan/pah_triangulene7_hs/kt30/nao}{1212}
\setval{case/svpscan/pah_triangulene7_hs/kt30/status}{converged}
\setval{case/svpscan/pah_triangulene7_hs/kt30/t}{66}
\setval{case/svpscan/pah_triangulene7_hs/kt30/tfirst}{4}
\setval{case/svpscan/pah_triangulene7_hs/kt30/tfock}{56}
\setval{case/svpscan/pah_triangulene7_hs/kt30/th}{0.0}
\setval{case/svpscan/pah_triangulene7_hs/kt30/tlast}{3}
\setval{case/svpscan/pah_triangulene7_hs/kt30/tnonfock}{11}
\setval{case/svpscan/pah_triangulene7_hs/kt40/E}{-2981.6610}
\setval{case/svpscan/pah_triangulene7_hs/kt40/N}{16}
\setval{case/svpscan/pah_triangulene7_hs/kt40/Nn}{9}
\setval{case/svpscan/pah_triangulene7_hs/kt40/Nw}{7}
\setval{case/svpscan/pah_triangulene7_hs/kt40/gn}{0.0}
\setval{case/svpscan/pah_triangulene7_hs/kt40/gsw}{0.0}
\setval{case/svpscan/pah_triangulene7_hs/kt40/nao}{1212}
\setval{case/svpscan/pah_triangulene7_hs/kt40/status}{converged}
\setval{case/svpscan/pah_triangulene7_hs/kt40/t}{65}
\setval{case/svpscan/pah_triangulene7_hs/kt40/tfirst}{4}
\setval{case/svpscan/pah_triangulene7_hs/kt40/tfock}{55}
\setval{case/svpscan/pah_triangulene7_hs/kt40/th}{0.0}
\setval{case/svpscan/pah_triangulene7_hs/kt40/tlast}{2}
\setval{case/svpscan/pah_triangulene7_hs/kt40/tnonfock}{10}
\setval{case/svpscan/pah_triangulene7_hs/kt8/E}{-2981.6610}
\setval{case/svpscan/pah_triangulene7_hs/kt8/N}{17}
\setval{case/svpscan/pah_triangulene7_hs/kt8/Nn}{10}
\setval{case/svpscan/pah_triangulene7_hs/kt8/Nw}{7}
\setval{case/svpscan/pah_triangulene7_hs/kt8/gn}{0.0}
\setval{case/svpscan/pah_triangulene7_hs/kt8/gsw}{0.0}
\setval{case/svpscan/pah_triangulene7_hs/kt8/nao}{1212}
\setval{case/svpscan/pah_triangulene7_hs/kt8/status}{converged}
\setval{case/svpscan/pah_triangulene7_hs/kt8/t}{68}
\setval{case/svpscan/pah_triangulene7_hs/kt8/tfirst}{4}
\setval{case/svpscan/pah_triangulene7_hs/kt8/tfock}{57}
\setval{case/svpscan/pah_triangulene7_hs/kt8/th}{0.0}
\setval{case/svpscan/pah_triangulene7_hs/kt8/tlast}{2}
\setval{case/svpscan/pah_triangulene7_hs/kt8/tnonfock}{10}
\setval{case/svpscan/pah_triangulene7_hs/kt80/E}{-2981.6610}
\setval{case/svpscan/pah_triangulene7_hs/kt80/N}{16}
\setval{case/svpscan/pah_triangulene7_hs/kt80/Nn}{9}
\setval{case/svpscan/pah_triangulene7_hs/kt80/Nw}{7}
\setval{case/svpscan/pah_triangulene7_hs/kt80/gn}{0.0}
\setval{case/svpscan/pah_triangulene7_hs/kt80/gsw}{0.0}
\setval{case/svpscan/pah_triangulene7_hs/kt80/nao}{1212}
\setval{case/svpscan/pah_triangulene7_hs/kt80/status}{converged}
\setval{case/svpscan/pah_triangulene7_hs/kt80/t}{66}
\setval{case/svpscan/pah_triangulene7_hs/kt80/tfirst}{4}
\setval{case/svpscan/pah_triangulene7_hs/kt80/tfock}{55}
\setval{case/svpscan/pah_triangulene7_hs/kt80/th}{0.0}
\setval{case/svpscan/pah_triangulene7_hs/kt80/tlast}{2}
\setval{case/svpscan/pah_triangulene7_hs/kt80/tnonfock}{11}
\setval{case/svpscan/pah_triangulene8_hs/diis/E}{-3706.3152}
\setval{case/svpscan/pah_triangulene8_hs/diis/N}{26}
\setval{case/svpscan/pah_triangulene8_hs/diis/gn}{0.0}
\setval{case/svpscan/pah_triangulene8_hs/diis/nao}{1493}
\setval{case/svpscan/pah_triangulene8_hs/diis/status}{converged}
\setval{case/svpscan/pah_triangulene8_hs/diis/t}{121}
\setval{case/svpscan/pah_triangulene8_hs/diis/tfirst}{7}
\setval{case/svpscan/pah_triangulene8_hs/diis/tfock}{119}
\setval{case/svpscan/pah_triangulene8_hs/diis/th}{0.0}
\setval{case/svpscan/pah_triangulene8_hs/diis/tlast}{3}
\setval{case/svpscan/pah_triangulene8_hs/diis/tnonfock}{2}
\setval{case/svpscan/pah_triangulene8_hs/kt0/E}{-3706.3152}
\setval{case/svpscan/pah_triangulene8_hs/kt0/N}{16}
\setval{case/svpscan/pah_triangulene8_hs/kt0/Nn}{9}
\setval{case/svpscan/pah_triangulene8_hs/kt0/Nw}{7}
\setval{case/svpscan/pah_triangulene8_hs/kt0/gn}{0.0}
\setval{case/svpscan/pah_triangulene8_hs/kt0/gsw}{0.0}
\setval{case/svpscan/pah_triangulene8_hs/kt0/nao}{1493}
\setval{case/svpscan/pah_triangulene8_hs/kt0/status}{converged}
\setval{case/svpscan/pah_triangulene8_hs/kt0/t}{97}
\setval{case/svpscan/pah_triangulene8_hs/kt0/tfirst}{7}
\setval{case/svpscan/pah_triangulene8_hs/kt0/tfock}{80}
\setval{case/svpscan/pah_triangulene8_hs/kt0/th}{0.0}
\setval{case/svpscan/pah_triangulene8_hs/kt0/tlast}{3}
\setval{case/svpscan/pah_triangulene8_hs/kt0/tnonfock}{16}
\setval{case/svpscan/pah_triangulene8_hs/kt10/E}{-3706.3152}
\setval{case/svpscan/pah_triangulene8_hs/kt10/N}{17}
\setval{case/svpscan/pah_triangulene8_hs/kt10/Nn}{10}
\setval{case/svpscan/pah_triangulene8_hs/kt10/Nw}{7}
\setval{case/svpscan/pah_triangulene8_hs/kt10/gn}{0.0}
\setval{case/svpscan/pah_triangulene8_hs/kt10/gsw}{0.0}
\setval{case/svpscan/pah_triangulene8_hs/kt10/nao}{1493}
\setval{case/svpscan/pah_triangulene8_hs/kt10/status}{converged}
\setval{case/svpscan/pah_triangulene8_hs/kt10/t}{98}
\setval{case/svpscan/pah_triangulene8_hs/kt10/tfirst}{6}
\setval{case/svpscan/pah_triangulene8_hs/kt10/tfock}{84}
\setval{case/svpscan/pah_triangulene8_hs/kt10/th}{0.0}
\setval{case/svpscan/pah_triangulene8_hs/kt10/tlast}{3}
\setval{case/svpscan/pah_triangulene8_hs/kt10/tnonfock}{14}
\setval{case/svpscan/pah_triangulene8_hs/kt20/E}{-3706.3152}
\setval{case/svpscan/pah_triangulene8_hs/kt20/N}{16}
\setval{case/svpscan/pah_triangulene8_hs/kt20/Nn}{9}
\setval{case/svpscan/pah_triangulene8_hs/kt20/Nw}{7}
\setval{case/svpscan/pah_triangulene8_hs/kt20/gn}{0.0}
\setval{case/svpscan/pah_triangulene8_hs/kt20/gsw}{0.0}
\setval{case/svpscan/pah_triangulene8_hs/kt20/nao}{1493}
\setval{case/svpscan/pah_triangulene8_hs/kt20/status}{converged}
\setval{case/svpscan/pah_triangulene8_hs/kt20/t}{94}
\setval{case/svpscan/pah_triangulene8_hs/kt20/tfirst}{7}
\setval{case/svpscan/pah_triangulene8_hs/kt20/tfock}{81}
\setval{case/svpscan/pah_triangulene8_hs/kt20/th}{0.0}
\setval{case/svpscan/pah_triangulene8_hs/kt20/tlast}{3}
\setval{case/svpscan/pah_triangulene8_hs/kt20/tnonfock}{13}
\setval{case/svpscan/pah_triangulene8_hs/kt30/E}{-3706.3152}
\setval{case/svpscan/pah_triangulene8_hs/kt30/N}{16}
\setval{case/svpscan/pah_triangulene8_hs/kt30/Nn}{9}
\setval{case/svpscan/pah_triangulene8_hs/kt30/Nw}{7}
\setval{case/svpscan/pah_triangulene8_hs/kt30/gn}{0.0}
\setval{case/svpscan/pah_triangulene8_hs/kt30/gsw}{0.0}
\setval{case/svpscan/pah_triangulene8_hs/kt30/nao}{1493}
\setval{case/svpscan/pah_triangulene8_hs/kt30/status}{converged}
\setval{case/svpscan/pah_triangulene8_hs/kt30/t}{94}
\setval{case/svpscan/pah_triangulene8_hs/kt30/tfirst}{7}
\setval{case/svpscan/pah_triangulene8_hs/kt30/tfock}{81}
\setval{case/svpscan/pah_triangulene8_hs/kt30/th}{0.0}
\setval{case/svpscan/pah_triangulene8_hs/kt30/tlast}{3}
\setval{case/svpscan/pah_triangulene8_hs/kt30/tnonfock}{13}
\setval{case/svpscan/pah_triangulene8_hs/kt40/E}{-3706.3152}
\setval{case/svpscan/pah_triangulene8_hs/kt40/N}{16}
\setval{case/svpscan/pah_triangulene8_hs/kt40/Nn}{9}
\setval{case/svpscan/pah_triangulene8_hs/kt40/Nw}{7}
\setval{case/svpscan/pah_triangulene8_hs/kt40/gn}{0.0}
\setval{case/svpscan/pah_triangulene8_hs/kt40/gsw}{0.0}
\setval{case/svpscan/pah_triangulene8_hs/kt40/nao}{1493}
\setval{case/svpscan/pah_triangulene8_hs/kt40/status}{converged}
\setval{case/svpscan/pah_triangulene8_hs/kt40/t}{96}
\setval{case/svpscan/pah_triangulene8_hs/kt40/tfirst}{7}
\setval{case/svpscan/pah_triangulene8_hs/kt40/tfock}{81}
\setval{case/svpscan/pah_triangulene8_hs/kt40/th}{0.0}
\setval{case/svpscan/pah_triangulene8_hs/kt40/tlast}{3}
\setval{case/svpscan/pah_triangulene8_hs/kt40/tnonfock}{15}
\setval{case/svpscan/pah_triangulene8_hs/kt8/E}{-3706.3152}
\setval{case/svpscan/pah_triangulene8_hs/kt8/N}{17}
\setval{case/svpscan/pah_triangulene8_hs/kt8/Nn}{10}
\setval{case/svpscan/pah_triangulene8_hs/kt8/Nw}{7}
\setval{case/svpscan/pah_triangulene8_hs/kt8/gn}{0.0}
\setval{case/svpscan/pah_triangulene8_hs/kt8/gsw}{0.0}
\setval{case/svpscan/pah_triangulene8_hs/kt8/nao}{1493}
\setval{case/svpscan/pah_triangulene8_hs/kt8/status}{converged}
\setval{case/svpscan/pah_triangulene8_hs/kt8/t}{98}
\setval{case/svpscan/pah_triangulene8_hs/kt8/tfirst}{6}
\setval{case/svpscan/pah_triangulene8_hs/kt8/tfock}{84}
\setval{case/svpscan/pah_triangulene8_hs/kt8/th}{0.0}
\setval{case/svpscan/pah_triangulene8_hs/kt8/tlast}{3}
\setval{case/svpscan/pah_triangulene8_hs/kt8/tnonfock}{14}
\setval{case/svpscan/pah_triangulene8_hs/kt80/E}{-3706.3152}
\setval{case/svpscan/pah_triangulene8_hs/kt80/N}{16}
\setval{case/svpscan/pah_triangulene8_hs/kt80/Nn}{9}
\setval{case/svpscan/pah_triangulene8_hs/kt80/Nw}{7}
\setval{case/svpscan/pah_triangulene8_hs/kt80/gn}{0.0}
\setval{case/svpscan/pah_triangulene8_hs/kt80/gsw}{0.0}
\setval{case/svpscan/pah_triangulene8_hs/kt80/nao}{1493}
\setval{case/svpscan/pah_triangulene8_hs/kt80/status}{converged}
\setval{case/svpscan/pah_triangulene8_hs/kt80/t}{96}
\setval{case/svpscan/pah_triangulene8_hs/kt80/tfirst}{7}
\setval{case/svpscan/pah_triangulene8_hs/kt80/tfock}{81}
\setval{case/svpscan/pah_triangulene8_hs/kt80/th}{0.0}
\setval{case/svpscan/pah_triangulene8_hs/kt80/tlast}{3}
\setval{case/svpscan/pah_triangulene8_hs/kt80/tnonfock}{15}
\setval{case/svpscan/rost61_m100/diis/E}{-3261.9763}
\setval{case/svpscan/rost61_m100/diis/N}{31}
\setval{case/svpscan/rost61_m100/diis/gn}{0.0}
\setval{case/svpscan/rost61_m100/diis/nao}{560}
\setval{case/svpscan/rost61_m100/diis/status}{converged}
\setval{case/svpscan/rost61_m100/diis/t}{142}
\setval{case/svpscan/rost61_m100/diis/tfirst}{5}
\setval{case/svpscan/rost61_m100/diis/tfock}{141}
\setval{case/svpscan/rost61_m100/diis/th}{0.0}
\setval{case/svpscan/rost61_m100/diis/tlast}{4}
\setval{case/svpscan/rost61_m100/diis/tnonfock}{1}
\setval{case/svpscan/rost61_m100/kt0/E}{-3261.9763}
\setval{case/svpscan/rost61_m100/kt0/N}{21}
\setval{case/svpscan/rost61_m100/kt0/Nn}{10}
\setval{case/svpscan/rost61_m100/kt0/Nw}{11}
\setval{case/svpscan/rost61_m100/kt0/gn}{0.0}
\setval{case/svpscan/rost61_m100/kt0/gsw}{0.0}
\setval{case/svpscan/rost61_m100/kt0/nao}{560}
\setval{case/svpscan/rost61_m100/kt0/status}{converged}
\setval{case/svpscan/rost61_m100/kt0/t}{104}
\setval{case/svpscan/rost61_m100/kt0/tfirst}{5}
\setval{case/svpscan/rost61_m100/kt0/tfock}{97}
\setval{case/svpscan/rost61_m100/kt0/th}{0.0}
\setval{case/svpscan/rost61_m100/kt0/tlast}{4}
\setval{case/svpscan/rost61_m100/kt0/tnonfock}{7}
\setval{case/svpscan/rost61_m100/kt10/E}{-3261.9763}
\setval{case/svpscan/rost61_m100/kt10/N}{21}
\setval{case/svpscan/rost61_m100/kt10/Nn}{10}
\setval{case/svpscan/rost61_m100/kt10/Nw}{11}
\setval{case/svpscan/rost61_m100/kt10/gn}{0.0}
\setval{case/svpscan/rost61_m100/kt10/gsw}{0.0}
\setval{case/svpscan/rost61_m100/kt10/nao}{560}
\setval{case/svpscan/rost61_m100/kt10/status}{converged}
\setval{case/svpscan/rost61_m100/kt10/t}{104}
\setval{case/svpscan/rost61_m100/kt10/tfirst}{5}
\setval{case/svpscan/rost61_m100/kt10/tfock}{97}
\setval{case/svpscan/rost61_m100/kt10/th}{0.0}
\setval{case/svpscan/rost61_m100/kt10/tlast}{4}
\setval{case/svpscan/rost61_m100/kt10/tnonfock}{7}
\setval{case/svpscan/rost61_m100/kt20/E}{-3261.9763}
\setval{case/svpscan/rost61_m100/kt20/N}{21}
\setval{case/svpscan/rost61_m100/kt20/Nn}{10}
\setval{case/svpscan/rost61_m100/kt20/Nw}{11}
\setval{case/svpscan/rost61_m100/kt20/gn}{0.0}
\setval{case/svpscan/rost61_m100/kt20/gsw}{0.0}
\setval{case/svpscan/rost61_m100/kt20/nao}{560}
\setval{case/svpscan/rost61_m100/kt20/status}{converged}
\setval{case/svpscan/rost61_m100/kt20/t}{103}
\setval{case/svpscan/rost61_m100/kt20/tfirst}{5}
\setval{case/svpscan/rost61_m100/kt20/tfock}{97}
\setval{case/svpscan/rost61_m100/kt20/th}{0.0}
\setval{case/svpscan/rost61_m100/kt20/tlast}{5}
\setval{case/svpscan/rost61_m100/kt20/tnonfock}{7}
\setval{case/svpscan/rost61_m100/kt30/E}{-3261.9763}
\setval{case/svpscan/rost61_m100/kt30/N}{20}
\setval{case/svpscan/rost61_m100/kt30/Nn}{9}
\setval{case/svpscan/rost61_m100/kt30/Nw}{11}
\setval{case/svpscan/rost61_m100/kt30/gn}{0.0}
\setval{case/svpscan/rost61_m100/kt30/gsw}{0.0}
\setval{case/svpscan/rost61_m100/kt30/nao}{560}
\setval{case/svpscan/rost61_m100/kt30/status}{converged}
\setval{case/svpscan/rost61_m100/kt30/t}{98}
\setval{case/svpscan/rost61_m100/kt30/tfirst}{5}
\setval{case/svpscan/rost61_m100/kt30/tfock}{92}
\setval{case/svpscan/rost61_m100/kt30/th}{0.0}
\setval{case/svpscan/rost61_m100/kt30/tlast}{4}
\setval{case/svpscan/rost61_m100/kt30/tnonfock}{6}
\setval{case/svpscan/rost61_m100/kt40/E}{-3261.9763}
\setval{case/svpscan/rost61_m100/kt40/N}{21}
\setval{case/svpscan/rost61_m100/kt40/Nn}{10}
\setval{case/svpscan/rost61_m100/kt40/Nw}{11}
\setval{case/svpscan/rost61_m100/kt40/gn}{0.0}
\setval{case/svpscan/rost61_m100/kt40/gsw}{0.0}
\setval{case/svpscan/rost61_m100/kt40/nao}{560}
\setval{case/svpscan/rost61_m100/kt40/status}{converged}
\setval{case/svpscan/rost61_m100/kt40/t}{105}
\setval{case/svpscan/rost61_m100/kt40/tfirst}{5}
\setval{case/svpscan/rost61_m100/kt40/tfock}{97}
\setval{case/svpscan/rost61_m100/kt40/th}{0.0}
\setval{case/svpscan/rost61_m100/kt40/tlast}{4}
\setval{case/svpscan/rost61_m100/kt40/tnonfock}{7}
\setval{case/svpscan/rost61_m100/kt8/E}{-3261.9763}
\setval{case/svpscan/rost61_m100/kt8/N}{21}
\setval{case/svpscan/rost61_m100/kt8/Nn}{10}
\setval{case/svpscan/rost61_m100/kt8/Nw}{11}
\setval{case/svpscan/rost61_m100/kt8/gn}{0.0}
\setval{case/svpscan/rost61_m100/kt8/gsw}{0.0}
\setval{case/svpscan/rost61_m100/kt8/nao}{560}
\setval{case/svpscan/rost61_m100/kt8/status}{converged}
\setval{case/svpscan/rost61_m100/kt8/t}{105}
\setval{case/svpscan/rost61_m100/kt8/tfirst}{5}
\setval{case/svpscan/rost61_m100/kt8/tfock}{99}
\setval{case/svpscan/rost61_m100/kt8/th}{0.0}
\setval{case/svpscan/rost61_m100/kt8/tlast}{4}
\setval{case/svpscan/rost61_m100/kt8/tnonfock}{6}
\setval{case/svpscan/rost61_m100/kt80/E}{-3261.9763}
\setval{case/svpscan/rost61_m100/kt80/N}{21}
\setval{case/svpscan/rost61_m100/kt80/Nn}{10}
\setval{case/svpscan/rost61_m100/kt80/Nw}{11}
\setval{case/svpscan/rost61_m100/kt80/gn}{0.0}
\setval{case/svpscan/rost61_m100/kt80/gsw}{0.0}
\setval{case/svpscan/rost61_m100/kt80/nao}{560}
\setval{case/svpscan/rost61_m100/kt80/status}{converged}
\setval{case/svpscan/rost61_m100/kt80/t}{104}
\setval{case/svpscan/rost61_m100/kt80/tfirst}{5}
\setval{case/svpscan/rost61_m100/kt80/tfock}{97}
\setval{case/svpscan/rost61_m100/kt80/th}{0.0}
\setval{case/svpscan/rost61_m100/kt80/tlast}{4}
\setval{case/svpscan/rost61_m100/kt80/tnonfock}{7}
\setval{case/svpscan/rost61_m109/diis/E}{-2659.9491}
\setval{case/svpscan/rost61_m109/diis/N}{26}
\setval{case/svpscan/rost61_m109/diis/gn}{0.0}
\setval{case/svpscan/rost61_m109/diis/nao}{487}
\setval{case/svpscan/rost61_m109/diis/status}{converged}
\setval{case/svpscan/rost61_m109/diis/t}{146}
\setval{case/svpscan/rost61_m109/diis/tfirst}{6}
\setval{case/svpscan/rost61_m109/diis/tfock}{145}
\setval{case/svpscan/rost61_m109/diis/th}{0.0}
\setval{case/svpscan/rost61_m109/diis/tlast}{5}
\setval{case/svpscan/rost61_m109/diis/tnonfock}{1}
\setval{case/svpscan/rost61_m109/kt0/E}{-2659.9491}
\setval{case/svpscan/rost61_m109/kt0/N}{17}
\setval{case/svpscan/rost61_m109/kt0/Nn}{8}
\setval{case/svpscan/rost61_m109/kt0/Nw}{9}
\setval{case/svpscan/rost61_m109/kt0/gn}{0.0}
\setval{case/svpscan/rost61_m109/kt0/gsw}{0.0}
\setval{case/svpscan/rost61_m109/kt0/nao}{487}
\setval{case/svpscan/rost61_m109/kt0/status}{converged}
\setval{case/svpscan/rost61_m109/kt0/t}{96}
\setval{case/svpscan/rost61_m109/kt0/tfirst}{5}
\setval{case/svpscan/rost61_m109/kt0/tfock}{90}
\setval{case/svpscan/rost61_m109/kt0/th}{0.0}
\setval{case/svpscan/rost61_m109/kt0/tlast}{5}
\setval{case/svpscan/rost61_m109/kt0/tnonfock}{6}
\setval{case/svpscan/rost61_m109/kt10/E}{-2659.9491}
\setval{case/svpscan/rost61_m109/kt10/N}{17}
\setval{case/svpscan/rost61_m109/kt10/Nn}{8}
\setval{case/svpscan/rost61_m109/kt10/Nw}{9}
\setval{case/svpscan/rost61_m109/kt10/gn}{0.0}
\setval{case/svpscan/rost61_m109/kt10/gsw}{0.0}
\setval{case/svpscan/rost61_m109/kt10/nao}{487}
\setval{case/svpscan/rost61_m109/kt10/status}{converged}
\setval{case/svpscan/rost61_m109/kt10/t}{101}
\setval{case/svpscan/rost61_m109/kt10/tfirst}{6}
\setval{case/svpscan/rost61_m109/kt10/tfock}{95}
\setval{case/svpscan/rost61_m109/kt10/th}{0.0}
\setval{case/svpscan/rost61_m109/kt10/tlast}{5}
\setval{case/svpscan/rost61_m109/kt10/tnonfock}{6}
\setval{case/svpscan/rost61_m109/kt20/E}{-2659.9491}
\setval{case/svpscan/rost61_m109/kt20/N}{17}
\setval{case/svpscan/rost61_m109/kt20/Nn}{8}
\setval{case/svpscan/rost61_m109/kt20/Nw}{9}
\setval{case/svpscan/rost61_m109/kt20/gn}{0.0}
\setval{case/svpscan/rost61_m109/kt20/gsw}{0.0}
\setval{case/svpscan/rost61_m109/kt20/nao}{487}
\setval{case/svpscan/rost61_m109/kt20/status}{converged}
\setval{case/svpscan/rost61_m109/kt20/t}{100}
\setval{case/svpscan/rost61_m109/kt20/tfirst}{5}
\setval{case/svpscan/rost61_m109/kt20/tfock}{94}
\setval{case/svpscan/rost61_m109/kt20/th}{0.0}
\setval{case/svpscan/rost61_m109/kt20/tlast}{5}
\setval{case/svpscan/rost61_m109/kt20/tnonfock}{5}
\setval{case/svpscan/rost61_m109/kt30/E}{-2659.9491}
\setval{case/svpscan/rost61_m109/kt30/N}{17}
\setval{case/svpscan/rost61_m109/kt30/Nn}{8}
\setval{case/svpscan/rost61_m109/kt30/Nw}{9}
\setval{case/svpscan/rost61_m109/kt30/gn}{0.0}
\setval{case/svpscan/rost61_m109/kt30/gsw}{0.0}
\setval{case/svpscan/rost61_m109/kt30/nao}{487}
\setval{case/svpscan/rost61_m109/kt30/status}{converged}
\setval{case/svpscan/rost61_m109/kt30/t}{99}
\setval{case/svpscan/rost61_m109/kt30/tfirst}{5}
\setval{case/svpscan/rost61_m109/kt30/tfock}{94}
\setval{case/svpscan/rost61_m109/kt30/th}{0.0}
\setval{case/svpscan/rost61_m109/kt30/tlast}{6}
\setval{case/svpscan/rost61_m109/kt30/tnonfock}{6}
\setval{case/svpscan/rost61_m109/kt40/E}{-2659.9491}
\setval{case/svpscan/rost61_m109/kt40/N}{17}
\setval{case/svpscan/rost61_m109/kt40/Nn}{8}
\setval{case/svpscan/rost61_m109/kt40/Nw}{9}
\setval{case/svpscan/rost61_m109/kt40/gn}{0.0}
\setval{case/svpscan/rost61_m109/kt40/gsw}{0.0}
\setval{case/svpscan/rost61_m109/kt40/nao}{487}
\setval{case/svpscan/rost61_m109/kt40/status}{converged}
\setval{case/svpscan/rost61_m109/kt40/t}{99}
\setval{case/svpscan/rost61_m109/kt40/tfirst}{5}
\setval{case/svpscan/rost61_m109/kt40/tfock}{93}
\setval{case/svpscan/rost61_m109/kt40/th}{0.0}
\setval{case/svpscan/rost61_m109/kt40/tlast}{6}
\setval{case/svpscan/rost61_m109/kt40/tnonfock}{6}
\setval{case/svpscan/rost61_m109/kt8/E}{-2659.9491}
\setval{case/svpscan/rost61_m109/kt8/N}{18}
\setval{case/svpscan/rost61_m109/kt8/Nn}{9}
\setval{case/svpscan/rost61_m109/kt8/Nw}{9}
\setval{case/svpscan/rost61_m109/kt8/gn}{0.0}
\setval{case/svpscan/rost61_m109/kt8/gsw}{0.0}
\setval{case/svpscan/rost61_m109/kt8/nao}{487}
\setval{case/svpscan/rost61_m109/kt8/status}{converged}
\setval{case/svpscan/rost61_m109/kt8/t}{107}
\setval{case/svpscan/rost61_m109/kt8/tfirst}{7}
\setval{case/svpscan/rost61_m109/kt8/tfock}{100}
\setval{case/svpscan/rost61_m109/kt8/th}{0.0}
\setval{case/svpscan/rost61_m109/kt8/tlast}{5}
\setval{case/svpscan/rost61_m109/kt8/tnonfock}{7}
\setval{case/svpscan/rost61_m109/kt80/E}{-2659.9491}
\setval{case/svpscan/rost61_m109/kt80/N}{17}
\setval{case/svpscan/rost61_m109/kt80/Nn}{8}
\setval{case/svpscan/rost61_m109/kt80/Nw}{9}
\setval{case/svpscan/rost61_m109/kt80/gn}{0.0}
\setval{case/svpscan/rost61_m109/kt80/gsw}{0.0}
\setval{case/svpscan/rost61_m109/kt80/nao}{487}
\setval{case/svpscan/rost61_m109/kt80/status}{converged}
\setval{case/svpscan/rost61_m109/kt80/t}{102}
\setval{case/svpscan/rost61_m109/kt80/tfirst}{6}
\setval{case/svpscan/rost61_m109/kt80/tfock}{96}
\setval{case/svpscan/rost61_m109/kt80/th}{0.0}
\setval{case/svpscan/rost61_m109/kt80/tlast}{5}
\setval{case/svpscan/rost61_m109/kt80/tnonfock}{5}
\setval{case/svpscan/rost61_m11/diis/E}{-2288.5830}
\setval{case/svpscan/rost61_m11/diis/N}{56}
\setval{case/svpscan/rost61_m11/diis/gn}{0.0}
\setval{case/svpscan/rost61_m11/diis/nao}{336}
\setval{case/svpscan/rost61_m11/diis/status}{converged}
\setval{case/svpscan/rost61_m11/diis/t}{210}
\setval{case/svpscan/rost61_m11/diis/tfirst}{4}
\setval{case/svpscan/rost61_m11/diis/tfock}{209}
\setval{case/svpscan/rost61_m11/diis/th}{0.1}
\setval{case/svpscan/rost61_m11/diis/tlast}{4}
\setval{case/svpscan/rost61_m11/diis/tnonfock}{1}
\setval{case/svpscan/rost61_m11/kt0/E}{-2288.5830}
\setval{case/svpscan/rost61_m11/kt0/N}{49}
\setval{case/svpscan/rost61_m11/kt0/Nn}{10}
\setval{case/svpscan/rost61_m11/kt0/Nw}{39}
\setval{case/svpscan/rost61_m11/kt0/gn}{0.0}
\setval{case/svpscan/rost61_m11/kt0/gsw}{0.0}
\setval{case/svpscan/rost61_m11/kt0/nao}{336}
\setval{case/svpscan/rost61_m11/kt0/status}{converged}
\setval{case/svpscan/rost61_m11/kt0/t}{190}
\setval{case/svpscan/rost61_m11/kt0/tfirst}{4}
\setval{case/svpscan/rost61_m11/kt0/tfock}{184}
\setval{case/svpscan/rost61_m11/kt0/th}{0.1}
\setval{case/svpscan/rost61_m11/kt0/tlast}{3}
\setval{case/svpscan/rost61_m11/kt0/tnonfock}{6}
\setval{case/svpscan/rost61_m11/kt10/E}{-2288.5830}
\setval{case/svpscan/rost61_m11/kt10/N}{49}
\setval{case/svpscan/rost61_m11/kt10/Nn}{10}
\setval{case/svpscan/rost61_m11/kt10/Nw}{39}
\setval{case/svpscan/rost61_m11/kt10/gn}{0.0}
\setval{case/svpscan/rost61_m11/kt10/gsw}{0.0}
\setval{case/svpscan/rost61_m11/kt10/nao}{336}
\setval{case/svpscan/rost61_m11/kt10/status}{converged}
\setval{case/svpscan/rost61_m11/kt10/t}{189}
\setval{case/svpscan/rost61_m11/kt10/tfirst}{4}
\setval{case/svpscan/rost61_m11/kt10/tfock}{183}
\setval{case/svpscan/rost61_m11/kt10/th}{0.1}
\setval{case/svpscan/rost61_m11/kt10/tlast}{4}
\setval{case/svpscan/rost61_m11/kt10/tnonfock}{6}
\setval{case/svpscan/rost61_m11/kt20/E}{-2288.5830}
\setval{case/svpscan/rost61_m11/kt20/N}{49}
\setval{case/svpscan/rost61_m11/kt20/Nn}{10}
\setval{case/svpscan/rost61_m11/kt20/Nw}{39}
\setval{case/svpscan/rost61_m11/kt20/gn}{0.0}
\setval{case/svpscan/rost61_m11/kt20/gsw}{0.0}
\setval{case/svpscan/rost61_m11/kt20/nao}{336}
\setval{case/svpscan/rost61_m11/kt20/status}{converged}
\setval{case/svpscan/rost61_m11/kt20/t}{190}
\setval{case/svpscan/rost61_m11/kt20/tfirst}{4}
\setval{case/svpscan/rost61_m11/kt20/tfock}{184}
\setval{case/svpscan/rost61_m11/kt20/th}{0.1}
\setval{case/svpscan/rost61_m11/kt20/tlast}{4}
\setval{case/svpscan/rost61_m11/kt20/tnonfock}{6}
\setval{case/svpscan/rost61_m11/kt30/E}{-2288.5830}
\setval{case/svpscan/rost61_m11/kt30/N}{49}
\setval{case/svpscan/rost61_m11/kt30/Nn}{10}
\setval{case/svpscan/rost61_m11/kt30/Nw}{39}
\setval{case/svpscan/rost61_m11/kt30/gn}{0.0}
\setval{case/svpscan/rost61_m11/kt30/gsw}{0.0}
\setval{case/svpscan/rost61_m11/kt30/nao}{336}
\setval{case/svpscan/rost61_m11/kt30/status}{converged}
\setval{case/svpscan/rost61_m11/kt30/t}{190}
\setval{case/svpscan/rost61_m11/kt30/tfirst}{4}
\setval{case/svpscan/rost61_m11/kt30/tfock}{184}
\setval{case/svpscan/rost61_m11/kt30/th}{0.1}
\setval{case/svpscan/rost61_m11/kt30/tlast}{4}
\setval{case/svpscan/rost61_m11/kt30/tnonfock}{6}
\setval{case/svpscan/rost61_m11/kt40/E}{-2288.5830}
\setval{case/svpscan/rost61_m11/kt40/N}{49}
\setval{case/svpscan/rost61_m11/kt40/Nn}{10}
\setval{case/svpscan/rost61_m11/kt40/Nw}{39}
\setval{case/svpscan/rost61_m11/kt40/gn}{0.0}
\setval{case/svpscan/rost61_m11/kt40/gsw}{0.0}
\setval{case/svpscan/rost61_m11/kt40/nao}{336}
\setval{case/svpscan/rost61_m11/kt40/status}{converged}
\setval{case/svpscan/rost61_m11/kt40/t}{191}
\setval{case/svpscan/rost61_m11/kt40/tfirst}{4}
\setval{case/svpscan/rost61_m11/kt40/tfock}{185}
\setval{case/svpscan/rost61_m11/kt40/th}{0.1}
\setval{case/svpscan/rost61_m11/kt40/tlast}{4}
\setval{case/svpscan/rost61_m11/kt40/tnonfock}{6}
\setval{case/svpscan/rost61_m11/kt8/E}{-2288.5830}
\setval{case/svpscan/rost61_m11/kt8/N}{49}
\setval{case/svpscan/rost61_m11/kt8/Nn}{10}
\setval{case/svpscan/rost61_m11/kt8/Nw}{39}
\setval{case/svpscan/rost61_m11/kt8/gn}{0.0}
\setval{case/svpscan/rost61_m11/kt8/gsw}{0.0}
\setval{case/svpscan/rost61_m11/kt8/nao}{336}
\setval{case/svpscan/rost61_m11/kt8/status}{converged}
\setval{case/svpscan/rost61_m11/kt8/t}{191}
\setval{case/svpscan/rost61_m11/kt8/tfirst}{4}
\setval{case/svpscan/rost61_m11/kt8/tfock}{185}
\setval{case/svpscan/rost61_m11/kt8/th}{0.1}
\setval{case/svpscan/rost61_m11/kt8/tlast}{3}
\setval{case/svpscan/rost61_m11/kt8/tnonfock}{6}
\setval{case/svpscan/rost61_m11/kt80/E}{-2288.5830}
\setval{case/svpscan/rost61_m11/kt80/N}{49}
\setval{case/svpscan/rost61_m11/kt80/Nn}{10}
\setval{case/svpscan/rost61_m11/kt80/Nw}{39}
\setval{case/svpscan/rost61_m11/kt80/gn}{0.0}
\setval{case/svpscan/rost61_m11/kt80/gsw}{0.0}
\setval{case/svpscan/rost61_m11/kt80/nao}{336}
\setval{case/svpscan/rost61_m11/kt80/status}{converged}
\setval{case/svpscan/rost61_m11/kt80/t}{189}
\setval{case/svpscan/rost61_m11/kt80/tfirst}{4}
\setval{case/svpscan/rost61_m11/kt80/tfock}{183}
\setval{case/svpscan/rost61_m11/kt80/th}{0.1}
\setval{case/svpscan/rost61_m11/kt80/tlast}{4}
\setval{case/svpscan/rost61_m11/kt80/tnonfock}{6}
\setval{case/svpscan/rost61_m127/diis/E}{-3130.9955}
\setval{case/svpscan/rost61_m127/diis/N}{22}
\setval{case/svpscan/rost61_m127/diis/gn}{0.0}
\setval{case/svpscan/rost61_m127/diis/nao}{696}
\setval{case/svpscan/rost61_m127/diis/status}{converged}
\setval{case/svpscan/rost61_m127/diis/t}{117}
\setval{case/svpscan/rost61_m127/diis/tfirst}{7}
\setval{case/svpscan/rost61_m127/diis/tfock}{116}
\setval{case/svpscan/rost61_m127/diis/th}{0.0}
\setval{case/svpscan/rost61_m127/diis/tlast}{5}
\setval{case/svpscan/rost61_m127/diis/tnonfock}{1}
\setval{case/svpscan/rost61_m127/kt0/E}{-3130.9955}
\setval{case/svpscan/rost61_m127/kt0/N}{17}
\setval{case/svpscan/rost61_m127/kt0/Nn}{8}
\setval{case/svpscan/rost61_m127/kt0/Nw}{9}
\setval{case/svpscan/rost61_m127/kt0/gn}{0.0}
\setval{case/svpscan/rost61_m127/kt0/gsw}{0.0}
\setval{case/svpscan/rost61_m127/kt0/nao}{696}
\setval{case/svpscan/rost61_m127/kt0/status}{converged}
\setval{case/svpscan/rost61_m127/kt0/t}{99}
\setval{case/svpscan/rost61_m127/kt0/tfirst}{7}
\setval{case/svpscan/rost61_m127/kt0/tfock}{92}
\setval{case/svpscan/rost61_m127/kt0/th}{0.0}
\setval{case/svpscan/rost61_m127/kt0/tlast}{5}
\setval{case/svpscan/rost61_m127/kt0/tnonfock}{6}
\setval{case/svpscan/rost61_m127/kt10/E}{-3130.9955}
\setval{case/svpscan/rost61_m127/kt10/N}{16}
\setval{case/svpscan/rost61_m127/kt10/Nn}{7}
\setval{case/svpscan/rost61_m127/kt10/Nw}{9}
\setval{case/svpscan/rost61_m127/kt10/gn}{0.0}
\setval{case/svpscan/rost61_m127/kt10/gsw}{0.0}
\setval{case/svpscan/rost61_m127/kt10/nao}{696}
\setval{case/svpscan/rost61_m127/kt10/status}{converged}
\setval{case/svpscan/rost61_m127/kt10/t}{91}
\setval{case/svpscan/rost61_m127/kt10/tfirst}{6}
\setval{case/svpscan/rost61_m127/kt10/tfock}{86}
\setval{case/svpscan/rost61_m127/kt10/th}{0.0}
\setval{case/svpscan/rost61_m127/kt10/tlast}{5}
\setval{case/svpscan/rost61_m127/kt10/tnonfock}{6}
\setval{case/svpscan/rost61_m127/kt20/E}{-3130.9955}
\setval{case/svpscan/rost61_m127/kt20/N}{16}
\setval{case/svpscan/rost61_m127/kt20/Nn}{7}
\setval{case/svpscan/rost61_m127/kt20/Nw}{9}
\setval{case/svpscan/rost61_m127/kt20/gn}{0.0}
\setval{case/svpscan/rost61_m127/kt20/gsw}{0.0}
\setval{case/svpscan/rost61_m127/kt20/nao}{696}
\setval{case/svpscan/rost61_m127/kt20/status}{converged}
\setval{case/svpscan/rost61_m127/kt20/t}{93}
\setval{case/svpscan/rost61_m127/kt20/tfirst}{6}
\setval{case/svpscan/rost61_m127/kt20/tfock}{87}
\setval{case/svpscan/rost61_m127/kt20/th}{0.0}
\setval{case/svpscan/rost61_m127/kt20/tlast}{5}
\setval{case/svpscan/rost61_m127/kt20/tnonfock}{6}
\setval{case/svpscan/rost61_m127/kt30/E}{-3130.9955}
\setval{case/svpscan/rost61_m127/kt30/N}{16}
\setval{case/svpscan/rost61_m127/kt30/Nn}{7}
\setval{case/svpscan/rost61_m127/kt30/Nw}{9}
\setval{case/svpscan/rost61_m127/kt30/gn}{0.0}
\setval{case/svpscan/rost61_m127/kt30/gsw}{0.0}
\setval{case/svpscan/rost61_m127/kt30/nao}{696}
\setval{case/svpscan/rost61_m127/kt30/status}{converged}
\setval{case/svpscan/rost61_m127/kt30/t}{92}
\setval{case/svpscan/rost61_m127/kt30/tfirst}{6}
\setval{case/svpscan/rost61_m127/kt30/tfock}{86}
\setval{case/svpscan/rost61_m127/kt30/th}{0.0}
\setval{case/svpscan/rost61_m127/kt30/tlast}{5}
\setval{case/svpscan/rost61_m127/kt30/tnonfock}{6}
\setval{case/svpscan/rost61_m127/kt40/E}{-3130.9955}
\setval{case/svpscan/rost61_m127/kt40/N}{17}
\setval{case/svpscan/rost61_m127/kt40/Nn}{8}
\setval{case/svpscan/rost61_m127/kt40/Nw}{9}
\setval{case/svpscan/rost61_m127/kt40/gn}{0.0}
\setval{case/svpscan/rost61_m127/kt40/gsw}{0.0}
\setval{case/svpscan/rost61_m127/kt40/nao}{696}
\setval{case/svpscan/rost61_m127/kt40/status}{converged}
\setval{case/svpscan/rost61_m127/kt40/t}{98}
\setval{case/svpscan/rost61_m127/kt40/tfirst}{6}
\setval{case/svpscan/rost61_m127/kt40/tfock}{91}
\setval{case/svpscan/rost61_m127/kt40/th}{0.0}
\setval{case/svpscan/rost61_m127/kt40/tlast}{4}
\setval{case/svpscan/rost61_m127/kt40/tnonfock}{7}
\setval{case/svpscan/rost61_m127/kt8/E}{-3130.9955}
\setval{case/svpscan/rost61_m127/kt8/N}{17}
\setval{case/svpscan/rost61_m127/kt8/Nn}{8}
\setval{case/svpscan/rost61_m127/kt8/Nw}{9}
\setval{case/svpscan/rost61_m127/kt8/gn}{0.0}
\setval{case/svpscan/rost61_m127/kt8/gsw}{0.0}
\setval{case/svpscan/rost61_m127/kt8/nao}{696}
\setval{case/svpscan/rost61_m127/kt8/status}{converged}
\setval{case/svpscan/rost61_m127/kt8/t}{97}
\setval{case/svpscan/rost61_m127/kt8/tfirst}{5}
\setval{case/svpscan/rost61_m127/kt8/tfock}{91}
\setval{case/svpscan/rost61_m127/kt8/th}{0.0}
\setval{case/svpscan/rost61_m127/kt8/tlast}{4}
\setval{case/svpscan/rost61_m127/kt8/tnonfock}{6}
\setval{case/svpscan/rost61_m127/kt80/E}{-3130.9955}
\setval{case/svpscan/rost61_m127/kt80/N}{17}
\setval{case/svpscan/rost61_m127/kt80/Nn}{8}
\setval{case/svpscan/rost61_m127/kt80/Nw}{9}
\setval{case/svpscan/rost61_m127/kt80/gn}{0.0}
\setval{case/svpscan/rost61_m127/kt80/gsw}{0.0}
\setval{case/svpscan/rost61_m127/kt80/nao}{696}
\setval{case/svpscan/rost61_m127/kt80/status}{converged}
\setval{case/svpscan/rost61_m127/kt80/t}{99}
\setval{case/svpscan/rost61_m127/kt80/tfirst}{6}
\setval{case/svpscan/rost61_m127/kt80/tfock}{93}
\setval{case/svpscan/rost61_m127/kt80/th}{0.0}
\setval{case/svpscan/rost61_m127/kt80/tlast}{5}
\setval{case/svpscan/rost61_m127/kt80/tnonfock}{6}
\setval{case/svpscan/rost61_m30/diis/E}{-6283.7824}
\setval{case/svpscan/rost61_m30/diis/N}{26}
\setval{case/svpscan/rost61_m30/diis/gn}{0.0}
\setval{case/svpscan/rost61_m30/diis/nao}{190}
\setval{case/svpscan/rost61_m30/diis/status}{converged}
\setval{case/svpscan/rost61_m30/diis/t}{90}
\setval{case/svpscan/rost61_m30/diis/tfirst}{4}
\setval{case/svpscan/rost61_m30/diis/tfock}{90}
\setval{case/svpscan/rost61_m30/diis/th}{0.0}
\setval{case/svpscan/rost61_m30/diis/tlast}{3}
\setval{case/svpscan/rost61_m30/diis/tnonfock}{0}
\setval{case/svpscan/rost61_m30/kt0/E}{-6283.7824}
\setval{case/svpscan/rost61_m30/kt0/N}{19}
\setval{case/svpscan/rost61_m30/kt0/Nn}{12}
\setval{case/svpscan/rost61_m30/kt0/Nw}{7}
\setval{case/svpscan/rost61_m30/kt0/gn}{0.0}
\setval{case/svpscan/rost61_m30/kt0/gsw}{0.0}
\setval{case/svpscan/rost61_m30/kt0/nao}{190}
\setval{case/svpscan/rost61_m30/kt0/status}{converged}
\setval{case/svpscan/rost61_m30/kt0/t}{73}
\setval{case/svpscan/rost61_m30/kt0/tfirst}{3}
\setval{case/svpscan/rost61_m30/kt0/tfock}{64}
\setval{case/svpscan/rost61_m30/kt0/th}{0.0}
\setval{case/svpscan/rost61_m30/kt0/tlast}{3}
\setval{case/svpscan/rost61_m30/kt0/tnonfock}{9}
\setval{case/svpscan/rost61_m30/kt10/E}{-6283.7824}
\setval{case/svpscan/rost61_m30/kt10/N}{20}
\setval{case/svpscan/rost61_m30/kt10/Nn}{13}
\setval{case/svpscan/rost61_m30/kt10/Nw}{7}
\setval{case/svpscan/rost61_m30/kt10/gn}{0.0}
\setval{case/svpscan/rost61_m30/kt10/gsw}{0.0}
\setval{case/svpscan/rost61_m30/kt10/nao}{190}
\setval{case/svpscan/rost61_m30/kt10/status}{converged}
\setval{case/svpscan/rost61_m30/kt10/t}{77}
\setval{case/svpscan/rost61_m30/kt10/tfirst}{3}
\setval{case/svpscan/rost61_m30/kt10/tfock}{70}
\setval{case/svpscan/rost61_m30/kt10/th}{0.0}
\setval{case/svpscan/rost61_m30/kt10/tlast}{3}
\setval{case/svpscan/rost61_m30/kt10/tnonfock}{7}
\setval{case/svpscan/rost61_m30/kt20/E}{-6283.7824}
\setval{case/svpscan/rost61_m30/kt20/N}{19}
\setval{case/svpscan/rost61_m30/kt20/Nn}{12}
\setval{case/svpscan/rost61_m30/kt20/Nw}{7}
\setval{case/svpscan/rost61_m30/kt20/gn}{0.0}
\setval{case/svpscan/rost61_m30/kt20/gsw}{0.0}
\setval{case/svpscan/rost61_m30/kt20/nao}{190}
\setval{case/svpscan/rost61_m30/kt20/status}{converged}
\setval{case/svpscan/rost61_m30/kt20/t}{73}
\setval{case/svpscan/rost61_m30/kt20/tfirst}{4}
\setval{case/svpscan/rost61_m30/kt20/tfock}{66}
\setval{case/svpscan/rost61_m30/kt20/th}{0.0}
\setval{case/svpscan/rost61_m30/kt20/tlast}{3}
\setval{case/svpscan/rost61_m30/kt20/tnonfock}{7}
\setval{case/svpscan/rost61_m30/kt30/E}{-6283.7824}
\setval{case/svpscan/rost61_m30/kt30/N}{19}
\setval{case/svpscan/rost61_m30/kt30/Nn}{12}
\setval{case/svpscan/rost61_m30/kt30/Nw}{7}
\setval{case/svpscan/rost61_m30/kt30/gn}{0.0}
\setval{case/svpscan/rost61_m30/kt30/gsw}{0.0}
\setval{case/svpscan/rost61_m30/kt30/nao}{190}
\setval{case/svpscan/rost61_m30/kt30/status}{converged}
\setval{case/svpscan/rost61_m30/kt30/t}{73}
\setval{case/svpscan/rost61_m30/kt30/tfirst}{4}
\setval{case/svpscan/rost61_m30/kt30/tfock}{66}
\setval{case/svpscan/rost61_m30/kt30/th}{0.0}
\setval{case/svpscan/rost61_m30/kt30/tlast}{4}
\setval{case/svpscan/rost61_m30/kt30/tnonfock}{7}
\setval{case/svpscan/rost61_m30/kt40/E}{-6283.7824}
\setval{case/svpscan/rost61_m30/kt40/N}{19}
\setval{case/svpscan/rost61_m30/kt40/Nn}{12}
\setval{case/svpscan/rost61_m30/kt40/Nw}{7}
\setval{case/svpscan/rost61_m30/kt40/gn}{0.0}
\setval{case/svpscan/rost61_m30/kt40/gsw}{0.0}
\setval{case/svpscan/rost61_m30/kt40/nao}{190}
\setval{case/svpscan/rost61_m30/kt40/status}{converged}
\setval{case/svpscan/rost61_m30/kt40/t}{74}
\setval{case/svpscan/rost61_m30/kt40/tfirst}{3}
\setval{case/svpscan/rost61_m30/kt40/tfock}{67}
\setval{case/svpscan/rost61_m30/kt40/th}{0.0}
\setval{case/svpscan/rost61_m30/kt40/tlast}{3}
\setval{case/svpscan/rost61_m30/kt40/tnonfock}{7}
\setval{case/svpscan/rost61_m30/kt8/E}{-6283.7824}
\setval{case/svpscan/rost61_m30/kt8/N}{20}
\setval{case/svpscan/rost61_m30/kt8/Nn}{13}
\setval{case/svpscan/rost61_m30/kt8/Nw}{7}
\setval{case/svpscan/rost61_m30/kt8/gn}{0.0}
\setval{case/svpscan/rost61_m30/kt8/gsw}{0.0}
\setval{case/svpscan/rost61_m30/kt8/nao}{190}
\setval{case/svpscan/rost61_m30/kt8/status}{converged}
\setval{case/svpscan/rost61_m30/kt8/t}{79}
\setval{case/svpscan/rost61_m30/kt8/tfirst}{3}
\setval{case/svpscan/rost61_m30/kt8/tfock}{72}
\setval{case/svpscan/rost61_m30/kt8/th}{0.0}
\setval{case/svpscan/rost61_m30/kt8/tlast}{3}
\setval{case/svpscan/rost61_m30/kt8/tnonfock}{7}
\setval{case/svpscan/rost61_m30/kt80/E}{-6283.7824}
\setval{case/svpscan/rost61_m30/kt80/N}{19}
\setval{case/svpscan/rost61_m30/kt80/Nn}{12}
\setval{case/svpscan/rost61_m30/kt80/Nw}{7}
\setval{case/svpscan/rost61_m30/kt80/gn}{0.0}
\setval{case/svpscan/rost61_m30/kt80/gsw}{0.0}
\setval{case/svpscan/rost61_m30/kt80/nao}{190}
\setval{case/svpscan/rost61_m30/kt80/status}{converged}
\setval{case/svpscan/rost61_m30/kt80/t}{72}
\setval{case/svpscan/rost61_m30/kt80/tfirst}{4}
\setval{case/svpscan/rost61_m30/kt80/tfock}{66}
\setval{case/svpscan/rost61_m30/kt80/th}{0.0}
\setval{case/svpscan/rost61_m30/kt80/tlast}{3}
\setval{case/svpscan/rost61_m30/kt80/tnonfock}{6}
\setval{case/svpscan/rost61_m40/diis/E}{-640.0474}
\setval{case/svpscan/rost61_m40/diis/N}{24}
\setval{case/svpscan/rost61_m40/diis/gn}{0.0}
\setval{case/svpscan/rost61_m40/diis/nao}{234}
\setval{case/svpscan/rost61_m40/diis/status}{converged}
\setval{case/svpscan/rost61_m40/diis/t}{64}
\setval{case/svpscan/rost61_m40/diis/tfirst}{3}
\setval{case/svpscan/rost61_m40/diis/tfock}{64}
\setval{case/svpscan/rost61_m40/diis/th}{0.0}
\setval{case/svpscan/rost61_m40/diis/tlast}{2}
\setval{case/svpscan/rost61_m40/diis/tnonfock}{1}
\setval{case/svpscan/rost61_m40/kt0/E}{-640.0474}
\setval{case/svpscan/rost61_m40/kt0/N}{16}
\setval{case/svpscan/rost61_m40/kt0/Nn}{9}
\setval{case/svpscan/rost61_m40/kt0/Nw}{7}
\setval{case/svpscan/rost61_m40/kt0/gn}{0.0}
\setval{case/svpscan/rost61_m40/kt0/gsw}{0.0}
\setval{case/svpscan/rost61_m40/kt0/nao}{234}
\setval{case/svpscan/rost61_m40/kt0/status}{converged}
\setval{case/svpscan/rost61_m40/kt0/t}{46}
\setval{case/svpscan/rost61_m40/kt0/tfirst}{3}
\setval{case/svpscan/rost61_m40/kt0/tfock}{42}
\setval{case/svpscan/rost61_m40/kt0/th}{0.0}
\setval{case/svpscan/rost61_m40/kt0/tlast}{3}
\setval{case/svpscan/rost61_m40/kt0/tnonfock}{5}
\setval{case/svpscan/rost61_m40/kt10/E}{-640.0474}
\setval{case/svpscan/rost61_m40/kt10/N}{15}
\setval{case/svpscan/rost61_m40/kt10/Nn}{8}
\setval{case/svpscan/rost61_m40/kt10/Nw}{7}
\setval{case/svpscan/rost61_m40/kt10/gn}{0.0}
\setval{case/svpscan/rost61_m40/kt10/gsw}{0.0}
\setval{case/svpscan/rost61_m40/kt10/nao}{234}
\setval{case/svpscan/rost61_m40/kt10/status}{converged}
\setval{case/svpscan/rost61_m40/kt10/t}{45}
\setval{case/svpscan/rost61_m40/kt10/tfirst}{3}
\setval{case/svpscan/rost61_m40/kt10/tfock}{41}
\setval{case/svpscan/rost61_m40/kt10/th}{0.0}
\setval{case/svpscan/rost61_m40/kt10/tlast}{3}
\setval{case/svpscan/rost61_m40/kt10/tnonfock}{4}
\setval{case/svpscan/rost61_m40/kt20/E}{-640.0474}
\setval{case/svpscan/rost61_m40/kt20/N}{15}
\setval{case/svpscan/rost61_m40/kt20/Nn}{8}
\setval{case/svpscan/rost61_m40/kt20/Nw}{7}
\setval{case/svpscan/rost61_m40/kt20/gn}{0.0}
\setval{case/svpscan/rost61_m40/kt20/gsw}{0.0}
\setval{case/svpscan/rost61_m40/kt20/nao}{234}
\setval{case/svpscan/rost61_m40/kt20/status}{converged}
\setval{case/svpscan/rost61_m40/kt20/t}{46}
\setval{case/svpscan/rost61_m40/kt20/tfirst}{3}
\setval{case/svpscan/rost61_m40/kt20/tfock}{42}
\setval{case/svpscan/rost61_m40/kt20/th}{0.0}
\setval{case/svpscan/rost61_m40/kt20/tlast}{3}
\setval{case/svpscan/rost61_m40/kt20/tnonfock}{4}
\setval{case/svpscan/rost61_m40/kt30/E}{-640.0474}
\setval{case/svpscan/rost61_m40/kt30/N}{15}
\setval{case/svpscan/rost61_m40/kt30/Nn}{8}
\setval{case/svpscan/rost61_m40/kt30/Nw}{7}
\setval{case/svpscan/rost61_m40/kt30/gn}{0.0}
\setval{case/svpscan/rost61_m40/kt30/gsw}{0.0}
\setval{case/svpscan/rost61_m40/kt30/nao}{234}
\setval{case/svpscan/rost61_m40/kt30/status}{converged}
\setval{case/svpscan/rost61_m40/kt30/t}{46}
\setval{case/svpscan/rost61_m40/kt30/tfirst}{3}
\setval{case/svpscan/rost61_m40/kt30/tfock}{41}
\setval{case/svpscan/rost61_m40/kt30/th}{0.0}
\setval{case/svpscan/rost61_m40/kt30/tlast}{2}
\setval{case/svpscan/rost61_m40/kt30/tnonfock}{4}
\setval{case/svpscan/rost61_m40/kt40/E}{-640.0474}
\setval{case/svpscan/rost61_m40/kt40/N}{16}
\setval{case/svpscan/rost61_m40/kt40/Nn}{9}
\setval{case/svpscan/rost61_m40/kt40/Nw}{7}
\setval{case/svpscan/rost61_m40/kt40/gn}{0.0}
\setval{case/svpscan/rost61_m40/kt40/gsw}{0.0}
\setval{case/svpscan/rost61_m40/kt40/nao}{234}
\setval{case/svpscan/rost61_m40/kt40/status}{converged}
\setval{case/svpscan/rost61_m40/kt40/t}{48}
\setval{case/svpscan/rost61_m40/kt40/tfirst}{3}
\setval{case/svpscan/rost61_m40/kt40/tfock}{43}
\setval{case/svpscan/rost61_m40/kt40/th}{0.0}
\setval{case/svpscan/rost61_m40/kt40/tlast}{4}
\setval{case/svpscan/rost61_m40/kt40/tnonfock}{5}
\setval{case/svpscan/rost61_m40/kt8/E}{-640.0474}
\setval{case/svpscan/rost61_m40/kt8/N}{16}
\setval{case/svpscan/rost61_m40/kt8/Nn}{9}
\setval{case/svpscan/rost61_m40/kt8/Nw}{7}
\setval{case/svpscan/rost61_m40/kt8/gn}{0.0}
\setval{case/svpscan/rost61_m40/kt8/gsw}{0.0}
\setval{case/svpscan/rost61_m40/kt8/nao}{234}
\setval{case/svpscan/rost61_m40/kt8/status}{converged}
\setval{case/svpscan/rost61_m40/kt8/t}{48}
\setval{case/svpscan/rost61_m40/kt8/tfirst}{4}
\setval{case/svpscan/rost61_m40/kt8/tfock}{43}
\setval{case/svpscan/rost61_m40/kt8/th}{0.0}
\setval{case/svpscan/rost61_m40/kt8/tlast}{3}
\setval{case/svpscan/rost61_m40/kt8/tnonfock}{5}
\setval{case/svpscan/rost61_m40/kt80/E}{-640.0474}
\setval{case/svpscan/rost61_m40/kt80/N}{16}
\setval{case/svpscan/rost61_m40/kt80/Nn}{9}
\setval{case/svpscan/rost61_m40/kt80/Nw}{7}
\setval{case/svpscan/rost61_m40/kt80/gn}{0.0}
\setval{case/svpscan/rost61_m40/kt80/gsw}{0.0}
\setval{case/svpscan/rost61_m40/kt80/nao}{234}
\setval{case/svpscan/rost61_m40/kt80/status}{converged}
\setval{case/svpscan/rost61_m40/kt80/t}{47}
\setval{case/svpscan/rost61_m40/kt80/tfirst}{3}
\setval{case/svpscan/rost61_m40/kt80/tfock}{43}
\setval{case/svpscan/rost61_m40/kt80/th}{0.0}
\setval{case/svpscan/rost61_m40/kt80/tlast}{3}
\setval{case/svpscan/rost61_m40/kt80/tnonfock}{5}
\setval{case/svpscan/rost61_m49/diis/E}{-2328.1248}
\setval{case/svpscan/rost61_m49/diis/N}{26}
\setval{case/svpscan/rost61_m49/diis/gn}{0.0}
\setval{case/svpscan/rost61_m49/diis/nao}{331}
\setval{case/svpscan/rost61_m49/diis/status}{converged}
\setval{case/svpscan/rost61_m49/diis/t}{97}
\setval{case/svpscan/rost61_m49/diis/tfirst}{4}
\setval{case/svpscan/rost61_m49/diis/tfock}{96}
\setval{case/svpscan/rost61_m49/diis/th}{0.0}
\setval{case/svpscan/rost61_m49/diis/tlast}{4}
\setval{case/svpscan/rost61_m49/diis/tnonfock}{1}
\setval{case/svpscan/rost61_m49/kt0/E}{-2328.1248}
\setval{case/svpscan/rost61_m49/kt0/N}{19}
\setval{case/svpscan/rost61_m49/kt0/Nn}{9}
\setval{case/svpscan/rost61_m49/kt0/Nw}{10}
\setval{case/svpscan/rost61_m49/kt0/gn}{0.0}
\setval{case/svpscan/rost61_m49/kt0/gsw}{0.0}
\setval{case/svpscan/rost61_m49/kt0/nao}{331}
\setval{case/svpscan/rost61_m49/kt0/status}{converged}
\setval{case/svpscan/rost61_m49/kt0/t}{76}
\setval{case/svpscan/rost61_m49/kt0/tfirst}{4}
\setval{case/svpscan/rost61_m49/kt0/tfock}{71}
\setval{case/svpscan/rost61_m49/kt0/th}{0.0}
\setval{case/svpscan/rost61_m49/kt0/tlast}{4}
\setval{case/svpscan/rost61_m49/kt0/tnonfock}{5}
\setval{case/svpscan/rost61_m49/kt10/E}{-2328.1248}
\setval{case/svpscan/rost61_m49/kt10/N}{19}
\setval{case/svpscan/rost61_m49/kt10/Nn}{9}
\setval{case/svpscan/rost61_m49/kt10/Nw}{10}
\setval{case/svpscan/rost61_m49/kt10/gn}{0.0}
\setval{case/svpscan/rost61_m49/kt10/gsw}{0.0}
\setval{case/svpscan/rost61_m49/kt10/nao}{331}
\setval{case/svpscan/rost61_m49/kt10/status}{converged}
\setval{case/svpscan/rost61_m49/kt10/t}{75}
\setval{case/svpscan/rost61_m49/kt10/tfirst}{4}
\setval{case/svpscan/rost61_m49/kt10/tfock}{70}
\setval{case/svpscan/rost61_m49/kt10/th}{0.0}
\setval{case/svpscan/rost61_m49/kt10/tlast}{4}
\setval{case/svpscan/rost61_m49/kt10/tnonfock}{5}
\setval{case/svpscan/rost61_m49/kt20/E}{-2328.1248}
\setval{case/svpscan/rost61_m49/kt20/N}{19}
\setval{case/svpscan/rost61_m49/kt20/Nn}{9}
\setval{case/svpscan/rost61_m49/kt20/Nw}{10}
\setval{case/svpscan/rost61_m49/kt20/gn}{0.0}
\setval{case/svpscan/rost61_m49/kt20/gsw}{0.0}
\setval{case/svpscan/rost61_m49/kt20/nao}{331}
\setval{case/svpscan/rost61_m49/kt20/status}{converged}
\setval{case/svpscan/rost61_m49/kt20/t}{75}
\setval{case/svpscan/rost61_m49/kt20/tfirst}{4}
\setval{case/svpscan/rost61_m49/kt20/tfock}{70}
\setval{case/svpscan/rost61_m49/kt20/th}{0.0}
\setval{case/svpscan/rost61_m49/kt20/tlast}{4}
\setval{case/svpscan/rost61_m49/kt20/tnonfock}{5}
\setval{case/svpscan/rost61_m49/kt30/E}{-2328.1248}
\setval{case/svpscan/rost61_m49/kt30/N}{19}
\setval{case/svpscan/rost61_m49/kt30/Nn}{9}
\setval{case/svpscan/rost61_m49/kt30/Nw}{10}
\setval{case/svpscan/rost61_m49/kt30/gn}{0.0}
\setval{case/svpscan/rost61_m49/kt30/gsw}{0.0}
\setval{case/svpscan/rost61_m49/kt30/nao}{331}
\setval{case/svpscan/rost61_m49/kt30/status}{converged}
\setval{case/svpscan/rost61_m49/kt30/t}{75}
\setval{case/svpscan/rost61_m49/kt30/tfirst}{4}
\setval{case/svpscan/rost61_m49/kt30/tfock}{70}
\setval{case/svpscan/rost61_m49/kt30/th}{0.0}
\setval{case/svpscan/rost61_m49/kt30/tlast}{4}
\setval{case/svpscan/rost61_m49/kt30/tnonfock}{5}
\setval{case/svpscan/rost61_m49/kt40/E}{-2328.1248}
\setval{case/svpscan/rost61_m49/kt40/N}{19}
\setval{case/svpscan/rost61_m49/kt40/Nn}{9}
\setval{case/svpscan/rost61_m49/kt40/Nw}{10}
\setval{case/svpscan/rost61_m49/kt40/gn}{0.0}
\setval{case/svpscan/rost61_m49/kt40/gsw}{0.0}
\setval{case/svpscan/rost61_m49/kt40/nao}{331}
\setval{case/svpscan/rost61_m49/kt40/status}{converged}
\setval{case/svpscan/rost61_m49/kt40/t}{75}
\setval{case/svpscan/rost61_m49/kt40/tfirst}{4}
\setval{case/svpscan/rost61_m49/kt40/tfock}{70}
\setval{case/svpscan/rost61_m49/kt40/th}{0.0}
\setval{case/svpscan/rost61_m49/kt40/tlast}{4}
\setval{case/svpscan/rost61_m49/kt40/tnonfock}{5}
\setval{case/svpscan/rost61_m49/kt8/E}{-2328.1248}
\setval{case/svpscan/rost61_m49/kt8/N}{20}
\setval{case/svpscan/rost61_m49/kt8/Nn}{10}
\setval{case/svpscan/rost61_m49/kt8/Nw}{10}
\setval{case/svpscan/rost61_m49/kt8/gn}{0.0}
\setval{case/svpscan/rost61_m49/kt8/gsw}{0.0}
\setval{case/svpscan/rost61_m49/kt8/nao}{331}
\setval{case/svpscan/rost61_m49/kt8/status}{converged}
\setval{case/svpscan/rost61_m49/kt8/t}{81}
\setval{case/svpscan/rost61_m49/kt8/tfirst}{4}
\setval{case/svpscan/rost61_m49/kt8/tfock}{76}
\setval{case/svpscan/rost61_m49/kt8/th}{0.0}
\setval{case/svpscan/rost61_m49/kt8/tlast}{4}
\setval{case/svpscan/rost61_m49/kt8/tnonfock}{6}
\setval{case/svpscan/rost61_m49/kt80/E}{-2328.1248}
\setval{case/svpscan/rost61_m49/kt80/N}{19}
\setval{case/svpscan/rost61_m49/kt80/Nn}{9}
\setval{case/svpscan/rost61_m49/kt80/Nw}{10}
\setval{case/svpscan/rost61_m49/kt80/gn}{0.0}
\setval{case/svpscan/rost61_m49/kt80/gsw}{0.0}
\setval{case/svpscan/rost61_m49/kt80/nao}{331}
\setval{case/svpscan/rost61_m49/kt80/status}{converged}
\setval{case/svpscan/rost61_m49/kt80/t}{77}
\setval{case/svpscan/rost61_m49/kt80/tfirst}{4}
\setval{case/svpscan/rost61_m49/kt80/tfock}{71}
\setval{case/svpscan/rost61_m49/kt80/th}{0.0}
\setval{case/svpscan/rost61_m49/kt80/tlast}{3}
\setval{case/svpscan/rost61_m49/kt80/tnonfock}{6}
\setval{case/svpscan/rost61_m7/diis/E}{-2131.6742}
\setval{case/svpscan/rost61_m7/diis/N}{19}
\setval{case/svpscan/rost61_m7/diis/gn}{0.0}
\setval{case/svpscan/rost61_m7/diis/nao}{240}
\setval{case/svpscan/rost61_m7/diis/status}{converged}
\setval{case/svpscan/rost61_m7/diis/t}{71}
\setval{case/svpscan/rost61_m7/diis/tfirst}{4}
\setval{case/svpscan/rost61_m7/diis/tfock}{71}
\setval{case/svpscan/rost61_m7/diis/th}{0.0}
\setval{case/svpscan/rost61_m7/diis/tlast}{5}
\setval{case/svpscan/rost61_m7/diis/tnonfock}{0}
\setval{case/svpscan/rost61_m7/kt0/E}{-2131.6742}
\setval{case/svpscan/rost61_m7/kt0/N}{16}
\setval{case/svpscan/rost61_m7/kt0/Nn}{9}
\setval{case/svpscan/rost61_m7/kt0/Nw}{7}
\setval{case/svpscan/rost61_m7/kt0/gn}{0.0}
\setval{case/svpscan/rost61_m7/kt0/gsw}{0.0}
\setval{case/svpscan/rost61_m7/kt0/nao}{240}
\setval{case/svpscan/rost61_m7/kt0/status}{converged}
\setval{case/svpscan/rost61_m7/kt0/t}{62}
\setval{case/svpscan/rost61_m7/kt0/tfirst}{4}
\setval{case/svpscan/rost61_m7/kt0/tfock}{57}
\setval{case/svpscan/rost61_m7/kt0/th}{0.0}
\setval{case/svpscan/rost61_m7/kt0/tlast}{3}
\setval{case/svpscan/rost61_m7/kt0/tnonfock}{5}
\setval{case/svpscan/rost61_m7/kt10/E}{-2131.6742}
\setval{case/svpscan/rost61_m7/kt10/N}{16}
\setval{case/svpscan/rost61_m7/kt10/Nn}{9}
\setval{case/svpscan/rost61_m7/kt10/Nw}{7}
\setval{case/svpscan/rost61_m7/kt10/gn}{0.0}
\setval{case/svpscan/rost61_m7/kt10/gsw}{0.0}
\setval{case/svpscan/rost61_m7/kt10/nao}{240}
\setval{case/svpscan/rost61_m7/kt10/status}{converged}
\setval{case/svpscan/rost61_m7/kt10/t}{63}
\setval{case/svpscan/rost61_m7/kt10/tfirst}{3}
\setval{case/svpscan/rost61_m7/kt10/tfock}{58}
\setval{case/svpscan/rost61_m7/kt10/th}{0.0}
\setval{case/svpscan/rost61_m7/kt10/tlast}{3}
\setval{case/svpscan/rost61_m7/kt10/tnonfock}{5}
\setval{case/svpscan/rost61_m7/kt20/E}{-2131.6742}
\setval{case/svpscan/rost61_m7/kt20/N}{16}
\setval{case/svpscan/rost61_m7/kt20/Nn}{9}
\setval{case/svpscan/rost61_m7/kt20/Nw}{7}
\setval{case/svpscan/rost61_m7/kt20/gn}{0.0}
\setval{case/svpscan/rost61_m7/kt20/gsw}{0.0}
\setval{case/svpscan/rost61_m7/kt20/nao}{240}
\setval{case/svpscan/rost61_m7/kt20/status}{converged}
\setval{case/svpscan/rost61_m7/kt20/t}{62}
\setval{case/svpscan/rost61_m7/kt20/tfirst}{3}
\setval{case/svpscan/rost61_m7/kt20/tfock}{57}
\setval{case/svpscan/rost61_m7/kt20/th}{0.0}
\setval{case/svpscan/rost61_m7/kt20/tlast}{3}
\setval{case/svpscan/rost61_m7/kt20/tnonfock}{5}
\setval{case/svpscan/rost61_m7/kt30/E}{-2131.6742}
\setval{case/svpscan/rost61_m7/kt30/N}{16}
\setval{case/svpscan/rost61_m7/kt30/Nn}{9}
\setval{case/svpscan/rost61_m7/kt30/Nw}{7}
\setval{case/svpscan/rost61_m7/kt30/gn}{0.0}
\setval{case/svpscan/rost61_m7/kt30/gsw}{0.0}
\setval{case/svpscan/rost61_m7/kt30/nao}{240}
\setval{case/svpscan/rost61_m7/kt30/status}{converged}
\setval{case/svpscan/rost61_m7/kt30/t}{64}
\setval{case/svpscan/rost61_m7/kt30/tfirst}{4}
\setval{case/svpscan/rost61_m7/kt30/tfock}{59}
\setval{case/svpscan/rost61_m7/kt30/th}{0.0}
\setval{case/svpscan/rost61_m7/kt30/tlast}{4}
\setval{case/svpscan/rost61_m7/kt30/tnonfock}{5}
\setval{case/svpscan/rost61_m7/kt40/E}{-2131.6742}
\setval{case/svpscan/rost61_m7/kt40/N}{16}
\setval{case/svpscan/rost61_m7/kt40/Nn}{9}
\setval{case/svpscan/rost61_m7/kt40/Nw}{7}
\setval{case/svpscan/rost61_m7/kt40/gn}{0.0}
\setval{case/svpscan/rost61_m7/kt40/gsw}{0.0}
\setval{case/svpscan/rost61_m7/kt40/nao}{240}
\setval{case/svpscan/rost61_m7/kt40/status}{converged}
\setval{case/svpscan/rost61_m7/kt40/t}{64}
\setval{case/svpscan/rost61_m7/kt40/tfirst}{4}
\setval{case/svpscan/rost61_m7/kt40/tfock}{59}
\setval{case/svpscan/rost61_m7/kt40/th}{0.0}
\setval{case/svpscan/rost61_m7/kt40/tlast}{3}
\setval{case/svpscan/rost61_m7/kt40/tnonfock}{5}
\setval{case/svpscan/rost61_m7/kt8/E}{-2131.6742}
\setval{case/svpscan/rost61_m7/kt8/N}{16}
\setval{case/svpscan/rost61_m7/kt8/Nn}{9}
\setval{case/svpscan/rost61_m7/kt8/Nw}{7}
\setval{case/svpscan/rost61_m7/kt8/gn}{0.0}
\setval{case/svpscan/rost61_m7/kt8/gsw}{0.0}
\setval{case/svpscan/rost61_m7/kt8/nao}{240}
\setval{case/svpscan/rost61_m7/kt8/status}{converged}
\setval{case/svpscan/rost61_m7/kt8/t}{64}
\setval{case/svpscan/rost61_m7/kt8/tfirst}{4}
\setval{case/svpscan/rost61_m7/kt8/tfock}{59}
\setval{case/svpscan/rost61_m7/kt8/th}{0.0}
\setval{case/svpscan/rost61_m7/kt8/tlast}{3}
\setval{case/svpscan/rost61_m7/kt8/tnonfock}{5}
\setval{case/svpscan/rost61_m7/kt80/E}{-2131.6742}
\setval{case/svpscan/rost61_m7/kt80/N}{16}
\setval{case/svpscan/rost61_m7/kt80/Nn}{9}
\setval{case/svpscan/rost61_m7/kt80/Nw}{7}
\setval{case/svpscan/rost61_m7/kt80/gn}{0.0}
\setval{case/svpscan/rost61_m7/kt80/gsw}{0.0}
\setval{case/svpscan/rost61_m7/kt80/nao}{240}
\setval{case/svpscan/rost61_m7/kt80/status}{converged}
\setval{case/svpscan/rost61_m7/kt80/t}{62}
\setval{case/svpscan/rost61_m7/kt80/tfirst}{4}
\setval{case/svpscan/rost61_m7/kt80/tfock}{58}
\setval{case/svpscan/rost61_m7/kt80/th}{0.0}
\setval{case/svpscan/rost61_m7/kt80/tlast}{4}
\setval{case/svpscan/rost61_m7/kt80/tnonfock}{5}
\setval{case/svpscan/s12l_4a_radical_anion/diis/E}{-4581.2060}
\setval{case/svpscan/s12l_4a_radical_anion/diis/N}{28}
\setval{case/svpscan/s12l_4a_radical_anion/diis/gn}{0.0}
\setval{case/svpscan/s12l_4a_radical_anion/diis/nao}{1820}
\setval{case/svpscan/s12l_4a_radical_anion/diis/status}{converged}
\setval{case/svpscan/s12l_4a_radical_anion/diis/t}{291}
\setval{case/svpscan/s12l_4a_radical_anion/diis/tfirst}{17}
\setval{case/svpscan/s12l_4a_radical_anion/diis/tfock}{288}
\setval{case/svpscan/s12l_4a_radical_anion/diis/th}{0.1}
\setval{case/svpscan/s12l_4a_radical_anion/diis/tlast}{5}
\setval{case/svpscan/s12l_4a_radical_anion/diis/tnonfock}{3}
\setval{case/svpscan/s12l_4a_radical_anion/kt0/E}{-4581.2060}
\setval{case/svpscan/s12l_4a_radical_anion/kt0/N}{16}
\setval{case/svpscan/s12l_4a_radical_anion/kt0/Nn}{8}
\setval{case/svpscan/s12l_4a_radical_anion/kt0/Nw}{8}
\setval{case/svpscan/s12l_4a_radical_anion/kt0/gn}{0.0}
\setval{case/svpscan/s12l_4a_radical_anion/kt0/gsw}{0.0}
\setval{case/svpscan/s12l_4a_radical_anion/kt0/nao}{1820}
\setval{case/svpscan/s12l_4a_radical_anion/kt0/status}{converged}
\setval{case/svpscan/s12l_4a_radical_anion/kt0/t}{219}
\setval{case/svpscan/s12l_4a_radical_anion/kt0/tfirst}{17}
\setval{case/svpscan/s12l_4a_radical_anion/kt0/tfock}{196}
\setval{case/svpscan/s12l_4a_radical_anion/kt0/th}{0.1}
\setval{case/svpscan/s12l_4a_radical_anion/kt0/tlast}{5}
\setval{case/svpscan/s12l_4a_radical_anion/kt0/tnonfock}{23}
\setval{case/svpscan/s12l_4a_radical_anion/kt10/E}{-4581.2060}
\setval{case/svpscan/s12l_4a_radical_anion/kt10/N}{16}
\setval{case/svpscan/s12l_4a_radical_anion/kt10/Nn}{8}
\setval{case/svpscan/s12l_4a_radical_anion/kt10/Nw}{8}
\setval{case/svpscan/s12l_4a_radical_anion/kt10/gn}{0.0}
\setval{case/svpscan/s12l_4a_radical_anion/kt10/gsw}{0.0}
\setval{case/svpscan/s12l_4a_radical_anion/kt10/nao}{1820}
\setval{case/svpscan/s12l_4a_radical_anion/kt10/status}{converged}
\setval{case/svpscan/s12l_4a_radical_anion/kt10/t}{214}
\setval{case/svpscan/s12l_4a_radical_anion/kt10/tfirst}{17}
\setval{case/svpscan/s12l_4a_radical_anion/kt10/tfock}{196}
\setval{case/svpscan/s12l_4a_radical_anion/kt10/th}{0.1}
\setval{case/svpscan/s12l_4a_radical_anion/kt10/tlast}{6}
\setval{case/svpscan/s12l_4a_radical_anion/kt10/tnonfock}{18}
\setval{case/svpscan/s12l_4a_radical_anion/kt20/E}{-4581.2060}
\setval{case/svpscan/s12l_4a_radical_anion/kt20/N}{16}
\setval{case/svpscan/s12l_4a_radical_anion/kt20/Nn}{8}
\setval{case/svpscan/s12l_4a_radical_anion/kt20/Nw}{8}
\setval{case/svpscan/s12l_4a_radical_anion/kt20/gn}{0.0}
\setval{case/svpscan/s12l_4a_radical_anion/kt20/gsw}{0.0}
\setval{case/svpscan/s12l_4a_radical_anion/kt20/nao}{1820}
\setval{case/svpscan/s12l_4a_radical_anion/kt20/status}{converged}
\setval{case/svpscan/s12l_4a_radical_anion/kt20/t}{214}
\setval{case/svpscan/s12l_4a_radical_anion/kt20/tfirst}{17}
\setval{case/svpscan/s12l_4a_radical_anion/kt20/tfock}{196}
\setval{case/svpscan/s12l_4a_radical_anion/kt20/th}{0.1}
\setval{case/svpscan/s12l_4a_radical_anion/kt20/tlast}{6}
\setval{case/svpscan/s12l_4a_radical_anion/kt20/tnonfock}{18}
\setval{case/svpscan/s12l_4a_radical_anion/kt30/E}{-4581.2060}
\setval{case/svpscan/s12l_4a_radical_anion/kt30/N}{16}
\setval{case/svpscan/s12l_4a_radical_anion/kt30/Nn}{8}
\setval{case/svpscan/s12l_4a_radical_anion/kt30/Nw}{8}
\setval{case/svpscan/s12l_4a_radical_anion/kt30/gn}{0.0}
\setval{case/svpscan/s12l_4a_radical_anion/kt30/gsw}{0.0}
\setval{case/svpscan/s12l_4a_radical_anion/kt30/nao}{1820}
\setval{case/svpscan/s12l_4a_radical_anion/kt30/status}{converged}
\setval{case/svpscan/s12l_4a_radical_anion/kt30/t}{214}
\setval{case/svpscan/s12l_4a_radical_anion/kt30/tfirst}{16}
\setval{case/svpscan/s12l_4a_radical_anion/kt30/tfock}{195}
\setval{case/svpscan/s12l_4a_radical_anion/kt30/th}{0.1}
\setval{case/svpscan/s12l_4a_radical_anion/kt30/tlast}{5}
\setval{case/svpscan/s12l_4a_radical_anion/kt30/tnonfock}{19}
\setval{case/svpscan/s12l_4a_radical_anion/kt40/E}{-4581.2060}
\setval{case/svpscan/s12l_4a_radical_anion/kt40/N}{16}
\setval{case/svpscan/s12l_4a_radical_anion/kt40/Nn}{8}
\setval{case/svpscan/s12l_4a_radical_anion/kt40/Nw}{8}
\setval{case/svpscan/s12l_4a_radical_anion/kt40/gn}{0.0}
\setval{case/svpscan/s12l_4a_radical_anion/kt40/gsw}{0.0}
\setval{case/svpscan/s12l_4a_radical_anion/kt40/nao}{1820}
\setval{case/svpscan/s12l_4a_radical_anion/kt40/status}{converged}
\setval{case/svpscan/s12l_4a_radical_anion/kt40/t}{215}
\setval{case/svpscan/s12l_4a_radical_anion/kt40/tfirst}{17}
\setval{case/svpscan/s12l_4a_radical_anion/kt40/tfock}{195}
\setval{case/svpscan/s12l_4a_radical_anion/kt40/th}{0.1}
\setval{case/svpscan/s12l_4a_radical_anion/kt40/tlast}{5}
\setval{case/svpscan/s12l_4a_radical_anion/kt40/tnonfock}{19}
\setval{case/svpscan/s12l_4a_radical_anion/kt8/E}{-4581.2060}
\setval{case/svpscan/s12l_4a_radical_anion/kt8/N}{16}
\setval{case/svpscan/s12l_4a_radical_anion/kt8/Nn}{8}
\setval{case/svpscan/s12l_4a_radical_anion/kt8/Nw}{8}
\setval{case/svpscan/s12l_4a_radical_anion/kt8/gn}{0.0}
\setval{case/svpscan/s12l_4a_radical_anion/kt8/gsw}{0.0}
\setval{case/svpscan/s12l_4a_radical_anion/kt8/nao}{1820}
\setval{case/svpscan/s12l_4a_radical_anion/kt8/status}{converged}
\setval{case/svpscan/s12l_4a_radical_anion/kt8/t}{214}
\setval{case/svpscan/s12l_4a_radical_anion/kt8/tfirst}{16}
\setval{case/svpscan/s12l_4a_radical_anion/kt8/tfock}{197}
\setval{case/svpscan/s12l_4a_radical_anion/kt8/th}{0.1}
\setval{case/svpscan/s12l_4a_radical_anion/kt8/tlast}{6}
\setval{case/svpscan/s12l_4a_radical_anion/kt8/tnonfock}{17}
\setval{case/svpscan/s12l_4a_radical_anion/kt80/E}{-4581.2060}
\setval{case/svpscan/s12l_4a_radical_anion/kt80/N}{16}
\setval{case/svpscan/s12l_4a_radical_anion/kt80/Nn}{8}
\setval{case/svpscan/s12l_4a_radical_anion/kt80/Nw}{8}
\setval{case/svpscan/s12l_4a_radical_anion/kt80/gn}{0.0}
\setval{case/svpscan/s12l_4a_radical_anion/kt80/gsw}{0.0}
\setval{case/svpscan/s12l_4a_radical_anion/kt80/nao}{1820}
\setval{case/svpscan/s12l_4a_radical_anion/kt80/status}{converged}
\setval{case/svpscan/s12l_4a_radical_anion/kt80/t}{216}
\setval{case/svpscan/s12l_4a_radical_anion/kt80/tfirst}{17}
\setval{case/svpscan/s12l_4a_radical_anion/kt80/tfock}{195}
\setval{case/svpscan/s12l_4a_radical_anion/kt80/th}{0.1}
\setval{case/svpscan/s12l_4a_radical_anion/kt80/tlast}{5}
\setval{case/svpscan/s12l_4a_radical_anion/kt80/tnonfock}{21}
\setval{case/svpscan/s30l_01_di/diis/E}{-2292.7936}
\setval{case/svpscan/s30l_01_di/diis/N}{20}
\setval{case/svpscan/s30l_01_di/diis/gn}{0.0}
\setval{case/svpscan/s30l_01_di/diis/nao}{982}
\setval{case/svpscan/s30l_01_di/diis/status}{converged}
\setval{case/svpscan/s30l_01_di/diis/t}{48}
\setval{case/svpscan/s30l_01_di/diis/tfirst}{3}
\setval{case/svpscan/s30l_01_di/diis/tfock}{47}
\setval{case/svpscan/s30l_01_di/diis/th}{0.0}
\setval{case/svpscan/s30l_01_di/diis/tlast}{1}
\setval{case/svpscan/s30l_01_di/diis/tnonfock}{1}
\setval{case/svpscan/s30l_01_di/kt0/E}{-2292.7936}
\setval{case/svpscan/s30l_01_di/kt0/N}{13}
\setval{case/svpscan/s30l_01_di/kt0/Nn}{6}
\setval{case/svpscan/s30l_01_di/kt0/Nw}{7}
\setval{case/svpscan/s30l_01_di/kt0/gn}{0.0}
\setval{case/svpscan/s30l_01_di/kt0/gsw}{0.0}
\setval{case/svpscan/s30l_01_di/kt0/nao}{982}
\setval{case/svpscan/s30l_01_di/kt0/status}{converged}
\setval{case/svpscan/s30l_01_di/kt0/t}{42}
\setval{case/svpscan/s30l_01_di/kt0/tfirst}{3}
\setval{case/svpscan/s30l_01_di/kt0/tfock}{34}
\setval{case/svpscan/s30l_01_di/kt0/th}{0.0}
\setval{case/svpscan/s30l_01_di/kt0/tlast}{2}
\setval{case/svpscan/s30l_01_di/kt0/tnonfock}{8}
\setval{case/svpscan/s30l_01_di/kt10/E}{-2292.7936}
\setval{case/svpscan/s30l_01_di/kt10/N}{13}
\setval{case/svpscan/s30l_01_di/kt10/Nn}{6}
\setval{case/svpscan/s30l_01_di/kt10/Nw}{7}
\setval{case/svpscan/s30l_01_di/kt10/gn}{0.0}
\setval{case/svpscan/s30l_01_di/kt10/gsw}{0.0}
\setval{case/svpscan/s30l_01_di/kt10/nao}{982}
\setval{case/svpscan/s30l_01_di/kt10/status}{converged}
\setval{case/svpscan/s30l_01_di/kt10/t}{36}
\setval{case/svpscan/s30l_01_di/kt10/tfirst}{3}
\setval{case/svpscan/s30l_01_di/kt10/tfock}{33}
\setval{case/svpscan/s30l_01_di/kt10/th}{0.0}
\setval{case/svpscan/s30l_01_di/kt10/tlast}{2}
\setval{case/svpscan/s30l_01_di/kt10/tnonfock}{3}
\setval{case/svpscan/s30l_01_di/kt20/E}{-2292.7936}
\setval{case/svpscan/s30l_01_di/kt20/N}{13}
\setval{case/svpscan/s30l_01_di/kt20/Nn}{6}
\setval{case/svpscan/s30l_01_di/kt20/Nw}{7}
\setval{case/svpscan/s30l_01_di/kt20/gn}{0.0}
\setval{case/svpscan/s30l_01_di/kt20/gsw}{0.0}
\setval{case/svpscan/s30l_01_di/kt20/nao}{982}
\setval{case/svpscan/s30l_01_di/kt20/status}{converged}
\setval{case/svpscan/s30l_01_di/kt20/t}{37}
\setval{case/svpscan/s30l_01_di/kt20/tfirst}{3}
\setval{case/svpscan/s30l_01_di/kt20/tfock}{34}
\setval{case/svpscan/s30l_01_di/kt20/th}{0.0}
\setval{case/svpscan/s30l_01_di/kt20/tlast}{2}
\setval{case/svpscan/s30l_01_di/kt20/tnonfock}{3}
\setval{case/svpscan/s30l_01_di/kt30/E}{-2292.7936}
\setval{case/svpscan/s30l_01_di/kt30/N}{13}
\setval{case/svpscan/s30l_01_di/kt30/Nn}{6}
\setval{case/svpscan/s30l_01_di/kt30/Nw}{7}
\setval{case/svpscan/s30l_01_di/kt30/gn}{0.0}
\setval{case/svpscan/s30l_01_di/kt30/gsw}{0.0}
\setval{case/svpscan/s30l_01_di/kt30/nao}{982}
\setval{case/svpscan/s30l_01_di/kt30/status}{converged}
\setval{case/svpscan/s30l_01_di/kt30/t}{37}
\setval{case/svpscan/s30l_01_di/kt30/tfirst}{3}
\setval{case/svpscan/s30l_01_di/kt30/tfock}{34}
\setval{case/svpscan/s30l_01_di/kt30/th}{0.0}
\setval{case/svpscan/s30l_01_di/kt30/tlast}{2}
\setval{case/svpscan/s30l_01_di/kt30/tnonfock}{3}
\setval{case/svpscan/s30l_01_di/kt40/E}{-2292.7936}
\setval{case/svpscan/s30l_01_di/kt40/N}{13}
\setval{case/svpscan/s30l_01_di/kt40/Nn}{6}
\setval{case/svpscan/s30l_01_di/kt40/Nw}{7}
\setval{case/svpscan/s30l_01_di/kt40/gn}{0.0}
\setval{case/svpscan/s30l_01_di/kt40/gsw}{0.0}
\setval{case/svpscan/s30l_01_di/kt40/nao}{982}
\setval{case/svpscan/s30l_01_di/kt40/status}{converged}
\setval{case/svpscan/s30l_01_di/kt40/t}{36}
\setval{case/svpscan/s30l_01_di/kt40/tfirst}{3}
\setval{case/svpscan/s30l_01_di/kt40/tfock}{33}
\setval{case/svpscan/s30l_01_di/kt40/th}{0.0}
\setval{case/svpscan/s30l_01_di/kt40/tlast}{2}
\setval{case/svpscan/s30l_01_di/kt40/tnonfock}{3}
\setval{case/svpscan/s30l_01_di/kt8/E}{-2292.7936}
\setval{case/svpscan/s30l_01_di/kt8/N}{13}
\setval{case/svpscan/s30l_01_di/kt8/Nn}{6}
\setval{case/svpscan/s30l_01_di/kt8/Nw}{7}
\setval{case/svpscan/s30l_01_di/kt8/gn}{0.0}
\setval{case/svpscan/s30l_01_di/kt8/gsw}{0.0}
\setval{case/svpscan/s30l_01_di/kt8/nao}{982}
\setval{case/svpscan/s30l_01_di/kt8/status}{converged}
\setval{case/svpscan/s30l_01_di/kt8/t}{37}
\setval{case/svpscan/s30l_01_di/kt8/tfirst}{3}
\setval{case/svpscan/s30l_01_di/kt8/tfock}{34}
\setval{case/svpscan/s30l_01_di/kt8/th}{0.0}
\setval{case/svpscan/s30l_01_di/kt8/tlast}{2}
\setval{case/svpscan/s30l_01_di/kt8/tnonfock}{3}
\setval{case/svpscan/s30l_01_di/kt80/E}{-2292.7936}
\setval{case/svpscan/s30l_01_di/kt80/N}{13}
\setval{case/svpscan/s30l_01_di/kt80/Nn}{6}
\setval{case/svpscan/s30l_01_di/kt80/Nw}{7}
\setval{case/svpscan/s30l_01_di/kt80/gn}{0.0}
\setval{case/svpscan/s30l_01_di/kt80/gsw}{0.0}
\setval{case/svpscan/s30l_01_di/kt80/nao}{982}
\setval{case/svpscan/s30l_01_di/kt80/status}{converged}
\setval{case/svpscan/s30l_01_di/kt80/t}{37}
\setval{case/svpscan/s30l_01_di/kt80/tfirst}{3}
\setval{case/svpscan/s30l_01_di/kt80/tfock}{34}
\setval{case/svpscan/s30l_01_di/kt80/th}{0.0}
\setval{case/svpscan/s30l_01_di/kt80/tlast}{2}
\setval{case/svpscan/s30l_01_di/kt80/tnonfock}{3}
\setval{case/svpscan/s30l_05_di/diis/E}{-3018.5443}
\setval{case/svpscan/s30l_05_di/diis/N}{23}
\setval{case/svpscan/s30l_05_di/diis/gn}{0.0}
\setval{case/svpscan/s30l_05_di/diis/nao}{1121}
\setval{case/svpscan/s30l_05_di/diis/status}{converged}
\setval{case/svpscan/s30l_05_di/diis/t}{65}
\setval{case/svpscan/s30l_05_di/diis/tfirst}{4}
\setval{case/svpscan/s30l_05_di/diis/tfock}{64}
\setval{case/svpscan/s30l_05_di/diis/th}{0.0}
\setval{case/svpscan/s30l_05_di/diis/tlast}{2}
\setval{case/svpscan/s30l_05_di/diis/tnonfock}{1}
\setval{case/svpscan/s30l_05_di/kt0/E}{-3018.5443}
\setval{case/svpscan/s30l_05_di/kt0/N}{17}
\setval{case/svpscan/s30l_05_di/kt0/Nn}{7}
\setval{case/svpscan/s30l_05_di/kt0/Nw}{10}
\setval{case/svpscan/s30l_05_di/kt0/gn}{0.0}
\setval{case/svpscan/s30l_05_di/kt0/gsw}{0.0}
\setval{case/svpscan/s30l_05_di/kt0/nao}{1121}
\setval{case/svpscan/s30l_05_di/kt0/status}{converged}
\setval{case/svpscan/s30l_05_di/kt0/t}{59}
\setval{case/svpscan/s30l_05_di/kt0/tfirst}{4}
\setval{case/svpscan/s30l_05_di/kt0/tfock}{51}
\setval{case/svpscan/s30l_05_di/kt0/th}{0.0}
\setval{case/svpscan/s30l_05_di/kt0/tlast}{2}
\setval{case/svpscan/s30l_05_di/kt0/tnonfock}{8}
\setval{case/svpscan/s30l_05_di/kt10/E}{-3018.5443}
\setval{case/svpscan/s30l_05_di/kt10/N}{16}
\setval{case/svpscan/s30l_05_di/kt10/Nn}{6}
\setval{case/svpscan/s30l_05_di/kt10/Nw}{10}
\setval{case/svpscan/s30l_05_di/kt10/gn}{0.0}
\setval{case/svpscan/s30l_05_di/kt10/gsw}{0.0}
\setval{case/svpscan/s30l_05_di/kt10/nao}{1121}
\setval{case/svpscan/s30l_05_di/kt10/status}{converged}
\setval{case/svpscan/s30l_05_di/kt10/t}{53}
\setval{case/svpscan/s30l_05_di/kt10/tfirst}{4}
\setval{case/svpscan/s30l_05_di/kt10/tfock}{49}
\setval{case/svpscan/s30l_05_di/kt10/th}{0.0}
\setval{case/svpscan/s30l_05_di/kt10/tlast}{2}
\setval{case/svpscan/s30l_05_di/kt10/tnonfock}{4}
\setval{case/svpscan/s30l_05_di/kt20/E}{-3018.5443}
\setval{case/svpscan/s30l_05_di/kt20/N}{16}
\setval{case/svpscan/s30l_05_di/kt20/Nn}{6}
\setval{case/svpscan/s30l_05_di/kt20/Nw}{10}
\setval{case/svpscan/s30l_05_di/kt20/gn}{0.0}
\setval{case/svpscan/s30l_05_di/kt20/gsw}{0.0}
\setval{case/svpscan/s30l_05_di/kt20/nao}{1121}
\setval{case/svpscan/s30l_05_di/kt20/status}{converged}
\setval{case/svpscan/s30l_05_di/kt20/t}{53}
\setval{case/svpscan/s30l_05_di/kt20/tfirst}{4}
\setval{case/svpscan/s30l_05_di/kt20/tfock}{49}
\setval{case/svpscan/s30l_05_di/kt20/th}{0.0}
\setval{case/svpscan/s30l_05_di/kt20/tlast}{2}
\setval{case/svpscan/s30l_05_di/kt20/tnonfock}{4}
\setval{case/svpscan/s30l_05_di/kt30/E}{-3018.5443}
\setval{case/svpscan/s30l_05_di/kt30/N}{16}
\setval{case/svpscan/s30l_05_di/kt30/Nn}{6}
\setval{case/svpscan/s30l_05_di/kt30/Nw}{10}
\setval{case/svpscan/s30l_05_di/kt30/gn}{0.0}
\setval{case/svpscan/s30l_05_di/kt30/gsw}{0.0}
\setval{case/svpscan/s30l_05_di/kt30/nao}{1121}
\setval{case/svpscan/s30l_05_di/kt30/status}{converged}
\setval{case/svpscan/s30l_05_di/kt30/t}{53}
\setval{case/svpscan/s30l_05_di/kt30/tfirst}{4}
\setval{case/svpscan/s30l_05_di/kt30/tfock}{49}
\setval{case/svpscan/s30l_05_di/kt30/th}{0.0}
\setval{case/svpscan/s30l_05_di/kt30/tlast}{2}
\setval{case/svpscan/s30l_05_di/kt30/tnonfock}{4}
\setval{case/svpscan/s30l_05_di/kt40/E}{-3018.5443}
\setval{case/svpscan/s30l_05_di/kt40/N}{16}
\setval{case/svpscan/s30l_05_di/kt40/Nn}{6}
\setval{case/svpscan/s30l_05_di/kt40/Nw}{10}
\setval{case/svpscan/s30l_05_di/kt40/gn}{0.0}
\setval{case/svpscan/s30l_05_di/kt40/gsw}{0.0}
\setval{case/svpscan/s30l_05_di/kt40/nao}{1121}
\setval{case/svpscan/s30l_05_di/kt40/status}{converged}
\setval{case/svpscan/s30l_05_di/kt40/t}{53}
\setval{case/svpscan/s30l_05_di/kt40/tfirst}{4}
\setval{case/svpscan/s30l_05_di/kt40/tfock}{49}
\setval{case/svpscan/s30l_05_di/kt40/th}{0.0}
\setval{case/svpscan/s30l_05_di/kt40/tlast}{2}
\setval{case/svpscan/s30l_05_di/kt40/tnonfock}{4}
\setval{case/svpscan/s30l_05_di/kt8/E}{-3018.5443}
\setval{case/svpscan/s30l_05_di/kt8/N}{16}
\setval{case/svpscan/s30l_05_di/kt8/Nn}{6}
\setval{case/svpscan/s30l_05_di/kt8/Nw}{10}
\setval{case/svpscan/s30l_05_di/kt8/gn}{0.0}
\setval{case/svpscan/s30l_05_di/kt8/gsw}{0.0}
\setval{case/svpscan/s30l_05_di/kt8/nao}{1121}
\setval{case/svpscan/s30l_05_di/kt8/status}{converged}
\setval{case/svpscan/s30l_05_di/kt8/t}{53}
\setval{case/svpscan/s30l_05_di/kt8/tfirst}{4}
\setval{case/svpscan/s30l_05_di/kt8/tfock}{49}
\setval{case/svpscan/s30l_05_di/kt8/th}{0.0}
\setval{case/svpscan/s30l_05_di/kt8/tlast}{2}
\setval{case/svpscan/s30l_05_di/kt8/tnonfock}{4}
\setval{case/svpscan/s30l_05_di/kt80/E}{-3018.5443}
\setval{case/svpscan/s30l_05_di/kt80/N}{17}
\setval{case/svpscan/s30l_05_di/kt80/Nn}{7}
\setval{case/svpscan/s30l_05_di/kt80/Nw}{10}
\setval{case/svpscan/s30l_05_di/kt80/gn}{0.0}
\setval{case/svpscan/s30l_05_di/kt80/gsw}{0.0}
\setval{case/svpscan/s30l_05_di/kt80/nao}{1121}
\setval{case/svpscan/s30l_05_di/kt80/status}{converged}
\setval{case/svpscan/s30l_05_di/kt80/t}{55}
\setval{case/svpscan/s30l_05_di/kt80/tfirst}{4}
\setval{case/svpscan/s30l_05_di/kt80/tfock}{50}
\setval{case/svpscan/s30l_05_di/kt80/th}{0.0}
\setval{case/svpscan/s30l_05_di/kt80/tlast}{2}
\setval{case/svpscan/s30l_05_di/kt80/tnonfock}{4}
\setval{case/svpscan/s30l_10_di/diis/E}{-4961.5610}
\setval{case/svpscan/s30l_10_di/diis/N}{23}
\setval{case/svpscan/s30l_10_di/diis/gn}{0.0}
\setval{case/svpscan/s30l_10_di/diis/nao}{1960}
\setval{case/svpscan/s30l_10_di/diis/status}{converged}
\setval{case/svpscan/s30l_10_di/diis/t}{246}
\setval{case/svpscan/s30l_10_di/diis/tfirst}{17}
\setval{case/svpscan/s30l_10_di/diis/tfock}{245}
\setval{case/svpscan/s30l_10_di/diis/th}{0.1}
\setval{case/svpscan/s30l_10_di/diis/tlast}{5}
\setval{case/svpscan/s30l_10_di/diis/tnonfock}{1}
\setval{case/svpscan/s30l_10_di/kt0/E}{-4961.5610}
\setval{case/svpscan/s30l_10_di/kt0/N}{13}
\setval{case/svpscan/s30l_10_di/kt0/Nn}{5}
\setval{case/svpscan/s30l_10_di/kt0/Nw}{8}
\setval{case/svpscan/s30l_10_di/kt0/gn}{0.0}
\setval{case/svpscan/s30l_10_di/kt0/gsw}{0.0}
\setval{case/svpscan/s30l_10_di/kt0/nao}{1960}
\setval{case/svpscan/s30l_10_di/kt0/status}{converged}
\setval{case/svpscan/s30l_10_di/kt0/t}{184}
\setval{case/svpscan/s30l_10_di/kt0/tfirst}{17}
\setval{case/svpscan/s30l_10_di/kt0/tfock}{171}
\setval{case/svpscan/s30l_10_di/kt0/th}{0.1}
\setval{case/svpscan/s30l_10_di/kt0/tlast}{6}
\setval{case/svpscan/s30l_10_di/kt0/tnonfock}{13}
\setval{case/svpscan/s30l_10_di/kt10/E}{-4961.5610}
\setval{case/svpscan/s30l_10_di/kt10/N}{13}
\setval{case/svpscan/s30l_10_di/kt10/Nn}{5}
\setval{case/svpscan/s30l_10_di/kt10/Nw}{8}
\setval{case/svpscan/s30l_10_di/kt10/gn}{0.0}
\setval{case/svpscan/s30l_10_di/kt10/gsw}{0.0}
\setval{case/svpscan/s30l_10_di/kt10/nao}{1960}
\setval{case/svpscan/s30l_10_di/kt10/status}{converged}
\setval{case/svpscan/s30l_10_di/kt10/t}{178}
\setval{case/svpscan/s30l_10_di/kt10/tfirst}{17}
\setval{case/svpscan/s30l_10_di/kt10/tfock}{170}
\setval{case/svpscan/s30l_10_di/kt10/th}{0.0}
\setval{case/svpscan/s30l_10_di/kt10/tlast}{6}
\setval{case/svpscan/s30l_10_di/kt10/tnonfock}{8}
\setval{case/svpscan/s30l_10_di/kt20/E}{-4961.5610}
\setval{case/svpscan/s30l_10_di/kt20/N}{13}
\setval{case/svpscan/s30l_10_di/kt20/Nn}{5}
\setval{case/svpscan/s30l_10_di/kt20/Nw}{8}
\setval{case/svpscan/s30l_10_di/kt20/gn}{0.0}
\setval{case/svpscan/s30l_10_di/kt20/gsw}{0.0}
\setval{case/svpscan/s30l_10_di/kt20/nao}{1960}
\setval{case/svpscan/s30l_10_di/kt20/status}{converged}
\setval{case/svpscan/s30l_10_di/kt20/t}{177}
\setval{case/svpscan/s30l_10_di/kt20/tfirst}{17}
\setval{case/svpscan/s30l_10_di/kt20/tfock}{170}
\setval{case/svpscan/s30l_10_di/kt20/th}{0.0}
\setval{case/svpscan/s30l_10_di/kt20/tlast}{6}
\setval{case/svpscan/s30l_10_di/kt20/tnonfock}{7}
\setval{case/svpscan/s30l_10_di/kt30/E}{-4961.5610}
\setval{case/svpscan/s30l_10_di/kt30/N}{13}
\setval{case/svpscan/s30l_10_di/kt30/Nn}{5}
\setval{case/svpscan/s30l_10_di/kt30/Nw}{8}
\setval{case/svpscan/s30l_10_di/kt30/gn}{0.0}
\setval{case/svpscan/s30l_10_di/kt30/gsw}{0.0}
\setval{case/svpscan/s30l_10_di/kt30/nao}{1960}
\setval{case/svpscan/s30l_10_di/kt30/status}{converged}
\setval{case/svpscan/s30l_10_di/kt30/t}{179}
\setval{case/svpscan/s30l_10_di/kt30/tfirst}{17}
\setval{case/svpscan/s30l_10_di/kt30/tfock}{171}
\setval{case/svpscan/s30l_10_di/kt30/th}{0.0}
\setval{case/svpscan/s30l_10_di/kt30/tlast}{6}
\setval{case/svpscan/s30l_10_di/kt30/tnonfock}{8}
\setval{case/svpscan/s30l_10_di/kt40/E}{-4961.5610}
\setval{case/svpscan/s30l_10_di/kt40/N}{13}
\setval{case/svpscan/s30l_10_di/kt40/Nn}{5}
\setval{case/svpscan/s30l_10_di/kt40/Nw}{8}
\setval{case/svpscan/s30l_10_di/kt40/gn}{0.0}
\setval{case/svpscan/s30l_10_di/kt40/gsw}{0.0}
\setval{case/svpscan/s30l_10_di/kt40/nao}{1960}
\setval{case/svpscan/s30l_10_di/kt40/status}{converged}
\setval{case/svpscan/s30l_10_di/kt40/t}{179}
\setval{case/svpscan/s30l_10_di/kt40/tfirst}{17}
\setval{case/svpscan/s30l_10_di/kt40/tfock}{171}
\setval{case/svpscan/s30l_10_di/kt40/th}{0.0}
\setval{case/svpscan/s30l_10_di/kt40/tlast}{6}
\setval{case/svpscan/s30l_10_di/kt40/tnonfock}{8}
\setval{case/svpscan/s30l_10_di/kt8/E}{-4961.5610}
\setval{case/svpscan/s30l_10_di/kt8/N}{13}
\setval{case/svpscan/s30l_10_di/kt8/Nn}{5}
\setval{case/svpscan/s30l_10_di/kt8/Nw}{8}
\setval{case/svpscan/s30l_10_di/kt8/gn}{0.0}
\setval{case/svpscan/s30l_10_di/kt8/gsw}{0.0}
\setval{case/svpscan/s30l_10_di/kt8/nao}{1960}
\setval{case/svpscan/s30l_10_di/kt8/status}{converged}
\setval{case/svpscan/s30l_10_di/kt8/t}{177}
\setval{case/svpscan/s30l_10_di/kt8/tfirst}{17}
\setval{case/svpscan/s30l_10_di/kt8/tfock}{170}
\setval{case/svpscan/s30l_10_di/kt8/th}{0.0}
\setval{case/svpscan/s30l_10_di/kt8/tlast}{6}
\setval{case/svpscan/s30l_10_di/kt8/tnonfock}{7}
\setval{case/svpscan/s30l_10_di/kt80/E}{-4961.5610}
\setval{case/svpscan/s30l_10_di/kt80/N}{13}
\setval{case/svpscan/s30l_10_di/kt80/Nn}{5}
\setval{case/svpscan/s30l_10_di/kt80/Nw}{8}
\setval{case/svpscan/s30l_10_di/kt80/gn}{0.0}
\setval{case/svpscan/s30l_10_di/kt80/gsw}{0.0}
\setval{case/svpscan/s30l_10_di/kt80/nao}{1960}
\setval{case/svpscan/s30l_10_di/kt80/status}{converged}
\setval{case/svpscan/s30l_10_di/kt80/t}{180}
\setval{case/svpscan/s30l_10_di/kt80/tfirst}{17}
\setval{case/svpscan/s30l_10_di/kt80/tfock}{171}
\setval{case/svpscan/s30l_10_di/kt80/th}{0.1}
\setval{case/svpscan/s30l_10_di/kt80/tlast}{6}
\setval{case/svpscan/s30l_10_di/kt80/tnonfock}{9}
\setval{case/svpscan/s30l_11_di/diis/E}{-8175.1822}
\setval{case/svpscan/s30l_11_di/diis/N}{20}
\setval{case/svpscan/s30l_11_di/diis/gn}{0.0}
\setval{case/svpscan/s30l_11_di/diis/nao}{1820}
\setval{case/svpscan/s30l_11_di/diis/status}{converged}
\setval{case/svpscan/s30l_11_di/diis/t}{210}
\setval{case/svpscan/s30l_11_di/diis/tfirst}{16}
\setval{case/svpscan/s30l_11_di/diis/tfock}{209}
\setval{case/svpscan/s30l_11_di/diis/th}{0.1}
\setval{case/svpscan/s30l_11_di/diis/tlast}{5}
\setval{case/svpscan/s30l_11_di/diis/tnonfock}{1}
\setval{case/svpscan/s30l_11_di/kt0/E}{-8175.1822}
\setval{case/svpscan/s30l_11_di/kt0/N}{13}
\setval{case/svpscan/s30l_11_di/kt0/Nn}{5}
\setval{case/svpscan/s30l_11_di/kt0/Nw}{8}
\setval{case/svpscan/s30l_11_di/kt0/gn}{0.0}
\setval{case/svpscan/s30l_11_di/kt0/gsw}{0.0}
\setval{case/svpscan/s30l_11_di/kt0/nao}{1820}
\setval{case/svpscan/s30l_11_di/kt0/status}{converged}
\setval{case/svpscan/s30l_11_di/kt0/t}{171}
\setval{case/svpscan/s30l_11_di/kt0/tfirst}{16}
\setval{case/svpscan/s30l_11_di/kt0/tfock}{159}
\setval{case/svpscan/s30l_11_di/kt0/th}{0.0}
\setval{case/svpscan/s30l_11_di/kt0/tlast}{6}
\setval{case/svpscan/s30l_11_di/kt0/tnonfock}{12}
\setval{case/svpscan/s30l_11_di/kt10/E}{-8175.1822}
\setval{case/svpscan/s30l_11_di/kt10/N}{13}
\setval{case/svpscan/s30l_11_di/kt10/Nn}{5}
\setval{case/svpscan/s30l_11_di/kt10/Nw}{8}
\setval{case/svpscan/s30l_11_di/kt10/gn}{0.0}
\setval{case/svpscan/s30l_11_di/kt10/gsw}{0.0}
\setval{case/svpscan/s30l_11_di/kt10/nao}{1820}
\setval{case/svpscan/s30l_11_di/kt10/status}{converged}
\setval{case/svpscan/s30l_11_di/kt10/t}{165}
\setval{case/svpscan/s30l_11_di/kt10/tfirst}{16}
\setval{case/svpscan/s30l_11_di/kt10/tfock}{159}
\setval{case/svpscan/s30l_11_di/kt10/th}{0.0}
\setval{case/svpscan/s30l_11_di/kt10/tlast}{6}
\setval{case/svpscan/s30l_11_di/kt10/tnonfock}{6}
\setval{case/svpscan/s30l_11_di/kt20/E}{-8175.1822}
\setval{case/svpscan/s30l_11_di/kt20/N}{13}
\setval{case/svpscan/s30l_11_di/kt20/Nn}{5}
\setval{case/svpscan/s30l_11_di/kt20/Nw}{8}
\setval{case/svpscan/s30l_11_di/kt20/gn}{0.0}
\setval{case/svpscan/s30l_11_di/kt20/gsw}{0.0}
\setval{case/svpscan/s30l_11_di/kt20/nao}{1820}
\setval{case/svpscan/s30l_11_di/kt20/status}{converged}
\setval{case/svpscan/s30l_11_di/kt20/t}{166}
\setval{case/svpscan/s30l_11_di/kt20/tfirst}{16}
\setval{case/svpscan/s30l_11_di/kt20/tfock}{159}
\setval{case/svpscan/s30l_11_di/kt20/th}{0.0}
\setval{case/svpscan/s30l_11_di/kt20/tlast}{6}
\setval{case/svpscan/s30l_11_di/kt20/tnonfock}{7}
\setval{case/svpscan/s30l_11_di/kt30/E}{-8175.1822}
\setval{case/svpscan/s30l_11_di/kt30/N}{13}
\setval{case/svpscan/s30l_11_di/kt30/Nn}{5}
\setval{case/svpscan/s30l_11_di/kt30/Nw}{8}
\setval{case/svpscan/s30l_11_di/kt30/gn}{0.0}
\setval{case/svpscan/s30l_11_di/kt30/gsw}{0.0}
\setval{case/svpscan/s30l_11_di/kt30/nao}{1820}
\setval{case/svpscan/s30l_11_di/kt30/status}{converged}
\setval{case/svpscan/s30l_11_di/kt30/t}{166}
\setval{case/svpscan/s30l_11_di/kt30/tfirst}{16}
\setval{case/svpscan/s30l_11_di/kt30/tfock}{159}
\setval{case/svpscan/s30l_11_di/kt30/th}{0.0}
\setval{case/svpscan/s30l_11_di/kt30/tlast}{6}
\setval{case/svpscan/s30l_11_di/kt30/tnonfock}{7}
\setval{case/svpscan/s30l_11_di/kt40/E}{-8175.1822}
\setval{case/svpscan/s30l_11_di/kt40/N}{13}
\setval{case/svpscan/s30l_11_di/kt40/Nn}{5}
\setval{case/svpscan/s30l_11_di/kt40/Nw}{8}
\setval{case/svpscan/s30l_11_di/kt40/gn}{0.0}
\setval{case/svpscan/s30l_11_di/kt40/gsw}{0.0}
\setval{case/svpscan/s30l_11_di/kt40/nao}{1820}
\setval{case/svpscan/s30l_11_di/kt40/status}{converged}
\setval{case/svpscan/s30l_11_di/kt40/t}{166}
\setval{case/svpscan/s30l_11_di/kt40/tfirst}{16}
\setval{case/svpscan/s30l_11_di/kt40/tfock}{159}
\setval{case/svpscan/s30l_11_di/kt40/th}{0.0}
\setval{case/svpscan/s30l_11_di/kt40/tlast}{6}
\setval{case/svpscan/s30l_11_di/kt40/tnonfock}{7}
\setval{case/svpscan/s30l_11_di/kt8/E}{-8175.1822}
\setval{case/svpscan/s30l_11_di/kt8/N}{13}
\setval{case/svpscan/s30l_11_di/kt8/Nn}{5}
\setval{case/svpscan/s30l_11_di/kt8/Nw}{8}
\setval{case/svpscan/s30l_11_di/kt8/gn}{0.0}
\setval{case/svpscan/s30l_11_di/kt8/gsw}{0.0}
\setval{case/svpscan/s30l_11_di/kt8/nao}{1820}
\setval{case/svpscan/s30l_11_di/kt8/status}{converged}
\setval{case/svpscan/s30l_11_di/kt8/t}{165}
\setval{case/svpscan/s30l_11_di/kt8/tfirst}{16}
\setval{case/svpscan/s30l_11_di/kt8/tfock}{159}
\setval{case/svpscan/s30l_11_di/kt8/th}{0.0}
\setval{case/svpscan/s30l_11_di/kt8/tlast}{6}
\setval{case/svpscan/s30l_11_di/kt8/tnonfock}{6}
\setval{case/svpscan/s30l_11_di/kt80/E}{-8175.1822}
\setval{case/svpscan/s30l_11_di/kt80/N}{13}
\setval{case/svpscan/s30l_11_di/kt80/Nn}{5}
\setval{case/svpscan/s30l_11_di/kt80/Nw}{8}
\setval{case/svpscan/s30l_11_di/kt80/gn}{0.0}
\setval{case/svpscan/s30l_11_di/kt80/gsw}{0.0}
\setval{case/svpscan/s30l_11_di/kt80/nao}{1820}
\setval{case/svpscan/s30l_11_di/kt80/status}{converged}
\setval{case/svpscan/s30l_11_di/kt80/t}{168}
\setval{case/svpscan/s30l_11_di/kt80/tfirst}{16}
\setval{case/svpscan/s30l_11_di/kt80/tfock}{160}
\setval{case/svpscan/s30l_11_di/kt80/th}{0.0}
\setval{case/svpscan/s30l_11_di/kt80/tlast}{6}
\setval{case/svpscan/s30l_11_di/kt80/tnonfock}{8}
\setval{case/svpscan/s30l_11_di_vertical_cation/diis/E}{-8174.9338}
\setval{case/svpscan/s30l_11_di_vertical_cation/diis/N}{43}
\setval{case/svpscan/s30l_11_di_vertical_cation/diis/gn}{0.0}
\setval{case/svpscan/s30l_11_di_vertical_cation/diis/nao}{1820}
\setval{case/svpscan/s30l_11_di_vertical_cation/diis/status}{converged}
\setval{case/svpscan/s30l_11_di_vertical_cation/diis/t}{534}
\setval{case/svpscan/s30l_11_di_vertical_cation/diis/tfirst}{19}
\setval{case/svpscan/s30l_11_di_vertical_cation/diis/tfock}{530}
\setval{case/svpscan/s30l_11_di_vertical_cation/diis/th}{0.1}
\setval{case/svpscan/s30l_11_di_vertical_cation/diis/tlast}{7}
\setval{case/svpscan/s30l_11_di_vertical_cation/diis/tnonfock}{4}
\setval{case/svpscan/s30l_11_di_vertical_cation/kt0/E}{-8174.9338}
\setval{case/svpscan/s30l_11_di_vertical_cation/kt0/N}{20}
\setval{case/svpscan/s30l_11_di_vertical_cation/kt0/Nn}{12}
\setval{case/svpscan/s30l_11_di_vertical_cation/kt0/Nw}{8}
\setval{case/svpscan/s30l_11_di_vertical_cation/kt0/gn}{0.0}
\setval{case/svpscan/s30l_11_di_vertical_cation/kt0/gsw}{0.0}
\setval{case/svpscan/s30l_11_di_vertical_cation/kt0/nao}{1820}
\setval{case/svpscan/s30l_11_di_vertical_cation/kt0/status}{converged}
\setval{case/svpscan/s30l_11_di_vertical_cation/kt0/t}{317}
\setval{case/svpscan/s30l_11_di_vertical_cation/kt0/tfirst}{19}
\setval{case/svpscan/s30l_11_di_vertical_cation/kt0/tfock}{282}
\setval{case/svpscan/s30l_11_di_vertical_cation/kt0/th}{0.1}
\setval{case/svpscan/s30l_11_di_vertical_cation/kt0/tlast}{7}
\setval{case/svpscan/s30l_11_di_vertical_cation/kt0/tnonfock}{35}
\setval{case/svpscan/s30l_11_di_vertical_cation/kt10/E}{-8174.9338}
\setval{case/svpscan/s30l_11_di_vertical_cation/kt10/N}{20}
\setval{case/svpscan/s30l_11_di_vertical_cation/kt10/Nn}{12}
\setval{case/svpscan/s30l_11_di_vertical_cation/kt10/Nw}{8}
\setval{case/svpscan/s30l_11_di_vertical_cation/kt10/gn}{0.0}
\setval{case/svpscan/s30l_11_di_vertical_cation/kt10/gsw}{0.0}
\setval{case/svpscan/s30l_11_di_vertical_cation/kt10/nao}{1820}
\setval{case/svpscan/s30l_11_di_vertical_cation/kt10/status}{converged}
\setval{case/svpscan/s30l_11_di_vertical_cation/kt10/t}{308}
\setval{case/svpscan/s30l_11_di_vertical_cation/kt10/tfirst}{19}
\setval{case/svpscan/s30l_11_di_vertical_cation/kt10/tfock}{281}
\setval{case/svpscan/s30l_11_di_vertical_cation/kt10/th}{0.1}
\setval{case/svpscan/s30l_11_di_vertical_cation/kt10/tlast}{7}
\setval{case/svpscan/s30l_11_di_vertical_cation/kt10/tnonfock}{27}
\setval{case/svpscan/s30l_11_di_vertical_cation/kt20/E}{-8174.9338}
\setval{case/svpscan/s30l_11_di_vertical_cation/kt20/N}{20}
\setval{case/svpscan/s30l_11_di_vertical_cation/kt20/Nn}{12}
\setval{case/svpscan/s30l_11_di_vertical_cation/kt20/Nw}{8}
\setval{case/svpscan/s30l_11_di_vertical_cation/kt20/gn}{0.0}
\setval{case/svpscan/s30l_11_di_vertical_cation/kt20/gsw}{0.0}
\setval{case/svpscan/s30l_11_di_vertical_cation/kt20/nao}{1820}
\setval{case/svpscan/s30l_11_di_vertical_cation/kt20/status}{converged}
\setval{case/svpscan/s30l_11_di_vertical_cation/kt20/t}{311}
\setval{case/svpscan/s30l_11_di_vertical_cation/kt20/tfirst}{19}
\setval{case/svpscan/s30l_11_di_vertical_cation/kt20/tfock}{283}
\setval{case/svpscan/s30l_11_di_vertical_cation/kt20/th}{0.1}
\setval{case/svpscan/s30l_11_di_vertical_cation/kt20/tlast}{7}
\setval{case/svpscan/s30l_11_di_vertical_cation/kt20/tnonfock}{29}
\setval{case/svpscan/s30l_11_di_vertical_cation/kt30/E}{-8174.9338}
\setval{case/svpscan/s30l_11_di_vertical_cation/kt30/N}{20}
\setval{case/svpscan/s30l_11_di_vertical_cation/kt30/Nn}{12}
\setval{case/svpscan/s30l_11_di_vertical_cation/kt30/Nw}{8}
\setval{case/svpscan/s30l_11_di_vertical_cation/kt30/gn}{0.0}
\setval{case/svpscan/s30l_11_di_vertical_cation/kt30/gsw}{0.0}
\setval{case/svpscan/s30l_11_di_vertical_cation/kt30/nao}{1820}
\setval{case/svpscan/s30l_11_di_vertical_cation/kt30/status}{converged}
\setval{case/svpscan/s30l_11_di_vertical_cation/kt30/t}{312}
\setval{case/svpscan/s30l_11_di_vertical_cation/kt30/tfirst}{20}
\setval{case/svpscan/s30l_11_di_vertical_cation/kt30/tfock}{283}
\setval{case/svpscan/s30l_11_di_vertical_cation/kt30/th}{0.1}
\setval{case/svpscan/s30l_11_di_vertical_cation/kt30/tlast}{7}
\setval{case/svpscan/s30l_11_di_vertical_cation/kt30/tnonfock}{29}
\setval{case/svpscan/s30l_11_di_vertical_cation/kt40/E}{-8174.9338}
\setval{case/svpscan/s30l_11_di_vertical_cation/kt40/N}{20}
\setval{case/svpscan/s30l_11_di_vertical_cation/kt40/Nn}{12}
\setval{case/svpscan/s30l_11_di_vertical_cation/kt40/Nw}{8}
\setval{case/svpscan/s30l_11_di_vertical_cation/kt40/gn}{0.0}
\setval{case/svpscan/s30l_11_di_vertical_cation/kt40/gsw}{0.0}
\setval{case/svpscan/s30l_11_di_vertical_cation/kt40/nao}{1820}
\setval{case/svpscan/s30l_11_di_vertical_cation/kt40/status}{converged}
\setval{case/svpscan/s30l_11_di_vertical_cation/kt40/t}{315}
\setval{case/svpscan/s30l_11_di_vertical_cation/kt40/tfirst}{20}
\setval{case/svpscan/s30l_11_di_vertical_cation/kt40/tfock}{284}
\setval{case/svpscan/s30l_11_di_vertical_cation/kt40/th}{0.1}
\setval{case/svpscan/s30l_11_di_vertical_cation/kt40/tlast}{7}
\setval{case/svpscan/s30l_11_di_vertical_cation/kt40/tnonfock}{31}
\setval{case/svpscan/s30l_11_di_vertical_cation/kt8/E}{-8174.9338}
\setval{case/svpscan/s30l_11_di_vertical_cation/kt8/N}{20}
\setval{case/svpscan/s30l_11_di_vertical_cation/kt8/Nn}{12}
\setval{case/svpscan/s30l_11_di_vertical_cation/kt8/Nw}{8}
\setval{case/svpscan/s30l_11_di_vertical_cation/kt8/gn}{0.0}
\setval{case/svpscan/s30l_11_di_vertical_cation/kt8/gsw}{0.0}
\setval{case/svpscan/s30l_11_di_vertical_cation/kt8/nao}{1820}
\setval{case/svpscan/s30l_11_di_vertical_cation/kt8/status}{converged}
\setval{case/svpscan/s30l_11_di_vertical_cation/kt8/t}{308}
\setval{case/svpscan/s30l_11_di_vertical_cation/kt8/tfirst}{19}
\setval{case/svpscan/s30l_11_di_vertical_cation/kt8/tfock}{282}
\setval{case/svpscan/s30l_11_di_vertical_cation/kt8/th}{0.1}
\setval{case/svpscan/s30l_11_di_vertical_cation/kt8/tlast}{7}
\setval{case/svpscan/s30l_11_di_vertical_cation/kt8/tnonfock}{26}
\setval{case/svpscan/s30l_11_di_vertical_cation/kt80/E}{-8174.9338}
\setval{case/svpscan/s30l_11_di_vertical_cation/kt80/N}{20}
\setval{case/svpscan/s30l_11_di_vertical_cation/kt80/Nn}{12}
\setval{case/svpscan/s30l_11_di_vertical_cation/kt80/Nw}{8}
\setval{case/svpscan/s30l_11_di_vertical_cation/kt80/gn}{0.0}
\setval{case/svpscan/s30l_11_di_vertical_cation/kt80/gsw}{0.0}
\setval{case/svpscan/s30l_11_di_vertical_cation/kt80/nao}{1820}
\setval{case/svpscan/s30l_11_di_vertical_cation/kt80/status}{converged}
\setval{case/svpscan/s30l_11_di_vertical_cation/kt80/t}{317}
\setval{case/svpscan/s30l_11_di_vertical_cation/kt80/tfirst}{19}
\setval{case/svpscan/s30l_11_di_vertical_cation/kt80/tfock}{282}
\setval{case/svpscan/s30l_11_di_vertical_cation/kt80/th}{0.1}
\setval{case/svpscan/s30l_11_di_vertical_cation/kt80/tlast}{7}
\setval{case/svpscan/s30l_11_di_vertical_cation/kt80/tnonfock}{35}
\setval{case/svpscan/s30l_12_di/diis/E}{-8555.6270}
\setval{case/svpscan/s30l_12_di/diis/N}{22}
\setval{case/svpscan/s30l_12_di/diis/gn}{0.0}
\setval{case/svpscan/s30l_12_di/diis/nao}{1960}
\setval{case/svpscan/s30l_12_di/diis/status}{converged}
\setval{case/svpscan/s30l_12_di/diis/t}{266}
\setval{case/svpscan/s30l_12_di/diis/tfirst}{18}
\setval{case/svpscan/s30l_12_di/diis/tfock}{264}
\setval{case/svpscan/s30l_12_di/diis/th}{0.1}
\setval{case/svpscan/s30l_12_di/diis/tlast}{6}
\setval{case/svpscan/s30l_12_di/diis/tnonfock}{2}
\setval{case/svpscan/s30l_12_di/kt0/E}{-8555.6270}
\setval{case/svpscan/s30l_12_di/kt0/N}{13}
\setval{case/svpscan/s30l_12_di/kt0/Nn}{5}
\setval{case/svpscan/s30l_12_di/kt0/Nw}{8}
\setval{case/svpscan/s30l_12_di/kt0/gn}{0.0}
\setval{case/svpscan/s30l_12_di/kt0/gsw}{0.0}
\setval{case/svpscan/s30l_12_di/kt0/nao}{1960}
\setval{case/svpscan/s30l_12_di/kt0/status}{converged}
\setval{case/svpscan/s30l_12_di/kt0/t}{202}
\setval{case/svpscan/s30l_12_di/kt0/tfirst}{18}
\setval{case/svpscan/s30l_12_di/kt0/tfock}{188}
\setval{case/svpscan/s30l_12_di/kt0/th}{0.1}
\setval{case/svpscan/s30l_12_di/kt0/tlast}{7}
\setval{case/svpscan/s30l_12_di/kt0/tnonfock}{14}
\setval{case/svpscan/s30l_12_di/kt10/E}{-8555.6270}
\setval{case/svpscan/s30l_12_di/kt10/N}{13}
\setval{case/svpscan/s30l_12_di/kt10/Nn}{5}
\setval{case/svpscan/s30l_12_di/kt10/Nw}{8}
\setval{case/svpscan/s30l_12_di/kt10/gn}{0.0}
\setval{case/svpscan/s30l_12_di/kt10/gsw}{0.0}
\setval{case/svpscan/s30l_12_di/kt10/nao}{1960}
\setval{case/svpscan/s30l_12_di/kt10/status}{converged}
\setval{case/svpscan/s30l_12_di/kt10/t}{194}
\setval{case/svpscan/s30l_12_di/kt10/tfirst}{18}
\setval{case/svpscan/s30l_12_di/kt10/tfock}{186}
\setval{case/svpscan/s30l_12_di/kt10/th}{0.1}
\setval{case/svpscan/s30l_12_di/kt10/tlast}{6}
\setval{case/svpscan/s30l_12_di/kt10/tnonfock}{8}
\setval{case/svpscan/s30l_12_di/kt20/E}{-8555.6270}
\setval{case/svpscan/s30l_12_di/kt20/N}{13}
\setval{case/svpscan/s30l_12_di/kt20/Nn}{5}
\setval{case/svpscan/s30l_12_di/kt20/Nw}{8}
\setval{case/svpscan/s30l_12_di/kt20/gn}{0.0}
\setval{case/svpscan/s30l_12_di/kt20/gsw}{0.0}
\setval{case/svpscan/s30l_12_di/kt20/nao}{1960}
\setval{case/svpscan/s30l_12_di/kt20/status}{converged}
\setval{case/svpscan/s30l_12_di/kt20/t}{194}
\setval{case/svpscan/s30l_12_di/kt20/tfirst}{18}
\setval{case/svpscan/s30l_12_di/kt20/tfock}{187}
\setval{case/svpscan/s30l_12_di/kt20/th}{0.1}
\setval{case/svpscan/s30l_12_di/kt20/tlast}{7}
\setval{case/svpscan/s30l_12_di/kt20/tnonfock}{7}
\setval{case/svpscan/s30l_12_di/kt30/E}{-8555.6270}
\setval{case/svpscan/s30l_12_di/kt30/N}{13}
\setval{case/svpscan/s30l_12_di/kt30/Nn}{5}
\setval{case/svpscan/s30l_12_di/kt30/Nw}{8}
\setval{case/svpscan/s30l_12_di/kt30/gn}{0.0}
\setval{case/svpscan/s30l_12_di/kt30/gsw}{0.0}
\setval{case/svpscan/s30l_12_di/kt30/nao}{1960}
\setval{case/svpscan/s30l_12_di/kt30/status}{converged}
\setval{case/svpscan/s30l_12_di/kt30/t}{196}
\setval{case/svpscan/s30l_12_di/kt30/tfirst}{18}
\setval{case/svpscan/s30l_12_di/kt30/tfock}{188}
\setval{case/svpscan/s30l_12_di/kt30/th}{0.1}
\setval{case/svpscan/s30l_12_di/kt30/tlast}{7}
\setval{case/svpscan/s30l_12_di/kt30/tnonfock}{8}
\setval{case/svpscan/s30l_12_di/kt40/E}{-8555.6270}
\setval{case/svpscan/s30l_12_di/kt40/N}{13}
\setval{case/svpscan/s30l_12_di/kt40/Nn}{5}
\setval{case/svpscan/s30l_12_di/kt40/Nw}{8}
\setval{case/svpscan/s30l_12_di/kt40/gn}{0.0}
\setval{case/svpscan/s30l_12_di/kt40/gsw}{0.0}
\setval{case/svpscan/s30l_12_di/kt40/nao}{1960}
\setval{case/svpscan/s30l_12_di/kt40/status}{converged}
\setval{case/svpscan/s30l_12_di/kt40/t}{196}
\setval{case/svpscan/s30l_12_di/kt40/tfirst}{18}
\setval{case/svpscan/s30l_12_di/kt40/tfock}{188}
\setval{case/svpscan/s30l_12_di/kt40/th}{0.1}
\setval{case/svpscan/s30l_12_di/kt40/tlast}{7}
\setval{case/svpscan/s30l_12_di/kt40/tnonfock}{8}
\setval{case/svpscan/s30l_12_di/kt8/E}{-8555.6270}
\setval{case/svpscan/s30l_12_di/kt8/N}{13}
\setval{case/svpscan/s30l_12_di/kt8/Nn}{5}
\setval{case/svpscan/s30l_12_di/kt8/Nw}{8}
\setval{case/svpscan/s30l_12_di/kt8/gn}{0.0}
\setval{case/svpscan/s30l_12_di/kt8/gsw}{0.0}
\setval{case/svpscan/s30l_12_di/kt8/nao}{1960}
\setval{case/svpscan/s30l_12_di/kt8/status}{converged}
\setval{case/svpscan/s30l_12_di/kt8/t}{194}
\setval{case/svpscan/s30l_12_di/kt8/tfirst}{18}
\setval{case/svpscan/s30l_12_di/kt8/tfock}{187}
\setval{case/svpscan/s30l_12_di/kt8/th}{0.1}
\setval{case/svpscan/s30l_12_di/kt8/tlast}{7}
\setval{case/svpscan/s30l_12_di/kt8/tnonfock}{7}
\setval{case/svpscan/s30l_12_di/kt80/E}{-8555.6270}
\setval{case/svpscan/s30l_12_di/kt80/N}{13}
\setval{case/svpscan/s30l_12_di/kt80/Nn}{5}
\setval{case/svpscan/s30l_12_di/kt80/Nw}{8}
\setval{case/svpscan/s30l_12_di/kt80/gn}{0.0}
\setval{case/svpscan/s30l_12_di/kt80/gsw}{0.0}
\setval{case/svpscan/s30l_12_di/kt80/nao}{1960}
\setval{case/svpscan/s30l_12_di/kt80/status}{converged}
\setval{case/svpscan/s30l_12_di/kt80/t}{197}
\setval{case/svpscan/s30l_12_di/kt80/tfirst}{18}
\setval{case/svpscan/s30l_12_di/kt80/tfock}{188}
\setval{case/svpscan/s30l_12_di/kt80/th}{0.1}
\setval{case/svpscan/s30l_12_di/kt80/tlast}{7}
\setval{case/svpscan/s30l_12_di/kt80/tnonfock}{9}
\setval{case/svpscan/s30l_25_di/diis/E}{-3220.2997}
\setval{case/svpscan/s30l_25_di/diis/N}{18}
\setval{case/svpscan/s30l_25_di/diis/gn}{0.0}
\setval{case/svpscan/s30l_25_di/diis/nao}{1448}
\setval{case/svpscan/s30l_25_di/diis/status}{converged}
\setval{case/svpscan/s30l_25_di/diis/t}{66}
\setval{case/svpscan/s30l_25_di/diis/tfirst}{5}
\setval{case/svpscan/s30l_25_di/diis/tfock}{65}
\setval{case/svpscan/s30l_25_di/diis/th}{0.0}
\setval{case/svpscan/s30l_25_di/diis/tlast}{3}
\setval{case/svpscan/s30l_25_di/diis/tnonfock}{1}
\setval{case/svpscan/s30l_25_di/kt0/E}{-3220.2997}
\setval{case/svpscan/s30l_25_di/kt0/N}{14}
\setval{case/svpscan/s30l_25_di/kt0/Nn}{7}
\setval{case/svpscan/s30l_25_di/kt0/Nw}{7}
\setval{case/svpscan/s30l_25_di/kt0/gn}{0.0}
\setval{case/svpscan/s30l_25_di/kt0/gsw}{0.0}
\setval{case/svpscan/s30l_25_di/kt0/nao}{1448}
\setval{case/svpscan/s30l_25_di/kt0/status}{converged}
\setval{case/svpscan/s30l_25_di/kt0/t}{64}
\setval{case/svpscan/s30l_25_di/kt0/tfirst}{5}
\setval{case/svpscan/s30l_25_di/kt0/tfock}{54}
\setval{case/svpscan/s30l_25_di/kt0/th}{0.0}
\setval{case/svpscan/s30l_25_di/kt0/tlast}{2}
\setval{case/svpscan/s30l_25_di/kt0/tnonfock}{10}
\setval{case/svpscan/s30l_25_di/kt10/E}{-3220.2997}
\setval{case/svpscan/s30l_25_di/kt10/N}{13}
\setval{case/svpscan/s30l_25_di/kt10/Nn}{6}
\setval{case/svpscan/s30l_25_di/kt10/Nw}{7}
\setval{case/svpscan/s30l_25_di/kt10/gn}{0.0}
\setval{case/svpscan/s30l_25_di/kt10/gsw}{0.0}
\setval{case/svpscan/s30l_25_di/kt10/nao}{1448}
\setval{case/svpscan/s30l_25_di/kt10/status}{converged}
\setval{case/svpscan/s30l_25_di/kt10/t}{56}
\setval{case/svpscan/s30l_25_di/kt10/tfirst}{5}
\setval{case/svpscan/s30l_25_di/kt10/tfock}{51}
\setval{case/svpscan/s30l_25_di/kt10/th}{0.0}
\setval{case/svpscan/s30l_25_di/kt10/tlast}{2}
\setval{case/svpscan/s30l_25_di/kt10/tnonfock}{5}
\setval{case/svpscan/s30l_25_di/kt20/E}{-3220.2997}
\setval{case/svpscan/s30l_25_di/kt20/N}{13}
\setval{case/svpscan/s30l_25_di/kt20/Nn}{6}
\setval{case/svpscan/s30l_25_di/kt20/Nw}{7}
\setval{case/svpscan/s30l_25_di/kt20/gn}{0.0}
\setval{case/svpscan/s30l_25_di/kt20/gsw}{0.0}
\setval{case/svpscan/s30l_25_di/kt20/nao}{1448}
\setval{case/svpscan/s30l_25_di/kt20/status}{converged}
\setval{case/svpscan/s30l_25_di/kt20/t}{56}
\setval{case/svpscan/s30l_25_di/kt20/tfirst}{5}
\setval{case/svpscan/s30l_25_di/kt20/tfock}{51}
\setval{case/svpscan/s30l_25_di/kt20/th}{0.0}
\setval{case/svpscan/s30l_25_di/kt20/tlast}{2}
\setval{case/svpscan/s30l_25_di/kt20/tnonfock}{5}
\setval{case/svpscan/s30l_25_di/kt30/E}{-3220.2997}
\setval{case/svpscan/s30l_25_di/kt30/N}{14}
\setval{case/svpscan/s30l_25_di/kt30/Nn}{7}
\setval{case/svpscan/s30l_25_di/kt30/Nw}{7}
\setval{case/svpscan/s30l_25_di/kt30/gn}{0.0}
\setval{case/svpscan/s30l_25_di/kt30/gsw}{0.0}
\setval{case/svpscan/s30l_25_di/kt30/nao}{1448}
\setval{case/svpscan/s30l_25_di/kt30/status}{converged}
\setval{case/svpscan/s30l_25_di/kt30/t}{60}
\setval{case/svpscan/s30l_25_di/kt30/tfirst}{5}
\setval{case/svpscan/s30l_25_di/kt30/tfock}{53}
\setval{case/svpscan/s30l_25_di/kt30/th}{0.0}
\setval{case/svpscan/s30l_25_di/kt30/tlast}{2}
\setval{case/svpscan/s30l_25_di/kt30/tnonfock}{7}
\setval{case/svpscan/s30l_25_di/kt40/E}{-3220.2997}
\setval{case/svpscan/s30l_25_di/kt40/N}{14}
\setval{case/svpscan/s30l_25_di/kt40/Nn}{7}
\setval{case/svpscan/s30l_25_di/kt40/Nw}{7}
\setval{case/svpscan/s30l_25_di/kt40/gn}{0.0}
\setval{case/svpscan/s30l_25_di/kt40/gsw}{0.0}
\setval{case/svpscan/s30l_25_di/kt40/nao}{1448}
\setval{case/svpscan/s30l_25_di/kt40/status}{converged}
\setval{case/svpscan/s30l_25_di/kt40/t}{60}
\setval{case/svpscan/s30l_25_di/kt40/tfirst}{5}
\setval{case/svpscan/s30l_25_di/kt40/tfock}{53}
\setval{case/svpscan/s30l_25_di/kt40/th}{0.0}
\setval{case/svpscan/s30l_25_di/kt40/tlast}{2}
\setval{case/svpscan/s30l_25_di/kt40/tnonfock}{7}
\setval{case/svpscan/s30l_25_di/kt8/E}{-3220.2997}
\setval{case/svpscan/s30l_25_di/kt8/N}{13}
\setval{case/svpscan/s30l_25_di/kt8/Nn}{6}
\setval{case/svpscan/s30l_25_di/kt8/Nw}{7}
\setval{case/svpscan/s30l_25_di/kt8/gn}{0.0}
\setval{case/svpscan/s30l_25_di/kt8/gsw}{0.0}
\setval{case/svpscan/s30l_25_di/kt8/nao}{1448}
\setval{case/svpscan/s30l_25_di/kt8/status}{converged}
\setval{case/svpscan/s30l_25_di/kt8/t}{56}
\setval{case/svpscan/s30l_25_di/kt8/tfirst}{5}
\setval{case/svpscan/s30l_25_di/kt8/tfock}{51}
\setval{case/svpscan/s30l_25_di/kt8/th}{0.0}
\setval{case/svpscan/s30l_25_di/kt8/tlast}{2}
\setval{case/svpscan/s30l_25_di/kt8/tnonfock}{5}
\setval{case/svpscan/s30l_25_di/kt80/E}{-3220.2997}
\setval{case/svpscan/s30l_25_di/kt80/N}{14}
\setval{case/svpscan/s30l_25_di/kt80/Nn}{7}
\setval{case/svpscan/s30l_25_di/kt80/Nw}{7}
\setval{case/svpscan/s30l_25_di/kt80/gn}{0.0}
\setval{case/svpscan/s30l_25_di/kt80/gsw}{0.0}
\setval{case/svpscan/s30l_25_di/kt80/nao}{1448}
\setval{case/svpscan/s30l_25_di/kt80/status}{converged}
\setval{case/svpscan/s30l_25_di/kt80/t}{60}
\setval{case/svpscan/s30l_25_di/kt80/tfirst}{5}
\setval{case/svpscan/s30l_25_di/kt80/tfock}{54}
\setval{case/svpscan/s30l_25_di/kt80/th}{0.0}
\setval{case/svpscan/s30l_25_di/kt80/tlast}{2}
\setval{case/svpscan/s30l_25_di/kt80/tnonfock}{6}
\setval{case/svpscan/user_identified6/diis/E}{-3753.4785}
\setval{case/svpscan/user_identified6/diis/N}{19}
\setval{case/svpscan/user_identified6/diis/gn}{0.0}
\setval{case/svpscan/user_identified6/diis/nao}{1723}
\setval{case/svpscan/user_identified6/diis/status}{converged}
\setval{case/svpscan/user_identified6/diis/t}{96}
\setval{case/svpscan/user_identified6/diis/tfirst}{7}
\setval{case/svpscan/user_identified6/diis/tfock}{95}
\setval{case/svpscan/user_identified6/diis/th}{0.0}
\setval{case/svpscan/user_identified6/diis/tlast}{3}
\setval{case/svpscan/user_identified6/diis/tnonfock}{1}
\setval{case/svpscan/user_identified6/kt0/E}{-3753.4785}
\setval{case/svpscan/user_identified6/kt0/N}{13}
\setval{case/svpscan/user_identified6/kt0/Nn}{6}
\setval{case/svpscan/user_identified6/kt0/Nw}{7}
\setval{case/svpscan/user_identified6/kt0/gn}{0.0}
\setval{case/svpscan/user_identified6/kt0/gsw}{0.0}
\setval{case/svpscan/user_identified6/kt0/nao}{1723}
\setval{case/svpscan/user_identified6/kt0/status}{converged}
\setval{case/svpscan/user_identified6/kt0/t}{86}
\setval{case/svpscan/user_identified6/kt0/tfirst}{7}
\setval{case/svpscan/user_identified6/kt0/tfock}{73}
\setval{case/svpscan/user_identified6/kt0/th}{0.0}
\setval{case/svpscan/user_identified6/kt0/tlast}{3}
\setval{case/svpscan/user_identified6/kt0/tnonfock}{12}
\setval{case/svpscan/user_identified6/kt10/E}{-3753.4785}
\setval{case/svpscan/user_identified6/kt10/N}{12}
\setval{case/svpscan/user_identified6/kt10/Nn}{5}
\setval{case/svpscan/user_identified6/kt10/Nw}{7}
\setval{case/svpscan/user_identified6/kt10/gn}{0.0}
\setval{case/svpscan/user_identified6/kt10/gsw}{0.0}
\setval{case/svpscan/user_identified6/kt10/nao}{1723}
\setval{case/svpscan/user_identified6/kt10/status}{converged}
\setval{case/svpscan/user_identified6/kt10/t}{76}
\setval{case/svpscan/user_identified6/kt10/tfirst}{7}
\setval{case/svpscan/user_identified6/kt10/tfock}{71}
\setval{case/svpscan/user_identified6/kt10/th}{0.0}
\setval{case/svpscan/user_identified6/kt10/tlast}{3}
\setval{case/svpscan/user_identified6/kt10/tnonfock}{6}
\setval{case/svpscan/user_identified6/kt20/E}{-3753.4785}
\setval{case/svpscan/user_identified6/kt20/N}{12}
\setval{case/svpscan/user_identified6/kt20/Nn}{5}
\setval{case/svpscan/user_identified6/kt20/Nw}{7}
\setval{case/svpscan/user_identified6/kt20/gn}{0.0}
\setval{case/svpscan/user_identified6/kt20/gsw}{0.0}
\setval{case/svpscan/user_identified6/kt20/nao}{1723}
\setval{case/svpscan/user_identified6/kt20/status}{converged}
\setval{case/svpscan/user_identified6/kt20/t}{76}
\setval{case/svpscan/user_identified6/kt20/tfirst}{7}
\setval{case/svpscan/user_identified6/kt20/tfock}{70}
\setval{case/svpscan/user_identified6/kt20/th}{0.0}
\setval{case/svpscan/user_identified6/kt20/tlast}{3}
\setval{case/svpscan/user_identified6/kt20/tnonfock}{6}
\setval{case/svpscan/user_identified6/kt30/E}{-3753.4785}
\setval{case/svpscan/user_identified6/kt30/N}{13}
\setval{case/svpscan/user_identified6/kt30/Nn}{6}
\setval{case/svpscan/user_identified6/kt30/Nw}{7}
\setval{case/svpscan/user_identified6/kt30/gn}{0.0}
\setval{case/svpscan/user_identified6/kt30/gsw}{0.0}
\setval{case/svpscan/user_identified6/kt30/nao}{1723}
\setval{case/svpscan/user_identified6/kt30/status}{converged}
\setval{case/svpscan/user_identified6/kt30/t}{81}
\setval{case/svpscan/user_identified6/kt30/tfirst}{8}
\setval{case/svpscan/user_identified6/kt30/tfock}{73}
\setval{case/svpscan/user_identified6/kt30/th}{0.0}
\setval{case/svpscan/user_identified6/kt30/tlast}{3}
\setval{case/svpscan/user_identified6/kt30/tnonfock}{8}
\setval{case/svpscan/user_identified6/kt40/E}{-3753.4785}
\setval{case/svpscan/user_identified6/kt40/N}{13}
\setval{case/svpscan/user_identified6/kt40/Nn}{6}
\setval{case/svpscan/user_identified6/kt40/Nw}{7}
\setval{case/svpscan/user_identified6/kt40/gn}{0.0}
\setval{case/svpscan/user_identified6/kt40/gsw}{0.0}
\setval{case/svpscan/user_identified6/kt40/nao}{1723}
\setval{case/svpscan/user_identified6/kt40/status}{converged}
\setval{case/svpscan/user_identified6/kt40/t}{81}
\setval{case/svpscan/user_identified6/kt40/tfirst}{7}
\setval{case/svpscan/user_identified6/kt40/tfock}{74}
\setval{case/svpscan/user_identified6/kt40/th}{0.0}
\setval{case/svpscan/user_identified6/kt40/tlast}{3}
\setval{case/svpscan/user_identified6/kt40/tnonfock}{8}
\setval{case/svpscan/user_identified6/kt8/E}{-3753.4785}
\setval{case/svpscan/user_identified6/kt8/N}{12}
\setval{case/svpscan/user_identified6/kt8/Nn}{5}
\setval{case/svpscan/user_identified6/kt8/Nw}{7}
\setval{case/svpscan/user_identified6/kt8/gn}{0.0}
\setval{case/svpscan/user_identified6/kt8/gsw}{0.0}
\setval{case/svpscan/user_identified6/kt8/nao}{1723}
\setval{case/svpscan/user_identified6/kt8/status}{converged}
\setval{case/svpscan/user_identified6/kt8/t}{76}
\setval{case/svpscan/user_identified6/kt8/tfirst}{8}
\setval{case/svpscan/user_identified6/kt8/tfock}{70}
\setval{case/svpscan/user_identified6/kt8/th}{0.0}
\setval{case/svpscan/user_identified6/kt8/tlast}{3}
\setval{case/svpscan/user_identified6/kt8/tnonfock}{5}
\setval{case/svpscan/user_identified6/kt80/E}{-3753.4785}
\setval{case/svpscan/user_identified6/kt80/N}{13}
\setval{case/svpscan/user_identified6/kt80/Nn}{6}
\setval{case/svpscan/user_identified6/kt80/Nw}{7}
\setval{case/svpscan/user_identified6/kt80/gn}{0.0}
\setval{case/svpscan/user_identified6/kt80/gsw}{0.0}
\setval{case/svpscan/user_identified6/kt80/nao}{1723}
\setval{case/svpscan/user_identified6/kt80/status}{converged}
\setval{case/svpscan/user_identified6/kt80/t}{81}
\setval{case/svpscan/user_identified6/kt80/tfirst}{7}
\setval{case/svpscan/user_identified6/kt80/tfock}{73}
\setval{case/svpscan/user_identified6/kt80/th}{0.0}
\setval{case/svpscan/user_identified6/kt80/tlast}{3}
\setval{case/svpscan/user_identified6/kt80/tnonfock}{8}
\setval{case/tzvp/cod_1101151_mn12_hs/diis/E}{-18465.9127}
\setval{case/tzvp/cod_1101151_mn12_hs/diis/N}{90}
\setval{case/tzvp/cod_1101151_mn12_hs/diis/gn}{0.0}
\setval{case/tzvp/cod_1101151_mn12_hs/diis/nao}{3562}
\setval{case/tzvp/cod_1101151_mn12_hs/diis/status}{converged}
\setval{case/tzvp/cod_1101151_mn12_hs/diis/t}{21898}
\setval{case/tzvp/cod_1101151_mn12_hs/diis/tfirst}{247}
\setval{case/tzvp/cod_1101151_mn12_hs/diis/tfock}{21853}
\setval{case/tzvp/cod_1101151_mn12_hs/diis/th}{6.1}
\setval{case/tzvp/cod_1101151_mn12_hs/diis/tlast}{67}
\setval{case/tzvp/cod_1101151_mn12_hs/diis/tnonfock}{45}
\setval{case/tzvp/cod_1101151_mn12_hs/kt40/E}{-18465.9127}
\setval{case/tzvp/cod_1101151_mn12_hs/kt40/N}{72}
\setval{case/tzvp/cod_1101151_mn12_hs/kt40/Nn}{13}
\setval{case/tzvp/cod_1101151_mn12_hs/kt40/Nw}{59}
\setval{case/tzvp/cod_1101151_mn12_hs/kt40/gn}{0.0}
\setval{case/tzvp/cod_1101151_mn12_hs/kt40/gsw}{0.0}
\setval{case/tzvp/cod_1101151_mn12_hs/kt40/nao}{3562}
\setval{case/tzvp/cod_1101151_mn12_hs/kt40/status}{converged}
\setval{case/tzvp/cod_1101151_mn12_hs/kt40/t}{18529}
\setval{case/tzvp/cod_1101151_mn12_hs/kt40/tfirst}{250}
\setval{case/tzvp/cod_1101151_mn12_hs/kt40/tfock}{18343}
\setval{case/tzvp/cod_1101151_mn12_hs/kt40/th}{5.1}
\setval{case/tzvp/cod_1101151_mn12_hs/kt40/tlast}{64}
\setval{case/tzvp/cod_1101151_mn12_hs/kt40/tnonfock}{186}
\setval{case/tzvp/cod_1514468_co4_mixedvalent/diis/N}{401}
\setval{case/tzvp/cod_1514468_co4_mixedvalent/diis/gn}{145.1}
\setval{case/tzvp/cod_1514468_co4_mixedvalent/diis/nao}{4248}
\setval{case/tzvp/cod_1514468_co4_mixedvalent/diis/status}{not converged}
\setval{case/tzvp/cod_1514468_co4_mixedvalent/diis/t}{194505}
\setval{case/tzvp/cod_1514468_co4_mixedvalent/diis/tfirst}{345}
\setval{case/tzvp/cod_1514468_co4_mixedvalent/diis/tfock}{194221}
\setval{case/tzvp/cod_1514468_co4_mixedvalent/diis/th}{54.0}
\setval{case/tzvp/cod_1514468_co4_mixedvalent/diis/tlast}{486}
\setval{case/tzvp/cod_1514468_co4_mixedvalent/diis/tnonfock}{284}
\setval{case/tzvp/cod_1514468_co4_mixedvalent/kt40/N}{801}
\setval{case/tzvp/cod_1514468_co4_mixedvalent/kt40/Nn}{400}
\setval{case/tzvp/cod_1514468_co4_mixedvalent/kt40/Nw}{401}
\setval{case/tzvp/cod_1514468_co4_mixedvalent/kt40/gn}{121.2}
\setval{case/tzvp/cod_1514468_co4_mixedvalent/kt40/gsw}{149.6}
\setval{case/tzvp/cod_1514468_co4_mixedvalent/kt40/nao}{4248}
\setval{case/tzvp/cod_1514468_co4_mixedvalent/kt40/status}{not converged}
\setval{case/tzvp/cod_1514468_co4_mixedvalent/kt40/t}{389983}
\setval{case/tzvp/cod_1514468_co4_mixedvalent/kt40/tfirst}{346}
\setval{case/tzvp/cod_1514468_co4_mixedvalent/kt40/tfock}{378145}
\setval{case/tzvp/cod_1514468_co4_mixedvalent/kt40/th}{108.3}
\setval{case/tzvp/cod_1514468_co4_mixedvalent/kt40/tlast}{456}
\setval{case/tzvp/cod_1514468_co4_mixedvalent/kt40/tnonfock}{11838}
\setval{case/tzvp/cod_1548878_fe2_sco_hs/diis/E}{-5131.8253}
\setval{case/tzvp/cod_1548878_fe2_sco_hs/diis/N}{389}
\setval{case/tzvp/cod_1548878_fe2_sco_hs/diis/gn}{0.0}
\setval{case/tzvp/cod_1548878_fe2_sco_hs/diis/nao}{2629}
\setval{case/tzvp/cod_1548878_fe2_sco_hs/diis/status}{converged}
\setval{case/tzvp/cod_1548878_fe2_sco_hs/diis/t}{18235}
\setval{case/tzvp/cod_1548878_fe2_sco_hs/diis/tfirst}{75}
\setval{case/tzvp/cod_1548878_fe2_sco_hs/diis/tfock}{18147}
\setval{case/tzvp/cod_1548878_fe2_sco_hs/diis/th}{5.1}
\setval{case/tzvp/cod_1548878_fe2_sco_hs/diis/tlast}{36}
\setval{case/tzvp/cod_1548878_fe2_sco_hs/diis/tnonfock}{89}
\setval{case/tzvp/cod_1548878_fe2_sco_hs/kt40/E}{-5131.7231}
\setval{case/tzvp/cod_1548878_fe2_sco_hs/kt40/N}{193}
\setval{case/tzvp/cod_1548878_fe2_sco_hs/kt40/Nn}{72}
\setval{case/tzvp/cod_1548878_fe2_sco_hs/kt40/Nw}{121}
\setval{case/tzvp/cod_1548878_fe2_sco_hs/kt40/gn}{0.0}
\setval{case/tzvp/cod_1548878_fe2_sco_hs/kt40/gsw}{0.0}
\setval{case/tzvp/cod_1548878_fe2_sco_hs/kt40/nao}{2629}
\setval{case/tzvp/cod_1548878_fe2_sco_hs/kt40/status}{converged}
\setval{case/tzvp/cod_1548878_fe2_sco_hs/kt40/t}{14652}
\setval{case/tzvp/cod_1548878_fe2_sco_hs/kt40/tfirst}{76}
\setval{case/tzvp/cod_1548878_fe2_sco_hs/kt40/tfock}{14379}
\setval{case/tzvp/cod_1548878_fe2_sco_hs/kt40/th}{4.1}
\setval{case/tzvp/cod_1548878_fe2_sco_hs/kt40/tlast}{41}
\setval{case/tzvp/cod_1548878_fe2_sco_hs/kt40/tnonfock}{273}
\setval{case/tzvp/cod_2004097_feofe_porph_hs/diis/E}{-6651.8580}
\setval{case/tzvp/cod_2004097_feofe_porph_hs/diis/N}{78}
\setval{case/tzvp/cod_2004097_feofe_porph_hs/diis/gn}{0.0}
\setval{case/tzvp/cod_2004097_feofe_porph_hs/diis/nao}{3477}
\setval{case/tzvp/cod_2004097_feofe_porph_hs/diis/status}{converged}
\setval{case/tzvp/cod_2004097_feofe_porph_hs/diis/t}{13843}
\setval{case/tzvp/cod_2004097_feofe_porph_hs/diis/tfirst}{211}
\setval{case/tzvp/cod_2004097_feofe_porph_hs/diis/tfock}{13812}
\setval{case/tzvp/cod_2004097_feofe_porph_hs/diis/th}{3.8}
\setval{case/tzvp/cod_2004097_feofe_porph_hs/diis/tlast}{60}
\setval{case/tzvp/cod_2004097_feofe_porph_hs/diis/tnonfock}{31}
\setval{case/tzvp/cod_2004097_feofe_porph_hs/kt40/E}{-6651.8580}
\setval{case/tzvp/cod_2004097_feofe_porph_hs/kt40/N}{59}
\setval{case/tzvp/cod_2004097_feofe_porph_hs/kt40/Nn}{12}
\setval{case/tzvp/cod_2004097_feofe_porph_hs/kt40/Nw}{47}
\setval{case/tzvp/cod_2004097_feofe_porph_hs/kt40/gn}{0.0}
\setval{case/tzvp/cod_2004097_feofe_porph_hs/kt40/gsw}{0.0}
\setval{case/tzvp/cod_2004097_feofe_porph_hs/kt40/nao}{3477}
\setval{case/tzvp/cod_2004097_feofe_porph_hs/kt40/status}{converged}
\setval{case/tzvp/cod_2004097_feofe_porph_hs/kt40/t}{12336}
\setval{case/tzvp/cod_2004097_feofe_porph_hs/kt40/tfirst}{211}
\setval{case/tzvp/cod_2004097_feofe_porph_hs/kt40/tfock}{12194}
\setval{case/tzvp/cod_2004097_feofe_porph_hs/kt40/th}{3.4}
\setval{case/tzvp/cod_2004097_feofe_porph_hs/kt40/tlast}{67}
\setval{case/tzvp/cod_2004097_feofe_porph_hs/kt40/tnonfock}{143}
\setval{case/tzvp/cod_4085941_fe2_nhc_hs/diis/E}{-3273.1150}
\setval{case/tzvp/cod_4085941_fe2_nhc_hs/diis/N}{164}
\setval{case/tzvp/cod_4085941_fe2_nhc_hs/diis/gn}{0.0}
\setval{case/tzvp/cod_4085941_fe2_nhc_hs/diis/nao}{2008}
\setval{case/tzvp/cod_4085941_fe2_nhc_hs/diis/status}{converged}
\setval{case/tzvp/cod_4085941_fe2_nhc_hs/diis/t}{8065}
\setval{case/tzvp/cod_4085941_fe2_nhc_hs/diis/tfirst}{62}
\setval{case/tzvp/cod_4085941_fe2_nhc_hs/diis/tfock}{8046}
\setval{case/tzvp/cod_4085941_fe2_nhc_hs/diis/th}{2.2}
\setval{case/tzvp/cod_4085941_fe2_nhc_hs/diis/tlast}{32}
\setval{case/tzvp/cod_4085941_fe2_nhc_hs/diis/tnonfock}{20}
\setval{case/tzvp/cod_4085941_fe2_nhc_hs/kt40/E}{-3273.1150}
\setval{case/tzvp/cod_4085941_fe2_nhc_hs/kt40/N}{68}
\setval{case/tzvp/cod_4085941_fe2_nhc_hs/kt40/Nn}{27}
\setval{case/tzvp/cod_4085941_fe2_nhc_hs/kt40/Nw}{41}
\setval{case/tzvp/cod_4085941_fe2_nhc_hs/kt40/gn}{0.0}
\setval{case/tzvp/cod_4085941_fe2_nhc_hs/kt40/gsw}{0.0}
\setval{case/tzvp/cod_4085941_fe2_nhc_hs/kt40/nao}{2008}
\setval{case/tzvp/cod_4085941_fe2_nhc_hs/kt40/status}{converged}
\setval{case/tzvp/cod_4085941_fe2_nhc_hs/kt40/t}{4051}
\setval{case/tzvp/cod_4085941_fe2_nhc_hs/kt40/tfirst}{63}
\setval{case/tzvp/cod_4085941_fe2_nhc_hs/kt40/tfock}{3974}
\setval{case/tzvp/cod_4085941_fe2_nhc_hs/kt40/th}{1.1}
\setval{case/tzvp/cod_4085941_fe2_nhc_hs/kt40/tlast}{31}
\setval{case/tzvp/cod_4085941_fe2_nhc_hs/kt40/tnonfock}{77}
\setval{case/tzvp/cod_4107513_fe2_porph_hs/diis/N}{401}
\setval{case/tzvp/cod_4107513_fe2_porph_hs/diis/gn}{0.0}
\setval{case/tzvp/cod_4107513_fe2_porph_hs/diis/nao}{1923}
\setval{case/tzvp/cod_4107513_fe2_porph_hs/diis/status}{not converged}
\setval{case/tzvp/cod_4107513_fe2_porph_hs/diis/t}{16811}
\setval{case/tzvp/cod_4107513_fe2_porph_hs/diis/tfirst}{50}
\setval{case/tzvp/cod_4107513_fe2_porph_hs/diis/tfock}{16767}
\setval{case/tzvp/cod_4107513_fe2_porph_hs/diis/th}{4.7}
\setval{case/tzvp/cod_4107513_fe2_porph_hs/diis/tlast}{31}
\setval{case/tzvp/cod_4107513_fe2_porph_hs/diis/tnonfock}{44}
\setval{case/tzvp/cod_4107513_fe2_porph_hs/kt40/E}{-3439.9172}
\setval{case/tzvp/cod_4107513_fe2_porph_hs/kt40/N}{155}
\setval{case/tzvp/cod_4107513_fe2_porph_hs/kt40/Nn}{31}
\setval{case/tzvp/cod_4107513_fe2_porph_hs/kt40/Nw}{124}
\setval{case/tzvp/cod_4107513_fe2_porph_hs/kt40/gn}{0.0}
\setval{case/tzvp/cod_4107513_fe2_porph_hs/kt40/gsw}{0.0}
\setval{case/tzvp/cod_4107513_fe2_porph_hs/kt40/nao}{1923}
\setval{case/tzvp/cod_4107513_fe2_porph_hs/kt40/status}{converged}
\setval{case/tzvp/cod_4107513_fe2_porph_hs/kt40/t}{8188}
\setval{case/tzvp/cod_4107513_fe2_porph_hs/kt40/tfirst}{51}
\setval{case/tzvp/cod_4107513_fe2_porph_hs/kt40/tfock}{8114}
\setval{case/tzvp/cod_4107513_fe2_porph_hs/kt40/th}{2.3}
\setval{case/tzvp/cod_4107513_fe2_porph_hs/kt40/tlast}{25}
\setval{case/tzvp/cod_4107513_fe2_porph_hs/kt40/tnonfock}{74}
\setval{case/tzvp/cod_4116984_fe4s4ni2_hs/diis/N}{401}
\setval{case/tzvp/cod_4116984_fe4s4ni2_hs/diis/gn}{128.1}
\setval{case/tzvp/cod_4116984_fe4s4ni2_hs/diis/nao}{2940}
\setval{case/tzvp/cod_4116984_fe4s4ni2_hs/diis/status}{not converged}
\setval{case/tzvp/cod_4116984_fe4s4ni2_hs/diis/t}{70590}
\setval{case/tzvp/cod_4116984_fe4s4ni2_hs/diis/tfirst}{138}
\setval{case/tzvp/cod_4116984_fe4s4ni2_hs/diis/tfock}{70476}
\setval{case/tzvp/cod_4116984_fe4s4ni2_hs/diis/th}{19.6}
\setval{case/tzvp/cod_4116984_fe4s4ni2_hs/diis/tlast}{179}
\setval{case/tzvp/cod_4116984_fe4s4ni2_hs/diis/tnonfock}{113}
\setval{case/tzvp/cod_4116984_fe4s4ni2_hs/kt40/N}{801}
\setval{case/tzvp/cod_4116984_fe4s4ni2_hs/kt40/Nn}{400}
\setval{case/tzvp/cod_4116984_fe4s4ni2_hs/kt40/Nw}{401}
\setval{case/tzvp/cod_4116984_fe4s4ni2_hs/kt40/gn}{90.8}
\setval{case/tzvp/cod_4116984_fe4s4ni2_hs/kt40/gsw}{130.4}
\setval{case/tzvp/cod_4116984_fe4s4ni2_hs/kt40/nao}{2940}
\setval{case/tzvp/cod_4116984_fe4s4ni2_hs/kt40/status}{not converged}
\setval{case/tzvp/cod_4116984_fe4s4ni2_hs/kt40/t}{141377}
\setval{case/tzvp/cod_4116984_fe4s4ni2_hs/kt40/tfirst}{138}
\setval{case/tzvp/cod_4116984_fe4s4ni2_hs/kt40/tfock}{137757}
\setval{case/tzvp/cod_4116984_fe4s4ni2_hs/kt40/th}{39.3}
\setval{case/tzvp/cod_4116984_fe4s4ni2_hs/kt40/tlast}{174}
\setval{case/tzvp/cod_4116984_fe4s4ni2_hs/kt40/tnonfock}{3620}
\setval{case/tzvp/cod_4304278_fe8_hs/diis/N}{401}
\setval{case/tzvp/cod_4304278_fe8_hs/diis/gn}{116.0}
\setval{case/tzvp/cod_4304278_fe8_hs/diis/nao}{3545}
\setval{case/tzvp/cod_4304278_fe8_hs/diis/status}{not converged}
\setval{case/tzvp/cod_4304278_fe8_hs/diis/t}{128356}
\setval{case/tzvp/cod_4304278_fe8_hs/diis/tfirst}{232}
\setval{case/tzvp/cod_4304278_fe8_hs/diis/tfock}{128158}
\setval{case/tzvp/cod_4304278_fe8_hs/diis/th}{35.7}
\setval{case/tzvp/cod_4304278_fe8_hs/diis/tlast}{330}
\setval{case/tzvp/cod_4304278_fe8_hs/diis/tnonfock}{198}
\setval{case/tzvp/cod_4304278_fe8_hs/kt40/N}{801}
\setval{case/tzvp/cod_4304278_fe8_hs/kt40/Nn}{400}
\setval{case/tzvp/cod_4304278_fe8_hs/kt40/Nw}{401}
\setval{case/tzvp/cod_4304278_fe8_hs/kt40/gn}{132.9}
\setval{case/tzvp/cod_4304278_fe8_hs/kt40/gsw}{147.8}
\setval{case/tzvp/cod_4304278_fe8_hs/kt40/nao}{3545}
\setval{case/tzvp/cod_4304278_fe8_hs/kt40/status}{not converged}
\setval{case/tzvp/cod_4304278_fe8_hs/kt40/t}{254735}
\setval{case/tzvp/cod_4304278_fe8_hs/kt40/tfirst}{233}
\setval{case/tzvp/cod_4304278_fe8_hs/kt40/tfock}{248687}
\setval{case/tzvp/cod_4304278_fe8_hs/kt40/th}{70.8}
\setval{case/tzvp/cod_4304278_fe8_hs/kt40/tlast}{307}
\setval{case/tzvp/cod_4304278_fe8_hs/kt40/tnonfock}{6048}
\setval{case/tzvp/fe4s4_sch3_hs/diis/E}{-8398.5653}
\setval{case/tzvp/fe4s4_sch3_hs/diis/N}{238}
\setval{case/tzvp/fe4s4_sch3_hs/diis/gn}{0.0}
\setval{case/tzvp/fe4s4_sch3_hs/diis/nao}{672}
\setval{case/tzvp/fe4s4_sch3_hs/diis/status}{converged}
\setval{case/tzvp/fe4s4_sch3_hs/diis/t}{4216}
\setval{case/tzvp/fe4s4_sch3_hs/diis/tfirst}{18}
\setval{case/tzvp/fe4s4_sch3_hs/diis/tfock}{4207}
\setval{case/tzvp/fe4s4_sch3_hs/diis/th}{1.2}
\setval{case/tzvp/fe4s4_sch3_hs/diis/tlast}{19}
\setval{case/tzvp/fe4s4_sch3_hs/diis/tnonfock}{9}
\setval{case/tzvp/fe4s4_sch3_hs/kt40/E}{-8398.5654}
\setval{case/tzvp/fe4s4_sch3_hs/kt40/N}{102}
\setval{case/tzvp/fe4s4_sch3_hs/kt40/Nn}{45}
\setval{case/tzvp/fe4s4_sch3_hs/kt40/Nw}{57}
\setval{case/tzvp/fe4s4_sch3_hs/kt40/gn}{0.0}
\setval{case/tzvp/fe4s4_sch3_hs/kt40/gsw}{0.0}
\setval{case/tzvp/fe4s4_sch3_hs/kt40/nao}{672}
\setval{case/tzvp/fe4s4_sch3_hs/kt40/status}{converged}
\setval{case/tzvp/fe4s4_sch3_hs/kt40/t}{1979}
\setval{case/tzvp/fe4s4_sch3_hs/kt40/tfirst}{31}
\setval{case/tzvp/fe4s4_sch3_hs/kt40/tfock}{1919}
\setval{case/tzvp/fe4s4_sch3_hs/kt40/th}{0.5}
\setval{case/tzvp/fe4s4_sch3_hs/kt40/tlast}{17}
\setval{case/tzvp/fe4s4_sch3_hs/kt40/tnonfock}{60}
\setval{case/tzvp/gmt_amino20x4_ala_xab/diis/E}{-495.4749}
\setval{case/tzvp/gmt_amino20x4_ala_xab/diis/N}{16}
\setval{case/tzvp/gmt_amino20x4_ala_xab/diis/gn}{0.0}
\setval{case/tzvp/gmt_amino20x4_ala_xab/diis/nao}{382}
\setval{case/tzvp/gmt_amino20x4_ala_xab/diis/status}{converged}
\setval{case/tzvp/gmt_amino20x4_ala_xab/diis/t}{37}
\setval{case/tzvp/gmt_amino20x4_ala_xab/diis/tfirst}{2}
\setval{case/tzvp/gmt_amino20x4_ala_xab/diis/tfock}{37}
\setval{case/tzvp/gmt_amino20x4_ala_xab/diis/th}{0.0}
\setval{case/tzvp/gmt_amino20x4_ala_xab/diis/tlast}{2}
\setval{case/tzvp/gmt_amino20x4_ala_xab/diis/tnonfock}{0}
\setval{case/tzvp/gmt_amino20x4_ala_xab/kt40/E}{-495.4749}
\setval{case/tzvp/gmt_amino20x4_ala_xab/kt40/N}{13}
\setval{case/tzvp/gmt_amino20x4_ala_xab/kt40/Nn}{6}
\setval{case/tzvp/gmt_amino20x4_ala_xab/kt40/Nw}{7}
\setval{case/tzvp/gmt_amino20x4_ala_xab/kt40/gn}{0.0}
\setval{case/tzvp/gmt_amino20x4_ala_xab/kt40/gsw}{0.0}
\setval{case/tzvp/gmt_amino20x4_ala_xab/kt40/nao}{382}
\setval{case/tzvp/gmt_amino20x4_ala_xab/kt40/status}{converged}
\setval{case/tzvp/gmt_amino20x4_ala_xab/kt40/t}{35}
\setval{case/tzvp/gmt_amino20x4_ala_xab/kt40/tfirst}{2}
\setval{case/tzvp/gmt_amino20x4_ala_xab/kt40/tfock}{30}
\setval{case/tzvp/gmt_amino20x4_ala_xab/kt40/th}{0.0}
\setval{case/tzvp/gmt_amino20x4_ala_xab/kt40/tlast}{2}
\setval{case/tzvp/gmt_amino20x4_ala_xab/kt40/tnonfock}{5}
\setval{case/tzvp/gmt_amino20x4_asp_xau/diis/E}{-683.9418}
\setval{case/tzvp/gmt_amino20x4_asp_xau/diis/N}{18}
\setval{case/tzvp/gmt_amino20x4_asp_xau/diis/gn}{0.0}
\setval{case/tzvp/gmt_amino20x4_asp_xau/diis/nao}{475}
\setval{case/tzvp/gmt_amino20x4_asp_xau/diis/status}{converged}
\setval{case/tzvp/gmt_amino20x4_asp_xau/diis/t}{53}
\setval{case/tzvp/gmt_amino20x4_asp_xau/diis/tfirst}{3}
\setval{case/tzvp/gmt_amino20x4_asp_xau/diis/tfock}{52}
\setval{case/tzvp/gmt_amino20x4_asp_xau/diis/th}{0.0}
\setval{case/tzvp/gmt_amino20x4_asp_xau/diis/tlast}{2}
\setval{case/tzvp/gmt_amino20x4_asp_xau/diis/tnonfock}{0}
\setval{case/tzvp/gmt_amino20x4_asp_xau/kt40/E}{-683.9418}
\setval{case/tzvp/gmt_amino20x4_asp_xau/kt40/N}{13}
\setval{case/tzvp/gmt_amino20x4_asp_xau/kt40/Nn}{6}
\setval{case/tzvp/gmt_amino20x4_asp_xau/kt40/Nw}{7}
\setval{case/tzvp/gmt_amino20x4_asp_xau/kt40/gn}{0.0}
\setval{case/tzvp/gmt_amino20x4_asp_xau/kt40/gsw}{0.0}
\setval{case/tzvp/gmt_amino20x4_asp_xau/kt40/nao}{475}
\setval{case/tzvp/gmt_amino20x4_asp_xau/kt40/status}{converged}
\setval{case/tzvp/gmt_amino20x4_asp_xau/kt40/t}{45}
\setval{case/tzvp/gmt_amino20x4_asp_xau/kt40/tfirst}{3}
\setval{case/tzvp/gmt_amino20x4_asp_xau/kt40/tfock}{40}
\setval{case/tzvp/gmt_amino20x4_asp_xau/kt40/th}{0.0}
\setval{case/tzvp/gmt_amino20x4_asp_xau/kt40/tlast}{3}
\setval{case/tzvp/gmt_amino20x4_asp_xau/kt40/tnonfock}{6}
\setval{case/tzvp/gmt_c60iso_1/diis/E}{-2284.3796}
\setval{case/tzvp/gmt_c60iso_1/diis/N}{12}
\setval{case/tzvp/gmt_c60iso_1/diis/gn}{0.0}
\setval{case/tzvp/gmt_c60iso_1/diis/nao}{1860}
\setval{case/tzvp/gmt_c60iso_1/diis/status}{converged}
\setval{case/tzvp/gmt_c60iso_1/diis/t}{640}
\setval{case/tzvp/gmt_c60iso_1/diis/tfirst}{68}
\setval{case/tzvp/gmt_c60iso_1/diis/tfock}{639}
\setval{case/tzvp/gmt_c60iso_1/diis/th}{0.2}
\setval{case/tzvp/gmt_c60iso_1/diis/tlast}{30}
\setval{case/tzvp/gmt_c60iso_1/diis/tnonfock}{1}
\setval{case/tzvp/gmt_c60iso_1/kt40/E}{-2284.3796}
\setval{case/tzvp/gmt_c60iso_1/kt40/N}{10}
\setval{case/tzvp/gmt_c60iso_1/kt40/Nn}{5}
\setval{case/tzvp/gmt_c60iso_1/kt40/Nw}{5}
\setval{case/tzvp/gmt_c60iso_1/kt40/gn}{0.0}
\setval{case/tzvp/gmt_c60iso_1/kt40/gsw}{0.0}
\setval{case/tzvp/gmt_c60iso_1/kt40/nao}{1860}
\setval{case/tzvp/gmt_c60iso_1/kt40/status}{converged}
\setval{case/tzvp/gmt_c60iso_1/kt40/t}{574}
\setval{case/tzvp/gmt_c60iso_1/kt40/tfirst}{70}
\setval{case/tzvp/gmt_c60iso_1/kt40/tfock}{565}
\setval{case/tzvp/gmt_c60iso_1/kt40/th}{0.2}
\setval{case/tzvp/gmt_c60iso_1/kt40/tlast}{30}
\setval{case/tzvp/gmt_c60iso_1/kt40/tnonfock}{8}
\setval{case/tzvp/gmt_dc13_c20bowl/diis/E}{-760.8609}
\setval{case/tzvp/gmt_dc13_c20bowl/diis/N}{15}
\setval{case/tzvp/gmt_dc13_c20bowl/diis/gn}{0.0}
\setval{case/tzvp/gmt_dc13_c20bowl/diis/nao}{620}
\setval{case/tzvp/gmt_dc13_c20bowl/diis/status}{converged}
\setval{case/tzvp/gmt_dc13_c20bowl/diis/t}{52}
\setval{case/tzvp/gmt_dc13_c20bowl/diis/tfirst}{4}
\setval{case/tzvp/gmt_dc13_c20bowl/diis/tfock}{51}
\setval{case/tzvp/gmt_dc13_c20bowl/diis/th}{0.0}
\setval{case/tzvp/gmt_dc13_c20bowl/diis/tlast}{3}
\setval{case/tzvp/gmt_dc13_c20bowl/diis/tnonfock}{0}
\setval{case/tzvp/gmt_dc13_c20bowl/kt40/E}{-760.8609}
\setval{case/tzvp/gmt_dc13_c20bowl/kt40/N}{12}
\setval{case/tzvp/gmt_dc13_c20bowl/kt40/Nn}{6}
\setval{case/tzvp/gmt_dc13_c20bowl/kt40/Nw}{6}
\setval{case/tzvp/gmt_dc13_c20bowl/kt40/gn}{0.0}
\setval{case/tzvp/gmt_dc13_c20bowl/kt40/gsw}{0.0}
\setval{case/tzvp/gmt_dc13_c20bowl/kt40/nao}{620}
\setval{case/tzvp/gmt_dc13_c20bowl/kt40/status}{converged}
\setval{case/tzvp/gmt_dc13_c20bowl/kt40/t}{48}
\setval{case/tzvp/gmt_dc13_c20bowl/kt40/tfirst}{4}
\setval{case/tzvp/gmt_dc13_c20bowl/kt40/tfock}{43}
\setval{case/tzvp/gmt_dc13_c20bowl/kt40/th}{0.0}
\setval{case/tzvp/gmt_dc13_c20bowl/kt40/tlast}{3}
\setval{case/tzvp/gmt_dc13_c20bowl/kt40/tnonfock}{5}
\setval{case/tzvp/gmt_dc13_omcb/diis/E}{-471.2898}
\setval{case/tzvp/gmt_dc13_omcb/diis/N}{12}
\setval{case/tzvp/gmt_dc13_omcb/diis/gn}{0.0}
\setval{case/tzvp/gmt_dc13_omcb/diis/nao}{516}
\setval{case/tzvp/gmt_dc13_omcb/diis/status}{converged}
\setval{case/tzvp/gmt_dc13_omcb/diis/t}{36}
\setval{case/tzvp/gmt_dc13_omcb/diis/tfirst}{3}
\setval{case/tzvp/gmt_dc13_omcb/diis/tfock}{36}
\setval{case/tzvp/gmt_dc13_omcb/diis/th}{0.0}
\setval{case/tzvp/gmt_dc13_omcb/diis/tlast}{3}
\setval{case/tzvp/gmt_dc13_omcb/diis/tnonfock}{0}
\setval{case/tzvp/gmt_dc13_omcb/kt40/E}{-471.2898}
\setval{case/tzvp/gmt_dc13_omcb/kt40/N}{11}
\setval{case/tzvp/gmt_dc13_omcb/kt40/Nn}{5}
\setval{case/tzvp/gmt_dc13_omcb/kt40/Nw}{6}
\setval{case/tzvp/gmt_dc13_omcb/kt40/gn}{0.0}
\setval{case/tzvp/gmt_dc13_omcb/kt40/gsw}{0.0}
\setval{case/tzvp/gmt_dc13_omcb/kt40/nao}{516}
\setval{case/tzvp/gmt_dc13_omcb/kt40/status}{converged}
\setval{case/tzvp/gmt_dc13_omcb/kt40/t}{39}
\setval{case/tzvp/gmt_dc13_omcb/kt40/tfirst}{3}
\setval{case/tzvp/gmt_dc13_omcb/kt40/tfock}{34}
\setval{case/tzvp/gmt_dc13_omcb/kt40/th}{0.0}
\setval{case/tzvp/gmt_dc13_omcb/kt40/tlast}{3}
\setval{case/tzvp/gmt_dc13_omcb/kt40/tnonfock}{5}
\setval{case/tzvp/gmt_g2rc_88/diis/E}{-155.8350}
\setval{case/tzvp/gmt_g2rc_88/diis/N}{10}
\setval{case/tzvp/gmt_g2rc_88/diis/gn}{0.0}
\setval{case/tzvp/gmt_g2rc_88/diis/nao}{160}
\setval{case/tzvp/gmt_g2rc_88/diis/status}{converged}
\setval{case/tzvp/gmt_g2rc_88/diis/t}{16}
\setval{case/tzvp/gmt_g2rc_88/diis/tfirst}{2}
\setval{case/tzvp/gmt_g2rc_88/diis/tfock}{15}
\setval{case/tzvp/gmt_g2rc_88/diis/th}{0.0}
\setval{case/tzvp/gmt_g2rc_88/diis/tlast}{2}
\setval{case/tzvp/gmt_g2rc_88/diis/tnonfock}{0}
\setval{case/tzvp/gmt_g2rc_88/kt40/E}{-155.8350}
\setval{case/tzvp/gmt_g2rc_88/kt40/N}{10}
\setval{case/tzvp/gmt_g2rc_88/kt40/Nn}{6}
\setval{case/tzvp/gmt_g2rc_88/kt40/Nw}{4}
\setval{case/tzvp/gmt_g2rc_88/kt40/gn}{0.0}
\setval{case/tzvp/gmt_g2rc_88/kt40/gsw}{0.0}
\setval{case/tzvp/gmt_g2rc_88/kt40/nao}{160}
\setval{case/tzvp/gmt_g2rc_88/kt40/status}{converged}
\setval{case/tzvp/gmt_g2rc_88/kt40/t}{20}
\setval{case/tzvp/gmt_g2rc_88/kt40/tfirst}{2}
\setval{case/tzvp/gmt_g2rc_88/kt40/tfock}{16}
\setval{case/tzvp/gmt_g2rc_88/kt40/th}{0.0}
\setval{case/tzvp/gmt_g2rc_88/kt40/tlast}{2}
\setval{case/tzvp/gmt_g2rc_88/kt40/tnonfock}{5}
\setval{case/tzvp/gmt_idisp_pc22/diis/E}{-618.7662}
\setval{case/tzvp/gmt_idisp_pc22/diis/N}{13}
\setval{case/tzvp/gmt_idisp_pc22/diis/gn}{0.0}
\setval{case/tzvp/gmt_idisp_pc22/diis/nao}{592}
\setval{case/tzvp/gmt_idisp_pc22/diis/status}{converged}
\setval{case/tzvp/gmt_idisp_pc22/diis/t}{48}
\setval{case/tzvp/gmt_idisp_pc22/diis/tfirst}{5}
\setval{case/tzvp/gmt_idisp_pc22/diis/tfock}{47}
\setval{case/tzvp/gmt_idisp_pc22/diis/th}{0.0}
\setval{case/tzvp/gmt_idisp_pc22/diis/tlast}{3}
\setval{case/tzvp/gmt_idisp_pc22/diis/tnonfock}{0}
\setval{case/tzvp/gmt_idisp_pc22/kt40/E}{-618.7662}
\setval{case/tzvp/gmt_idisp_pc22/kt40/N}{11}
\setval{case/tzvp/gmt_idisp_pc22/kt40/Nn}{5}
\setval{case/tzvp/gmt_idisp_pc22/kt40/Nw}{6}
\setval{case/tzvp/gmt_idisp_pc22/kt40/gn}{0.0}
\setval{case/tzvp/gmt_idisp_pc22/kt40/gsw}{0.0}
\setval{case/tzvp/gmt_idisp_pc22/kt40/nao}{592}
\setval{case/tzvp/gmt_idisp_pc22/kt40/status}{converged}
\setval{case/tzvp/gmt_idisp_pc22/kt40/t}{46}
\setval{case/tzvp/gmt_idisp_pc22/kt40/tfirst}{4}
\setval{case/tzvp/gmt_idisp_pc22/kt40/tfock}{41}
\setval{case/tzvp/gmt_idisp_pc22/kt40/th}{0.0}
\setval{case/tzvp/gmt_idisp_pc22/kt40/tlast}{3}
\setval{case/tzvp/gmt_idisp_pc22/kt40/tnonfock}{5}
\setval{case/tzvp/gmt_isol24_i1p/diis/E}{-1315.6676}
\setval{case/tzvp/gmt_isol24_i1p/diis/N}{18}
\setval{case/tzvp/gmt_isol24_i1p/diis/gn}{0.0}
\setval{case/tzvp/gmt_isol24_i1p/diis/nao}{1182}
\setval{case/tzvp/gmt_isol24_i1p/diis/status}{converged}
\setval{case/tzvp/gmt_isol24_i1p/diis/t}{187}
\setval{case/tzvp/gmt_isol24_i1p/diis/tfirst}{13}
\setval{case/tzvp/gmt_isol24_i1p/diis/tfock}{186}
\setval{case/tzvp/gmt_isol24_i1p/diis/th}{0.1}
\setval{case/tzvp/gmt_isol24_i1p/diis/tlast}{7}
\setval{case/tzvp/gmt_isol24_i1p/diis/tnonfock}{1}
\setval{case/tzvp/gmt_isol24_i1p/kt40/E}{-1315.6676}
\setval{case/tzvp/gmt_isol24_i1p/kt40/N}{14}
\setval{case/tzvp/gmt_isol24_i1p/kt40/Nn}{7}
\setval{case/tzvp/gmt_isol24_i1p/kt40/Nw}{7}
\setval{case/tzvp/gmt_isol24_i1p/kt40/gn}{0.0}
\setval{case/tzvp/gmt_isol24_i1p/kt40/gsw}{0.0}
\setval{case/tzvp/gmt_isol24_i1p/kt40/nao}{1182}
\setval{case/tzvp/gmt_isol24_i1p/kt40/status}{converged}
\setval{case/tzvp/gmt_isol24_i1p/kt40/t}{159}
\setval{case/tzvp/gmt_isol24_i1p/kt40/tfirst}{13}
\setval{case/tzvp/gmt_isol24_i1p/kt40/tfock}{151}
\setval{case/tzvp/gmt_isol24_i1p/kt40/th}{0.0}
\setval{case/tzvp/gmt_isol24_i1p/kt40/tlast}{6}
\setval{case/tzvp/gmt_isol24_i1p/kt40/tnonfock}{7}
\setval{case/tzvp/gmt_isol24_i5p/diis/E}{-655.8335}
\setval{case/tzvp/gmt_isol24_i5p/diis/N}{16}
\setval{case/tzvp/gmt_isol24_i5p/diis/gn}{0.0}
\setval{case/tzvp/gmt_isol24_i5p/diis/nao}{592}
\setval{case/tzvp/gmt_isol24_i5p/diis/status}{converged}
\setval{case/tzvp/gmt_isol24_i5p/diis/t}{50}
\setval{case/tzvp/gmt_isol24_i5p/diis/tfirst}{3}
\setval{case/tzvp/gmt_isol24_i5p/diis/tfock}{50}
\setval{case/tzvp/gmt_isol24_i5p/diis/th}{0.0}
\setval{case/tzvp/gmt_isol24_i5p/diis/tlast}{3}
\setval{case/tzvp/gmt_isol24_i5p/diis/tnonfock}{0}
\setval{case/tzvp/gmt_isol24_i5p/kt40/E}{-655.8335}
\setval{case/tzvp/gmt_isol24_i5p/kt40/N}{13}
\setval{case/tzvp/gmt_isol24_i5p/kt40/Nn}{6}
\setval{case/tzvp/gmt_isol24_i5p/kt40/Nw}{7}
\setval{case/tzvp/gmt_isol24_i5p/kt40/gn}{0.0}
\setval{case/tzvp/gmt_isol24_i5p/kt40/gsw}{0.0}
\setval{case/tzvp/gmt_isol24_i5p/kt40/nao}{592}
\setval{case/tzvp/gmt_isol24_i5p/kt40/status}{converged}
\setval{case/tzvp/gmt_isol24_i5p/kt40/t}{46}
\setval{case/tzvp/gmt_isol24_i5p/kt40/tfirst}{3}
\setval{case/tzvp/gmt_isol24_i5p/kt40/tfock}{41}
\setval{case/tzvp/gmt_isol24_i5p/kt40/th}{0.0}
\setval{case/tzvp/gmt_isol24_i5p/kt40/tlast}{3}
\setval{case/tzvp/gmt_isol24_i5p/kt40/tnonfock}{5}
\setval{case/tzvp/gmt_isol24_i7p/diis/E}{-854.6652}
\setval{case/tzvp/gmt_isol24_i7p/diis/N}{15}
\setval{case/tzvp/gmt_isol24_i7p/diis/gn}{0.0}
\setval{case/tzvp/gmt_isol24_i7p/diis/nao}{831}
\setval{case/tzvp/gmt_isol24_i7p/diis/status}{converged}
\setval{case/tzvp/gmt_isol24_i7p/diis/t}{64}
\setval{case/tzvp/gmt_isol24_i7p/diis/tfirst}{5}
\setval{case/tzvp/gmt_isol24_i7p/diis/tfock}{64}
\setval{case/tzvp/gmt_isol24_i7p/diis/th}{0.0}
\setval{case/tzvp/gmt_isol24_i7p/diis/tlast}{3}
\setval{case/tzvp/gmt_isol24_i7p/diis/tnonfock}{0}
\setval{case/tzvp/gmt_isol24_i7p/kt40/E}{-854.6652}
\setval{case/tzvp/gmt_isol24_i7p/kt40/N}{13}
\setval{case/tzvp/gmt_isol24_i7p/kt40/Nn}{6}
\setval{case/tzvp/gmt_isol24_i7p/kt40/Nw}{7}
\setval{case/tzvp/gmt_isol24_i7p/kt40/gn}{0.0}
\setval{case/tzvp/gmt_isol24_i7p/kt40/gsw}{0.0}
\setval{case/tzvp/gmt_isol24_i7p/kt40/nao}{831}
\setval{case/tzvp/gmt_isol24_i7p/kt40/status}{converged}
\setval{case/tzvp/gmt_isol24_i7p/kt40/t}{63}
\setval{case/tzvp/gmt_isol24_i7p/kt40/tfirst}{5}
\setval{case/tzvp/gmt_isol24_i7p/kt40/tfock}{58}
\setval{case/tzvp/gmt_isol24_i7p/kt40/th}{0.0}
\setval{case/tzvp/gmt_isol24_i7p/kt40/tlast}{3}
\setval{case/tzvp/gmt_isol24_i7p/kt40/tnonfock}{5}
\setval{case/tzvp/gmt_rse43_e42/diis/E}{-284.2375}
\setval{case/tzvp/gmt_rse43_e42/diis/N}{14}
\setval{case/tzvp/gmt_rse43_e42/diis/gn}{0.0}
\setval{case/tzvp/gmt_rse43_e42/diis/nao}{185}
\setval{case/tzvp/gmt_rse43_e42/diis/status}{converged}
\setval{case/tzvp/gmt_rse43_e42/diis/t}{24}
\setval{case/tzvp/gmt_rse43_e42/diis/tfirst}{2}
\setval{case/tzvp/gmt_rse43_e42/diis/tfock}{23}
\setval{case/tzvp/gmt_rse43_e42/diis/th}{0.0}
\setval{case/tzvp/gmt_rse43_e42/diis/tlast}{2}
\setval{case/tzvp/gmt_rse43_e42/diis/tnonfock}{0}
\setval{case/tzvp/gmt_rse43_e42/kt40/E}{-284.2375}
\setval{case/tzvp/gmt_rse43_e42/kt40/N}{13}
\setval{case/tzvp/gmt_rse43_e42/kt40/Nn}{7}
\setval{case/tzvp/gmt_rse43_e42/kt40/Nw}{6}
\setval{case/tzvp/gmt_rse43_e42/kt40/gn}{0.0}
\setval{case/tzvp/gmt_rse43_e42/kt40/gsw}{0.0}
\setval{case/tzvp/gmt_rse43_e42/kt40/nao}{185}
\setval{case/tzvp/gmt_rse43_e42/kt40/status}{converged}
\setval{case/tzvp/gmt_rse43_e42/kt40/t}{26}
\setval{case/tzvp/gmt_rse43_e42/kt40/tfirst}{2}
\setval{case/tzvp/gmt_rse43_e42/kt40/tfock}{21}
\setval{case/tzvp/gmt_rse43_e42/kt40/th}{0.0}
\setval{case/tzvp/gmt_rse43_e42/kt40/tlast}{2}
\setval{case/tzvp/gmt_rse43_e42/kt40/tnonfock}{5}
\setval{case/tzvp/gmt_rse43_p19/diis/E}{-156.4028}
\setval{case/tzvp/gmt_rse43_p19/diis/N}{14}
\setval{case/tzvp/gmt_rse43_p19/diis/gn}{0.0}
\setval{case/tzvp/gmt_rse43_p19/diis/nao}{166}
\setval{case/tzvp/gmt_rse43_p19/diis/status}{converged}
\setval{case/tzvp/gmt_rse43_p19/diis/t}{22}
\setval{case/tzvp/gmt_rse43_p19/diis/tfirst}{2}
\setval{case/tzvp/gmt_rse43_p19/diis/tfock}{22}
\setval{case/tzvp/gmt_rse43_p19/diis/th}{0.0}
\setval{case/tzvp/gmt_rse43_p19/diis/tlast}{1}
\setval{case/tzvp/gmt_rse43_p19/diis/tnonfock}{0}
\setval{case/tzvp/gmt_rse43_p19/kt40/E}{-156.4028}
\setval{case/tzvp/gmt_rse43_p19/kt40/N}{11}
\setval{case/tzvp/gmt_rse43_p19/kt40/Nn}{7}
\setval{case/tzvp/gmt_rse43_p19/kt40/Nw}{4}
\setval{case/tzvp/gmt_rse43_p19/kt40/gn}{0.0}
\setval{case/tzvp/gmt_rse43_p19/kt40/gsw}{0.0}
\setval{case/tzvp/gmt_rse43_p19/kt40/nao}{166}
\setval{case/tzvp/gmt_rse43_p19/kt40/status}{converged}
\setval{case/tzvp/gmt_rse43_p19/kt40/t}{23}
\setval{case/tzvp/gmt_rse43_p19/kt40/tfirst}{2}
\setval{case/tzvp/gmt_rse43_p19/kt40/tfock}{19}
\setval{case/tzvp/gmt_rse43_p19/kt40/th}{0.0}
\setval{case/tzvp/gmt_rse43_p19/kt40/tlast}{1}
\setval{case/tzvp/gmt_rse43_p19/kt40/tnonfock}{5}
\setval{case/tzvp/gmt_rse43_p45/diis/E}{-196.9176}
\setval{case/tzvp/gmt_rse43_p45/diis/N}{14}
\setval{case/tzvp/gmt_rse43_p45/diis/gn}{0.0}
\setval{case/tzvp/gmt_rse43_p45/diis/nao}{221}
\setval{case/tzvp/gmt_rse43_p45/diis/status}{converged}
\setval{case/tzvp/gmt_rse43_p45/diis/t}{27}
\setval{case/tzvp/gmt_rse43_p45/diis/tfirst}{2}
\setval{case/tzvp/gmt_rse43_p45/diis/tfock}{26}
\setval{case/tzvp/gmt_rse43_p45/diis/th}{0.0}
\setval{case/tzvp/gmt_rse43_p45/diis/tlast}{2}
\setval{case/tzvp/gmt_rse43_p45/diis/tnonfock}{0}
\setval{case/tzvp/gmt_rse43_p45/kt40/E}{-196.9176}
\setval{case/tzvp/gmt_rse43_p45/kt40/N}{11}
\setval{case/tzvp/gmt_rse43_p45/kt40/Nn}{7}
\setval{case/tzvp/gmt_rse43_p45/kt40/Nw}{4}
\setval{case/tzvp/gmt_rse43_p45/kt40/gn}{0.0}
\setval{case/tzvp/gmt_rse43_p45/kt40/gsw}{0.0}
\setval{case/tzvp/gmt_rse43_p45/kt40/nao}{221}
\setval{case/tzvp/gmt_rse43_p45/kt40/status}{converged}
\setval{case/tzvp/gmt_rse43_p45/kt40/t}{22}
\setval{case/tzvp/gmt_rse43_p45/kt40/tfirst}{2}
\setval{case/tzvp/gmt_rse43_p45/kt40/tfock}{19}
\setval{case/tzvp/gmt_rse43_p45/kt40/th}{0.0}
\setval{case/tzvp/gmt_rse43_p45/kt40/tlast}{2}
\setval{case/tzvp/gmt_rse43_p45/kt40/tnonfock}{3}
\setval{case/tzvp/l7_c3gc_vertical_cation/diis/E}{-3003.8733}
\setval{case/tzvp/l7_c3gc_vertical_cation/diis/N}{57}
\setval{case/tzvp/l7_c3gc_vertical_cation/diis/gn}{0.0}
\setval{case/tzvp/l7_c3gc_vertical_cation/diis/nao}{2431}
\setval{case/tzvp/l7_c3gc_vertical_cation/diis/status}{converged}
\setval{case/tzvp/l7_c3gc_vertical_cation/diis/t}{4080}
\setval{case/tzvp/l7_c3gc_vertical_cation/diis/tfirst}{107}
\setval{case/tzvp/l7_c3gc_vertical_cation/diis/tfock}{4070}
\setval{case/tzvp/l7_c3gc_vertical_cation/diis/th}{1.1}
\setval{case/tzvp/l7_c3gc_vertical_cation/diis/tlast}{44}
\setval{case/tzvp/l7_c3gc_vertical_cation/diis/tnonfock}{10}
\setval{case/tzvp/l7_c3gc_vertical_cation/kt40/E}{-3003.8733}
\setval{case/tzvp/l7_c3gc_vertical_cation/kt40/N}{22}
\setval{case/tzvp/l7_c3gc_vertical_cation/kt40/Nn}{13}
\setval{case/tzvp/l7_c3gc_vertical_cation/kt40/Nw}{9}
\setval{case/tzvp/l7_c3gc_vertical_cation/kt40/gn}{0.0}
\setval{case/tzvp/l7_c3gc_vertical_cation/kt40/gsw}{0.0}
\setval{case/tzvp/l7_c3gc_vertical_cation/kt40/nao}{2431}
\setval{case/tzvp/l7_c3gc_vertical_cation/kt40/status}{converged}
\setval{case/tzvp/l7_c3gc_vertical_cation/kt40/t}{1910}
\setval{case/tzvp/l7_c3gc_vertical_cation/kt40/tfirst}{107}
\setval{case/tzvp/l7_c3gc_vertical_cation/kt40/tfock}{1875}
\setval{case/tzvp/l7_c3gc_vertical_cation/kt40/th}{0.5}
\setval{case/tzvp/l7_c3gc_vertical_cation/kt40/tlast}{42}
\setval{case/tzvp/l7_c3gc_vertical_cation/kt40/tnonfock}{35}
\setval{case/tzvp/l7_cbh/diis/E}{-1416.3992}
\setval{case/tzvp/l7_cbh/diis/N}{12}
\setval{case/tzvp/l7_cbh/diis/gn}{0.0}
\setval{case/tzvp/l7_cbh/diis/nao}{1572}
\setval{case/tzvp/l7_cbh/diis/status}{converged}
\setval{case/tzvp/l7_cbh/diis/t}{105}
\setval{case/tzvp/l7_cbh/diis/tfirst}{11}
\setval{case/tzvp/l7_cbh/diis/tfock}{105}
\setval{case/tzvp/l7_cbh/diis/th}{0.0}
\setval{case/tzvp/l7_cbh/diis/tlast}{6}
\setval{case/tzvp/l7_cbh/diis/tnonfock}{1}
\setval{case/tzvp/l7_cbh/kt40/E}{-1416.3992}
\setval{case/tzvp/l7_cbh/kt40/N}{11}
\setval{case/tzvp/l7_cbh/kt40/Nn}{6}
\setval{case/tzvp/l7_cbh/kt40/Nw}{5}
\setval{case/tzvp/l7_cbh/kt40/gn}{0.0}
\setval{case/tzvp/l7_cbh/kt40/gsw}{0.0}
\setval{case/tzvp/l7_cbh/kt40/nao}{1572}
\setval{case/tzvp/l7_cbh/kt40/status}{converged}
\setval{case/tzvp/l7_cbh/kt40/t}{105}
\setval{case/tzvp/l7_cbh/kt40/tfirst}{11}
\setval{case/tzvp/l7_cbh/kt40/tfock}{96}
\setval{case/tzvp/l7_cbh/kt40/th}{0.0}
\setval{case/tzvp/l7_cbh/kt40/tlast}{6}
\setval{case/tzvp/l7_cbh/kt40/tnonfock}{8}
\setval{case/tzvp/lc_s12l_3a/diis/E}{-3824.1560}
\setval{case/tzvp/lc_s12l_3a/diis/N}{24}
\setval{case/tzvp/lc_s12l_3a/diis/gn}{0.0}
\setval{case/tzvp/lc_s12l_3a/diis/nao}{2731}
\setval{case/tzvp/lc_s12l_3a/diis/status}{converged}
\setval{case/tzvp/lc_s12l_3a/diis/t}{1594}
\setval{case/tzvp/lc_s12l_3a/diis/tfirst}{99}
\setval{case/tzvp/lc_s12l_3a/diis/tfock}{1591}
\setval{case/tzvp/lc_s12l_3a/diis/th}{0.4}
\setval{case/tzvp/lc_s12l_3a/diis/tlast}{27}
\setval{case/tzvp/lc_s12l_3a/diis/tnonfock}{3}
\setval{case/tzvp/lc_s12l_3a/kt40/E}{-3824.1560}
\setval{case/tzvp/lc_s12l_3a/kt40/N}{16}
\setval{case/tzvp/lc_s12l_3a/kt40/Nn}{6}
\setval{case/tzvp/lc_s12l_3a/kt40/Nw}{10}
\setval{case/tzvp/lc_s12l_3a/kt40/gn}{0.0}
\setval{case/tzvp/lc_s12l_3a/kt40/gsw}{0.0}
\setval{case/tzvp/lc_s12l_3a/kt40/nao}{2731}
\setval{case/tzvp/lc_s12l_3a/kt40/status}{converged}
\setval{case/tzvp/lc_s12l_3a/kt40/t}{1265}
\setval{case/tzvp/lc_s12l_3a/kt40/tfirst}{99}
\setval{case/tzvp/lc_s12l_3a/kt40/tfock}{1248}
\setval{case/tzvp/lc_s12l_3a/kt40/th}{0.4}
\setval{case/tzvp/lc_s12l_3a/kt40/tlast}{33}
\setval{case/tzvp/lc_s12l_3a/kt40/tnonfock}{17}
\setval{case/tzvp/lc_s12l_4a/diis/E}{-4585.7638}
\setval{case/tzvp/lc_s12l_4a/diis/N}{20}
\setval{case/tzvp/lc_s12l_4a/diis/gn}{0.0}
\setval{case/tzvp/lc_s12l_4a/diis/nao}{3888}
\setval{case/tzvp/lc_s12l_4a/diis/status}{converged}
\setval{case/tzvp/lc_s12l_4a/diis/t}{4377}
\setval{case/tzvp/lc_s12l_4a/diis/tfirst}{332}
\setval{case/tzvp/lc_s12l_4a/diis/tfock}{4370}
\setval{case/tzvp/lc_s12l_4a/diis/th}{1.2}
\setval{case/tzvp/lc_s12l_4a/diis/tlast}{105}
\setval{case/tzvp/lc_s12l_4a/diis/tnonfock}{7}
\setval{case/tzvp/lc_s12l_4a/kt40/E}{-4585.7638}
\setval{case/tzvp/lc_s12l_4a/kt40/N}{13}
\setval{case/tzvp/lc_s12l_4a/kt40/Nn}{6}
\setval{case/tzvp/lc_s12l_4a/kt40/Nw}{7}
\setval{case/tzvp/lc_s12l_4a/kt40/gn}{0.0}
\setval{case/tzvp/lc_s12l_4a/kt40/gsw}{0.0}
\setval{case/tzvp/lc_s12l_4a/kt40/nao}{3888}
\setval{case/tzvp/lc_s12l_4a/kt40/status}{converged}
\setval{case/tzvp/lc_s12l_4a/kt40/t}{3405}
\setval{case/tzvp/lc_s12l_4a/kt40/tfirst}{333}
\setval{case/tzvp/lc_s12l_4a/kt40/tfock}{3361}
\setval{case/tzvp/lc_s12l_4a/kt40/th}{0.9}
\setval{case/tzvp/lc_s12l_4a/kt40/tlast}{110}
\setval{case/tzvp/lc_s12l_4a/kt40/tnonfock}{43}
\setval{case/tzvp/lc_s12l_4a_vertical_cation/diis/E}{-4585.5065}
\setval{case/tzvp/lc_s12l_4a_vertical_cation/diis/N}{36}
\setval{case/tzvp/lc_s12l_4a_vertical_cation/diis/gn}{0.0}
\setval{case/tzvp/lc_s12l_4a_vertical_cation/diis/nao}{3888}
\setval{case/tzvp/lc_s12l_4a_vertical_cation/diis/status}{converged}
\setval{case/tzvp/lc_s12l_4a_vertical_cation/diis/t}{8975}
\setval{case/tzvp/lc_s12l_4a_vertical_cation/diis/tfirst}{398}
\setval{case/tzvp/lc_s12l_4a_vertical_cation/diis/tfock}{8954}
\setval{case/tzvp/lc_s12l_4a_vertical_cation/diis/th}{2.5}
\setval{case/tzvp/lc_s12l_4a_vertical_cation/diis/tlast}{125}
\setval{case/tzvp/lc_s12l_4a_vertical_cation/diis/tnonfock}{21}
\setval{case/tzvp/lc_s12l_4a_vertical_cation/kt40/E}{-4585.5065}
\setval{case/tzvp/lc_s12l_4a_vertical_cation/kt40/N}{18}
\setval{case/tzvp/lc_s12l_4a_vertical_cation/kt40/Nn}{10}
\setval{case/tzvp/lc_s12l_4a_vertical_cation/kt40/Nw}{8}
\setval{case/tzvp/lc_s12l_4a_vertical_cation/kt40/gn}{0.0}
\setval{case/tzvp/lc_s12l_4a_vertical_cation/kt40/gsw}{0.0}
\setval{case/tzvp/lc_s12l_4a_vertical_cation/kt40/nao}{3888}
\setval{case/tzvp/lc_s12l_4a_vertical_cation/kt40/status}{converged}
\setval{case/tzvp/lc_s12l_4a_vertical_cation/kt40/t}{5488}
\setval{case/tzvp/lc_s12l_4a_vertical_cation/kt40/tfirst}{395}
\setval{case/tzvp/lc_s12l_4a_vertical_cation/kt40/tfock}{5351}
\setval{case/tzvp/lc_s12l_4a_vertical_cation/kt40/th}{1.5}
\setval{case/tzvp/lc_s12l_4a_vertical_cation/kt40/tlast}{133}
\setval{case/tzvp/lc_s12l_4a_vertical_cation/kt40/tnonfock}{137}
\setval{case/tzvp/lc_s12l_5a/diis/E}{-3290.5011}
\setval{case/tzvp/lc_s12l_5a/diis/N}{19}
\setval{case/tzvp/lc_s12l_5a/diis/gn}{0.0}
\setval{case/tzvp/lc_s12l_5a/diis/nao}{2764}
\setval{case/tzvp/lc_s12l_5a/diis/status}{converged}
\setval{case/tzvp/lc_s12l_5a/diis/t}{876}
\setval{case/tzvp/lc_s12l_5a/diis/tfirst}{67}
\setval{case/tzvp/lc_s12l_5a/diis/tfock}{874}
\setval{case/tzvp/lc_s12l_5a/diis/th}{0.2}
\setval{case/tzvp/lc_s12l_5a/diis/tlast}{21}
\setval{case/tzvp/lc_s12l_5a/diis/tnonfock}{2}
\setval{case/tzvp/lc_s12l_5a/kt40/E}{-3290.5011}
\setval{case/tzvp/lc_s12l_5a/kt40/N}{14}
\setval{case/tzvp/lc_s12l_5a/kt40/Nn}{6}
\setval{case/tzvp/lc_s12l_5a/kt40/Nw}{8}
\setval{case/tzvp/lc_s12l_5a/kt40/gn}{0.0}
\setval{case/tzvp/lc_s12l_5a/kt40/gsw}{0.0}
\setval{case/tzvp/lc_s12l_5a/kt40/nao}{2764}
\setval{case/tzvp/lc_s12l_5a/kt40/status}{converged}
\setval{case/tzvp/lc_s12l_5a/kt40/t}{762}
\setval{case/tzvp/lc_s12l_5a/kt40/tfirst}{68}
\setval{case/tzvp/lc_s12l_5a/kt40/tfock}{745}
\setval{case/tzvp/lc_s12l_5a/kt40/th}{0.2}
\setval{case/tzvp/lc_s12l_5a/kt40/tlast}{25}
\setval{case/tzvp/lc_s12l_5a/kt40/tnonfock}{16}
\setval{case/tzvp/lc_s12l_7a_vertical_cation/diis/E}{-6284.8785}
\setval{case/tzvp/lc_s12l_7a_vertical_cation/diis/N}{76}
\setval{case/tzvp/lc_s12l_7a_vertical_cation/diis/gn}{0.0}
\setval{case/tzvp/lc_s12l_7a_vertical_cation/diis/nao}{3701}
\setval{case/tzvp/lc_s12l_7a_vertical_cation/diis/status}{converged}
\setval{case/tzvp/lc_s12l_7a_vertical_cation/diis/t}{13022}
\setval{case/tzvp/lc_s12l_7a_vertical_cation/diis/tfirst}{266}
\setval{case/tzvp/lc_s12l_7a_vertical_cation/diis/tfock}{12981}
\setval{case/tzvp/lc_s12l_7a_vertical_cation/diis/th}{3.6}
\setval{case/tzvp/lc_s12l_7a_vertical_cation/diis/tlast}{79}
\setval{case/tzvp/lc_s12l_7a_vertical_cation/diis/tnonfock}{41}
\setval{case/tzvp/lc_s12l_7a_vertical_cation/kt40/E}{-6284.8792}
\setval{case/tzvp/lc_s12l_7a_vertical_cation/kt40/N}{52}
\setval{case/tzvp/lc_s12l_7a_vertical_cation/kt40/Nn}{33}
\setval{case/tzvp/lc_s12l_7a_vertical_cation/kt40/Nw}{19}
\setval{case/tzvp/lc_s12l_7a_vertical_cation/kt40/gn}{0.0}
\setval{case/tzvp/lc_s12l_7a_vertical_cation/kt40/gsw}{0.0}
\setval{case/tzvp/lc_s12l_7a_vertical_cation/kt40/nao}{3701}
\setval{case/tzvp/lc_s12l_7a_vertical_cation/kt40/status}{converged}
\setval{case/tzvp/lc_s12l_7a_vertical_cation/kt40/t}{11000}
\setval{case/tzvp/lc_s12l_7a_vertical_cation/kt40/tfirst}{266}
\setval{case/tzvp/lc_s12l_7a_vertical_cation/kt40/tfock}{10561}
\setval{case/tzvp/lc_s12l_7a_vertical_cation/kt40/th}{3.1}
\setval{case/tzvp/lc_s12l_7a_vertical_cation/kt40/tlast}{76}
\setval{case/tzvp/lc_s12l_7a_vertical_cation/kt40/tnonfock}{438}
\setval{case/tzvp/lc_s12l_host5/diis/E}{-2874.7528}
\setval{case/tzvp/lc_s12l_host5/diis/N}{19}
\setval{case/tzvp/lc_s12l_host5/diis/gn}{0.0}
\setval{case/tzvp/lc_s12l_host5/diis/nao}{2480}
\setval{case/tzvp/lc_s12l_host5/diis/status}{converged}
\setval{case/tzvp/lc_s12l_host5/diis/t}{580}
\setval{case/tzvp/lc_s12l_host5/diis/tfirst}{44}
\setval{case/tzvp/lc_s12l_host5/diis/tfock}{578}
\setval{case/tzvp/lc_s12l_host5/diis/th}{0.2}
\setval{case/tzvp/lc_s12l_host5/diis/tlast}{14}
\setval{case/tzvp/lc_s12l_host5/diis/tnonfock}{2}
\setval{case/tzvp/lc_s12l_host5/kt40/E}{-2874.7528}
\setval{case/tzvp/lc_s12l_host5/kt40/N}{14}
\setval{case/tzvp/lc_s12l_host5/kt40/Nn}{7}
\setval{case/tzvp/lc_s12l_host5/kt40/Nw}{7}
\setval{case/tzvp/lc_s12l_host5/kt40/gn}{0.0}
\setval{case/tzvp/lc_s12l_host5/kt40/gsw}{0.0}
\setval{case/tzvp/lc_s12l_host5/kt40/nao}{2480}
\setval{case/tzvp/lc_s12l_host5/kt40/status}{converged}
\setval{case/tzvp/lc_s12l_host5/kt40/t}{488}
\setval{case/tzvp/lc_s12l_host5/kt40/tfirst}{44}
\setval{case/tzvp/lc_s12l_host5/kt40/tfock}{473}
\setval{case/tzvp/lc_s12l_host5/kt40/th}{0.1}
\setval{case/tzvp/lc_s12l_host5/kt40/tlast}{16}
\setval{case/tzvp/lc_s12l_host5/kt40/tnonfock}{15}
\setval{case/tzvp/lc_s30l_13/diis/E}{-5135.5149}
\setval{case/tzvp/lc_s30l_13/diis/N}{20}
\setval{case/tzvp/lc_s30l_13/diis/gn}{0.0}
\setval{case/tzvp/lc_s30l_13/diis/nao}{4130}
\setval{case/tzvp/lc_s30l_13/diis/status}{converged}
\setval{case/tzvp/lc_s30l_13/diis/t}{2776}
\setval{case/tzvp/lc_s30l_13/diis/tfirst}{222}
\setval{case/tzvp/lc_s30l_13/diis/tfock}{2769}
\setval{case/tzvp/lc_s30l_13/diis/th}{0.8}
\setval{case/tzvp/lc_s30l_13/diis/tlast}{50}
\setval{case/tzvp/lc_s30l_13/diis/tnonfock}{7}
\setval{case/tzvp/lc_s30l_13/kt40/E}{-5135.5149}
\setval{case/tzvp/lc_s30l_13/kt40/N}{15}
\setval{case/tzvp/lc_s30l_13/kt40/Nn}{7}
\setval{case/tzvp/lc_s30l_13/kt40/Nw}{8}
\setval{case/tzvp/lc_s30l_13/kt40/gn}{0.0}
\setval{case/tzvp/lc_s30l_13/kt40/gsw}{0.0}
\setval{case/tzvp/lc_s30l_13/kt40/nao}{4130}
\setval{case/tzvp/lc_s30l_13/kt40/status}{converged}
\setval{case/tzvp/lc_s30l_13/kt40/t}{2432}
\setval{case/tzvp/lc_s30l_13/kt40/tfirst}{221}
\setval{case/tzvp/lc_s30l_13/kt40/tfock}{2368}
\setval{case/tzvp/lc_s30l_13/kt40/th}{0.7}
\setval{case/tzvp/lc_s30l_13/kt40/tlast}{54}
\setval{case/tzvp/lc_s30l_13/kt40/tnonfock}{64}
\setval{case/tzvp/lc_s30l_29/diis/E}{-2643.8031}
\setval{case/tzvp/lc_s30l_29/diis/N}{18}
\setval{case/tzvp/lc_s30l_29/diis/gn}{0.0}
\setval{case/tzvp/lc_s30l_29/diis/nao}{2226}
\setval{case/tzvp/lc_s30l_29/diis/status}{converged}
\setval{case/tzvp/lc_s30l_29/diis/t}{661}
\setval{case/tzvp/lc_s30l_29/diis/tfirst}{53}
\setval{case/tzvp/lc_s30l_29/diis/tfock}{660}
\setval{case/tzvp/lc_s30l_29/diis/th}{0.2}
\setval{case/tzvp/lc_s30l_29/diis/tlast}{17}
\setval{case/tzvp/lc_s30l_29/diis/tnonfock}{2}
\setval{case/tzvp/lc_s30l_29/kt40/E}{-2643.8031}
\setval{case/tzvp/lc_s30l_29/kt40/N}{14}
\setval{case/tzvp/lc_s30l_29/kt40/Nn}{7}
\setval{case/tzvp/lc_s30l_29/kt40/Nw}{7}
\setval{case/tzvp/lc_s30l_29/kt40/gn}{0.0}
\setval{case/tzvp/lc_s30l_29/kt40/gsw}{0.0}
\setval{case/tzvp/lc_s30l_29/kt40/nao}{2226}
\setval{case/tzvp/lc_s30l_29/kt40/status}{converged}
\setval{case/tzvp/lc_s30l_29/kt40/t}{570}
\setval{case/tzvp/lc_s30l_29/kt40/tfirst}{53}
\setval{case/tzvp/lc_s30l_29/kt40/tfock}{556}
\setval{case/tzvp/lc_s30l_29/kt40/th}{0.2}
\setval{case/tzvp/lc_s30l_29/kt40/tlast}{16}
\setval{case/tzvp/lc_s30l_29/kt40/tnonfock}{14}
\setval{case/tzvp/lnci16_molmus_guest_vertical_cation/diis/E}{-5811.1996}
\setval{case/tzvp/lnci16_molmus_guest_vertical_cation/diis/N}{45}
\setval{case/tzvp/lnci16_molmus_guest_vertical_cation/diis/gn}{0.0}
\setval{case/tzvp/lnci16_molmus_guest_vertical_cation/diis/nao}{4304}
\setval{case/tzvp/lnci16_molmus_guest_vertical_cation/diis/status}{converged}
\setval{case/tzvp/lnci16_molmus_guest_vertical_cation/diis/t}{4624}
\setval{case/tzvp/lnci16_molmus_guest_vertical_cation/diis/tfirst}{142}
\setval{case/tzvp/lnci16_molmus_guest_vertical_cation/diis/tfock}{4590}
\setval{case/tzvp/lnci16_molmus_guest_vertical_cation/diis/th}{1.3}
\setval{case/tzvp/lnci16_molmus_guest_vertical_cation/diis/tlast}{59}
\setval{case/tzvp/lnci16_molmus_guest_vertical_cation/diis/tnonfock}{34}
\setval{case/tzvp/lnci16_molmus_guest_vertical_cation/kt40/E}{-5811.1996}
\setval{case/tzvp/lnci16_molmus_guest_vertical_cation/kt40/N}{30}
\setval{case/tzvp/lnci16_molmus_guest_vertical_cation/kt40/Nn}{11}
\setval{case/tzvp/lnci16_molmus_guest_vertical_cation/kt40/Nw}{19}
\setval{case/tzvp/lnci16_molmus_guest_vertical_cation/kt40/gn}{0.0}
\setval{case/tzvp/lnci16_molmus_guest_vertical_cation/kt40/gsw}{0.0}
\setval{case/tzvp/lnci16_molmus_guest_vertical_cation/kt40/nao}{4304}
\setval{case/tzvp/lnci16_molmus_guest_vertical_cation/kt40/status}{converged}
\setval{case/tzvp/lnci16_molmus_guest_vertical_cation/kt40/t}{3655}
\setval{case/tzvp/lnci16_molmus_guest_vertical_cation/kt40/tfirst}{142}
\setval{case/tzvp/lnci16_molmus_guest_vertical_cation/kt40/tfock}{3405}
\setval{case/tzvp/lnci16_molmus_guest_vertical_cation/kt40/th}{1.0}
\setval{case/tzvp/lnci16_molmus_guest_vertical_cation/kt40/tlast}{54}
\setval{case/tzvp/lnci16_molmus_guest_vertical_cation/kt40/tnonfock}{250}
\setval{case/tzvp/pah_acene16_triplet/diis/E}{-2534.5835}
\setval{case/tzvp/pah_acene16_triplet/diis/N}{36}
\setval{case/tzvp/pah_acene16_triplet/diis/gn}{0.0}
\setval{case/tzvp/pah_acene16_triplet/diis/nao}{2262}
\setval{case/tzvp/pah_acene16_triplet/diis/status}{converged}
\setval{case/tzvp/pah_acene16_triplet/diis/t}{920}
\setval{case/tzvp/pah_acene16_triplet/diis/tfirst}{34}
\setval{case/tzvp/pah_acene16_triplet/diis/tfock}{914}
\setval{case/tzvp/pah_acene16_triplet/diis/th}{0.3}
\setval{case/tzvp/pah_acene16_triplet/diis/tlast}{18}
\setval{case/tzvp/pah_acene16_triplet/diis/tnonfock}{6}
\setval{case/tzvp/pah_acene16_triplet/kt40/E}{-2534.5835}
\setval{case/tzvp/pah_acene16_triplet/kt40/N}{17}
\setval{case/tzvp/pah_acene16_triplet/kt40/Nn}{10}
\setval{case/tzvp/pah_acene16_triplet/kt40/Nw}{7}
\setval{case/tzvp/pah_acene16_triplet/kt40/gn}{0.0}
\setval{case/tzvp/pah_acene16_triplet/kt40/gsw}{0.0}
\setval{case/tzvp/pah_acene16_triplet/kt40/nao}{2262}
\setval{case/tzvp/pah_acene16_triplet/kt40/status}{converged}
\setval{case/tzvp/pah_acene16_triplet/kt40/t}{508}
\setval{case/tzvp/pah_acene16_triplet/kt40/tfirst}{34}
\setval{case/tzvp/pah_acene16_triplet/kt40/tfock}{486}
\setval{case/tzvp/pah_acene16_triplet/kt40/th}{0.1}
\setval{case/tzvp/pah_acene16_triplet/kt40/tlast}{18}
\setval{case/tzvp/pah_acene16_triplet/kt40/tnonfock}{22}
\setval{case/tzvp/pah_acene20_triplet/diis/E}{-3148.6028}
\setval{case/tzvp/pah_acene20_triplet/diis/N}{39}
\setval{case/tzvp/pah_acene20_triplet/diis/gn}{0.0}
\setval{case/tzvp/pah_acene20_triplet/diis/nao}{2806}
\setval{case/tzvp/pah_acene20_triplet/diis/status}{converged}
\setval{case/tzvp/pah_acene20_triplet/diis/t}{1476}
\setval{case/tzvp/pah_acene20_triplet/diis/tfirst}{57}
\setval{case/tzvp/pah_acene20_triplet/diis/tfock}{1466}
\setval{case/tzvp/pah_acene20_triplet/diis/th}{0.4}
\setval{case/tzvp/pah_acene20_triplet/diis/tlast}{25}
\setval{case/tzvp/pah_acene20_triplet/diis/tnonfock}{10}
\setval{case/tzvp/pah_acene20_triplet/kt40/E}{-3148.6028}
\setval{case/tzvp/pah_acene20_triplet/kt40/N}{18}
\setval{case/tzvp/pah_acene20_triplet/kt40/Nn}{11}
\setval{case/tzvp/pah_acene20_triplet/kt40/Nw}{7}
\setval{case/tzvp/pah_acene20_triplet/kt40/gn}{0.0}
\setval{case/tzvp/pah_acene20_triplet/kt40/gsw}{0.0}
\setval{case/tzvp/pah_acene20_triplet/kt40/nao}{2806}
\setval{case/tzvp/pah_acene20_triplet/kt40/status}{converged}
\setval{case/tzvp/pah_acene20_triplet/kt40/t}{820}
\setval{case/tzvp/pah_acene20_triplet/kt40/tfirst}{50}
\setval{case/tzvp/pah_acene20_triplet/kt40/tfock}{767}
\setval{case/tzvp/pah_acene20_triplet/kt40/th}{0.2}
\setval{case/tzvp/pah_acene20_triplet/kt40/tlast}{24}
\setval{case/tzvp/pah_acene20_triplet/kt40/tnonfock}{53}
\setval{case/tzvp/pah_acene8_triplet/diis/E}{-1306.5680}
\setval{case/tzvp/pah_acene8_triplet/diis/N}{20}
\setval{case/tzvp/pah_acene8_triplet/diis/gn}{0.0}
\setval{case/tzvp/pah_acene8_triplet/diis/nao}{1174}
\setval{case/tzvp/pah_acene8_triplet/diis/status}{converged}
\setval{case/tzvp/pah_acene8_triplet/diis/t}{166}
\setval{case/tzvp/pah_acene8_triplet/diis/tfirst}{10}
\setval{case/tzvp/pah_acene8_triplet/diis/tfock}{165}
\setval{case/tzvp/pah_acene8_triplet/diis/th}{0.0}
\setval{case/tzvp/pah_acene8_triplet/diis/tlast}{7}
\setval{case/tzvp/pah_acene8_triplet/diis/tnonfock}{1}
\setval{case/tzvp/pah_acene8_triplet/kt40/E}{-1306.5680}
\setval{case/tzvp/pah_acene8_triplet/kt40/N}{14}
\setval{case/tzvp/pah_acene8_triplet/kt40/Nn}{8}
\setval{case/tzvp/pah_acene8_triplet/kt40/Nw}{6}
\setval{case/tzvp/pah_acene8_triplet/kt40/gn}{0.0}
\setval{case/tzvp/pah_acene8_triplet/kt40/gsw}{0.0}
\setval{case/tzvp/pah_acene8_triplet/kt40/nao}{1174}
\setval{case/tzvp/pah_acene8_triplet/kt40/status}{converged}
\setval{case/tzvp/pah_acene8_triplet/kt40/t}{128}
\setval{case/tzvp/pah_acene8_triplet/kt40/tfirst}{10}
\setval{case/tzvp/pah_acene8_triplet/kt40/tfock}{122}
\setval{case/tzvp/pah_acene8_triplet/kt40/th}{0.0}
\setval{case/tzvp/pah_acene8_triplet/kt40/tlast}{6}
\setval{case/tzvp/pah_acene8_triplet/kt40/tnonfock}{7}
\setval{case/tzvp/pah_triangulene3_triplet/diis/E}{-844.8940}
\setval{case/tzvp/pah_triangulene3_triplet/diis/N}{20}
\setval{case/tzvp/pah_triangulene3_triplet/diis/gn}{0.0}
\setval{case/tzvp/pah_triangulene3_triplet/diis/nao}{754}
\setval{case/tzvp/pah_triangulene3_triplet/diis/status}{converged}
\setval{case/tzvp/pah_triangulene3_triplet/diis/t}{108}
\setval{case/tzvp/pah_triangulene3_triplet/diis/tfirst}{6}
\setval{case/tzvp/pah_triangulene3_triplet/diis/tfock}{107}
\setval{case/tzvp/pah_triangulene3_triplet/diis/th}{0.0}
\setval{case/tzvp/pah_triangulene3_triplet/diis/tlast}{4}
\setval{case/tzvp/pah_triangulene3_triplet/diis/tnonfock}{1}
\setval{case/tzvp/pah_triangulene3_triplet/kt40/E}{-844.8940}
\setval{case/tzvp/pah_triangulene3_triplet/kt40/N}{14}
\setval{case/tzvp/pah_triangulene3_triplet/kt40/Nn}{8}
\setval{case/tzvp/pah_triangulene3_triplet/kt40/Nw}{6}
\setval{case/tzvp/pah_triangulene3_triplet/kt40/gn}{0.0}
\setval{case/tzvp/pah_triangulene3_triplet/kt40/gsw}{0.0}
\setval{case/tzvp/pah_triangulene3_triplet/kt40/nao}{754}
\setval{case/tzvp/pah_triangulene3_triplet/kt40/status}{converged}
\setval{case/tzvp/pah_triangulene3_triplet/kt40/t}{89}
\setval{case/tzvp/pah_triangulene3_triplet/kt40/tfirst}{6}
\setval{case/tzvp/pah_triangulene3_triplet/kt40/tfock}{77}
\setval{case/tzvp/pah_triangulene3_triplet/kt40/th}{0.0}
\setval{case/tzvp/pah_triangulene3_triplet/kt40/tlast}{4}
\setval{case/tzvp/pah_triangulene3_triplet/kt40/tnonfock}{12}
\setval{case/tzvp/pah_triangulene7_hs/diis/E}{-2984.7076}
\setval{case/tzvp/pah_triangulene7_hs/diis/N}{26}
\setval{case/tzvp/pah_triangulene7_hs/diis/gn}{0.0}
\setval{case/tzvp/pah_triangulene7_hs/diis/nao}{2562}
\setval{case/tzvp/pah_triangulene7_hs/diis/status}{converged}
\setval{case/tzvp/pah_triangulene7_hs/diis/t}{1661}
\setval{case/tzvp/pah_triangulene7_hs/diis/tfirst}{93}
\setval{case/tzvp/pah_triangulene7_hs/diis/tfock}{1656}
\setval{case/tzvp/pah_triangulene7_hs/diis/th}{0.5}
\setval{case/tzvp/pah_triangulene7_hs/diis/tlast}{37}
\setval{case/tzvp/pah_triangulene7_hs/diis/tnonfock}{6}
\setval{case/tzvp/pah_triangulene7_hs/kt40/E}{-2984.7076}
\setval{case/tzvp/pah_triangulene7_hs/kt40/N}{16}
\setval{case/tzvp/pah_triangulene7_hs/kt40/Nn}{9}
\setval{case/tzvp/pah_triangulene7_hs/kt40/Nw}{7}
\setval{case/tzvp/pah_triangulene7_hs/kt40/gn}{0.0}
\setval{case/tzvp/pah_triangulene7_hs/kt40/gsw}{0.0}
\setval{case/tzvp/pah_triangulene7_hs/kt40/nao}{2562}
\setval{case/tzvp/pah_triangulene7_hs/kt40/status}{converged}
\setval{case/tzvp/pah_triangulene7_hs/kt40/t}{1182}
\setval{case/tzvp/pah_triangulene7_hs/kt40/tfirst}{94}
\setval{case/tzvp/pah_triangulene7_hs/kt40/tfock}{1154}
\setval{case/tzvp/pah_triangulene7_hs/kt40/th}{0.3}
\setval{case/tzvp/pah_triangulene7_hs/kt40/tlast}{40}
\setval{case/tzvp/pah_triangulene7_hs/kt40/tnonfock}{28}
\setval{case/tzvp/pah_triangulene8_hs/diis/E}{-3710.0986}
\setval{case/tzvp/pah_triangulene8_hs/diis/N}{28}
\setval{case/tzvp/pah_triangulene8_hs/diis/gn}{0.0}
\setval{case/tzvp/pah_triangulene8_hs/diis/nao}{3169}
\setval{case/tzvp/pah_triangulene8_hs/diis/status}{converged}
\setval{case/tzvp/pah_triangulene8_hs/diis/t}{2875}
\setval{case/tzvp/pah_triangulene8_hs/diis/tfirst}{154}
\setval{case/tzvp/pah_triangulene8_hs/diis/tfock}{2866}
\setval{case/tzvp/pah_triangulene8_hs/diis/th}{0.8}
\setval{case/tzvp/pah_triangulene8_hs/diis/tlast}{63}
\setval{case/tzvp/pah_triangulene8_hs/diis/tnonfock}{10}
\setval{case/tzvp/pah_triangulene8_hs/kt40/E}{-3710.0986}
\setval{case/tzvp/pah_triangulene8_hs/kt40/N}{16}
\setval{case/tzvp/pah_triangulene8_hs/kt40/Nn}{9}
\setval{case/tzvp/pah_triangulene8_hs/kt40/Nw}{7}
\setval{case/tzvp/pah_triangulene8_hs/kt40/gn}{0.0}
\setval{case/tzvp/pah_triangulene8_hs/kt40/gsw}{0.0}
\setval{case/tzvp/pah_triangulene8_hs/kt40/nao}{3169}
\setval{case/tzvp/pah_triangulene8_hs/kt40/status}{converged}
\setval{case/tzvp/pah_triangulene8_hs/kt40/t}{1960}
\setval{case/tzvp/pah_triangulene8_hs/kt40/tfirst}{164}
\setval{case/tzvp/pah_triangulene8_hs/kt40/tfock}{1898}
\setval{case/tzvp/pah_triangulene8_hs/kt40/th}{0.5}
\setval{case/tzvp/pah_triangulene8_hs/kt40/tlast}{65}
\setval{case/tzvp/pah_triangulene8_hs/kt40/tnonfock}{62}
\setval{case/tzvp/pcluster_pn_hs/diis/N}{401}
\setval{case/tzvp/pcluster_pn_hs/diis/gn}{104.1}
\setval{case/tzvp/pcluster_pn_hs/diis/nao}{2357}
\setval{case/tzvp/pcluster_pn_hs/diis/status}{not converged}
\setval{case/tzvp/pcluster_pn_hs/diis/t}{32532}
\setval{case/tzvp/pcluster_pn_hs/diis/tfirst}{66}
\setval{case/tzvp/pcluster_pn_hs/diis/tfock}{32464}
\setval{case/tzvp/pcluster_pn_hs/diis/th}{9.0}
\setval{case/tzvp/pcluster_pn_hs/diis/tlast}{79}
\setval{case/tzvp/pcluster_pn_hs/diis/tnonfock}{68}
\setval{case/tzvp/pcluster_pn_hs/kt40/N}{801}
\setval{case/tzvp/pcluster_pn_hs/kt40/Nn}{400}
\setval{case/tzvp/pcluster_pn_hs/kt40/Nw}{401}
\setval{case/tzvp/pcluster_pn_hs/kt40/gn}{73.6}
\setval{case/tzvp/pcluster_pn_hs/kt40/gsw}{80.8}
\setval{case/tzvp/pcluster_pn_hs/kt40/nao}{2357}
\setval{case/tzvp/pcluster_pn_hs/kt40/status}{not converged}
\setval{case/tzvp/pcluster_pn_hs/kt40/t}{63744}
\setval{case/tzvp/pcluster_pn_hs/kt40/tfirst}{66}
\setval{case/tzvp/pcluster_pn_hs/kt40/tfock}{62340}
\setval{case/tzvp/pcluster_pn_hs/kt40/th}{17.7}
\setval{case/tzvp/pcluster_pn_hs/kt40/tlast}{74}
\setval{case/tzvp/pcluster_pn_hs/kt40/tnonfock}{1404}
\setval{case/tzvp/pcluster_synthetic_hs/diis/N}{401}
\setval{case/tzvp/pcluster_synthetic_hs/diis/gn}{0.0}
\setval{case/tzvp/pcluster_synthetic_hs/diis/nao}{2867}
\setval{case/tzvp/pcluster_synthetic_hs/diis/status}{not converged}
\setval{case/tzvp/pcluster_synthetic_hs/diis/t}{38946}
\setval{case/tzvp/pcluster_synthetic_hs/diis/tfirst}{135}
\setval{case/tzvp/pcluster_synthetic_hs/diis/tfock}{38839}
\setval{case/tzvp/pcluster_synthetic_hs/diis/th}{10.8}
\setval{case/tzvp/pcluster_synthetic_hs/diis/tlast}{68}
\setval{case/tzvp/pcluster_synthetic_hs/diis/tnonfock}{107}
\setval{case/tzvp/pcluster_synthetic_hs/kt40/E}{-17795.2993}
\setval{case/tzvp/pcluster_synthetic_hs/kt40/N}{138}
\setval{case/tzvp/pcluster_synthetic_hs/kt40/Nn}{57}
\setval{case/tzvp/pcluster_synthetic_hs/kt40/Nw}{81}
\setval{case/tzvp/pcluster_synthetic_hs/kt40/gn}{0.0}
\setval{case/tzvp/pcluster_synthetic_hs/kt40/gsw}{0.0}
\setval{case/tzvp/pcluster_synthetic_hs/kt40/nao}{2867}
\setval{case/tzvp/pcluster_synthetic_hs/kt40/status}{converged}
\setval{case/tzvp/pcluster_synthetic_hs/kt40/t}{17580}
\setval{case/tzvp/pcluster_synthetic_hs/kt40/tfirst}{135}
\setval{case/tzvp/pcluster_synthetic_hs/kt40/tfock}{17218}
\setval{case/tzvp/pcluster_synthetic_hs/kt40/th}{4.9}
\setval{case/tzvp/pcluster_synthetic_hs/kt40/tlast}{50}
\setval{case/tzvp/pcluster_synthetic_hs/kt40/tnonfock}{363}
\setval{case/tzvp/rost61_m11/diis/E}{-2289.4786}
\setval{case/tzvp/rost61_m11/diis/N}{25}
\setval{case/tzvp/rost61_m11/diis/gn}{0.0}
\setval{case/tzvp/rost61_m11/diis/nao}{598}
\setval{case/tzvp/rost61_m11/diis/status}{converged}
\setval{case/tzvp/rost61_m11/diis/t}{425}
\setval{case/tzvp/rost61_m11/diis/tfirst}{18}
\setval{case/tzvp/rost61_m11/diis/tfock}{424}
\setval{case/tzvp/rost61_m11/diis/th}{0.1}
\setval{case/tzvp/rost61_m11/diis/tlast}{15}
\setval{case/tzvp/rost61_m11/diis/tnonfock}{1}
\setval{case/tzvp/rost61_m11/kt40/E}{-2289.4786}
\setval{case/tzvp/rost61_m11/kt40/N}{18}
\setval{case/tzvp/rost61_m11/kt40/Nn}{10}
\setval{case/tzvp/rost61_m11/kt40/Nw}{8}
\setval{case/tzvp/rost61_m11/kt40/gn}{0.0}
\setval{case/tzvp/rost61_m11/kt40/gsw}{0.0}
\setval{case/tzvp/rost61_m11/kt40/nao}{598}
\setval{case/tzvp/rost61_m11/kt40/status}{converged}
\setval{case/tzvp/rost61_m11/kt40/t}{320}
\setval{case/tzvp/rost61_m11/kt40/tfirst}{19}
\setval{case/tzvp/rost61_m11/kt40/tfock}{311}
\setval{case/tzvp/rost61_m11/kt40/th}{0.1}
\setval{case/tzvp/rost61_m11/kt40/tlast}{16}
\setval{case/tzvp/rost61_m11/kt40/tnonfock}{9}
\setval{case/tzvp/rost61_m150/diis/E}{-3379.2882}
\setval{case/tzvp/rost61_m150/diis/N}{23}
\setval{case/tzvp/rost61_m150/diis/gn}{0.0}
\setval{case/tzvp/rost61_m150/diis/nao}{1242}
\setval{case/tzvp/rost61_m150/diis/status}{converged}
\setval{case/tzvp/rost61_m150/diis/t}{663}
\setval{case/tzvp/rost61_m150/diis/tfirst}{31}
\setval{case/tzvp/rost61_m150/diis/tfock}{661}
\setval{case/tzvp/rost61_m150/diis/th}{0.2}
\setval{case/tzvp/rost61_m150/diis/tlast}{20}
\setval{case/tzvp/rost61_m150/diis/tnonfock}{2}
\setval{case/tzvp/rost61_m150/kt40/E}{-3379.2882}
\setval{case/tzvp/rost61_m150/kt40/N}{17}
\setval{case/tzvp/rost61_m150/kt40/Nn}{9}
\setval{case/tzvp/rost61_m150/kt40/Nw}{8}
\setval{case/tzvp/rost61_m150/kt40/gn}{0.0}
\setval{case/tzvp/rost61_m150/kt40/gsw}{0.0}
\setval{case/tzvp/rost61_m150/kt40/nao}{1242}
\setval{case/tzvp/rost61_m150/kt40/status}{converged}
\setval{case/tzvp/rost61_m150/kt40/t}{495}
\setval{case/tzvp/rost61_m150/kt40/tfirst}{31}
\setval{case/tzvp/rost61_m150/kt40/tfock}{484}
\setval{case/tzvp/rost61_m150/kt40/th}{0.1}
\setval{case/tzvp/rost61_m150/kt40/tlast}{21}
\setval{case/tzvp/rost61_m150/kt40/tnonfock}{11}
\setval{case/tzvp/rost61_m19/diis/E}{-2331.0469}
\setval{case/tzvp/rost61_m19/diis/N}{62}
\setval{case/tzvp/rost61_m19/diis/gn}{0.0}
\setval{case/tzvp/rost61_m19/diis/nao}{717}
\setval{case/tzvp/rost61_m19/diis/status}{converged}
\setval{case/tzvp/rost61_m19/diis/t}{662}
\setval{case/tzvp/rost61_m19/diis/tfirst}{12}
\setval{case/tzvp/rost61_m19/diis/tfock}{660}
\setval{case/tzvp/rost61_m19/diis/th}{0.2}
\setval{case/tzvp/rost61_m19/diis/tlast}{9}
\setval{case/tzvp/rost61_m19/diis/tnonfock}{2}
\setval{case/tzvp/rost61_m19/kt40/E}{-2331.0469}
\setval{case/tzvp/rost61_m19/kt40/N}{36}
\setval{case/tzvp/rost61_m19/kt40/Nn}{14}
\setval{case/tzvp/rost61_m19/kt40/Nw}{22}
\setval{case/tzvp/rost61_m19/kt40/gn}{0.0}
\setval{case/tzvp/rost61_m19/kt40/gsw}{0.0}
\setval{case/tzvp/rost61_m19/kt40/nao}{717}
\setval{case/tzvp/rost61_m19/kt40/status}{converged}
\setval{case/tzvp/rost61_m19/kt40/t}{413}
\setval{case/tzvp/rost61_m19/kt40/tfirst}{12}
\setval{case/tzvp/rost61_m19/kt40/tfock}{401}
\setval{case/tzvp/rost61_m19/kt40/th}{0.1}
\setval{case/tzvp/rost61_m19/kt40/tlast}{9}
\setval{case/tzvp/rost61_m19/kt40/tnonfock}{11}
\setval{case/tzvp/rost61_m30/diis/E}{-6284.7399}
\setval{case/tzvp/rost61_m30/diis/N}{26}
\setval{case/tzvp/rost61_m30/diis/gn}{0.0}
\setval{case/tzvp/rost61_m30/diis/nao}{326}
\setval{case/tzvp/rost61_m30/diis/status}{converged}
\setval{case/tzvp/rost61_m30/diis/t}{292}
\setval{case/tzvp/rost61_m30/diis/tfirst}{12}
\setval{case/tzvp/rost61_m30/diis/tfock}{291}
\setval{case/tzvp/rost61_m30/diis/th}{0.1}
\setval{case/tzvp/rost61_m30/diis/tlast}{12}
\setval{case/tzvp/rost61_m30/diis/tnonfock}{1}
\setval{case/tzvp/rost61_m30/kt40/E}{-6284.7399}
\setval{case/tzvp/rost61_m30/kt40/N}{20}
\setval{case/tzvp/rost61_m30/kt40/Nn}{13}
\setval{case/tzvp/rost61_m30/kt40/Nw}{7}
\setval{case/tzvp/rost61_m30/kt40/gn}{0.0}
\setval{case/tzvp/rost61_m30/kt40/gsw}{0.0}
\setval{case/tzvp/rost61_m30/kt40/nao}{326}
\setval{case/tzvp/rost61_m30/kt40/status}{converged}
\setval{case/tzvp/rost61_m30/kt40/t}{267}
\setval{case/tzvp/rost61_m30/kt40/tfirst}{11}
\setval{case/tzvp/rost61_m30/kt40/tfock}{253}
\setval{case/tzvp/rost61_m30/kt40/th}{0.1}
\setval{case/tzvp/rost61_m30/kt40/tlast}{10}
\setval{case/tzvp/rost61_m30/kt40/tnonfock}{15}
\setval{case/tzvp/rost61_m49/diis/E}{-2329.1056}
\setval{case/tzvp/rost61_m49/diis/N}{32}
\setval{case/tzvp/rost61_m49/diis/gn}{0.0}
\setval{case/tzvp/rost61_m49/diis/nao}{618}
\setval{case/tzvp/rost61_m49/diis/status}{converged}
\setval{case/tzvp/rost61_m49/diis/t}{360}
\setval{case/tzvp/rost61_m49/diis/tfirst}{11}
\setval{case/tzvp/rost61_m49/diis/tfock}{359}
\setval{case/tzvp/rost61_m49/diis/th}{0.1}
\setval{case/tzvp/rost61_m49/diis/tlast}{9}
\setval{case/tzvp/rost61_m49/diis/tnonfock}{1}
\setval{case/tzvp/rost61_m49/kt40/E}{-2329.1056}
\setval{case/tzvp/rost61_m49/kt40/N}{22}
\setval{case/tzvp/rost61_m49/kt40/Nn}{11}
\setval{case/tzvp/rost61_m49/kt40/Nw}{11}
\setval{case/tzvp/rost61_m49/kt40/gn}{0.0}
\setval{case/tzvp/rost61_m49/kt40/gsw}{0.0}
\setval{case/tzvp/rost61_m49/kt40/nao}{618}
\setval{case/tzvp/rost61_m49/kt40/status}{converged}
\setval{case/tzvp/rost61_m49/kt40/t}{241}
\setval{case/tzvp/rost61_m49/kt40/tfirst}{12}
\setval{case/tzvp/rost61_m49/kt40/tfock}{232}
\setval{case/tzvp/rost61_m49/kt40/th}{0.1}
\setval{case/tzvp/rost61_m49/kt40/tlast}{9}
\setval{case/tzvp/rost61_m49/kt40/tnonfock}{9}
\setval{case/tzvp/rost61_m7/diis/E}{-2132.4044}
\setval{case/tzvp/rost61_m7/diis/N}{20}
\setval{case/tzvp/rost61_m7/diis/gn}{0.0}
\setval{case/tzvp/rost61_m7/diis/nao}{426}
\setval{case/tzvp/rost61_m7/diis/status}{converged}
\setval{case/tzvp/rost61_m7/diis/t}{310}
\setval{case/tzvp/rost61_m7/diis/tfirst}{16}
\setval{case/tzvp/rost61_m7/diis/tfock}{309}
\setval{case/tzvp/rost61_m7/diis/th}{0.1}
\setval{case/tzvp/rost61_m7/diis/tlast}{13}
\setval{case/tzvp/rost61_m7/diis/tnonfock}{1}
\setval{case/tzvp/rost61_m7/kt40/E}{-2132.4044}
\setval{case/tzvp/rost61_m7/kt40/N}{16}
\setval{case/tzvp/rost61_m7/kt40/Nn}{8}
\setval{case/tzvp/rost61_m7/kt40/Nw}{8}
\setval{case/tzvp/rost61_m7/kt40/gn}{0.0}
\setval{case/tzvp/rost61_m7/kt40/gsw}{0.0}
\setval{case/tzvp/rost61_m7/kt40/nao}{426}
\setval{case/tzvp/rost61_m7/kt40/status}{converged}
\setval{case/tzvp/rost61_m7/kt40/t}{252}
\setval{case/tzvp/rost61_m7/kt40/tfirst}{17}
\setval{case/tzvp/rost61_m7/kt40/tfock}{245}
\setval{case/tzvp/rost61_m7/kt40/th}{0.1}
\setval{case/tzvp/rost61_m7/kt40/tlast}{13}
\setval{case/tzvp/rost61_m7/kt40/tnonfock}{7}
\setval{case/tzvp/s12l_4a_radical_anion/diis/E}{-4585.8545}
\setval{case/tzvp/s12l_4a_radical_anion/diis/N}{28}
\setval{case/tzvp/s12l_4a_radical_anion/diis/gn}{0.0}
\setval{case/tzvp/s12l_4a_radical_anion/diis/nao}{3888}
\setval{case/tzvp/s12l_4a_radical_anion/diis/status}{converged}
\setval{case/tzvp/s12l_4a_radical_anion/diis/t}{6766}
\setval{case/tzvp/s12l_4a_radical_anion/diis/tfirst}{396}
\setval{case/tzvp/s12l_4a_radical_anion/diis/tfock}{6749}
\setval{case/tzvp/s12l_4a_radical_anion/diis/th}{1.9}
\setval{case/tzvp/s12l_4a_radical_anion/diis/tlast}{132}
\setval{case/tzvp/s12l_4a_radical_anion/diis/tnonfock}{17}
\setval{case/tzvp/s12l_4a_radical_anion/kt40/E}{-4585.8545}
\setval{case/tzvp/s12l_4a_radical_anion/kt40/N}{16}
\setval{case/tzvp/s12l_4a_radical_anion/kt40/Nn}{8}
\setval{case/tzvp/s12l_4a_radical_anion/kt40/Nw}{8}
\setval{case/tzvp/s12l_4a_radical_anion/kt40/gn}{0.0}
\setval{case/tzvp/s12l_4a_radical_anion/kt40/gsw}{0.0}
\setval{case/tzvp/s12l_4a_radical_anion/kt40/nao}{3888}
\setval{case/tzvp/s12l_4a_radical_anion/kt40/status}{converged}
\setval{case/tzvp/s12l_4a_radical_anion/kt40/t}{4829}
\setval{case/tzvp/s12l_4a_radical_anion/kt40/tfirst}{395}
\setval{case/tzvp/s12l_4a_radical_anion/kt40/tfock}{4718}
\setval{case/tzvp/s12l_4a_radical_anion/kt40/th}{1.3}
\setval{case/tzvp/s12l_4a_radical_anion/kt40/tlast}{134}
\setval{case/tzvp/s12l_4a_radical_anion/kt40/tnonfock}{111}
\setval{case/tzvp/s30l_01_di/diis/E}{-2295.1749}
\setval{case/tzvp/s30l_01_di/diis/N}{20}
\setval{case/tzvp/s30l_01_di/diis/gn}{0.0}
\setval{case/tzvp/s30l_01_di/diis/nao}{2002}
\setval{case/tzvp/s30l_01_di/diis/status}{converged}
\setval{case/tzvp/s30l_01_di/diis/t}{737}
\setval{case/tzvp/s30l_01_di/diis/tfirst}{52}
\setval{case/tzvp/s30l_01_di/diis/tfock}{735}
\setval{case/tzvp/s30l_01_di/diis/th}{0.2}
\setval{case/tzvp/s30l_01_di/diis/tlast}{18}
\setval{case/tzvp/s30l_01_di/diis/tnonfock}{1}
\setval{case/tzvp/s30l_01_di/kt40/E}{-2295.1749}
\setval{case/tzvp/s30l_01_di/kt40/N}{14}
\setval{case/tzvp/s30l_01_di/kt40/Nn}{6}
\setval{case/tzvp/s30l_01_di/kt40/Nw}{8}
\setval{case/tzvp/s30l_01_di/kt40/gn}{0.0}
\setval{case/tzvp/s30l_01_di/kt40/gsw}{0.0}
\setval{case/tzvp/s30l_01_di/kt40/nao}{2002}
\setval{case/tzvp/s30l_01_di/kt40/status}{converged}
\setval{case/tzvp/s30l_01_di/kt40/t}{592}
\setval{case/tzvp/s30l_01_di/kt40/tfirst}{52}
\setval{case/tzvp/s30l_01_di/kt40/tfock}{581}
\setval{case/tzvp/s30l_01_di/kt40/th}{0.2}
\setval{case/tzvp/s30l_01_di/kt40/tlast}{19}
\setval{case/tzvp/s30l_01_di/kt40/tnonfock}{11}
\setval{case/tzvp/s30l_05_di/diis/E}{-3021.7596}
\setval{case/tzvp/s30l_05_di/diis/N}{24}
\setval{case/tzvp/s30l_05_di/diis/gn}{0.0}
\setval{case/tzvp/s30l_05_di/diis/nao}{2325}
\setval{case/tzvp/s30l_05_di/diis/status}{converged}
\setval{case/tzvp/s30l_05_di/diis/t}{1152}
\setval{case/tzvp/s30l_05_di/diis/tfirst}{72}
\setval{case/tzvp/s30l_05_di/diis/tfock}{1150}
\setval{case/tzvp/s30l_05_di/diis/th}{0.3}
\setval{case/tzvp/s30l_05_di/diis/tlast}{20}
\setval{case/tzvp/s30l_05_di/diis/tnonfock}{2}
\setval{case/tzvp/s30l_05_di/kt40/E}{-3021.7596}
\setval{case/tzvp/s30l_05_di/kt40/N}{17}
\setval{case/tzvp/s30l_05_di/kt40/Nn}{7}
\setval{case/tzvp/s30l_05_di/kt40/Nw}{10}
\setval{case/tzvp/s30l_05_di/kt40/gn}{0.0}
\setval{case/tzvp/s30l_05_di/kt40/gsw}{0.0}
\setval{case/tzvp/s30l_05_di/kt40/nao}{2325}
\setval{case/tzvp/s30l_05_di/kt40/status}{converged}
\setval{case/tzvp/s30l_05_di/kt40/t}{945}
\setval{case/tzvp/s30l_05_di/kt40/tfirst}{72}
\setval{case/tzvp/s30l_05_di/kt40/tfock}{931}
\setval{case/tzvp/s30l_05_di/kt40/th}{0.3}
\setval{case/tzvp/s30l_05_di/kt40/tlast}{23}
\setval{case/tzvp/s30l_05_di/kt40/tnonfock}{14}
\setval{case/tzvp/s30l_10_di/diis/E}{-4966.5915}
\setval{case/tzvp/s30l_10_di/diis/N}{23}
\setval{case/tzvp/s30l_10_di/diis/gn}{0.0}
\setval{case/tzvp/s30l_10_di/diis/nao}{4198}
\setval{case/tzvp/s30l_10_di/diis/status}{converged}
\setval{case/tzvp/s30l_10_di/diis/t}{6087}
\setval{case/tzvp/s30l_10_di/diis/tfirst}{418}
\setval{case/tzvp/s30l_10_di/diis/tfock}{6078}
\setval{case/tzvp/s30l_10_di/diis/th}{1.7}
\setval{case/tzvp/s30l_10_di/diis/tlast}{118}
\setval{case/tzvp/s30l_10_di/diis/tnonfock}{9}
\setval{case/tzvp/s30l_10_di/kt40/E}{-4966.5915}
\setval{case/tzvp/s30l_10_di/kt40/N}{14}
\setval{case/tzvp/s30l_10_di/kt40/Nn}{6}
\setval{case/tzvp/s30l_10_di/kt40/Nw}{8}
\setval{case/tzvp/s30l_10_di/kt40/gn}{0.0}
\setval{case/tzvp/s30l_10_di/kt40/gsw}{0.0}
\setval{case/tzvp/s30l_10_di/kt40/nao}{4198}
\setval{case/tzvp/s30l_10_di/kt40/status}{converged}
\setval{case/tzvp/s30l_10_di/kt40/t}{4559}
\setval{case/tzvp/s30l_10_di/kt40/tfirst}{418}
\setval{case/tzvp/s30l_10_di/kt40/tfock}{4503}
\setval{case/tzvp/s30l_10_di/kt40/th}{1.3}
\setval{case/tzvp/s30l_10_di/kt40/tlast}{125}
\setval{case/tzvp/s30l_10_di/kt40/tnonfock}{56}
\setval{case/tzvp/s30l_11_di/diis/E}{-8180.8253}
\setval{case/tzvp/s30l_11_di/diis/N}{21}
\setval{case/tzvp/s30l_11_di/diis/gn}{0.0}
\setval{case/tzvp/s30l_11_di/diis/nao}{3900}
\setval{case/tzvp/s30l_11_di/diis/status}{converged}
\setval{case/tzvp/s30l_11_di/diis/t}{5220}
\setval{case/tzvp/s30l_11_di/diis/tfirst}{394}
\setval{case/tzvp/s30l_11_di/diis/tfock}{5214}
\setval{case/tzvp/s30l_11_di/diis/th}{1.5}
\setval{case/tzvp/s30l_11_di/diis/tlast}{111}
\setval{case/tzvp/s30l_11_di/diis/tnonfock}{6}
\setval{case/tzvp/s30l_11_di/kt40/E}{-8180.8253}
\setval{case/tzvp/s30l_11_di/kt40/N}{14}
\setval{case/tzvp/s30l_11_di/kt40/Nn}{6}
\setval{case/tzvp/s30l_11_di/kt40/Nw}{8}
\setval{case/tzvp/s30l_11_di/kt40/gn}{0.0}
\setval{case/tzvp/s30l_11_di/kt40/gsw}{0.0}
\setval{case/tzvp/s30l_11_di/kt40/nao}{3900}
\setval{case/tzvp/s30l_11_di/kt40/status}{converged}
\setval{case/tzvp/s30l_11_di/kt40/t}{4164}
\setval{case/tzvp/s30l_11_di/kt40/tfirst}{388}
\setval{case/tzvp/s30l_11_di/kt40/tfock}{4122}
\setval{case/tzvp/s30l_11_di/kt40/th}{1.2}
\setval{case/tzvp/s30l_11_di/kt40/tlast}{116}
\setval{case/tzvp/s30l_11_di/kt40/tnonfock}{43}
\setval{case/tzvp/s30l_11_di_vertical_cation/diis/E}{-8180.5783}
\setval{case/tzvp/s30l_11_di_vertical_cation/diis/N}{47}
\setval{case/tzvp/s30l_11_di_vertical_cation/diis/gn}{0.0}
\setval{case/tzvp/s30l_11_di_vertical_cation/diis/nao}{3900}
\setval{case/tzvp/s30l_11_di_vertical_cation/diis/status}{converged}
\setval{case/tzvp/s30l_11_di_vertical_cation/diis/t}{13540}
\setval{case/tzvp/s30l_11_di_vertical_cation/diis/tfirst}{455}
\setval{case/tzvp/s30l_11_di_vertical_cation/diis/tfock}{13510}
\setval{case/tzvp/s30l_11_di_vertical_cation/diis/th}{3.8}
\setval{case/tzvp/s30l_11_di_vertical_cation/diis/tlast}{166}
\setval{case/tzvp/s30l_11_di_vertical_cation/diis/tnonfock}{30}
\setval{case/tzvp/s30l_11_di_vertical_cation/kt40/E}{-8180.5783}
\setval{case/tzvp/s30l_11_di_vertical_cation/kt40/N}{21}
\setval{case/tzvp/s30l_11_di_vertical_cation/kt40/Nn}{12}
\setval{case/tzvp/s30l_11_di_vertical_cation/kt40/Nw}{9}
\setval{case/tzvp/s30l_11_di_vertical_cation/kt40/gn}{0.0}
\setval{case/tzvp/s30l_11_di_vertical_cation/kt40/gsw}{0.0}
\setval{case/tzvp/s30l_11_di_vertical_cation/kt40/nao}{3900}
\setval{case/tzvp/s30l_11_di_vertical_cation/kt40/status}{converged}
\setval{case/tzvp/s30l_11_di_vertical_cation/kt40/t}{7245}
\setval{case/tzvp/s30l_11_di_vertical_cation/kt40/tfirst}{455}
\setval{case/tzvp/s30l_11_di_vertical_cation/kt40/tfock}{7076}
\setval{case/tzvp/s30l_11_di_vertical_cation/kt40/th}{2.0}
\setval{case/tzvp/s30l_11_di_vertical_cation/kt40/tlast}{153}
\setval{case/tzvp/s30l_11_di_vertical_cation/kt40/tnonfock}{169}
\setval{case/tzvp/s30l_12_di/diis/E}{-8561.6542}
\setval{case/tzvp/s30l_12_di/diis/N}{22}
\setval{case/tzvp/s30l_12_di/diis/gn}{0.0}
\setval{case/tzvp/s30l_12_di/diis/nao}{4210}
\setval{case/tzvp/s30l_12_di/diis/status}{converged}
\setval{case/tzvp/s30l_12_di/diis/t}{6464}
\setval{case/tzvp/s30l_12_di/diis/tfirst}{459}
\setval{case/tzvp/s30l_12_di/diis/tfock}{6457}
\setval{case/tzvp/s30l_12_di/diis/th}{1.8}
\setval{case/tzvp/s30l_12_di/diis/tlast}{130}
\setval{case/tzvp/s30l_12_di/diis/tnonfock}{8}
\setval{case/tzvp/s30l_12_di/kt40/E}{-8561.6542}
\setval{case/tzvp/s30l_12_di/kt40/N}{14}
\setval{case/tzvp/s30l_12_di/kt40/Nn}{6}
\setval{case/tzvp/s30l_12_di/kt40/Nw}{8}
\setval{case/tzvp/s30l_12_di/kt40/gn}{0.0}
\setval{case/tzvp/s30l_12_di/kt40/gsw}{0.0}
\setval{case/tzvp/s30l_12_di/kt40/nao}{4210}
\setval{case/tzvp/s30l_12_di/kt40/status}{converged}
\setval{case/tzvp/s30l_12_di/kt40/t}{4943}
\setval{case/tzvp/s30l_12_di/kt40/tfirst}{460}
\setval{case/tzvp/s30l_12_di/kt40/tfock}{4889}
\setval{case/tzvp/s30l_12_di/kt40/th}{1.4}
\setval{case/tzvp/s30l_12_di/kt40/tlast}{139}
\setval{case/tzvp/s30l_12_di/kt40/tnonfock}{54}
\setval{case/tzvp/s30l_25_di/diis/E}{-3223.6264}
\setval{case/tzvp/s30l_25_di/diis/N}{19}
\setval{case/tzvp/s30l_25_di/diis/gn}{0.0}
\setval{case/tzvp/s30l_25_di/diis/nao}{2902}
\setval{case/tzvp/s30l_25_di/diis/status}{converged}
\setval{case/tzvp/s30l_25_di/diis/t}{1136}
\setval{case/tzvp/s30l_25_di/diis/tfirst}{88}
\setval{case/tzvp/s30l_25_di/diis/tfock}{1134}
\setval{case/tzvp/s30l_25_di/diis/th}{0.3}
\setval{case/tzvp/s30l_25_di/diis/tlast}{25}
\setval{case/tzvp/s30l_25_di/diis/tnonfock}{3}
\setval{case/tzvp/s30l_25_di/kt40/E}{-3223.6264}
\setval{case/tzvp/s30l_25_di/kt40/N}{14}
\setval{case/tzvp/s30l_25_di/kt40/Nn}{6}
\setval{case/tzvp/s30l_25_di/kt40/Nw}{8}
\setval{case/tzvp/s30l_25_di/kt40/gn}{0.0}
\setval{case/tzvp/s30l_25_di/kt40/gsw}{0.0}
\setval{case/tzvp/s30l_25_di/kt40/nao}{2902}
\setval{case/tzvp/s30l_25_di/kt40/status}{converged}
\setval{case/tzvp/s30l_25_di/kt40/t}{969}
\setval{case/tzvp/s30l_25_di/kt40/tfirst}{90}
\setval{case/tzvp/s30l_25_di/kt40/tfock}{949}
\setval{case/tzvp/s30l_25_di/kt40/th}{0.3}
\setval{case/tzvp/s30l_25_di/kt40/tlast}{30}
\setval{case/tzvp/s30l_25_di/kt40/tnonfock}{20}
\setval{case/tzvp/user_identified6/diis/E}{-3757.3212}
\setval{case/tzvp/user_identified6/diis/N}{19}
\setval{case/tzvp/user_identified6/diis/gn}{0.0}
\setval{case/tzvp/user_identified6/diis/nao}{3445}
\setval{case/tzvp/user_identified6/diis/status}{converged}
\setval{case/tzvp/user_identified6/diis/t}{1857}
\setval{case/tzvp/user_identified6/diis/tfirst}{147}
\setval{case/tzvp/user_identified6/diis/tfock}{1853}
\setval{case/tzvp/user_identified6/diis/th}{0.5}
\setval{case/tzvp/user_identified6/diis/tlast}{54}
\setval{case/tzvp/user_identified6/diis/tnonfock}{4}
\setval{case/tzvp/user_identified6/kt40/E}{-3757.3212}
\setval{case/tzvp/user_identified6/kt40/N}{14}
\setval{case/tzvp/user_identified6/kt40/Nn}{6}
\setval{case/tzvp/user_identified6/kt40/Nw}{8}
\setval{case/tzvp/user_identified6/kt40/gn}{0.0}
\setval{case/tzvp/user_identified6/kt40/gsw}{0.0}
\setval{case/tzvp/user_identified6/kt40/nao}{3445}
\setval{case/tzvp/user_identified6/kt40/status}{converged}
\setval{case/tzvp/user_identified6/kt40/t}{1575}
\setval{case/tzvp/user_identified6/kt40/tfirst}{148}
\setval{case/tzvp/user_identified6/kt40/tfock}{1544}
\setval{case/tzvp/user_identified6/kt40/th}{0.4}
\setval{case/tzvp/user_identified6/kt40/tlast}{44}
\setval{case/tzvp/user_identified6/kt40/tnonfock}{32}
\setval{case/tzvpd/gmt_amino20x4_asp_xau/diis/E}{-683.9455}
\setval{case/tzvpd/gmt_amino20x4_asp_xau/diis/N}{18}
\setval{case/tzvpd/gmt_amino20x4_asp_xau/diis/gn}{0.0}
\setval{case/tzvpd/gmt_amino20x4_asp_xau/diis/nao}{601}
\setval{case/tzvpd/gmt_amino20x4_asp_xau/diis/status}{converged}
\setval{case/tzvpd/gmt_amino20x4_asp_xau/diis/t}{48}
\setval{case/tzvpd/gmt_amino20x4_asp_xau/diis/tfirst}{3}
\setval{case/tzvpd/gmt_amino20x4_asp_xau/diis/tfock}{47}
\setval{case/tzvpd/gmt_amino20x4_asp_xau/diis/th}{0.0}
\setval{case/tzvpd/gmt_amino20x4_asp_xau/diis/tlast}{2}
\setval{case/tzvpd/gmt_amino20x4_asp_xau/diis/tnonfock}{0}
\setval{case/tzvpd/gmt_amino20x4_asp_xau/kt15/E}{-683.9455}
\setval{case/tzvpd/gmt_amino20x4_asp_xau/kt15/N}{13}
\setval{case/tzvpd/gmt_amino20x4_asp_xau/kt15/Nn}{6}
\setval{case/tzvpd/gmt_amino20x4_asp_xau/kt15/Nw}{7}
\setval{case/tzvpd/gmt_amino20x4_asp_xau/kt15/gn}{0.0}
\setval{case/tzvpd/gmt_amino20x4_asp_xau/kt15/gsw}{0.0}
\setval{case/tzvpd/gmt_amino20x4_asp_xau/kt15/nao}{601}
\setval{case/tzvpd/gmt_amino20x4_asp_xau/kt15/status}{converged}
\setval{case/tzvpd/gmt_amino20x4_asp_xau/kt15/t}{37}
\setval{case/tzvpd/gmt_amino20x4_asp_xau/kt15/tfirst}{3}
\setval{case/tzvpd/gmt_amino20x4_asp_xau/kt15/tfock}{35}
\setval{case/tzvpd/gmt_amino20x4_asp_xau/kt15/th}{0.0}
\setval{case/tzvpd/gmt_amino20x4_asp_xau/kt15/tlast}{2}
\setval{case/tzvpd/gmt_amino20x4_asp_xau/kt15/tnonfock}{2}
\setval{case/tzvpd/gmt_amino20x4_asp_xau/kt40/E}{-683.9455}
\setval{case/tzvpd/gmt_amino20x4_asp_xau/kt40/N}{13}
\setval{case/tzvpd/gmt_amino20x4_asp_xau/kt40/Nn}{6}
\setval{case/tzvpd/gmt_amino20x4_asp_xau/kt40/Nw}{7}
\setval{case/tzvpd/gmt_amino20x4_asp_xau/kt40/gn}{0.0}
\setval{case/tzvpd/gmt_amino20x4_asp_xau/kt40/gsw}{0.0}
\setval{case/tzvpd/gmt_amino20x4_asp_xau/kt40/nao}{601}
\setval{case/tzvpd/gmt_amino20x4_asp_xau/kt40/status}{converged}
\setval{case/tzvpd/gmt_amino20x4_asp_xau/kt40/t}{38}
\setval{case/tzvpd/gmt_amino20x4_asp_xau/kt40/tfirst}{3}
\setval{case/tzvpd/gmt_amino20x4_asp_xau/kt40/tfock}{35}
\setval{case/tzvpd/gmt_amino20x4_asp_xau/kt40/th}{0.0}
\setval{case/tzvpd/gmt_amino20x4_asp_xau/kt40/tlast}{2}
\setval{case/tzvpd/gmt_amino20x4_asp_xau/kt40/tnonfock}{2}
\setval{case/tzvpd/gmt_amino20x4_asp_xau/kt8/E}{-683.9455}
\setval{case/tzvpd/gmt_amino20x4_asp_xau/kt8/N}{13}
\setval{case/tzvpd/gmt_amino20x4_asp_xau/kt8/Nn}{6}
\setval{case/tzvpd/gmt_amino20x4_asp_xau/kt8/Nw}{7}
\setval{case/tzvpd/gmt_amino20x4_asp_xau/kt8/gn}{0.0}
\setval{case/tzvpd/gmt_amino20x4_asp_xau/kt8/gsw}{0.0}
\setval{case/tzvpd/gmt_amino20x4_asp_xau/kt8/nao}{601}
\setval{case/tzvpd/gmt_amino20x4_asp_xau/kt8/status}{converged}
\setval{case/tzvpd/gmt_amino20x4_asp_xau/kt8/t}{37}
\setval{case/tzvpd/gmt_amino20x4_asp_xau/kt8/tfirst}{3}
\setval{case/tzvpd/gmt_amino20x4_asp_xau/kt8/tfock}{35}
\setval{case/tzvpd/gmt_amino20x4_asp_xau/kt8/th}{0.0}
\setval{case/tzvpd/gmt_amino20x4_asp_xau/kt8/tlast}{2}
\setval{case/tzvpd/gmt_amino20x4_asp_xau/kt8/tnonfock}{2}
\setval{case/tzvpd/gmt_c60iso_1/diis/E}{-2284.3832}
\setval{case/tzvpd/gmt_c60iso_1/diis/N}{42}
\setval{case/tzvpd/gmt_c60iso_1/diis/gn}{0.0}
\setval{case/tzvpd/gmt_c60iso_1/diis/nao}{2220}
\setval{case/tzvpd/gmt_c60iso_1/diis/status}{converged}
\setval{case/tzvpd/gmt_c60iso_1/diis/t}{6427}
\setval{case/tzvpd/gmt_c60iso_1/diis/tfirst}{202}
\setval{case/tzvpd/gmt_c60iso_1/diis/tfock}{6421}
\setval{case/tzvpd/gmt_c60iso_1/diis/th}{1.8}
\setval{case/tzvpd/gmt_c60iso_1/diis/tlast}{151}
\setval{case/tzvpd/gmt_c60iso_1/diis/tnonfock}{6}
\setval{case/tzvpd/gmt_c60iso_1/kt15/E}{-2284.3832}
\setval{case/tzvpd/gmt_c60iso_1/kt15/N}{10}
\setval{case/tzvpd/gmt_c60iso_1/kt15/Nn}{5}
\setval{case/tzvpd/gmt_c60iso_1/kt15/Nw}{5}
\setval{case/tzvpd/gmt_c60iso_1/kt15/gn}{0.0}
\setval{case/tzvpd/gmt_c60iso_1/kt15/gsw}{0.0}
\setval{case/tzvpd/gmt_c60iso_1/kt15/nao}{2220}
\setval{case/tzvpd/gmt_c60iso_1/kt15/status}{converged}
\setval{case/tzvpd/gmt_c60iso_1/kt15/t}{1820}
\setval{case/tzvpd/gmt_c60iso_1/kt15/tfirst}{201}
\setval{case/tzvpd/gmt_c60iso_1/kt15/tfock}{1815}
\setval{case/tzvpd/gmt_c60iso_1/kt15/th}{0.5}
\setval{case/tzvpd/gmt_c60iso_1/kt15/tlast}{146}
\setval{case/tzvpd/gmt_c60iso_1/kt15/tnonfock}{5}
\setval{case/tzvpd/gmt_c60iso_1/kt40/E}{-2284.3832}
\setval{case/tzvpd/gmt_c60iso_1/kt40/N}{10}
\setval{case/tzvpd/gmt_c60iso_1/kt40/Nn}{5}
\setval{case/tzvpd/gmt_c60iso_1/kt40/Nw}{5}
\setval{case/tzvpd/gmt_c60iso_1/kt40/gn}{0.0}
\setval{case/tzvpd/gmt_c60iso_1/kt40/gsw}{0.0}
\setval{case/tzvpd/gmt_c60iso_1/kt40/nao}{2220}
\setval{case/tzvpd/gmt_c60iso_1/kt40/status}{converged}
\setval{case/tzvpd/gmt_c60iso_1/kt40/t}{1824}
\setval{case/tzvpd/gmt_c60iso_1/kt40/tfirst}{201}
\setval{case/tzvpd/gmt_c60iso_1/kt40/tfock}{1817}
\setval{case/tzvpd/gmt_c60iso_1/kt40/th}{0.5}
\setval{case/tzvpd/gmt_c60iso_1/kt40/tlast}{144}
\setval{case/tzvpd/gmt_c60iso_1/kt40/tnonfock}{7}
\setval{case/tzvpd/gmt_c60iso_1/kt8/E}{-2284.3832}
\setval{case/tzvpd/gmt_c60iso_1/kt8/N}{10}
\setval{case/tzvpd/gmt_c60iso_1/kt8/Nn}{5}
\setval{case/tzvpd/gmt_c60iso_1/kt8/Nw}{5}
\setval{case/tzvpd/gmt_c60iso_1/kt8/gn}{0.0}
\setval{case/tzvpd/gmt_c60iso_1/kt8/gsw}{0.0}
\setval{case/tzvpd/gmt_c60iso_1/kt8/nao}{2220}
\setval{case/tzvpd/gmt_c60iso_1/kt8/status}{converged}
\setval{case/tzvpd/gmt_c60iso_1/kt8/t}{1816}
\setval{case/tzvpd/gmt_c60iso_1/kt8/tfirst}{201}
\setval{case/tzvpd/gmt_c60iso_1/kt8/tfock}{1810}
\setval{case/tzvpd/gmt_c60iso_1/kt8/th}{0.5}
\setval{case/tzvpd/gmt_c60iso_1/kt8/tlast}{144}
\setval{case/tzvpd/gmt_c60iso_1/kt8/tnonfock}{5}
\setval{case/tzvpd/gmt_dc13_c20bowl/diis/E}{-760.8621}
\setval{case/tzvpd/gmt_dc13_c20bowl/diis/N}{15}
\setval{case/tzvpd/gmt_dc13_c20bowl/diis/gn}{0.0}
\setval{case/tzvpd/gmt_dc13_c20bowl/diis/nao}{740}
\setval{case/tzvpd/gmt_dc13_c20bowl/diis/status}{converged}
\setval{case/tzvpd/gmt_dc13_c20bowl/diis/t}{77}
\setval{case/tzvpd/gmt_dc13_c20bowl/diis/tfirst}{6}
\setval{case/tzvpd/gmt_dc13_c20bowl/diis/tfock}{77}
\setval{case/tzvpd/gmt_dc13_c20bowl/diis/th}{0.0}
\setval{case/tzvpd/gmt_dc13_c20bowl/diis/tlast}{4}
\setval{case/tzvpd/gmt_dc13_c20bowl/diis/tnonfock}{0}
\setval{case/tzvpd/gmt_dc13_c20bowl/kt15/E}{-760.8621}
\setval{case/tzvpd/gmt_dc13_c20bowl/kt15/N}{12}
\setval{case/tzvpd/gmt_dc13_c20bowl/kt15/Nn}{6}
\setval{case/tzvpd/gmt_dc13_c20bowl/kt15/Nw}{6}
\setval{case/tzvpd/gmt_dc13_c20bowl/kt15/gn}{0.0}
\setval{case/tzvpd/gmt_dc13_c20bowl/kt15/gsw}{0.0}
\setval{case/tzvpd/gmt_dc13_c20bowl/kt15/nao}{740}
\setval{case/tzvpd/gmt_dc13_c20bowl/kt15/status}{converged}
\setval{case/tzvpd/gmt_dc13_c20bowl/kt15/t}{66}
\setval{case/tzvpd/gmt_dc13_c20bowl/kt15/tfirst}{6}
\setval{case/tzvpd/gmt_dc13_c20bowl/kt15/tfock}{64}
\setval{case/tzvpd/gmt_dc13_c20bowl/kt15/th}{0.0}
\setval{case/tzvpd/gmt_dc13_c20bowl/kt15/tlast}{4}
\setval{case/tzvpd/gmt_dc13_c20bowl/kt15/tnonfock}{2}
\setval{case/tzvpd/gmt_dc13_c20bowl/kt40/E}{-760.8621}
\setval{case/tzvpd/gmt_dc13_c20bowl/kt40/N}{12}
\setval{case/tzvpd/gmt_dc13_c20bowl/kt40/Nn}{6}
\setval{case/tzvpd/gmt_dc13_c20bowl/kt40/Nw}{6}
\setval{case/tzvpd/gmt_dc13_c20bowl/kt40/gn}{0.0}
\setval{case/tzvpd/gmt_dc13_c20bowl/kt40/gsw}{0.0}
\setval{case/tzvpd/gmt_dc13_c20bowl/kt40/nao}{740}
\setval{case/tzvpd/gmt_dc13_c20bowl/kt40/status}{converged}
\setval{case/tzvpd/gmt_dc13_c20bowl/kt40/t}{67}
\setval{case/tzvpd/gmt_dc13_c20bowl/kt40/tfirst}{6}
\setval{case/tzvpd/gmt_dc13_c20bowl/kt40/tfock}{64}
\setval{case/tzvpd/gmt_dc13_c20bowl/kt40/th}{0.0}
\setval{case/tzvpd/gmt_dc13_c20bowl/kt40/tlast}{4}
\setval{case/tzvpd/gmt_dc13_c20bowl/kt40/tnonfock}{2}
\setval{case/tzvpd/gmt_dc13_c20bowl/kt8/E}{-760.8621}
\setval{case/tzvpd/gmt_dc13_c20bowl/kt8/N}{12}
\setval{case/tzvpd/gmt_dc13_c20bowl/kt8/Nn}{6}
\setval{case/tzvpd/gmt_dc13_c20bowl/kt8/Nw}{6}
\setval{case/tzvpd/gmt_dc13_c20bowl/kt8/gn}{0.0}
\setval{case/tzvpd/gmt_dc13_c20bowl/kt8/gsw}{0.0}
\setval{case/tzvpd/gmt_dc13_c20bowl/kt8/nao}{740}
\setval{case/tzvpd/gmt_dc13_c20bowl/kt8/status}{converged}
\setval{case/tzvpd/gmt_dc13_c20bowl/kt8/t}{66}
\setval{case/tzvpd/gmt_dc13_c20bowl/kt8/tfirst}{6}
\setval{case/tzvpd/gmt_dc13_c20bowl/kt8/tfock}{64}
\setval{case/tzvpd/gmt_dc13_c20bowl/kt8/th}{0.0}
\setval{case/tzvpd/gmt_dc13_c20bowl/kt8/tlast}{4}
\setval{case/tzvpd/gmt_dc13_c20bowl/kt8/tnonfock}{2}
\setval{case/tzvpd/gmt_dc13_omcb/diis/E}{-471.2912}
\setval{case/tzvpd/gmt_dc13_omcb/diis/N}{12}
\setval{case/tzvpd/gmt_dc13_omcb/diis/gn}{0.0}
\setval{case/tzvpd/gmt_dc13_omcb/diis/nao}{660}
\setval{case/tzvpd/gmt_dc13_omcb/diis/status}{converged}
\setval{case/tzvpd/gmt_dc13_omcb/diis/t}{50}
\setval{case/tzvpd/gmt_dc13_omcb/diis/tfirst}{4}
\setval{case/tzvpd/gmt_dc13_omcb/diis/tfock}{49}
\setval{case/tzvpd/gmt_dc13_omcb/diis/th}{0.0}
\setval{case/tzvpd/gmt_dc13_omcb/diis/tlast}{4}
\setval{case/tzvpd/gmt_dc13_omcb/diis/tnonfock}{0}
\setval{case/tzvpd/gmt_dc13_omcb/kt15/E}{-471.2912}
\setval{case/tzvpd/gmt_dc13_omcb/kt15/N}{11}
\setval{case/tzvpd/gmt_dc13_omcb/kt15/Nn}{5}
\setval{case/tzvpd/gmt_dc13_omcb/kt15/Nw}{6}
\setval{case/tzvpd/gmt_dc13_omcb/kt15/gn}{0.0}
\setval{case/tzvpd/gmt_dc13_omcb/kt15/gsw}{0.0}
\setval{case/tzvpd/gmt_dc13_omcb/kt15/nao}{660}
\setval{case/tzvpd/gmt_dc13_omcb/kt15/status}{converged}
\setval{case/tzvpd/gmt_dc13_omcb/kt15/t}{48}
\setval{case/tzvpd/gmt_dc13_omcb/kt15/tfirst}{4}
\setval{case/tzvpd/gmt_dc13_omcb/kt15/tfock}{47}
\setval{case/tzvpd/gmt_dc13_omcb/kt15/th}{0.0}
\setval{case/tzvpd/gmt_dc13_omcb/kt15/tlast}{4}
\setval{case/tzvpd/gmt_dc13_omcb/kt15/tnonfock}{1}
\setval{case/tzvpd/gmt_dc13_omcb/kt40/E}{-471.2912}
\setval{case/tzvpd/gmt_dc13_omcb/kt40/N}{11}
\setval{case/tzvpd/gmt_dc13_omcb/kt40/Nn}{5}
\setval{case/tzvpd/gmt_dc13_omcb/kt40/Nw}{6}
\setval{case/tzvpd/gmt_dc13_omcb/kt40/gn}{0.0}
\setval{case/tzvpd/gmt_dc13_omcb/kt40/gsw}{0.0}
\setval{case/tzvpd/gmt_dc13_omcb/kt40/nao}{660}
\setval{case/tzvpd/gmt_dc13_omcb/kt40/status}{converged}
\setval{case/tzvpd/gmt_dc13_omcb/kt40/t}{51}
\setval{case/tzvpd/gmt_dc13_omcb/kt40/tfirst}{4}
\setval{case/tzvpd/gmt_dc13_omcb/kt40/tfock}{46}
\setval{case/tzvpd/gmt_dc13_omcb/kt40/th}{0.0}
\setval{case/tzvpd/gmt_dc13_omcb/kt40/tlast}{4}
\setval{case/tzvpd/gmt_dc13_omcb/kt40/tnonfock}{5}
\setval{case/tzvpd/gmt_dc13_omcb/kt8/E}{-471.2912}
\setval{case/tzvpd/gmt_dc13_omcb/kt8/N}{11}
\setval{case/tzvpd/gmt_dc13_omcb/kt8/Nn}{5}
\setval{case/tzvpd/gmt_dc13_omcb/kt8/Nw}{6}
\setval{case/tzvpd/gmt_dc13_omcb/kt8/gn}{0.0}
\setval{case/tzvpd/gmt_dc13_omcb/kt8/gsw}{0.0}
\setval{case/tzvpd/gmt_dc13_omcb/kt8/nao}{660}
\setval{case/tzvpd/gmt_dc13_omcb/kt8/status}{converged}
\setval{case/tzvpd/gmt_dc13_omcb/kt8/t}{47}
\setval{case/tzvpd/gmt_dc13_omcb/kt8/tfirst}{4}
\setval{case/tzvpd/gmt_dc13_omcb/kt8/tfock}{46}
\setval{case/tzvpd/gmt_dc13_omcb/kt8/th}{0.0}
\setval{case/tzvpd/gmt_dc13_omcb/kt8/tlast}{5}
\setval{case/tzvpd/gmt_dc13_omcb/kt8/tnonfock}{1}
\setval{case/tzvpd/gmt_g2rc_88/diis/E}{-155.8354}
\setval{case/tzvpd/gmt_g2rc_88/diis/N}{10}
\setval{case/tzvpd/gmt_g2rc_88/diis/gn}{0.0}
\setval{case/tzvpd/gmt_g2rc_88/diis/nao}{202}
\setval{case/tzvpd/gmt_g2rc_88/diis/status}{converged}
\setval{case/tzvpd/gmt_g2rc_88/diis/t}{7}
\setval{case/tzvpd/gmt_g2rc_88/diis/tfirst}{1}
\setval{case/tzvpd/gmt_g2rc_88/diis/tfock}{6}
\setval{case/tzvpd/gmt_g2rc_88/diis/th}{0.0}
\setval{case/tzvpd/gmt_g2rc_88/diis/tlast}{1}
\setval{case/tzvpd/gmt_g2rc_88/diis/tnonfock}{0}
\setval{case/tzvpd/gmt_g2rc_88/kt15/E}{-155.8354}
\setval{case/tzvpd/gmt_g2rc_88/kt15/N}{10}
\setval{case/tzvpd/gmt_g2rc_88/kt15/Nn}{6}
\setval{case/tzvpd/gmt_g2rc_88/kt15/Nw}{4}
\setval{case/tzvpd/gmt_g2rc_88/kt15/gn}{0.0}
\setval{case/tzvpd/gmt_g2rc_88/kt15/gsw}{0.0}
\setval{case/tzvpd/gmt_g2rc_88/kt15/nao}{202}
\setval{case/tzvpd/gmt_g2rc_88/kt15/status}{converged}
\setval{case/tzvpd/gmt_g2rc_88/kt15/t}{8}
\setval{case/tzvpd/gmt_g2rc_88/kt15/tfirst}{1}
\setval{case/tzvpd/gmt_g2rc_88/kt15/tfock}{7}
\setval{case/tzvpd/gmt_g2rc_88/kt15/th}{0.0}
\setval{case/tzvpd/gmt_g2rc_88/kt15/tlast}{1}
\setval{case/tzvpd/gmt_g2rc_88/kt15/tnonfock}{1}
\setval{case/tzvpd/gmt_g2rc_88/kt40/E}{-155.8354}
\setval{case/tzvpd/gmt_g2rc_88/kt40/N}{10}
\setval{case/tzvpd/gmt_g2rc_88/kt40/Nn}{6}
\setval{case/tzvpd/gmt_g2rc_88/kt40/Nw}{4}
\setval{case/tzvpd/gmt_g2rc_88/kt40/gn}{0.0}
\setval{case/tzvpd/gmt_g2rc_88/kt40/gsw}{0.0}
\setval{case/tzvpd/gmt_g2rc_88/kt40/nao}{202}
\setval{case/tzvpd/gmt_g2rc_88/kt40/status}{converged}
\setval{case/tzvpd/gmt_g2rc_88/kt40/t}{13}
\setval{case/tzvpd/gmt_g2rc_88/kt40/tfirst}{1}
\setval{case/tzvpd/gmt_g2rc_88/kt40/tfock}{6}
\setval{case/tzvpd/gmt_g2rc_88/kt40/th}{0.0}
\setval{case/tzvpd/gmt_g2rc_88/kt40/tlast}{1}
\setval{case/tzvpd/gmt_g2rc_88/kt40/tnonfock}{6}
\setval{case/tzvpd/gmt_g2rc_88/kt8/E}{-155.8354}
\setval{case/tzvpd/gmt_g2rc_88/kt8/N}{9}
\setval{case/tzvpd/gmt_g2rc_88/kt8/Nn}{5}
\setval{case/tzvpd/gmt_g2rc_88/kt8/Nw}{4}
\setval{case/tzvpd/gmt_g2rc_88/kt8/gn}{0.0}
\setval{case/tzvpd/gmt_g2rc_88/kt8/gsw}{0.0}
\setval{case/tzvpd/gmt_g2rc_88/kt8/nao}{202}
\setval{case/tzvpd/gmt_g2rc_88/kt8/status}{converged}
\setval{case/tzvpd/gmt_g2rc_88/kt8/t}{7}
\setval{case/tzvpd/gmt_g2rc_88/kt8/tfirst}{1}
\setval{case/tzvpd/gmt_g2rc_88/kt8/tfock}{6}
\setval{case/tzvpd/gmt_g2rc_88/kt8/th}{0.0}
\setval{case/tzvpd/gmt_g2rc_88/kt8/tlast}{1}
\setval{case/tzvpd/gmt_g2rc_88/kt8/tnonfock}{1}
\setval{case/tzvpd/gmt_idisp_pc22/diis/E}{-618.7679}
\setval{case/tzvpd/gmt_idisp_pc22/diis/N}{13}
\setval{case/tzvpd/gmt_idisp_pc22/diis/gn}{0.0}
\setval{case/tzvpd/gmt_idisp_pc22/diis/nao}{736}
\setval{case/tzvpd/gmt_idisp_pc22/diis/status}{converged}
\setval{case/tzvpd/gmt_idisp_pc22/diis/t}{71}
\setval{case/tzvpd/gmt_idisp_pc22/diis/tfirst}{6}
\setval{case/tzvpd/gmt_idisp_pc22/diis/tfock}{71}
\setval{case/tzvpd/gmt_idisp_pc22/diis/th}{0.0}
\setval{case/tzvpd/gmt_idisp_pc22/diis/tlast}{5}
\setval{case/tzvpd/gmt_idisp_pc22/diis/tnonfock}{0}
\setval{case/tzvpd/gmt_idisp_pc22/kt15/E}{-618.7679}
\setval{case/tzvpd/gmt_idisp_pc22/kt15/N}{11}
\setval{case/tzvpd/gmt_idisp_pc22/kt15/Nn}{5}
\setval{case/tzvpd/gmt_idisp_pc22/kt15/Nw}{6}
\setval{case/tzvpd/gmt_idisp_pc22/kt15/gn}{0.0}
\setval{case/tzvpd/gmt_idisp_pc22/kt15/gsw}{0.0}
\setval{case/tzvpd/gmt_idisp_pc22/kt15/nao}{736}
\setval{case/tzvpd/gmt_idisp_pc22/kt15/status}{converged}
\setval{case/tzvpd/gmt_idisp_pc22/kt15/t}{65}
\setval{case/tzvpd/gmt_idisp_pc22/kt15/tfirst}{6}
\setval{case/tzvpd/gmt_idisp_pc22/kt15/tfock}{64}
\setval{case/tzvpd/gmt_idisp_pc22/kt15/th}{0.0}
\setval{case/tzvpd/gmt_idisp_pc22/kt15/tlast}{5}
\setval{case/tzvpd/gmt_idisp_pc22/kt15/tnonfock}{2}
\setval{case/tzvpd/gmt_idisp_pc22/kt40/E}{-618.7679}
\setval{case/tzvpd/gmt_idisp_pc22/kt40/N}{11}
\setval{case/tzvpd/gmt_idisp_pc22/kt40/Nn}{5}
\setval{case/tzvpd/gmt_idisp_pc22/kt40/Nw}{6}
\setval{case/tzvpd/gmt_idisp_pc22/kt40/gn}{0.0}
\setval{case/tzvpd/gmt_idisp_pc22/kt40/gsw}{0.0}
\setval{case/tzvpd/gmt_idisp_pc22/kt40/nao}{736}
\setval{case/tzvpd/gmt_idisp_pc22/kt40/status}{converged}
\setval{case/tzvpd/gmt_idisp_pc22/kt40/t}{67}
\setval{case/tzvpd/gmt_idisp_pc22/kt40/tfirst}{6}
\setval{case/tzvpd/gmt_idisp_pc22/kt40/tfock}{62}
\setval{case/tzvpd/gmt_idisp_pc22/kt40/th}{0.0}
\setval{case/tzvpd/gmt_idisp_pc22/kt40/tlast}{5}
\setval{case/tzvpd/gmt_idisp_pc22/kt40/tnonfock}{5}
\setval{case/tzvpd/gmt_idisp_pc22/kt8/E}{-618.7679}
\setval{case/tzvpd/gmt_idisp_pc22/kt8/N}{11}
\setval{case/tzvpd/gmt_idisp_pc22/kt8/Nn}{5}
\setval{case/tzvpd/gmt_idisp_pc22/kt8/Nw}{6}
\setval{case/tzvpd/gmt_idisp_pc22/kt8/gn}{0.0}
\setval{case/tzvpd/gmt_idisp_pc22/kt8/gsw}{0.0}
\setval{case/tzvpd/gmt_idisp_pc22/kt8/nao}{736}
\setval{case/tzvpd/gmt_idisp_pc22/kt8/status}{converged}
\setval{case/tzvpd/gmt_idisp_pc22/kt8/t}{65}
\setval{case/tzvpd/gmt_idisp_pc22/kt8/tfirst}{6}
\setval{case/tzvpd/gmt_idisp_pc22/kt8/tfock}{63}
\setval{case/tzvpd/gmt_idisp_pc22/kt8/th}{0.0}
\setval{case/tzvpd/gmt_idisp_pc22/kt8/tlast}{5}
\setval{case/tzvpd/gmt_idisp_pc22/kt8/tnonfock}{2}
\setval{case/tzvpd/gmt_isol24_i1p/diis/E}{-1315.6718}
\setval{case/tzvpd/gmt_isol24_i1p/diis/N}{18}
\setval{case/tzvpd/gmt_isol24_i1p/diis/gn}{0.0}
\setval{case/tzvpd/gmt_isol24_i1p/diis/nao}{1500}
\setval{case/tzvpd/gmt_isol24_i1p/diis/status}{converged}
\setval{case/tzvpd/gmt_isol24_i1p/diis/t}{578}
\setval{case/tzvpd/gmt_isol24_i1p/diis/tfirst}{39}
\setval{case/tzvpd/gmt_isol24_i1p/diis/tfock}{577}
\setval{case/tzvpd/gmt_isol24_i1p/diis/th}{0.2}
\setval{case/tzvpd/gmt_isol24_i1p/diis/tlast}{23}
\setval{case/tzvpd/gmt_isol24_i1p/diis/tnonfock}{1}
\setval{case/tzvpd/gmt_isol24_i1p/kt15/E}{-1315.6718}
\setval{case/tzvpd/gmt_isol24_i1p/kt15/N}{13}
\setval{case/tzvpd/gmt_isol24_i1p/kt15/Nn}{6}
\setval{case/tzvpd/gmt_isol24_i1p/kt15/Nw}{7}
\setval{case/tzvpd/gmt_isol24_i1p/kt15/gn}{0.0}
\setval{case/tzvpd/gmt_isol24_i1p/kt15/gsw}{0.0}
\setval{case/tzvpd/gmt_isol24_i1p/kt15/nao}{1500}
\setval{case/tzvpd/gmt_isol24_i1p/kt15/status}{converged}
\setval{case/tzvpd/gmt_isol24_i1p/kt15/t}{452}
\setval{case/tzvpd/gmt_isol24_i1p/kt15/tfirst}{39}
\setval{case/tzvpd/gmt_isol24_i1p/kt15/tfock}{449}
\setval{case/tzvpd/gmt_isol24_i1p/kt15/th}{0.1}
\setval{case/tzvpd/gmt_isol24_i1p/kt15/tlast}{24}
\setval{case/tzvpd/gmt_isol24_i1p/kt15/tnonfock}{3}
\setval{case/tzvpd/gmt_isol24_i1p/kt40/E}{-1315.6718}
\setval{case/tzvpd/gmt_isol24_i1p/kt40/N}{14}
\setval{case/tzvpd/gmt_isol24_i1p/kt40/Nn}{7}
\setval{case/tzvpd/gmt_isol24_i1p/kt40/Nw}{7}
\setval{case/tzvpd/gmt_isol24_i1p/kt40/gn}{0.0}
\setval{case/tzvpd/gmt_isol24_i1p/kt40/gsw}{0.0}
\setval{case/tzvpd/gmt_isol24_i1p/kt40/nao}{1500}
\setval{case/tzvpd/gmt_isol24_i1p/kt40/status}{converged}
\setval{case/tzvpd/gmt_isol24_i1p/kt40/t}{480}
\setval{case/tzvpd/gmt_isol24_i1p/kt40/tfirst}{39}
\setval{case/tzvpd/gmt_isol24_i1p/kt40/tfock}{471}
\setval{case/tzvpd/gmt_isol24_i1p/kt40/th}{0.1}
\setval{case/tzvpd/gmt_isol24_i1p/kt40/tlast}{22}
\setval{case/tzvpd/gmt_isol24_i1p/kt40/tnonfock}{8}
\setval{case/tzvpd/gmt_isol24_i1p/kt8/E}{-1315.6718}
\setval{case/tzvpd/gmt_isol24_i1p/kt8/N}{13}
\setval{case/tzvpd/gmt_isol24_i1p/kt8/Nn}{6}
\setval{case/tzvpd/gmt_isol24_i1p/kt8/Nw}{7}
\setval{case/tzvpd/gmt_isol24_i1p/kt8/gn}{0.0}
\setval{case/tzvpd/gmt_isol24_i1p/kt8/gsw}{0.0}
\setval{case/tzvpd/gmt_isol24_i1p/kt8/nao}{1500}
\setval{case/tzvpd/gmt_isol24_i1p/kt8/status}{converged}
\setval{case/tzvpd/gmt_isol24_i1p/kt8/t}{453}
\setval{case/tzvpd/gmt_isol24_i1p/kt8/tfirst}{39}
\setval{case/tzvpd/gmt_isol24_i1p/kt8/tfock}{449}
\setval{case/tzvpd/gmt_isol24_i1p/kt8/th}{0.1}
\setval{case/tzvpd/gmt_isol24_i1p/kt8/tlast}{25}
\setval{case/tzvpd/gmt_isol24_i1p/kt8/tnonfock}{4}
\setval{case/tzvpd/gmt_isol24_i7p/diis/E}{-854.6686}
\setval{case/tzvpd/gmt_isol24_i7p/diis/N}{15}
\setval{case/tzvpd/gmt_isol24_i7p/diis/gn}{0.0}
\setval{case/tzvpd/gmt_isol24_i7p/diis/nao}{1050}
\setval{case/tzvpd/gmt_isol24_i7p/diis/status}{converged}
\setval{case/tzvpd/gmt_isol24_i7p/diis/t}{136}
\setval{case/tzvpd/gmt_isol24_i7p/diis/tfirst}{11}
\setval{case/tzvpd/gmt_isol24_i7p/diis/tfock}{136}
\setval{case/tzvpd/gmt_isol24_i7p/diis/th}{0.0}
\setval{case/tzvpd/gmt_isol24_i7p/diis/tlast}{7}
\setval{case/tzvpd/gmt_isol24_i7p/diis/tnonfock}{1}
\setval{case/tzvpd/gmt_isol24_i7p/kt15/E}{-854.6686}
\setval{case/tzvpd/gmt_isol24_i7p/kt15/N}{12}
\setval{case/tzvpd/gmt_isol24_i7p/kt15/Nn}{5}
\setval{case/tzvpd/gmt_isol24_i7p/kt15/Nw}{7}
\setval{case/tzvpd/gmt_isol24_i7p/kt15/gn}{0.0}
\setval{case/tzvpd/gmt_isol24_i7p/kt15/gsw}{0.0}
\setval{case/tzvpd/gmt_isol24_i7p/kt15/nao}{1050}
\setval{case/tzvpd/gmt_isol24_i7p/kt15/status}{converged}
\setval{case/tzvpd/gmt_isol24_i7p/kt15/t}{116}
\setval{case/tzvpd/gmt_isol24_i7p/kt15/tfirst}{11}
\setval{case/tzvpd/gmt_isol24_i7p/kt15/tfock}{114}
\setval{case/tzvpd/gmt_isol24_i7p/kt15/th}{0.0}
\setval{case/tzvpd/gmt_isol24_i7p/kt15/tlast}{7}
\setval{case/tzvpd/gmt_isol24_i7p/kt15/tnonfock}{2}
\setval{case/tzvpd/gmt_isol24_i7p/kt40/E}{-854.6686}
\setval{case/tzvpd/gmt_isol24_i7p/kt40/N}{13}
\setval{case/tzvpd/gmt_isol24_i7p/kt40/Nn}{6}
\setval{case/tzvpd/gmt_isol24_i7p/kt40/Nw}{7}
\setval{case/tzvpd/gmt_isol24_i7p/kt40/gn}{0.0}
\setval{case/tzvpd/gmt_isol24_i7p/kt40/gsw}{0.0}
\setval{case/tzvpd/gmt_isol24_i7p/kt40/nao}{1050}
\setval{case/tzvpd/gmt_isol24_i7p/kt40/status}{converged}
\setval{case/tzvpd/gmt_isol24_i7p/kt40/t}{124}
\setval{case/tzvpd/gmt_isol24_i7p/kt40/tfirst}{11}
\setval{case/tzvpd/gmt_isol24_i7p/kt40/tfock}{121}
\setval{case/tzvpd/gmt_isol24_i7p/kt40/th}{0.0}
\setval{case/tzvpd/gmt_isol24_i7p/kt40/tlast}{7}
\setval{case/tzvpd/gmt_isol24_i7p/kt40/tnonfock}{3}
\setval{case/tzvpd/gmt_isol24_i7p/kt8/E}{-854.6686}
\setval{case/tzvpd/gmt_isol24_i7p/kt8/N}{12}
\setval{case/tzvpd/gmt_isol24_i7p/kt8/Nn}{5}
\setval{case/tzvpd/gmt_isol24_i7p/kt8/Nw}{7}
\setval{case/tzvpd/gmt_isol24_i7p/kt8/gn}{0.0}
\setval{case/tzvpd/gmt_isol24_i7p/kt8/gsw}{0.0}
\setval{case/tzvpd/gmt_isol24_i7p/kt8/nao}{1050}
\setval{case/tzvpd/gmt_isol24_i7p/kt8/status}{converged}
\setval{case/tzvpd/gmt_isol24_i7p/kt8/t}{116}
\setval{case/tzvpd/gmt_isol24_i7p/kt8/tfirst}{11}
\setval{case/tzvpd/gmt_isol24_i7p/kt8/tfock}{114}
\setval{case/tzvpd/gmt_isol24_i7p/kt8/th}{0.0}
\setval{case/tzvpd/gmt_isol24_i7p/kt8/tlast}{7}
\setval{case/tzvpd/gmt_isol24_i7p/kt8/tnonfock}{2}
\setval{case/tzvpd/gmt_rse43_e42/diis/E}{-284.2403}
\setval{case/tzvpd/gmt_rse43_e42/diis/N}{14}
\setval{case/tzvpd/gmt_rse43_e42/diis/gn}{0.0}
\setval{case/tzvpd/gmt_rse43_e42/diis/nao}{236}
\setval{case/tzvpd/gmt_rse43_e42/diis/status}{converged}
\setval{case/tzvpd/gmt_rse43_e42/diis/t}{11}
\setval{case/tzvpd/gmt_rse43_e42/diis/tfirst}{1}
\setval{case/tzvpd/gmt_rse43_e42/diis/tfock}{11}
\setval{case/tzvpd/gmt_rse43_e42/diis/th}{0.0}
\setval{case/tzvpd/gmt_rse43_e42/diis/tlast}{1}
\setval{case/tzvpd/gmt_rse43_e42/diis/tnonfock}{0}
\setval{case/tzvpd/gmt_rse43_e42/kt15/E}{-284.2403}
\setval{case/tzvpd/gmt_rse43_e42/kt15/N}{12}
\setval{case/tzvpd/gmt_rse43_e42/kt15/Nn}{6}
\setval{case/tzvpd/gmt_rse43_e42/kt15/Nw}{6}
\setval{case/tzvpd/gmt_rse43_e42/kt15/gn}{0.0}
\setval{case/tzvpd/gmt_rse43_e42/kt15/gsw}{0.0}
\setval{case/tzvpd/gmt_rse43_e42/kt15/nao}{236}
\setval{case/tzvpd/gmt_rse43_e42/kt15/status}{converged}
\setval{case/tzvpd/gmt_rse43_e42/kt15/t}{11}
\setval{case/tzvpd/gmt_rse43_e42/kt15/tfirst}{1}
\setval{case/tzvpd/gmt_rse43_e42/kt15/tfock}{10}
\setval{case/tzvpd/gmt_rse43_e42/kt15/th}{0.0}
\setval{case/tzvpd/gmt_rse43_e42/kt15/tlast}{1}
\setval{case/tzvpd/gmt_rse43_e42/kt15/tnonfock}{1}
\setval{case/tzvpd/gmt_rse43_e42/kt40/E}{-284.2403}
\setval{case/tzvpd/gmt_rse43_e42/kt40/N}{13}
\setval{case/tzvpd/gmt_rse43_e42/kt40/Nn}{7}
\setval{case/tzvpd/gmt_rse43_e42/kt40/Nw}{6}
\setval{case/tzvpd/gmt_rse43_e42/kt40/gn}{0.0}
\setval{case/tzvpd/gmt_rse43_e42/kt40/gsw}{0.0}
\setval{case/tzvpd/gmt_rse43_e42/kt40/nao}{236}
\setval{case/tzvpd/gmt_rse43_e42/kt40/status}{converged}
\setval{case/tzvpd/gmt_rse43_e42/kt40/t}{13}
\setval{case/tzvpd/gmt_rse43_e42/kt40/tfirst}{1}
\setval{case/tzvpd/gmt_rse43_e42/kt40/tfock}{11}
\setval{case/tzvpd/gmt_rse43_e42/kt40/th}{0.0}
\setval{case/tzvpd/gmt_rse43_e42/kt40/tlast}{1}
\setval{case/tzvpd/gmt_rse43_e42/kt40/tnonfock}{3}
\setval{case/tzvpd/gmt_rse43_e42/kt8/E}{-284.2403}
\setval{case/tzvpd/gmt_rse43_e42/kt8/N}{12}
\setval{case/tzvpd/gmt_rse43_e42/kt8/Nn}{6}
\setval{case/tzvpd/gmt_rse43_e42/kt8/Nw}{6}
\setval{case/tzvpd/gmt_rse43_e42/kt8/gn}{0.0}
\setval{case/tzvpd/gmt_rse43_e42/kt8/gsw}{0.0}
\setval{case/tzvpd/gmt_rse43_e42/kt8/nao}{236}
\setval{case/tzvpd/gmt_rse43_e42/kt8/status}{converged}
\setval{case/tzvpd/gmt_rse43_e42/kt8/t}{11}
\setval{case/tzvpd/gmt_rse43_e42/kt8/tfirst}{1}
\setval{case/tzvpd/gmt_rse43_e42/kt8/tfock}{10}
\setval{case/tzvpd/gmt_rse43_e42/kt8/th}{0.0}
\setval{case/tzvpd/gmt_rse43_e42/kt8/tlast}{1}
\setval{case/tzvpd/gmt_rse43_e42/kt8/tnonfock}{1}
\setval{case/tzvpd/gmt_rse43_p19/diis/E}{-156.4032}
\setval{case/tzvpd/gmt_rse43_p19/diis/N}{14}
\setval{case/tzvpd/gmt_rse43_p19/diis/gn}{0.0}
\setval{case/tzvpd/gmt_rse43_p19/diis/nao}{211}
\setval{case/tzvpd/gmt_rse43_p19/diis/status}{converged}
\setval{case/tzvpd/gmt_rse43_p19/diis/t}{24}
\setval{case/tzvpd/gmt_rse43_p19/diis/tfirst}{2}
\setval{case/tzvpd/gmt_rse43_p19/diis/tfock}{23}
\setval{case/tzvpd/gmt_rse43_p19/diis/th}{0.0}
\setval{case/tzvpd/gmt_rse43_p19/diis/tlast}{2}
\setval{case/tzvpd/gmt_rse43_p19/diis/tnonfock}{0}
\setval{case/tzvpd/gmt_rse43_p19/kt15/E}{-156.4032}
\setval{case/tzvpd/gmt_rse43_p19/kt15/N}{12}
\setval{case/tzvpd/gmt_rse43_p19/kt15/Nn}{8}
\setval{case/tzvpd/gmt_rse43_p19/kt15/Nw}{4}
\setval{case/tzvpd/gmt_rse43_p19/kt15/gn}{0.0}
\setval{case/tzvpd/gmt_rse43_p19/kt15/gsw}{0.0}
\setval{case/tzvpd/gmt_rse43_p19/kt15/nao}{211}
\setval{case/tzvpd/gmt_rse43_p19/kt15/status}{converged}
\setval{case/tzvpd/gmt_rse43_p19/kt15/t}{22}
\setval{case/tzvpd/gmt_rse43_p19/kt15/tfirst}{2}
\setval{case/tzvpd/gmt_rse43_p19/kt15/tfock}{20}
\setval{case/tzvpd/gmt_rse43_p19/kt15/th}{0.0}
\setval{case/tzvpd/gmt_rse43_p19/kt15/tlast}{2}
\setval{case/tzvpd/gmt_rse43_p19/kt15/tnonfock}{3}
\setval{case/tzvpd/gmt_rse43_p19/kt40/E}{-156.4032}
\setval{case/tzvpd/gmt_rse43_p19/kt40/N}{11}
\setval{case/tzvpd/gmt_rse43_p19/kt40/Nn}{7}
\setval{case/tzvpd/gmt_rse43_p19/kt40/Nw}{4}
\setval{case/tzvpd/gmt_rse43_p19/kt40/gn}{0.0}
\setval{case/tzvpd/gmt_rse43_p19/kt40/gsw}{0.0}
\setval{case/tzvpd/gmt_rse43_p19/kt40/nao}{211}
\setval{case/tzvpd/gmt_rse43_p19/kt40/status}{converged}
\setval{case/tzvpd/gmt_rse43_p19/kt40/t}{23}
\setval{case/tzvpd/gmt_rse43_p19/kt40/tfirst}{2}
\setval{case/tzvpd/gmt_rse43_p19/kt40/tfock}{18}
\setval{case/tzvpd/gmt_rse43_p19/kt40/th}{0.0}
\setval{case/tzvpd/gmt_rse43_p19/kt40/tlast}{2}
\setval{case/tzvpd/gmt_rse43_p19/kt40/tnonfock}{5}
\setval{case/tzvpd/gmt_rse43_p19/kt8/E}{-156.4032}
\setval{case/tzvpd/gmt_rse43_p19/kt8/N}{12}
\setval{case/tzvpd/gmt_rse43_p19/kt8/Nn}{8}
\setval{case/tzvpd/gmt_rse43_p19/kt8/Nw}{4}
\setval{case/tzvpd/gmt_rse43_p19/kt8/gn}{0.0}
\setval{case/tzvpd/gmt_rse43_p19/kt8/gsw}{0.0}
\setval{case/tzvpd/gmt_rse43_p19/kt8/nao}{211}
\setval{case/tzvpd/gmt_rse43_p19/kt8/status}{converged}
\setval{case/tzvpd/gmt_rse43_p19/kt8/t}{22}
\setval{case/tzvpd/gmt_rse43_p19/kt8/tfirst}{2}
\setval{case/tzvpd/gmt_rse43_p19/kt8/tfock}{20}
\setval{case/tzvpd/gmt_rse43_p19/kt8/th}{0.0}
\setval{case/tzvpd/gmt_rse43_p19/kt8/tlast}{2}
\setval{case/tzvpd/gmt_rse43_p19/kt8/tnonfock}{3}
\setval{case/tzvpd/gmt_rse43_p45/diis/E}{-196.9182}
\setval{case/tzvpd/gmt_rse43_p45/diis/N}{14}
\setval{case/tzvpd/gmt_rse43_p45/diis/gn}{0.0}
\setval{case/tzvpd/gmt_rse43_p45/diis/nao}{284}
\setval{case/tzvpd/gmt_rse43_p45/diis/status}{converged}
\setval{case/tzvpd/gmt_rse43_p45/diis/t}{14}
\setval{case/tzvpd/gmt_rse43_p45/diis/tfirst}{1}
\setval{case/tzvpd/gmt_rse43_p45/diis/tfock}{13}
\setval{case/tzvpd/gmt_rse43_p45/diis/th}{0.0}
\setval{case/tzvpd/gmt_rse43_p45/diis/tlast}{1}
\setval{case/tzvpd/gmt_rse43_p45/diis/tnonfock}{0}
\setval{case/tzvpd/gmt_rse43_p45/kt15/E}{-196.9182}
\setval{case/tzvpd/gmt_rse43_p45/kt15/N}{12}
\setval{case/tzvpd/gmt_rse43_p45/kt15/Nn}{7}
\setval{case/tzvpd/gmt_rse43_p45/kt15/Nw}{5}
\setval{case/tzvpd/gmt_rse43_p45/kt15/gn}{0.0}
\setval{case/tzvpd/gmt_rse43_p45/kt15/gsw}{0.0}
\setval{case/tzvpd/gmt_rse43_p45/kt15/nao}{284}
\setval{case/tzvpd/gmt_rse43_p45/kt15/status}{converged}
\setval{case/tzvpd/gmt_rse43_p45/kt15/t}{14}
\setval{case/tzvpd/gmt_rse43_p45/kt15/tfirst}{1}
\setval{case/tzvpd/gmt_rse43_p45/kt15/tfock}{12}
\setval{case/tzvpd/gmt_rse43_p45/kt15/th}{0.0}
\setval{case/tzvpd/gmt_rse43_p45/kt15/tlast}{1}
\setval{case/tzvpd/gmt_rse43_p45/kt15/tnonfock}{2}
\setval{case/tzvpd/gmt_rse43_p45/kt40/E}{-196.9182}
\setval{case/tzvpd/gmt_rse43_p45/kt40/N}{12}
\setval{case/tzvpd/gmt_rse43_p45/kt40/Nn}{7}
\setval{case/tzvpd/gmt_rse43_p45/kt40/Nw}{5}
\setval{case/tzvpd/gmt_rse43_p45/kt40/gn}{0.0}
\setval{case/tzvpd/gmt_rse43_p45/kt40/gsw}{0.0}
\setval{case/tzvpd/gmt_rse43_p45/kt40/nao}{284}
\setval{case/tzvpd/gmt_rse43_p45/kt40/status}{converged}
\setval{case/tzvpd/gmt_rse43_p45/kt40/t}{17}
\setval{case/tzvpd/gmt_rse43_p45/kt40/tfirst}{1}
\setval{case/tzvpd/gmt_rse43_p45/kt40/tfock}{12}
\setval{case/tzvpd/gmt_rse43_p45/kt40/th}{0.0}
\setval{case/tzvpd/gmt_rse43_p45/kt40/tlast}{1}
\setval{case/tzvpd/gmt_rse43_p45/kt40/tnonfock}{5}
\setval{case/tzvpd/gmt_rse43_p45/kt8/E}{-196.9182}
\setval{case/tzvpd/gmt_rse43_p45/kt8/N}{12}
\setval{case/tzvpd/gmt_rse43_p45/kt8/Nn}{7}
\setval{case/tzvpd/gmt_rse43_p45/kt8/Nw}{5}
\setval{case/tzvpd/gmt_rse43_p45/kt8/gn}{0.0}
\setval{case/tzvpd/gmt_rse43_p45/kt8/gsw}{0.0}
\setval{case/tzvpd/gmt_rse43_p45/kt8/nao}{284}
\setval{case/tzvpd/gmt_rse43_p45/kt8/status}{converged}
\setval{case/tzvpd/gmt_rse43_p45/kt8/t}{14}
\setval{case/tzvpd/gmt_rse43_p45/kt8/tfirst}{1}
\setval{case/tzvpd/gmt_rse43_p45/kt8/tfock}{12}
\setval{case/tzvpd/gmt_rse43_p45/kt8/th}{0.0}
\setval{case/tzvpd/gmt_rse43_p45/kt8/tlast}{1}
\setval{case/tzvpd/gmt_rse43_p45/kt8/tnonfock}{2}
\setval{case/tzvpd/l7_cbh/diis/E}{-1416.4036}
\setval{case/tzvpd/l7_cbh/diis/N}{12}
\setval{case/tzvpd/l7_cbh/diis/gn}{0.0}
\setval{case/tzvpd/l7_cbh/diis/nao}{2016}
\setval{case/tzvpd/l7_cbh/diis/status}{converged}
\setval{case/tzvpd/l7_cbh/diis/t}{367}
\setval{case/tzvpd/l7_cbh/diis/tfirst}{38}
\setval{case/tzvpd/l7_cbh/diis/tfock}{366}
\setval{case/tzvpd/l7_cbh/diis/th}{0.1}
\setval{case/tzvpd/l7_cbh/diis/tlast}{20}
\setval{case/tzvpd/l7_cbh/diis/tnonfock}{1}
\setval{case/tzvpd/l7_cbh/kt15/E}{-1416.4036}
\setval{case/tzvpd/l7_cbh/kt15/N}{11}
\setval{case/tzvpd/l7_cbh/kt15/Nn}{6}
\setval{case/tzvpd/l7_cbh/kt15/Nw}{5}
\setval{case/tzvpd/l7_cbh/kt15/gn}{0.0}
\setval{case/tzvpd/l7_cbh/kt15/gsw}{0.0}
\setval{case/tzvpd/l7_cbh/kt15/nao}{2016}
\setval{case/tzvpd/l7_cbh/kt15/status}{converged}
\setval{case/tzvpd/l7_cbh/kt15/t}{349}
\setval{case/tzvpd/l7_cbh/kt15/tfirst}{38}
\setval{case/tzvpd/l7_cbh/kt15/tfock}{344}
\setval{case/tzvpd/l7_cbh/kt15/th}{0.1}
\setval{case/tzvpd/l7_cbh/kt15/tlast}{19}
\setval{case/tzvpd/l7_cbh/kt15/tnonfock}{5}
\setval{case/tzvpd/l7_cbh/kt40/E}{-1416.4036}
\setval{case/tzvpd/l7_cbh/kt40/N}{11}
\setval{case/tzvpd/l7_cbh/kt40/Nn}{6}
\setval{case/tzvpd/l7_cbh/kt40/Nw}{5}
\setval{case/tzvpd/l7_cbh/kt40/gn}{0.0}
\setval{case/tzvpd/l7_cbh/kt40/gsw}{0.0}
\setval{case/tzvpd/l7_cbh/kt40/nao}{2016}
\setval{case/tzvpd/l7_cbh/kt40/status}{converged}
\setval{case/tzvpd/l7_cbh/kt40/t}{355}
\setval{case/tzvpd/l7_cbh/kt40/tfirst}{38}
\setval{case/tzvpd/l7_cbh/kt40/tfock}{347}
\setval{case/tzvpd/l7_cbh/kt40/th}{0.1}
\setval{case/tzvpd/l7_cbh/kt40/tlast}{20}
\setval{case/tzvpd/l7_cbh/kt40/tnonfock}{8}
\setval{case/tzvpd/l7_cbh/kt8/N}{5}
\setval{case/tzvpd/l7_cbh/kt8/nao}{2016}
\setval{case/tzvpd/l7_cbh/kt8/status}{error}
\setval{case/tzvpd/l7_cbh/kt8/t}{187}
\setval{case/tzvpd/l7_cbh/kt8/tfirst}{38}
\setval{case/tzvpd/l7_cbh/kt8/tfock}{186}
\setval{case/tzvpd/l7_cbh/kt8/th}{0.1}
\setval{case/tzvpd/l7_cbh/kt8/tlast}{33}
\setval{case/tzvpd/l7_cbh/kt8/tnonfock}{1}
\setval{case/tzvpd/lc_s12l_3a/diis/E}{-3824.1704}
\setval{case/tzvpd/lc_s12l_3a/diis/N}{198}
\setval{case/tzvpd/lc_s12l_3a/diis/gn}{0.0}
\setval{case/tzvpd/lc_s12l_3a/diis/nao}{3403}
\setval{case/tzvpd/lc_s12l_3a/diis/status}{converged}
\setval{case/tzvpd/lc_s12l_3a/diis/t}{51988}
\setval{case/tzvpd/lc_s12l_3a/diis/tfirst}{456}
\setval{case/tzvpd/lc_s12l_3a/diis/tfock}{51951}
\setval{case/tzvpd/lc_s12l_3a/diis/th}{14.4}
\setval{case/tzvpd/lc_s12l_3a/diis/tlast}{277}
\setval{case/tzvpd/lc_s12l_3a/diis/tnonfock}{36}
\setval{case/tzvpd/lc_s12l_3a/kt15/E}{-3824.1704}
\setval{case/tzvpd/lc_s12l_3a/kt15/N}{16}
\setval{case/tzvpd/lc_s12l_3a/kt15/Nn}{6}
\setval{case/tzvpd/lc_s12l_3a/kt15/Nw}{10}
\setval{case/tzvpd/lc_s12l_3a/kt15/gn}{0.0}
\setval{case/tzvpd/lc_s12l_3a/kt15/gsw}{0.0}
\setval{case/tzvpd/lc_s12l_3a/kt15/nao}{3403}
\setval{case/tzvpd/lc_s12l_3a/kt15/status}{converged}
\setval{case/tzvpd/lc_s12l_3a/kt15/t}{6193}
\setval{case/tzvpd/lc_s12l_3a/kt15/tfirst}{455}
\setval{case/tzvpd/lc_s12l_3a/kt15/tfock}{6165}
\setval{case/tzvpd/lc_s12l_3a/kt15/th}{1.7}
\setval{case/tzvpd/lc_s12l_3a/kt15/tlast}{239}
\setval{case/tzvpd/lc_s12l_3a/kt15/tnonfock}{28}
\setval{case/tzvpd/lc_s12l_3a/kt40/E}{-3824.1704}
\setval{case/tzvpd/lc_s12l_3a/kt40/N}{17}
\setval{case/tzvpd/lc_s12l_3a/kt40/Nn}{7}
\setval{case/tzvpd/lc_s12l_3a/kt40/Nw}{10}
\setval{case/tzvpd/lc_s12l_3a/kt40/gn}{0.0}
\setval{case/tzvpd/lc_s12l_3a/kt40/gsw}{0.0}
\setval{case/tzvpd/lc_s12l_3a/kt40/nao}{3403}
\setval{case/tzvpd/lc_s12l_3a/kt40/status}{converged}
\setval{case/tzvpd/lc_s12l_3a/kt40/t}{6488}
\setval{case/tzvpd/lc_s12l_3a/kt40/tfirst}{457}
\setval{case/tzvpd/lc_s12l_3a/kt40/tfock}{6453}
\setval{case/tzvpd/lc_s12l_3a/kt40/th}{1.8}
\setval{case/tzvpd/lc_s12l_3a/kt40/tlast}{252}
\setval{case/tzvpd/lc_s12l_3a/kt40/tnonfock}{35}
\setval{case/tzvpd/lc_s12l_3a/kt8/E}{-3824.1704}
\setval{case/tzvpd/lc_s12l_3a/kt8/N}{16}
\setval{case/tzvpd/lc_s12l_3a/kt8/Nn}{6}
\setval{case/tzvpd/lc_s12l_3a/kt8/Nw}{10}
\setval{case/tzvpd/lc_s12l_3a/kt8/gn}{0.0}
\setval{case/tzvpd/lc_s12l_3a/kt8/gsw}{0.0}
\setval{case/tzvpd/lc_s12l_3a/kt8/nao}{3403}
\setval{case/tzvpd/lc_s12l_3a/kt8/status}{converged}
\setval{case/tzvpd/lc_s12l_3a/kt8/t}{6191}
\setval{case/tzvpd/lc_s12l_3a/kt8/tfirst}{455}
\setval{case/tzvpd/lc_s12l_3a/kt8/tfock}{6166}
\setval{case/tzvpd/lc_s12l_3a/kt8/th}{1.7}
\setval{case/tzvpd/lc_s12l_3a/kt8/tlast}{243}
\setval{case/tzvpd/lc_s12l_3a/kt8/tnonfock}{25}
\setval{case/tzvpd/lc_s12l_5a/diis/E}{-3290.5111}
\setval{case/tzvpd/lc_s12l_5a/diis/N}{19}
\setval{case/tzvpd/lc_s12l_5a/diis/gn}{0.0}
\setval{case/tzvpd/lc_s12l_5a/diis/nao}{3442}
\setval{case/tzvpd/lc_s12l_5a/diis/status}{converged}
\setval{case/tzvpd/lc_s12l_5a/diis/t}{4325}
\setval{case/tzvpd/lc_s12l_5a/diis/tfirst}{311}
\setval{case/tzvpd/lc_s12l_5a/diis/tfock}{4321}
\setval{case/tzvpd/lc_s12l_5a/diis/th}{1.2}
\setval{case/tzvpd/lc_s12l_5a/diis/tlast}{159}
\setval{case/tzvpd/lc_s12l_5a/diis/tnonfock}{4}
\setval{case/tzvpd/lc_s12l_5a/kt15/E}{-3290.5111}
\setval{case/tzvpd/lc_s12l_5a/kt15/N}{14}
\setval{case/tzvpd/lc_s12l_5a/kt15/Nn}{6}
\setval{case/tzvpd/lc_s12l_5a/kt15/Nw}{8}
\setval{case/tzvpd/lc_s12l_5a/kt15/gn}{0.0}
\setval{case/tzvpd/lc_s12l_5a/kt15/gsw}{0.0}
\setval{case/tzvpd/lc_s12l_5a/kt15/nao}{3442}
\setval{case/tzvpd/lc_s12l_5a/kt15/status}{converged}
\setval{case/tzvpd/lc_s12l_5a/kt15/t}{3542}
\setval{case/tzvpd/lc_s12l_5a/kt15/tfirst}{312}
\setval{case/tzvpd/lc_s12l_5a/kt15/tfock}{3520}
\setval{case/tzvpd/lc_s12l_5a/kt15/th}{1.0}
\setval{case/tzvpd/lc_s12l_5a/kt15/tlast}{150}
\setval{case/tzvpd/lc_s12l_5a/kt15/tnonfock}{22}
\setval{case/tzvpd/lc_s12l_5a/kt40/E}{-3290.5111}
\setval{case/tzvpd/lc_s12l_5a/kt40/N}{14}
\setval{case/tzvpd/lc_s12l_5a/kt40/Nn}{6}
\setval{case/tzvpd/lc_s12l_5a/kt40/Nw}{8}
\setval{case/tzvpd/lc_s12l_5a/kt40/gn}{0.0}
\setval{case/tzvpd/lc_s12l_5a/kt40/gsw}{0.0}
\setval{case/tzvpd/lc_s12l_5a/kt40/nao}{3442}
\setval{case/tzvpd/lc_s12l_5a/kt40/status}{converged}
\setval{case/tzvpd/lc_s12l_5a/kt40/t}{3560}
\setval{case/tzvpd/lc_s12l_5a/kt40/tfirst}{312}
\setval{case/tzvpd/lc_s12l_5a/kt40/tfock}{3531}
\setval{case/tzvpd/lc_s12l_5a/kt40/th}{1.0}
\setval{case/tzvpd/lc_s12l_5a/kt40/tlast}{148}
\setval{case/tzvpd/lc_s12l_5a/kt40/tnonfock}{28}
\setval{case/tzvpd/lc_s12l_host5/diis/E}{-2874.7615}
\setval{case/tzvpd/lc_s12l_host5/diis/N}{19}
\setval{case/tzvpd/lc_s12l_host5/diis/gn}{0.0}
\setval{case/tzvpd/lc_s12l_host5/diis/nao}{3086}
\setval{case/tzvpd/lc_s12l_host5/diis/status}{converged}
\setval{case/tzvpd/lc_s12l_host5/diis/t}{2541}
\setval{case/tzvpd/lc_s12l_host5/diis/tfirst}{185}
\setval{case/tzvpd/lc_s12l_host5/diis/tfock}{2538}
\setval{case/tzvpd/lc_s12l_host5/diis/th}{0.7}
\setval{case/tzvpd/lc_s12l_host5/diis/tlast}{89}
\setval{case/tzvpd/lc_s12l_host5/diis/tnonfock}{3}
\setval{case/tzvpd/lc_s12l_host5/kt15/E}{-2874.7615}
\setval{case/tzvpd/lc_s12l_host5/kt15/N}{14}
\setval{case/tzvpd/lc_s12l_host5/kt15/Nn}{7}
\setval{case/tzvpd/lc_s12l_host5/kt15/Nw}{7}
\setval{case/tzvpd/lc_s12l_host5/kt15/gn}{0.0}
\setval{case/tzvpd/lc_s12l_host5/kt15/gsw}{0.0}
\setval{case/tzvpd/lc_s12l_host5/kt15/nao}{3086}
\setval{case/tzvpd/lc_s12l_host5/kt15/status}{converged}
\setval{case/tzvpd/lc_s12l_host5/kt15/t}{2068}
\setval{case/tzvpd/lc_s12l_host5/kt15/tfirst}{185}
\setval{case/tzvpd/lc_s12l_host5/kt15/tfock}{2051}
\setval{case/tzvpd/lc_s12l_host5/kt15/th}{0.6}
\setval{case/tzvpd/lc_s12l_host5/kt15/tlast}{88}
\setval{case/tzvpd/lc_s12l_host5/kt15/tnonfock}{17}
\setval{case/tzvpd/lc_s12l_host5/kt40/E}{-2874.7615}
\setval{case/tzvpd/lc_s12l_host5/kt40/N}{14}
\setval{case/tzvpd/lc_s12l_host5/kt40/Nn}{7}
\setval{case/tzvpd/lc_s12l_host5/kt40/Nw}{7}
\setval{case/tzvpd/lc_s12l_host5/kt40/gn}{0.0}
\setval{case/tzvpd/lc_s12l_host5/kt40/gsw}{0.0}
\setval{case/tzvpd/lc_s12l_host5/kt40/nao}{3086}
\setval{case/tzvpd/lc_s12l_host5/kt40/status}{converged}
\setval{case/tzvpd/lc_s12l_host5/kt40/t}{2077}
\setval{case/tzvpd/lc_s12l_host5/kt40/tfirst}{185}
\setval{case/tzvpd/lc_s12l_host5/kt40/tfock}{2057}
\setval{case/tzvpd/lc_s12l_host5/kt40/th}{0.6}
\setval{case/tzvpd/lc_s12l_host5/kt40/tlast}{86}
\setval{case/tzvpd/lc_s12l_host5/kt40/tnonfock}{19}
\setval{case/tzvpd/lc_s12l_host5/kt8/E}{-2874.7615}
\setval{case/tzvpd/lc_s12l_host5/kt8/N}{13}
\setval{case/tzvpd/lc_s12l_host5/kt8/Nn}{6}
\setval{case/tzvpd/lc_s12l_host5/kt8/Nw}{7}
\setval{case/tzvpd/lc_s12l_host5/kt8/gn}{0.0}
\setval{case/tzvpd/lc_s12l_host5/kt8/gsw}{0.0}
\setval{case/tzvpd/lc_s12l_host5/kt8/nao}{3086}
\setval{case/tzvpd/lc_s12l_host5/kt8/status}{converged}
\setval{case/tzvpd/lc_s12l_host5/kt8/t}{1972}
\setval{case/tzvpd/lc_s12l_host5/kt8/tfirst}{185}
\setval{case/tzvpd/lc_s12l_host5/kt8/tfock}{1958}
\setval{case/tzvpd/lc_s12l_host5/kt8/th}{0.5}
\setval{case/tzvpd/lc_s12l_host5/kt8/tlast}{88}
\setval{case/tzvpd/lc_s12l_host5/kt8/tnonfock}{15}
\setval{case/tzvpd/pah_acene16_triplet/diis/E}{-2534.5882}
\setval{case/tzvpd/pah_acene16_triplet/diis/N}{36}
\setval{case/tzvpd/pah_acene16_triplet/diis/gn}{0.0}
\setval{case/tzvpd/pah_acene16_triplet/diis/nao}{2766}
\setval{case/tzvpd/pah_acene16_triplet/diis/status}{converged}
\setval{case/tzvpd/pah_acene16_triplet/diis/t}{2844}
\setval{case/tzvpd/pah_acene16_triplet/diis/tfirst}{100}
\setval{case/tzvpd/pah_acene16_triplet/diis/tfock}{2835}
\setval{case/tzvpd/pah_acene16_triplet/diis/th}{0.8}
\setval{case/tzvpd/pah_acene16_triplet/diis/tlast}{65}
\setval{case/tzvpd/pah_acene16_triplet/diis/tnonfock}{9}
\setval{case/tzvpd/pah_acene16_triplet/kt15/E}{-2534.5882}
\setval{case/tzvpd/pah_acene16_triplet/kt15/N}{17}
\setval{case/tzvpd/pah_acene16_triplet/kt15/Nn}{10}
\setval{case/tzvpd/pah_acene16_triplet/kt15/Nw}{7}
\setval{case/tzvpd/pah_acene16_triplet/kt15/gn}{0.0}
\setval{case/tzvpd/pah_acene16_triplet/kt15/gsw}{0.0}
\setval{case/tzvpd/pah_acene16_triplet/kt15/nao}{2766}
\setval{case/tzvpd/pah_acene16_triplet/kt15/status}{converged}
\setval{case/tzvpd/pah_acene16_triplet/kt15/t}{1513}
\setval{case/tzvpd/pah_acene16_triplet/kt15/tfirst}{100}
\setval{case/tzvpd/pah_acene16_triplet/kt15/tfock}{1480}
\setval{case/tzvpd/pah_acene16_triplet/kt15/th}{0.4}
\setval{case/tzvpd/pah_acene16_triplet/kt15/tlast}{67}
\setval{case/tzvpd/pah_acene16_triplet/kt15/tnonfock}{33}
\setval{case/tzvpd/pah_acene16_triplet/kt40/E}{-2534.5882}
\setval{case/tzvpd/pah_acene16_triplet/kt40/N}{17}
\setval{case/tzvpd/pah_acene16_triplet/kt40/Nn}{10}
\setval{case/tzvpd/pah_acene16_triplet/kt40/Nw}{7}
\setval{case/tzvpd/pah_acene16_triplet/kt40/gn}{0.0}
\setval{case/tzvpd/pah_acene16_triplet/kt40/gsw}{0.0}
\setval{case/tzvpd/pah_acene16_triplet/kt40/nao}{2766}
\setval{case/tzvpd/pah_acene16_triplet/kt40/status}{converged}
\setval{case/tzvpd/pah_acene16_triplet/kt40/t}{1508}
\setval{case/tzvpd/pah_acene16_triplet/kt40/tfirst}{100}
\setval{case/tzvpd/pah_acene16_triplet/kt40/tfock}{1473}
\setval{case/tzvpd/pah_acene16_triplet/kt40/th}{0.4}
\setval{case/tzvpd/pah_acene16_triplet/kt40/tlast}{64}
\setval{case/tzvpd/pah_acene16_triplet/kt40/tnonfock}{35}
\setval{case/tzvpd/pah_acene16_triplet/kt8/E}{-2534.5882}
\setval{case/tzvpd/pah_acene16_triplet/kt8/N}{18}
\setval{case/tzvpd/pah_acene16_triplet/kt8/Nn}{11}
\setval{case/tzvpd/pah_acene16_triplet/kt8/Nw}{7}
\setval{case/tzvpd/pah_acene16_triplet/kt8/gn}{0.0}
\setval{case/tzvpd/pah_acene16_triplet/kt8/gsw}{0.0}
\setval{case/tzvpd/pah_acene16_triplet/kt8/nao}{2766}
\setval{case/tzvpd/pah_acene16_triplet/kt8/status}{converged}
\setval{case/tzvpd/pah_acene16_triplet/kt8/t}{1584}
\setval{case/tzvpd/pah_acene16_triplet/kt8/tfirst}{100}
\setval{case/tzvpd/pah_acene16_triplet/kt8/tfock}{1549}
\setval{case/tzvpd/pah_acene16_triplet/kt8/th}{0.4}
\setval{case/tzvpd/pah_acene16_triplet/kt8/tlast}{62}
\setval{case/tzvpd/pah_acene16_triplet/kt8/tnonfock}{35}
\setval{case/tzvpd/pah_acene20_triplet/diis/E}{-3148.6085}
\setval{case/tzvpd/pah_acene20_triplet/diis/N}{37}
\setval{case/tzvpd/pah_acene20_triplet/diis/gn}{0.0}
\setval{case/tzvpd/pah_acene20_triplet/diis/nao}{3430}
\setval{case/tzvpd/pah_acene20_triplet/diis/status}{converged}
\setval{case/tzvpd/pah_acene20_triplet/diis/t}{4902}
\setval{case/tzvpd/pah_acene20_triplet/diis/tfirst}{164}
\setval{case/tzvpd/pah_acene20_triplet/diis/tfock}{4880}
\setval{case/tzvpd/pah_acene20_triplet/diis/th}{1.4}
\setval{case/tzvpd/pah_acene20_triplet/diis/tlast}{111}
\setval{case/tzvpd/pah_acene20_triplet/diis/tnonfock}{22}
\setval{case/tzvpd/pah_acene20_triplet/kt15/E}{-3148.6085}
\setval{case/tzvpd/pah_acene20_triplet/kt15/N}{18}
\setval{case/tzvpd/pah_acene20_triplet/kt15/Nn}{11}
\setval{case/tzvpd/pah_acene20_triplet/kt15/Nw}{7}
\setval{case/tzvpd/pah_acene20_triplet/kt15/gn}{0.0}
\setval{case/tzvpd/pah_acene20_triplet/kt15/gsw}{0.0}
\setval{case/tzvpd/pah_acene20_triplet/kt15/nao}{3430}
\setval{case/tzvpd/pah_acene20_triplet/kt15/status}{converged}
\setval{case/tzvpd/pah_acene20_triplet/kt15/t}{2493}
\setval{case/tzvpd/pah_acene20_triplet/kt15/tfirst}{155}
\setval{case/tzvpd/pah_acene20_triplet/kt15/tfock}{2416}
\setval{case/tzvpd/pah_acene20_triplet/kt15/th}{0.7}
\setval{case/tzvpd/pah_acene20_triplet/kt15/tlast}{102}
\setval{case/tzvpd/pah_acene20_triplet/kt15/tnonfock}{77}
\setval{case/tzvpd/pah_acene20_triplet/kt40/E}{-3148.6085}
\setval{case/tzvpd/pah_acene20_triplet/kt40/N}{18}
\setval{case/tzvpd/pah_acene20_triplet/kt40/Nn}{11}
\setval{case/tzvpd/pah_acene20_triplet/kt40/Nw}{7}
\setval{case/tzvpd/pah_acene20_triplet/kt40/gn}{0.0}
\setval{case/tzvpd/pah_acene20_triplet/kt40/gsw}{0.0}
\setval{case/tzvpd/pah_acene20_triplet/kt40/nao}{3430}
\setval{case/tzvpd/pah_acene20_triplet/kt40/status}{converged}
\setval{case/tzvpd/pah_acene20_triplet/kt40/t}{2481}
\setval{case/tzvpd/pah_acene20_triplet/kt40/tfirst}{155}
\setval{case/tzvpd/pah_acene20_triplet/kt40/tfock}{2392}
\setval{case/tzvpd/pah_acene20_triplet/kt40/th}{0.7}
\setval{case/tzvpd/pah_acene20_triplet/kt40/tlast}{97}
\setval{case/tzvpd/pah_acene20_triplet/kt40/tnonfock}{89}
\setval{case/tzvpd/pah_acene20_triplet/kt8/E}{-3148.6085}
\setval{case/tzvpd/pah_acene20_triplet/kt8/N}{19}
\setval{case/tzvpd/pah_acene20_triplet/kt8/Nn}{12}
\setval{case/tzvpd/pah_acene20_triplet/kt8/Nw}{7}
\setval{case/tzvpd/pah_acene20_triplet/kt8/gn}{0.0}
\setval{case/tzvpd/pah_acene20_triplet/kt8/gsw}{0.0}
\setval{case/tzvpd/pah_acene20_triplet/kt8/nao}{3430}
\setval{case/tzvpd/pah_acene20_triplet/kt8/status}{converged}
\setval{case/tzvpd/pah_acene20_triplet/kt8/t}{2609}
\setval{case/tzvpd/pah_acene20_triplet/kt8/tfirst}{155}
\setval{case/tzvpd/pah_acene20_triplet/kt8/tfock}{2526}
\setval{case/tzvpd/pah_acene20_triplet/kt8/th}{0.7}
\setval{case/tzvpd/pah_acene20_triplet/kt8/tlast}{102}
\setval{case/tzvpd/pah_acene20_triplet/kt8/tnonfock}{83}
\setval{case/tzvpd/pah_triangulene7_hs/diis/N}{401}
\setval{case/tzvpd/pah_triangulene7_hs/diis/gn}{0.0}
\setval{case/tzvpd/pah_triangulene7_hs/diis/nao}{3102}
\setval{case/tzvpd/pah_triangulene7_hs/diis/status}{not converged}
\setval{case/tzvpd/pah_triangulene7_hs/diis/t}{93971}
\setval{case/tzvpd/pah_triangulene7_hs/diis/tfirst}{337}
\setval{case/tzvpd/pah_triangulene7_hs/diis/tfock}{93846}
\setval{case/tzvpd/pah_triangulene7_hs/diis/th}{26.1}
\setval{case/tzvpd/pah_triangulene7_hs/diis/tlast}{231}
\setval{case/tzvpd/pah_triangulene7_hs/diis/tnonfock}{126}
\setval{case/tzvpd/pah_triangulene7_hs/kt15/E}{-2984.7116}
\setval{case/tzvpd/pah_triangulene7_hs/kt15/N}{20}
\setval{case/tzvpd/pah_triangulene7_hs/kt15/Nn}{13}
\setval{case/tzvpd/pah_triangulene7_hs/kt15/Nw}{7}
\setval{case/tzvpd/pah_triangulene7_hs/kt15/gn}{0.0}
\setval{case/tzvpd/pah_triangulene7_hs/kt15/gsw}{0.0}
\setval{case/tzvpd/pah_triangulene7_hs/kt15/nao}{3102}
\setval{case/tzvpd/pah_triangulene7_hs/kt15/status}{converged}
\setval{case/tzvpd/pah_triangulene7_hs/kt15/t}{5642}
\setval{case/tzvpd/pah_triangulene7_hs/kt15/tfirst}{337}
\setval{case/tzvpd/pah_triangulene7_hs/kt15/tfock}{5557}
\setval{case/tzvpd/pah_triangulene7_hs/kt15/th}{1.6}
\setval{case/tzvpd/pah_triangulene7_hs/kt15/tlast}{268}
\setval{case/tzvpd/pah_triangulene7_hs/kt15/tnonfock}{85}
\setval{case/tzvpd/pah_triangulene7_hs/kt40/E}{-2984.7116}
\setval{case/tzvpd/pah_triangulene7_hs/kt40/N}{20}
\setval{case/tzvpd/pah_triangulene7_hs/kt40/Nn}{13}
\setval{case/tzvpd/pah_triangulene7_hs/kt40/Nw}{7}
\setval{case/tzvpd/pah_triangulene7_hs/kt40/gn}{0.0}
\setval{case/tzvpd/pah_triangulene7_hs/kt40/gsw}{0.0}
\setval{case/tzvpd/pah_triangulene7_hs/kt40/nao}{3102}
\setval{case/tzvpd/pah_triangulene7_hs/kt40/status}{converged}
\setval{case/tzvpd/pah_triangulene7_hs/kt40/t}{5581}
\setval{case/tzvpd/pah_triangulene7_hs/kt40/tfirst}{337}
\setval{case/tzvpd/pah_triangulene7_hs/kt40/tfock}{5492}
\setval{case/tzvpd/pah_triangulene7_hs/kt40/th}{1.6}
\setval{case/tzvpd/pah_triangulene7_hs/kt40/tlast}{233}
\setval{case/tzvpd/pah_triangulene7_hs/kt40/tnonfock}{89}
\setval{case/tzvpd/pah_triangulene7_hs/kt8/E}{-2984.7116}
\setval{case/tzvpd/pah_triangulene7_hs/kt8/N}{22}
\setval{case/tzvpd/pah_triangulene7_hs/kt8/Nn}{15}
\setval{case/tzvpd/pah_triangulene7_hs/kt8/Nw}{7}
\setval{case/tzvpd/pah_triangulene7_hs/kt8/gn}{0.0}
\setval{case/tzvpd/pah_triangulene7_hs/kt8/gsw}{0.0}
\setval{case/tzvpd/pah_triangulene7_hs/kt8/nao}{3102}
\setval{case/tzvpd/pah_triangulene7_hs/kt8/status}{converged}
\setval{case/tzvpd/pah_triangulene7_hs/kt8/t}{6100}
\setval{case/tzvpd/pah_triangulene7_hs/kt8/tfirst}{337}
\setval{case/tzvpd/pah_triangulene7_hs/kt8/tfock}{6007}
\setval{case/tzvpd/pah_triangulene7_hs/kt8/th}{1.7}
\setval{case/tzvpd/pah_triangulene7_hs/kt8/tlast}{263}
\setval{case/tzvpd/pah_triangulene7_hs/kt8/tnonfock}{93}
\setval{case/tzvpd/rost61_m109/diis/E}{-2661.3274}
\setval{case/tzvpd/rost61_m109/diis/N}{26}
\setval{case/tzvpd/rost61_m109/diis/gn}{0.0}
\setval{case/tzvpd/rost61_m109/diis/nao}{1101}
\setval{case/tzvpd/rost61_m109/diis/status}{converged}
\setval{case/tzvpd/rost61_m109/diis/t}{482}
\setval{case/tzvpd/rost61_m109/diis/tfirst}{22}
\setval{case/tzvpd/rost61_m109/diis/tfock}{478}
\setval{case/tzvpd/rost61_m109/diis/th}{0.1}
\setval{case/tzvpd/rost61_m109/diis/tlast}{14}
\setval{case/tzvpd/rost61_m109/diis/tnonfock}{4}
\setval{case/tzvpd/rost61_m109/kt15/E}{-2661.3274}
\setval{case/tzvpd/rost61_m109/kt15/N}{17}
\setval{case/tzvpd/rost61_m109/kt15/Nn}{9}
\setval{case/tzvpd/rost61_m109/kt15/Nw}{8}
\setval{case/tzvpd/rost61_m109/kt15/gn}{0.0}
\setval{case/tzvpd/rost61_m109/kt15/gsw}{0.0}
\setval{case/tzvpd/rost61_m109/kt15/nao}{1101}
\setval{case/tzvpd/rost61_m109/kt15/status}{converged}
\setval{case/tzvpd/rost61_m109/kt15/t}{338}
\setval{case/tzvpd/rost61_m109/kt15/tfirst}{22}
\setval{case/tzvpd/rost61_m109/kt15/tfock}{330}
\setval{case/tzvpd/rost61_m109/kt15/th}{0.1}
\setval{case/tzvpd/rost61_m109/kt15/tlast}{14}
\setval{case/tzvpd/rost61_m109/kt15/tnonfock}{8}
\setval{case/tzvpd/rost61_m109/kt40/E}{-2661.3274}
\setval{case/tzvpd/rost61_m109/kt40/N}{17}
\setval{case/tzvpd/rost61_m109/kt40/Nn}{9}
\setval{case/tzvpd/rost61_m109/kt40/Nw}{8}
\setval{case/tzvpd/rost61_m109/kt40/gn}{0.0}
\setval{case/tzvpd/rost61_m109/kt40/gsw}{0.0}
\setval{case/tzvpd/rost61_m109/kt40/nao}{1101}
\setval{case/tzvpd/rost61_m109/kt40/status}{converged}
\setval{case/tzvpd/rost61_m109/kt40/t}{357}
\setval{case/tzvpd/rost61_m109/kt40/tfirst}{22}
\setval{case/tzvpd/rost61_m109/kt40/tfock}{330}
\setval{case/tzvpd/rost61_m109/kt40/th}{0.1}
\setval{case/tzvpd/rost61_m109/kt40/tlast}{14}
\setval{case/tzvpd/rost61_m109/kt40/tnonfock}{27}
\setval{case/tzvpd/rost61_m109/kt8/E}{-2661.3274}
\setval{case/tzvpd/rost61_m109/kt8/N}{18}
\setval{case/tzvpd/rost61_m109/kt8/Nn}{10}
\setval{case/tzvpd/rost61_m109/kt8/Nw}{8}
\setval{case/tzvpd/rost61_m109/kt8/gn}{0.0}
\setval{case/tzvpd/rost61_m109/kt8/gsw}{0.0}
\setval{case/tzvpd/rost61_m109/kt8/nao}{1101}
\setval{case/tzvpd/rost61_m109/kt8/status}{converged}
\setval{case/tzvpd/rost61_m109/kt8/t}{353}
\setval{case/tzvpd/rost61_m109/kt8/tfirst}{22}
\setval{case/tzvpd/rost61_m109/kt8/tfock}{345}
\setval{case/tzvpd/rost61_m109/kt8/th}{0.1}
\setval{case/tzvpd/rost61_m109/kt8/tlast}{14}
\setval{case/tzvpd/rost61_m109/kt8/tnonfock}{9}
\setval{case/tzvpd/rost61_m127/diis/E}{-3132.7083}
\setval{case/tzvpd/rost61_m127/diis/N}{22}
\setval{case/tzvpd/rost61_m127/diis/gn}{0.0}
\setval{case/tzvpd/rost61_m127/diis/nao}{1578}
\setval{case/tzvpd/rost61_m127/diis/status}{converged}
\setval{case/tzvpd/rost61_m127/diis/t}{1043}
\setval{case/tzvpd/rost61_m127/diis/tfirst}{57}
\setval{case/tzvpd/rost61_m127/diis/tfock}{1039}
\setval{case/tzvpd/rost61_m127/diis/th}{0.3}
\setval{case/tzvpd/rost61_m127/diis/tlast}{32}
\setval{case/tzvpd/rost61_m127/diis/tnonfock}{5}
\setval{case/tzvpd/rost61_m127/kt15/E}{-3132.7083}
\setval{case/tzvpd/rost61_m127/kt15/N}{17}
\setval{case/tzvpd/rost61_m127/kt15/Nn}{8}
\setval{case/tzvpd/rost61_m127/kt15/Nw}{9}
\setval{case/tzvpd/rost61_m127/kt15/gn}{0.0}
\setval{case/tzvpd/rost61_m127/kt15/gsw}{0.0}
\setval{case/tzvpd/rost61_m127/kt15/nao}{1578}
\setval{case/tzvpd/rost61_m127/kt15/status}{converged}
\setval{case/tzvpd/rost61_m127/kt15/t}{856}
\setval{case/tzvpd/rost61_m127/kt15/tfirst}{57}
\setval{case/tzvpd/rost61_m127/kt15/tfock}{846}
\setval{case/tzvpd/rost61_m127/kt15/th}{0.2}
\setval{case/tzvpd/rost61_m127/kt15/tlast}{33}
\setval{case/tzvpd/rost61_m127/kt15/tnonfock}{10}
\setval{case/tzvpd/rost61_m127/kt40/E}{-3132.7083}
\setval{case/tzvpd/rost61_m127/kt40/N}{17}
\setval{case/tzvpd/rost61_m127/kt40/Nn}{8}
\setval{case/tzvpd/rost61_m127/kt40/Nw}{9}
\setval{case/tzvpd/rost61_m127/kt40/gn}{0.0}
\setval{case/tzvpd/rost61_m127/kt40/gsw}{0.0}
\setval{case/tzvpd/rost61_m127/kt40/nao}{1578}
\setval{case/tzvpd/rost61_m127/kt40/status}{converged}
\setval{case/tzvpd/rost61_m127/kt40/t}{872}
\setval{case/tzvpd/rost61_m127/kt40/tfirst}{57}
\setval{case/tzvpd/rost61_m127/kt40/tfock}{848}
\setval{case/tzvpd/rost61_m127/kt40/th}{0.2}
\setval{case/tzvpd/rost61_m127/kt40/tlast}{32}
\setval{case/tzvpd/rost61_m127/kt40/tnonfock}{25}
\setval{case/tzvpd/rost61_m127/kt8/E}{-3132.7083}
\setval{case/tzvpd/rost61_m127/kt8/N}{17}
\setval{case/tzvpd/rost61_m127/kt8/Nn}{8}
\setval{case/tzvpd/rost61_m127/kt8/Nw}{9}
\setval{case/tzvpd/rost61_m127/kt8/gn}{0.0}
\setval{case/tzvpd/rost61_m127/kt8/gsw}{0.0}
\setval{case/tzvpd/rost61_m127/kt8/nao}{1578}
\setval{case/tzvpd/rost61_m127/kt8/status}{converged}
\setval{case/tzvpd/rost61_m127/kt8/t}{858}
\setval{case/tzvpd/rost61_m127/kt8/tfirst}{57}
\setval{case/tzvpd/rost61_m127/kt8/tfock}{848}
\setval{case/tzvpd/rost61_m127/kt8/th}{0.2}
\setval{case/tzvpd/rost61_m127/kt8/tlast}{32}
\setval{case/tzvpd/rost61_m127/kt8/tnonfock}{10}
\setval{case/tzvpd/rost61_m40/diis/E}{-640.7118}
\setval{case/tzvpd/rost61_m40/diis/N}{25}
\setval{case/tzvpd/rost61_m40/diis/gn}{0.0}
\setval{case/tzvpd/rost61_m40/diis/nao}{556}
\setval{case/tzvpd/rost61_m40/diis/status}{converged}
\setval{case/tzvpd/rost61_m40/diis/t}{107}
\setval{case/tzvpd/rost61_m40/diis/tfirst}{4}
\setval{case/tzvpd/rost61_m40/diis/tfock}{106}
\setval{case/tzvpd/rost61_m40/diis/th}{0.0}
\setval{case/tzvpd/rost61_m40/diis/tlast}{4}
\setval{case/tzvpd/rost61_m40/diis/tnonfock}{1}
\setval{case/tzvpd/rost61_m40/kt15/E}{-640.7118}
\setval{case/tzvpd/rost61_m40/kt15/N}{16}
\setval{case/tzvpd/rost61_m40/kt15/Nn}{9}
\setval{case/tzvpd/rost61_m40/kt15/Nw}{7}
\setval{case/tzvpd/rost61_m40/kt15/gn}{0.0}
\setval{case/tzvpd/rost61_m40/kt15/gsw}{0.0}
\setval{case/tzvpd/rost61_m40/kt15/nao}{556}
\setval{case/tzvpd/rost61_m40/kt15/status}{converged}
\setval{case/tzvpd/rost61_m40/kt15/t}{73}
\setval{case/tzvpd/rost61_m40/kt15/tfirst}{4}
\setval{case/tzvpd/rost61_m40/kt15/tfock}{69}
\setval{case/tzvpd/rost61_m40/kt15/th}{0.0}
\setval{case/tzvpd/rost61_m40/kt15/tlast}{6}
\setval{case/tzvpd/rost61_m40/kt15/tnonfock}{4}
\setval{case/tzvpd/rost61_m40/kt40/E}{-640.7118}
\setval{case/tzvpd/rost61_m40/kt40/N}{17}
\setval{case/tzvpd/rost61_m40/kt40/Nn}{10}
\setval{case/tzvpd/rost61_m40/kt40/Nw}{7}
\setval{case/tzvpd/rost61_m40/kt40/gn}{0.0}
\setval{case/tzvpd/rost61_m40/kt40/gsw}{0.0}
\setval{case/tzvpd/rost61_m40/kt40/nao}{556}
\setval{case/tzvpd/rost61_m40/kt40/status}{converged}
\setval{case/tzvpd/rost61_m40/kt40/t}{87}
\setval{case/tzvpd/rost61_m40/kt40/tfirst}{4}
\setval{case/tzvpd/rost61_m40/kt40/tfock}{71}
\setval{case/tzvpd/rost61_m40/kt40/th}{0.0}
\setval{case/tzvpd/rost61_m40/kt40/tlast}{4}
\setval{case/tzvpd/rost61_m40/kt40/tnonfock}{15}
\setval{case/tzvpd/rost61_m40/kt8/E}{-640.7118}
\setval{case/tzvpd/rost61_m40/kt8/N}{17}
\setval{case/tzvpd/rost61_m40/kt8/Nn}{10}
\setval{case/tzvpd/rost61_m40/kt8/Nw}{7}
\setval{case/tzvpd/rost61_m40/kt8/gn}{0.0}
\setval{case/tzvpd/rost61_m40/kt8/gsw}{0.0}
\setval{case/tzvpd/rost61_m40/kt8/nao}{556}
\setval{case/tzvpd/rost61_m40/kt8/status}{converged}
\setval{case/tzvpd/rost61_m40/kt8/t}{76}
\setval{case/tzvpd/rost61_m40/kt8/tfirst}{4}
\setval{case/tzvpd/rost61_m40/kt8/tfock}{71}
\setval{case/tzvpd/rost61_m40/kt8/th}{0.0}
\setval{case/tzvpd/rost61_m40/kt8/tlast}{4}
\setval{case/tzvpd/rost61_m40/kt8/tnonfock}{5}
\setval{case/tzvpd/rost61_m49/diis/E}{-2329.1094}
\setval{case/tzvpd/rost61_m49/diis/N}{35}
\setval{case/tzvpd/rost61_m49/diis/gn}{0.0}
\setval{case/tzvpd/rost61_m49/diis/nao}{771}
\setval{case/tzvpd/rost61_m49/diis/status}{converged}
\setval{case/tzvpd/rost61_m49/diis/t}{463}
\setval{case/tzvpd/rost61_m49/diis/tfirst}{16}
\setval{case/tzvpd/rost61_m49/diis/tfock}{461}
\setval{case/tzvpd/rost61_m49/diis/th}{0.1}
\setval{case/tzvpd/rost61_m49/diis/tlast}{11}
\setval{case/tzvpd/rost61_m49/diis/tnonfock}{1}
\setval{case/tzvpd/rost61_m49/kt15/E}{-2329.1094}
\setval{case/tzvpd/rost61_m49/kt15/N}{23}
\setval{case/tzvpd/rost61_m49/kt15/Nn}{12}
\setval{case/tzvpd/rost61_m49/kt15/Nw}{11}
\setval{case/tzvpd/rost61_m49/kt15/gn}{0.0}
\setval{case/tzvpd/rost61_m49/kt15/gsw}{0.0}
\setval{case/tzvpd/rost61_m49/kt15/nao}{771}
\setval{case/tzvpd/rost61_m49/kt15/status}{converged}
\setval{case/tzvpd/rost61_m49/kt15/t}{319}
\setval{case/tzvpd/rost61_m49/kt15/tfirst}{14}
\setval{case/tzvpd/rost61_m49/kt15/tfock}{310}
\setval{case/tzvpd/rost61_m49/kt15/th}{0.1}
\setval{case/tzvpd/rost61_m49/kt15/tlast}{12}
\setval{case/tzvpd/rost61_m49/kt15/tnonfock}{9}
\setval{case/tzvpd/rost61_m49/kt40/E}{-2329.1094}
\setval{case/tzvpd/rost61_m49/kt40/N}{22}
\setval{case/tzvpd/rost61_m49/kt40/Nn}{11}
\setval{case/tzvpd/rost61_m49/kt40/Nw}{11}
\setval{case/tzvpd/rost61_m49/kt40/gn}{0.0}
\setval{case/tzvpd/rost61_m49/kt40/gsw}{0.0}
\setval{case/tzvpd/rost61_m49/kt40/nao}{771}
\setval{case/tzvpd/rost61_m49/kt40/status}{converged}
\setval{case/tzvpd/rost61_m49/kt40/t}{311}
\setval{case/tzvpd/rost61_m49/kt40/tfirst}{15}
\setval{case/tzvpd/rost61_m49/kt40/tfock}{302}
\setval{case/tzvpd/rost61_m49/kt40/th}{0.1}
\setval{case/tzvpd/rost61_m49/kt40/tlast}{13}
\setval{case/tzvpd/rost61_m49/kt40/tnonfock}{9}
\setval{case/tzvpd/rost61_m49/kt8/E}{-2329.1094}
\setval{case/tzvpd/rost61_m49/kt8/N}{23}
\setval{case/tzvpd/rost61_m49/kt8/Nn}{12}
\setval{case/tzvpd/rost61_m49/kt8/Nw}{11}
\setval{case/tzvpd/rost61_m49/kt8/gn}{0.0}
\setval{case/tzvpd/rost61_m49/kt8/gsw}{0.0}
\setval{case/tzvpd/rost61_m49/kt8/nao}{771}
\setval{case/tzvpd/rost61_m49/kt8/status}{converged}
\setval{case/tzvpd/rost61_m49/kt8/t}{319}
\setval{case/tzvpd/rost61_m49/kt8/tfirst}{16}
\setval{case/tzvpd/rost61_m49/kt8/tfock}{309}
\setval{case/tzvpd/rost61_m49/kt8/th}{0.1}
\setval{case/tzvpd/rost61_m49/kt8/tlast}{11}
\setval{case/tzvpd/rost61_m49/kt8/tnonfock}{10}
\setval{case/tzvpd/rost61_m7/diis/E}{-2132.4063}
\setval{case/tzvpd/rost61_m7/diis/N}{20}
\setval{case/tzvpd/rost61_m7/diis/gn}{0.0}
\setval{case/tzvpd/rost61_m7/diis/nao}{534}
\setval{case/tzvpd/rost61_m7/diis/status}{converged}
\setval{case/tzvpd/rost61_m7/diis/t}{153}
\setval{case/tzvpd/rost61_m7/diis/tfirst}{8}
\setval{case/tzvpd/rost61_m7/diis/tfock}{153}
\setval{case/tzvpd/rost61_m7/diis/th}{0.0}
\setval{case/tzvpd/rost61_m7/diis/tlast}{6}
\setval{case/tzvpd/rost61_m7/diis/tnonfock}{1}
\setval{case/tzvpd/rost61_m7/kt15/E}{-2132.4063}
\setval{case/tzvpd/rost61_m7/kt15/N}{17}
\setval{case/tzvpd/rost61_m7/kt15/Nn}{8}
\setval{case/tzvpd/rost61_m7/kt15/Nw}{9}
\setval{case/tzvpd/rost61_m7/kt15/gn}{0.0}
\setval{case/tzvpd/rost61_m7/kt15/gsw}{0.0}
\setval{case/tzvpd/rost61_m7/kt15/nao}{534}
\setval{case/tzvpd/rost61_m7/kt15/status}{converged}
\setval{case/tzvpd/rost61_m7/kt15/t}{141}
\setval{case/tzvpd/rost61_m7/kt15/tfirst}{8}
\setval{case/tzvpd/rost61_m7/kt15/tfock}{134}
\setval{case/tzvpd/rost61_m7/kt15/th}{0.0}
\setval{case/tzvpd/rost61_m7/kt15/tlast}{7}
\setval{case/tzvpd/rost61_m7/kt15/tnonfock}{7}
\setval{case/tzvpd/rost61_m7/kt40/E}{-2132.4063}
\setval{case/tzvpd/rost61_m7/kt40/N}{17}
\setval{case/tzvpd/rost61_m7/kt40/Nn}{8}
\setval{case/tzvpd/rost61_m7/kt40/Nw}{9}
\setval{case/tzvpd/rost61_m7/kt40/gn}{0.0}
\setval{case/tzvpd/rost61_m7/kt40/gsw}{0.0}
\setval{case/tzvpd/rost61_m7/kt40/nao}{534}
\setval{case/tzvpd/rost61_m7/kt40/status}{converged}
\setval{case/tzvpd/rost61_m7/kt40/t}{146}
\setval{case/tzvpd/rost61_m7/kt40/tfirst}{8}
\setval{case/tzvpd/rost61_m7/kt40/tfock}{133}
\setval{case/tzvpd/rost61_m7/kt40/th}{0.0}
\setval{case/tzvpd/rost61_m7/kt40/tlast}{7}
\setval{case/tzvpd/rost61_m7/kt40/tnonfock}{13}
\setval{case/tzvpd/rost61_m7/kt8/E}{-2132.4063}
\setval{case/tzvpd/rost61_m7/kt8/N}{17}
\setval{case/tzvpd/rost61_m7/kt8/Nn}{8}
\setval{case/tzvpd/rost61_m7/kt8/Nw}{9}
\setval{case/tzvpd/rost61_m7/kt8/gn}{0.0}
\setval{case/tzvpd/rost61_m7/kt8/gsw}{0.0}
\setval{case/tzvpd/rost61_m7/kt8/nao}{534}
\setval{case/tzvpd/rost61_m7/kt8/status}{converged}
\setval{case/tzvpd/rost61_m7/kt8/t}{140}
\setval{case/tzvpd/rost61_m7/kt8/tfirst}{8}
\setval{case/tzvpd/rost61_m7/kt8/tfock}{133}
\setval{case/tzvpd/rost61_m7/kt8/th}{0.0}
\setval{case/tzvpd/rost61_m7/kt8/tlast}{7}
\setval{case/tzvpd/rost61_m7/kt8/tnonfock}{7}
\setval{case/tzvpd/s30l_01_di/diis/E}{-2295.1805}
\setval{case/tzvpd/s30l_01_di/diis/N}{20}
\setval{case/tzvpd/s30l_01_di/diis/gn}{0.0}
\setval{case/tzvpd/s30l_01_di/diis/nao}{2452}
\setval{case/tzvpd/s30l_01_di/diis/status}{converged}
\setval{case/tzvpd/s30l_01_di/diis/t}{2901}
\setval{case/tzvpd/s30l_01_di/diis/tfirst}{189}
\setval{case/tzvpd/s30l_01_di/diis/tfock}{2899}
\setval{case/tzvpd/s30l_01_di/diis/th}{0.8}
\setval{case/tzvpd/s30l_01_di/diis/tlast}{101}
\setval{case/tzvpd/s30l_01_di/diis/tnonfock}{2}
\setval{case/tzvpd/s30l_01_di/kt15/E}{-2295.1805}
\setval{case/tzvpd/s30l_01_di/kt15/N}{14}
\setval{case/tzvpd/s30l_01_di/kt15/Nn}{6}
\setval{case/tzvpd/s30l_01_di/kt15/Nw}{8}
\setval{case/tzvpd/s30l_01_di/kt15/gn}{0.0}
\setval{case/tzvpd/s30l_01_di/kt15/gsw}{0.0}
\setval{case/tzvpd/s30l_01_di/kt15/nao}{2452}
\setval{case/tzvpd/s30l_01_di/kt15/status}{converged}
\setval{case/tzvpd/s30l_01_di/kt15/t}{2231}
\setval{case/tzvpd/s30l_01_di/kt15/tfirst}{189}
\setval{case/tzvpd/s30l_01_di/kt15/tfock}{2223}
\setval{case/tzvpd/s30l_01_di/kt15/th}{0.6}
\setval{case/tzvpd/s30l_01_di/kt15/tlast}{100}
\setval{case/tzvpd/s30l_01_di/kt15/tnonfock}{8}
\setval{case/tzvpd/s30l_01_di/kt40/E}{-2295.1805}
\setval{case/tzvpd/s30l_01_di/kt40/N}{14}
\setval{case/tzvpd/s30l_01_di/kt40/Nn}{6}
\setval{case/tzvpd/s30l_01_di/kt40/Nw}{8}
\setval{case/tzvpd/s30l_01_di/kt40/gn}{0.0}
\setval{case/tzvpd/s30l_01_di/kt40/gsw}{0.0}
\setval{case/tzvpd/s30l_01_di/kt40/nao}{2452}
\setval{case/tzvpd/s30l_01_di/kt40/status}{converged}
\setval{case/tzvpd/s30l_01_di/kt40/t}{2239}
\setval{case/tzvpd/s30l_01_di/kt40/tfirst}{189}
\setval{case/tzvpd/s30l_01_di/kt40/tfock}{2230}
\setval{case/tzvpd/s30l_01_di/kt40/th}{0.6}
\setval{case/tzvpd/s30l_01_di/kt40/tlast}{101}
\setval{case/tzvpd/s30l_01_di/kt40/tnonfock}{9}
\setval{case/tzvpd/s30l_01_di/kt8/E}{-2295.1805}
\setval{case/tzvpd/s30l_01_di/kt8/N}{14}
\setval{case/tzvpd/s30l_01_di/kt8/Nn}{6}
\setval{case/tzvpd/s30l_01_di/kt8/Nw}{8}
\setval{case/tzvpd/s30l_01_di/kt8/gn}{0.0}
\setval{case/tzvpd/s30l_01_di/kt8/gsw}{0.0}
\setval{case/tzvpd/s30l_01_di/kt8/nao}{2452}
\setval{case/tzvpd/s30l_01_di/kt8/status}{converged}
\setval{case/tzvpd/s30l_01_di/kt8/t}{2230}
\setval{case/tzvpd/s30l_01_di/kt8/tfirst}{189}
\setval{case/tzvpd/s30l_01_di/kt8/tfock}{2222}
\setval{case/tzvpd/s30l_01_di/kt8/th}{0.6}
\setval{case/tzvpd/s30l_01_di/kt8/tlast}{101}
\setval{case/tzvpd/s30l_01_di/kt8/tnonfock}{8}
\setval{case/tzvpd/s30l_05_di/diis/E}{-3021.7693}
\setval{case/tzvpd/s30l_05_di/diis/N}{67}
\setval{case/tzvpd/s30l_05_di/diis/gn}{0.0}
\setval{case/tzvpd/s30l_05_di/diis/nao}{2853}
\setval{case/tzvpd/s30l_05_di/diis/status}{converged}
\setval{case/tzvpd/s30l_05_di/diis/t}{11795}
\setval{case/tzvpd/s30l_05_di/diis/tfirst}{284}
\setval{case/tzvpd/s30l_05_di/diis/tfock}{11785}
\setval{case/tzvpd/s30l_05_di/diis/th}{3.3}
\setval{case/tzvpd/s30l_05_di/diis/tlast}{172}
\setval{case/tzvpd/s30l_05_di/diis/tnonfock}{11}
\setval{case/tzvpd/s30l_05_di/kt15/E}{-3021.7693}
\setval{case/tzvpd/s30l_05_di/kt15/N}{16}
\setval{case/tzvpd/s30l_05_di/kt15/Nn}{6}
\setval{case/tzvpd/s30l_05_di/kt15/Nw}{10}
\setval{case/tzvpd/s30l_05_di/kt15/gn}{0.0}
\setval{case/tzvpd/s30l_05_di/kt15/gsw}{0.0}
\setval{case/tzvpd/s30l_05_di/kt15/nao}{2853}
\setval{case/tzvpd/s30l_05_di/kt15/status}{converged}
\setval{case/tzvpd/s30l_05_di/kt15/t}{3863}
\setval{case/tzvpd/s30l_05_di/kt15/tfirst}{284}
\setval{case/tzvpd/s30l_05_di/kt15/tfock}{3835}
\setval{case/tzvpd/s30l_05_di/kt15/th}{1.1}
\setval{case/tzvpd/s30l_05_di/kt15/tlast}{148}
\setval{case/tzvpd/s30l_05_di/kt15/tnonfock}{28}
\setval{case/tzvpd/s30l_05_di/kt40/E}{-3021.7693}
\setval{case/tzvpd/s30l_05_di/kt40/N}{17}
\setval{case/tzvpd/s30l_05_di/kt40/Nn}{7}
\setval{case/tzvpd/s30l_05_di/kt40/Nw}{10}
\setval{case/tzvpd/s30l_05_di/kt40/gn}{0.0}
\setval{case/tzvpd/s30l_05_di/kt40/gsw}{0.0}
\setval{case/tzvpd/s30l_05_di/kt40/nao}{2853}
\setval{case/tzvpd/s30l_05_di/kt40/status}{converged}
\setval{case/tzvpd/s30l_05_di/kt40/t}{4036}
\setval{case/tzvpd/s30l_05_di/kt40/tfirst}{285}
\setval{case/tzvpd/s30l_05_di/kt40/tfock}{4008}
\setval{case/tzvpd/s30l_05_di/kt40/th}{1.1}
\setval{case/tzvpd/s30l_05_di/kt40/tlast}{154}
\setval{case/tzvpd/s30l_05_di/kt40/tnonfock}{29}
\setval{case/tzvpd/s30l_05_di/kt8/E}{-3021.7693}
\setval{case/tzvpd/s30l_05_di/kt8/N}{16}
\setval{case/tzvpd/s30l_05_di/kt8/Nn}{6}
\setval{case/tzvpd/s30l_05_di/kt8/Nw}{10}
\setval{case/tzvpd/s30l_05_di/kt8/gn}{0.0}
\setval{case/tzvpd/s30l_05_di/kt8/gsw}{0.0}
\setval{case/tzvpd/s30l_05_di/kt8/nao}{2853}
\setval{case/tzvpd/s30l_05_di/kt8/status}{converged}
\setval{case/tzvpd/s30l_05_di/kt8/t}{3863}
\setval{case/tzvpd/s30l_05_di/kt8/tfirst}{285}
\setval{case/tzvpd/s30l_05_di/kt8/tfock}{3842}
\setval{case/tzvpd/s30l_05_di/kt8/th}{1.1}
\setval{case/tzvpd/s30l_05_di/kt8/tlast}{151}
\setval{case/tzvpd/s30l_05_di/kt8/tnonfock}{20}
\setval{case/tzvpd/s30l_25_di/diis/E}{-3223.6349}
\setval{case/tzvpd/s30l_25_di/diis/N}{37}
\setval{case/tzvpd/s30l_25_di/diis/gn}{0.0}
\setval{case/tzvpd/s30l_25_di/diis/nao}{3574}
\setval{case/tzvpd/s30l_25_di/diis/status}{converged}
\setval{case/tzvpd/s30l_25_di/diis/t}{8859}
\setval{case/tzvpd/s30l_25_di/diis/tfirst}{373}
\setval{case/tzvpd/s30l_25_di/diis/tfock}{8850}
\setval{case/tzvpd/s30l_25_di/diis/th}{2.5}
\setval{case/tzvpd/s30l_25_di/diis/tlast}{220}
\setval{case/tzvpd/s30l_25_di/diis/tnonfock}{9}
\setval{case/tzvpd/s30l_25_di/kt15/E}{-3223.6349}
\setval{case/tzvpd/s30l_25_di/kt15/N}{14}
\setval{case/tzvpd/s30l_25_di/kt15/Nn}{6}
\setval{case/tzvpd/s30l_25_di/kt15/Nw}{8}
\setval{case/tzvpd/s30l_25_di/kt15/gn}{0.0}
\setval{case/tzvpd/s30l_25_di/kt15/gsw}{0.0}
\setval{case/tzvpd/s30l_25_di/kt15/nao}{3574}
\setval{case/tzvpd/s30l_25_di/kt15/status}{converged}
\setval{case/tzvpd/s30l_25_di/kt15/t}{4270}
\setval{case/tzvpd/s30l_25_di/kt15/tfirst}{372}
\setval{case/tzvpd/s30l_25_di/kt15/tfock}{4228}
\setval{case/tzvpd/s30l_25_di/kt15/th}{1.2}
\setval{case/tzvpd/s30l_25_di/kt15/tlast}{192}
\setval{case/tzvpd/s30l_25_di/kt15/tnonfock}{42}
\setval{case/tzvpd/s30l_25_di/kt40/E}{-3223.6349}
\setval{case/tzvpd/s30l_25_di/kt40/N}{14}
\setval{case/tzvpd/s30l_25_di/kt40/Nn}{6}
\setval{case/tzvpd/s30l_25_di/kt40/Nw}{8}
\setval{case/tzvpd/s30l_25_di/kt40/gn}{0.0}
\setval{case/tzvpd/s30l_25_di/kt40/gsw}{0.0}
\setval{case/tzvpd/s30l_25_di/kt40/nao}{3574}
\setval{case/tzvpd/s30l_25_di/kt40/status}{converged}
\setval{case/tzvpd/s30l_25_di/kt40/t}{4280}
\setval{case/tzvpd/s30l_25_di/kt40/tfirst}{373}
\setval{case/tzvpd/s30l_25_di/kt40/tfock}{4247}
\setval{case/tzvpd/s30l_25_di/kt40/th}{1.2}
\setval{case/tzvpd/s30l_25_di/kt40/tlast}{194}
\setval{case/tzvpd/s30l_25_di/kt40/tnonfock}{33}
\setval{case/tzvpd/s30l_25_di/kt8/E}{-3223.6349}
\setval{case/tzvpd/s30l_25_di/kt8/N}{14}
\setval{case/tzvpd/s30l_25_di/kt8/Nn}{6}
\setval{case/tzvpd/s30l_25_di/kt8/Nw}{8}
\setval{case/tzvpd/s30l_25_di/kt8/gn}{0.0}
\setval{case/tzvpd/s30l_25_di/kt8/gsw}{0.0}
\setval{case/tzvpd/s30l_25_di/kt8/nao}{3574}
\setval{case/tzvpd/s30l_25_di/kt8/status}{converged}
\setval{case/tzvpd/s30l_25_di/kt8/t}{4261}
\setval{case/tzvpd/s30l_25_di/kt8/tfirst}{372}
\setval{case/tzvpd/s30l_25_di/kt8/tfock}{4230}
\setval{case/tzvpd/s30l_25_di/kt8/th}{1.2}
\setval{case/tzvpd/s30l_25_di/kt8/tlast}{195}
\setval{case/tzvpd/s30l_25_di/kt8/tnonfock}{31}
\setval{case/tzvpd/user_identified6/diis/N}{401}
\setval{case/tzvpd/user_identified6/diis/gn}{0.0}
\setval{case/tzvpd/user_identified6/diis/nao}{4246}
\setval{case/tzvpd/user_identified6/diis/status}{not converged}
\setval{case/tzvpd/user_identified6/diis/t}{162645}
\setval{case/tzvpd/user_identified6/diis/tfirst}{691}
\setval{case/tzvpd/user_identified6/diis/tfock}{162501}
\setval{case/tzvpd/user_identified6/diis/th}{45.2}
\setval{case/tzvpd/user_identified6/diis/tlast}{407}
\setval{case/tzvpd/user_identified6/diis/tnonfock}{144}
\setval{case/tzvpd/user_identified6/kt15/E}{-3757.3305}
\setval{case/tzvpd/user_identified6/kt15/N}{28}
\setval{case/tzvpd/user_identified6/kt15/Nn}{20}
\setval{case/tzvpd/user_identified6/kt15/Nw}{8}
\setval{case/tzvpd/user_identified6/kt15/gn}{0.0}
\setval{case/tzvpd/user_identified6/kt15/gsw}{0.0}
\setval{case/tzvpd/user_identified6/kt15/nao}{4246}
\setval{case/tzvpd/user_identified6/kt15/status}{converged}
\setval{case/tzvpd/user_identified6/kt15/t}{13917}
\setval{case/tzvpd/user_identified6/kt15/tfirst}{692}
\setval{case/tzvpd/user_identified6/kt15/tfock}{13762}
\setval{case/tzvpd/user_identified6/kt15/th}{3.9}
\setval{case/tzvpd/user_identified6/kt15/tlast}{424}
\setval{case/tzvpd/user_identified6/kt15/tnonfock}{155}
\setval{case/tzvpd/user_identified6/kt40/E}{-3757.3305}
\setval{case/tzvpd/user_identified6/kt40/N}{26}
\setval{case/tzvpd/user_identified6/kt40/Nn}{18}
\setval{case/tzvpd/user_identified6/kt40/Nw}{8}
\setval{case/tzvpd/user_identified6/kt40/gn}{0.0}
\setval{case/tzvpd/user_identified6/kt40/gsw}{0.0}
\setval{case/tzvpd/user_identified6/kt40/nao}{4246}
\setval{case/tzvpd/user_identified6/kt40/status}{converged}
\setval{case/tzvpd/user_identified6/kt40/t}{13079}
\setval{case/tzvpd/user_identified6/kt40/tfirst}{691}
\setval{case/tzvpd/user_identified6/kt40/tfock}{12922}
\setval{case/tzvpd/user_identified6/kt40/th}{3.6}
\setval{case/tzvpd/user_identified6/kt40/tlast}{447}
\setval{case/tzvpd/user_identified6/kt40/tnonfock}{157}
\setval{case/tzvpd/user_identified6/kt8/E}{-3757.3305}
\setval{case/tzvpd/user_identified6/kt8/N}{22}
\setval{case/tzvpd/user_identified6/kt8/Nn}{14}
\setval{case/tzvpd/user_identified6/kt8/Nw}{8}
\setval{case/tzvpd/user_identified6/kt8/gn}{0.0}
\setval{case/tzvpd/user_identified6/kt8/gsw}{0.0}
\setval{case/tzvpd/user_identified6/kt8/nao}{4246}
\setval{case/tzvpd/user_identified6/kt8/status}{converged}
\setval{case/tzvpd/user_identified6/kt8/t}{11230}
\setval{case/tzvpd/user_identified6/kt8/tfirst}{692}
\setval{case/tzvpd/user_identified6/kt8/tfock}{11120}
\setval{case/tzvpd/user_identified6/kt8/th}{3.1}
\setval{case/tzvpd/user_identified6/kt8/tlast}{419}
\setval{case/tzvpd/user_identified6/kt8/tnonfock}{110}
\setval{cost/all/agree}{162}
\setval{cost/all/badmax}{5.4}
\setval{cost/all/badnames}{ISOL24 i1p (def2-SVP), RSE43 p19 (def2-TZVP), G2RC 88 (def2-QZVP), RSE43 e42 (def2-QZVP), RSE43 p45 (def2-QZVP)}
\setval{cost/all/corr}{0.98}
\setval{cost/all/n}{167}
\setval{cost/qzvp/all/n}{11}
\setval{cost/qzvp/all/r}{0.04}
\setval{cost/qzvp/open/bspeed}{2.45}
\setval{cost/qzvp/open/n}{3}
\setval{cost/qzvp/open/nao}{5166}
\setval{cost/qzvp/open/nspeed}{1.89}
\setval{cost/qzvp/open/r}{0.03}
\setval{cost/qzvp/open/save}{1.45}
\setval{cost/qzvp/open/taux}{14.58}
\setval{cost/qzvp/open/tf}{585.1}
\setval{cost/qzvp/open/tf1}{835.3}
\setval{cost/qzvp/open/wratio}{1.64}
\setval{cost/qzvp/small/bspeed}{1.34}
\setval{cost/qzvp/small/n}{8}
\setval{cost/qzvp/small/nao}{858}
\setval{cost/qzvp/small/nspeed}{1.17}
\setval{cost/qzvp/small/r}{0.09}
\setval{cost/qzvp/small/save}{0.34}
\setval{cost/qzvp/small/taux}{0.99}
\setval{cost/qzvp/small/tf}{11.8}
\setval{cost/qzvp/small/tf1}{14.1}
\setval{cost/qzvp/small/wratio}{1.06}
\setval{cost/svp/all/n}{55}
\setval{cost/svp/all/r}{0.34}
\setval{cost/svp/closed/bspeed}{2.00}
\setval{cost/svp/closed/n}{13}
\setval{cost/svp/closed/nao}{1448}
\setval{cost/svp/closed/nspeed}{1.44}
\setval{cost/svp/closed/r}{0.43}
\setval{cost/svp/closed/save}{1.00}
\setval{cost/svp/closed/taux}{1.29}
\setval{cost/svp/closed/tf}{3.0}
\setval{cost/svp/closed/tf1}{5.4}
\setval{cost/svp/closed/wratio}{1.13}
\setval{cost/svp/hard/bspeed}{1.78}
\setval{cost/svp/hard/n}{4}
\setval{cost/svp/hard/nao}{352}
\setval{cost/svp/hard/nspeed}{1.32}
\setval{cost/svp/hard/r}{0.99}
\setval{cost/svp/hard/save}{0.78}
\setval{cost/svp/hard/taux}{1.38}
\setval{cost/svp/hard/tf}{2.2}
\setval{cost/svp/hard/tf1}{2.2}
\setval{cost/svp/hard/wratio}{0.88}
\setval{cost/svp/open/bspeed}{2.82}
\setval{cost/svp/open/n}{14}
\setval{cost/svp/open/nao}{1638}
\setval{cost/svp/open/nspeed}{1.97}
\setval{cost/svp/open/r}{0.26}
\setval{cost/svp/open/save}{1.82}
\setval{cost/svp/open/taux}{1.75}
\setval{cost/svp/open/tf}{7.1}
\setval{cost/svp/open/tf1}{9.2}
\setval{cost/svp/open/wratio}{1.49}
\setval{cost/svp/small/bspeed}{1.56}
\setval{cost/svp/small/n}{24}
\setval{cost/svp/small/nao}{318}
\setval{cost/svp/small/nspeed}{1.28}
\setval{cost/svp/small/r}{0.64}
\setval{cost/svp/small/save}{0.56}
\setval{cost/svp/small/taux}{0.78}
\setval{cost/svp/small/tf}{1.5}
\setval{cost/svp/small/tf1}{2.1}
\setval{cost/svp/small/wratio}{0.97}
\setval{cost/tzvp/all/n}{47}
\setval{cost/tzvp/all/r}{0.07}
\setval{cost/tzvp/closed/bspeed}{1.83}
\setval{cost/tzvp/closed/n}{13}
\setval{cost/tzvp/closed/nao}{2902}
\setval{cost/tzvp/closed/nspeed}{1.36}
\setval{cost/tzvp/closed/r}{0.06}
\setval{cost/tzvp/closed/save}{0.83}
\setval{cost/tzvp/closed/taux}{2.79}
\setval{cost/tzvp/closed/tf}{51.9}
\setval{cost/tzvp/closed/tf1}{99.1}
\setval{cost/tzvp/closed/wratio}{1.19}
\setval{cost/tzvp/hard/bspeed}{1.73}
\setval{cost/tzvp/hard/n}{4}
\setval{cost/tzvp/hard/nao}{676}
\setval{cost/tzvp/hard/nspeed}{1.41}
\setval{cost/tzvp/hard/r}{0.07}
\setval{cost/tzvp/hard/save}{0.72}
\setval{cost/tzvp/hard/taux}{0.75}
\setval{cost/tzvp/hard/tf}{11.3}
\setval{cost/tzvp/hard/tf1}{13.5}
\setval{cost/tzvp/hard/wratio}{1.26}
\setval{cost/tzvp/lecp/bspeed}{1.89}
\setval{cost/tzvp/lecp/n}{29}
\setval{cost/tzvp/lecp/nao}{924}
\setval{cost/tzvp/lecp/nspeed}{1.42}
\setval{cost/tzvp/lecp/r}{0.08}
\setval{cost/tzvp/lecp/save}{0.89}
\setval{cost/tzvp/lecp/taux}{0.82}
\setval{cost/tzvp/lecp/tf}{11.3}
\setval{cost/tzvp/lecp/wratio}{1.32}
\setval{cost/tzvp/open/bspeed}{2.69}
\setval{cost/tzvp/open/n}{12}
\setval{cost/tzvp/open/nao}{3323}
\setval{cost/tzvp/open/nspeed}{1.88}
\setval{cost/tzvp/open/r}{0.06}
\setval{cost/tzvp/open/save}{1.69}
\setval{cost/tzvp/open/taux}{7.93}
\setval{cost/tzvp/open/tf}{90.7}
\setval{cost/tzvp/open/tf1}{152.9}
\setval{cost/tzvp/open/wratio}{1.55}
\setval{cost/tzvp/small/bspeed}{1.48}
\setval{cost/tzvp/small/n}{18}
\setval{cost/tzvp/small/nao}{592}
\setval{cost/tzvp/small/nspeed}{1.26}
\setval{cost/tzvp/small/r}{0.22}
\setval{cost/tzvp/small/save}{0.48}
\setval{cost/tzvp/small/taux}{0.80}
\setval{cost/tzvp/small/tf}{3.4}
\setval{cost/tzvp/small/tf1}{3.9}
\setval{cost/tzvp/small/wratio}{1.09}
\setval{cost/tzvpd/all/n}{25}
\setval{cost/tzvpd/all/r}{0.05}
\setval{cost/tzvpd/closed/bspeed}{3.33}
\setval{cost/tzvpd/closed/n}{6}
\setval{cost/tzvpd/closed/nao}{3244}
\setval{cost/tzvpd/closed/nspeed}{2.00}
\setval{cost/tzvpd/closed/r}{0.02}
\setval{cost/tzvpd/closed/save}{2.33}
\setval{cost/tzvpd/closed/taux}{3.36}
\setval{cost/tzvpd/closed/tf}{189.7}
\setval{cost/tzvpd/closed/tf1}{298.4}
\setval{cost/tzvpd/closed/wratio}{1.65}
\setval{cost/tzvpd/hard/bspeed}{1.38}
\setval{cost/tzvpd/hard/n}{1}
\setval{cost/tzvpd/hard/nao}{534}
\setval{cost/tzvpd/hard/nspeed}{1.18}
\setval{cost/tzvpd/hard/r}{0.20}
\setval{cost/tzvpd/hard/save}{0.38}
\setval{cost/tzvpd/hard/taux}{1.49}
\setval{cost/tzvpd/hard/tf}{7.3}
\setval{cost/tzvpd/hard/tf1}{8.3}
\setval{cost/tzvpd/hard/wratio}{1.05}
\setval{cost/tzvpd/open/bspeed}{2.81}
\setval{cost/tzvpd/open/n}{2}
\setval{cost/tzvpd/open/nao}{3098}
\setval{cost/tzvpd/open/nspeed}{2.09}
\setval{cost/tzvpd/open/r}{0.05}
\setval{cost/tzvpd/open/save}{1.81}
\setval{cost/tzvpd/open/taux}{5.09}
\setval{cost/tzvpd/open/tf}{100.1}
\setval{cost/tzvpd/open/tf1}{127.3}
\setval{cost/tzvpd/open/wratio}{1.93}
\setval{cost/tzvpd/small/bspeed}{1.54}
\setval{cost/tzvpd/small/n}{16}
\setval{cost/tzvpd/small/nao}{738}
\setval{cost/tzvpd/small/nspeed}{1.28}
\setval{cost/tzvpd/small/r}{0.12}
\setval{cost/tzvpd/small/save}{0.54}
\setval{cost/tzvpd/small/taux}{0.81}
\setval{cost/tzvpd/small/tf}{5.1}
\setval{cost/tzvpd/small/tf1}{5.8}
\setval{cost/tzvpd/small/wratio}{1.18}
\setval{cr2/follow/E}{-2086.150633}
\setval{cr2/follow/N0}{47}
\setval{cr2/follow/N1}{74}
\setval{cr2/follow/dEtrah}{2.7\times10^{-9}}
\setval{cr2/follow/l1}{1.0\times10^{-5}}
\setval{cr2/orca/diis/E}{-2085.691758}
\setval{cr2/orca/diis/N}{21}
\setval{cr2/orca/trah/E}{-2086.150633}
\setval{cr2/orca/trah/N}{227}
\setval{cr2/orca/trah/macro}{12}
\setval{cr2/orca/trah/micro}{164}
\setval{cr2/py/diis/E}{-2085.691758}
\setval{cr2/py/diis/N}{15}
\setval{cr2/py/diis/l1}{$-1.38$}
\setval{cr2/py/ris/E}{-2086.150545}
\setval{cr2/py/ris/N}{52}
\setval{cr2/py/ris/dEdiis}{459}
\setval{cr2/py/ris/dEtrah}{0.088}
\setval{cr2/py/ris/gmin_saddle}{1.8\times10^{-6}}
\setval{cr2/py/ris/l1}{$-0.0045$}
\setval{cr2/py/ris/nsaddle}{20}
\setval{cr2/repro/C1}{-2086.145611}
\setval{cr2/repro/C1iter}{240}
\setval{cr2/repro/D2h}{-2085.683249}
\setval{cr2/repro/maxdev}{3.1\times10^{-9}}
\setval{cr2/si/C1}{-2086.145611}
\setval{cr2/si/C1dalton}{-2085.797496}
\setval{cr2/si/C1iter}{247}
\setval{cr2/si/D2h}{-2085.683249}
\setval{cr2ms1/ls_hi}{$+5.1$}
\setval{cr2ms1/ls_lo}{$-3.1$}
\setval{dev/cpu_svp_diis/N}{20}
\setval{dev/cpu_svp_diis/Nwn}{20}
\setval{dev/cpu_svp_diis/chg}{--}
\setval{dev/cpu_svp_diis/dEmEh}{0.0}
\setval{dev/cpu_svp_diis/t}{4534.4}
\setval{dev/cpu_svp_double/N}{13}
\setval{dev/cpu_svp_double/Nwn}{7+6}
\setval{dev/cpu_svp_double/chg}{$-20.2$}
\setval{dev/cpu_svp_double/dEmEh}{0.0}
\setval{dev/cpu_svp_double/t}{3616.6}
\setval{dev/cpu_tzvp_diis/N}{21}
\setval{dev/cpu_tzvp_diis/Nwn}{21}
\setval{dev/cpu_tzvp_diis/chg}{--}
\setval{dev/cpu_tzvp_diis/dEmEh}{0.0}
\setval{dev/cpu_tzvp_diis/t}{30277.2}
\setval{dev/cpu_tzvp_double/N}{14}
\setval{dev/cpu_tzvp_double/Nwn}{8+6}
\setval{dev/cpu_tzvp_double/chg}{$-22.6$}
\setval{dev/cpu_tzvp_double/dEmEh}{0.0}
\setval{dev/cpu_tzvp_double/t}{23436.0}
\setval{dev/gpu_tzvp_diis/N}{19}
\setval{dev/gpu_tzvp_diis/Nwn}{19}
\setval{dev/gpu_tzvp_diis/chg}{--}
\setval{dev/gpu_tzvp_diis/dEmEh}{0.0}
\setval{dev/gpu_tzvp_diis/t}{1835.8}
\setval{dev/gpu_tzvp_double/N}{16}
\setval{dev/gpu_tzvp_double/Nwn}{7+9}
\setval{dev/gpu_tzvp_double/chg}{$-8.1$}
\setval{dev/gpu_tzvp_double/dEmEh}{0.0}
\setval{dev/gpu_tzvp_double/t}{1687.2}
\setval{dev/gpu_tzvp_single/N}{23}
\setval{dev/gpu_tzvp_single/Nwn}{7+16}
\setval{dev/gpu_tzvp_single/chg}{$+36.4$}
\setval{dev/gpu_tzvp_single/dEmEh}{0.0}
\setval{dev/gpu_tzvp_single/t}{2504.1}
\setval{dev/kt0_rks170_sp/N}{13}
\setval{dev/kt0_rks170_sp/Nwn}{6+7}
\setval{dev/kt0_rks170_sp/chg}{$-11.5$}
\setval{dev/kt0_rks170_sp/dEmEh}{0.0}
\setval{dev/kt0_rks170_sp/t}{84.2}
\setval{dev/kt40_rks170_sp/N}{13}
\setval{dev/kt40_rks170_sp/Nwn}{6+7}
\setval{dev/kt40_rks170_sp/chg}{$-14.4$}
\setval{dev/kt40_rks170_sp/dEmEh}{0.0}
\setval{dev/kt40_rks170_sp/t}{81.5}
\setval{dev/kt40_rks170_spd/N}{12}
\setval{dev/kt40_rks170_spd/Nwn}{6+6}
\setval{dev/kt40_rks170_spd/chg}{$-16.1$}
\setval{dev/kt40_rks170_spd/dEmEh}{0.0}
\setval{dev/kt40_rks170_spd/t}{80.0}
\setval{dev/kt40_uks234_sp/N}{41}
\setval{dev/kt40_uks234_sp/Nwn}{22+19}
\setval{dev/kt40_uks234_sp/chg}{$+20.4$}
\setval{dev/kt40_uks234_sp/dEmEh}{0.0}
\setval{dev/kt40_uks234_sp/t}{450.0}
\setval{dev/o12_rks170_spd_r1/N}{12}
\setval{dev/o12_rks170_spd_r1/Nwn}{6+6}
\setval{dev/o12_rks170_spd_r1/chg}{$-14.6$}
\setval{dev/o12_rks170_spd_r1/dEmEh}{0.0}
\setval{dev/o12_rks170_spd_r1/t}{81.3}
\setval{dev/o12_rks170_spd_r1/tmax}{81.5}
\setval{dev/o12_rks170_spd_r1/tmin}{81.1}
\setval{dev/o12_uks234_sp_r1/N}{41}
\setval{dev/o12_uks234_sp_r1/Nwn}{22+19}
\setval{dev/o12_uks234_sp_r1/chg}{$+32.8$}
\setval{dev/o12_uks234_sp_r1/dEmEh}{0.0}
\setval{dev/o12_uks234_sp_r1/t}{496.5}
\setval{dev/o12_uks234_sp_r1/tmax}{497.4}
\setval{dev/o12_uks234_sp_r1/tmin}{495.5}
\setval{dev/rks170_diis_rep1/N}{19}
\setval{dev/rks170_diis_rep1/Nwn}{19}
\setval{dev/rks170_diis_rep1/chg}{--}
\setval{dev/rks170_diis_rep1/dEmEh}{0.0}
\setval{dev/rks170_diis_rep1/t}{95.2}
\setval{dev/rks170_diis_rep1/tmax}{95.4}
\setval{dev/rks170_diis_rep1/tmin}{95.2}
\setval{dev/rks170_double_rep1/N}{12}
\setval{dev/rks170_double_rep1/Nwn}{6+6}
\setval{dev/rks170_double_rep1/chg}{$-8.1$}
\setval{dev/rks170_double_rep1/dEmEh}{0.0}
\setval{dev/rks170_double_rep1/t}{87.5}
\setval{dev/rks170_double_rep1/tmax}{87.6}
\setval{dev/rks170_double_rep1/tmin}{87.2}
\setval{dev/rks170_g0.3_gap/N}{11}
\setval{dev/rks170_g0.3_gap/Nwn}{5+6}
\setval{dev/rks170_g0.3_gap/chg}{$-20.7$}
\setval{dev/rks170_g0.3_gap/dEmEh}{0.0}
\setval{dev/rks170_g0.3_gap/t}{75.5}
\setval{dev/rks170_single_mvp_rep1/N}{12}
\setval{dev/rks170_single_mvp_rep1/Nwn}{6+6}
\setval{dev/rks170_single_mvp_rep1/chg}{$-7.1$}
\setval{dev/rks170_single_mvp_rep1/dEmEh}{0.0}
\setval{dev/rks170_single_mvp_rep1/t}{88.4}
\setval{dev/rks170_single_mvp_rep1/tmax}{89.3}
\setval{dev/rks170_single_mvp_rep1/tmin}{87.9}
\setval{dev/rks170_single_rep1/N}{12}
\setval{dev/rks170_single_rep1/Nwn}{6+6}
\setval{dev/rks170_single_rep1/chg}{$-4.7$}
\setval{dev/rks170_single_rep1/dEmEh}{0.0}
\setval{dev/rks170_single_rep1/t}{90.8}
\setval{dev/rks170_single_rep1/tmax}{93.3}
\setval{dev/rks170_single_rep1/tmin}{90.4}
\setval{dev/rks170_spd_g0.01/N}{13}
\setval{dev/rks170_spd_g0.01/Nwn}{8+5}
\setval{dev/rks170_spd_g0.01/chg}{$-12.4$}
\setval{dev/rks170_spd_g0.01/dEmEh}{0.0}
\setval{dev/rks170_spd_g0.01/t}{83.5}
\setval{dev/rks170_spd_g0.03/N}{12}
\setval{dev/rks170_spd_g0.03/Nwn}{7+5}
\setval{dev/rks170_spd_g0.03/chg}{$-15.4$}
\setval{dev/rks170_spd_g0.03/dEmEh}{0.0}
\setval{dev/rks170_spd_g0.03/t}{80.6}
\setval{dev/rks170_spd_g0.3/N}{11}
\setval{dev/rks170_spd_g0.3/Nwn}{5+6}
\setval{dev/rks170_spd_g0.3/chg}{$-18.9$}
\setval{dev/rks170_spd_g0.3/dEmEh}{0.0}
\setval{dev/rks170_spd_g0.3/t}{77.2}
\setval{dev/uks234_diis/N}{51}
\setval{dev/uks234_diis/Nwn}{51}
\setval{dev/uks234_diis/chg}{--}
\setval{dev/uks234_diis/dEmEh}{0.0}
\setval{dev/uks234_diis/t}{373.8}
\setval{dev/uks234_g0.1_gap/N}{42}
\setval{dev/uks234_g0.1_gap/Nwn}{22+20}
\setval{dev/uks234_g0.1_gap/chg}{$+25.0$}
\setval{dev/uks234_g0.1_gap/dEmEh}{0.0}
\setval{dev/uks234_g0.1_gap/t}{467.2}
\setval{dev/uks234_g0.3_gap/N}{39}
\setval{dev/uks234_g0.3_gap/Nwn}{5+34}
\setval{dev/uks234_g0.3_gap/chg}{$+42.4$}
\setval{dev/uks234_g0.3_gap/dEmEh}{0.0}
\setval{dev/uks234_g0.3_gap/t}{532.4}
\setval{dev/uks234_sp_g0.01/N}{35}
\setval{dev/uks234_sp_g0.01/Nwn}{27+8}
\setval{dev/uks234_sp_g0.01/chg}{$-12.7$}
\setval{dev/uks234_sp_g0.01/dEmEh}{0.0}
\setval{dev/uks234_sp_g0.01/t}{326.3}
\setval{dev/uks234_sp_g0.03/N}{34}
\setval{dev/uks234_sp_g0.03/Nwn}{24+10}
\setval{dev/uks234_sp_g0.03/chg}{$-11.3$}
\setval{dev/uks234_sp_g0.03/dEmEh}{0.0}
\setval{dev/uks234_sp_g0.03/t}{331.5}
\setval{dev/uks234_sp_g0.3/N}{99}
\setval{dev/uks234_sp_g0.3/Nwn}{5+94}
\setval{dev/uks234_sp_g0.3/chg}{$+297.5$}
\setval{dev/uks234_sp_g0.3/dEmEh}{6.9}
\setval{dev/uks234_sp_g0.3/t}{1485.8}
\setval{ecp/atommax}{225}
\setval{ecp/atommin}{20}
\setval{ecp/femoco/diis/N}{401}
\setval{ecp/femoco/kt40/N}{801}
\setval{ecp/nelem}{14}
\setval{ecp/nmor41}{2}
\setval{ecp/nrost}{25}
\setval{ecp/ns30l}{2}
\setval{ecp/nstates}{30}
\setval{fig/perstate/n}{47}
\setval{fig/perstate/nall}{56}
\setval{fig/perstate/nbothfail}{4}
\setval{fig/perstate/ndiff}{3}
\setval{fig/perstate/nfewer}{46}
\setval{fig/perstate/nrescue}{2}
\setval{fig/perstate/nrisfail}{0}
\setval{js/dmax}{52}
\setval{js/dmax2}{3}
\setval{js/dmin}{1}
\setval{js/higher}{11}
\setval{js/mn12/status}{not converged}
\setval{js/n}{11}
\setval{meta/cell1/formula}{C$_{396}$H$_{264}$}
\setval{meta/cell1/natoms}{660}
\setval{meta/cod_1101151_mn12_hs/charge}{0}
\setval{meta/cod_1101151_mn12_hs/formula}{C$_{42}$H$_{80}$Mn$_{12}$O$_{40}$}
\setval{meta/cod_1101151_mn12_hs/natoms}{174}
\setval{meta/cod_1101151_mn12_hs/spin}{56}
\setval{meta/cod_1514468_co4_mixedvalent/charge}{-1}
\setval{meta/cod_1514468_co4_mixedvalent/formula}{C$_{90}$H$_{72}$Br$_{6}$Co$_{4}$N$_{6}$O$_{12}$}
\setval{meta/cod_1514468_co4_mixedvalent/natoms}{190}
\setval{meta/cod_1514468_co4_mixedvalent/spin}{3}
\setval{meta/cod_1548878_fe2_sco_hs/charge}{0}
\setval{meta/cod_1548878_fe2_sco_hs/formula}{C$_{60}$H$_{36}$FeN$_{14}$S$_{2}$}
\setval{meta/cod_1548878_fe2_sco_hs/natoms}{113}
\setval{meta/cod_1548878_fe2_sco_hs/spin}{4}
\setval{meta/cod_2004097_feofe_porph_bs/charge}{0}
\setval{meta/cod_2004097_feofe_porph_bs/formula}{C$_{72}$H$_{84}$Fe$_{2}$N$_{12}$O$_{9}$}
\setval{meta/cod_2004097_feofe_porph_bs/natoms}{179}
\setval{meta/cod_2004097_feofe_porph_bs/spin}{0}
\setval{meta/cod_2004097_feofe_porph_hs/charge}{0}
\setval{meta/cod_2004097_feofe_porph_hs/formula}{C$_{72}$H$_{84}$Fe$_{2}$N$_{12}$O$_{9}$}
\setval{meta/cod_2004097_feofe_porph_hs/natoms}{179}
\setval{meta/cod_2004097_feofe_porph_hs/spin}{10}
\setval{meta/cod_4085941_fe2_nhc_hs/charge}{0}
\setval{meta/cod_4085941_fe2_nhc_hs/formula}{C$_{43}$H$_{74}$FeN$_{6}$}
\setval{meta/cod_4085941_fe2_nhc_hs/natoms}{124}
\setval{meta/cod_4085941_fe2_nhc_hs/spin}{4}
\setval{meta/cod_4107513_fe2_porph_hs/charge}{0}
\setval{meta/cod_4107513_fe2_porph_hs/formula}{C$_{48}$H$_{34}$FeN$_{6}$}
\setval{meta/cod_4107513_fe2_porph_hs/natoms}{89}
\setval{meta/cod_4107513_fe2_porph_hs/spin}{4}
\setval{meta/cod_4116984_fe4s4ni2_hs/charge}{0}
\setval{meta/cod_4116984_fe4s4ni2_hs/formula}{C$_{52}$H$_{94}$Fe$_{4}$N$_{4}$Ni$_{2}$S$_{10}$}
\setval{meta/cod_4116984_fe4s4ni2_hs/natoms}{166}
\setval{meta/cod_4116984_fe4s4ni2_hs/spin}{18}
\setval{meta/cod_4302140_fe8s7co2/charge}{0}
\setval{meta/cod_4302140_fe8s7co2/formula}{C$_{64}$H$_{130}$Co$_{2}$Fe$_{8}$N$_{4}$S$_{7}$Si$_{8}$}
\setval{meta/cod_4302140_fe8s7co2/natoms}{223}
\setval{meta/cod_4302140_fe8s7co2/spin}{0}
\setval{meta/cod_4304278_fe8_hs/charge}{5}
\setval{meta/cod_4304278_fe8_hs/formula}{C$_{59}$H$_{71}$Fe$_{8}$N$_{8}$O$_{22}$}
\setval{meta/cod_4304278_fe8_hs/natoms}{168}
\setval{meta/cod_4304278_fe8_hs/spin}{40}
\setval{meta/cod_4308796_mn12wheel_hs/charge}{0}
\setval{meta/cod_4308796_mn12wheel_hs/formula}{C$_{68}$H$_{130}$Mn$_{12}$N$_{8}$O$_{44}$}
\setval{meta/cod_4308796_mn12wheel_hs/natoms}{262}
\setval{meta/cod_4308796_mn12wheel_hs/spin}{54}
\setval{meta/fe4s4_sch3_hs/charge}{-2}
\setval{meta/fe4s4_sch3_hs/formula}{C$_{4}$H$_{12}$Fe$_{4}$S$_{8}$}
\setval{meta/fe4s4_sch3_hs/natoms}{28}
\setval{meta/fe4s4_sch3_hs/spin}{18}
\setval{meta/fe4s4_sch3_ms0/charge}{-2}
\setval{meta/fe4s4_sch3_ms0/formula}{C$_{4}$H$_{12}$Fe$_{4}$S$_{8}$}
\setval{meta/fe4s4_sch3_ms0/natoms}{28}
\setval{meta/fe4s4_sch3_ms0/spin}{0}
\setval{meta/femoco_li2019_hs/charge}{-3}
\setval{meta/femoco_li2019_hs/formula}{C$_{47}$H$_{112}$Fe$_{7}$MoN$_{18}$O$_{30}$S$_{10}$}
\setval{meta/femoco_li2019_hs/natoms}{225}
\setval{meta/femoco_li2019_hs/spin}{35}
\setval{meta/femoco_li2019_s3half/charge}{-3}
\setval{meta/femoco_li2019_s3half/formula}{C$_{47}$H$_{112}$Fe$_{7}$MoN$_{18}$O$_{30}$S$_{10}$}
\setval{meta/femoco_li2019_s3half/natoms}{225}
\setval{meta/femoco_li2019_s3half/spin}{3}
\setval{meta/gmt_amino20x4_ala_xab/charge}{0}
\setval{meta/gmt_amino20x4_ala_xab/formula}{C$_{6}$H$_{12}$N$_{2}$O$_{2}$}
\setval{meta/gmt_amino20x4_ala_xab/natoms}{22}
\setval{meta/gmt_amino20x4_ala_xab/spin}{0}
\setval{meta/gmt_amino20x4_asp_xau/charge}{0}
\setval{meta/gmt_amino20x4_asp_xau/formula}{C$_{7}$H$_{12}$N$_{2}$O$_{4}$}
\setval{meta/gmt_amino20x4_asp_xau/natoms}{25}
\setval{meta/gmt_amino20x4_asp_xau/spin}{0}
\setval{meta/gmt_amino20x4_cys_xah/charge}{0}
\setval{meta/gmt_amino20x4_cys_xah/formula}{C$_{6}$H$_{12}$N$_{2}$O$_{2}$S}
\setval{meta/gmt_amino20x4_cys_xah/natoms}{23}
\setval{meta/gmt_amino20x4_cys_xah/spin}{0}
\setval{meta/gmt_amino20x4_glu_xav/charge}{0}
\setval{meta/gmt_amino20x4_glu_xav/formula}{C$_{8}$H$_{14}$N$_{2}$O$_{4}$}
\setval{meta/gmt_amino20x4_glu_xav/natoms}{28}
\setval{meta/gmt_amino20x4_glu_xav/spin}{0}
\setval{meta/gmt_amino20x4_gly_xad/charge}{0}
\setval{meta/gmt_amino20x4_gly_xad/formula}{C$_{5}$H$_{10}$N$_{2}$O$_{2}$}
\setval{meta/gmt_amino20x4_gly_xad/natoms}{19}
\setval{meta/gmt_amino20x4_gly_xad/spin}{0}
\setval{meta/gmt_amino20x4_his_xam/charge}{0}
\setval{meta/gmt_amino20x4_his_xam/formula}{C$_{9}$H$_{14}$N$_{4}$O$_{2}$}
\setval{meta/gmt_amino20x4_his_xam/natoms}{29}
\setval{meta/gmt_amino20x4_his_xam/spin}{0}
\setval{meta/gmt_amino20x4_leu_xaq/charge}{0}
\setval{meta/gmt_amino20x4_leu_xaq/formula}{C$_{9}$H$_{18}$N$_{2}$O$_{2}$}
\setval{meta/gmt_amino20x4_leu_xaq/natoms}{31}
\setval{meta/gmt_amino20x4_leu_xaq/spin}{0}
\setval{meta/gmt_amino20x4_met_xag/charge}{0}
\setval{meta/gmt_amino20x4_met_xag/formula}{C$_{8}$H$_{16}$N$_{2}$O$_{2}$S}
\setval{meta/gmt_amino20x4_met_xag/natoms}{29}
\setval{meta/gmt_amino20x4_met_xag/spin}{0}
\setval{meta/gmt_amino20x4_phe_xal/charge}{0}
\setval{meta/gmt_amino20x4_phe_xal/formula}{C$_{12}$H$_{16}$N$_{2}$O$_{2}$}
\setval{meta/gmt_amino20x4_phe_xal/natoms}{32}
\setval{meta/gmt_amino20x4_phe_xal/spin}{0}
\setval{meta/gmt_amino20x4_pro_xab/charge}{0}
\setval{meta/gmt_amino20x4_pro_xab/formula}{C$_{8}$H$_{14}$N$_{2}$O$_{2}$}
\setval{meta/gmt_amino20x4_pro_xab/natoms}{26}
\setval{meta/gmt_amino20x4_pro_xab/spin}{0}
\setval{meta/gmt_amino20x4_ser_xah/charge}{0}
\setval{meta/gmt_amino20x4_ser_xah/formula}{C$_{6}$H$_{12}$N$_{2}$O$_{3}$}
\setval{meta/gmt_amino20x4_ser_xah/natoms}{23}
\setval{meta/gmt_amino20x4_ser_xah/spin}{0}
\setval{meta/gmt_c60iso_1/charge}{0}
\setval{meta/gmt_c60iso_1/formula}{C$_{60}$}
\setval{meta/gmt_c60iso_1/natoms}{60}
\setval{meta/gmt_c60iso_1/spin}{0}
\setval{meta/gmt_darc_maleinnh/charge}{0}
\setval{meta/gmt_darc_maleinnh/formula}{C$_{4}$H$_{3}$NO$_{2}$}
\setval{meta/gmt_darc_maleinnh/natoms}{10}
\setval{meta/gmt_darc_maleinnh/spin}{0}
\setval{meta/gmt_darc_p6/charge}{0}
\setval{meta/gmt_darc_p6/formula}{C$_{8}$H$_{10}$}
\setval{meta/gmt_darc_p6/natoms}{18}
\setval{meta/gmt_darc_p6/spin}{0}
\setval{meta/gmt_darc_p7/charge}{0}
\setval{meta/gmt_darc_p7/formula}{C$_{8}$H$_{6}$O$_{4}$}
\setval{meta/gmt_darc_p7/natoms}{18}
\setval{meta/gmt_darc_p7/spin}{0}
\setval{meta/gmt_dc13_c20bowl/charge}{0}
\setval{meta/gmt_dc13_c20bowl/formula}{C$_{20}$}
\setval{meta/gmt_dc13_c20bowl/natoms}{20}
\setval{meta/gmt_dc13_c20bowl/spin}{0}
\setval{meta/gmt_dc13_c6cl6/charge}{0}
\setval{meta/gmt_dc13_c6cl6/formula}{C$_{6}$Cl$_{6}$}
\setval{meta/gmt_dc13_c6cl6/natoms}{12}
\setval{meta/gmt_dc13_c6cl6/spin}{0}
\setval{meta/gmt_dc13_iso_p36/charge}{0}
\setval{meta/gmt_dc13_iso_p36/formula}{C$_{5}$H$_{5}$NO}
\setval{meta/gmt_dc13_iso_p36/natoms}{12}
\setval{meta/gmt_dc13_iso_p36/spin}{0}
\setval{meta/gmt_dc13_omcb/charge}{0}
\setval{meta/gmt_dc13_omcb/formula}{C$_{12}$H$_{24}$}
\setval{meta/gmt_dc13_omcb/natoms}{36}
\setval{meta/gmt_dc13_omcb/spin}{0}
\setval{meta/gmt_fh51_c2h5conh2/charge}{0}
\setval{meta/gmt_fh51_c2h5conh2/formula}{C$_{3}$H$_{7}$NO}
\setval{meta/gmt_fh51_c2h5conh2/natoms}{12}
\setval{meta/gmt_fh51_c2h5conh2/spin}{0}
\setval{meta/gmt_fh51_c4h9nh2/charge}{0}
\setval{meta/gmt_fh51_c4h9nh2/formula}{C$_{4}$H$_{11}$N}
\setval{meta/gmt_fh51_c4h9nh2/natoms}{16}
\setval{meta/gmt_fh51_c4h9nh2/spin}{0}
\setval{meta/gmt_fh51_co_2nhc3h7_2/charge}{0}
\setval{meta/gmt_fh51_co_2nhc3h7_2/formula}{C$_{7}$H$_{16}$N$_{2}$O}
\setval{meta/gmt_fh51_co_2nhc3h7_2/natoms}{26}
\setval{meta/gmt_fh51_co_2nhc3h7_2/spin}{0}
\setval{meta/gmt_fh51_n_nonane/charge}{0}
\setval{meta/gmt_fh51_n_nonane/formula}{C$_{9}$H$_{20}$}
\setval{meta/gmt_fh51_n_nonane/natoms}{29}
\setval{meta/gmt_fh51_n_nonane/spin}{0}
\setval{meta/gmt_fh51_propyloxirane/charge}{0}
\setval{meta/gmt_fh51_propyloxirane/formula}{C$_{5}$H$_{10}$O}
\setval{meta/gmt_fh51_propyloxirane/natoms}{16}
\setval{meta/gmt_fh51_propyloxirane/spin}{0}
\setval{meta/gmt_fh51_tetramethylpentane/charge}{0}
\setval{meta/gmt_fh51_tetramethylpentane/formula}{C$_{9}$H$_{20}$}
\setval{meta/gmt_fh51_tetramethylpentane/natoms}{29}
\setval{meta/gmt_fh51_tetramethylpentane/spin}{0}
\setval{meta/gmt_g2rc_118/charge}{0}
\setval{meta/gmt_g2rc_118/formula}{C$_{2}$H$_{6}$OS}
\setval{meta/gmt_g2rc_118/natoms}{10}
\setval{meta/gmt_g2rc_118/spin}{0}
\setval{meta/gmt_g2rc_88/charge}{0}
\setval{meta/gmt_g2rc_88/formula}{C$_{4}$H$_{6}$}
\setval{meta/gmt_g2rc_88/natoms}{10}
\setval{meta/gmt_g2rc_88/spin}{0}
\setval{meta/gmt_idisp_antdimer/charge}{0}
\setval{meta/gmt_idisp_antdimer/formula}{C$_{28}$H$_{20}$}
\setval{meta/gmt_idisp_antdimer/natoms}{48}
\setval{meta/gmt_idisp_antdimer/spin}{0}
\setval{meta/gmt_idisp_f14f/charge}{0}
\setval{meta/gmt_idisp_f14f/formula}{C$_{14}$H$_{30}$}
\setval{meta/gmt_idisp_f14f/natoms}{44}
\setval{meta/gmt_idisp_f14f/spin}{0}
\setval{meta/gmt_idisp_f22l/charge}{0}
\setval{meta/gmt_idisp_f22l/formula}{C$_{22}$H$_{46}$}
\setval{meta/gmt_idisp_f22l/natoms}{68}
\setval{meta/gmt_idisp_f22l/spin}{0}
\setval{meta/gmt_idisp_octane1/charge}{0}
\setval{meta/gmt_idisp_octane1/formula}{C$_{8}$H$_{18}$}
\setval{meta/gmt_idisp_octane1/natoms}{26}
\setval{meta/gmt_idisp_octane1/spin}{0}
\setval{meta/gmt_idisp_pc22/charge}{0}
\setval{meta/gmt_idisp_pc22/formula}{C$_{16}$H$_{16}$}
\setval{meta/gmt_idisp_pc22/natoms}{32}
\setval{meta/gmt_idisp_pc22/spin}{0}
\setval{meta/gmt_idisp_pxylene/charge}{0}
\setval{meta/gmt_idisp_pxylene/formula}{C$_{8}$H$_{10}$}
\setval{meta/gmt_idisp_pxylene/natoms}{18}
\setval{meta/gmt_idisp_pxylene/spin}{0}
\setval{meta/gmt_idisp_undecan1/charge}{0}
\setval{meta/gmt_idisp_undecan1/formula}{C$_{11}$H$_{24}$}
\setval{meta/gmt_idisp_undecan1/natoms}{35}
\setval{meta/gmt_idisp_undecan1/spin}{0}
\setval{meta/gmt_idisp_undecan2/charge}{0}
\setval{meta/gmt_idisp_undecan2/formula}{C$_{11}$H$_{24}$}
\setval{meta/gmt_idisp_undecan2/natoms}{35}
\setval{meta/gmt_idisp_undecan2/spin}{0}
\setval{meta/gmt_iso34_e27/charge}{0}
\setval{meta/gmt_iso34_e27/formula}{C$_{2}$H$_{6}$O$_{2}$}
\setval{meta/gmt_iso34_e27/natoms}{10}
\setval{meta/gmt_iso34_e27/spin}{0}
\setval{meta/gmt_iso34_e5/charge}{0}
\setval{meta/gmt_iso34_e5/formula}{C$_{4}$H$_{8}$}
\setval{meta/gmt_iso34_e5/natoms}{12}
\setval{meta/gmt_iso34_e5/spin}{0}
\setval{meta/gmt_iso34_p11/charge}{0}
\setval{meta/gmt_iso34_p11/formula}{C$_{8}$H$_{18}$}
\setval{meta/gmt_iso34_p11/natoms}{26}
\setval{meta/gmt_iso34_p11/spin}{0}
\setval{meta/gmt_iso34_p8/charge}{0}
\setval{meta/gmt_iso34_p8/formula}{C$_{5}$H$_{8}$}
\setval{meta/gmt_iso34_p8/natoms}{13}
\setval{meta/gmt_iso34_p8/spin}{0}
\setval{meta/gmt_isol24_i13p/charge}{0}
\setval{meta/gmt_isol24_i13p/formula}{C$_{12}$H$_{12}$N$_{2}$}
\setval{meta/gmt_isol24_i13p/natoms}{26}
\setval{meta/gmt_isol24_i13p/spin}{0}
\setval{meta/gmt_isol24_i16e/charge}{0}
\setval{meta/gmt_isol24_i16e/formula}{C$_{21}$H$_{23}$NO$_{6}$}
\setval{meta/gmt_isol24_i16e/natoms}{51}
\setval{meta/gmt_isol24_i16e/spin}{0}
\setval{meta/gmt_isol24_i16p/charge}{0}
\setval{meta/gmt_isol24_i16p/formula}{C$_{21}$H$_{23}$NO$_{6}$}
\setval{meta/gmt_isol24_i16p/natoms}{51}
\setval{meta/gmt_isol24_i16p/spin}{0}
\setval{meta/gmt_isol24_i17e/charge}{0}
\setval{meta/gmt_isol24_i17e/formula}{C$_{24}$H$_{20}$}
\setval{meta/gmt_isol24_i17e/natoms}{44}
\setval{meta/gmt_isol24_i17e/spin}{0}
\setval{meta/gmt_isol24_i1e/charge}{0}
\setval{meta/gmt_isol24_i1e/formula}{C$_{26}$H$_{42}$O$_{4}$}
\setval{meta/gmt_isol24_i1e/natoms}{72}
\setval{meta/gmt_isol24_i1e/spin}{0}
\setval{meta/gmt_isol24_i1p/charge}{0}
\setval{meta/gmt_isol24_i1p/formula}{C$_{26}$H$_{42}$O$_{4}$}
\setval{meta/gmt_isol24_i1p/natoms}{72}
\setval{meta/gmt_isol24_i1p/spin}{0}
\setval{meta/gmt_isol24_i23e/charge}{1}
\setval{meta/gmt_isol24_i23e/formula}{C$_{16}$H$_{21}$ClN}
\setval{meta/gmt_isol24_i23e/natoms}{39}
\setval{meta/gmt_isol24_i23e/spin}{0}
\setval{meta/gmt_isol24_i24e/charge}{1}
\setval{meta/gmt_isol24_i24e/formula}{C$_{18}$H$_{33}$Si}
\setval{meta/gmt_isol24_i24e/natoms}{52}
\setval{meta/gmt_isol24_i24e/spin}{0}
\setval{meta/gmt_isol24_i24p/charge}{1}
\setval{meta/gmt_isol24_i24p/formula}{C$_{18}$H$_{33}$Si}
\setval{meta/gmt_isol24_i24p/natoms}{52}
\setval{meta/gmt_isol24_i24p/spin}{0}
\setval{meta/gmt_isol24_i3p/charge}{0}
\setval{meta/gmt_isol24_i3p/formula}{C$_{6}$H$_{12}$O$_{6}$}
\setval{meta/gmt_isol24_i3p/natoms}{24}
\setval{meta/gmt_isol24_i3p/spin}{0}
\setval{meta/gmt_isol24_i4e/charge}{0}
\setval{meta/gmt_isol24_i4e/formula}{C$_{30}$H$_{50}$O}
\setval{meta/gmt_isol24_i4e/natoms}{81}
\setval{meta/gmt_isol24_i4e/spin}{0}
\setval{meta/gmt_isol24_i4p/charge}{0}
\setval{meta/gmt_isol24_i4p/formula}{C$_{30}$H$_{50}$O}
\setval{meta/gmt_isol24_i4p/natoms}{81}
\setval{meta/gmt_isol24_i4p/spin}{0}
\setval{meta/gmt_isol24_i5p/charge}{0}
\setval{meta/gmt_isol24_i5p/formula}{C$_{15}$H$_{16}$O}
\setval{meta/gmt_isol24_i5p/natoms}{32}
\setval{meta/gmt_isol24_i5p/spin}{0}
\setval{meta/gmt_isol24_i6e/charge}{0}
\setval{meta/gmt_isol24_i6e/formula}{C$_{26}$H$_{20}$N$_{2}$}
\setval{meta/gmt_isol24_i6e/natoms}{48}
\setval{meta/gmt_isol24_i6e/spin}{0}
\setval{meta/gmt_isol24_i6p/charge}{0}
\setval{meta/gmt_isol24_i6p/formula}{C$_{26}$H$_{20}$N$_{2}$}
\setval{meta/gmt_isol24_i6p/natoms}{48}
\setval{meta/gmt_isol24_i6p/spin}{0}
\setval{meta/gmt_isol24_i7e/charge}{0}
\setval{meta/gmt_isol24_i7e/formula}{C$_{20}$H$_{30}$O}
\setval{meta/gmt_isol24_i7e/natoms}{51}
\setval{meta/gmt_isol24_i7e/spin}{0}
\setval{meta/gmt_isol24_i7p/charge}{0}
\setval{meta/gmt_isol24_i7p/formula}{C$_{20}$H$_{30}$O}
\setval{meta/gmt_isol24_i7p/natoms}{51}
\setval{meta/gmt_isol24_i7p/spin}{0}
\setval{meta/gmt_pconf21_357/charge}{0}
\setval{meta/gmt_pconf21_357/formula}{C$_{13}$H$_{17}$N$_{3}$O$_{4}$}
\setval{meta/gmt_pconf21_357/natoms}{37}
\setval{meta/gmt_pconf21_357/spin}{0}
\setval{meta/gmt_pconf21_gly_pii/charge}{0}
\setval{meta/gmt_pconf21_gly_pii/formula}{C$_{11}$H$_{20}$N$_{4}$O$_{4}$}
\setval{meta/gmt_pconf21_gly_pii/natoms}{39}
\setval{meta/gmt_pconf21_gly_pii/spin}{0}
\setval{meta/gmt_pconf21_ser_ab/charge}{0}
\setval{meta/gmt_pconf21_ser_ab/formula}{C$_{12}$H$_{22}$N$_{4}$O$_{5}$}
\setval{meta/gmt_pconf21_ser_ab/natoms}{43}
\setval{meta/gmt_pconf21_ser_ab/spin}{0}
\setval{meta/gmt_rse43_e38/charge}{0}
\setval{meta/gmt_rse43_e38/formula}{C$_{2}$H$_{6}$O$_{2}$S}
\setval{meta/gmt_rse43_e38/natoms}{11}
\setval{meta/gmt_rse43_e38/spin}{0}
\setval{meta/gmt_rse43_e42/charge}{0}
\setval{meta/gmt_rse43_e42/formula}{C$_{2}$H$_{5}$NO$_{2}$}
\setval{meta/gmt_rse43_e42/natoms}{10}
\setval{meta/gmt_rse43_e42/spin}{0}
\setval{meta/gmt_rse43_e44/charge}{0}
\setval{meta/gmt_rse43_e44/formula}{C$_{4}$H$_{10}$}
\setval{meta/gmt_rse43_e44/natoms}{14}
\setval{meta/gmt_rse43_e44/spin}{0}
\setval{meta/gmt_rse43_p19/charge}{0}
\setval{meta/gmt_rse43_p19/formula}{C$_{4}$H$_{7}$}
\setval{meta/gmt_rse43_p19/natoms}{11}
\setval{meta/gmt_rse43_p19/spin}{1}
\setval{meta/gmt_rse43_p31/charge}{0}
\setval{meta/gmt_rse43_p31/formula}{C$_{3}$H$_{5}$O$_{2}$}
\setval{meta/gmt_rse43_p31/natoms}{10}
\setval{meta/gmt_rse43_p31/spin}{1}
\setval{meta/gmt_rse43_p45/charge}{0}
\setval{meta/gmt_rse43_p45/formula}{C$_{5}$H$_{11}$}
\setval{meta/gmt_rse43_p45/natoms}{16}
\setval{meta/gmt_rse43_p45/spin}{1}
\setval{meta/gmt_sconf_c12/charge}{0}
\setval{meta/gmt_sconf_c12/formula}{C$_{7}$H$_{14}$O$_{5}$}
\setval{meta/gmt_sconf_c12/natoms}{26}
\setval{meta/gmt_sconf_c12/spin}{0}
\setval{meta/gmt_sconf_g3/charge}{0}
\setval{meta/gmt_sconf_g3/formula}{C$_{6}$H$_{12}$O$_{6}$}
\setval{meta/gmt_sconf_g3/natoms}{24}
\setval{meta/gmt_sconf_g3/spin}{0}
\setval{meta/gmt_upu23_7p/charge}{-1}
\setval{meta/gmt_upu23_7p/formula}{C$_{18}$H$_{22}$N$_{4}$O$_{14}$P}
\setval{meta/gmt_upu23_7p/natoms}{59}
\setval{meta/gmt_upu23_7p/spin}{0}
\setval{meta/gmt_w411_propane/charge}{0}
\setval{meta/gmt_w411_propane/formula}{C$_{3}$H$_{8}$}
\setval{meta/gmt_w411_propane/natoms}{11}
\setval{meta/gmt_w411_propane/spin}{0}
\setval{meta/gmt_ybde18_nme3_cbh22/charge}{0}
\setval{meta/gmt_ybde18_nme3_cbh22/formula}{C$_{4}$H$_{13}$B$_{2}$N}
\setval{meta/gmt_ybde18_nme3_cbh22/natoms}{20}
\setval{meta/gmt_ybde18_nme3_cbh22/spin}{0}
\setval{meta/gmt_ybde18_nme3_ch2/charge}{0}
\setval{meta/gmt_ybde18_nme3_ch2/formula}{C$_{4}$H$_{11}$N}
\setval{meta/gmt_ybde18_nme3_ch2/natoms}{16}
\setval{meta/gmt_ybde18_nme3_ch2/spin}{0}
\setval{meta/gmt_ybde18_ph3_cbh22/charge}{0}
\setval{meta/gmt_ybde18_ph3_cbh22/formula}{CH$_{7}$B$_{2}$P}
\setval{meta/gmt_ybde18_ph3_cbh22/natoms}{11}
\setval{meta/gmt_ybde18_ph3_cbh22/spin}{0}
\setval{meta/l7_c2c2pd/charge}{0}
\setval{meta/l7_c2c2pd/formula}{C$_{48}$H$_{24}$}
\setval{meta/l7_c2c2pd/natoms}{72}
\setval{meta/l7_c2c2pd/spin}{0}
\setval{meta/l7_c3a/charge}{0}
\setval{meta/l7_c3a/formula}{C$_{59}$H$_{23}$N$_{5}$}
\setval{meta/l7_c3a/natoms}{87}
\setval{meta/l7_c3a/spin}{0}
\setval{meta/l7_c3gc/charge}{0}
\setval{meta/l7_c3gc/formula}{C$_{63}$H$_{28}$N$_{8}$O$_{2}$}
\setval{meta/l7_c3gc/natoms}{101}
\setval{meta/l7_c3gc/spin}{0}
\setval{meta/l7_c3gc_vertical_cation/charge}{1}
\setval{meta/l7_c3gc_vertical_cation/formula}{C$_{63}$H$_{28}$N$_{8}$O$_{2}$}
\setval{meta/l7_c3gc_vertical_cation/natoms}{101}
\setval{meta/l7_c3gc_vertical_cation/spin}{1}
\setval{meta/l7_cbh/charge}{0}
\setval{meta/l7_cbh/formula}{C$_{36}$H$_{76}$}
\setval{meta/l7_cbh/natoms}{112}
\setval{meta/l7_cbh/spin}{0}
\setval{meta/l7_gcgc/charge}{0}
\setval{meta/l7_gcgc/formula}{C$_{18}$H$_{20}$N$_{16}$O$_{4}$}
\setval{meta/l7_gcgc/natoms}{58}
\setval{meta/l7_gcgc/spin}{0}
\setval{meta/l7_phe/charge}{0}
\setval{meta/l7_phe/formula}{C$_{33}$H$_{42}$N$_{6}$O$_{6}$}
\setval{meta/l7_phe/natoms}{87}
\setval{meta/l7_phe/spin}{0}
\setval{meta/lc_s12l_3a/charge}{0}
\setval{meta/lc_s12l_3a/formula}{C$_{55}$H$_{47}$N$_{5}$O$_{19}$}
\setval{meta/lc_s12l_3a/natoms}{126}
\setval{meta/lc_s12l_3a/spin}{0}
\setval{meta/lc_s12l_4a/charge}{0}
\setval{meta/lc_s12l_4a/formula}{C$_{120}$H$_{28}$}
\setval{meta/lc_s12l_4a/natoms}{148}
\setval{meta/lc_s12l_4a/spin}{0}
\setval{meta/lc_s12l_4a_vertical_cation/charge}{1}
\setval{meta/lc_s12l_4a_vertical_cation/formula}{C$_{120}$H$_{28}$}
\setval{meta/lc_s12l_4a_vertical_cation/natoms}{148}
\setval{meta/lc_s12l_4a_vertical_cation/spin}{1}
\setval{meta/lc_s12l_5a/charge}{0}
\setval{meta/lc_s12l_5a/formula}{C$_{62}$H$_{68}$N$_{8}$O$_{6}$}
\setval{meta/lc_s12l_5a/natoms}{144}
\setval{meta/lc_s12l_5a/spin}{0}
\setval{meta/lc_s12l_6a/charge}{1}
\setval{meta/lc_s12l_6a/formula}{C$_{40}$H$_{48}$N$_{25}$O$_{12}$}
\setval{meta/lc_s12l_6a/natoms}{125}
\setval{meta/lc_s12l_6a/spin}{0}
\setval{meta/lc_s12l_7a/charge}{2}
\setval{meta/lc_s12l_7a/formula}{C$_{60}$H$_{72}$FeN$_{30}$O$_{14}$}
\setval{meta/lc_s12l_7a/natoms}{177}
\setval{meta/lc_s12l_7a/spin}{0}
\setval{meta/lc_s12l_7a_vertical_cation/charge}{3}
\setval{meta/lc_s12l_7a_vertical_cation/formula}{C$_{60}$H$_{72}$FeN$_{30}$O$_{14}$}
\setval{meta/lc_s12l_7a_vertical_cation/natoms}{177}
\setval{meta/lc_s12l_7a_vertical_cation/spin}{1}
\setval{meta/lc_s12l_host5/charge}{0}
\setval{meta/lc_s12l_host5/formula}{C$_{58}$H$_{62}$N$_{6}$O$_{4}$}
\setval{meta/lc_s12l_host5/natoms}{130}
\setval{meta/lc_s12l_host5/spin}{0}
\setval{meta/lc_s30l_07/charge}{0}
\setval{meta/lc_s30l_07/formula}{C$_{104}$H$_{52}$}
\setval{meta/lc_s30l_07/natoms}{156}
\setval{meta/lc_s30l_07/spin}{0}
\setval{meta/lc_s30l_13/charge}{0}
\setval{meta/lc_s30l_13/formula}{C$_{92}$H$_{89}$N$_{11}$O$_{13}$}
\setval{meta/lc_s30l_13/natoms}{205}
\setval{meta/lc_s30l_13/spin}{0}
\setval{meta/lc_s30l_19/charge}{0}
\setval{meta/lc_s30l_19/formula}{C$_{47}$H$_{80}$O$_{36}$}
\setval{meta/lc_s30l_19/natoms}{163}
\setval{meta/lc_s30l_19/spin}{0}
\setval{meta/lc_s30l_29/charge}{-1}
\setval{meta/lc_s30l_29/formula}{C$_{48}$H$_{61}$N$_{6}$O$_{6}$}
\setval{meta/lc_s30l_29/natoms}{121}
\setval{meta/lc_s30l_29/spin}{0}
\setval{meta/lnci16_2xhb238_host/charge}{0}
\setval{meta/lnci16_2xhb238_host/formula}{C$_{366}$H$_{54}$}
\setval{meta/lnci16_2xhb238_host/natoms}{420}
\setval{meta/lnci16_2xhb238_host/spin}{0}
\setval{meta/lnci16_2xhb238_host_vertical_cation/charge}{1}
\setval{meta/lnci16_2xhb238_host_vertical_cation/formula}{C$_{366}$H$_{54}$}
\setval{meta/lnci16_2xhb238_host_vertical_cation/natoms}{420}
\setval{meta/lnci16_2xhb238_host_vertical_cation/spin}{1}
\setval{meta/lnci16_bntube_complex/charge}{0}
\setval{meta/lnci16_bntube_complex/formula}{C$_{3}$H$_{39}$B$_{168}$N$_{169}$O$_{2}$}
\setval{meta/lnci16_bntube_complex/natoms}{381}
\setval{meta/lnci16_bntube_complex/spin}{0}
\setval{meta/lnci16_bpocbenz_complex/charge}{0}
\setval{meta/lnci16_bpocbenz_complex/formula}{b$_{24}$c$_{246}$h$_{126}$o$_{48}$}
\setval{meta/lnci16_bpocbenz_complex/natoms}{444}
\setval{meta/lnci16_bpocbenz_complex/spin}{0}
\setval{meta/lnci16_bpocmeoh_complex/charge}{0}
\setval{meta/lnci16_bpocmeoh_complex/formula}{b$_{24}$c$_{241}$h$_{124}$o$_{49}$}
\setval{meta/lnci16_bpocmeoh_complex/natoms}{438}
\setval{meta/lnci16_bpocmeoh_complex/spin}{0}
\setval{meta/lnci16_brcap_complex/charge}{0}
\setval{meta/lnci16_brcap_complex/formula}{C$_{180}$H$_{136}$Br$_{4}$F$_{16}$N$_{20}$O$_{24}$}
\setval{meta/lnci16_brcap_complex/natoms}{380}
\setval{meta/lnci16_brcap_complex/spin}{0}
\setval{meta/lnci16_dithbrcap_complex/charge}{0}
\setval{meta/lnci16_dithbrcap_complex/formula}{C$_{188}$H$_{152}$Br$_{4}$F$_{16}$N$_{20}$O$_{24}$S$_{4}$}
\setval{meta/lnci16_dithbrcap_complex/natoms}{408}
\setval{meta/lnci16_dithbrcap_complex/spin}{0}
\setval{meta/lnci16_dna_guest/charge}{0}
\setval{meta/lnci16_dna_guest/formula}{C$_{135}$H$_{171}$N$_{54}$O$_{82}$P$_{13}$}
\setval{meta/lnci16_dna_guest/natoms}{455}
\setval{meta/lnci16_dna_guest/spin}{0}
\setval{meta/lnci16_dna_host/charge}{0}
\setval{meta/lnci16_dna_host/formula}{C$_{135}$H$_{171}$N$_{54}$O$_{82}$P$_{13}$}
\setval{meta/lnci16_dna_host/natoms}{455}
\setval{meta/lnci16_dna_host/spin}{0}
\setval{meta/lnci16_fullgraph_guest/charge}{0}
\setval{meta/lnci16_fullgraph_guest/formula}{C$_{248}$H$_{108}$O$_{24}$S$_{4}$}
\setval{meta/lnci16_fullgraph_guest/natoms}{384}
\setval{meta/lnci16_fullgraph_guest/spin}{0}
\setval{meta/lnci16_fullgraph_guest_vertical_cation/charge}{1}
\setval{meta/lnci16_fullgraph_guest_vertical_cation/formula}{C$_{248}$H$_{108}$O$_{24}$S$_{4}$}
\setval{meta/lnci16_fullgraph_guest_vertical_cation/natoms}{384}
\setval{meta/lnci16_fullgraph_guest_vertical_cation/spin}{1}
\setval{meta/lnci16_grama_guest/charge}{0}
\setval{meta/lnci16_grama_guest/formula}{C$_{99}$H$_{140}$N$_{20}$O$_{17}$}
\setval{meta/lnci16_grama_guest/natoms}{276}
\setval{meta/lnci16_grama_guest/spin}{0}
\setval{meta/lnci16_grama_guest_vertical_cation/charge}{1}
\setval{meta/lnci16_grama_guest_vertical_cation/formula}{C$_{99}$H$_{140}$N$_{20}$O$_{17}$}
\setval{meta/lnci16_grama_guest_vertical_cation/natoms}{276}
\setval{meta/lnci16_grama_guest_vertical_cation/spin}{1}
\setval{meta/lnci16_molmus_complex/charge}{0}
\setval{meta/lnci16_molmus_complex/formula}{C$_{154}$H$_{236}$N$_{12}$O$_{66}$}
\setval{meta/lnci16_molmus_complex/natoms}{468}
\setval{meta/lnci16_molmus_complex/spin}{0}
\setval{meta/lnci16_molmus_guest/charge}{0}
\setval{meta/lnci16_molmus_guest/formula}{C$_{77}$H$_{118}$N$_{6}$O$_{33}$}
\setval{meta/lnci16_molmus_guest/natoms}{234}
\setval{meta/lnci16_molmus_guest/spin}{0}
\setval{meta/lnci16_molmus_guest_vertical_cation/charge}{1}
\setval{meta/lnci16_molmus_guest_vertical_cation/formula}{C$_{77}$H$_{118}$N$_{6}$O$_{33}$}
\setval{meta/lnci16_molmus_guest_vertical_cation/natoms}{234}
\setval{meta/lnci16_molmus_guest_vertical_cation/spin}{1}
\setval{meta/mor41_pr24/charge}{0}
\setval{meta/mor41_pr24/formula}{C$_{43}$H$_{72}$Cl$_{2}$P$_{2}$Ru}
\setval{meta/mor41_pr24/natoms}{120}
\setval{meta/mor41_pr24/spin}{0}
\setval{meta/mor41_pr25/charge}{0}
\setval{meta/mor41_pr25/formula}{C$_{46}$H$_{65}$Cl$_{2}$N$_{2}$PRu}
\setval{meta/mor41_pr25/natoms}{117}
\setval{meta/mor41_pr25/spin}{0}
\setval{meta/pah_acene16_triplet/charge}{0}
\setval{meta/pah_acene16_triplet/formula}{C$_{66}$H$_{36}$}
\setval{meta/pah_acene16_triplet/natoms}{102}
\setval{meta/pah_acene16_triplet/spin}{2}
\setval{meta/pah_acene20_bs_singlet/charge}{0}
\setval{meta/pah_acene20_bs_singlet/formula}{C$_{82}$H$_{44}$}
\setval{meta/pah_acene20_bs_singlet/natoms}{126}
\setval{meta/pah_acene20_bs_singlet/spin}{0}
\setval{meta/pah_acene20_triplet/charge}{0}
\setval{meta/pah_acene20_triplet/formula}{C$_{82}$H$_{44}$}
\setval{meta/pah_acene20_triplet/natoms}{126}
\setval{meta/pah_acene20_triplet/spin}{2}
\setval{meta/pah_acene8_bs_singlet/charge}{0}
\setval{meta/pah_acene8_bs_singlet/formula}{C$_{34}$H$_{20}$}
\setval{meta/pah_acene8_bs_singlet/natoms}{54}
\setval{meta/pah_acene8_bs_singlet/spin}{0}
\setval{meta/pah_acene8_triplet/charge}{0}
\setval{meta/pah_acene8_triplet/formula}{C$_{34}$H$_{20}$}
\setval{meta/pah_acene8_triplet/natoms}{54}
\setval{meta/pah_acene8_triplet/spin}{2}
\setval{meta/pah_triangulene3_triplet/charge}{0}
\setval{meta/pah_triangulene3_triplet/formula}{C$_{22}$H$_{12}$}
\setval{meta/pah_triangulene3_triplet/natoms}{34}
\setval{meta/pah_triangulene3_triplet/spin}{2}
\setval{meta/pah_triangulene7_hs/charge}{0}
\setval{meta/pah_triangulene7_hs/formula}{C$_{78}$H$_{24}$}
\setval{meta/pah_triangulene7_hs/natoms}{102}
\setval{meta/pah_triangulene7_hs/spin}{6}
\setval{meta/pah_triangulene8_hs/charge}{0}
\setval{meta/pah_triangulene8_hs/formula}{C$_{97}$H$_{27}$}
\setval{meta/pah_triangulene8_hs/natoms}{124}
\setval{meta/pah_triangulene8_hs/spin}{7}
\setval{meta/pcluster_p1plus_ms1half/charge}{-4}
\setval{meta/pcluster_p1plus_ms1half/formula}{C$_{23}$H$_{45}$Fe$_{8}$N$_{8}$O$_{9}$S$_{13}$}
\setval{meta/pcluster_p1plus_ms1half/natoms}{106}
\setval{meta/pcluster_p1plus_ms1half/spin}{1}
\setval{meta/pcluster_pn_hs/charge}{-4}
\setval{meta/pcluster_pn_hs/formula}{C$_{23}$H$_{46}$Fe$_{8}$N$_{8}$O$_{9}$S$_{13}$}
\setval{meta/pcluster_pn_hs/natoms}{107}
\setval{meta/pcluster_pn_hs/spin}{32}
\setval{meta/pcluster_pn_ms0/charge}{-4}
\setval{meta/pcluster_pn_ms0/formula}{C$_{23}$H$_{46}$Fe$_{8}$N$_{8}$O$_{9}$S$_{13}$}
\setval{meta/pcluster_pn_ms0/natoms}{107}
\setval{meta/pcluster_pn_ms0/spin}{0}
\setval{meta/pcluster_pox_ms3/charge}{-4}
\setval{meta/pcluster_pox_ms3/formula}{C$_{23}$H$_{44}$Fe$_{8}$N$_{8}$O$_{9}$S$_{13}$}
\setval{meta/pcluster_pox_ms3/natoms}{105}
\setval{meta/pcluster_pox_ms3/spin}{6}
\setval{meta/pcluster_synthetic_hs/charge}{0}
\setval{meta/pcluster_synthetic_hs/formula}{C$_{34}$H$_{96}$Fe$_{8}$N$_{8}$S$_{9}$Si$_{8}$}
\setval{meta/pcluster_synthetic_hs/natoms}{163}
\setval{meta/pcluster_synthetic_hs/spin}{34}
\setval{meta/project_cr2_r2a_triplet/charge}{0}
\setval{meta/project_cr2_r2a_triplet/formula}{Cr$_{2}$}
\setval{meta/project_cr2_r2a_triplet/natoms}{2}
\setval{meta/project_cr2_r2a_triplet/spin}{2}
\setval{meta/rost61_m100/charge}{-1}
\setval{meta/rost61_m100/formula}{C$_{17}$H$_{11}$Cl$_{3}$F$_{10}$MoN$_{3}$}
\setval{meta/rost61_m100/natoms}{45}
\setval{meta/rost61_m100/spin}{2}
\setval{meta/rost61_m103/charge}{0}
\setval{meta/rost61_m103/formula}{C$_{8}$H$_{16}$Cl$_{4}$MoO$_{2}$}
\setval{meta/rost61_m103/natoms}{31}
\setval{meta/rost61_m103/spin}{2}
\setval{meta/rost61_m108/charge}{0}
\setval{meta/rost61_m108/formula}{C$_{4}$H$_{10}$Cl$_{4}$O$_{2}$W}
\setval{meta/rost61_m108/natoms}{21}
\setval{meta/rost61_m108/spin}{2}
\setval{meta/rost61_m109/charge}{1}
\setval{meta/rost61_m109/formula}{C$_{14}$H$_{31}$Cl$_{2}$OOsP$_{3}$}
\setval{meta/rost61_m109/natoms}{52}
\setval{meta/rost61_m109/spin}{1}
\setval{meta/rost61_m11/charge}{1}
\setval{meta/rost61_m11/formula}{C$_{10}$H$_{23}$CrNS$_{2}$}
\setval{meta/rost61_m11/natoms}{37}
\setval{meta/rost61_m11/spin}{3}
\setval{meta/rost61_m113/charge}{0}
\setval{meta/rost61_m113/formula}{C$_{14}$H$_{19}$Zr}
\setval{meta/rost61_m113/natoms}{34}
\setval{meta/rost61_m113/spin}{1}
\setval{meta/rost61_m114/charge}{0}
\setval{meta/rost61_m114/formula}{C$_{4}$H$_{10}$Cl$_{3}$NbO$_{2}$}
\setval{meta/rost61_m114/natoms}{20}
\setval{meta/rost61_m114/spin}{2}
\setval{meta/rost61_m116/charge}{0}
\setval{meta/rost61_m116/formula}{C$_{24}$H$_{42}$ClN$_{2}$NbP$_{2}$Si$_{4}$}
\setval{meta/rost61_m116/natoms}{76}
\setval{meta/rost61_m116/spin}{2}
\setval{meta/rost61_m126/charge}{0}
\setval{meta/rost61_m126/formula}{C$_{20}$H$_{28}$Cl$_{2}$N$_{2}$O$_{2}$Rh}
\setval{meta/rost61_m126/natoms}{55}
\setval{meta/rost61_m126/spin}{1}
\setval{meta/rost61_m127/charge}{0}
\setval{meta/rost61_m127/formula}{C$_{23}$H$_{47}$Cl$_{2}$P$_{2}$Si$_{2}$Zr}
\setval{meta/rost61_m127/natoms}{77}
\setval{meta/rost61_m127/spin}{1}
\setval{meta/rost61_m131/charge}{1}
\setval{meta/rost61_m131/formula}{C$_{15}$H$_{17}$ClN$_{2}$PdS$_{2}$}
\setval{meta/rost61_m131/natoms}{38}
\setval{meta/rost61_m131/spin}{1}
\setval{meta/rost61_m133/charge}{0}
\setval{meta/rost61_m133/formula}{C$_{14}$H$_{38}$P$_{4}$S$_{2}$Tc}
\setval{meta/rost61_m133/natoms}{59}
\setval{meta/rost61_m133/spin}{1}
\setval{meta/rost61_m134/charge}{0}
\setval{meta/rost61_m134/formula}{C$_{14}$H$_{8}$AgN$_{2}$O$_{8}$}
\setval{meta/rost61_m134/natoms}{33}
\setval{meta/rost61_m134/spin}{1}
\setval{meta/rost61_m136/charge}{0}
\setval{meta/rost61_m136/formula}{C$_{22}$H$_{14}$AgN$_{4}$O$_{4}$}
\setval{meta/rost61_m136/natoms}{45}
\setval{meta/rost61_m136/spin}{1}
\setval{meta/rost61_m141/charge}{2}
\setval{meta/rost61_m141/formula}{C$_{24}$H$_{32}$IrN$_{4}$}
\setval{meta/rost61_m141/natoms}{61}
\setval{meta/rost61_m141/spin}{1}
\setval{meta/rost61_m142/charge}{0}
\setval{meta/rost61_m142/formula}{C$_{9}$H$_{23}$Cl$_{2}$IrP}
\setval{meta/rost61_m142/natoms}{36}
\setval{meta/rost61_m142/spin}{1}
\setval{meta/rost61_m145/charge}{0}
\setval{meta/rost61_m145/formula}{C$_{16}$H$_{26}$Si$_{2}$Y}
\setval{meta/rost61_m145/natoms}{45}
\setval{meta/rost61_m145/spin}{1}
\setval{meta/rost61_m147/charge}{-1}
\setval{meta/rost61_m147/formula}{C$_{24}$H$_{39}$Si$_{3}$Y}
\setval{meta/rost61_m147/natoms}{67}
\setval{meta/rost61_m147/spin}{1}
\setval{meta/rost61_m150/charge}{-1}
\setval{meta/rost61_m150/formula}{C$_{18}$H$_{54}$N$_{3}$ScSi$_{6}$}
\setval{meta/rost61_m150/natoms}{82}
\setval{meta/rost61_m150/spin}{1}
\setval{meta/rost61_m19/charge}{1}
\setval{meta/rost61_m19/formula}{C$_{9}$H$_{19}$CoN$_{4}$O$_{5}$}
\setval{meta/rost61_m19/natoms}{38}
\setval{meta/rost61_m19/spin}{1}
\setval{meta/rost61_m22/charge}{0}
\setval{meta/rost61_m22/formula}{C$_{8}$H$_{18}$CoN$_{4}$O$_{6}$}
\setval{meta/rost61_m22/natoms}{37}
\setval{meta/rost61_m22/spin}{1}
\setval{meta/rost61_m28/charge}{0}
\setval{meta/rost61_m28/formula}{C$_{9}$H$_{21}$Cl$_{3}$CrN$_{3}$O$_{3}$}
\setval{meta/rost61_m28/natoms}{40}
\setval{meta/rost61_m28/spin}{3}
\setval{meta/rost61_m30/charge}{1}
\setval{meta/rost61_m30/formula}{C$_{5}$H$_{5}$Br$_{2}$V}
\setval{meta/rost61_m30/natoms}{13}
\setval{meta/rost61_m30/spin}{1}
\setval{meta/rost61_m34/charge}{0}
\setval{meta/rost61_m34/formula}{C$_{10}$H$_{10}$Br$_{2}$Ta}
\setval{meta/rost61_m34/natoms}{23}
\setval{meta/rost61_m34/spin}{1}
\setval{meta/rost61_m36/charge}{0}
\setval{meta/rost61_m36/formula}{C$_{10}$H$_{10}$Cl$_{2}$Nb}
\setval{meta/rost61_m36/natoms}{23}
\setval{meta/rost61_m36/spin}{1}
\setval{meta/rost61_m39/charge}{0}
\setval{meta/rost61_m39/formula}{C$_{15}$H$_{40}$CrN$_{4}$Si$_{3}$}
\setval{meta/rost61_m39/natoms}{63}
\setval{meta/rost61_m39/spin}{2}
\setval{meta/rost61_m40/charge}{0}
\setval{meta/rost61_m40/formula}{C$_{9}$H$_{7}$MoO$_{3}$}
\setval{meta/rost61_m40/natoms}{20}
\setval{meta/rost61_m40/spin}{1}
\setval{meta/rost61_m42/charge}{-1}
\setval{meta/rost61_m42/formula}{C$_{9}$H$_{7}$ClMoO$_{3}$}
\setval{meta/rost61_m42/natoms}{21}
\setval{meta/rost61_m42/spin}{1}
\setval{meta/rost61_m43/charge}{0}
\setval{meta/rost61_m43/formula}{C$_{23}$H$_{23}$PZr}
\setval{meta/rost61_m43/natoms}{48}
\setval{meta/rost61_m43/spin}{2}
\setval{meta/rost61_m49/charge}{2}
\setval{meta/rost61_m49/formula}{C$_{11}$H$_{18}$CuN$_{2}$O$_{2}$}
\setval{meta/rost61_m49/natoms}{34}
\setval{meta/rost61_m49/spin}{1}
\setval{meta/rost61_m51/charge}{2}
\setval{meta/rost61_m51/formula}{C$_{17}$H$_{25}$CuN$_{3}$O$_{5}$}
\setval{meta/rost61_m51/natoms}{51}
\setval{meta/rost61_m51/spin}{1}
\setval{meta/rost61_m54/charge}{0}
\setval{meta/rost61_m54/formula}{C$_{29}$H$_{41}$Cl$_{2}$CrN$_{2}$O$_{2}$}
\setval{meta/rost61_m54/natoms}{77}
\setval{meta/rost61_m54/spin}{3}
\setval{meta/rost61_m60/charge}{0}
\setval{meta/rost61_m60/formula}{C$_{24}$H$_{30}$N$_{2}$P$_{3}$RuSi}
\setval{meta/rost61_m60/natoms}{61}
\setval{meta/rost61_m60/spin}{1}
\setval{meta/rost61_m67/charge}{1}
\setval{meta/rost61_m67/formula}{C$_{22}$H$_{25}$NOTi}
\setval{meta/rost61_m67/natoms}{50}
\setval{meta/rost61_m67/spin}{1}
\setval{meta/rost61_m69/charge}{-1}
\setval{meta/rost61_m69/formula}{C$_{10}$H$_{10}$Cl$_{2}$Ti}
\setval{meta/rost61_m69/natoms}{23}
\setval{meta/rost61_m69/spin}{1}
\setval{meta/rost61_m7/charge}{1}
\setval{meta/rost61_m7/formula}{C$_{6}$H$_{15}$CrNS$_{2}$}
\setval{meta/rost61_m7/natoms}{25}
\setval{meta/rost61_m7/spin}{5}
\setval{meta/rost61_m71/charge}{0}
\setval{meta/rost61_m71/formula}{C$_{10}$H$_{17}$Cl$_{2}$O$_{2}$W}
\setval{meta/rost61_m71/natoms}{32}
\setval{meta/rost61_m71/spin}{1}
\setval{meta/rost61_m84/charge}{0}
\setval{meta/rost61_m84/formula}{C$_{23}$H$_{20}$Cl$_{2}$PRu}
\setval{meta/rost61_m84/natoms}{47}
\setval{meta/rost61_m84/spin}{1}
\setval{meta/rost61_m88/charge}{0}
\setval{meta/rost61_m88/formula}{C$_{11}$H$_{13}$V}
\setval{meta/rost61_m88/natoms}{25}
\setval{meta/rost61_m88/spin}{2}
\setval{meta/rost61_m92/charge}{0}
\setval{meta/rost61_m92/formula}{C$_{12}$H$_{24}$P$_{2}$V}
\setval{meta/rost61_m92/natoms}{39}
\setval{meta/rost61_m92/spin}{3}
\setval{meta/rost61_m94/charge}{0}
\setval{meta/rost61_m94/formula}{C$_{23}$H$_{32}$P$_{2}$SiV}
\setval{meta/rost61_m94/natoms}{59}
\setval{meta/rost61_m94/spin}{3}
\setval{meta/rost61_m98/charge}{0}
\setval{meta/rost61_m98/formula}{C$_{23}$H$_{31}$Cl$_{2}$P$_{2}$SiV}
\setval{meta/rost61_m98/natoms}{60}
\setval{meta/rost61_m98/spin}{2}
\setval{meta/s12l_4a_radical_anion/charge}{-1}
\setval{meta/s12l_4a_radical_anion/formula}{C$_{120}$H$_{28}$}
\setval{meta/s12l_4a_radical_anion/natoms}{148}
\setval{meta/s12l_4a_radical_anion/spin}{1}
\setval{meta/s30l_01_di/charge}{0}
\setval{meta/s30l_01_di/formula}{C$_{54}$H$_{34}$N$_{4}$}
\setval{meta/s30l_01_di/natoms}{92}
\setval{meta/s30l_01_di/spin}{0}
\setval{meta/s30l_02_di/charge}{0}
\setval{meta/s30l_02_di/formula}{C$_{50}$H$_{34}$N$_{2}$}
\setval{meta/s30l_02_di/natoms}{86}
\setval{meta/s30l_02_di/spin}{0}
\setval{meta/s30l_03_di/charge}{0}
\setval{meta/s30l_03_di/formula}{C$_{55}$H$_{47}$N$_{5}$O$_{19}$}
\setval{meta/s30l_03_di/natoms}{126}
\setval{meta/s30l_03_di/spin}{0}
\setval{meta/s30l_04_di/charge}{0}
\setval{meta/s30l_04_di/formula}{C$_{48}$H$_{44}$ClN$_{5}$O$_{15}$}
\setval{meta/s30l_04_di/natoms}{113}
\setval{meta/s30l_04_di/spin}{0}
\setval{meta/s30l_05_di/charge}{0}
\setval{meta/s30l_05_di/formula}{C$_{55}$H$_{31}$N$_{7}$O$_{7}$}
\setval{meta/s30l_05_di/natoms}{100}
\setval{meta/s30l_05_di/spin}{0}
\setval{meta/s30l_06_di/charge}{0}
\setval{meta/s30l_06_di/formula}{C$_{54}$H$_{30}$N$_{8}$}
\setval{meta/s30l_06_di/natoms}{92}
\setval{meta/s30l_06_di/spin}{0}
\setval{meta/s30l_09_di/charge}{0}
\setval{meta/s30l_09_di/formula}{C$_{120}$H$_{28}$}
\setval{meta/s30l_09_di/natoms}{148}
\setval{meta/s30l_09_di/spin}{0}
\setval{meta/s30l_10_di/charge}{0}
\setval{meta/s30l_10_di/formula}{C$_{130}$H$_{28}$}
\setval{meta/s30l_10_di/natoms}{158}
\setval{meta/s30l_10_di/spin}{0}
\setval{meta/s30l_11_di/charge}{0}
\setval{meta/s30l_11_di/formula}{C$_{110}$H$_{20}$S$_{10}$}
\setval{meta/s30l_11_di/natoms}{140}
\setval{meta/s30l_11_di/spin}{0}
\setval{meta/s30l_11_di_vertical_cation/charge}{1}
\setval{meta/s30l_11_di_vertical_cation/formula}{C$_{110}$H$_{20}$S$_{10}$}
\setval{meta/s30l_11_di_vertical_cation/natoms}{140}
\setval{meta/s30l_11_di_vertical_cation/spin}{1}
\setval{meta/s30l_12_di/charge}{0}
\setval{meta/s30l_12_di/formula}{C$_{120}$H$_{20}$S$_{10}$}
\setval{meta/s30l_12_di/natoms}{150}
\setval{meta/s30l_12_di/spin}{0}
\setval{meta/s30l_15_di/charge}{0}
\setval{meta/s30l_15_di/formula}{C$_{31}$H$_{18}$F$_{15}$I$_{3}$N$_{2}$}
\setval{meta/s30l_15_di/natoms}{69}
\setval{meta/s30l_15_di/spin}{0}
\setval{meta/s30l_16_di/charge}{0}
\setval{meta/s30l_16_di/formula}{C$_{34}$H$_{19}$F$_{15}$I$_{3}$N$_{3}$}
\setval{meta/s30l_16_di/natoms}{74}
\setval{meta/s30l_16_di/spin}{0}
\setval{meta/s30l_17_di/charge}{0}
\setval{meta/s30l_17_di/formula}{C$_{62}$H$_{68}$N$_{8}$O$_{6}$}
\setval{meta/s30l_17_di/natoms}{144}
\setval{meta/s30l_17_di/spin}{0}
\setval{meta/s30l_18_di/charge}{0}
\setval{meta/s30l_18_di/formula}{C$_{64}$H$_{66}$N$_{6}$O$_{6}$}
\setval{meta/s30l_18_di/natoms}{142}
\setval{meta/s30l_18_di/spin}{0}
\setval{meta/s30l_22_di/charge}{0}
\setval{meta/s30l_22_di/formula}{C$_{45}$H$_{70}$N$_{10}$O$_{8}$}
\setval{meta/s30l_22_di/natoms}{133}
\setval{meta/s30l_22_di/spin}{0}
\setval{meta/s30l_23_di/charge}{1}
\setval{meta/s30l_23_di/formula}{C$_{45}$H$_{42}$N$_{11}$}
\setval{meta/s30l_23_di/natoms}{98}
\setval{meta/s30l_23_di/spin}{0}
\setval{meta/s30l_25_di/charge}{4}
\setval{meta/s30l_25_di/formula}{C$_{78}$H$_{60}$N$_{4}$}
\setval{meta/s30l_25_di/natoms}{142}
\setval{meta/s30l_25_di/spin}{0}
\setval{meta/s30l_26_di/charge}{4}
\setval{meta/s30l_26_di/formula}{C$_{78}$H$_{60}$N$_{4}$}
\setval{meta/s30l_26_di/natoms}{142}
\setval{meta/s30l_26_di/spin}{0}
\setval{meta/smoke_butadiene_rks/charge}{0}
\setval{meta/smoke_butadiene_rks/formula}{C$_{4}$H$_{6}$}
\setval{meta/smoke_butadiene_rks/natoms}{10}
\setval{meta/smoke_butadiene_rks/spin}{0}
\setval{meta/smoke_cytosine_rks/charge}{0}
\setval{meta/smoke_cytosine_rks/formula}{C$_{4}$H$_{5}$N$_{3}$O}
\setval{meta/smoke_cytosine_rks/natoms}{13}
\setval{meta/smoke_cytosine_rks/spin}{0}
\setval{meta/smoke_h2o_rks/charge}{0}
\setval{meta/smoke_h2o_rks/formula}{H$_{2}$O}
\setval{meta/smoke_h2o_rks/natoms}{3}
\setval{meta/smoke_h2o_rks/spin}{0}
\setval{meta/smoke_o2_triplet/charge}{0}
\setval{meta/smoke_o2_triplet/formula}{O$_{2}$}
\setval{meta/smoke_o2_triplet/natoms}{2}
\setval{meta/smoke_o2_triplet/spin}{2}
\setval{meta/smoke_oh_uks/charge}{0}
\setval{meta/smoke_oh_uks/formula}{HO}
\setval{meta/smoke_oh_uks/natoms}{2}
\setval{meta/smoke_oh_uks/spin}{1}
\setval{meta/user_identified6/charge}{0}
\setval{meta/user_identified6/formula}{C$_{94}$H$_{73}$BN$_{2}$}
\setval{meta/user_identified6/natoms}{170}
\setval{meta/user_identified6/spin}{0}
\setval{mn12rr/Eold}{-18465.912664}
\setval{mn12rr/Nn}{13}
\setval{mn12rr/Nw}{59}
\setval{mn12rr/dEold}{7.9\times10^{-10}}
\setval{mn12rr/diis/N}{90}
\setval{mn12rr/diis/status}{converged}
\setval{mn12rr/diis/t}{21898}
\setval{mn12rr/gsw}{0.022}
\setval{mn12rr/taux}{143}
\setval{mn12same/dE}{$7.3\times10^{-10}$}
\setval{mn12sw/dEmax}{$3.6\times10^{-11}$}
\setval{mn12sw/loc/N}{87}
\setval{mn12sw/loc/Nw}{75}
\setval{mn12sw/loc/gsw}{0.019}
\setval{pair/ecp/femoco_li2019_hs/outcome}{neither}
\setval{pair/ecp/femoco_li2019_hs/sametrace}{55}
\setval{pair/ecp/mor41_pr24/build}{1.3}
\setval{pair/ecp/mor41_pr24/dE}{$9.6\times10^{-11}$}
\setval{pair/ecp/mor41_pr24/dEmEh}{0.00}
\setval{pair/ecp/mor41_pr24/daux}{10}
\setval{pair/ecp/mor41_pr24/dfock}{137}
\setval{pair/ecp/mor41_pr24/fred}{23.1}
\setval{pair/ecp/mor41_pr24/lower}{ris}
\setval{pair/ecp/mor41_pr24/mvp}{4.0}
\setval{pair/ecp/mor41_pr24/outcome}{paired}
\setval{pair/ecp/mor41_pr24/r}{0.05}
\setval{pair/ecp/mor41_pr24/ratio}{1.16}
\setval{pair/ecp/mor41_pr24/sametrace}{0}
\setval{pair/ecp/mor41_pr24/save}{0.86}
\setval{pair/ecp/mor41_pr24/taux}{1.4}
\setval{pair/ecp/mor41_pr24/tf}{29}
\setval{pair/ecp/mor41_pr24/wred}{13.7}
\setval{pair/ecp/mor41_pr25/build}{1.4}
\setval{pair/ecp/mor41_pr25/dE}{$6.2\times10^{-11}$}
\setval{pair/ecp/mor41_pr25/dEmEh}{0.00}
\setval{pair/ecp/mor41_pr25/daux}{12}
\setval{pair/ecp/mor41_pr25/dfock}{159}
\setval{pair/ecp/mor41_pr25/fred}{18.2}
\setval{pair/ecp/mor41_pr25/lower}{ris}
\setval{pair/ecp/mor41_pr25/mvp}{4.0}
\setval{pair/ecp/mor41_pr25/outcome}{paired}
\setval{pair/ecp/mor41_pr25/r}{0.05}
\setval{pair/ecp/mor41_pr25/ratio}{1.11}
\setval{pair/ecp/mor41_pr25/sametrace}{6}
\setval{pair/ecp/mor41_pr25/save}{0.75}
\setval{pair/ecp/mor41_pr25/taux}{1.5}
\setval{pair/ecp/mor41_pr25/tf}{33}
\setval{pair/ecp/mor41_pr25/wred}{10.3}
\setval{pair/ecp/rost61_m100/build}{0.7}
\setval{pair/ecp/rost61_m100/dE}{$3.8\times10^{-11}$}
\setval{pair/ecp/rost61_m100/dEmEh}{0.00}
\setval{pair/ecp/rost61_m100/dS2}{$1.6\times10^{-7}$}
\setval{pair/ecp/rost61_m100/daux}{8}
\setval{pair/ecp/rost61_m100/dfock}{141}
\setval{pair/ecp/rost61_m100/fred}{33.3}
\setval{pair/ecp/rost61_m100/lower}{ris}
\setval{pair/ecp/rost61_m100/mvp}{4.0}
\setval{pair/ecp/rost61_m100/outcome}{paired}
\setval{pair/ecp/rost61_m100/r}{0.06}
\setval{pair/ecp/rost61_m100/ratio}{1.38}
\setval{pair/ecp/rost61_m100/sametrace}{0}
\setval{pair/ecp/rost61_m100/save}{1.10}
\setval{pair/ecp/rost61_m100/taux}{0.8}
\setval{pair/ecp/rost61_m100/tf}{14}
\setval{pair/ecp/rost61_m100/wred}{27.6}
\setval{pair/ecp/rost61_m103/build}{0.5}
\setval{pair/ecp/rost61_m103/dE}{$3.9\times10^{-11}$}
\setval{pair/ecp/rost61_m103/dEmEh}{0.00}
\setval{pair/ecp/rost61_m103/dS2}{$2.7\times10^{-7}$}
\setval{pair/ecp/rost61_m103/daux}{7}
\setval{pair/ecp/rost61_m103/dfock}{90}
\setval{pair/ecp/rost61_m103/fred}{36.7}
\setval{pair/ecp/rost61_m103/lower}{ris}
\setval{pair/ecp/rost61_m103/mvp}{4.0}
\setval{pair/ecp/rost61_m103/outcome}{paired}
\setval{pair/ecp/rost61_m103/r}{0.07}
\setval{pair/ecp/rost61_m103/ratio}{1.49}
\setval{pair/ecp/rost61_m103/sametrace}{1}
\setval{pair/ecp/rost61_m103/save}{0.92}
\setval{pair/ecp/rost61_m103/taux}{0.6}
\setval{pair/ecp/rost61_m103/tf}{8}
\setval{pair/ecp/rost61_m103/wred}{33.0}
\setval{pair/ecp/rost61_m108/build}{0.5}
\setval{pair/ecp/rost61_m108/dE}{$2.2\times10^{-11}$}
\setval{pair/ecp/rost61_m108/dEmEh}{0.00}
\setval{pair/ecp/rost61_m108/dS2}{$1.5\times10^{-9}$}
\setval{pair/ecp/rost61_m108/daux}{6}
\setval{pair/ecp/rost61_m108/dfock}{101}
\setval{pair/ecp/rost61_m108/fred}{43.3}
\setval{pair/ecp/rost61_m108/lower}{ris}
\setval{pair/ecp/rost61_m108/mvp}{4.0}
\setval{pair/ecp/rost61_m108/outcome}{paired}
\setval{pair/ecp/rost61_m108/r}{0.08}
\setval{pair/ecp/rost61_m108/ratio}{1.69}
\setval{pair/ecp/rost61_m108/sametrace}{0}
\setval{pair/ecp/rost61_m108/save}{1.30}
\setval{pair/ecp/rost61_m108/taux}{0.6}
\setval{pair/ecp/rost61_m108/tf}{8}
\setval{pair/ecp/rost61_m108/wred}{40.9}
\setval{pair/ecp/rost61_m109/build}{0.7}
\setval{pair/ecp/rost61_m109/dE}{$2.9\times10^{-11}$}
\setval{pair/ecp/rost61_m109/dEmEh}{0.00}
\setval{pair/ecp/rost61_m109/dS2}{$1.1\times10^{-7}$}
\setval{pair/ecp/rost61_m109/daux}{7}
\setval{pair/ecp/rost61_m109/dfock}{90}
\setval{pair/ecp/rost61_m109/fred}{32.0}
\setval{pair/ecp/rost61_m109/lower}{ris}
\setval{pair/ecp/rost61_m109/mvp}{4.0}
\setval{pair/ecp/rost61_m109/outcome}{paired}
\setval{pair/ecp/rost61_m109/r}{0.07}
\setval{pair/ecp/rost61_m109/ratio}{1.39}
\setval{pair/ecp/rost61_m109/sametrace}{1}
\setval{pair/ecp/rost61_m109/save}{0.89}
\setval{pair/ecp/rost61_m109/taux}{0.8}
\setval{pair/ecp/rost61_m109/tf}{11}
\setval{pair/ecp/rost61_m109/wred}{27.9}
\setval{pair/ecp/rost61_m113/build}{0.4}
\setval{pair/ecp/rost61_m113/dE}{$8.6\times10^{-12}$}
\setval{pair/ecp/rost61_m113/dEmEh}{0.00}
\setval{pair/ecp/rost61_m113/dS2}{$8.5\times10^{-8}$}
\setval{pair/ecp/rost61_m113/daux}{4}
\setval{pair/ecp/rost61_m113/dfock}{18}
\setval{pair/ecp/rost61_m113/fred}{20.8}
\setval{pair/ecp/rost61_m113/lower}{ris}
\setval{pair/ecp/rost61_m113/mvp}{4.0}
\setval{pair/ecp/rost61_m113/outcome}{paired}
\setval{pair/ecp/rost61_m113/r}{0.09}
\setval{pair/ecp/rost61_m113/ratio}{1.15}
\setval{pair/ecp/rost61_m113/sametrace}{0}
\setval{pair/ecp/rost61_m113/save}{0.56}
\setval{pair/ecp/rost61_m113/taux}{0.4}
\setval{pair/ecp/rost61_m113/tf}{5}
\setval{pair/ecp/rost61_m113/wred}{12.8}
\setval{pair/ecp/rost61_m114/build}{0.8}
\setval{pair/ecp/rost61_m114/dE}{$2.3\times10^{-11}$}
\setval{pair/ecp/rost61_m114/dEmEh}{0.00}
\setval{pair/ecp/rost61_m114/dS2}{$6.5\times10^{-8}$}
\setval{pair/ecp/rost61_m114/daux}{12}
\setval{pair/ecp/rost61_m114/dfock}{75}
\setval{pair/ecp/rost61_m114/fred}{31.2}
\setval{pair/ecp/rost61_m114/lower}{ris}
\setval{pair/ecp/rost61_m114/mvp}{4.0}
\setval{pair/ecp/rost61_m114/outcome}{paired}
\setval{pair/ecp/rost61_m114/r}{0.13}
\setval{pair/ecp/rost61_m114/ratio}{1.37}
\setval{pair/ecp/rost61_m114/sametrace}{2}
\setval{pair/ecp/rost61_m114/save}{0.91}
\setval{pair/ecp/rost61_m114/taux}{0.9}
\setval{pair/ecp/rost61_m114/tf}{7}
\setval{pair/ecp/rost61_m114/wred}{26.9}
\setval{pair/ecp/rost61_m116/build}{0.9}
\setval{pair/ecp/rost61_m116/dE}{$3.5\times10^{-11}$}
\setval{pair/ecp/rost61_m116/dEmEh}{0.00}
\setval{pair/ecp/rost61_m116/dS2}{$4.3\times10^{-8}$}
\setval{pair/ecp/rost61_m116/daux}{10}
\setval{pair/ecp/rost61_m116/dfock}{241}
\setval{pair/ecp/rost61_m116/fred}{35.1}
\setval{pair/ecp/rost61_m116/lower}{ris}
\setval{pair/ecp/rost61_m116/mvp}{4.0}
\setval{pair/ecp/rost61_m116/outcome}{paired}
\setval{pair/ecp/rost61_m116/r}{0.05}
\setval{pair/ecp/rost61_m116/ratio}{1.36}
\setval{pair/ecp/rost61_m116/sametrace}{4}
\setval{pair/ecp/rost61_m116/save}{1.30}
\setval{pair/ecp/rost61_m116/taux}{1.0}
\setval{pair/ecp/rost61_m116/tf}{21}
\setval{pair/ecp/rost61_m116/wred}{26.6}
\setval{pair/ecp/rost61_m126/build}{0.9}
\setval{pair/ecp/rost61_m126/dE}{$5.0\times10^{-11}$}
\setval{pair/ecp/rost61_m126/dEmEh}{0.00}
\setval{pair/ecp/rost61_m126/dS2}{$1.3\times10^{-7}$}
\setval{pair/ecp/rost61_m126/daux}{12}
\setval{pair/ecp/rost61_m126/dfock}{203}
\setval{pair/ecp/rost61_m126/fred}{41.0}
\setval{pair/ecp/rost61_m126/lower}{ris}
\setval{pair/ecp/rost61_m126/mvp}{4.0}
\setval{pair/ecp/rost61_m126/outcome}{paired}
\setval{pair/ecp/rost61_m126/r}{0.07}
\setval{pair/ecp/rost61_m126/ratio}{1.53}
\setval{pair/ecp/rost61_m126/sametrace}{0}
\setval{pair/ecp/rost61_m126/save}{1.23}
\setval{pair/ecp/rost61_m126/taux}{1.0}
\setval{pair/ecp/rost61_m126/tf}{13}
\setval{pair/ecp/rost61_m126/wred}{34.7}
\setval{pair/ecp/rost61_m127/build}{1.8}
\setval{pair/ecp/rost61_m127/dE}{$2.2\times10^{-11}$}
\setval{pair/ecp/rost61_m127/dEmEh}{0.00}
\setval{pair/ecp/rost61_m127/dS2}{$1.6\times10^{-8}$}
\setval{pair/ecp/rost61_m127/daux}{22}
\setval{pair/ecp/rost61_m127/dfock}{92}
\setval{pair/ecp/rost61_m127/fred}{26.1}
\setval{pair/ecp/rost61_m127/lower}{ris}
\setval{pair/ecp/rost61_m127/mvp}{4.0}
\setval{pair/ecp/rost61_m127/outcome}{paired}
\setval{pair/ecp/rost61_m127/r}{0.12}
\setval{pair/ecp/rost61_m127/ratio}{1.20}
\setval{pair/ecp/rost61_m127/sametrace}{0}
\setval{pair/ecp/rost61_m127/save}{0.75}
\setval{pair/ecp/rost61_m127/taux}{1.9}
\setval{pair/ecp/rost61_m127/tf}{16}
\setval{pair/ecp/rost61_m127/wred}{16.7}
\setval{pair/ecp/rost61_m131/build}{0.6}
\setval{pair/ecp/rost61_m131/dE}{$2.9\times10^{-11}$}
\setval{pair/ecp/rost61_m131/dEmEh}{0.00}
\setval{pair/ecp/rost61_m131/dS2}{$3.5\times10^{-7}$}
\setval{pair/ecp/rost61_m131/daux}{8}
\setval{pair/ecp/rost61_m131/dfock}{101}
\setval{pair/ecp/rost61_m131/fred}{29.4}
\setval{pair/ecp/rost61_m131/lower}{ris}
\setval{pair/ecp/rost61_m131/mvp}{4.0}
\setval{pair/ecp/rost61_m131/outcome}{paired}
\setval{pair/ecp/rost61_m131/r}{0.07}
\setval{pair/ecp/rost61_m131/ratio}{1.32}
\setval{pair/ecp/rost61_m131/sametrace}{0}
\setval{pair/ecp/rost61_m131/save}{1.00}
\setval{pair/ecp/rost61_m131/taux}{0.7}
\setval{pair/ecp/rost61_m131/tf}{11}
\setval{pair/ecp/rost61_m131/wred}{24.0}
\setval{pair/ecp/rost61_m133/build}{0.6}
\setval{pair/ecp/rost61_m133/dE}{$2.5\times10^{-11}$}
\setval{pair/ecp/rost61_m133/dEmEh}{0.00}
\setval{pair/ecp/rost61_m133/dS2}{$3.5\times10^{-8}$}
\setval{pair/ecp/rost61_m133/daux}{7}
\setval{pair/ecp/rost61_m133/dfock}{45}
\setval{pair/ecp/rost61_m133/fred}{19.0}
\setval{pair/ecp/rost61_m133/lower}{ris}
\setval{pair/ecp/rost61_m133/mvp}{4.0}
\setval{pair/ecp/rost61_m133/outcome}{paired}
\setval{pair/ecp/rost61_m133/r}{0.07}
\setval{pair/ecp/rost61_m133/ratio}{1.17}
\setval{pair/ecp/rost61_m133/sametrace}{0}
\setval{pair/ecp/rost61_m133/save}{0.44}
\setval{pair/ecp/rost61_m133/taux}{0.7}
\setval{pair/ecp/rost61_m133/tf}{11}
\setval{pair/ecp/rost61_m133/wred}{14.6}
\setval{pair/ecp/rost61_m134/build}{0.5}
\setval{pair/ecp/rost61_m134/dE}{$8.6\times10^{-12}$}
\setval{pair/ecp/rost61_m134/dEmEh}{0.00}
\setval{pair/ecp/rost61_m134/dS2}{$6.2\times10^{-8}$}
\setval{pair/ecp/rost61_m134/daux}{6}
\setval{pair/ecp/rost61_m134/dfock}{57}
\setval{pair/ecp/rost61_m134/fred}{29.4}
\setval{pair/ecp/rost61_m134/lower}{ris}
\setval{pair/ecp/rost61_m134/mvp}{4.0}
\setval{pair/ecp/rost61_m134/outcome}{paired}
\setval{pair/ecp/rost61_m134/r}{0.10}
\setval{pair/ecp/rost61_m134/ratio}{1.31}
\setval{pair/ecp/rost61_m134/sametrace}{0}
\setval{pair/ecp/rost61_m134/save}{1.00}
\setval{pair/ecp/rost61_m134/taux}{0.6}
\setval{pair/ecp/rost61_m134/tf}{6}
\setval{pair/ecp/rost61_m134/wred}{23.8}
\setval{pair/ecp/rost61_m136/build}{0.7}
\setval{pair/ecp/rost61_m136/dE}{$1.8\times10^{-11}$}
\setval{pair/ecp/rost61_m136/dEmEh}{0.00}
\setval{pair/ecp/rost61_m136/dS2}{$1.3\times10^{-7}$}
\setval{pair/ecp/rost61_m136/daux}{9}
\setval{pair/ecp/rost61_m136/dfock}{86}
\setval{pair/ecp/rost61_m136/fred}{33.3}
\setval{pair/ecp/rost61_m136/lower}{ris}
\setval{pair/ecp/rost61_m136/mvp}{4.0}
\setval{pair/ecp/rost61_m136/outcome}{paired}
\setval{pair/ecp/rost61_m136/r}{0.09}
\setval{pair/ecp/rost61_m136/ratio}{1.34}
\setval{pair/ecp/rost61_m136/sametrace}{0}
\setval{pair/ecp/rost61_m136/save}{1.00}
\setval{pair/ecp/rost61_m136/taux}{0.8}
\setval{pair/ecp/rost61_m136/tf}{8}
\setval{pair/ecp/rost61_m136/wred}{25.3}
\setval{pair/ecp/rost61_m141/build}{0.7}
\setval{pair/ecp/rost61_m141/dE}{$1.4\times10^{-11}$}
\setval{pair/ecp/rost61_m141/dEmEh}{0.00}
\setval{pair/ecp/rost61_m141/dS2}{$8.7\times10^{-8}$}
\setval{pair/ecp/rost61_m141/daux}{8}
\setval{pair/ecp/rost61_m141/dfock}{70}
\setval{pair/ecp/rost61_m141/fred}{26.1}
\setval{pair/ecp/rost61_m141/lower}{ris}
\setval{pair/ecp/rost61_m141/mvp}{4.0}
\setval{pair/ecp/rost61_m141/outcome}{paired}
\setval{pair/ecp/rost61_m141/r}{0.07}
\setval{pair/ecp/rost61_m141/ratio}{1.25}
\setval{pair/ecp/rost61_m141/sametrace}{3}
\setval{pair/ecp/rost61_m141/save}{0.67}
\setval{pair/ecp/rost61_m141/taux}{0.8}
\setval{pair/ecp/rost61_m141/tf}{12}
\setval{pair/ecp/rost61_m141/wred}{19.9}
\setval{pair/ecp/rost61_m142/build}{0.6}
\setval{pair/ecp/rost61_m142/dE}{$2.1\times10^{-11}$}
\setval{pair/ecp/rost61_m142/dEmEh}{0.00}
\setval{pair/ecp/rost61_m142/dS2}{$1.4\times10^{-7}$}
\setval{pair/ecp/rost61_m142/daux}{6}
\setval{pair/ecp/rost61_m142/dfock}{68}
\setval{pair/ecp/rost61_m142/fred}{33.3}
\setval{pair/ecp/rost61_m142/lower}{ris}
\setval{pair/ecp/rost61_m142/mvp}{4.0}
\setval{pair/ecp/rost61_m142/outcome}{paired}
\setval{pair/ecp/rost61_m142/r}{0.09}
\setval{pair/ecp/rost61_m142/ratio}{1.42}
\setval{pair/ecp/rost61_m142/sametrace}{0}
\setval{pair/ecp/rost61_m142/save}{1.00}
\setval{pair/ecp/rost61_m142/taux}{0.8}
\setval{pair/ecp/rost61_m142/tf}{9}
\setval{pair/ecp/rost61_m142/wred}{29.5}
\setval{pair/ecp/rost61_m145/build}{0.8}
\setval{pair/ecp/rost61_m145/dE}{$2.0\times10^{-11}$}
\setval{pair/ecp/rost61_m145/dEmEh}{0.00}
\setval{pair/ecp/rost61_m145/dS2}{$4.4\times10^{-8}$}
\setval{pair/ecp/rost61_m145/daux}{10}
\setval{pair/ecp/rost61_m145/dfock}{103}
\setval{pair/ecp/rost61_m145/fred}{33.3}
\setval{pair/ecp/rost61_m145/lower}{ris}
\setval{pair/ecp/rost61_m145/mvp}{4.0}
\setval{pair/ecp/rost61_m145/outcome}{paired}
\setval{pair/ecp/rost61_m145/r}{0.10}
\setval{pair/ecp/rost61_m145/ratio}{1.40}
\setval{pair/ecp/rost61_m145/sametrace}{0}
\setval{pair/ecp/rost61_m145/save}{1.00}
\setval{pair/ecp/rost61_m145/taux}{0.9}
\setval{pair/ecp/rost61_m145/tf}{10}
\setval{pair/ecp/rost61_m145/wred}{28.4}
\setval{pair/ecp/rost61_m147/build}{1.8}
\setval{pair/ecp/rost61_m147/dE}{$1.2\times10^{-11}$}
\setval{pair/ecp/rost61_m147/dEmEh}{0.00}
\setval{pair/ecp/rost61_m147/dS2}{$1.9\times10^{-8}$}
\setval{pair/ecp/rost61_m147/daux}{15}
\setval{pair/ecp/rost61_m147/dfock}{101}
\setval{pair/ecp/rost61_m147/fred}{25.9}
\setval{pair/ecp/rost61_m147/lower}{ris}
\setval{pair/ecp/rost61_m147/mvp}{4.0}
\setval{pair/ecp/rost61_m147/outcome}{paired}
\setval{pair/ecp/rost61_m147/r}{0.13}
\setval{pair/ecp/rost61_m147/ratio}{1.24}
\setval{pair/ecp/rost61_m147/sametrace}{0}
\setval{pair/ecp/rost61_m147/save}{0.88}
\setval{pair/ecp/rost61_m147/taux}{1.9}
\setval{pair/ecp/rost61_m147/tf}{15}
\setval{pair/ecp/rost61_m147/wred}{19.1}
\setval{pair/ecp/rost61_m34/build}{0.7}
\setval{pair/ecp/rost61_m34/dE}{$1.0\times10^{-11}$}
\setval{pair/ecp/rost61_m34/dEmEh}{0.00}
\setval{pair/ecp/rost61_m34/dS2}{$8.0\times10^{-8}$}
\setval{pair/ecp/rost61_m34/daux}{7}
\setval{pair/ecp/rost61_m34/dfock}{49}
\setval{pair/ecp/rost61_m34/fred}{25.0}
\setval{pair/ecp/rost61_m34/lower}{ris}
\setval{pair/ecp/rost61_m34/mvp}{4.0}
\setval{pair/ecp/rost61_m34/outcome}{paired}
\setval{pair/ecp/rost61_m34/r}{0.08}
\setval{pair/ecp/rost61_m34/ratio}{1.24}
\setval{pair/ecp/rost61_m34/sametrace}{0}
\setval{pair/ecp/rost61_m34/save}{0.62}
\setval{pair/ecp/rost61_m34/taux}{0.8}
\setval{pair/ecp/rost61_m34/tf}{11}
\setval{pair/ecp/rost61_m34/wred}{19.6}
\setval{pair/ecp/rost61_m36/build}{1.4}
\setval{pair/ecp/rost61_m36/dE}{$1.1\times10^{-11}$}
\setval{pair/ecp/rost61_m36/dEmEh}{0.00}
\setval{pair/ecp/rost61_m36/dS2}{$7.2\times10^{-8}$}
\setval{pair/ecp/rost61_m36/daux}{18}
\setval{pair/ecp/rost61_m36/dfock}{23}
\setval{pair/ecp/rost61_m36/fred}{17.4}
\setval{pair/ecp/rost61_m36/lower}{ris}
\setval{pair/ecp/rost61_m36/mvp}{4.0}
\setval{pair/ecp/rost61_m36/outcome}{paired}
\setval{pair/ecp/rost61_m36/r}{0.19}
\setval{pair/ecp/rost61_m36/ratio}{1.03}
\setval{pair/ecp/rost61_m36/sametrace}{0}
\setval{pair/ecp/rost61_m36/save}{0.44}
\setval{pair/ecp/rost61_m36/taux}{1.5}
\setval{pair/ecp/rost61_m36/tf}{8}
\setval{pair/ecp/rost61_m36/wred}{3.1}
\setval{pair/ecp/rost61_m40/build}{0.3}
\setval{pair/ecp/rost61_m40/dE}{$5.2\times10^{-12}$}
\setval{pair/ecp/rost61_m40/dEmEh}{0.00}
\setval{pair/ecp/rost61_m40/dS2}{$4.5\times10^{-8}$}
\setval{pair/ecp/rost61_m40/daux}{4}
\setval{pair/ecp/rost61_m40/dfock}{28}
\setval{pair/ecp/rost61_m40/fred}{32.0}
\setval{pair/ecp/rost61_m40/lower}{ris}
\setval{pair/ecp/rost61_m40/mvp}{4.0}
\setval{pair/ecp/rost61_m40/outcome}{paired}
\setval{pair/ecp/rost61_m40/r}{0.12}
\setval{pair/ecp/rost61_m40/ratio}{1.33}
\setval{pair/ecp/rost61_m40/sametrace}{0}
\setval{pair/ecp/rost61_m40/save}{0.89}
\setval{pair/ecp/rost61_m40/taux}{0.4}
\setval{pair/ecp/rost61_m40/tf}{4}
\setval{pair/ecp/rost61_m40/wred}{25.0}
\setval{pair/ecp/rost61_m42/build}{0.4}
\setval{pair/ecp/rost61_m42/dE}{$9.1\times10^{-12}$}
\setval{pair/ecp/rost61_m42/dEmEh}{0.00}
\setval{pair/ecp/rost61_m42/dS2}{$6.0\times10^{-10}$}
\setval{pair/ecp/rost61_m42/daux}{5}
\setval{pair/ecp/rost61_m42/dfock}{52}
\setval{pair/ecp/rost61_m42/fred}{29.2}
\setval{pair/ecp/rost61_m42/lower}{ris}
\setval{pair/ecp/rost61_m42/mvp}{4.0}
\setval{pair/ecp/rost61_m42/outcome}{paired}
\setval{pair/ecp/rost61_m42/r}{0.07}
\setval{pair/ecp/rost61_m42/ratio}{1.34}
\setval{pair/ecp/rost61_m42/sametrace}{0}
\setval{pair/ecp/rost61_m42/save}{0.78}
\setval{pair/ecp/rost61_m42/taux}{0.6}
\setval{pair/ecp/rost61_m42/tf}{8}
\setval{pair/ecp/rost61_m42/wred}{25.6}
\setval{pair/ecp/rost61_m43/build}{0.9}
\setval{pair/ecp/rost61_m43/dE}{$4.5\times10^{-13}$}
\setval{pair/ecp/rost61_m43/dEmEh}{0.00}
\setval{pair/ecp/rost61_m43/dS2}{$9.2\times10^{-9}$}
\setval{pair/ecp/rost61_m43/daux}{9}
\setval{pair/ecp/rost61_m43/dfock}{93}
\setval{pair/ecp/rost61_m43/fred}{27.6}
\setval{pair/ecp/rost61_m43/lower}{DIIS}
\setval{pair/ecp/rost61_m43/mvp}{4.0}
\setval{pair/ecp/rost61_m43/outcome}{paired}
\setval{pair/ecp/rost61_m43/r}{0.08}
\setval{pair/ecp/rost61_m43/ratio}{1.29}
\setval{pair/ecp/rost61_m43/sametrace}{0}
\setval{pair/ecp/rost61_m43/save}{0.89}
\setval{pair/ecp/rost61_m43/taux}{1.0}
\setval{pair/ecp/rost61_m43/tf}{12}
\setval{pair/ecp/rost61_m43/wred}{22.3}
\setval{pair/ecp/rost61_m60/build}{0.8}
\setval{pair/ecp/rost61_m60/dE}{$1.1\times10^{-11}$}
\setval{pair/ecp/rost61_m60/dEmEh}{0.00}
\setval{pair/ecp/rost61_m60/dS2}{$9.0\times10^{-8}$}
\setval{pair/ecp/rost61_m60/daux}{9}
\setval{pair/ecp/rost61_m60/dfock}{127}
\setval{pair/ecp/rost61_m60/fred}{29.0}
\setval{pair/ecp/rost61_m60/lower}{ris}
\setval{pair/ecp/rost61_m60/mvp}{4.0}
\setval{pair/ecp/rost61_m60/outcome}{paired}
\setval{pair/ecp/rost61_m60/r}{0.06}
\setval{pair/ecp/rost61_m60/ratio}{1.28}
\setval{pair/ecp/rost61_m60/sametrace}{0}
\setval{pair/ecp/rost61_m60/save}{0.90}
\setval{pair/ecp/rost61_m60/taux}{0.9}
\setval{pair/ecp/rost61_m60/tf}{15}
\setval{pair/ecp/rost61_m60/wred}{22.0}
\setval{pair/ecp/rost61_m71/build}{0.5}
\setval{pair/ecp/rost61_m71/dE}{$1.1\times10^{-11}$}
\setval{pair/ecp/rost61_m71/dEmEh}{0.00}
\setval{pair/ecp/rost61_m71/dS2}{$9.4\times10^{-8}$}
\setval{pair/ecp/rost61_m71/daux}{5}
\setval{pair/ecp/rost61_m71/dfock}{65}
\setval{pair/ecp/rost61_m71/fred}{31.8}
\setval{pair/ecp/rost61_m71/lower}{ris}
\setval{pair/ecp/rost61_m71/mvp}{4.0}
\setval{pair/ecp/rost61_m71/outcome}{paired}
\setval{pair/ecp/rost61_m71/r}{0.07}
\setval{pair/ecp/rost61_m71/ratio}{1.41}
\setval{pair/ecp/rost61_m71/sametrace}{0}
\setval{pair/ecp/rost61_m71/save}{0.88}
\setval{pair/ecp/rost61_m71/taux}{0.7}
\setval{pair/ecp/rost61_m71/tf}{9}
\setval{pair/ecp/rost61_m71/wred}{29.2}
\setval{pair/ecp/rost61_m84/build}{0.7}
\setval{pair/ecp/rost61_m84/dE}{$1.0\times10^{-11}$}
\setval{pair/ecp/rost61_m84/dEmEh}{0.00}
\setval{pair/ecp/rost61_m84/dS2}{$1.3\times10^{-7}$}
\setval{pair/ecp/rost61_m84/daux}{8}
\setval{pair/ecp/rost61_m84/dfock}{172}
\setval{pair/ecp/rost61_m84/fred}{34.1}
\setval{pair/ecp/rost61_m84/lower}{ris}
\setval{pair/ecp/rost61_m84/mvp}{4.0}
\setval{pair/ecp/rost61_m84/outcome}{paired}
\setval{pair/ecp/rost61_m84/r}{0.06}
\setval{pair/ecp/rost61_m84/ratio}{1.38}
\setval{pair/ecp/rost61_m84/sametrace}{1}
\setval{pair/ecp/rost61_m84/save}{1.36}
\setval{pair/ecp/rost61_m84/taux}{0.8}
\setval{pair/ecp/rost61_m84/tf}{13}
\setval{pair/ecp/rost61_m84/wred}{27.6}
\setval{pair/ecp/s30l_15_di/build}{1.5}
\setval{pair/ecp/s30l_15_di/dE}{$3.6\times10^{-12}$}
\setval{pair/ecp/s30l_15_di/dEmEh}{0.00}
\setval{pair/ecp/s30l_15_di/daux}{14}
\setval{pair/ecp/s30l_15_di/dfock}{69}
\setval{pair/ecp/s30l_15_di/fred}{14.3}
\setval{pair/ecp/s30l_15_di/lower}{DIIS}
\setval{pair/ecp/s30l_15_di/mvp}{4.0}
\setval{pair/ecp/s30l_15_di/outcome}{paired}
\setval{pair/ecp/s30l_15_di/r}{0.09}
\setval{pair/ecp/s30l_15_di/ratio}{1.09}
\setval{pair/ecp/s30l_15_di/sametrace}{1}
\setval{pair/ecp/s30l_15_di/save}{0.50}
\setval{pair/ecp/s30l_15_di/taux}{1.6}
\setval{pair/ecp/s30l_15_di/tf}{18}
\setval{pair/ecp/s30l_15_di/wred}{8.1}
\setval{pair/ecp/s30l_16_di/build}{2.0}
\setval{pair/ecp/s30l_16_di/dE}{$1.1\times10^{-11}$}
\setval{pair/ecp/s30l_16_di/dEmEh}{0.00}
\setval{pair/ecp/s30l_16_di/daux}{20}
\setval{pair/ecp/s30l_16_di/dfock}{100}
\setval{pair/ecp/s30l_16_di/fred}{19.2}
\setval{pair/ecp/s30l_16_di/lower}{ris}
\setval{pair/ecp/s30l_16_di/mvp}{4.0}
\setval{pair/ecp/s30l_16_di/outcome}{paired}
\setval{pair/ecp/s30l_16_di/r}{0.09}
\setval{pair/ecp/s30l_16_di/ratio}{1.11}
\setval{pair/ecp/s30l_16_di/sametrace}{6}
\setval{pair/ecp/s30l_16_di/save}{0.71}
\setval{pair/ecp/s30l_16_di/taux}{2.2}
\setval{pair/ecp/s30l_16_di/tf}{23}
\setval{pair/ecp/s30l_16_di/wred}{10.1}
\setval{pair/local/cell1/build}{153.8}
\setval{pair/local/cell1/dE}{$3.4\times10^{-9}$}
\setval{pair/local/cell1/dEmEh}{0.00}
\setval{pair/local/cell1/daux}{1514}
\setval{pair/local/cell1/dfock}{7982}
\setval{pair/local/cell1/fred}{36.4}
\setval{pair/local/cell1/lower}{ris}
\setval{pair/local/cell1/mvp}{4.0}
\setval{pair/local/cell1/outcome}{paired}
\setval{pair/local/cell1/r}{0.19}
\setval{pair/local/cell1/ratio}{1.19}
\setval{pair/local/cell1/sametrace}{9}
\setval{pair/local/cell1/save}{1.33}
\setval{pair/local/cell1/taux}{263.5}
\setval{pair/local/cell1/tf}{1399}
\setval{pair/local/cell1/wred}{15.9}
\setval{pair/local/mn12/build}{10.6}
\setval{pair/local/mn12/dE}{$7.3\times10^{-10}$}
\setval{pair/local/mn12/dEmEh}{0.00}
\setval{pair/local/mn12/dS2}{$4.1\times10^{-8}$}
\setval{pair/local/mn12/daux}{140}
\setval{pair/local/mn12/dfock}{3510}
\setval{pair/local/mn12/fred}{20.0}
\setval{pair/local/mn12/lower}{ris}
\setval{pair/local/mn12/mvp}{4.0}
\setval{pair/local/mn12/outcome}{paired}
\setval{pair/local/mn12/r}{0.09}
\setval{pair/local/mn12/ratio}{1.18}
\setval{pair/local/mn12/sametrace}{0}
\setval{pair/local/mn12/save}{1.38}
\setval{pair/local/mn12/taux}{11.0}
\setval{pair/local/mn12/tf}{122}
\setval{pair/local/mn12/wred}{15.4}
\setval{pair/qzvp/gmt_amino20x4_asp_xau/build}{0.9}
\setval{pair/qzvp/gmt_amino20x4_asp_xau/dE}{$2.5\times10^{-12}$}
\setval{pair/qzvp/gmt_amino20x4_asp_xau/dEmEh}{0.00}
\setval{pair/qzvp/gmt_amino20x4_asp_xau/daux}{8}
\setval{pair/qzvp/gmt_amino20x4_asp_xau/dfock}{66}
\setval{pair/qzvp/gmt_amino20x4_asp_xau/fred}{27.8}
\setval{pair/qzvp/gmt_amino20x4_asp_xau/lower}{ris}
\setval{pair/qzvp/gmt_amino20x4_asp_xau/mvp}{4.0}
\setval{pair/qzvp/gmt_amino20x4_asp_xau/outcome}{paired}
\setval{pair/qzvp/gmt_amino20x4_asp_xau/r}{0.06}
\setval{pair/qzvp/gmt_amino20x4_asp_xau/ratio}{1.24}
\setval{pair/qzvp/gmt_amino20x4_asp_xau/sametrace}{0}
\setval{pair/qzvp/gmt_amino20x4_asp_xau/save}{0.83}
\setval{pair/qzvp/gmt_amino20x4_asp_xau/taux}{1.0}
\setval{pair/qzvp/gmt_amino20x4_asp_xau/tf}{16}
\setval{pair/qzvp/gmt_amino20x4_asp_xau/wred}{19.4}
\setval{pair/qzvp/gmt_dc13_c20bowl/build}{0.9}
\setval{pair/qzvp/gmt_dc13_c20bowl/dE}{$9.1\times10^{-13}$}
\setval{pair/qzvp/gmt_dc13_c20bowl/dEmEh}{0.00}
\setval{pair/qzvp/gmt_dc13_c20bowl/daux}{6}
\setval{pair/qzvp/gmt_dc13_c20bowl/dfock}{56}
\setval{pair/qzvp/gmt_dc13_c20bowl/fred}{20.0}
\setval{pair/qzvp/gmt_dc13_c20bowl/lower}{ris}
\setval{pair/qzvp/gmt_dc13_c20bowl/mvp}{4.0}
\setval{pair/qzvp/gmt_dc13_c20bowl/outcome}{paired}
\setval{pair/qzvp/gmt_dc13_c20bowl/r}{0.04}
\setval{pair/qzvp/gmt_dc13_c20bowl/ratio}{1.14}
\setval{pair/qzvp/gmt_dc13_c20bowl/sametrace}{0}
\setval{pair/qzvp/gmt_dc13_c20bowl/save}{0.50}
\setval{pair/qzvp/gmt_dc13_c20bowl/taux}{1.0}
\setval{pair/qzvp/gmt_dc13_c20bowl/tf}{26}
\setval{pair/qzvp/gmt_dc13_c20bowl/wred}{12.2}
\setval{pair/qzvp/gmt_dc13_omcb/build}{1.0}
\setval{pair/qzvp/gmt_dc13_omcb/dE}{$4.5\times10^{-13}$}
\setval{pair/qzvp/gmt_dc13_omcb/dEmEh}{0.00}
\setval{pair/qzvp/gmt_dc13_omcb/daux}{5}
\setval{pair/qzvp/gmt_dc13_omcb/dfock}{18}
\setval{pair/qzvp/gmt_dc13_omcb/fred}{8.3}
\setval{pair/qzvp/gmt_dc13_omcb/lower}{ris}
\setval{pair/qzvp/gmt_dc13_omcb/mvp}{4.0}
\setval{pair/qzvp/gmt_dc13_omcb/outcome}{paired}
\setval{pair/qzvp/gmt_dc13_omcb/r}{0.03}
\setval{pair/qzvp/gmt_dc13_omcb/ratio}{1.03}
\setval{pair/qzvp/gmt_dc13_omcb/sametrace}{3}
\setval{pair/qzvp/gmt_dc13_omcb/save}{0.20}
\setval{pair/qzvp/gmt_dc13_omcb/taux}{1.0}
\setval{pair/qzvp/gmt_dc13_omcb/tf}{31}
\setval{pair/qzvp/gmt_dc13_omcb/wred}{3.0}
\setval{pair/qzvp/gmt_g2rc_88/build}{0.7}
\setval{pair/qzvp/gmt_g2rc_88/dE}{$2.3\times10^{-13}$}
\setval{pair/qzvp/gmt_g2rc_88/dEmEh}{0.00}
\setval{pair/qzvp/gmt_g2rc_88/daux}{5}
\setval{pair/qzvp/gmt_g2rc_88/dfock}{4}
\setval{pair/qzvp/gmt_g2rc_88/fred}{9.1}
\setval{pair/qzvp/gmt_g2rc_88/lower}{ris}
\setval{pair/qzvp/gmt_g2rc_88/mvp}{4.0}
\setval{pair/qzvp/gmt_g2rc_88/outcome}{paired}
\setval{pair/qzvp/gmt_g2rc_88/r}{0.15}
\setval{pair/qzvp/gmt_g2rc_88/ratio}{0.98}
\setval{pair/qzvp/gmt_g2rc_88/sametrace}{0}
\setval{pair/qzvp/gmt_g2rc_88/save}{0.17}
\setval{pair/qzvp/gmt_g2rc_88/taux}{0.8}
\setval{pair/qzvp/gmt_g2rc_88/tf}{5}
\setval{pair/qzvp/gmt_g2rc_88/wred}{-1.9}
\setval{pair/qzvp/gmt_idisp_pc22/build}{1.0}
\setval{pair/qzvp/gmt_idisp_pc22/dE}{$2.3\times10^{-12}$}
\setval{pair/qzvp/gmt_idisp_pc22/dEmEh}{0.00}
\setval{pair/qzvp/gmt_idisp_pc22/daux}{6}
\setval{pair/qzvp/gmt_idisp_pc22/dfock}{47}
\setval{pair/qzvp/gmt_idisp_pc22/fred}{15.4}
\setval{pair/qzvp/gmt_idisp_pc22/lower}{ris}
\setval{pair/qzvp/gmt_idisp_pc22/mvp}{4.0}
\setval{pair/qzvp/gmt_idisp_pc22/outcome}{paired}
\setval{pair/qzvp/gmt_idisp_pc22/r}{0.03}
\setval{pair/qzvp/gmt_idisp_pc22/ratio}{1.09}
\setval{pair/qzvp/gmt_idisp_pc22/sametrace}{6}
\setval{pair/qzvp/gmt_idisp_pc22/save}{0.40}
\setval{pair/qzvp/gmt_idisp_pc22/taux}{1.1}
\setval{pair/qzvp/gmt_idisp_pc22/tf}{34}
\setval{pair/qzvp/gmt_idisp_pc22/wred}{8.4}
\setval{pair/qzvp/gmt_rse43_e42/build}{0.6}
\setval{pair/qzvp/gmt_rse43_e42/dE}{$1.3\times10^{-12}$}
\setval{pair/qzvp/gmt_rse43_e42/dEmEh}{0.00}
\setval{pair/qzvp/gmt_rse43_e42/daux}{10}
\setval{pair/qzvp/gmt_rse43_e42/dfock}{5}
\setval{pair/qzvp/gmt_rse43_e42/fred}{7.1}
\setval{pair/qzvp/gmt_rse43_e42/lower}{ris}
\setval{pair/qzvp/gmt_rse43_e42/mvp}{4.0}
\setval{pair/qzvp/gmt_rse43_e42/outcome}{paired}
\setval{pair/qzvp/gmt_rse43_e42/r}{0.13}
\setval{pair/qzvp/gmt_rse43_e42/ratio}{0.95}
\setval{pair/qzvp/gmt_rse43_e42/sametrace}{3}
\setval{pair/qzvp/gmt_rse43_e42/save}{0.14}
\setval{pair/qzvp/gmt_rse43_e42/taux}{0.7}
\setval{pair/qzvp/gmt_rse43_e42/tf}{6}
\setval{pair/qzvp/gmt_rse43_e42/wred}{-5.4}
\setval{pair/qzvp/gmt_rse43_p19/build}{0.6}
\setval{pair/qzvp/gmt_rse43_p19/dE}{$5.1\times10^{-13}$}
\setval{pair/qzvp/gmt_rse43_p19/dEmEh}{0.00}
\setval{pair/qzvp/gmt_rse43_p19/dS2}{$3.5\times10^{-8}$}
\setval{pair/qzvp/gmt_rse43_p19/daux}{5}
\setval{pair/qzvp/gmt_rse43_p19/dfock}{15}
\setval{pair/qzvp/gmt_rse43_p19/fred}{21.4}
\setval{pair/qzvp/gmt_rse43_p19/lower}{ris}
\setval{pair/qzvp/gmt_rse43_p19/mvp}{4.0}
\setval{pair/qzvp/gmt_rse43_p19/outcome}{paired}
\setval{pair/qzvp/gmt_rse43_p19/r}{0.12}
\setval{pair/qzvp/gmt_rse43_p19/ratio}{1.14}
\setval{pair/qzvp/gmt_rse43_p19/sametrace}{0}
\setval{pair/qzvp/gmt_rse43_p19/save}{0.43}
\setval{pair/qzvp/gmt_rse43_p19/taux}{0.7}
\setval{pair/qzvp/gmt_rse43_p19/tf}{6}
\setval{pair/qzvp/gmt_rse43_p19/wred}{12.3}
\setval{pair/qzvp/gmt_rse43_p45/build}{1.7}
\setval{pair/qzvp/gmt_rse43_p45/dE}{$2.2\times10^{-12}$}
\setval{pair/qzvp/gmt_rse43_p45/dEmEh}{0.00}
\setval{pair/qzvp/gmt_rse43_p45/dS2}{$2.5\times10^{-8}$}
\setval{pair/qzvp/gmt_rse43_p45/daux}{16}
\setval{pair/qzvp/gmt_rse43_p45/dfock}{14}
\setval{pair/qzvp/gmt_rse43_p45/fred}{14.3}
\setval{pair/qzvp/gmt_rse43_p45/lower}{ris}
\setval{pair/qzvp/gmt_rse43_p45/mvp}{4.0}
\setval{pair/qzvp/gmt_rse43_p45/outcome}{paired}
\setval{pair/qzvp/gmt_rse43_p45/r}{0.24}
\setval{pair/qzvp/gmt_rse43_p45/ratio}{0.98}
\setval{pair/qzvp/gmt_rse43_p45/sametrace}{0}
\setval{pair/qzvp/gmt_rse43_p45/save}{0.29}
\setval{pair/qzvp/gmt_rse43_p45/taux}{1.9}
\setval{pair/qzvp/gmt_rse43_p45/tf}{8}
\setval{pair/qzvp/gmt_rse43_p45/wred}{-2.5}
\setval{pair/qzvp/pah_acene16_triplet/build}{11.0}
\setval{pair/qzvp/pah_acene16_triplet/dE}{$3.8\times10^{-11}$}
\setval{pair/qzvp/pah_acene16_triplet/dEmEh}{0.00}
\setval{pair/qzvp/pah_acene16_triplet/dS2}{$4.3\times10^{-6}$}
\setval{pair/qzvp/pah_acene16_triplet/daux}{105}
\setval{pair/qzvp/pah_acene16_triplet/dfock}{6271}
\setval{pair/qzvp/pah_acene16_triplet/fred}{52.8}
\setval{pair/qzvp/pah_acene16_triplet/lower}{ris}
\setval{pair/qzvp/pah_acene16_triplet/mvp}{4.0}
\setval{pair/qzvp/pah_acene16_triplet/outcome}{paired}
\setval{pair/qzvp/pah_acene16_triplet/r}{0.03}
\setval{pair/qzvp/pah_acene16_triplet/ratio}{1.79}
\setval{pair/qzvp/pah_acene16_triplet/sametrace}{7}
\setval{pair/qzvp/pah_acene16_triplet/save}{1.90}
\setval{pair/qzvp/pah_acene16_triplet/taux}{11.4}
\setval{pair/qzvp/pah_acene16_triplet/tf}{391}
\setval{pair/qzvp/pah_acene16_triplet/wred}{44.3}
\setval{pair/qzvp/pah_acene20_triplet/build}{21.0}
\setval{pair/qzvp/pah_acene20_triplet/dE}{$1.0\times10^{-10}$}
\setval{pair/qzvp/pah_acene20_triplet/dEmEh}{0.00}
\setval{pair/qzvp/pah_acene20_triplet/dS2}{$5.5\times10^{-6}$}
\setval{pair/qzvp/pah_acene20_triplet/daux}{221}
\setval{pair/qzvp/pah_acene20_triplet/dfock}{8224}
\setval{pair/qzvp/pah_acene20_triplet/fred}{47.1}
\setval{pair/qzvp/pah_acene20_triplet/lower}{ris}
\setval{pair/qzvp/pah_acene20_triplet/mvp}{4.0}
\setval{pair/qzvp/pah_acene20_triplet/outcome}{paired}
\setval{pair/qzvp/pah_acene20_triplet/r}{0.04}
\setval{pair/qzvp/pah_acene20_triplet/ratio}{1.64}
\setval{pair/qzvp/pah_acene20_triplet/sametrace}{7}
\setval{pair/qzvp/pah_acene20_triplet/save}{1.45}
\setval{pair/qzvp/pah_acene20_triplet/taux}{21.4}
\setval{pair/qzvp/pah_acene20_triplet/tf}{585}
\setval{pair/qzvp/pah_acene20_triplet/wred}{39.2}
\setval{pair/qzvp/pah_triangulene7_hs/build}{14.2}
\setval{pair/qzvp/pah_triangulene7_hs/dE}{$9.6\times10^{-11}$}
\setval{pair/qzvp/pah_triangulene7_hs/dEmEh}{0.00}
\setval{pair/qzvp/pah_triangulene7_hs/dS2}{$2.0\times10^{-6}$}
\setval{pair/qzvp/pah_triangulene7_hs/daux}{132}
\setval{pair/qzvp/pah_triangulene7_hs/dfock}{6202}
\setval{pair/qzvp/pah_triangulene7_hs/fred}{38.5}
\setval{pair/qzvp/pah_triangulene7_hs/lower}{ris}
\setval{pair/qzvp/pah_triangulene7_hs/mvp}{4.0}
\setval{pair/qzvp/pah_triangulene7_hs/outcome}{paired}
\setval{pair/qzvp/pah_triangulene7_hs/r}{0.02}
\setval{pair/qzvp/pah_triangulene7_hs/ratio}{1.40}
\setval{pair/qzvp/pah_triangulene7_hs/sametrace}{8}
\setval{pair/qzvp/pah_triangulene7_hs/save}{1.11}
\setval{pair/qzvp/pah_triangulene7_hs/taux}{14.6}
\setval{pair/qzvp/pah_triangulene7_hs/tf}{769}
\setval{pair/qzvp/pah_triangulene7_hs/wred}{28.6}
\setval{pair/tzvp/cod_1101151_mn12_hs/build}{10.6}
\setval{pair/tzvp/cod_1101151_mn12_hs/dE}{$7.3\times10^{-10}$}
\setval{pair/tzvp/cod_1101151_mn12_hs/dEmEh}{0.00}
\setval{pair/tzvp/cod_1101151_mn12_hs/dS2}{$4.1\times10^{-8}$}
\setval{pair/tzvp/cod_1101151_mn12_hs/daux}{140}
\setval{pair/tzvp/cod_1101151_mn12_hs/dfock}{3510}
\setval{pair/tzvp/cod_1101151_mn12_hs/fred}{20.0}
\setval{pair/tzvp/cod_1101151_mn12_hs/lower}{ris}
\setval{pair/tzvp/cod_1101151_mn12_hs/mvp}{4.0}
\setval{pair/tzvp/cod_1101151_mn12_hs/outcome}{paired}
\setval{pair/tzvp/cod_1101151_mn12_hs/r}{0.09}
\setval{pair/tzvp/cod_1101151_mn12_hs/ratio}{1.18}
\setval{pair/tzvp/cod_1101151_mn12_hs/sametrace}{0}
\setval{pair/tzvp/cod_1101151_mn12_hs/save}{1.38}
\setval{pair/tzvp/cod_1101151_mn12_hs/taux}{11.0}
\setval{pair/tzvp/cod_1101151_mn12_hs/tf}{122}
\setval{pair/tzvp/cod_1101151_mn12_hs/wred}{15.4}
\setval{pair/tzvp/cod_1514468_co4_mixedvalent/outcome}{neither}
\setval{pair/tzvp/cod_1514468_co4_mixedvalent/sametrace}{72}
\setval{pair/tzvp/cod_1548878_fe2_sco_hs/dE}{$1.0\times10^{-1}$}
\setval{pair/tzvp/cod_1548878_fe2_sco_hs/dEmEh}{102.17}
\setval{pair/tzvp/cod_1548878_fe2_sco_hs/dS2}{$3.8\times10^{-1}$}
\setval{pair/tzvp/cod_1548878_fe2_sco_hs/fred}{50.4}
\setval{pair/tzvp/cod_1548878_fe2_sco_hs/lower}{DIIS}
\setval{pair/tzvp/cod_1548878_fe2_sco_hs/ls_d}{$+3.84$}
\setval{pair/tzvp/cod_1548878_fe2_sco_hs/ls_r}{$+2.14$}
\setval{pair/tzvp/cod_1548878_fe2_sco_hs/outcome}{different states}
\setval{pair/tzvp/cod_1548878_fe2_sco_hs/ratio}{1.24}
\setval{pair/tzvp/cod_1548878_fe2_sco_hs/sametrace}{0}
\setval{pair/tzvp/cod_1548878_fe2_sco_hs/wred}{19.6}
\setval{pair/tzvp/cod_2004097_feofe_porph_hs/build}{9.5}
\setval{pair/tzvp/cod_2004097_feofe_porph_hs/dE}{$5.2\times10^{-10}$}
\setval{pair/tzvp/cod_2004097_feofe_porph_hs/dEmEh}{0.00}
\setval{pair/tzvp/cod_2004097_feofe_porph_hs/dS2}{$1.3\times10^{-7}$}
\setval{pair/tzvp/cod_2004097_feofe_porph_hs/daux}{112}
\setval{pair/tzvp/cod_2004097_feofe_porph_hs/dfock}{1619}
\setval{pair/tzvp/cod_2004097_feofe_porph_hs/fred}{24.4}
\setval{pair/tzvp/cod_2004097_feofe_porph_hs/lower}{ris}
\setval{pair/tzvp/cod_2004097_feofe_porph_hs/mvp}{4.0}
\setval{pair/tzvp/cod_2004097_feofe_porph_hs/outcome}{paired}
\setval{pair/tzvp/cod_2004097_feofe_porph_hs/r}{0.08}
\setval{pair/tzvp/cod_2004097_feofe_porph_hs/ratio}{1.12}
\setval{pair/tzvp/cod_2004097_feofe_porph_hs/sametrace}{30}
\setval{pair/tzvp/cod_2004097_feofe_porph_hs/save}{1.58}
\setval{pair/tzvp/cod_2004097_feofe_porph_hs/taux}{9.8}
\setval{pair/tzvp/cod_2004097_feofe_porph_hs/tf}{116}
\setval{pair/tzvp/cod_2004097_feofe_porph_hs/wred}{10.9}
\setval{pair/tzvp/cod_4085941_fe2_nhc_hs/build}{2.1}
\setval{pair/tzvp/cod_4085941_fe2_nhc_hs/dE}{$3.6\times10^{-10}$}
\setval{pair/tzvp/cod_4085941_fe2_nhc_hs/dEmEh}{0.00}
\setval{pair/tzvp/cod_4085941_fe2_nhc_hs/dS2}{$5.3\times10^{-7}$}
\setval{pair/tzvp/cod_4085941_fe2_nhc_hs/daux}{57}
\setval{pair/tzvp/cod_4085941_fe2_nhc_hs/dfock}{4071}
\setval{pair/tzvp/cod_4085941_fe2_nhc_hs/fred}{58.5}
\setval{pair/tzvp/cod_4085941_fe2_nhc_hs/lower}{ris}
\setval{pair/tzvp/cod_4085941_fe2_nhc_hs/mvp}{4.0}
\setval{pair/tzvp/cod_4085941_fe2_nhc_hs/outcome}{paired}
\setval{pair/tzvp/cod_4085941_fe2_nhc_hs/r}{0.05}
\setval{pair/tzvp/cod_4085941_fe2_nhc_hs/ratio}{1.99}
\setval{pair/tzvp/cod_4085941_fe2_nhc_hs/sametrace}{12}
\setval{pair/tzvp/cod_4085941_fe2_nhc_hs/save}{3.56}
\setval{pair/tzvp/cod_4085941_fe2_nhc_hs/taux}{2.3}
\setval{pair/tzvp/cod_4085941_fe2_nhc_hs/tf}{48}
\setval{pair/tzvp/cod_4085941_fe2_nhc_hs/wred}{49.8}
\setval{pair/tzvp/cod_4107513_fe2_porph_hs/outcome}{ris only}
\setval{pair/tzvp/cod_4107513_fe2_porph_hs/sametrace}{0}
\setval{pair/tzvp/cod_4116984_fe4s4ni2_hs/outcome}{neither}
\setval{pair/tzvp/cod_4116984_fe4s4ni2_hs/sametrace}{38}
\setval{pair/tzvp/cod_4304278_fe8_hs/outcome}{neither}
\setval{pair/tzvp/cod_4304278_fe8_hs/sametrace}{65}
\setval{pair/tzvp/fe4s4_sch3_hs/dE}{$3.5\times10^{-5}$}
\setval{pair/tzvp/fe4s4_sch3_hs/dEmEh}{0.04}
\setval{pair/tzvp/fe4s4_sch3_hs/dS2}{$2.3\times10^{-3}$}
\setval{pair/tzvp/fe4s4_sch3_hs/fred}{57.1}
\setval{pair/tzvp/fe4s4_sch3_hs/lower}{ris}
\setval{pair/tzvp/fe4s4_sch3_hs/ls_d}{$+3.77$}
\setval{pair/tzvp/fe4s4_sch3_hs/ls_r}{$+3.79$}
\setval{pair/tzvp/fe4s4_sch3_hs/outcome}{different states}
\setval{pair/tzvp/fe4s4_sch3_hs/ratio}{2.13}
\setval{pair/tzvp/fe4s4_sch3_hs/sametrace}{0}
\setval{pair/tzvp/fe4s4_sch3_hs/wred}{53.1}
\setval{pair/tzvp/gmt_amino20x4_ala_xab/build}{0.7}
\setval{pair/tzvp/gmt_amino20x4_ala_xab/dE}{$2.0\times10^{-12}$}
\setval{pair/tzvp/gmt_amino20x4_ala_xab/dEmEh}{0.00}
\setval{pair/tzvp/gmt_amino20x4_ala_xab/daux}{5}
\setval{pair/tzvp/gmt_amino20x4_ala_xab/dfock}{7}
\setval{pair/tzvp/gmt_amino20x4_ala_xab/fred}{18.8}
\setval{pair/tzvp/gmt_amino20x4_ala_xab/lower}{ris}
\setval{pair/tzvp/gmt_amino20x4_ala_xab/mvp}{4.0}
\setval{pair/tzvp/gmt_amino20x4_ala_xab/outcome}{paired}
\setval{pair/tzvp/gmt_amino20x4_ala_xab/r}{0.33}
\setval{pair/tzvp/gmt_amino20x4_ala_xab/ratio}{1.08}
\setval{pair/tzvp/gmt_amino20x4_ala_xab/sametrace}{0}
\setval{pair/tzvp/gmt_amino20x4_ala_xab/save}{0.50}
\setval{pair/tzvp/gmt_amino20x4_ala_xab/taux}{0.7}
\setval{pair/tzvp/gmt_amino20x4_ala_xab/tf}{2}
\setval{pair/tzvp/gmt_amino20x4_ala_xab/wred}{7.6}
\setval{pair/tzvp/gmt_amino20x4_asp_xau/build}{0.8}
\setval{pair/tzvp/gmt_amino20x4_asp_xau/dE}{$3.9\times10^{-12}$}
\setval{pair/tzvp/gmt_amino20x4_asp_xau/dEmEh}{0.00}
\setval{pair/tzvp/gmt_amino20x4_asp_xau/daux}{5}
\setval{pair/tzvp/gmt_amino20x4_asp_xau/dfock}{12}
\setval{pair/tzvp/gmt_amino20x4_asp_xau/fred}{27.8}
\setval{pair/tzvp/gmt_amino20x4_asp_xau/lower}{ris}
\setval{pair/tzvp/gmt_amino20x4_asp_xau/mvp}{4.0}
\setval{pair/tzvp/gmt_amino20x4_asp_xau/outcome}{paired}
\setval{pair/tzvp/gmt_amino20x4_asp_xau/r}{0.27}
\setval{pair/tzvp/gmt_amino20x4_asp_xau/ratio}{1.16}
\setval{pair/tzvp/gmt_amino20x4_asp_xau/sametrace}{0}
\setval{pair/tzvp/gmt_amino20x4_asp_xau/save}{0.83}
\setval{pair/tzvp/gmt_amino20x4_asp_xau/taux}{0.9}
\setval{pair/tzvp/gmt_amino20x4_asp_xau/tf}{3}
\setval{pair/tzvp/gmt_amino20x4_asp_xau/wred}{13.7}
\setval{pair/tzvp/gmt_c60iso_1/build}{1.3}
\setval{pair/tzvp/gmt_c60iso_1/dE}{$9.1\times10^{-12}$}
\setval{pair/tzvp/gmt_c60iso_1/dEmEh}{0.00}
\setval{pair/tzvp/gmt_c60iso_1/daux}{7}
\setval{pair/tzvp/gmt_c60iso_1/dfock}{74}
\setval{pair/tzvp/gmt_c60iso_1/fred}{16.7}
\setval{pair/tzvp/gmt_c60iso_1/lower}{DIIS}
\setval{pair/tzvp/gmt_c60iso_1/mvp}{4.0}
\setval{pair/tzvp/gmt_c60iso_1/outcome}{paired}
\setval{pair/tzvp/gmt_c60iso_1/r}{0.03}
\setval{pair/tzvp/gmt_c60iso_1/ratio}{1.12}
\setval{pair/tzvp/gmt_c60iso_1/sametrace}{0}
\setval{pair/tzvp/gmt_c60iso_1/save}{0.40}
\setval{pair/tzvp/gmt_c60iso_1/taux}{1.4}
\setval{pair/tzvp/gmt_c60iso_1/tf}{44}
\setval{pair/tzvp/gmt_c60iso_1/wred}{10.4}
\setval{pair/tzvp/gmt_dc13_c20bowl/build}{0.7}
\setval{pair/tzvp/gmt_dc13_c20bowl/dE}{$4.1\times10^{-12}$}
\setval{pair/tzvp/gmt_dc13_c20bowl/dEmEh}{0.00}
\setval{pair/tzvp/gmt_dc13_c20bowl/daux}{5}
\setval{pair/tzvp/gmt_dc13_c20bowl/dfock}{8}
\setval{pair/tzvp/gmt_dc13_c20bowl/fred}{20.0}
\setval{pair/tzvp/gmt_dc13_c20bowl/lower}{ris}
\setval{pair/tzvp/gmt_dc13_c20bowl/mvp}{4.0}
\setval{pair/tzvp/gmt_dc13_c20bowl/outcome}{paired}
\setval{pair/tzvp/gmt_dc13_c20bowl/r}{0.24}
\setval{pair/tzvp/gmt_dc13_c20bowl/ratio}{1.07}
\setval{pair/tzvp/gmt_dc13_c20bowl/sametrace}{2}
\setval{pair/tzvp/gmt_dc13_c20bowl/save}{0.50}
\setval{pair/tzvp/gmt_dc13_c20bowl/taux}{0.8}
\setval{pair/tzvp/gmt_dc13_c20bowl/tf}{3}
\setval{pair/tzvp/gmt_dc13_c20bowl/wred}{6.9}
\setval{pair/tzvp/gmt_dc13_omcb/build}{0.9}
\setval{pair/tzvp/gmt_dc13_omcb/dE}{$0.0\times10^{0}$}
\setval{pair/tzvp/gmt_dc13_omcb/dEmEh}{0.00}
\setval{pair/tzvp/gmt_dc13_omcb/daux}{5}
\setval{pair/tzvp/gmt_dc13_omcb/dfock}{2}
\setval{pair/tzvp/gmt_dc13_omcb/fred}{8.3}
\setval{pair/tzvp/gmt_dc13_omcb/lower}{DIIS}
\setval{pair/tzvp/gmt_dc13_omcb/mvp}{4.0}
\setval{pair/tzvp/gmt_dc13_omcb/outcome}{paired}
\setval{pair/tzvp/gmt_dc13_omcb/r}{0.33}
\setval{pair/tzvp/gmt_dc13_omcb/ratio}{0.92}
\setval{pair/tzvp/gmt_dc13_omcb/sametrace}{0}
\setval{pair/tzvp/gmt_dc13_omcb/save}{0.20}
\setval{pair/tzvp/gmt_dc13_omcb/taux}{1.0}
\setval{pair/tzvp/gmt_dc13_omcb/tf}{3}
\setval{pair/tzvp/gmt_dc13_omcb/wred}{-8.3}
\setval{pair/tzvp/gmt_g2rc_88/build}{0.6}
\setval{pair/tzvp/gmt_g2rc_88/dE}{$1.7\times10^{-13}$}
\setval{pair/tzvp/gmt_g2rc_88/dEmEh}{0.00}
\setval{pair/tzvp/gmt_g2rc_88/daux}{4}
\setval{pair/tzvp/gmt_g2rc_88/dfock}{-0}
\setval{pair/tzvp/gmt_g2rc_88/fred}{0.0}
\setval{pair/tzvp/gmt_g2rc_88/lower}{ris}
\setval{pair/tzvp/gmt_g2rc_88/mvp}{4.0}
\setval{pair/tzvp/gmt_g2rc_88/outcome}{paired}
\setval{pair/tzvp/gmt_g2rc_88/r}{0.45}
\setval{pair/tzvp/gmt_g2rc_88/ratio}{0.76}
\setval{pair/tzvp/gmt_g2rc_88/sametrace}{1}
\setval{pair/tzvp/gmt_g2rc_88/save}{0.00}
\setval{pair/tzvp/gmt_g2rc_88/taux}{0.7}
\setval{pair/tzvp/gmt_g2rc_88/tf}{2}
\setval{pair/tzvp/gmt_g2rc_88/wred}{-30.8}
\setval{pair/tzvp/gmt_idisp_pc22/build}{0.8}
\setval{pair/tzvp/gmt_idisp_pc22/dE}{$1.6\times10^{-12}$}
\setval{pair/tzvp/gmt_idisp_pc22/dEmEh}{0.00}
\setval{pair/tzvp/gmt_idisp_pc22/daux}{5}
\setval{pair/tzvp/gmt_idisp_pc22/dfock}{6}
\setval{pair/tzvp/gmt_idisp_pc22/fred}{15.4}
\setval{pair/tzvp/gmt_idisp_pc22/lower}{ris}
\setval{pair/tzvp/gmt_idisp_pc22/mvp}{4.0}
\setval{pair/tzvp/gmt_idisp_pc22/outcome}{paired}
\setval{pair/tzvp/gmt_idisp_pc22/r}{0.26}
\setval{pair/tzvp/gmt_idisp_pc22/ratio}{1.03}
\setval{pair/tzvp/gmt_idisp_pc22/sametrace}{0}
\setval{pair/tzvp/gmt_idisp_pc22/save}{0.40}
\setval{pair/tzvp/gmt_idisp_pc22/taux}{0.9}
\setval{pair/tzvp/gmt_idisp_pc22/tf}{3}
\setval{pair/tzvp/gmt_idisp_pc22/wred}{2.8}
\setval{pair/tzvp/gmt_isol24_i1p/build}{0.8}
\setval{pair/tzvp/gmt_isol24_i1p/dE}{$1.1\times10^{-11}$}
\setval{pair/tzvp/gmt_isol24_i1p/dEmEh}{0.00}
\setval{pair/tzvp/gmt_isol24_i1p/daux}{7}
\setval{pair/tzvp/gmt_isol24_i1p/dfock}{35}
\setval{pair/tzvp/gmt_isol24_i1p/fred}{22.2}
\setval{pair/tzvp/gmt_isol24_i1p/lower}{ris}
\setval{pair/tzvp/gmt_isol24_i1p/mvp}{4.0}
\setval{pair/tzvp/gmt_isol24_i1p/outcome}{paired}
\setval{pair/tzvp/gmt_isol24_i1p/r}{0.11}
\setval{pair/tzvp/gmt_isol24_i1p/ratio}{1.18}
\setval{pair/tzvp/gmt_isol24_i1p/sametrace}{1}
\setval{pair/tzvp/gmt_isol24_i1p/save}{0.57}
\setval{pair/tzvp/gmt_isol24_i1p/taux}{0.9}
\setval{pair/tzvp/gmt_isol24_i1p/tf}{9}
\setval{pair/tzvp/gmt_isol24_i1p/wred}{15.1}
\setval{pair/tzvp/gmt_isol24_i5p/build}{0.7}
\setval{pair/tzvp/gmt_isol24_i5p/dE}{$6.8\times10^{-12}$}
\setval{pair/tzvp/gmt_isol24_i5p/dEmEh}{0.00}
\setval{pair/tzvp/gmt_isol24_i5p/daux}{5}
\setval{pair/tzvp/gmt_isol24_i5p/dfock}{8}
\setval{pair/tzvp/gmt_isol24_i5p/fred}{18.8}
\setval{pair/tzvp/gmt_isol24_i5p/lower}{ris}
\setval{pair/tzvp/gmt_isol24_i5p/mvp}{4.0}
\setval{pair/tzvp/gmt_isol24_i5p/outcome}{paired}
\setval{pair/tzvp/gmt_isol24_i5p/r}{0.25}
\setval{pair/tzvp/gmt_isol24_i5p/ratio}{1.08}
\setval{pair/tzvp/gmt_isol24_i5p/sametrace}{0}
\setval{pair/tzvp/gmt_isol24_i5p/save}{0.50}
\setval{pair/tzvp/gmt_isol24_i5p/taux}{0.8}
\setval{pair/tzvp/gmt_isol24_i5p/tf}{3}
\setval{pair/tzvp/gmt_isol24_i5p/wred}{7.4}
\setval{pair/tzvp/gmt_isol24_i7p/build}{0.7}
\setval{pair/tzvp/gmt_isol24_i7p/dE}{$2.7\times10^{-12}$}
\setval{pair/tzvp/gmt_isol24_i7p/dEmEh}{0.00}
\setval{pair/tzvp/gmt_isol24_i7p/daux}{5}
\setval{pair/tzvp/gmt_isol24_i7p/dfock}{6}
\setval{pair/tzvp/gmt_isol24_i7p/fred}{13.3}
\setval{pair/tzvp/gmt_isol24_i7p/lower}{ris}
\setval{pair/tzvp/gmt_isol24_i7p/mvp}{4.0}
\setval{pair/tzvp/gmt_isol24_i7p/outcome}{paired}
\setval{pair/tzvp/gmt_isol24_i7p/r}{0.21}
\setval{pair/tzvp/gmt_isol24_i7p/ratio}{1.02}
\setval{pair/tzvp/gmt_isol24_i7p/sametrace}{0}
\setval{pair/tzvp/gmt_isol24_i7p/save}{0.33}
\setval{pair/tzvp/gmt_isol24_i7p/taux}{0.8}
\setval{pair/tzvp/gmt_isol24_i7p/tf}{4}
\setval{pair/tzvp/gmt_isol24_i7p/wred}{1.7}
\setval{pair/tzvp/gmt_rse43_e42/build}{0.6}
\setval{pair/tzvp/gmt_rse43_e42/dE}{$8.0\times10^{-13}$}
\setval{pair/tzvp/gmt_rse43_e42/dEmEh}{0.00}
\setval{pair/tzvp/gmt_rse43_e42/daux}{5}
\setval{pair/tzvp/gmt_rse43_e42/dfock}{2}
\setval{pair/tzvp/gmt_rse43_e42/fred}{7.1}
\setval{pair/tzvp/gmt_rse43_e42/lower}{DIIS}
\setval{pair/tzvp/gmt_rse43_e42/mvp}{4.0}
\setval{pair/tzvp/gmt_rse43_e42/outcome}{paired}
\setval{pair/tzvp/gmt_rse43_e42/r}{0.40}
\setval{pair/tzvp/gmt_rse43_e42/ratio}{0.91}
\setval{pair/tzvp/gmt_rse43_e42/sametrace}{0}
\setval{pair/tzvp/gmt_rse43_e42/save}{0.14}
\setval{pair/tzvp/gmt_rse43_e42/taux}{0.7}
\setval{pair/tzvp/gmt_rse43_e42/tf}{2}
\setval{pair/tzvp/gmt_rse43_e42/wred}{-10.3}
\setval{pair/tzvp/gmt_rse43_p19/build}{0.5}
\setval{pair/tzvp/gmt_rse43_p19/dE}{$1.7\times10^{-13}$}
\setval{pair/tzvp/gmt_rse43_p19/dEmEh}{0.00}
\setval{pair/tzvp/gmt_rse43_p19/dS2}{$3.3\times10^{-8}$}
\setval{pair/tzvp/gmt_rse43_p19/daux}{4}
\setval{pair/tzvp/gmt_rse43_p19/dfock}{3}
\setval{pair/tzvp/gmt_rse43_p19/fred}{21.4}
\setval{pair/tzvp/gmt_rse43_p19/lower}{ris}
\setval{pair/tzvp/gmt_rse43_p19/mvp}{4.0}
\setval{pair/tzvp/gmt_rse43_p19/outcome}{paired}
\setval{pair/tzvp/gmt_rse43_p19/r}{0.35}
\setval{pair/tzvp/gmt_rse43_p19/ratio}{0.96}
\setval{pair/tzvp/gmt_rse43_p19/sametrace}{0}
\setval{pair/tzvp/gmt_rse43_p19/save}{0.43}
\setval{pair/tzvp/gmt_rse43_p19/taux}{0.6}
\setval{pair/tzvp/gmt_rse43_p19/tf}{2}
\setval{pair/tzvp/gmt_rse43_p19/wred}{-4.7}
\setval{pair/tzvp/gmt_rse43_p45/build}{0.3}
\setval{pair/tzvp/gmt_rse43_p45/dE}{$5.7\times10^{-13}$}
\setval{pair/tzvp/gmt_rse43_p45/dEmEh}{0.00}
\setval{pair/tzvp/gmt_rse43_p45/dS2}{$2.3\times10^{-8}$}
\setval{pair/tzvp/gmt_rse43_p45/daux}{2}
\setval{pair/tzvp/gmt_rse43_p45/dfock}{7}
\setval{pair/tzvp/gmt_rse43_p45/fred}{21.4}
\setval{pair/tzvp/gmt_rse43_p45/lower}{ris}
\setval{pair/tzvp/gmt_rse43_p45/mvp}{4.0}
\setval{pair/tzvp/gmt_rse43_p45/outcome}{paired}
\setval{pair/tzvp/gmt_rse43_p45/r}{0.20}
\setval{pair/tzvp/gmt_rse43_p45/ratio}{1.21}
\setval{pair/tzvp/gmt_rse43_p45/sametrace}{2}
\setval{pair/tzvp/gmt_rse43_p45/save}{0.43}
\setval{pair/tzvp/gmt_rse43_p45/taux}{0.3}
\setval{pair/tzvp/gmt_rse43_p45/tf}{2}
\setval{pair/tzvp/gmt_rse43_p45/wred}{17.4}
\setval{pair/tzvp/l7_c3gc_vertical_cation/build}{2.1}
\setval{pair/tzvp/l7_c3gc_vertical_cation/dE}{$2.4\times10^{-10}$}
\setval{pair/tzvp/l7_c3gc_vertical_cation/dEmEh}{0.00}
\setval{pair/tzvp/l7_c3gc_vertical_cation/dS2}{$1.5\times10^{-6}$}
\setval{pair/tzvp/l7_c3gc_vertical_cation/daux}{25}
\setval{pair/tzvp/l7_c3gc_vertical_cation/dfock}{2196}
\setval{pair/tzvp/l7_c3gc_vertical_cation/fred}{61.4}
\setval{pair/tzvp/l7_c3gc_vertical_cation/lower}{ris}
\setval{pair/tzvp/l7_c3gc_vertical_cation/mvp}{4.0}
\setval{pair/tzvp/l7_c3gc_vertical_cation/outcome}{paired}
\setval{pair/tzvp/l7_c3gc_vertical_cation/r}{0.03}
\setval{pair/tzvp/l7_c3gc_vertical_cation/ratio}{2.14}
\setval{pair/tzvp/l7_c3gc_vertical_cation/sametrace}{4}
\setval{pair/tzvp/l7_c3gc_vertical_cation/save}{2.69}
\setval{pair/tzvp/l7_c3gc_vertical_cation/taux}{2.3}
\setval{pair/tzvp/l7_c3gc_vertical_cation/tf}{71}
\setval{pair/tzvp/l7_c3gc_vertical_cation/wred}{53.2}
\setval{pair/tzvp/l7_cbh/build}{1.1}
\setval{pair/tzvp/l7_cbh/dE}{$2.6\times10^{-11}$}
\setval{pair/tzvp/l7_cbh/dEmEh}{0.00}
\setval{pair/tzvp/l7_cbh/daux}{7}
\setval{pair/tzvp/l7_cbh/dfock}{8}
\setval{pair/tzvp/l7_cbh/fred}{8.3}
\setval{pair/tzvp/l7_cbh/lower}{ris}
\setval{pair/tzvp/l7_cbh/mvp}{4.0}
\setval{pair/tzvp/l7_cbh/outcome}{paired}
\setval{pair/tzvp/l7_cbh/r}{0.17}
\setval{pair/tzvp/l7_cbh/ratio}{1.01}
\setval{pair/tzvp/l7_cbh/sametrace}{1}
\setval{pair/tzvp/l7_cbh/save}{0.17}
\setval{pair/tzvp/l7_cbh/taux}{1.2}
\setval{pair/tzvp/l7_cbh/tf}{7}
\setval{pair/tzvp/l7_cbh/wred}{0.8}
\setval{pair/tzvp/lc_s12l_3a/build}{2.2}
\setval{pair/tzvp/lc_s12l_3a/dE}{$1.7\times10^{-10}$}
\setval{pair/tzvp/lc_s12l_3a/dEmEh}{0.00}
\setval{pair/tzvp/lc_s12l_3a/daux}{14}
\setval{pair/tzvp/lc_s12l_3a/dfock}{342}
\setval{pair/tzvp/lc_s12l_3a/fred}{33.3}
\setval{pair/tzvp/lc_s12l_3a/lower}{ris}
\setval{pair/tzvp/lc_s12l_3a/mvp}{4.0}
\setval{pair/tzvp/lc_s12l_3a/outcome}{paired}
\setval{pair/tzvp/lc_s12l_3a/r}{0.05}
\setval{pair/tzvp/lc_s12l_3a/ratio}{1.26}
\setval{pair/tzvp/lc_s12l_3a/sametrace}{1}
\setval{pair/tzvp/lc_s12l_3a/save}{1.33}
\setval{pair/tzvp/lc_s12l_3a/taux}{2.4}
\setval{pair/tzvp/lc_s12l_3a/tf}{52}
\setval{pair/tzvp/lc_s12l_3a/wred}{20.6}
\setval{pair/tzvp/lc_s12l_4a/build}{6.0}
\setval{pair/tzvp/lc_s12l_4a/dE}{$2.5\times10^{-11}$}
\setval{pair/tzvp/lc_s12l_4a/dEmEh}{0.00}
\setval{pair/tzvp/lc_s12l_4a/daux}{37}
\setval{pair/tzvp/lc_s12l_4a/dfock}{1009}
\setval{pair/tzvp/lc_s12l_4a/fred}{35.0}
\setval{pair/tzvp/lc_s12l_4a/lower}{ris}
\setval{pair/tzvp/lc_s12l_4a/mvp}{4.0}
\setval{pair/tzvp/lc_s12l_4a/outcome}{paired}
\setval{pair/tzvp/lc_s12l_4a/r}{0.03}
\setval{pair/tzvp/lc_s12l_4a/ratio}{1.29}
\setval{pair/tzvp/lc_s12l_4a/sametrace}{7}
\setval{pair/tzvp/lc_s12l_4a/save}{1.17}
\setval{pair/tzvp/lc_s12l_4a/taux}{6.1}
\setval{pair/tzvp/lc_s12l_4a/tf}{182}
\setval{pair/tzvp/lc_s12l_4a/wred}{22.2}
\setval{pair/tzvp/lc_s12l_4a_vertical_cation/build}{12.0}
\setval{pair/tzvp/lc_s12l_4a_vertical_cation/dE}{$1.1\times10^{-10}$}
\setval{pair/tzvp/lc_s12l_4a_vertical_cation/dEmEh}{0.00}
\setval{pair/tzvp/lc_s12l_4a_vertical_cation/dS2}{$6.8\times10^{-9}$}
\setval{pair/tzvp/lc_s12l_4a_vertical_cation/daux}{115}
\setval{pair/tzvp/lc_s12l_4a_vertical_cation/dfock}{3603}
\setval{pair/tzvp/lc_s12l_4a_vertical_cation/fred}{50.0}
\setval{pair/tzvp/lc_s12l_4a_vertical_cation/lower}{ris}
\setval{pair/tzvp/lc_s12l_4a_vertical_cation/mvp}{4.0}
\setval{pair/tzvp/lc_s12l_4a_vertical_cation/outcome}{paired}
\setval{pair/tzvp/lc_s12l_4a_vertical_cation/r}{0.05}
\setval{pair/tzvp/lc_s12l_4a_vertical_cation/ratio}{1.64}
\setval{pair/tzvp/lc_s12l_4a_vertical_cation/sametrace}{7}
\setval{pair/tzvp/lc_s12l_4a_vertical_cation/save}{1.80}
\setval{pair/tzvp/lc_s12l_4a_vertical_cation/taux}{12.4}
\setval{pair/tzvp/lc_s12l_4a_vertical_cation/tf}{227}
\setval{pair/tzvp/lc_s12l_4a_vertical_cation/wred}{38.9}
\setval{pair/tzvp/lc_s12l_5a/build}{2.2}
\setval{pair/tzvp/lc_s12l_5a/dE}{$1.1\times10^{-10}$}
\setval{pair/tzvp/lc_s12l_5a/dEmEh}{0.00}
\setval{pair/tzvp/lc_s12l_5a/daux}{14}
\setval{pair/tzvp/lc_s12l_5a/dfock}{128}
\setval{pair/tzvp/lc_s12l_5a/fred}{26.3}
\setval{pair/tzvp/lc_s12l_5a/lower}{ris}
\setval{pair/tzvp/lc_s12l_5a/mvp}{4.0}
\setval{pair/tzvp/lc_s12l_5a/outcome}{paired}
\setval{pair/tzvp/lc_s12l_5a/r}{0.06}
\setval{pair/tzvp/lc_s12l_5a/ratio}{1.15}
\setval{pair/tzvp/lc_s12l_5a/sametrace}{7}
\setval{pair/tzvp/lc_s12l_5a/save}{0.83}
\setval{pair/tzvp/lc_s12l_5a/taux}{2.3}
\setval{pair/tzvp/lc_s12l_5a/tf}{37}
\setval{pair/tzvp/lc_s12l_5a/wred}{13.1}
\setval{pair/tzvp/lc_s12l_7a_vertical_cation/dE}{$7.4\times10^{-4}$}
\setval{pair/tzvp/lc_s12l_7a_vertical_cation/dEmEh}{0.74}
\setval{pair/tzvp/lc_s12l_7a_vertical_cation/dS2}{$3.3\times10^{-4}$}
\setval{pair/tzvp/lc_s12l_7a_vertical_cation/fred}{31.6}
\setval{pair/tzvp/lc_s12l_7a_vertical_cation/lower}{ris}
\setval{pair/tzvp/lc_s12l_7a_vertical_cation/ls_d}{$+1.30$}
\setval{pair/tzvp/lc_s12l_7a_vertical_cation/ls_r}{$+1.29$}
\setval{pair/tzvp/lc_s12l_7a_vertical_cation/outcome}{different states}
\setval{pair/tzvp/lc_s12l_7a_vertical_cation/ratio}{1.18}
\setval{pair/tzvp/lc_s12l_7a_vertical_cation/sametrace}{19}
\setval{pair/tzvp/lc_s12l_7a_vertical_cation/wred}{15.5}
\setval{pair/tzvp/lc_s12l_host5/build}{1.7}
\setval{pair/tzvp/lc_s12l_host5/dE}{$6.4\times10^{-11}$}
\setval{pair/tzvp/lc_s12l_host5/dEmEh}{0.00}
\setval{pair/tzvp/lc_s12l_host5/daux}{13}
\setval{pair/tzvp/lc_s12l_host5/dfock}{105}
\setval{pair/tzvp/lc_s12l_host5/fred}{26.3}
\setval{pair/tzvp/lc_s12l_host5/lower}{ris}
\setval{pair/tzvp/lc_s12l_host5/mvp}{4.0}
\setval{pair/tzvp/lc_s12l_host5/outcome}{paired}
\setval{pair/tzvp/lc_s12l_host5/r}{0.07}
\setval{pair/tzvp/lc_s12l_host5/ratio}{1.19}
\setval{pair/tzvp/lc_s12l_host5/sametrace}{7}
\setval{pair/tzvp/lc_s12l_host5/save}{0.71}
\setval{pair/tzvp/lc_s12l_host5/taux}{1.8}
\setval{pair/tzvp/lc_s12l_host5/tf}{25}
\setval{pair/tzvp/lc_s12l_host5/wred}{15.8}
\setval{pair/tzvp/lc_s30l_13/build}{8.0}
\setval{pair/tzvp/lc_s30l_13/dE}{$3.5\times10^{-10}$}
\setval{pair/tzvp/lc_s30l_13/dEmEh}{0.00}
\setval{pair/tzvp/lc_s30l_13/daux}{58}
\setval{pair/tzvp/lc_s30l_13/dfock}{401}
\setval{pair/tzvp/lc_s30l_13/fred}{25.0}
\setval{pair/tzvp/lc_s30l_13/lower}{ris}
\setval{pair/tzvp/lc_s30l_13/mvp}{4.0}
\setval{pair/tzvp/lc_s30l_13/outcome}{paired}
\setval{pair/tzvp/lc_s30l_13/r}{0.08}
\setval{pair/tzvp/lc_s30l_13/ratio}{1.14}
\setval{pair/tzvp/lc_s30l_13/sametrace}{5}
\setval{pair/tzvp/lc_s30l_13/save}{0.71}
\setval{pair/tzvp/lc_s30l_13/taux}{8.2}
\setval{pair/tzvp/lc_s30l_13/tf}{101}
\setval{pair/tzvp/lc_s30l_13/wred}{12.4}
\setval{pair/tzvp/lc_s30l_29/build}{1.7}
\setval{pair/tzvp/lc_s30l_29/dE}{$7.6\times10^{-11}$}
\setval{pair/tzvp/lc_s30l_29/dEmEh}{0.00}
\setval{pair/tzvp/lc_s30l_29/daux}{12}
\setval{pair/tzvp/lc_s30l_29/dfock}{104}
\setval{pair/tzvp/lc_s30l_29/fred}{22.2}
\setval{pair/tzvp/lc_s30l_29/lower}{ris}
\setval{pair/tzvp/lc_s30l_29/mvp}{4.0}
\setval{pair/tzvp/lc_s30l_29/outcome}{paired}
\setval{pair/tzvp/lc_s30l_29/r}{0.06}
\setval{pair/tzvp/lc_s30l_29/ratio}{1.16}
\setval{pair/tzvp/lc_s30l_29/sametrace}{3}
\setval{pair/tzvp/lc_s30l_29/save}{0.57}
\setval{pair/tzvp/lc_s30l_29/taux}{1.8}
\setval{pair/tzvp/lc_s30l_29/tf}{28}
\setval{pair/tzvp/lc_s30l_29/wred}{13.8}
\setval{pair/tzvp/lnci16_molmus_guest_vertical_cation/build}{19.5}
\setval{pair/tzvp/lnci16_molmus_guest_vertical_cation/dE}{$4.4\times10^{-10}$}
\setval{pair/tzvp/lnci16_molmus_guest_vertical_cation/dEmEh}{0.00}
\setval{pair/tzvp/lnci16_molmus_guest_vertical_cation/dS2}{$1.1\times10^{-7}$}
\setval{pair/tzvp/lnci16_molmus_guest_vertical_cation/daux}{216}
\setval{pair/tzvp/lnci16_molmus_guest_vertical_cation/dfock}{1185}
\setval{pair/tzvp/lnci16_molmus_guest_vertical_cation/fred}{33.3}
\setval{pair/tzvp/lnci16_molmus_guest_vertical_cation/lower}{ris}
\setval{pair/tzvp/lnci16_molmus_guest_vertical_cation/mvp}{4.0}
\setval{pair/tzvp/lnci16_molmus_guest_vertical_cation/outcome}{paired}
\setval{pair/tzvp/lnci16_molmus_guest_vertical_cation/r}{0.24}
\setval{pair/tzvp/lnci16_molmus_guest_vertical_cation/ratio}{1.27}
\setval{pair/tzvp/lnci16_molmus_guest_vertical_cation/sametrace}{19}
\setval{pair/tzvp/lnci16_molmus_guest_vertical_cation/save}{1.36}
\setval{pair/tzvp/lnci16_molmus_guest_vertical_cation/taux}{20.2}
\setval{pair/tzvp/lnci16_molmus_guest_vertical_cation/tf}{84}
\setval{pair/tzvp/lnci16_molmus_guest_vertical_cation/wred}{20.9}
\setval{pair/tzvp/pah_acene16_triplet/build}{1.7}
\setval{pair/tzvp/pah_acene16_triplet/dE}{$5.5\times10^{-12}$}
\setval{pair/tzvp/pah_acene16_triplet/dEmEh}{0.00}
\setval{pair/tzvp/pah_acene16_triplet/dS2}{$5.2\times10^{-6}$}
\setval{pair/tzvp/pah_acene16_triplet/daux}{16}
\setval{pair/tzvp/pah_acene16_triplet/dfock}{428}
\setval{pair/tzvp/pah_acene16_triplet/fred}{52.8}
\setval{pair/tzvp/pah_acene16_triplet/lower}{ris}
\setval{pair/tzvp/pah_acene16_triplet/mvp}{4.0}
\setval{pair/tzvp/pah_acene16_triplet/outcome}{paired}
\setval{pair/tzvp/pah_acene16_triplet/r}{0.07}
\setval{pair/tzvp/pah_acene16_triplet/ratio}{1.81}
\setval{pair/tzvp/pah_acene16_triplet/sametrace}{0}
\setval{pair/tzvp/pah_acene16_triplet/save}{1.90}
\setval{pair/tzvp/pah_acene16_triplet/taux}{1.9}
\setval{pair/tzvp/pah_acene16_triplet/tf}{25}
\setval{pair/tzvp/pah_acene16_triplet/wred}{44.8}
\setval{pair/tzvp/pah_acene20_triplet/build}{3.9}
\setval{pair/tzvp/pah_acene20_triplet/dE}{$3.6\times10^{-11}$}
\setval{pair/tzvp/pah_acene20_triplet/dEmEh}{0.00}
\setval{pair/tzvp/pah_acene20_triplet/dS2}{$1.9\times10^{-6}$}
\setval{pair/tzvp/pah_acene20_triplet/daux}{43}
\setval{pair/tzvp/pah_acene20_triplet/dfock}{699}
\setval{pair/tzvp/pah_acene20_triplet/fred}{53.8}
\setval{pair/tzvp/pah_acene20_triplet/lower}{ris}
\setval{pair/tzvp/pah_acene20_triplet/mvp}{4.0}
\setval{pair/tzvp/pah_acene20_triplet/outcome}{paired}
\setval{pair/tzvp/pah_acene20_triplet/r}{0.11}
\setval{pair/tzvp/pah_acene20_triplet/ratio}{1.80}
\setval{pair/tzvp/pah_acene20_triplet/sametrace}{0}
\setval{pair/tzvp/pah_acene20_triplet/save}{1.91}
\setval{pair/tzvp/pah_acene20_triplet/taux}{4.2}
\setval{pair/tzvp/pah_acene20_triplet/tf}{38}
\setval{pair/tzvp/pah_acene20_triplet/wred}{44.4}
\setval{pair/tzvp/pah_acene8_triplet/build}{0.6}
\setval{pair/tzvp/pah_acene8_triplet/dE}{$9.1\times10^{-13}$}
\setval{pair/tzvp/pah_acene8_triplet/dEmEh}{0.00}
\setval{pair/tzvp/pah_acene8_triplet/dS2}{$1.8\times10^{-7}$}
\setval{pair/tzvp/pah_acene8_triplet/daux}{5}
\setval{pair/tzvp/pah_acene8_triplet/dfock}{43}
\setval{pair/tzvp/pah_acene8_triplet/fred}{30.0}
\setval{pair/tzvp/pah_acene8_triplet/lower}{ris}
\setval{pair/tzvp/pah_acene8_triplet/mvp}{4.0}
\setval{pair/tzvp/pah_acene8_triplet/outcome}{paired}
\setval{pair/tzvp/pah_acene8_triplet/r}{0.09}
\setval{pair/tzvp/pah_acene8_triplet/ratio}{1.30}
\setval{pair/tzvp/pah_acene8_triplet/sametrace}{1}
\setval{pair/tzvp/pah_acene8_triplet/save}{0.75}
\setval{pair/tzvp/pah_acene8_triplet/taux}{0.7}
\setval{pair/tzvp/pah_acene8_triplet/tf}{8}
\setval{pair/tzvp/pah_acene8_triplet/wred}{22.8}
\setval{pair/tzvp/pah_triangulene3_triplet/build}{0.9}
\setval{pair/tzvp/pah_triangulene3_triplet/dE}{$5.0\times10^{-12}$}
\setval{pair/tzvp/pah_triangulene3_triplet/dEmEh}{0.00}
\setval{pair/tzvp/pah_triangulene3_triplet/dS2}{$2.8\times10^{-6}$}
\setval{pair/tzvp/pah_triangulene3_triplet/daux}{11}
\setval{pair/tzvp/pah_triangulene3_triplet/dfock}{30}
\setval{pair/tzvp/pah_triangulene3_triplet/fred}{30.0}
\setval{pair/tzvp/pah_triangulene3_triplet/lower}{ris}
\setval{pair/tzvp/pah_triangulene3_triplet/mvp}{4.0}
\setval{pair/tzvp/pah_triangulene3_triplet/outcome}{paired}
\setval{pair/tzvp/pah_triangulene3_triplet/r}{0.20}
\setval{pair/tzvp/pah_triangulene3_triplet/ratio}{1.21}
\setval{pair/tzvp/pah_triangulene3_triplet/sametrace}{0}
\setval{pair/tzvp/pah_triangulene3_triplet/save}{0.75}
\setval{pair/tzvp/pah_triangulene3_triplet/taux}{1.0}
\setval{pair/tzvp/pah_triangulene3_triplet/tf}{5}
\setval{pair/tzvp/pah_triangulene3_triplet/wred}{17.4}
\setval{pair/tzvp/pah_triangulene7_hs/build}{2.4}
\setval{pair/tzvp/pah_triangulene7_hs/dE}{$4.0\times10^{-11}$}
\setval{pair/tzvp/pah_triangulene7_hs/dEmEh}{0.00}
\setval{pair/tzvp/pah_triangulene7_hs/dS2}{$1.7\times10^{-6}$}
\setval{pair/tzvp/pah_triangulene7_hs/daux}{22}
\setval{pair/tzvp/pah_triangulene7_hs/dfock}{501}
\setval{pair/tzvp/pah_triangulene7_hs/fred}{38.5}
\setval{pair/tzvp/pah_triangulene7_hs/lower}{ris}
\setval{pair/tzvp/pah_triangulene7_hs/mvp}{4.0}
\setval{pair/tzvp/pah_triangulene7_hs/outcome}{paired}
\setval{pair/tzvp/pah_triangulene7_hs/r}{0.04}
\setval{pair/tzvp/pah_triangulene7_hs/ratio}{1.41}
\setval{pair/tzvp/pah_triangulene7_hs/sametrace}{6}
\setval{pair/tzvp/pah_triangulene7_hs/save}{1.11}
\setval{pair/tzvp/pah_triangulene7_hs/taux}{2.6}
\setval{pair/tzvp/pah_triangulene7_hs/tf}{60}
\setval{pair/tzvp/pah_triangulene7_hs/wred}{28.8}
\setval{pair/tzvp/pah_triangulene8_hs/build}{5.9}
\setval{pair/tzvp/pah_triangulene8_hs/dE}{$8.7\times10^{-11}$}
\setval{pair/tzvp/pah_triangulene8_hs/dEmEh}{0.00}
\setval{pair/tzvp/pah_triangulene8_hs/dS2}{$3.8\times10^{-6}$}
\setval{pair/tzvp/pah_triangulene8_hs/daux}{52}
\setval{pair/tzvp/pah_triangulene8_hs/dfock}{968}
\setval{pair/tzvp/pah_triangulene8_hs/fred}{42.9}
\setval{pair/tzvp/pah_triangulene8_hs/lower}{ris}
\setval{pair/tzvp/pah_triangulene8_hs/mvp}{4.0}
\setval{pair/tzvp/pah_triangulene8_hs/outcome}{paired}
\setval{pair/tzvp/pah_triangulene8_hs/r}{0.06}
\setval{pair/tzvp/pah_triangulene8_hs/ratio}{1.47}
\setval{pair/tzvp/pah_triangulene8_hs/sametrace}{0}
\setval{pair/tzvp/pah_triangulene8_hs/save}{1.33}
\setval{pair/tzvp/pah_triangulene8_hs/taux}{6.1}
\setval{pair/tzvp/pah_triangulene8_hs/tf}{97}
\setval{pair/tzvp/pah_triangulene8_hs/wred}{31.8}
\setval{pair/tzvp/pcluster_pn_hs/outcome}{neither}
\setval{pair/tzvp/pcluster_pn_hs/sametrace}{0}
\setval{pair/tzvp/pcluster_synthetic_hs/outcome}{ris only}
\setval{pair/tzvp/pcluster_synthetic_hs/sametrace}{16}
\setval{pair/tzvp/rost61_m11/build}{0.7}
\setval{pair/tzvp/rost61_m11/dE}{$3.4\times10^{-11}$}
\setval{pair/tzvp/rost61_m11/dEmEh}{0.00}
\setval{pair/tzvp/rost61_m11/dS2}{$2.6\times10^{-6}$}
\setval{pair/tzvp/rost61_m11/daux}{8}
\setval{pair/tzvp/rost61_m11/dfock}{113}
\setval{pair/tzvp/rost61_m11/fred}{28.0}
\setval{pair/tzvp/rost61_m11/lower}{ris}
\setval{pair/tzvp/rost61_m11/mvp}{4.0}
\setval{pair/tzvp/rost61_m11/outcome}{paired}
\setval{pair/tzvp/rost61_m11/r}{0.05}
\setval{pair/tzvp/rost61_m11/ratio}{1.33}
\setval{pair/tzvp/rost61_m11/sametrace}{0}
\setval{pair/tzvp/rost61_m11/save}{0.70}
\setval{pair/tzvp/rost61_m11/taux}{0.8}
\setval{pair/tzvp/rost61_m11/tf}{17}
\setval{pair/tzvp/rost61_m11/wred}{24.8}
\setval{pair/tzvp/rost61_m150/build}{1.0}
\setval{pair/tzvp/rost61_m150/dE}{$1.8\times10^{-11}$}
\setval{pair/tzvp/rost61_m150/dEmEh}{0.00}
\setval{pair/tzvp/rost61_m150/dS2}{$1.6\times10^{-8}$}
\setval{pair/tzvp/rost61_m150/daux}{10}
\setval{pair/tzvp/rost61_m150/dfock}{177}
\setval{pair/tzvp/rost61_m150/fred}{26.1}
\setval{pair/tzvp/rost61_m150/lower}{ris}
\setval{pair/tzvp/rost61_m150/mvp}{4.0}
\setval{pair/tzvp/rost61_m150/outcome}{paired}
\setval{pair/tzvp/rost61_m150/r}{0.04}
\setval{pair/tzvp/rost61_m150/ratio}{1.34}
\setval{pair/tzvp/rost61_m150/sametrace}{1}
\setval{pair/tzvp/rost61_m150/save}{0.67}
\setval{pair/tzvp/rost61_m150/taux}{1.1}
\setval{pair/tzvp/rost61_m150/tf}{25}
\setval{pair/tzvp/rost61_m150/wred}{25.3}
\setval{pair/tzvp/rost61_m19/build}{0.6}
\setval{pair/tzvp/rost61_m19/dE}{$3.1\times10^{-11}$}
\setval{pair/tzvp/rost61_m19/dEmEh}{0.00}
\setval{pair/tzvp/rost61_m19/dS2}{$8.2\times10^{-8}$}
\setval{pair/tzvp/rost61_m19/daux}{9}
\setval{pair/tzvp/rost61_m19/dfock}{259}
\setval{pair/tzvp/rost61_m19/fred}{41.9}
\setval{pair/tzvp/rost61_m19/lower}{ris}
\setval{pair/tzvp/rost61_m19/mvp}{4.0}
\setval{pair/tzvp/rost61_m19/outcome}{paired}
\setval{pair/tzvp/rost61_m19/r}{0.07}
\setval{pair/tzvp/rost61_m19/ratio}{1.60}
\setval{pair/tzvp/rost61_m19/sametrace}{2}
\setval{pair/tzvp/rost61_m19/save}{1.86}
\setval{pair/tzvp/rost61_m19/taux}{0.7}
\setval{pair/tzvp/rost61_m19/tf}{10}
\setval{pair/tzvp/rost61_m19/wred}{37.6}
\setval{pair/tzvp/rost61_m30/build}{0.9}
\setval{pair/tzvp/rost61_m30/dE}{$2.4\times10^{-11}$}
\setval{pair/tzvp/rost61_m30/dEmEh}{0.00}
\setval{pair/tzvp/rost61_m30/dS2}{$4.0\times10^{-7}$}
\setval{pair/tzvp/rost61_m30/daux}{14}
\setval{pair/tzvp/rost61_m30/dfock}{39}
\setval{pair/tzvp/rost61_m30/fred}{23.1}
\setval{pair/tzvp/rost61_m30/lower}{ris}
\setval{pair/tzvp/rost61_m30/mvp}{4.0}
\setval{pair/tzvp/rost61_m30/outcome}{paired}
\setval{pair/tzvp/rost61_m30/r}{0.08}
\setval{pair/tzvp/rost61_m30/ratio}{1.09}
\setval{pair/tzvp/rost61_m30/sametrace}{0}
\setval{pair/tzvp/rost61_m30/save}{0.46}
\setval{pair/tzvp/rost61_m30/taux}{1.1}
\setval{pair/tzvp/rost61_m30/tf}{13}
\setval{pair/tzvp/rost61_m30/wred}{8.5}
\setval{pair/tzvp/rost61_m49/build}{0.6}
\setval{pair/tzvp/rost61_m49/dE}{$1.8\times10^{-11}$}
\setval{pair/tzvp/rost61_m49/dEmEh}{0.00}
\setval{pair/tzvp/rost61_m49/dS2}{$2.3\times10^{-8}$}
\setval{pair/tzvp/rost61_m49/daux}{8}
\setval{pair/tzvp/rost61_m49/dfock}{127}
\setval{pair/tzvp/rost61_m49/fred}{31.2}
\setval{pair/tzvp/rost61_m49/lower}{ris}
\setval{pair/tzvp/rost61_m49/mvp}{4.0}
\setval{pair/tzvp/rost61_m49/outcome}{paired}
\setval{pair/tzvp/rost61_m49/r}{0.07}
\setval{pair/tzvp/rost61_m49/ratio}{1.49}
\setval{pair/tzvp/rost61_m49/sametrace}{0}
\setval{pair/tzvp/rost61_m49/save}{0.91}
\setval{pair/tzvp/rost61_m49/taux}{0.7}
\setval{pair/tzvp/rost61_m49/tf}{10}
\setval{pair/tzvp/rost61_m49/wred}{33.1}
\setval{pair/tzvp/rost61_m7/build}{0.6}
\setval{pair/tzvp/rost61_m7/dE}{$7.7\times10^{-12}$}
\setval{pair/tzvp/rost61_m7/dEmEh}{0.00}
\setval{pair/tzvp/rost61_m7/dS2}{$6.3\times10^{-8}$}
\setval{pair/tzvp/rost61_m7/daux}{6}
\setval{pair/tzvp/rost61_m7/dfock}{64}
\setval{pair/tzvp/rost61_m7/fred}{20.0}
\setval{pair/tzvp/rost61_m7/lower}{ris}
\setval{pair/tzvp/rost61_m7/mvp}{4.0}
\setval{pair/tzvp/rost61_m7/outcome}{paired}
\setval{pair/tzvp/rost61_m7/r}{0.05}
\setval{pair/tzvp/rost61_m7/ratio}{1.23}
\setval{pair/tzvp/rost61_m7/sametrace}{0}
\setval{pair/tzvp/rost61_m7/save}{0.50}
\setval{pair/tzvp/rost61_m7/taux}{0.7}
\setval{pair/tzvp/rost61_m7/tf}{15}
\setval{pair/tzvp/rost61_m7/wred}{18.7}
\setval{pair/tzvp/s12l_4a_radical_anion/build}{12.0}
\setval{pair/tzvp/s12l_4a_radical_anion/dE}{$1.1\times10^{-11}$}
\setval{pair/tzvp/s12l_4a_radical_anion/dEmEh}{0.00}
\setval{pair/tzvp/s12l_4a_radical_anion/dS2}{$1.1\times10^{-7}$}
\setval{pair/tzvp/s12l_4a_radical_anion/daux}{93}
\setval{pair/tzvp/s12l_4a_radical_anion/dfock}{2031}
\setval{pair/tzvp/s12l_4a_radical_anion/fred}{42.9}
\setval{pair/tzvp/s12l_4a_radical_anion/lower}{DIIS}
\setval{pair/tzvp/s12l_4a_radical_anion/mvp}{4.0}
\setval{pair/tzvp/s12l_4a_radical_anion/outcome}{paired}
\setval{pair/tzvp/s12l_4a_radical_anion/r}{0.06}
\setval{pair/tzvp/s12l_4a_radical_anion/ratio}{1.40}
\setval{pair/tzvp/s12l_4a_radical_anion/sametrace}{7}
\setval{pair/tzvp/s12l_4a_radical_anion/save}{1.50}
\setval{pair/tzvp/s12l_4a_radical_anion/taux}{12.4}
\setval{pair/tzvp/s12l_4a_radical_anion/tf}{204}
\setval{pair/tzvp/s12l_4a_radical_anion/wred}{28.6}
\setval{pair/tzvp/s30l_01_di/build}{1.5}
\setval{pair/tzvp/s30l_01_di/dE}{$6.2\times10^{-11}$}
\setval{pair/tzvp/s30l_01_di/dEmEh}{0.00}
\setval{pair/tzvp/s30l_01_di/daux}{9}
\setval{pair/tzvp/s30l_01_di/dfock}{154}
\setval{pair/tzvp/s30l_01_di/fred}{30.0}
\setval{pair/tzvp/s30l_01_di/lower}{ris}
\setval{pair/tzvp/s30l_01_di/mvp}{4.0}
\setval{pair/tzvp/s30l_01_di/outcome}{paired}
\setval{pair/tzvp/s30l_01_di/r}{0.05}
\setval{pair/tzvp/s30l_01_di/ratio}{1.24}
\setval{pair/tzvp/s30l_01_di/sametrace}{10}
\setval{pair/tzvp/s30l_01_di/save}{1.00}
\setval{pair/tzvp/s30l_01_di/taux}{1.6}
\setval{pair/tzvp/s30l_01_di/tf}{30}
\setval{pair/tzvp/s30l_01_di/wred}{19.6}
\setval{pair/tzvp/s30l_05_di/build}{1.6}
\setval{pair/tzvp/s30l_05_di/dE}{$9.6\times10^{-11}$}
\setval{pair/tzvp/s30l_05_di/dEmEh}{0.00}
\setval{pair/tzvp/s30l_05_di/daux}{12}
\setval{pair/tzvp/s30l_05_di/dfock}{219}
\setval{pair/tzvp/s30l_05_di/fred}{29.2}
\setval{pair/tzvp/s30l_05_di/lower}{ris}
\setval{pair/tzvp/s30l_05_di/mvp}{4.0}
\setval{pair/tzvp/s30l_05_di/outcome}{paired}
\setval{pair/tzvp/s30l_05_di/r}{0.05}
\setval{pair/tzvp/s30l_05_di/ratio}{1.22}
\setval{pair/tzvp/s30l_05_di/sametrace}{12}
\setval{pair/tzvp/s30l_05_di/save}{1.00}
\setval{pair/tzvp/s30l_05_di/taux}{1.7}
\setval{pair/tzvp/s30l_05_di/tf}{37}
\setval{pair/tzvp/s30l_05_di/wred}{18.0}
\setval{pair/tzvp/s30l_10_di/build}{7.8}
\setval{pair/tzvp/s30l_10_di/dE}{$3.2\times10^{-10}$}
\setval{pair/tzvp/s30l_10_di/dEmEh}{0.00}
\setval{pair/tzvp/s30l_10_di/daux}{47}
\setval{pair/tzvp/s30l_10_di/dfock}{1575}
\setval{pair/tzvp/s30l_10_di/fred}{39.1}
\setval{pair/tzvp/s30l_10_di/lower}{ris}
\setval{pair/tzvp/s30l_10_di/mvp}{4.0}
\setval{pair/tzvp/s30l_10_di/outcome}{paired}
\setval{pair/tzvp/s30l_10_di/r}{0.04}
\setval{pair/tzvp/s30l_10_di/ratio}{1.34}
\setval{pair/tzvp/s30l_10_di/sametrace}{10}
\setval{pair/tzvp/s30l_10_di/save}{1.50}
\setval{pair/tzvp/s30l_10_di/taux}{8.1}
\setval{pair/tzvp/s30l_10_di/tf}{216}
\setval{pair/tzvp/s30l_10_di/wred}{25.1}
\setval{pair/tzvp/s30l_11_di/build}{6.0}
\setval{pair/tzvp/s30l_11_di/dE}{$1.4\times10^{-10}$}
\setval{pair/tzvp/s30l_11_di/dEmEh}{0.00}
\setval{pair/tzvp/s30l_11_di/daux}{37}
\setval{pair/tzvp/s30l_11_di/dfock}{1092}
\setval{pair/tzvp/s30l_11_di/fred}{33.3}
\setval{pair/tzvp/s30l_11_di/lower}{ris}
\setval{pair/tzvp/s30l_11_di/mvp}{4.0}
\setval{pair/tzvp/s30l_11_di/outcome}{paired}
\setval{pair/tzvp/s30l_11_di/r}{0.03}
\setval{pair/tzvp/s30l_11_di/ratio}{1.25}
\setval{pair/tzvp/s30l_11_di/sametrace}{0}
\setval{pair/tzvp/s30l_11_di/save}{1.17}
\setval{pair/tzvp/s30l_11_di/taux}{6.2}
\setval{pair/tzvp/s30l_11_di/tf}{199}
\setval{pair/tzvp/s30l_11_di/wred}{20.2}
\setval{pair/tzvp/s30l_11_di_vertical_cation/build}{12.3}
\setval{pair/tzvp/s30l_11_di_vertical_cation/dE}{$2.5\times10^{-10}$}
\setval{pair/tzvp/s30l_11_di_vertical_cation/dEmEh}{0.00}
\setval{pair/tzvp/s30l_11_di_vertical_cation/dS2}{$2.0\times10^{-7}$}
\setval{pair/tzvp/s30l_11_di_vertical_cation/daux}{139}
\setval{pair/tzvp/s30l_11_di_vertical_cation/dfock}{6434}
\setval{pair/tzvp/s30l_11_di_vertical_cation/fred}{55.3}
\setval{pair/tzvp/s30l_11_di_vertical_cation/lower}{ris}
\setval{pair/tzvp/s30l_11_di_vertical_cation/mvp}{4.0}
\setval{pair/tzvp/s30l_11_di_vertical_cation/outcome}{paired}
\setval{pair/tzvp/s30l_11_di_vertical_cation/r}{0.05}
\setval{pair/tzvp/s30l_11_di_vertical_cation/ratio}{1.87}
\setval{pair/tzvp/s30l_11_di_vertical_cation/sametrace}{9}
\setval{pair/tzvp/s30l_11_di_vertical_cation/save}{2.17}
\setval{pair/tzvp/s30l_11_di_vertical_cation/taux}{12.7}
\setval{pair/tzvp/s30l_11_di_vertical_cation/tf}{264}
\setval{pair/tzvp/s30l_11_di_vertical_cation/wred}{46.5}
\setval{pair/tzvp/s30l_12_di/build}{7.6}
\setval{pair/tzvp/s30l_12_di/dE}{$3.6\times10^{-10}$}
\setval{pair/tzvp/s30l_12_di/dEmEh}{0.00}
\setval{pair/tzvp/s30l_12_di/daux}{47}
\setval{pair/tzvp/s30l_12_di/dfock}{1568}
\setval{pair/tzvp/s30l_12_di/fred}{36.4}
\setval{pair/tzvp/s30l_12_di/lower}{ris}
\setval{pair/tzvp/s30l_12_di/mvp}{4.0}
\setval{pair/tzvp/s30l_12_di/outcome}{paired}
\setval{pair/tzvp/s30l_12_di/r}{0.03}
\setval{pair/tzvp/s30l_12_di/ratio}{1.31}
\setval{pair/tzvp/s30l_12_di/sametrace}{8}
\setval{pair/tzvp/s30l_12_di/save}{1.33}
\setval{pair/tzvp/s30l_12_di/taux}{7.8}
\setval{pair/tzvp/s30l_12_di/tf}{236}
\setval{pair/tzvp/s30l_12_di/wred}{23.5}
\setval{pair/tzvp/s30l_25_di/build}{2.6}
\setval{pair/tzvp/s30l_25_di/dE}{$1.3\times10^{-10}$}
\setval{pair/tzvp/s30l_25_di/dEmEh}{0.00}
\setval{pair/tzvp/s30l_25_di/daux}{17}
\setval{pair/tzvp/s30l_25_di/dfock}{184}
\setval{pair/tzvp/s30l_25_di/fred}{26.3}
\setval{pair/tzvp/s30l_25_di/lower}{ris}
\setval{pair/tzvp/s30l_25_di/mvp}{4.0}
\setval{pair/tzvp/s30l_25_di/outcome}{paired}
\setval{pair/tzvp/s30l_25_di/r}{0.06}
\setval{pair/tzvp/s30l_25_di/ratio}{1.17}
\setval{pair/tzvp/s30l_25_di/sametrace}{0}
\setval{pair/tzvp/s30l_25_di/save}{0.83}
\setval{pair/tzvp/s30l_25_di/taux}{2.8}
\setval{pair/tzvp/s30l_25_di/tf}{46}
\setval{pair/tzvp/s30l_25_di/wred}{14.7}
\setval{pair/tzvp/user_identified6/build}{4.5}
\setval{pair/tzvp/user_identified6/dE}{$2.0\times10^{-10}$}
\setval{pair/tzvp/user_identified6/dEmEh}{0.00}
\setval{pair/tzvp/user_identified6/daux}{27}
\setval{pair/tzvp/user_identified6/dfock}{309}
\setval{pair/tzvp/user_identified6/fred}{26.3}
\setval{pair/tzvp/user_identified6/lower}{ris}
\setval{pair/tzvp/user_identified6/mvp}{4.0}
\setval{pair/tzvp/user_identified6/outcome}{paired}
\setval{pair/tzvp/user_identified6/r}{0.06}
\setval{pair/tzvp/user_identified6/ratio}{1.18}
\setval{pair/tzvp/user_identified6/sametrace}{2}
\setval{pair/tzvp/user_identified6/save}{0.83}
\setval{pair/tzvp/user_identified6/taux}{4.6}
\setval{pair/tzvp/user_identified6/tf}{75}
\setval{pair/tzvp/user_identified6/wred}{15.2}
\setval{pair/tzvpd/gmt_amino20x4_asp_xau/build}{0.3}
\setval{pair/tzvpd/gmt_amino20x4_asp_xau/dE}{$6.6\times10^{-12}$}
\setval{pair/tzvpd/gmt_amino20x4_asp_xau/dEmEh}{0.00}
\setval{pair/tzvpd/gmt_amino20x4_asp_xau/daux}{2}
\setval{pair/tzvpd/gmt_amino20x4_asp_xau/dfock}{12}
\setval{pair/tzvpd/gmt_amino20x4_asp_xau/fred}{27.8}
\setval{pair/tzvpd/gmt_amino20x4_asp_xau/lower}{ris}
\setval{pair/tzvpd/gmt_amino20x4_asp_xau/mvp}{4.0}
\setval{pair/tzvpd/gmt_amino20x4_asp_xau/outcome}{paired}
\setval{pair/tzvpd/gmt_amino20x4_asp_xau/r}{0.12}
\setval{pair/tzvpd/gmt_amino20x4_asp_xau/ratio}{1.26}
\setval{pair/tzvpd/gmt_amino20x4_asp_xau/sametrace}{6}
\setval{pair/tzvpd/gmt_amino20x4_asp_xau/save}{0.83}
\setval{pair/tzvpd/gmt_amino20x4_asp_xau/taux}{0.3}
\setval{pair/tzvpd/gmt_amino20x4_asp_xau/tf}{3}
\setval{pair/tzvpd/gmt_amino20x4_asp_xau/wred}{20.9}
\setval{pair/tzvpd/gmt_c60iso_1/build}{1.0}
\setval{pair/tzvpd/gmt_c60iso_1/dE}{$8.9\times10^{-11}$}
\setval{pair/tzvpd/gmt_c60iso_1/dEmEh}{0.00}
\setval{pair/tzvpd/gmt_c60iso_1/daux}{1}
\setval{pair/tzvpd/gmt_c60iso_1/dfock}{4604}
\setval{pair/tzvpd/gmt_c60iso_1/fred}{76.2}
\setval{pair/tzvpd/gmt_c60iso_1/lower}{DIIS}
\setval{pair/tzvpd/gmt_c60iso_1/mvp}{4.0}
\setval{pair/tzvpd/gmt_c60iso_1/outcome}{paired}
\setval{pair/tzvpd/gmt_c60iso_1/r}{0.01}
\setval{pair/tzvpd/gmt_c60iso_1/ratio}{3.52}
\setval{pair/tzvpd/gmt_c60iso_1/sametrace}{6}
\setval{pair/tzvpd/gmt_c60iso_1/save}{6.40}
\setval{pair/tzvpd/gmt_c60iso_1/taux}{1.1}
\setval{pair/tzvpd/gmt_c60iso_1/tf}{161}
\setval{pair/tzvpd/gmt_c60iso_1/wred}{71.6}
\setval{pair/tzvpd/gmt_dc13_c20bowl/build}{0.3}
\setval{pair/tzvpd/gmt_dc13_c20bowl/dE}{$2.7\times10^{-12}$}
\setval{pair/tzvpd/gmt_dc13_c20bowl/dEmEh}{0.00}
\setval{pair/tzvpd/gmt_dc13_c20bowl/daux}{2}
\setval{pair/tzvpd/gmt_dc13_c20bowl/dfock}{13}
\setval{pair/tzvpd/gmt_dc13_c20bowl/fred}{20.0}
\setval{pair/tzvpd/gmt_dc13_c20bowl/lower}{ris}
\setval{pair/tzvpd/gmt_dc13_c20bowl/mvp}{4.0}
\setval{pair/tzvpd/gmt_dc13_c20bowl/outcome}{paired}
\setval{pair/tzvpd/gmt_dc13_c20bowl/r}{0.07}
\setval{pair/tzvpd/gmt_dc13_c20bowl/ratio}{1.16}
\setval{pair/tzvpd/gmt_dc13_c20bowl/sametrace}{5}
\setval{pair/tzvpd/gmt_dc13_c20bowl/save}{0.50}
\setval{pair/tzvpd/gmt_dc13_c20bowl/taux}{0.3}
\setval{pair/tzvpd/gmt_dc13_c20bowl/tf}{5}
\setval{pair/tzvpd/gmt_dc13_c20bowl/wred}{13.9}
\setval{pair/tzvpd/gmt_dc13_omcb/build}{0.8}
\setval{pair/tzvpd/gmt_dc13_omcb/dE}{$0.0\times10^{0}$}
\setval{pair/tzvpd/gmt_dc13_omcb/dEmEh}{0.00}
\setval{pair/tzvpd/gmt_dc13_omcb/daux}{5}
\setval{pair/tzvpd/gmt_dc13_omcb/dfock}{3}
\setval{pair/tzvpd/gmt_dc13_omcb/fred}{8.3}
\setval{pair/tzvpd/gmt_dc13_omcb/lower}{DIIS}
\setval{pair/tzvpd/gmt_dc13_omcb/mvp}{4.0}
\setval{pair/tzvpd/gmt_dc13_omcb/outcome}{paired}
\setval{pair/tzvpd/gmt_dc13_omcb/r}{0.23}
\setval{pair/tzvpd/gmt_dc13_omcb/ratio}{0.97}
\setval{pair/tzvpd/gmt_dc13_omcb/sametrace}{0}
\setval{pair/tzvpd/gmt_dc13_omcb/save}{0.20}
\setval{pair/tzvpd/gmt_dc13_omcb/taux}{0.9}
\setval{pair/tzvpd/gmt_dc13_omcb/tf}{4}
\setval{pair/tzvpd/gmt_dc13_omcb/wred}{-3.3}
\setval{pair/tzvpd/gmt_g2rc_88/build}{0.2}
\setval{pair/tzvpd/gmt_g2rc_88/dE}{$1.7\times10^{-13}$}
\setval{pair/tzvpd/gmt_g2rc_88/dEmEh}{0.00}
\setval{pair/tzvpd/gmt_g2rc_88/daux}{6}
\setval{pair/tzvpd/gmt_g2rc_88/dfock}{-0}
\setval{pair/tzvpd/gmt_g2rc_88/fred}{0.0}
\setval{pair/tzvpd/gmt_g2rc_88/lower}{ris}
\setval{pair/tzvpd/gmt_g2rc_88/mvp}{4.0}
\setval{pair/tzvpd/gmt_g2rc_88/outcome}{paired}
\setval{pair/tzvpd/gmt_g2rc_88/r}{0.43}
\setval{pair/tzvpd/gmt_g2rc_88/ratio}{0.53}
\setval{pair/tzvpd/gmt_g2rc_88/sametrace}{0}
\setval{pair/tzvpd/gmt_g2rc_88/save}{0.00}
\setval{pair/tzvpd/gmt_g2rc_88/taux}{0.3}
\setval{pair/tzvpd/gmt_g2rc_88/tf}{1}
\setval{pair/tzvpd/gmt_g2rc_88/wred}{-89.6}
\setval{pair/tzvpd/gmt_idisp_pc22/build}{0.8}
\setval{pair/tzvpd/gmt_idisp_pc22/dE}{$2.3\times10^{-13}$}
\setval{pair/tzvpd/gmt_idisp_pc22/dEmEh}{0.00}
\setval{pair/tzvpd/gmt_idisp_pc22/daux}{5}
\setval{pair/tzvpd/gmt_idisp_pc22/dfock}{9}
\setval{pair/tzvpd/gmt_idisp_pc22/fred}{15.4}
\setval{pair/tzvpd/gmt_idisp_pc22/lower}{DIIS}
\setval{pair/tzvpd/gmt_idisp_pc22/mvp}{4.0}
\setval{pair/tzvpd/gmt_idisp_pc22/outcome}{paired}
\setval{pair/tzvpd/gmt_idisp_pc22/r}{0.17}
\setval{pair/tzvpd/gmt_idisp_pc22/ratio}{1.06}
\setval{pair/tzvpd/gmt_idisp_pc22/sametrace}{1}
\setval{pair/tzvpd/gmt_idisp_pc22/save}{0.40}
\setval{pair/tzvpd/gmt_idisp_pc22/taux}{0.9}
\setval{pair/tzvpd/gmt_idisp_pc22/tf}{5}
\setval{pair/tzvpd/gmt_idisp_pc22/wred}{6.0}
\setval{pair/tzvpd/gmt_isol24_i1p/build}{1.0}
\setval{pair/tzvpd/gmt_isol24_i1p/dE}{$3.6\times10^{-11}$}
\setval{pair/tzvpd/gmt_isol24_i1p/dEmEh}{0.00}
\setval{pair/tzvpd/gmt_isol24_i1p/daux}{7}
\setval{pair/tzvpd/gmt_isol24_i1p/dfock}{105}
\setval{pair/tzvpd/gmt_isol24_i1p/fred}{22.2}
\setval{pair/tzvpd/gmt_isol24_i1p/lower}{DIIS}
\setval{pair/tzvpd/gmt_isol24_i1p/mvp}{4.0}
\setval{pair/tzvpd/gmt_isol24_i1p/outcome}{paired}
\setval{pair/tzvpd/gmt_isol24_i1p/r}{0.04}
\setval{pair/tzvpd/gmt_isol24_i1p/ratio}{1.20}
\setval{pair/tzvpd/gmt_isol24_i1p/sametrace}{8}
\setval{pair/tzvpd/gmt_isol24_i1p/save}{0.57}
\setval{pair/tzvpd/gmt_isol24_i1p/taux}{1.1}
\setval{pair/tzvpd/gmt_isol24_i1p/tf}{29}
\setval{pair/tzvpd/gmt_isol24_i1p/wred}{16.9}
\setval{pair/tzvpd/gmt_isol24_i7p/build}{0.4}
\setval{pair/tzvpd/gmt_isol24_i7p/dE}{$1.3\times10^{-11}$}
\setval{pair/tzvpd/gmt_isol24_i7p/dEmEh}{0.00}
\setval{pair/tzvpd/gmt_isol24_i7p/daux}{3}
\setval{pair/tzvpd/gmt_isol24_i7p/dfock}{14}
\setval{pair/tzvpd/gmt_isol24_i7p/fred}{13.3}
\setval{pair/tzvpd/gmt_isol24_i7p/lower}{ris}
\setval{pair/tzvpd/gmt_isol24_i7p/mvp}{4.0}
\setval{pair/tzvpd/gmt_isol24_i7p/outcome}{paired}
\setval{pair/tzvpd/gmt_isol24_i7p/r}{0.05}
\setval{pair/tzvpd/gmt_isol24_i7p/ratio}{1.10}
\setval{pair/tzvpd/gmt_isol24_i7p/sametrace}{8}
\setval{pair/tzvpd/gmt_isol24_i7p/save}{0.33}
\setval{pair/tzvpd/gmt_isol24_i7p/taux}{0.4}
\setval{pair/tzvpd/gmt_isol24_i7p/tf}{8}
\setval{pair/tzvpd/gmt_isol24_i7p/wred}{8.7}
\setval{pair/tzvpd/gmt_rse43_e42/build}{0.2}
\setval{pair/tzvpd/gmt_rse43_e42/dE}{$8.0\times10^{-13}$}
\setval{pair/tzvpd/gmt_rse43_e42/dEmEh}{0.00}
\setval{pair/tzvpd/gmt_rse43_e42/daux}{2}
\setval{pair/tzvpd/gmt_rse43_e42/dfock}{1}
\setval{pair/tzvpd/gmt_rse43_e42/fred}{7.1}
\setval{pair/tzvpd/gmt_rse43_e42/lower}{ris}
\setval{pair/tzvpd/gmt_rse43_e42/mvp}{4.0}
\setval{pair/tzvpd/gmt_rse43_e42/outcome}{paired}
\setval{pair/tzvpd/gmt_rse43_e42/r}{0.40}
\setval{pair/tzvpd/gmt_rse43_e42/ratio}{0.87}
\setval{pair/tzvpd/gmt_rse43_e42/sametrace}{0}
\setval{pair/tzvpd/gmt_rse43_e42/save}{0.14}
\setval{pair/tzvpd/gmt_rse43_e42/taux}{0.3}
\setval{pair/tzvpd/gmt_rse43_e42/tf}{1}
\setval{pair/tzvpd/gmt_rse43_e42/wred}{-15.4}
\setval{pair/tzvpd/gmt_rse43_p19/build}{0.5}
\setval{pair/tzvpd/gmt_rse43_p19/dE}{$1.7\times10^{-13}$}
\setval{pair/tzvpd/gmt_rse43_p19/dEmEh}{0.00}
\setval{pair/tzvpd/gmt_rse43_p19/dS2}{$4.0\times10^{-8}$}
\setval{pair/tzvpd/gmt_rse43_p19/daux}{4}
\setval{pair/tzvpd/gmt_rse43_p19/dfock}{5}
\setval{pair/tzvpd/gmt_rse43_p19/fred}{21.4}
\setval{pair/tzvpd/gmt_rse43_p19/lower}{ris}
\setval{pair/tzvpd/gmt_rse43_p19/mvp}{4.0}
\setval{pair/tzvpd/gmt_rse43_p19/outcome}{paired}
\setval{pair/tzvpd/gmt_rse43_p19/r}{0.35}
\setval{pair/tzvpd/gmt_rse43_p19/ratio}{1.04}
\setval{pair/tzvpd/gmt_rse43_p19/sametrace}{0}
\setval{pair/tzvpd/gmt_rse43_p19/save}{0.43}
\setval{pair/tzvpd/gmt_rse43_p19/taux}{0.6}
\setval{pair/tzvpd/gmt_rse43_p19/tf}{2}
\setval{pair/tzvpd/gmt_rse43_p19/wred}{3.7}
\setval{pair/tzvpd/gmt_rse43_p45/build}{0.6}
\setval{pair/tzvpd/gmt_rse43_p45/dE}{$9.7\times10^{-13}$}
\setval{pair/tzvpd/gmt_rse43_p45/dEmEh}{0.00}
\setval{pair/tzvpd/gmt_rse43_p45/dS2}{$2.1\times10^{-8}$}
\setval{pair/tzvpd/gmt_rse43_p45/daux}{5}
\setval{pair/tzvpd/gmt_rse43_p45/dfock}{2}
\setval{pair/tzvpd/gmt_rse43_p45/fred}{14.3}
\setval{pair/tzvpd/gmt_rse43_p45/lower}{ris}
\setval{pair/tzvpd/gmt_rse43_p45/mvp}{4.0}
\setval{pair/tzvpd/gmt_rse43_p45/outcome}{paired}
\setval{pair/tzvpd/gmt_rse43_p45/r}{0.66}
\setval{pair/tzvpd/gmt_rse43_p45/ratio}{0.83}
\setval{pair/tzvpd/gmt_rse43_p45/sametrace}{0}
\setval{pair/tzvpd/gmt_rse43_p45/save}{0.29}
\setval{pair/tzvpd/gmt_rse43_p45/taux}{0.6}
\setval{pair/tzvpd/gmt_rse43_p45/tf}{1}
\setval{pair/tzvpd/gmt_rse43_p45/wred}{-20.1}
\setval{pair/tzvpd/l7_cbh/build}{1.1}
\setval{pair/tzvpd/l7_cbh/dE}{$3.8\times10^{-11}$}
\setval{pair/tzvpd/l7_cbh/dEmEh}{0.00}
\setval{pair/tzvpd/l7_cbh/daux}{8}
\setval{pair/tzvpd/l7_cbh/dfock}{19}
\setval{pair/tzvpd/l7_cbh/fred}{8.3}
\setval{pair/tzvpd/l7_cbh/lower}{ris}
\setval{pair/tzvpd/l7_cbh/mvp}{4.0}
\setval{pair/tzvpd/l7_cbh/outcome}{paired}
\setval{pair/tzvpd/l7_cbh/r}{0.05}
\setval{pair/tzvpd/l7_cbh/ratio}{1.03}
\setval{pair/tzvpd/l7_cbh/sametrace}{5}
\setval{pair/tzvpd/l7_cbh/save}{0.17}
\setval{pair/tzvpd/l7_cbh/taux}{1.2}
\setval{pair/tzvpd/l7_cbh/tf}{27}
\setval{pair/tzvpd/l7_cbh/wred}{3.1}
\setval{pair/tzvpd/lc_s12l_3a/build}{4.1}
\setval{pair/tzvpd/lc_s12l_3a/dE}{$2.5\times10^{-9}$}
\setval{pair/tzvpd/lc_s12l_3a/dEmEh}{0.00}
\setval{pair/tzvpd/lc_s12l_3a/daux}{-1}
\setval{pair/tzvpd/lc_s12l_3a/dfock}{45498}
\setval{pair/tzvpd/lc_s12l_3a/fred}{91.4}
\setval{pair/tzvpd/lc_s12l_3a/lower}{ris}
\setval{pair/tzvpd/lc_s12l_3a/mvp}{4.0}
\setval{pair/tzvpd/lc_s12l_3a/outcome}{paired}
\setval{pair/tzvpd/lc_s12l_3a/r}{0.01}
\setval{pair/tzvpd/lc_s12l_3a/ratio}{8.01}
\setval{pair/tzvpd/lc_s12l_3a/sametrace}{10}
\setval{pair/tzvpd/lc_s12l_3a/save}{25.86}
\setval{pair/tzvpd/lc_s12l_3a/taux}{4.4}
\setval{pair/tzvpd/lc_s12l_3a/tf}{294}
\setval{pair/tzvpd/lc_s12l_3a/wred}{87.5}
\setval{pair/tzvpd/lc_s12l_5a/build}{3.9}
\setval{pair/tzvpd/lc_s12l_5a/dE}{$1.1\times10^{-10}$}
\setval{pair/tzvpd/lc_s12l_5a/dEmEh}{0.00}
\setval{pair/tzvpd/lc_s12l_5a/daux}{24}
\setval{pair/tzvpd/lc_s12l_5a/dfock}{789}
\setval{pair/tzvpd/lc_s12l_5a/fred}{26.3}
\setval{pair/tzvpd/lc_s12l_5a/lower}{ris}
\setval{pair/tzvpd/lc_s12l_5a/mvp}{4.0}
\setval{pair/tzvpd/lc_s12l_5a/outcome}{paired}
\setval{pair/tzvpd/lc_s12l_5a/r}{0.02}
\setval{pair/tzvpd/lc_s12l_5a/ratio}{1.21}
\setval{pair/tzvpd/lc_s12l_5a/sametrace}{8}
\setval{pair/tzvpd/lc_s12l_5a/save}{0.83}
\setval{pair/tzvpd/lc_s12l_5a/taux}{4.1}
\setval{pair/tzvpd/lc_s12l_5a/tf}{195}
\setval{pair/tzvpd/lc_s12l_5a/wred}{17.7}
\setval{pair/tzvpd/lc_s12l_host5/build}{2.2}
\setval{pair/tzvpd/lc_s12l_host5/dE}{$1.6\times10^{-10}$}
\setval{pair/tzvpd/lc_s12l_host5/dEmEh}{0.00}
\setval{pair/tzvpd/lc_s12l_host5/daux}{16}
\setval{pair/tzvpd/lc_s12l_host5/dfock}{481}
\setval{pair/tzvpd/lc_s12l_host5/fred}{26.3}
\setval{pair/tzvpd/lc_s12l_host5/lower}{ris}
\setval{pair/tzvpd/lc_s12l_host5/mvp}{4.0}
\setval{pair/tzvpd/lc_s12l_host5/outcome}{paired}
\setval{pair/tzvpd/lc_s12l_host5/r}{0.02}
\setval{pair/tzvpd/lc_s12l_host5/ratio}{1.22}
\setval{pair/tzvpd/lc_s12l_host5/sametrace}{8}
\setval{pair/tzvpd/lc_s12l_host5/save}{0.71}
\setval{pair/tzvpd/lc_s12l_host5/taux}{2.3}
\setval{pair/tzvpd/lc_s12l_host5/tf}{116}
\setval{pair/tzvpd/lc_s12l_host5/wred}{18.3}
\setval{pair/tzvpd/pah_acene16_triplet/build}{2.7}
\setval{pair/tzvpd/pah_acene16_triplet/dE}{$1.1\times10^{-11}$}
\setval{pair/tzvpd/pah_acene16_triplet/dEmEh}{0.00}
\setval{pair/tzvpd/pah_acene16_triplet/dS2}{$4.4\times10^{-6}$}
\setval{pair/tzvpd/pah_acene16_triplet/daux}{26}
\setval{pair/tzvpd/pah_acene16_triplet/dfock}{1361}
\setval{pair/tzvpd/pah_acene16_triplet/fred}{52.8}
\setval{pair/tzvpd/pah_acene16_triplet/lower}{ris}
\setval{pair/tzvpd/pah_acene16_triplet/mvp}{4.0}
\setval{pair/tzvpd/pah_acene16_triplet/outcome}{paired}
\setval{pair/tzvpd/pah_acene16_triplet/r}{0.04}
\setval{pair/tzvpd/pah_acene16_triplet/ratio}{1.89}
\setval{pair/tzvpd/pah_acene16_triplet/sametrace}{7}
\setval{pair/tzvpd/pah_acene16_triplet/save}{1.90}
\setval{pair/tzvpd/pah_acene16_triplet/taux}{2.9}
\setval{pair/tzvpd/pah_acene16_triplet/tf}{79}
\setval{pair/tzvpd/pah_acene16_triplet/wred}{47.0}
\setval{pair/tzvpd/pah_acene20_triplet/build}{7.0}
\setval{pair/tzvpd/pah_acene20_triplet/dE}{$1.7\times10^{-10}$}
\setval{pair/tzvpd/pah_acene20_triplet/dEmEh}{0.00}
\setval{pair/tzvpd/pah_acene20_triplet/dS2}{$4.2\times10^{-6}$}
\setval{pair/tzvpd/pah_acene20_triplet/daux}{67}
\setval{pair/tzvpd/pah_acene20_triplet/dfock}{2488}
\setval{pair/tzvpd/pah_acene20_triplet/fred}{51.4}
\setval{pair/tzvpd/pah_acene20_triplet/lower}{ris}
\setval{pair/tzvpd/pah_acene20_triplet/mvp}{4.0}
\setval{pair/tzvpd/pah_acene20_triplet/outcome}{paired}
\setval{pair/tzvpd/pah_acene20_triplet/r}{0.06}
\setval{pair/tzvpd/pah_acene20_triplet/ratio}{1.98}
\setval{pair/tzvpd/pah_acene20_triplet/sametrace}{0}
\setval{pair/tzvpd/pah_acene20_triplet/save}{1.73}
\setval{pair/tzvpd/pah_acene20_triplet/taux}{7.2}
\setval{pair/tzvpd/pah_acene20_triplet/tf}{121}
\setval{pair/tzvpd/pah_acene20_triplet/wred}{49.4}
\setval{pair/tzvpd/pah_triangulene7_hs/outcome}{ris only}
\setval{pair/tzvpd/pah_triangulene7_hs/sametrace}{8}
\setval{pair/tzvpd/rost61_m109/build}{2.0}
\setval{pair/tzvpd/rost61_m109/dE}{$3.5\times10^{-11}$}
\setval{pair/tzvpd/rost61_m109/dEmEh}{0.00}
\setval{pair/tzvpd/rost61_m109/dS2}{$5.9\times10^{-8}$}
\setval{pair/tzvpd/rost61_m109/daux}{23}
\setval{pair/tzvpd/rost61_m109/dfock}{148}
\setval{pair/tzvpd/rost61_m109/fred}{34.6}
\setval{pair/tzvpd/rost61_m109/lower}{ris}
\setval{pair/tzvpd/rost61_m109/mvp}{4.0}
\setval{pair/tzvpd/rost61_m109/outcome}{paired}
\setval{pair/tzvpd/rost61_m109/r}{0.12}
\setval{pair/tzvpd/rost61_m109/ratio}{1.35}
\setval{pair/tzvpd/rost61_m109/sametrace}{8}
\setval{pair/tzvpd/rost61_m109/save}{1.00}
\setval{pair/tzvpd/rost61_m109/taux}{2.1}
\setval{pair/tzvpd/rost61_m109/tf}{18}
\setval{pair/tzvpd/rost61_m109/wred}{25.9}
\setval{pair/tzvpd/rost61_m127/build}{1.9}
\setval{pair/tzvpd/rost61_m127/dE}{$3.5\times10^{-11}$}
\setval{pair/tzvpd/rost61_m127/dEmEh}{0.00}
\setval{pair/tzvpd/rost61_m127/dS2}{$1.2\times10^{-8}$}
\setval{pair/tzvpd/rost61_m127/daux}{20}
\setval{pair/tzvpd/rost61_m127/dfock}{191}
\setval{pair/tzvpd/rost61_m127/fred}{22.7}
\setval{pair/tzvpd/rost61_m127/lower}{ris}
\setval{pair/tzvpd/rost61_m127/mvp}{4.0}
\setval{pair/tzvpd/rost61_m127/outcome}{paired}
\setval{pair/tzvpd/rost61_m127/r}{0.05}
\setval{pair/tzvpd/rost61_m127/ratio}{1.20}
\setval{pair/tzvpd/rost61_m127/sametrace}{10}
\setval{pair/tzvpd/rost61_m127/save}{0.62}
\setval{pair/tzvpd/rost61_m127/taux}{2.0}
\setval{pair/tzvpd/rost61_m127/tf}{42}
\setval{pair/tzvpd/rost61_m127/wred}{16.4}
\setval{pair/tzvpd/rost61_m40/build}{0.9}
\setval{pair/tzvpd/rost61_m40/dE}{$9.3\times10^{-12}$}
\setval{pair/tzvpd/rost61_m40/dEmEh}{0.00}
\setval{pair/tzvpd/rost61_m40/dS2}{$4.7\times10^{-8}$}
\setval{pair/tzvpd/rost61_m40/daux}{15}
\setval{pair/tzvpd/rost61_m40/dfock}{34}
\setval{pair/tzvpd/rost61_m40/fred}{32.0}
\setval{pair/tzvpd/rost61_m40/lower}{ris}
\setval{pair/tzvpd/rost61_m40/mvp}{4.0}
\setval{pair/tzvpd/rost61_m40/outcome}{paired}
\setval{pair/tzvpd/rost61_m40/r}{0.24}
\setval{pair/tzvpd/rost61_m40/ratio}{1.23}
\setval{pair/tzvpd/rost61_m40/sametrace}{0}
\setval{pair/tzvpd/rost61_m40/save}{0.80}
\setval{pair/tzvpd/rost61_m40/taux}{1.0}
\setval{pair/tzvpd/rost61_m40/tf}{4}
\setval{pair/tzvpd/rost61_m40/wred}{18.7}
\setval{pair/tzvpd/rost61_m49/build}{0.6}
\setval{pair/tzvpd/rost61_m49/dE}{$2.5\times10^{-11}$}
\setval{pair/tzvpd/rost61_m49/dEmEh}{0.00}
\setval{pair/tzvpd/rost61_m49/dS2}{$2.1\times10^{-8}$}
\setval{pair/tzvpd/rost61_m49/daux}{8}
\setval{pair/tzvpd/rost61_m49/dfock}{159}
\setval{pair/tzvpd/rost61_m49/fred}{37.1}
\setval{pair/tzvpd/rost61_m49/lower}{ris}
\setval{pair/tzvpd/rost61_m49/mvp}{4.0}
\setval{pair/tzvpd/rost61_m49/outcome}{paired}
\setval{pair/tzvpd/rost61_m49/r}{0.05}
\setval{pair/tzvpd/rost61_m49/ratio}{1.49}
\setval{pair/tzvpd/rost61_m49/sametrace}{0}
\setval{pair/tzvpd/rost61_m49/save}{1.18}
\setval{pair/tzvpd/rost61_m49/taux}{0.7}
\setval{pair/tzvpd/rost61_m49/tf}{13}
\setval{pair/tzvpd/rost61_m49/wred}{32.7}
\setval{pair/tzvpd/rost61_m7/build}{1.4}
\setval{pair/tzvpd/rost61_m7/dE}{$8.2\times10^{-12}$}
\setval{pair/tzvpd/rost61_m7/dEmEh}{0.00}
\setval{pair/tzvpd/rost61_m7/dS2}{$3.5\times10^{-8}$}
\setval{pair/tzvpd/rost61_m7/daux}{12}
\setval{pair/tzvpd/rost61_m7/dfock}{20}
\setval{pair/tzvpd/rost61_m7/fred}{15.0}
\setval{pair/tzvpd/rost61_m7/lower}{ris}
\setval{pair/tzvpd/rost61_m7/mvp}{4.0}
\setval{pair/tzvpd/rost61_m7/outcome}{paired}
\setval{pair/tzvpd/rost61_m7/r}{0.20}
\setval{pair/tzvpd/rost61_m7/ratio}{1.05}
\setval{pair/tzvpd/rost61_m7/sametrace}{4}
\setval{pair/tzvpd/rost61_m7/save}{0.38}
\setval{pair/tzvpd/rost61_m7/taux}{1.5}
\setval{pair/tzvpd/rost61_m7/tf}{7}
\setval{pair/tzvpd/rost61_m7/wred}{5.1}
\setval{pair/tzvpd/s30l_01_di/build}{1.1}
\setval{pair/tzvpd/s30l_01_di/dE}{$2.4\times10^{-11}$}
\setval{pair/tzvpd/s30l_01_di/dEmEh}{0.00}
\setval{pair/tzvpd/s30l_01_di/daux}{7}
\setval{pair/tzvpd/s30l_01_di/dfock}{669}
\setval{pair/tzvpd/s30l_01_di/fred}{30.0}
\setval{pair/tzvpd/s30l_01_di/lower}{ris}
\setval{pair/tzvpd/s30l_01_di/mvp}{4.0}
\setval{pair/tzvpd/s30l_01_di/outcome}{paired}
\setval{pair/tzvpd/s30l_01_di/r}{0.01}
\setval{pair/tzvpd/s30l_01_di/ratio}{1.30}
\setval{pair/tzvpd/s30l_01_di/sametrace}{9}
\setval{pair/tzvpd/s30l_01_di/save}{1.00}
\setval{pair/tzvpd/s30l_01_di/taux}{1.2}
\setval{pair/tzvpd/s30l_01_di/tf}{129}
\setval{pair/tzvpd/s30l_01_di/wred}{22.8}
\setval{pair/tzvpd/s30l_05_di/build}{2.5}
\setval{pair/tzvpd/s30l_05_di/dE}{$3.2\times10^{-10}$}
\setval{pair/tzvpd/s30l_05_di/dEmEh}{0.00}
\setval{pair/tzvpd/s30l_05_di/daux}{18}
\setval{pair/tzvpd/s30l_05_di/dfock}{7777}
\setval{pair/tzvpd/s30l_05_di/fred}{74.6}
\setval{pair/tzvpd/s30l_05_di/lower}{ris}
\setval{pair/tzvpd/s30l_05_di/mvp}{4.0}
\setval{pair/tzvpd/s30l_05_di/outcome}{paired}
\setval{pair/tzvpd/s30l_05_di/r}{0.01}
\setval{pair/tzvpd/s30l_05_di/ratio}{2.92}
\setval{pair/tzvpd/s30l_05_di/sametrace}{10}
\setval{pair/tzvpd/s30l_05_di/save}{7.14}
\setval{pair/tzvpd/s30l_05_di/taux}{2.6}
\setval{pair/tzvpd/s30l_05_di/tf}{184}
\setval{pair/tzvpd/s30l_05_di/wred}{65.8}
\setval{pair/tzvpd/s30l_25_di/build}{4.6}
\setval{pair/tzvpd/s30l_25_di/dE}{$1.6\times10^{-10}$}
\setval{pair/tzvpd/s30l_25_di/dEmEh}{0.00}
\setval{pair/tzvpd/s30l_25_di/daux}{24}
\setval{pair/tzvpd/s30l_25_di/dfock}{4603}
\setval{pair/tzvpd/s30l_25_di/fred}{62.2}
\setval{pair/tzvpd/s30l_25_di/lower}{ris}
\setval{pair/tzvpd/s30l_25_di/mvp}{4.0}
\setval{pair/tzvpd/s30l_25_di/outcome}{paired}
\setval{pair/tzvpd/s30l_25_di/r}{0.02}
\setval{pair/tzvpd/s30l_25_di/ratio}{2.07}
\setval{pair/tzvpd/s30l_25_di/sametrace}{9}
\setval{pair/tzvpd/s30l_25_di/save}{3.83}
\setval{pair/tzvpd/s30l_25_di/taux}{4.7}
\setval{pair/tzvpd/s30l_25_di/tf}{235}
\setval{pair/tzvpd/s30l_25_di/wred}{51.7}
\setval{pair/tzvpd/user_identified6/outcome}{ris only}
\setval{pair/tzvpd/user_identified6/sametrace}{9}
\setval{pom/atommax}{309}
\setval{pom/atommin}{31}
\setval{pom/dE}{$3.9\times10^{-10}$}
\setval{pom/mo6i/diis/N}{26}
\setval{pom/mo6i/fratio}{1.18}
\setval{pom/mo6i/kt40/N}{22}
\setval{pom/mo6i/wratio}{1.06}
\setval{pom/mo6te/diis/N}{401}
\setval{pom/mo6te/diis/g}{$8.2\times10^{-5}$}
\setval{pom/mo6te/diis/t}{3560}
\setval{pom/mo6te/kt40/Nn}{75}
\setval{pom/mo6te/kt40/Nw}{401}
\setval{pom/mo6te/kt40/g}{$6.5\times10^{-7}$}
\setval{pom/mo6te/kt40/t}{4312}
\setval{pom/mo6te/ls/g}{$3.4\times10^{-6}$}
\setval{pom/mo6te/lsratio}{24}
\setval{pom/naomax}{9916}
\setval{pom/naomin}{1034}
\setval{pom/ndone}{19}
\setval{pom/nopen}{4}
\setval{pom/npairs}{2}
\setval{pom/nplanned}{19}
\setval{pom/nstates}{7}
\setval{pom/preyssler/diis/N}{34}
\setval{pom/preyssler/fratio}{1.26}
\setval{pom/preyssler/kt40/N}{27}
\setval{pom/preyssler/wratio}{1.11}
\setval{pom/qmax}{0}
\setval{pom/qmin}{-26}
\setval{probe/aux4}{255}
\setval{probe/build}{155}
\setval{probe/fock}{2700}
\setval{probe/fold}{4.3}
\setval{probe/mvp}{25}
\setval{probe/nao}{13860}
\setval{probe/nocc}{1320}
\setval{probe/oom}{out of memory}
\setval{probe/r1}{9.4}
\setval{probe/svp/aux}{57}
\setval{probe/svp/lastfirst}{18}
\setval{probe/svp/r1}{41}
\setval{probe/svp/rlast}{2.3}
\setval{qzvp/kt8err}{0}
\setval{qzvp/kt8missing}{3}
\setval{qzvp/nstates}{11}
\setval{repeat/diis/spread}{0.2}
\setval{repeat/ris/spread}{0.5}
\setval{scan/closed/fspread}{0.07}
\setval{scan/closed/kt0/fred}{1.41}
\setval{scan/closed/kt0/n}{12}
\setval{scan/closed/kt0/wred}{1.11}
\setval{scan/closed/kt10/fred}{1.48}
\setval{scan/closed/kt10/n}{12}
\setval{scan/closed/kt10/wred}{1.24}
\setval{scan/closed/kt20/fred}{1.48}
\setval{scan/closed/kt20/n}{12}
\setval{scan/closed/kt20/wred}{1.24}
\setval{scan/closed/kt30/fred}{1.46}
\setval{scan/closed/kt30/n}{12}
\setval{scan/closed/kt30/wred}{1.23}
\setval{scan/closed/kt40/fred}{1.45}
\setval{scan/closed/kt40/n}{12}
\setval{scan/closed/kt40/wred}{1.20}
\setval{scan/closed/kt8/fred}{1.50}
\setval{scan/closed/kt8/n}{11}
\setval{scan/closed/kt8/wred}{1.26}
\setval{scan/closed/kt80/fred}{1.41}
\setval{scan/closed/kt80/n}{12}
\setval{scan/closed/kt80/wred}{1.18}
\setval{scan/closed/n}{12}
\setval{scan/closed/wspread}{0.06}
\setval{scan/diisfail}{2}
\setval{scan/hard/fspread}{0.00}
\setval{scan/hard/kt0/fred}{1.17}
\setval{scan/hard/kt0/n}{2}
\setval{scan/hard/kt0/wred}{1.13}
\setval{scan/hard/kt10/fred}{1.17}
\setval{scan/hard/kt10/n}{2}
\setval{scan/hard/kt10/wred}{1.12}
\setval{scan/hard/kt20/fred}{1.17}
\setval{scan/hard/kt20/n}{2}
\setval{scan/hard/kt20/wred}{1.13}
\setval{scan/hard/kt30/fred}{1.17}
\setval{scan/hard/kt30/n}{2}
\setval{scan/hard/kt30/wred}{1.11}
\setval{scan/hard/kt40/fred}{1.17}
\setval{scan/hard/kt40/n}{2}
\setval{scan/hard/kt40/wred}{1.11}
\setval{scan/hard/kt8/fred}{1.17}
\setval{scan/hard/kt8/n}{2}
\setval{scan/hard/kt8/wred}{1.11}
\setval{scan/hard/kt80/fred}{1.17}
\setval{scan/hard/kt80/n}{2}
\setval{scan/hard/kt80/wred}{1.13}
\setval{scan/hard/n}{4}
\setval{scan/hard/wspread}{0.02}
\setval{scan/kt8err}{4}
\setval{scan/nstates}{46}
\setval{scan/open/fspread}{0.06}
\setval{scan/open/kt0/fred}{2.00}
\setval{scan/open/kt0/n}{11}
\setval{scan/open/kt0/wred}{1.46}
\setval{scan/open/kt10/fred}{1.94}
\setval{scan/open/kt10/n}{11}
\setval{scan/open/kt10/wred}{1.48}
\setval{scan/open/kt20/fred}{2.00}
\setval{scan/open/kt20/n}{11}
\setval{scan/open/kt20/wred}{1.53}
\setval{scan/open/kt30/fred}{1.94}
\setval{scan/open/kt30/n}{11}
\setval{scan/open/kt30/wred}{1.45}
\setval{scan/open/kt40/fred}{2.00}
\setval{scan/open/kt40/n}{11}
\setval{scan/open/kt40/wred}{1.49}
\setval{scan/open/kt8/fred}{1.89}
\setval{scan/open/kt8/n}{11}
\setval{scan/open/kt8/wred}{1.46}
\setval{scan/open/kt80/fred}{2.00}
\setval{scan/open/kt80/n}{11}
\setval{scan/open/kt80/wred}{1.46}
\setval{scan/open/n}{12}
\setval{scan/open/wspread}{0.08}
\setval{scan/outlier/N30}{119}
\setval{scan/outlier/N40}{63}
\setval{scan/outlier/name}{Fe(II) SCO complex}
\setval{scan/small/fspread}{0.05}
\setval{scan/small/kt0/fred}{1.27}
\setval{scan/small/kt0/n}{18}
\setval{scan/small/kt0/wred}{0.89}
\setval{scan/small/kt10/fred}{1.29}
\setval{scan/small/kt10/n}{18}
\setval{scan/small/kt10/wred}{1.15}
\setval{scan/small/kt20/fred}{1.32}
\setval{scan/small/kt20/n}{18}
\setval{scan/small/kt20/wred}{1.17}
\setval{scan/small/kt30/fred}{1.27}
\setval{scan/small/kt30/n}{18}
\setval{scan/small/kt30/wred}{1.12}
\setval{scan/small/kt40/fred}{1.27}
\setval{scan/small/kt40/n}{18}
\setval{scan/small/kt40/wred}{1.11}
\setval{scan/small/kt8/fred}{1.30}
\setval{scan/small/kt8/n}{15}
\setval{scan/small/kt8/wred}{1.19}
\setval{scan/small/kt80/fred}{1.27}
\setval{scan/small/kt80/n}{18}
\setval{scan/small/kt80/wred}{1.17}
\setval{scan/small/n}{18}
\setval{scan/small/wspread}{0.06}
\setval{single/c8diis/N}{22}
\setval{single/c8diis/nao}{6864}
\setval{single/c8diis/natoms}{660}
\setval{single/c8diis/nonfock}{24}
\setval{single/c8diis/t}{1697}
\setval{single/c8diis/tfirst}{139}
\setval{single/c8diis/tfmax}{150}
\setval{single/c8diis/tfmin}{25}
\setval{single/c8diis/tfock}{1673}
\setval{single/c8diis/tlast}{24.5}
\setval{single/c8g01/N}{13}
\setval{single/c8g01/Nn}{6}
\setval{single/c8g01/Nw}{7}
\setval{single/c8g01/auxadded}{465}
\setval{single/c8g01/auxstep}{78.5}
\setval{single/c8g01/buildstep}{33.6}
\setval{single/c8g01/dE}{$1.3\times10^{-9}$}
\setval{single/c8g01/fchg}{$-41$}
\setval{single/c8g01/focksaved}{400}
\setval{single/c8g01/krystep}{45.0}
\setval{single/c8g01/mvp}{48}
\setval{single/c8g01/nao}{6864}
\setval{single/c8g01/natoms}{660}
\setval{single/c8g01/nonfock}{488}
\setval{single/c8g01/t}{1761}
\setval{single/c8g01/tchg}{$+3.8$}
\setval{single/c8g01/tfirst}{139}
\setval{single/c8g01/tfmax}{150}
\setval{single/c8g01/tfmin}{33}
\setval{single/c8g01/tfock}{1273}
\setval{single/c8g01/tlast}{32.5}
\setval{single/c8g01/tmvp}{5.6}
\setval{single/c8k20/N}{13}
\setval{single/c8k20/Nn}{5}
\setval{single/c8k20/Nw}{8}
\setval{single/c8k20/auxadded}{396}
\setval{single/c8k20/auxstep}{80.6}
\setval{single/c8k20/buildstep}{33.6}
\setval{single/c8k20/dE}{$1.4\times10^{-9}$}
\setval{single/c8k20/fchg}{$-41$}
\setval{single/c8k20/focksaved}{378}
\setval{single/c8k20/krystep}{47.0}
\setval{single/c8k20/mvp}{40}
\setval{single/c8k20/nao}{6864}
\setval{single/c8k20/natoms}{660}
\setval{single/c8k20/nonfock}{420}
\setval{single/c8k20/t}{1715}
\setval{single/c8k20/tchg}{$+1.1$}
\setval{single/c8k20/tfirst}{139}
\setval{single/c8k20/tfmax}{150}
\setval{single/c8k20/tfmin}{38}
\setval{single/c8k20/tfock}{1295}
\setval{single/c8k20/tlast}{38.3}
\setval{single/c8k20/tmvp}{5.9}
\setval{single/c8k4/N}{14}
\setval{single/c8k4/Nn}{6}
\setval{single/c8k4/Nw}{8}
\setval{single/c8k4/auxadded}{335}
\setval{single/c8k4/auxstep}{56.6}
\setval{single/c8k4/buildstep}{33.6}
\setval{single/c8k4/dE}{$1.0\times10^{-9}$}
\setval{single/c8k4/fchg}{$-36$}
\setval{single/c8k4/focksaved}{351}
\setval{single/c8k4/krystep}{23.0}
\setval{single/c8k4/mvp}{24}
\setval{single/c8k4/nao}{6864}
\setval{single/c8k4/natoms}{660}
\setval{single/c8k4/nonfock}{359}
\setval{single/c8k4/t}{1682}
\setval{single/c8k4/tchg}{$-0.9$}
\setval{single/c8k4/tfirst}{139}
\setval{single/c8k4/tfmax}{150}
\setval{single/c8k4/tfmin}{28}
\setval{single/c8k4/tfock}{1323}
\setval{single/c8k4/tlast}{28.1}
\setval{single/c8k4/tmvp}{5.8}
\setval{single/t8diis/N}{19}
\setval{single/t8diis/nao}{3445}
\setval{single/t8diis/natoms}{170}
\setval{single/t8diis/nonfock}{4}
\setval{single/t8diis/t}{1831}
\setval{single/t8diis/tfirst}{147}
\setval{single/t8diis/tfmax}{157}
\setval{single/t8diis/tfmin}{41}
\setval{single/t8diis/tfock}{1827}
\setval{single/t8diis/tlast}{41.2}
\setval{single/t8fin/diis/N}{19}
\setval{single/t8fin/diis/tdelta}{1.4}
\setval{single/t8sp01/N}{13}
\setval{single/t8sp01/Nn}{6}
\setval{single/t8sp01/Nw}{7}
\setval{single/t8sp01/auxadded}{25}
\setval{single/t8sp01/auxstep}{4.2}
\setval{single/t8sp01/buildstep}{4.0}
\setval{single/t8sp01/dE}{$1.1\times10^{-10}$}
\setval{single/t8sp01/fchg}{$-32$}
\setval{single/t8sp01/focksaved}{368}
\setval{single/t8sp01/krystep}{0.2}
\setval{single/t8sp01/mvp}{24}
\setval{single/t8sp01/nao}{3445}
\setval{single/t8sp01/natoms}{170}
\setval{single/t8sp01/nonfock}{29}
\setval{single/t8sp01/t}{1488}
\setval{single/t8sp01/tchg}{$-18.7$}
\setval{single/t8sp01/tfirst}{147}
\setval{single/t8sp01/tfmax}{157}
\setval{single/t8sp01/tfmin}{48}
\setval{single/t8sp01/tfock}{1458}
\setval{single/t8sp01/tlast}{48.4}
\setval{single/t8sp01/tmvp}{0.0}
\setval{single/t8spd003/N}{13}
\setval{single/t8spd003/Nn}{5}
\setval{single/t8spd003/Nw}{8}
\setval{single/t8spd003/auxadded}{39}
\setval{single/t8spd003/auxstep}{7.9}
\setval{single/t8spd003/buildstep}{7.7}
\setval{single/t8spd003/dE}{$1.4\times10^{-10}$}
\setval{single/t8spd003/fchg}{$-32$}
\setval{single/t8spd003/focksaved}{359}
\setval{single/t8spd003/krystep}{0.2}
\setval{single/t8spd003/mvp}{20}
\setval{single/t8spd003/nao}{3445}
\setval{single/t8spd003/natoms}{170}
\setval{single/t8spd003/nonfock}{44}
\setval{single/t8spd003/t}{1511}
\setval{single/t8spd003/tchg}{$-17.5$}
\setval{single/t8spd003/tfirst}{147}
\setval{single/t8spd003/tfmax}{157}
\setval{single/t8spd003/tfmin}{51}
\setval{single/t8spd003/tfock}{1468}
\setval{single/t8spd003/tlast}{51.0}
\setval{single/t8spd003/tmvp}{0.0}
\setval{single/t8spd01/N}{12}
\setval{single/t8spd01/Nn}{5}
\setval{single/t8spd01/Nw}{7}
\setval{single/t8spd01/auxadded}{40}
\setval{single/t8spd01/auxstep}{8.1}
\setval{single/t8spd01/buildstep}{7.9}
\setval{single/t8spd01/dE}{$1.2\times10^{-10}$}
\setval{single/t8spd01/fchg}{$-37$}
\setval{single/t8spd01/focksaved}{424}
\setval{single/t8spd01/krystep}{0.2}
\setval{single/t8spd01/mvp}{20}
\setval{single/t8spd01/nao}{3445}
\setval{single/t8spd01/natoms}{170}
\setval{single/t8spd01/nonfock}{44}
\setval{single/t8spd01/t}{1447}
\setval{single/t8spd01/tchg}{$-20.9$}
\setval{single/t8spd01/tfirst}{147}
\setval{single/t8spd01/tfmax}{157}
\setval{single/t8spd01/tfmin}{57}
\setval{single/t8spd01/tfock}{1403}
\setval{single/t8spd01/tlast}{57.4}
\setval{single/t8spd01/tmvp}{0.0}
\setval{soft/clow}{0.0027}
\setval{soft/cratmax}{1.18}
\setval{soft/cratmin}{1.01}
\setval{soft/emax}{$-0.015$}
\setval{soft/emin}{$-0.039$}
\setval{soft/nneg}{6}
\setval{soft/ratmax}{0.99}
\setval{soft/ratmin}{0.94}
\setval{stab/lc_s12l_7a_vertical_cation/diis/E}{-6279.3695}
\setval{stab/lc_s12l_7a_vertical_cation/diis/l1}{$-0.0137$}
\setval{stab/lc_s12l_7a_vertical_cation/diis/l2}{$-0.0129$}
\setval{stab/lc_s12l_7a_vertical_cation/diis/nneg}{2}
\setval{stab/lc_s12l_7a_vertical_cation/ris_base/E}{-6279.3874}
\setval{stab/lc_s12l_7a_vertical_cation/ris_base/l1}{$+0.0010$}
\setval{stab/lc_s12l_7a_vertical_cation/ris_base/l2}{$+0.0144$}
\setval{stab/lc_s12l_7a_vertical_cation/ris_base/nneg}{0}
\setval{stab/pcluster_pn_hs/ris_base/E}{-17295.6745}
\setval{stab/pcluster_pn_hs/ris_base/l1}{$+0.0016$}
\setval{stab/pcluster_pn_hs/ris_base/l2}{$+0.0064$}
\setval{stab/pcluster_pn_hs/ris_base/nneg}{0}
\setval{stab/pcluster_pn_hs/ris_noH/E}{-17295.6745}
\setval{stab/pcluster_pn_hs/ris_noH/l1}{$+0.0016$}
\setval{stab/pcluster_pn_hs/ris_noH/l2}{$+0.0064$}
\setval{stab/pcluster_pn_hs/ris_noH/nneg}{0}
\setval{subset/q8/nmol}{8}
\setval{subset/q8/qzvp/fratio}{1.17}
\setval{subset/q8/qzvp/n}{8}
\setval{subset/q8/qzvp/ratio}{1.06}
\setval{subset/q8/svp/fratio}{1.21}
\setval{subset/q8/svp/n}{8}
\setval{subset/q8/svp/ratio}{0.70}
\setval{subset/q8/tzvpd/fratio}{1.17}
\setval{subset/q8/tzvpd/n}{8}
\setval{subset/q8/tzvpd/ratio}{1.00}
\setval{sw/budget}{250}
\setval{sw/control/N}{69}
\setval{sw/control/Nw}{57}
\setval{sw/control/gsw}{0.016}
\setval{sw/control/t}{17896}
\setval{sw/fail}{7}
\setval{sw/gmax}{98.8}
\setval{sw70/N}{251}
\setval{sw70/Nn}{180}
\setval{sw70/dEh}{2.23}
\setval{sw70/gn}{0.78}
\setval{sw70/gsw}{2.40}
\setval{tier/ecp/all/atoms}{20--225}
\setval{tier/ecp/all/bothfail}{1}
\setval{tier/ecp/all/diffstate}{0}
\setval{tier/ecp/all/done}{30}
\setval{tier/ecp/all/dtimeout}{0}
\setval{tier/ecp/all/faster}{29}
\setval{tier/ecp/all/fd}{833}
\setval{tier/ecp/all/fratio}{1.42}
\setval{tier/ecp/all/fratmax}{1.76}
\setval{tier/ecp/all/fratmin}{1.17}
\setval{tier/ecp/all/fred}{29.3}
\setval{tier/ecp/all/fv}{589}
\setval{tier/ecp/all/pairs}{29}
\setval{tier/ecp/all/pending}{0}
\setval{tier/ecp/all/planned}{30}
\setval{tier/ecp/all/ratio}{1.32}
\setval{tier/ecp/all/ratq1}{1.20}
\setval{tier/ecp/all/ratq3}{1.38}
\setval{tier/ecp/all/rescue}{0}
\setval{tier/ecp/all/risfail}{0}
\setval{tier/ecp/all/rtimeout}{0}
\setval{tier/ecp/all/wratmax}{1.69}
\setval{tier/ecp/all/wratmin}{1.03}
\setval{tier/ecp/all/wred}{20.5}
\setval{tier/ecp/closed/atoms}{117--120}
\setval{tier/ecp/closed/bothfail}{0}
\setval{tier/ecp/closed/diffstate}{0}
\setval{tier/ecp/closed/done}{2}
\setval{tier/ecp/closed/dtimeout}{0}
\setval{tier/ecp/closed/faster}{2}
\setval{tier/ecp/closed/fchg}{$-20.3$}
\setval{tier/ecp/closed/fd}{59}
\setval{tier/ecp/closed/fratio}{1.26}
\setval{tier/ecp/closed/fratmax}{1.30}
\setval{tier/ecp/closed/fratmin}{1.22}
\setval{tier/ecp/closed/fred}{20.3}
\setval{tier/ecp/closed/fv}{47}
\setval{tier/ecp/closed/pairs}{2}
\setval{tier/ecp/closed/pending}{0}
\setval{tier/ecp/closed/planned}{2}
\setval{tier/ecp/closed/ratio}{1.14}
\setval{tier/ecp/closed/ratq1}{1.13}
\setval{tier/ecp/closed/ratq3}{1.15}
\setval{tier/ecp/closed/rescue}{0}
\setval{tier/ecp/closed/risfail}{0}
\setval{tier/ecp/closed/rtimeout}{0}
\setval{tier/ecp/closed/wchg}{$-11.6$}
\setval{tier/ecp/closed/wd}{2350}
\setval{tier/ecp/closed/wdh}{0.7}
\setval{tier/ecp/closed/wratmax}{1.16}
\setval{tier/ecp/closed/wratmin}{1.11}
\setval{tier/ecp/closed/wred}{11.6}
\setval{tier/ecp/closed/wredword}{reduced by 11.6\%}
\setval{tier/ecp/closed/wv}{2076}
\setval{tier/ecp/closed/wvh}{0.6}
\setval{tier/ecp/hard/bothfail}{0}
\setval{tier/ecp/hard/diffstate}{0}
\setval{tier/ecp/hard/done}{0}
\setval{tier/ecp/hard/dtimeout}{0}
\setval{tier/ecp/hard/pairs}{0}
\setval{tier/ecp/hard/pending}{0}
\setval{tier/ecp/hard/planned}{0}
\setval{tier/ecp/hard/rescue}{0}
\setval{tier/ecp/hard/risfail}{0}
\setval{tier/ecp/hard/rtimeout}{0}
\setval{tier/ecp/open/atoms}{225--225}
\setval{tier/ecp/open/bothfail}{1}
\setval{tier/ecp/open/diffstate}{0}
\setval{tier/ecp/open/done}{1}
\setval{tier/ecp/open/dtimeout}{0}
\setval{tier/ecp/open/pairs}{0}
\setval{tier/ecp/open/pending}{0}
\setval{tier/ecp/open/planned}{1}
\setval{tier/ecp/open/rescue}{0}
\setval{tier/ecp/open/risfail}{0}
\setval{tier/ecp/open/rtimeout}{0}
\setval{tier/ecp/small/atoms}{20--77}
\setval{tier/ecp/small/bothfail}{0}
\setval{tier/ecp/small/diffstate}{0}
\setval{tier/ecp/small/done}{27}
\setval{tier/ecp/small/dtimeout}{0}
\setval{tier/ecp/small/faster}{27}
\setval{tier/ecp/small/fchg}{$-30.0$}
\setval{tier/ecp/small/fd}{774}
\setval{tier/ecp/small/fratio}{1.42}
\setval{tier/ecp/small/fratmax}{1.76}
\setval{tier/ecp/small/fratmin}{1.17}
\setval{tier/ecp/small/fred}{30.0}
\setval{tier/ecp/small/fv}{542}
\setval{tier/ecp/small/pairs}{27}
\setval{tier/ecp/small/pending}{0}
\setval{tier/ecp/small/planned}{27}
\setval{tier/ecp/small/ratio}{1.33}
\setval{tier/ecp/small/ratq1}{1.24}
\setval{tier/ecp/small/ratq3}{1.38}
\setval{tier/ecp/small/rescue}{0}
\setval{tier/ecp/small/risfail}{0}
\setval{tier/ecp/small/rtimeout}{0}
\setval{tier/ecp/small/wchg}{$-22.6$}
\setval{tier/ecp/small/wd}{9758}
\setval{tier/ecp/small/wdh}{2.7}
\setval{tier/ecp/small/wratmax}{1.69}
\setval{tier/ecp/small/wratmin}{1.03}
\setval{tier/ecp/small/wred}{22.6}
\setval{tier/ecp/small/wredword}{reduced by 22.6\%}
\setval{tier/ecp/small/wv}{7555}
\setval{tier/ecp/small/wvh}{2.1}
\setval{tier/qzvp/all/atoms}{10--126}
\setval{tier/qzvp/all/bothfail}{0}
\setval{tier/qzvp/all/diffstate}{0}
\setval{tier/qzvp/all/done}{11}
\setval{tier/qzvp/all/dtimeout}{0}
\setval{tier/qzvp/all/faster}{8}
\setval{tier/qzvp/all/fd}{207}
\setval{tier/qzvp/all/fratio}{1.25}
\setval{tier/qzvp/all/fratmax}{2.12}
\setval{tier/qzvp/all/fratmin}{1.08}
\setval{tier/qzvp/all/fred}{30.4}
\setval{tier/qzvp/all/fv}{144}
\setval{tier/qzvp/all/pairs}{11}
\setval{tier/qzvp/all/pending}{0}
\setval{tier/qzvp/all/planned}{11}
\setval{tier/qzvp/all/ratio}{1.14}
\setval{tier/qzvp/all/ratq1}{1.01}
\setval{tier/qzvp/all/ratq3}{1.32}
\setval{tier/qzvp/all/rescue}{0}
\setval{tier/qzvp/all/risfail}{0}
\setval{tier/qzvp/all/rtimeout}{0}
\setval{tier/qzvp/all/wratmax}{1.79}
\setval{tier/qzvp/all/wratmin}{0.95}
\setval{tier/qzvp/all/wred}{35.5}
\setval{tier/qzvp/closed/bothfail}{0}
\setval{tier/qzvp/closed/diffstate}{0}
\setval{tier/qzvp/closed/done}{0}
\setval{tier/qzvp/closed/dtimeout}{0}
\setval{tier/qzvp/closed/pairs}{0}
\setval{tier/qzvp/closed/pending}{0}
\setval{tier/qzvp/closed/planned}{0}
\setval{tier/qzvp/closed/rescue}{0}
\setval{tier/qzvp/closed/risfail}{0}
\setval{tier/qzvp/closed/rtimeout}{0}
\setval{tier/qzvp/hard/bothfail}{0}
\setval{tier/qzvp/hard/diffstate}{0}
\setval{tier/qzvp/hard/done}{0}
\setval{tier/qzvp/hard/dtimeout}{0}
\setval{tier/qzvp/hard/pairs}{0}
\setval{tier/qzvp/hard/pending}{0}
\setval{tier/qzvp/hard/planned}{0}
\setval{tier/qzvp/hard/rescue}{0}
\setval{tier/qzvp/hard/risfail}{0}
\setval{tier/qzvp/hard/rtimeout}{0}
\setval{tier/qzvp/open/atoms}{102--126}
\setval{tier/qzvp/open/bothfail}{0}
\setval{tier/qzvp/open/diffstate}{0}
\setval{tier/qzvp/open/done}{3}
\setval{tier/qzvp/open/dtimeout}{0}
\setval{tier/qzvp/open/faster}{3}
\setval{tier/qzvp/open/fchg}{$-46.9$}
\setval{tier/qzvp/open/fd}{96}
\setval{tier/qzvp/open/fratio}{1.89}
\setval{tier/qzvp/open/fratmax}{2.12}
\setval{tier/qzvp/open/fratmin}{1.62}
\setval{tier/qzvp/open/fred}{46.9}
\setval{tier/qzvp/open/fv}{51}
\setval{tier/qzvp/open/pairs}{3}
\setval{tier/qzvp/open/pending}{0}
\setval{tier/qzvp/open/planned}{3}
\setval{tier/qzvp/open/ratio}{1.64}
\setval{tier/qzvp/open/ratq1}{1.52}
\setval{tier/qzvp/open/ratq3}{1.72}
\setval{tier/qzvp/open/rescue}{0}
\setval{tier/qzvp/open/risfail}{0}
\setval{tier/qzvp/open/rtimeout}{0}
\setval{tier/qzvp/open/wchg}{$-36.4$}
\setval{tier/qzvp/open/wd}{55560}
\setval{tier/qzvp/open/wdh}{15.4}
\setval{tier/qzvp/open/wratmax}{1.79}
\setval{tier/qzvp/open/wratmin}{1.40}
\setval{tier/qzvp/open/wred}{36.4}
\setval{tier/qzvp/open/wredword}{reduced by 36.4\%}
\setval{tier/qzvp/open/wv}{35320}
\setval{tier/qzvp/open/wvh}{9.8}
\setval{tier/qzvp/small/atoms}{10--36}
\setval{tier/qzvp/small/bothfail}{0}
\setval{tier/qzvp/small/diffstate}{0}
\setval{tier/qzvp/small/done}{8}
\setval{tier/qzvp/small/dtimeout}{0}
\setval{tier/qzvp/small/faster}{5}
\setval{tier/qzvp/small/fchg}{$-16.2$}
\setval{tier/qzvp/small/fd}{111}
\setval{tier/qzvp/small/fratio}{1.17}
\setval{tier/qzvp/small/fratmax}{1.38}
\setval{tier/qzvp/small/fratmin}{1.08}
\setval{tier/qzvp/small/fred}{16.2}
\setval{tier/qzvp/small/fv}{93}
\setval{tier/qzvp/small/pairs}{8}
\setval{tier/qzvp/small/pending}{0}
\setval{tier/qzvp/small/planned}{8}
\setval{tier/qzvp/small/ratio}{1.06}
\setval{tier/qzvp/small/ratq1}{0.98}
\setval{tier/qzvp/small/ratq3}{1.14}
\setval{tier/qzvp/small/rescue}{0}
\setval{tier/qzvp/small/risfail}{0}
\setval{tier/qzvp/small/rtimeout}{0}
\setval{tier/qzvp/small/wchg}{$-8.3$}
\setval{tier/qzvp/small/wd}{1958}
\setval{tier/qzvp/small/wdh}{0.5}
\setval{tier/qzvp/small/wratmax}{1.24}
\setval{tier/qzvp/small/wratmin}{0.95}
\setval{tier/qzvp/small/wred}{8.3}
\setval{tier/qzvp/small/wredword}{reduced by 8.3\%}
\setval{tier/qzvp/small/wv}{1795}
\setval{tier/qzvp/small/wvh}{0.5}
\setval{tier/qzvpkt15/all/atoms}{10--126}
\setval{tier/qzvpkt15/all/bothfail}{0}
\setval{tier/qzvpkt15/all/diffstate}{0}
\setval{tier/qzvpkt15/all/done}{8}
\setval{tier/qzvpkt15/all/dtimeout}{0}
\setval{tier/qzvpkt15/all/faster}{8}
\setval{tier/qzvpkt15/all/fd}{111}
\setval{tier/qzvpkt15/all/fratio}{1.17}
\setval{tier/qzvpkt15/all/fratmax}{1.38}
\setval{tier/qzvpkt15/all/fratmin}{1.09}
\setval{tier/qzvpkt15/all/fred}{16.2}
\setval{tier/qzvpkt15/all/fv}{93}
\setval{tier/qzvpkt15/all/pairs}{8}
\setval{tier/qzvpkt15/all/pending}{3}
\setval{tier/qzvpkt15/all/planned}{11}
\setval{tier/qzvpkt15/all/ratio}{1.12}
\setval{tier/qzvpkt15/all/ratq1}{1.09}
\setval{tier/qzvpkt15/all/ratq3}{1.15}
\setval{tier/qzvpkt15/all/rescue}{0}
\setval{tier/qzvpkt15/all/risfail}{0}
\setval{tier/qzvpkt15/all/rtimeout}{0}
\setval{tier/qzvpkt15/all/wratmax}{1.28}
\setval{tier/qzvpkt15/all/wratmin}{1.04}
\setval{tier/qzvpkt15/all/wred}{11.1}
\setval{tier/qzvpkt15/closed/bothfail}{0}
\setval{tier/qzvpkt15/closed/diffstate}{0}
\setval{tier/qzvpkt15/closed/done}{0}
\setval{tier/qzvpkt15/closed/dtimeout}{0}
\setval{tier/qzvpkt15/closed/pairs}{0}
\setval{tier/qzvpkt15/closed/pending}{0}
\setval{tier/qzvpkt15/closed/planned}{0}
\setval{tier/qzvpkt15/closed/rescue}{0}
\setval{tier/qzvpkt15/closed/risfail}{0}
\setval{tier/qzvpkt15/closed/rtimeout}{0}
\setval{tier/qzvpkt15/hard/bothfail}{0}
\setval{tier/qzvpkt15/hard/diffstate}{0}
\setval{tier/qzvpkt15/hard/done}{0}
\setval{tier/qzvpkt15/hard/dtimeout}{0}
\setval{tier/qzvpkt15/hard/pairs}{0}
\setval{tier/qzvpkt15/hard/pending}{0}
\setval{tier/qzvpkt15/hard/planned}{0}
\setval{tier/qzvpkt15/hard/rescue}{0}
\setval{tier/qzvpkt15/hard/risfail}{0}
\setval{tier/qzvpkt15/hard/rtimeout}{0}
\setval{tier/qzvpkt15/open/atoms}{102--126}
\setval{tier/qzvpkt15/open/bothfail}{0}
\setval{tier/qzvpkt15/open/diffstate}{0}
\setval{tier/qzvpkt15/open/done}{0}
\setval{tier/qzvpkt15/open/dtimeout}{0}
\setval{tier/qzvpkt15/open/pending}{3}
\setval{tier/qzvpkt15/open/planned}{3}
\setval{tier/qzvpkt15/open/rescue}{0}
\setval{tier/qzvpkt15/open/risfail}{0}
\setval{tier/qzvpkt15/open/rtimeout}{0}
\setval{tier/qzvpkt15/small/atoms}{10--36}
\setval{tier/qzvpkt15/small/bothfail}{0}
\setval{tier/qzvpkt15/small/diffstate}{0}
\setval{tier/qzvpkt15/small/done}{8}
\setval{tier/qzvpkt15/small/dtimeout}{0}
\setval{tier/qzvpkt15/small/faster}{8}
\setval{tier/qzvpkt15/small/fchg}{$-16.2$}
\setval{tier/qzvpkt15/small/fd}{111}
\setval{tier/qzvpkt15/small/fratio}{1.17}
\setval{tier/qzvpkt15/small/fratmax}{1.38}
\setval{tier/qzvpkt15/small/fratmin}{1.09}
\setval{tier/qzvpkt15/small/fred}{16.2}
\setval{tier/qzvpkt15/small/fv}{93}
\setval{tier/qzvpkt15/small/pairs}{8}
\setval{tier/qzvpkt15/small/pending}{0}
\setval{tier/qzvpkt15/small/planned}{8}
\setval{tier/qzvpkt15/small/ratio}{1.12}
\setval{tier/qzvpkt15/small/ratq1}{1.09}
\setval{tier/qzvpkt15/small/ratq3}{1.15}
\setval{tier/qzvpkt15/small/rescue}{0}
\setval{tier/qzvpkt15/small/risfail}{0}
\setval{tier/qzvpkt15/small/rtimeout}{0}
\setval{tier/qzvpkt15/small/wchg}{$-11.1$}
\setval{tier/qzvpkt15/small/wd}{1958}
\setval{tier/qzvpkt15/small/wdh}{0.5}
\setval{tier/qzvpkt15/small/wratmax}{1.28}
\setval{tier/qzvpkt15/small/wratmin}{1.04}
\setval{tier/qzvpkt15/small/wred}{11.1}
\setval{tier/qzvpkt15/small/wredword}{reduced by 11.1\%}
\setval{tier/qzvpkt15/small/wv}{1741}
\setval{tier/qzvpkt15/small/wvh}{0.5}
\setval{tier/qzvpkt8/all/atoms}{10--126}
\setval{tier/qzvpkt8/all/bothfail}{0}
\setval{tier/qzvpkt8/all/diffstate}{0}
\setval{tier/qzvpkt8/all/done}{8}
\setval{tier/qzvpkt8/all/dtimeout}{0}
\setval{tier/qzvpkt8/all/faster}{8}
\setval{tier/qzvpkt8/all/fd}{111}
\setval{tier/qzvpkt8/all/fratio}{1.17}
\setval{tier/qzvpkt8/all/fratmax}{1.38}
\setval{tier/qzvpkt8/all/fratmin}{1.09}
\setval{tier/qzvpkt8/all/fred}{16.2}
\setval{tier/qzvpkt8/all/fv}{93}
\setval{tier/qzvpkt8/all/pairs}{8}
\setval{tier/qzvpkt8/all/pending}{3}
\setval{tier/qzvpkt8/all/planned}{11}
\setval{tier/qzvpkt8/all/ratio}{1.12}
\setval{tier/qzvpkt8/all/ratq1}{1.09}
\setval{tier/qzvpkt8/all/ratq3}{1.15}
\setval{tier/qzvpkt8/all/rescue}{0}
\setval{tier/qzvpkt8/all/risfail}{0}
\setval{tier/qzvpkt8/all/rtimeout}{0}
\setval{tier/qzvpkt8/all/wratmax}{1.27}
\setval{tier/qzvpkt8/all/wratmin}{1.04}
\setval{tier/qzvpkt8/all/wred}{11.1}
\setval{tier/qzvpkt8/closed/bothfail}{0}
\setval{tier/qzvpkt8/closed/diffstate}{0}
\setval{tier/qzvpkt8/closed/done}{0}
\setval{tier/qzvpkt8/closed/dtimeout}{0}
\setval{tier/qzvpkt8/closed/pairs}{0}
\setval{tier/qzvpkt8/closed/pending}{0}
\setval{tier/qzvpkt8/closed/planned}{0}
\setval{tier/qzvpkt8/closed/rescue}{0}
\setval{tier/qzvpkt8/closed/risfail}{0}
\setval{tier/qzvpkt8/closed/rtimeout}{0}
\setval{tier/qzvpkt8/hard/bothfail}{0}
\setval{tier/qzvpkt8/hard/diffstate}{0}
\setval{tier/qzvpkt8/hard/done}{0}
\setval{tier/qzvpkt8/hard/dtimeout}{0}
\setval{tier/qzvpkt8/hard/pairs}{0}
\setval{tier/qzvpkt8/hard/pending}{0}
\setval{tier/qzvpkt8/hard/planned}{0}
\setval{tier/qzvpkt8/hard/rescue}{0}
\setval{tier/qzvpkt8/hard/risfail}{0}
\setval{tier/qzvpkt8/hard/rtimeout}{0}
\setval{tier/qzvpkt8/open/atoms}{102--126}
\setval{tier/qzvpkt8/open/bothfail}{0}
\setval{tier/qzvpkt8/open/diffstate}{0}
\setval{tier/qzvpkt8/open/done}{0}
\setval{tier/qzvpkt8/open/dtimeout}{0}
\setval{tier/qzvpkt8/open/pending}{3}
\setval{tier/qzvpkt8/open/planned}{3}
\setval{tier/qzvpkt8/open/rescue}{0}
\setval{tier/qzvpkt8/open/risfail}{0}
\setval{tier/qzvpkt8/open/rtimeout}{0}
\setval{tier/qzvpkt8/small/atoms}{10--36}
\setval{tier/qzvpkt8/small/bothfail}{0}
\setval{tier/qzvpkt8/small/diffstate}{0}
\setval{tier/qzvpkt8/small/done}{8}
\setval{tier/qzvpkt8/small/dtimeout}{0}
\setval{tier/qzvpkt8/small/faster}{8}
\setval{tier/qzvpkt8/small/fchg}{$-16.2$}
\setval{tier/qzvpkt8/small/fd}{111}
\setval{tier/qzvpkt8/small/fratio}{1.17}
\setval{tier/qzvpkt8/small/fratmax}{1.38}
\setval{tier/qzvpkt8/small/fratmin}{1.09}
\setval{tier/qzvpkt8/small/fred}{16.2}
\setval{tier/qzvpkt8/small/fv}{93}
\setval{tier/qzvpkt8/small/pairs}{8}
\setval{tier/qzvpkt8/small/pending}{0}
\setval{tier/qzvpkt8/small/planned}{8}
\setval{tier/qzvpkt8/small/ratio}{1.12}
\setval{tier/qzvpkt8/small/ratq1}{1.09}
\setval{tier/qzvpkt8/small/ratq3}{1.15}
\setval{tier/qzvpkt8/small/rescue}{0}
\setval{tier/qzvpkt8/small/risfail}{0}
\setval{tier/qzvpkt8/small/rtimeout}{0}
\setval{tier/qzvpkt8/small/wchg}{$-11.1$}
\setval{tier/qzvpkt8/small/wd}{1958}
\setval{tier/qzvpkt8/small/wdh}{0.5}
\setval{tier/qzvpkt8/small/wratmax}{1.27}
\setval{tier/qzvpkt8/small/wratmin}{1.04}
\setval{tier/qzvpkt8/small/wred}{11.1}
\setval{tier/qzvpkt8/small/wredword}{reduced by 11.1\%}
\setval{tier/qzvpkt8/small/wv}{1741}
\setval{tier/qzvpkt8/small/wvh}{0.5}
\setval{tier/tzvp/all/atoms}{10--234}
\setval{tier/tzvp/all/bothfail}{4}
\setval{tier/tzvp/all/diffstate}{3}
\setval{tier/tzvp/all/done}{56}
\setval{tier/tzvp/all/dtimeout}{0}
\setval{tier/tzvp/all/faster}{43}
\setval{tier/tzvp/all/fd}{1369}
\setval{tier/tzvp/all/fratio}{1.36}
\setval{tier/tzvp/all/fratmax}{2.59}
\setval{tier/tzvp/all/fratmin}{1.00}
\setval{tier/tzvp/all/fred}{35.5}
\setval{tier/tzvp/all/fv}{883}
\setval{tier/tzvp/all/pairs}{47}
\setval{tier/tzvp/all/pending}{0}
\setval{tier/tzvp/all/planned}{56}
\setval{tier/tzvp/all/ratio}{1.21}
\setval{tier/tzvp/all/ratq1}{1.12}
\setval{tier/tzvp/all/ratq3}{1.34}
\setval{tier/tzvp/all/rescue}{2}
\setval{tier/tzvp/all/risfail}{0}
\setval{tier/tzvp/all/rtimeout}{0}
\setval{tier/tzvp/all/wratmax}{2.14}
\setval{tier/tzvp/all/wratmin}{0.76}
\setval{tier/tzvp/all/wred}{26.8}
\setval{tier/tzvp/closed/atoms}{100--205}
\setval{tier/tzvp/closed/bothfail}{0}
\setval{tier/tzvp/closed/diffstate}{0}
\setval{tier/tzvp/closed/done}{13}
\setval{tier/tzvp/closed/dtimeout}{0}
\setval{tier/tzvp/closed/faster}{13}
\setval{tier/tzvp/closed/fchg}{$-29.2$}
\setval{tier/tzvp/closed/fd}{260}
\setval{tier/tzvp/closed/fratio}{1.36}
\setval{tier/tzvp/closed/fratmax}{1.64}
\setval{tier/tzvp/closed/fratmin}{1.09}
\setval{tier/tzvp/closed/fred}{29.2}
\setval{tier/tzvp/closed/fv}{184}
\setval{tier/tzvp/closed/pairs}{13}
\setval{tier/tzvp/closed/pending}{0}
\setval{tier/tzvp/closed/planned}{13}
\setval{tier/tzvp/closed/ratio}{1.19}
\setval{tier/tzvp/closed/ratq1}{1.16}
\setval{tier/tzvp/closed/ratq3}{1.26}
\setval{tier/tzvp/closed/rescue}{0}
\setval{tier/tzvp/closed/risfail}{0}
\setval{tier/tzvp/closed/rtimeout}{0}
\setval{tier/tzvp/closed/wchg}{$-20.4$}
\setval{tier/tzvp/closed/wd}{32886}
\setval{tier/tzvp/closed/wdh}{9.1}
\setval{tier/tzvp/closed/wratmax}{1.34}
\setval{tier/tzvp/closed/wratmin}{1.01}
\setval{tier/tzvp/closed/wred}{20.4}
\setval{tier/tzvp/closed/wredword}{reduced by 20.4\%}
\setval{tier/tzvp/closed/wv}{26182}
\setval{tier/tzvp/closed/wvh}{7.3}
\setval{tier/tzvp/hard/atoms}{25--89}
\setval{tier/tzvp/hard/bothfail}{0}
\setval{tier/tzvp/hard/diffstate}{1}
\setval{tier/tzvp/hard/done}{6}
\setval{tier/tzvp/hard/dtimeout}{0}
\setval{tier/tzvp/hard/faster}{4}
\setval{tier/tzvp/hard/fchg}{$-27.1$}
\setval{tier/tzvp/hard/fd}{85}
\setval{tier/tzvp/hard/fratio}{1.41}
\setval{tier/tzvp/hard/fratmax}{1.43}
\setval{tier/tzvp/hard/fratmin}{1.25}
\setval{tier/tzvp/hard/fred}{27.1}
\setval{tier/tzvp/hard/fv}{62}
\setval{tier/tzvp/hard/pairs}{4}
\setval{tier/tzvp/hard/pending}{0}
\setval{tier/tzvp/hard/planned}{6}
\setval{tier/tzvp/hard/ratio}{1.26}
\setval{tier/tzvp/hard/ratq1}{1.22}
\setval{tier/tzvp/hard/ratq3}{1.30}
\setval{tier/tzvp/hard/rescue}{1}
\setval{tier/tzvp/hard/risfail}{0}
\setval{tier/tzvp/hard/rtimeout}{0}
\setval{tier/tzvp/hard/wchg}{$-21.8$}
\setval{tier/tzvp/hard/wd}{1009}
\setval{tier/tzvp/hard/wdh}{0.3}
\setval{tier/tzvp/hard/wratmax}{1.33}
\setval{tier/tzvp/hard/wratmin}{1.21}
\setval{tier/tzvp/hard/wred}{21.8}
\setval{tier/tzvp/hard/wredword}{reduced by 21.8\%}
\setval{tier/tzvp/hard/wv}{789}
\setval{tier/tzvp/hard/wvh}{0.2}
\setval{tier/tzvp/open/atoms}{101--234}
\setval{tier/tzvp/open/bothfail}{4}
\setval{tier/tzvp/open/diffstate}{2}
\setval{tier/tzvp/open/done}{19}
\setval{tier/tzvp/open/dtimeout}{0}
\setval{tier/tzvp/open/faster}{12}
\setval{tier/tzvp/open/fchg}{$-44.7$}
\setval{tier/tzvp/open/fd}{674}
\setval{tier/tzvp/open/fratio}{1.88}
\setval{tier/tzvp/open/fratmax}{2.59}
\setval{tier/tzvp/open/fratmin}{1.25}
\setval{tier/tzvp/open/fred}{44.7}
\setval{tier/tzvp/open/fv}{373}
\setval{tier/tzvp/open/pairs}{12}
\setval{tier/tzvp/open/pending}{0}
\setval{tier/tzvp/open/planned}{19}
\setval{tier/tzvp/open/ratio}{1.55}
\setval{tier/tzvp/open/ratq1}{1.37}
\setval{tier/tzvp/open/ratq3}{1.83}
\setval{tier/tzvp/open/rescue}{1}
\setval{tier/tzvp/open/risfail}{0}
\setval{tier/tzvp/open/rtimeout}{0}
\setval{tier/tzvp/open/wchg}{$-29.5$}
\setval{tier/tzvp/open/wd}{88724}
\setval{tier/tzvp/open/wdh}{24.6}
\setval{tier/tzvp/open/wratmax}{2.14}
\setval{tier/tzvp/open/wratmin}{1.12}
\setval{tier/tzvp/open/wred}{29.5}
\setval{tier/tzvp/open/wredword}{reduced by 29.5\%}
\setval{tier/tzvp/open/wv}{62512}
\setval{tier/tzvp/open/wvh}{17.4}
\setval{tier/tzvp/small/atoms}{10--92}
\setval{tier/tzvp/small/bothfail}{0}
\setval{tier/tzvp/small/diffstate}{0}
\setval{tier/tzvp/small/done}{18}
\setval{tier/tzvp/small/dtimeout}{0}
\setval{tier/tzvp/small/faster}{14}
\setval{tier/tzvp/small/fchg}{$-24.6$}
\setval{tier/tzvp/small/fd}{350}
\setval{tier/tzvp/small/fratio}{1.26}
\setval{tier/tzvp/small/fratmax}{1.72}
\setval{tier/tzvp/small/fratmin}{1.00}
\setval{tier/tzvp/small/fred}{24.6}
\setval{tier/tzvp/small/fv}{264}
\setval{tier/tzvp/small/pairs}{18}
\setval{tier/tzvp/small/pending}{0}
\setval{tier/tzvp/small/planned}{18}
\setval{tier/tzvp/small/ratio}{1.09}
\setval{tier/tzvp/small/ratq1}{1.02}
\setval{tier/tzvp/small/ratq3}{1.20}
\setval{tier/tzvp/small/rescue}{0}
\setval{tier/tzvp/small/risfail}{0}
\setval{tier/tzvp/small/rtimeout}{0}
\setval{tier/tzvp/small/wchg}{$-20.5$}
\setval{tier/tzvp/small/wd}{3969}
\setval{tier/tzvp/small/wdh}{1.1}
\setval{tier/tzvp/small/wratmax}{1.60}
\setval{tier/tzvp/small/wratmin}{0.76}
\setval{tier/tzvp/small/wred}{20.5}
\setval{tier/tzvp/small/wredword}{reduced by 20.5\%}
\setval{tier/tzvp/small/wv}{3156}
\setval{tier/tzvp/small/wvh}{0.9}
\setval{tier/tzvpd/all/atoms}{10--170}
\setval{tier/tzvpd/all/bothfail}{0}
\setval{tier/tzvpd/all/diffstate}{0}
\setval{tier/tzvpd/all/done}{27}
\setval{tier/tzvpd/all/dtimeout}{0}
\setval{tier/tzvpd/all/faster}{21}
\setval{tier/tzvpd/all/fd}{758}
\setval{tier/tzvpd/all/fratio}{1.36}
\setval{tier/tzvpd/all/fratmax}{11.65}
\setval{tier/tzvpd/all/fratmin}{1.00}
\setval{tier/tzvpd/all/fred}{53.0}
\setval{tier/tzvpd/all/fv}{356}
\setval{tier/tzvpd/all/pairs}{25}
\setval{tier/tzvpd/all/pending}{0}
\setval{tier/tzvpd/all/planned}{27}
\setval{tier/tzvpd/all/ratio}{1.21}
\setval{tier/tzvpd/all/ratq1}{1.05}
\setval{tier/tzvpd/all/ratq3}{1.49}
\setval{tier/tzvpd/all/rescue}{2}
\setval{tier/tzvpd/all/risfail}{0}
\setval{tier/tzvpd/all/rtimeout}{0}
\setval{tier/tzvpd/all/wratmax}{8.01}
\setval{tier/tzvpd/all/wratmin}{0.53}
\setval{tier/tzvpd/all/wred}{68.6}
\setval{tier/tzvpd/closed/atoms}{100--170}
\setval{tier/tzvpd/closed/bothfail}{0}
\setval{tier/tzvpd/closed/diffstate}{0}
\setval{tier/tzvpd/closed/done}{7}
\setval{tier/tzvpd/closed/dtimeout}{0}
\setval{tier/tzvpd/closed/faster}{6}
\setval{tier/tzvpd/closed/fchg}{$-75.3$}
\setval{tier/tzvpd/closed/fd}{352}
\setval{tier/tzvpd/closed/fratio}{2.00}
\setval{tier/tzvpd/closed/fratmax}{11.65}
\setval{tier/tzvpd/closed/fratmin}{1.09}
\setval{tier/tzvpd/closed/fred}{75.3}
\setval{tier/tzvpd/closed/fv}{87}
\setval{tier/tzvpd/closed/pairs}{6}
\setval{tier/tzvpd/closed/pending}{0}
\setval{tier/tzvpd/closed/planned}{7}
\setval{tier/tzvpd/closed/ratio}{1.65}
\setval{tier/tzvpd/closed/ratq1}{1.22}
\setval{tier/tzvpd/closed/ratq3}{2.71}
\setval{tier/tzvpd/closed/rescue}{1}
\setval{tier/tzvpd/closed/risfail}{0}
\setval{tier/tzvpd/closed/rtimeout}{0}
\setval{tier/tzvpd/closed/wchg}{$-74.0$}
\setval{tier/tzvpd/closed/wd}{79874}
\setval{tier/tzvpd/closed/wdh}{22.2}
\setval{tier/tzvpd/closed/wratmax}{8.01}
\setval{tier/tzvpd/closed/wratmin}{1.03}
\setval{tier/tzvpd/closed/wred}{74.0}
\setval{tier/tzvpd/closed/wredword}{reduced by 74.0\%}
\setval{tier/tzvpd/closed/wv}{20796}
\setval{tier/tzvpd/closed/wvh}{5.8}
\setval{tier/tzvpd/hard/atoms}{25--25}
\setval{tier/tzvpd/hard/bothfail}{0}
\setval{tier/tzvpd/hard/diffstate}{0}
\setval{tier/tzvpd/hard/done}{1}
\setval{tier/tzvpd/hard/dtimeout}{0}
\setval{tier/tzvpd/hard/faster}{1}
\setval{tier/tzvpd/hard/fchg}{$-15.0$}
\setval{tier/tzvpd/hard/fd}{20}
\setval{tier/tzvpd/hard/fratio}{1.18}
\setval{tier/tzvpd/hard/fratmax}{1.18}
\setval{tier/tzvpd/hard/fratmin}{1.18}
\setval{tier/tzvpd/hard/fred}{15.0}
\setval{tier/tzvpd/hard/fv}{17}
\setval{tier/tzvpd/hard/pairs}{1}
\setval{tier/tzvpd/hard/pending}{0}
\setval{tier/tzvpd/hard/planned}{1}
\setval{tier/tzvpd/hard/ratio}{1.05}
\setval{tier/tzvpd/hard/ratq1}{1.05}
\setval{tier/tzvpd/hard/ratq3}{1.05}
\setval{tier/tzvpd/hard/rescue}{0}
\setval{tier/tzvpd/hard/risfail}{0}
\setval{tier/tzvpd/hard/rtimeout}{0}
\setval{tier/tzvpd/hard/wchg}{$-5.1$}
\setval{tier/tzvpd/hard/wd}{153}
\setval{tier/tzvpd/hard/wdh}{0.0}
\setval{tier/tzvpd/hard/wratmax}{1.05}
\setval{tier/tzvpd/hard/wratmin}{1.05}
\setval{tier/tzvpd/hard/wred}{5.1}
\setval{tier/tzvpd/hard/wredword}{reduced by 5.1\%}
\setval{tier/tzvpd/hard/wv}{146}
\setval{tier/tzvpd/hard/wvh}{0.0}
\setval{tier/tzvpd/open/atoms}{102--126}
\setval{tier/tzvpd/open/bothfail}{0}
\setval{tier/tzvpd/open/diffstate}{0}
\setval{tier/tzvpd/open/done}{3}
\setval{tier/tzvpd/open/dtimeout}{0}
\setval{tier/tzvpd/open/faster}{2}
\setval{tier/tzvpd/open/fchg}{$-52.1$}
\setval{tier/tzvpd/open/fd}{73}
\setval{tier/tzvpd/open/fratio}{2.09}
\setval{tier/tzvpd/open/fratmax}{2.12}
\setval{tier/tzvpd/open/fratmin}{2.06}
\setval{tier/tzvpd/open/fred}{52.1}
\setval{tier/tzvpd/open/fv}{35}
\setval{tier/tzvpd/open/pairs}{2}
\setval{tier/tzvpd/open/pending}{0}
\setval{tier/tzvpd/open/planned}{3}
\setval{tier/tzvpd/open/ratio}{1.93}
\setval{tier/tzvpd/open/ratq1}{1.91}
\setval{tier/tzvpd/open/ratq3}{1.95}
\setval{tier/tzvpd/open/rescue}{1}
\setval{tier/tzvpd/open/risfail}{0}
\setval{tier/tzvpd/open/rtimeout}{0}
\setval{tier/tzvpd/open/wchg}{$-48.5$}
\setval{tier/tzvpd/open/wd}{7746}
\setval{tier/tzvpd/open/wdh}{2.2}
\setval{tier/tzvpd/open/wratmax}{1.98}
\setval{tier/tzvpd/open/wratmin}{1.89}
\setval{tier/tzvpd/open/wred}{48.5}
\setval{tier/tzvpd/open/wredword}{reduced by 48.5\%}
\setval{tier/tzvpd/open/wv}{3989}
\setval{tier/tzvpd/open/wvh}{1.1}
\setval{tier/tzvpd/small/atoms}{10--92}
\setval{tier/tzvpd/small/bothfail}{0}
\setval{tier/tzvpd/small/diffstate}{0}
\setval{tier/tzvpd/small/done}{16}
\setval{tier/tzvpd/small/dtimeout}{0}
\setval{tier/tzvpd/small/faster}{12}
\setval{tier/tzvpd/small/fchg}{$-30.7$}
\setval{tier/tzvpd/small/fd}{313}
\setval{tier/tzvpd/small/fratio}{1.28}
\setval{tier/tzvpd/small/fratmax}{4.20}
\setval{tier/tzvpd/small/fratmin}{1.00}
\setval{tier/tzvpd/small/fred}{30.7}
\setval{tier/tzvpd/small/fv}{217}
\setval{tier/tzvpd/small/pairs}{16}
\setval{tier/tzvpd/small/pending}{0}
\setval{tier/tzvpd/small/planned}{16}
\setval{tier/tzvpd/small/ratio}{1.18}
\setval{tier/tzvpd/small/ratq1}{1.02}
\setval{tier/tzvpd/small/ratq3}{1.27}
\setval{tier/tzvpd/small/rescue}{0}
\setval{tier/tzvpd/small/risfail}{0}
\setval{tier/tzvpd/small/rtimeout}{0}
\setval{tier/tzvpd/small/wchg}{$-47.1$}
\setval{tier/tzvpd/small/wd}{12439}
\setval{tier/tzvpd/small/wdh}{3.5}
\setval{tier/tzvpd/small/wratmax}{3.52}
\setval{tier/tzvpd/small/wratmin}{0.53}
\setval{tier/tzvpd/small/wred}{47.1}
\setval{tier/tzvpd/small/wredword}{reduced by 47.1\%}
\setval{tier/tzvpd/small/wv}{6583}
\setval{tier/tzvpd/small/wvh}{1.8}
\setval{tier/tzvpdkt15/all/atoms}{10--170}
\setval{tier/tzvpdkt15/all/bothfail}{0}
\setval{tier/tzvpdkt15/all/diffstate}{0}
\setval{tier/tzvpdkt15/all/done}{27}
\setval{tier/tzvpdkt15/all/dtimeout}{0}
\setval{tier/tzvpdkt15/all/faster}{23}
\setval{tier/tzvpdkt15/all/fd}{758}
\setval{tier/tzvpdkt15/all/fratio}{1.36}
\setval{tier/tzvpdkt15/all/fratmax}{12.38}
\setval{tier/tzvpdkt15/all/fratmin}{1.00}
\setval{tier/tzvpdkt15/all/fred}{53.6}
\setval{tier/tzvpdkt15/all/fv}{352}
\setval{tier/tzvpdkt15/all/pairs}{25}
\setval{tier/tzvpdkt15/all/pending}{0}
\setval{tier/tzvpdkt15/all/planned}{27}
\setval{tier/tzvpdkt15/all/ratio}{1.23}
\setval{tier/tzvpdkt15/all/ratq1}{1.09}
\setval{tier/tzvpdkt15/all/ratq3}{1.46}
\setval{tier/tzvpdkt15/all/rescue}{2}
\setval{tier/tzvpdkt15/all/risfail}{0}
\setval{tier/tzvpdkt15/all/rtimeout}{0}
\setval{tier/tzvpdkt15/all/wratmax}{8.39}
\setval{tier/tzvpdkt15/all/wratmin}{0.85}
\setval{tier/tzvpdkt15/all/wred}{69.2}
\setval{tier/tzvpdkt15/closed/atoms}{100--170}
\setval{tier/tzvpdkt15/closed/bothfail}{0}
\setval{tier/tzvpdkt15/closed/diffstate}{0}
\setval{tier/tzvpdkt15/closed/done}{7}
\setval{tier/tzvpdkt15/closed/dtimeout}{0}
\setval{tier/tzvpdkt15/closed/faster}{6}
\setval{tier/tzvpdkt15/closed/fchg}{$-75.9$}
\setval{tier/tzvpdkt15/closed/fd}{352}
\setval{tier/tzvpdkt15/closed/fratio}{2.00}
\setval{tier/tzvpdkt15/closed/fratmax}{12.38}
\setval{tier/tzvpdkt15/closed/fratmin}{1.09}
\setval{tier/tzvpdkt15/closed/fred}{75.9}
\setval{tier/tzvpdkt15/closed/fv}{85}
\setval{tier/tzvpdkt15/closed/pairs}{6}
\setval{tier/tzvpdkt15/closed/pending}{0}
\setval{tier/tzvpdkt15/closed/planned}{7}
\setval{tier/tzvpdkt15/closed/ratio}{1.65}
\setval{tier/tzvpdkt15/closed/ratq1}{1.22}
\setval{tier/tzvpdkt15/closed/ratq3}{2.81}
\setval{tier/tzvpdkt15/closed/rescue}{1}
\setval{tier/tzvpdkt15/closed/risfail}{0}
\setval{tier/tzvpdkt15/closed/rtimeout}{0}
\setval{tier/tzvpdkt15/closed/wchg}{$-74.6$}
\setval{tier/tzvpdkt15/closed/wd}{79874}
\setval{tier/tzvpdkt15/closed/wdh}{22.2}
\setval{tier/tzvpdkt15/closed/wratmax}{8.39}
\setval{tier/tzvpdkt15/closed/wratmin}{1.05}
\setval{tier/tzvpdkt15/closed/wred}{74.6}
\setval{tier/tzvpdkt15/closed/wredword}{reduced by 74.6\%}
\setval{tier/tzvpdkt15/closed/wv}{20286}
\setval{tier/tzvpdkt15/closed/wvh}{5.6}
\setval{tier/tzvpdkt15/hard/atoms}{25--25}
\setval{tier/tzvpdkt15/hard/bothfail}{0}
\setval{tier/tzvpdkt15/hard/diffstate}{0}
\setval{tier/tzvpdkt15/hard/done}{1}
\setval{tier/tzvpdkt15/hard/dtimeout}{0}
\setval{tier/tzvpdkt15/hard/faster}{1}
\setval{tier/tzvpdkt15/hard/fchg}{$-15.0$}
\setval{tier/tzvpdkt15/hard/fd}{20}
\setval{tier/tzvpdkt15/hard/fratio}{1.18}
\setval{tier/tzvpdkt15/hard/fratmax}{1.18}
\setval{tier/tzvpdkt15/hard/fratmin}{1.18}
\setval{tier/tzvpdkt15/hard/fred}{15.0}
\setval{tier/tzvpdkt15/hard/fv}{17}
\setval{tier/tzvpdkt15/hard/pairs}{1}
\setval{tier/tzvpdkt15/hard/pending}{0}
\setval{tier/tzvpdkt15/hard/planned}{1}
\setval{tier/tzvpdkt15/hard/ratio}{1.09}
\setval{tier/tzvpdkt15/hard/ratq1}{1.09}
\setval{tier/tzvpdkt15/hard/ratq3}{1.09}
\setval{tier/tzvpdkt15/hard/rescue}{0}
\setval{tier/tzvpdkt15/hard/risfail}{0}
\setval{tier/tzvpdkt15/hard/rtimeout}{0}
\setval{tier/tzvpdkt15/hard/wchg}{$-8.3$}
\setval{tier/tzvpdkt15/hard/wd}{153}
\setval{tier/tzvpdkt15/hard/wdh}{0.0}
\setval{tier/tzvpdkt15/hard/wratmax}{1.09}
\setval{tier/tzvpdkt15/hard/wratmin}{1.09}
\setval{tier/tzvpdkt15/hard/wred}{8.3}
\setval{tier/tzvpdkt15/hard/wredword}{reduced by 8.3\%}
\setval{tier/tzvpdkt15/hard/wv}{141}
\setval{tier/tzvpdkt15/hard/wvh}{0.0}
\setval{tier/tzvpdkt15/open/atoms}{102--126}
\setval{tier/tzvpdkt15/open/bothfail}{0}
\setval{tier/tzvpdkt15/open/diffstate}{0}
\setval{tier/tzvpdkt15/open/done}{3}
\setval{tier/tzvpdkt15/open/dtimeout}{0}
\setval{tier/tzvpdkt15/open/faster}{2}
\setval{tier/tzvpdkt15/open/fchg}{$-52.1$}
\setval{tier/tzvpdkt15/open/fd}{73}
\setval{tier/tzvpdkt15/open/fratio}{2.09}
\setval{tier/tzvpdkt15/open/fratmax}{2.12}
\setval{tier/tzvpdkt15/open/fratmin}{2.06}
\setval{tier/tzvpdkt15/open/fred}{52.1}
\setval{tier/tzvpdkt15/open/fv}{35}
\setval{tier/tzvpdkt15/open/pairs}{2}
\setval{tier/tzvpdkt15/open/pending}{0}
\setval{tier/tzvpdkt15/open/planned}{3}
\setval{tier/tzvpdkt15/open/ratio}{1.92}
\setval{tier/tzvpdkt15/open/ratq1}{1.90}
\setval{tier/tzvpdkt15/open/ratq3}{1.94}
\setval{tier/tzvpdkt15/open/rescue}{1}
\setval{tier/tzvpdkt15/open/risfail}{0}
\setval{tier/tzvpdkt15/open/rtimeout}{0}
\setval{tier/tzvpdkt15/open/wchg}{$-48.3$}
\setval{tier/tzvpdkt15/open/wd}{7746}
\setval{tier/tzvpdkt15/open/wdh}{2.2}
\setval{tier/tzvpdkt15/open/wratmax}{1.97}
\setval{tier/tzvpdkt15/open/wratmin}{1.88}
\setval{tier/tzvpdkt15/open/wred}{48.3}
\setval{tier/tzvpdkt15/open/wredword}{reduced by 48.3\%}
\setval{tier/tzvpdkt15/open/wv}{4006}
\setval{tier/tzvpdkt15/open/wvh}{1.1}
\setval{tier/tzvpdkt15/small/atoms}{10--92}
\setval{tier/tzvpdkt15/small/bothfail}{0}
\setval{tier/tzvpdkt15/small/diffstate}{0}
\setval{tier/tzvpdkt15/small/done}{16}
\setval{tier/tzvpdkt15/small/dtimeout}{0}
\setval{tier/tzvpdkt15/small/faster}{14}
\setval{tier/tzvpdkt15/small/fchg}{$-31.3$}
\setval{tier/tzvpdkt15/small/fd}{313}
\setval{tier/tzvpdkt15/small/fratio}{1.27}
\setval{tier/tzvpdkt15/small/fratmax}{4.20}
\setval{tier/tzvpdkt15/small/fratmin}{1.00}
\setval{tier/tzvpdkt15/small/fred}{31.3}
\setval{tier/tzvpdkt15/small/fv}{215}
\setval{tier/tzvpdkt15/small/pairs}{16}
\setval{tier/tzvpdkt15/small/pending}{0}
\setval{tier/tzvpdkt15/small/planned}{16}
\setval{tier/tzvpdkt15/small/ratio}{1.20}
\setval{tier/tzvpdkt15/small/ratq1}{1.06}
\setval{tier/tzvpdkt15/small/ratq3}{1.33}
\setval{tier/tzvpdkt15/small/rescue}{0}
\setval{tier/tzvpdkt15/small/risfail}{0}
\setval{tier/tzvpdkt15/small/rtimeout}{0}
\setval{tier/tzvpdkt15/small/wchg}{$-47.9$}
\setval{tier/tzvpdkt15/small/wd}{12439}
\setval{tier/tzvpdkt15/small/wdh}{3.5}
\setval{tier/tzvpdkt15/small/wratmax}{3.53}
\setval{tier/tzvpdkt15/small/wratmin}{0.85}
\setval{tier/tzvpdkt15/small/wred}{47.9}
\setval{tier/tzvpdkt15/small/wredword}{reduced by 47.9\%}
\setval{tier/tzvpdkt15/small/wv}{6477}
\setval{tier/tzvpdkt15/small/wvh}{1.8}
\setval{tier/tzvpdkt8/all/atoms}{10--170}
\setval{tier/tzvpdkt8/all/bothfail}{0}
\setval{tier/tzvpdkt8/all/diffstate}{0}
\setval{tier/tzvpdkt8/all/done}{26}
\setval{tier/tzvpdkt8/all/dtimeout}{0}
\setval{tier/tzvpdkt8/all/faster}{21}
\setval{tier/tzvpdkt8/all/fd}{727}
\setval{tier/tzvpdkt8/all/fratio}{1.38}
\setval{tier/tzvpdkt8/all/fratmax}{12.38}
\setval{tier/tzvpdkt8/all/fratmin}{1.09}
\setval{tier/tzvpdkt8/all/fred}{54.7}
\setval{tier/tzvpdkt8/all/fv}{329}
\setval{tier/tzvpdkt8/all/pairs}{23}
\setval{tier/tzvpdkt8/all/pending}{1}
\setval{tier/tzvpdkt8/all/planned}{27}
\setval{tier/tzvpdkt8/all/ratio}{1.29}
\setval{tier/tzvpdkt8/all/ratq1}{1.10}
\setval{tier/tzvpdkt8/all/ratq3}{1.62}
\setval{tier/tzvpdkt8/all/rescue}{2}
\setval{tier/tzvpdkt8/all/risfail}{1}
\setval{tier/tzvpdkt8/all/rtimeout}{0}
\setval{tier/tzvpdkt8/all/wratmax}{8.40}
\setval{tier/tzvpdkt8/all/wratmin}{0.98}
\setval{tier/tzvpdkt8/all/wred}{71.6}
\setval{tier/tzvpdkt8/closed/atoms}{100--170}
\setval{tier/tzvpdkt8/closed/bothfail}{0}
\setval{tier/tzvpdkt8/closed/diffstate}{0}
\setval{tier/tzvpdkt8/closed/done}{6}
\setval{tier/tzvpdkt8/closed/dtimeout}{0}
\setval{tier/tzvpdkt8/closed/faster}{4}
\setval{tier/tzvpdkt8/closed/fchg}{$-81.6$}
\setval{tier/tzvpdkt8/closed/fd}{321}
\setval{tier/tzvpdkt8/closed/fratio}{3.42}
\setval{tier/tzvpdkt8/closed/fratmax}{12.38}
\setval{tier/tzvpdkt8/closed/fratmin}{1.46}
\setval{tier/tzvpdkt8/closed/fred}{81.6}
\setval{tier/tzvpdkt8/closed/fv}{59}
\setval{tier/tzvpdkt8/closed/pairs}{4}
\setval{tier/tzvpdkt8/closed/pending}{1}
\setval{tier/tzvpdkt8/closed/planned}{7}
\setval{tier/tzvpdkt8/closed/ratio}{2.57}
\setval{tier/tzvpdkt8/closed/ratq1}{1.88}
\setval{tier/tzvpdkt8/closed/ratq3}{4.39}
\setval{tier/tzvpdkt8/closed/rescue}{1}
\setval{tier/tzvpdkt8/closed/risfail}{1}
\setval{tier/tzvpdkt8/closed/rtimeout}{0}
\setval{tier/tzvpdkt8/closed/wchg}{$-78.3$}
\setval{tier/tzvpdkt8/closed/wd}{75183}
\setval{tier/tzvpdkt8/closed/wdh}{20.9}
\setval{tier/tzvpdkt8/closed/wratmax}{8.40}
\setval{tier/tzvpdkt8/closed/wratmin}{1.29}
\setval{tier/tzvpdkt8/closed/wred}{78.3}
\setval{tier/tzvpdkt8/closed/wredword}{reduced by 78.3\%}
\setval{tier/tzvpdkt8/closed/wv}{16287}
\setval{tier/tzvpdkt8/closed/wvh}{4.5}
\setval{tier/tzvpdkt8/hard/atoms}{25--25}
\setval{tier/tzvpdkt8/hard/bothfail}{0}
\setval{tier/tzvpdkt8/hard/diffstate}{0}
\setval{tier/tzvpdkt8/hard/done}{1}
\setval{tier/tzvpdkt8/hard/dtimeout}{0}
\setval{tier/tzvpdkt8/hard/faster}{1}
\setval{tier/tzvpdkt8/hard/fchg}{$-15.0$}
\setval{tier/tzvpdkt8/hard/fd}{20}
\setval{tier/tzvpdkt8/hard/fratio}{1.18}
\setval{tier/tzvpdkt8/hard/fratmax}{1.18}
\setval{tier/tzvpdkt8/hard/fratmin}{1.18}
\setval{tier/tzvpdkt8/hard/fred}{15.0}
\setval{tier/tzvpdkt8/hard/fv}{17}
\setval{tier/tzvpdkt8/hard/pairs}{1}
\setval{tier/tzvpdkt8/hard/pending}{0}
\setval{tier/tzvpdkt8/hard/planned}{1}
\setval{tier/tzvpdkt8/hard/ratio}{1.10}
\setval{tier/tzvpdkt8/hard/ratq1}{1.10}
\setval{tier/tzvpdkt8/hard/ratq3}{1.10}
\setval{tier/tzvpdkt8/hard/rescue}{0}
\setval{tier/tzvpdkt8/hard/risfail}{0}
\setval{tier/tzvpdkt8/hard/rtimeout}{0}
\setval{tier/tzvpdkt8/hard/wchg}{$-9.1$}
\setval{tier/tzvpdkt8/hard/wd}{153}
\setval{tier/tzvpdkt8/hard/wdh}{0.0}
\setval{tier/tzvpdkt8/hard/wratmax}{1.10}
\setval{tier/tzvpdkt8/hard/wratmin}{1.10}
\setval{tier/tzvpdkt8/hard/wred}{9.1}
\setval{tier/tzvpdkt8/hard/wredword}{reduced by 9.1\%}
\setval{tier/tzvpdkt8/hard/wv}{140}
\setval{tier/tzvpdkt8/hard/wvh}{0.0}
\setval{tier/tzvpdkt8/open/atoms}{102--126}
\setval{tier/tzvpdkt8/open/bothfail}{0}
\setval{tier/tzvpdkt8/open/diffstate}{0}
\setval{tier/tzvpdkt8/open/done}{3}
\setval{tier/tzvpdkt8/open/dtimeout}{0}
\setval{tier/tzvpdkt8/open/faster}{2}
\setval{tier/tzvpdkt8/open/fchg}{$-49.3$}
\setval{tier/tzvpdkt8/open/fd}{73}
\setval{tier/tzvpdkt8/open/fratio}{1.97}
\setval{tier/tzvpdkt8/open/fratmax}{2.00}
\setval{tier/tzvpdkt8/open/fratmin}{1.95}
\setval{tier/tzvpdkt8/open/fred}{49.3}
\setval{tier/tzvpdkt8/open/fv}{37}
\setval{tier/tzvpdkt8/open/pairs}{2}
\setval{tier/tzvpdkt8/open/pending}{0}
\setval{tier/tzvpdkt8/open/planned}{3}
\setval{tier/tzvpdkt8/open/ratio}{1.84}
\setval{tier/tzvpdkt8/open/ratq1}{1.82}
\setval{tier/tzvpdkt8/open/ratq3}{1.86}
\setval{tier/tzvpdkt8/open/rescue}{1}
\setval{tier/tzvpdkt8/open/risfail}{0}
\setval{tier/tzvpdkt8/open/rtimeout}{0}
\setval{tier/tzvpdkt8/open/wchg}{$-45.9$}
\setval{tier/tzvpdkt8/open/wd}{7746}
\setval{tier/tzvpdkt8/open/wdh}{2.2}
\setval{tier/tzvpdkt8/open/wratmax}{1.88}
\setval{tier/tzvpdkt8/open/wratmin}{1.79}
\setval{tier/tzvpdkt8/open/wred}{45.9}
\setval{tier/tzvpdkt8/open/wredword}{reduced by 45.9\%}
\setval{tier/tzvpdkt8/open/wv}{4194}
\setval{tier/tzvpdkt8/open/wvh}{1.2}
\setval{tier/tzvpdkt8/small/atoms}{10--92}
\setval{tier/tzvpdkt8/small/bothfail}{0}
\setval{tier/tzvpdkt8/small/diffstate}{0}
\setval{tier/tzvpdkt8/small/done}{16}
\setval{tier/tzvpdkt8/small/dtimeout}{0}
\setval{tier/tzvpdkt8/small/faster}{14}
\setval{tier/tzvpdkt8/small/fchg}{$-31.0$}
\setval{tier/tzvpdkt8/small/fd}{313}
\setval{tier/tzvpdkt8/small/fratio}{1.27}
\setval{tier/tzvpdkt8/small/fratmax}{4.20}
\setval{tier/tzvpdkt8/small/fratmin}{1.09}
\setval{tier/tzvpdkt8/small/fred}{31.0}
\setval{tier/tzvpdkt8/small/fv}{216}
\setval{tier/tzvpdkt8/small/pairs}{16}
\setval{tier/tzvpdkt8/small/pending}{0}
\setval{tier/tzvpdkt8/small/planned}{16}
\setval{tier/tzvpdkt8/small/ratio}{1.20}
\setval{tier/tzvpdkt8/small/ratq1}{1.07}
\setval{tier/tzvpdkt8/small/ratq3}{1.32}
\setval{tier/tzvpdkt8/small/rescue}{0}
\setval{tier/tzvpdkt8/small/risfail}{0}
\setval{tier/tzvpdkt8/small/rtimeout}{0}
\setval{tier/tzvpdkt8/small/wchg}{$-47.8$}
\setval{tier/tzvpdkt8/small/wd}{12439}
\setval{tier/tzvpdkt8/small/wdh}{3.5}
\setval{tier/tzvpdkt8/small/wratmax}{3.54}
\setval{tier/tzvpdkt8/small/wratmin}{0.98}
\setval{tier/tzvpdkt8/small/wred}{47.8}
\setval{tier/tzvpdkt8/small/wredword}{reduced by 47.8\%}
\setval{tier/tzvpdkt8/small/wv}{6489}
\setval{tier/tzvpdkt8/small/wvh}{1.8}
\setval{traj/ediff}{$2.1\times10^{-11}$}
\setval{traj/natoms}{170}
\setval{traj/ndiis}{19}
\setval{traj/nris}{14}
\setval{tzvp/atommax}{234}
\setval{tzvp/atommin}{10}
\setval{tzvp/audit/dE}{$7.3\times10^{-10}$}
\setval{tzvp/audit/dS2}{$5.2\times10^{-6}$}
\setval{tzvp/audit/dloc}{$2.6\times10^{-5}$}
\setval{tzvp/droppedecp}{6}
\setval{tzvp/extra}{0}
\setval{tzvp/jfly}{0}
\setval{tzvp/jstored}{56}
\setval{tzvp/limit}{6}
\setval{tzvp/limitrr}{12}
\setval{tzvp/nalso}{2}
\setval{tzvp/naomax}{4304}
\setval{tzvp/naomin}{160}
\setval{tzvp/ndropped}{6}
\setval{tzvp/necp}{0}
\setval{tzvp/ngeom}{53}
\setval{tzvp/nilim}{5}
\setval{tzvp/nrerun}{10}
\setval{tzvp/nrks}{25}
\setval{tzvp/nstates}{56}
\setval{tzvp/nuks}{31}
\setval{tzvpd/budget}{400}
\setval{tzvpd/kt8err}{1}
\setval{tzvpd/kt8missing}{1}
\setval{tzvpd/limit}{1}
\setval{tzvpd/nstates}{27}

%% file: generated/revision_values.tex
\setval{rev/diis/adN}{346}
\setval{rev/diis/adT}{3.55}
\setval{rev/diis/fe2gap}{3.0}
\setval{rev/diis/lsN}{335}
\setval{rev/diis/lsT}{8.63}
\setval{rev/diis/nadiis}{5}
\setval{rev/diis/nfail}{9}
\setval{rev/diis/nls}{6}
\setval{rev/diis/pclg}{2.8e-04}
\setval{rev/diis/rescrisN1}{155}
\setval{rev/diis/rescrisN2}{138}
\setval{rev/diis/rescue}{2}
\setval{rev/exact/dnhi}{+5.6}
\setval{rev/exact/dnlo}{-25.0}
\setval{rev/exact/dnup}{5.6}
\setval{rev/exact/dwhi}{+246.7}
\setval{rev/exact/dwlo}{+29.7}
\setval{rev/exact/fe2N}{401}
\setval{rev/exact/fe2g}{3.5}
\setval{rev/exact/fe2risN}{155}
\setval{rev/exact/fe2t}{20.0}
\setval{rev/exact/mvp}{4}
\setval{rev/exact/mvpFhi}{2.1}
\setval{rev/exact/mvpFlo}{0.9}
\setval{rev/exact/n}{12}
\setval{rev/exact/ok}{11}
\setval{rev/exact/rhi}{8.3}
\setval{rev/exact/risrhi}{0.27}
\setval{rev/exact/risrlo}{0.03}
\setval{rev/exact/rlo}{3.7}
\setval{rev/func/HF/bmed}{1.46}
\setval{rev/func/HF/diff}{1}
\setval{rev/func/HF/faster}{21}
\setval{rev/func/HF/pairs}{25}
\setval{rev/func/HF/rescue}{9}
\setval{rev/func/HF/rmed}{0.07}
\setval{rev/func/HF/wmed}{1.25}
\setval{rev/func/PBE/bmed}{1.50}
\setval{rev/func/PBE/diff}{0}
\setval{rev/func/PBE/faster}{23}
\setval{rev/func/PBE/pairs}{27}
\setval{rev/func/PBE/rescue}{6}
\setval{rev/func/PBE/rmed}{0.22}
\setval{rev/func/PBE/wmed}{1.20}
\setval{rev/func/all/bmax}{3.14}
\setval{rev/func/all/bmed}{1.50}
\setval{rev/func/all/bmin}{1.00}
\setval{rev/func/all/faster}{71}
\setval{rev/func/all/wmax}{2.55}
\setval{rev/func/all/wmed}{1.26}
\setval{rev/func/all/wmin}{0.77}
\setval{rev/func/nboth}{2}
\setval{rev/func/nbothxc}{PBE}
\setval{rev/func/ndiff}{5}
\setval{rev/func/ndionly}{0}
\setval{rev/func/nrks}{17}
\setval{rev/func/nsolves}{210}
\setval{rev/func/nstates}{35}
\setval{rev/func/nuks}{18}
\setval{rev/func/pairs}{80}
\setval{rev/func/rescue}{18}
\setval{rev/func/wB97X/bmed}{1.55}
\setval{rev/func/wB97X/diff}{4}
\setval{rev/func/wB97X/faster}{27}
\setval{rev/func/wB97X/pairs}{28}
\setval{rev/func/wB97X/rescue}{3}
\setval{rev/func/wB97X/rmed}{0.04}
\setval{rev/func/wB97X/wmed}{1.31}
\setval{rev/rep/focksame}{identical}
\setval{rev/rep/lc5/mean}{0.855}
\setval{rev/rep/lc5/spread}{0.0}
\setval{rev/rep/n}{4}
\setval{rev/rep/rathi}{0.856}
\setval{rev/rep/ratlo}{0.746}
\setval{rev/rep/rost61/mean}{0.783}
\setval{rev/rep/rost61/spread}{1.1}
\setval{rev/rep/runs}{3}
\setval{rev/rep/s05/mean}{0.818}
\setval{rev/rep/s05/spread}{0.2}
\setval{rev/rep/s10/mean}{0.748}
\setval{rev/rep/s10/spread}{0.3}
\setval{rev/rep/spread}{1.1}
\setval{rev/rep/wspread}{10.9}
\setval{rev/sweep/acenebaseN}{17}
\setval{rev/sweep/acenehi}{19}
\setval{rev/sweep/acenelo}{17}
\setval{rev/sweep/acenethi}{0.16}
\setval{rev/sweep/acenetlo}{0.14}
\setval{rev/sweep/dEmax}{$3.1\times10^{-10}$}
\setval{rev/sweep/dnmax}{122}
\setval{rev/sweep/fe4/kry8t}{1054}
\setval{rev/sweep/fe4/prebuildhi}{20}
\setval{rev/sweep/fe4/prebuildlo}{11.0}
\setval{rev/sweep/fe4/prebuildnext}{17.5}
\setval{rev/sweep/fe4baseN}{102}
\setval{rev/sweep/fe4hi}{117}
\setval{rev/sweep/fe4lo}{96}
\setval{rev/sweep/fe4thi}{0.61}
\setval{rev/sweep/fe4tlo}{0.29}
\setval{rev/sweep/feofebaseN}{59}
\setval{rev/sweep/feofehi}{63}
\setval{rev/sweep/feofelo}{58}
\setval{rev/sweep/feofethi}{3.54}
\setval{rev/sweep/feofetlo}{3.41}
\setval{rev/sweep/mnbaseN}{72}
\setval{rev/sweep/mncap}{67}
\setval{rev/sweep/mnhi}{189}
\setval{rev/sweep/mnkry2}{152}
\setval{rev/sweep/mnkry8}{68}
\setval{rev/sweep/mnlo}{67}
\setval{rev/sweep/mnm20}{189}
\setval{rev/sweep/mnratio}{2.8}
\setval{rev/sweep/mnthi}{14.41}
\setval{rev/sweep/mntlo}{4.82}
\setval{rev/sweep/n}{7}
\setval{rev/sweep/nsame}{4}

%% file: generated/flags.tex
\newif\iftzvpcomplete\tzvpcompletetrue
\newif\ifcellpair\cellpairtrue
\newif\ifmnlocal\mnlocaltrue
\newif\ifuhsixpair\uhsixpairtrue
\newif\ifecpcomplete\ecpcompletetrue
\newif\iftrajfig\trajfigtrue

%% file: generated/tier_macros.tex
\newcommand{\tnStates}{62}

\newcommand{\tOneFaster}{11}

\newcommand{\tOneRatio}{0.97}

\newcommand{\tTwoFockRatio}{1.44}
\newcommand{\tTwoFaster}{12}

\newcommand{\tTwoRatio}{1.13}

\newcommand{\tTwoDiagBRatio}{0.86}

\newcommand{\tThreeFaster}{13}

\newcommand{\tThreeRatio}{1.49}

\newcommand{\tFourRatio}{0.88}

\newcommand{\tnAtomMin}{10}
\newcommand{\tnAtomMax}{234}

%% file: generated/lb_states_cmp.tex
\multirow{18}{=}{\shortstack{L1\\(10--92)}} & G2RC 88 & 10 & 0 & 0 & 86 & 160 & 202 & 408 & GMTKN55\cite{gmtkn2017} \\
 & RSE43 e42 & 10 & 0 & 0 & 95 & 185 & 236 & 435 & GMTKN55\cite{gmtkn2017} \\
 & RSE43 p19 & 11 & 0 & 1 & 91 & 166 & 211 & 438 & GMTKN55\cite{gmtkn2017} \\
 & ROST61 M30 & 13 & $+1$ & 1 & 190 & 326 & -- & -- & ROST61\cite{rost2021} \\
 & RSE43 p45 & 16 & 0 & 1 & 125 & 221 & 284 & 615 & GMTKN55\cite{gmtkn2017} \\
 & C$_{20}$ bowl & 20 & 0 & 0 & 280 & 620 & 740 & 1140 & GMTKN55\cite{gmtkn2017} \\
 & AMINO20x4 ala-xab & 22 & 0 & 0 & 200 & 382 & -- & -- & GMTKN55\cite{gmtkn2017} \\
 & AMINO20x4 asp-xau & 25 & 0 & 0 & 242 & 475 & 601 & 1101 & GMTKN55\cite{gmtkn2017} \\
 & IDISP pc22 & 32 & 0 & 0 & 304 & 592 & 736 & 1392 & GMTKN55\cite{gmtkn2017} \\
 & ISOL24 i5p & 32 & 0 & 0 & 304 & 592 & -- & -- & GMTKN55\cite{gmtkn2017} \\
 & ROST61 M49 & 34 & $+2$ & 1 & 331 & 618 & 771 & -- & ROST61\cite{rost2021} \\
 & DC13 omcb & 36 & 0 & 0 & 288 & 516 & 660 & 1404 & GMTKN55\cite{gmtkn2017} \\
 & ROST61 M19 & 38 & $+1$ & 1 & 378 & 717 & -- & -- & ROST61\cite{rost2021} \\
 & ISOL24 i7p & 51 & 0 & 0 & 444 & 831 & 1050 & -- & GMTKN55\cite{gmtkn2017} \\
 & C$_{60}$ isomer & 60 & 0 & 0 & 840 & 1860 & 2220 & -- & GMTKN55\cite{gmtkn2017} \\
 & ISOL24 i1p & 72 & 0 & 0 & 630 & 1182 & 1500 & -- & GMTKN55\cite{gmtkn2017} \\
 & ROST61 M150 & 82 & $-1$ & 1 & 703 & 1242 & -- & -- & ROST61\cite{rost2021} \\
 & S30L-1 & 92 & 0 & 0 & 982 & 2002 & 2452 & -- & S30L\cite{s30l2015} \\
\midrule
\multirow{13}{=}{\shortstack{L2\\(100--205)}} & S30L-5 & 100 & 0 & 0 & 1121 & 2325 & 2853 & -- & S30L\cite{s30l2015} \\
 & L7 CBH dimer & 112 & 0 & 0 & 884 & 1572 & 2016 & -- & L7\cite{l72013} \\
 & S30L-29 & 121 & $-1$ & 0 & 1145 & 2226 & -- & -- & S30L\cite{s30l2015} \\
 & S12L-3a & 126 & 0 & 0 & 1341 & 2731 & 3403 & -- & S12L\cite{s12l2012} \\
 & S12L-host5 & 130 & 0 & 0 & 1262 & 2480 & 3086 & -- & S12L\cite{s12l2012} \\
 & S30L-11 & 140 & 0 & 0 & 1820 & 3900 & -- & -- & S30L\cite{s30l2015} \\
 & S30L-25 & 142 & $+4$ & 0 & 1448 & 2902 & 3574 & -- & S30L\cite{s30l2015} \\
 & S12L-5a & 144 & 0 & 0 & 1404 & 2764 & 3442 & -- & S12L\cite{s12l2012} \\
 & S12L-4a & 148 & 0 & 0 & 1820 & 3888 & -- & -- & S12L\cite{s12l2012} \\
 & S30L-12 & 150 & 0 & 0 & 1960 & 4210 & -- & -- & S30L\cite{s30l2015} \\
 & S30L-10 & 158 & 0 & 0 & 1960 & 4198 & -- & -- & S30L\cite{s30l2015} \\
 & B,N-doped PAH & 170 & 0 & 0 & 1723 & 3445 & 4246 & -- & This work \\
 & S30L-13 & 205 & 0 & 0 & 2069 & 4130 & -- & -- & S30L\cite{s30l2015} \\
\midrule
\multirow{19}{=}{\shortstack{L3\\(101--234)}} & L7 C3GC stack & 101 & $+1$ & 1 & 1162 & 2431 & -- & -- & L7\cite{l72013} \\
 & Acene-16 & 102 & 0 & 2 & 1104 & 2262 & 2766 & 4842 & This work \\
 & Triangulene-7 & 102 & 0 & 6 & 1212 & 2562 & 3102 & 5166 & This work \\
 & P-cluster P$^{\mathrm{N}}$ & 107 & $-4$ & 32 & 1272 & 2357 & -- & -- & \cite{li2019pcluster} \\
 & Fe(II) SCO complex & 113 & 0 & 4 & 1283 & 2629 & -- & -- & COD 1548878 \\
 & Fe(II) NHC complex & 124 & 0 & 4 & 1087 & 2008 & -- & -- & COD 4085941 \\
 & Triangulene-8 & 124 & 0 & 7 & 1493 & 3169 & -- & -- & This work \\
 & Acene-20 & 126 & 0 & 2 & 1368 & 2806 & 3430 & 5994 & This work \\
 & S30L-11 complex & 140 & $+1$ & 1 & 1820 & 3900 & -- & -- & S30L\cite{s30l2015} \\
 & S12L-4a complex, anion & 148 & $-1$ & 1 & 1820 & 3888 & -- & -- & S12L\cite{s12l2012} \\
 & S12L-4a complex, cation & 148 & $+1$ & 1 & 1820 & 3888 & -- & -- & S12L\cite{s12l2012} \\
 & Synthetic P-cluster & 163 & 0 & 34 & 1622 & 2867 & -- & -- & \cite{li2019pcluster} \\
 & Fe$_4$S$_4$Ni$_2$ cluster & 166 & 0 & 18 & 1620 & 2940 & -- & -- & COD 4116984 \\
 & Fe(III)$_8$ cluster & 168 & $+5$ & 40 & 1849 & 3545 & -- & -- & COD 4304278 \\
 & Mn$_{12}$ cluster & 174 & 0 & 56 & 1920 & 3562 & -- & -- & COD 1101151 \\
 & S12L-7a Fe complex & 177 & $+3$ & 1 & 1847 & 3701 & -- & -- & S12L\cite{s12l2012} \\
 & Fe--O--Fe porphyrin & 179 & 0 & 10 & 1784 & 3477 & -- & -- & COD 2004097 \\
 & Mixed-valent Co$_4$ & 190 & $-1$ & 3 & 2188 & 4248 & -- & -- & COD 1514468 \\
 & Mol.-muscle guest & 234 & $+1$ & 1 & 2214 & 4304 & -- & -- & LNCI16\cite{lnci2022} \\
\midrule
\multirow{6}{=}{\shortstack{L4\\(25--89)}} & ROST61 Cr complex M7 & 25 & $+1$ & 5 & 240 & 426 & 534 & -- & ROST61\cite{rost2021} \\
 & Fe$_4$S$_4$(SCH$_3$)$_4$ & 28 & $-2$ & 18 & 384 & 672 & -- & -- & \cite{lee2019fes} \\
 & Triangulene-3 & 34 & 0 & 2 & 368 & 754 & -- & -- & This work \\
 & ROST61 Cr complex M11 & 37 & $+1$ & 3 & 336 & 598 & -- & -- & ROST61\cite{rost2021} \\
 & Acene-8 & 54 & 0 & 2 & 576 & 1174 & -- & -- & This work \\
 & Fe(II) porphyrin & 89 & 0 & 4 & 957 & 1923 & -- & -- & COD 4107513 \\

%% file: generated/lb_states_ecp.tex
\multirow{30}{=}{\shortstack{LECP\\(20--225)}} & ROST61 M114 & 20 & 0 & 2 & 397 & ROST61\cite{rost2021} \\
 & ROST61 M40 & 20 & 0 & 1 & 454 & ROST61\cite{rost2021} \\
 & ROST61 M108 & 21 & 0 & 2 & 434 & ROST61\cite{rost2021} \\
 & ROST61 M42 & 21 & $-1$ & 1 & 491 & ROST61\cite{rost2021} \\
 & ROST61 M34 & 23 & 0 & 1 & 506 & ROST61\cite{rost2021} \\
 & ROST61 M36 & 23 & 0 & 1 & 484 & ROST61\cite{rost2021} \\
 & ROST61 M103 & 31 & 0 & 2 & 594 & ROST61\cite{rost2021} \\
 & ROST61 M71 & 32 & 0 & 1 & 588 & ROST61\cite{rost2021} \\
 & ROST61 M134 & 33 & 0 & 1 & 832 & ROST61\cite{rost2021} \\
 & ROST61 M113 & 34 & 0 & 1 & 588 & ROST61\cite{rost2021} \\
 & ROST61 M142 & 36 & 0 & 1 & 568 & ROST61\cite{rost2021} \\
 & ROST61 M131 & 38 & $+1$ & 1 & 780 & ROST61\cite{rost2021} \\
 & ROST61 M100 & 45 & $-1$ & 2 & 1147 & ROST61\cite{rost2021} \\
 & ROST61 M136 & 45 & 0 & 1 & 1054 & ROST61\cite{rost2021} \\
 & ROST61 M145 & 45 & 0 & 1 & 766 & ROST61\cite{rost2021} \\
 & ROST61 M84 & 47 & 0 & 1 & 984 & ROST61\cite{rost2021} \\
 & ROST61 M43 & 48 & 0 & 2 & 928 & ROST61\cite{rost2021} \\
 & ROST61 M109 & 52 & $+1$ & 1 & 876 & ROST61\cite{rost2021} \\
 & ROST61 M126 & 55 & 0 & 1 & 1026 & ROST61\cite{rost2021} \\
 & ROST61 M133 & 59 & 0 & 1 & 924 & ROST61\cite{rost2021} \\
 & ROST61 M141 & 61 & $+2$ & 1 & 1100 & ROST61\cite{rost2021} \\
 & ROST61 M60 & 61 & 0 & 1 & 1174 & ROST61\cite{rost2021} \\
 & ROST61 M147 & 67 & $-1$ & 1 & 1129 & ROST61\cite{rost2021} \\
 & S30L-15 & 69 & 0 & 0 & 1746 & S30L\cite{s30l2015} \\
 & S30L-16 & 74 & 0 & 0 & 1876 & S30L\cite{s30l2015} \\
 & ROST61 M116 & 76 & 0 & 2 & 1357 & ROST61\cite{rost2021} \\
 & ROST61 M127 & 77 & 0 & 1 & 1257 & ROST61\cite{rost2021} \\
 & mor41\_pr25 & 117 & 0 & 0 & 2029 & MOR41\cite{mor41_2018} \\
 & mor41\_pr24 & 120 & 0 & 0 & 1953 & MOR41\cite{mor41_2018} \\
 & femoco\_li2019\_hs & 225 & $-3$ & 35 & 4342 & \cite{li2019femoco} \\

%% file: generated/lb_tzvp_tiers.tex
def2-TZVP & L1 & 18 & 18 & 1.00--1.72 & 1.26 & 0.76--1.60 & 1.09 & 0 & 0 & 0 & 0 \\
 & L2 & 13 & 13 & 1.09--1.64 & 1.36 & 1.01--1.34 & 1.19 & 0 & 0 & 0 & 0 \\
 & L3 & 19 & 12 & 1.25--2.59 & 1.88 & 1.12--2.14 & 1.55 & 1 & 0 & 4 & 2 \\
 & L4 & 6 & 4 & 1.25--1.43 & 1.41 & 1.21--1.33 & 1.26 & 1 & 0 & 0 & 1 \\

%% file: generated/lb_bigbasis_tiers.tex
def2-TZVPD & L1 & 16 & 16 & 1.00--4.20 & 1.28 & 0.53--3.52 & 1.18 & 0 & 0 & 0 & 0 \\
 & L2 & 7 & 6 & 1.09--11.65 & 2.00 & 1.03--8.01 & 1.65 & 1 & 0 & 0 & 0 \\
 & L3 & 3 & 2 & 2.06--2.12 & 2.09 & 1.89--1.98 & 1.93 & 1 & 0 & 0 & 0 \\
 & L4 & 1 & 1 & 1.18--1.18 & 1.18 & 1.05--1.05 & 1.05 & 0 & 0 & 0 & 0 \\
\addlinespace
def2-QZVP & L1 & 8 & 8 & 1.08--1.38 & 1.17 & 0.95--1.24 & 1.06 & 0 & 0 & 0 & 0 \\
 & L3 & 3 & 3 & 1.62--2.12 & 1.89 & 1.40--1.79 & 1.64 & 0 & 0 & 0 & 0 \\

%% file: generated/lb_tzvp_open.tex
L7 C3GC stack & 101 & 2431 & $+1$ & 1 & 57 & 4080 & 22 & 1910 & $2\times10^{-10}$ \\
Triangulene-7 & 102 & 2562 & 0 & 6 & 26 & 1661 & 16 & 1182 & $4\times10^{-11}$ \\
Acene-16 & 102 & 2262 & 0 & 2 & 36 & 920 & 17 & 508 & $5\times10^{-12}$ \\
P-cluster P$^{\mathrm{N}}$ & 107 & 2357 & $-4$ & 32 & 401$^{\dagger}$ & 32532 & 801$^{\dagger}$ & 63744 & -- \\
Fe(II) SCO complex & 113 & 2629 & 0 & 4 & 389 & 18235 & 193 & 14652 & $+102.17$ \\
Fe(II) NHC complex & 124 & 2008 & 0 & 4 & 164 & 8065 & 68 & 4051 & $4\times10^{-10}$ \\
Triangulene-8 & 124 & 3169 & 0 & 7 & 28 & 2875 & 16 & 1960 & $9\times10^{-11}$ \\
Acene-20 & 126 & 2806 & 0 & 2 & 39 & 1476 & 18 & 820 & $4\times10^{-11}$ \\
S30L-11 complex & 140 & 3900 & $+1$ & 1 & 47 & 13540 & 21 & 7245 & $3\times10^{-10}$ \\
S12L-4a complex, cation & 148 & 3888 & $+1$ & 1 & 36 & 8975 & 18 & 5488 & $1\times10^{-10}$ \\
S12L-4a complex, anion & 148 & 3888 & $-1$ & 1 & 28 & 6766 & 16 & 4829 & $1\times10^{-11}$ \\
Synthetic P-cluster & 163 & 2867 & 0 & 34 & 401$^{\dagger}$ & 38946 & 138 & 17580 & -- \\
Fe$_4$S$_4$Ni$_2$ cluster & 166 & 2940 & 0 & 18 & 401$^{\dagger}$ & 70590 & 801$^{\dagger}$ & 141377 & -- \\
Fe(III)$_8$ cluster & 168 & 3545 & $+5$ & 40 & 401$^{\dagger}$ & 128356 & 801$^{\dagger}$ & 254735 & -- \\
Mn$_{12}$ cluster & 174 & 3562 & 0 & 56 & 90 & 21898 & 72 & 18529 & $7\times10^{-10}$ \\
S12L-7a Fe complex & 177 & 3701 & $+3$ & 1 & 76 & 13022 & 52 & 11000 & $-0.74$ \\
Fe--O--Fe porphyrin & 179 & 3477 & 0 & 10 & 78 & 13843 & 59 & 12336 & $5\times10^{-10}$ \\
Mixed-valent Co$_4$ & 190 & 4248 & $-1$ & 3 & 401$^{\dagger}$ & 194505 & 801$^{\dagger}$ & 389983 & -- \\
Mol.-muscle guest & 234 & 4304 & $+1$ & 1 & 45 & 4624 & 30 & 3655 & $4\times10^{-10}$ \\

%% file: generated/lb_cost_basis.tex
def2-SVP & L1 & 24 & 1.5 & 7 & 7 & 0.78 & 0.64 & 1.56 & 1.28 & 0.97 \\
 & L2 & 13 & 3.0 & 8 & 6 & 1.29 & 0.43 & 2.00 & 1.44 & 1.13 \\
 & L3 & 14 & 7.1 & 8 & 12 & 1.75 & 0.26 & 2.82 & 1.97 & 1.49 \\
 & L4 & 4 & 2.2 & 6 & 8 & 1.38 & 0.99 & 1.78 & 1.32 & 0.88 \\
\addlinespace
def2-TZVP & L1 & 18 & 3.4 & 7 & 6 & 0.80 & 0.22 & 1.48 & 1.26 & 1.09 \\
 & L2 & 13 & 51.9 & 8 & 6 & 2.79 & 0.06 & 1.83 & 1.36 & 1.19 \\
 & L3 & 12 & 90.7 & 8 & 11 & 7.93 & 0.06 & 2.69 & 1.88 & 1.55 \\
 & L4 & 4 & 11.3 & 7 & 8 & 0.75 & 0.07 & 1.73 & 1.41 & 1.26 \\
 & LECP & 29 & 11.3 & 11 & 9 & 0.82 & 0.08 & 1.89 & 1.42 & 1.32 \\
\addlinespace
def2-TZVPD & L1 & 16 & 5.1 & 6 & 6 & 0.81 & 0.12 & 1.54 & 1.28 & 1.18 \\
 & L2 & 6 & 189.7 & 8 & 6 & 3.36 & 0.02 & 3.33 & 2.00 & 1.65 \\
 & L3 & 2 & 100.1 & 7 & 10 & 5.09 & 0.05 & 2.81 & 2.09 & 1.93 \\
 & L4 & 1 & 7.3 & 9 & 8 & 1.49 & 0.20 & 1.38 & 1.18 & 1.05 \\
\addlinespace
def2-QZVP & L1 & 8 & 11.8 & 6 & 6 & 0.99 & 0.09 & 1.34 & 1.17 & 1.06 \\
 & L3 & 3 & 585.1 & 7 & 10 & 14.58 & 0.03 & 2.45 & 1.89 & 1.64 \\

%% file: generated/lb_single_tzvp.tex
170-atom RKS (3445 AO) & DIIS & -- & 19 & 1831 & -- & -- \\
 & ris & $\mathcal{J}=$spd, $g_{\mathrm{sw}}=0.1$ & 12 & 1447 & $-37$ & $-20.9$ \\
 & ris & $\mathcal{J}=$spd, $g_{\mathrm{sw}}=0.03$ & 13 & 1511 & $-32$ & $-17.5$ \\
 & ris & $\mathcal{J}=$sp, $g_{\mathrm{sw}}=0.1$ & 13 & 1488 & $-32$ & $-18.7$ \\
 & ris & $\mathcal{J}=$sp, $g_{\mathrm{sw}}=0.03$ (default) & 14 & 1575 & $-26$ & $-14.0$ \\
\addlinespace
660-atom RKS (13860 AO) & DIIS & -- & 22 & 40593 & -- & -- \\
 & ris & $\mathcal{J}=$sp, $g_{\mathrm{sw}}=0.03$ (default) & 14 & 34126 & $-36$ & $-15.9$ \\

%% file: generated/lb_switch_sweep.tex
$\norm{\mathbf{g}}<0.03$ & 0.016 & 57 & 12 & 69 & 17896 & $\checkmark$ & $7.7\times10^{-7}$ & $-$18465.912664 \\
$N_\mathrm{w}=10$ & 98.799 & 11 & 240 & 251 & 78049 & $\times$ & 87.59 & $-$3934.135876 \\
$N_\mathrm{w}=20$ & 37.390 & 21 & 230 & 251 & 77521 & $\times$ & 30.77 & $-$17436.655169 \\
$N_\mathrm{w}=30$ & 24.290 & 31 & 220 & 251 & 76286 & $\times$ & 21.25 & $-$17991.385396 \\
$N_\mathrm{w}=40$ & 17.502 & 41 & 210 & 251 & 75842 & $\times$ & 14.17 & $-$18217.461937 \\
$N_\mathrm{w}=50$ & 8.690 & 51 & 200 & 251 & 76079 & $\times$ & 8.01 & $-$18417.907634 \\
$N_\mathrm{w}=60$ & 35.585 & 61 & 190 & 251 & 75878 & $\times$ & 33.72 & $-$17386.019738 \\
$N_\mathrm{w}=70$ & 2.400 & 71 & 180 & 251 & 69294 & $\times$ & 0.78 & $-$18463.681532 \\

%% file: generated/lb_tzvp_unpaired.tex
P-cluster P$^{\mathrm{N}}$ & 107 & 401$^{\dagger}$ & 32532 & 801$^{\dagger}$ & 63744 & -- \\
Fe(II) SCO complex & 113 & 389 & 18235 & 193 & 14652 & +102.17 \\
Synthetic P-cluster & 163 & 401$^{\dagger}$ & 38946 & 138 & 17580 & -- \\
Fe$_4$S$_4$Ni$_2$ cluster & 166 & 401$^{\dagger}$ & 70590 & 801$^{\dagger}$ & 141377 & -- \\
Fe(III)$_8$ cluster & 168 & 401$^{\dagger}$ & 128356 & 801$^{\dagger}$ & 254735 & -- \\
S12L-7a Fe complex & 177 & 76 & 13022 & 52 & 11000 & $-$0.74 \\
Mixed-valent Co$_4$ & 190 & 401$^{\dagger}$ & 194505 & 801$^{\dagger}$ & 389983 & -- \\
Fe$_4$S$_4$(SCH$_3$)$_4$ & 28 & 238 & 4216 & 102 & 1979 & $-$0.04 \\
Fe(II) porphyrin & 89 & 401$^{\dagger}$ & 16811 & 155 & 8188 & -- \\

%% file: generated/revision_funcstats.tex
PBE & 27 & 1.50 & 1.20 & 23 & 0.22 \\
$\omega$B97X & 28 & 1.55 & 1.31 & 27 & 0.04 \\
HF & 25 & 1.46 & 1.25 & 21 & 0.07 \\